\documentclass[10pt,letterpaper,final,oneside,titlepage]{book}
\usepackage[utf8]{inputenc}
\usepackage{amsmath}
\usepackage{amsfonts}
\usepackage{amssymb}
\usepackage{gensymb}
\usepackage{tabularx}
\usepackage{mathtools}
\usepackage{graphicx}
\usepackage{wrapfig}
\usepackage{color}
\usepackage{enumitem}
\usepackage{placeins}
\usepackage{caption}
\usepackage{subcaption}
\usepackage{multicol}
\usepackage[usenames,dvipsnames,svgnames,table]{xcolor}
\usepackage[font=small,labelfont=bf]{caption}
\usepackage[icon=Comment, color=yellow]{pdfcomment} %
\usepackage{listings}
\usepackage{titlesec} %
\usepackage{enumitem}%
\usepackage[T1]{fontenc}
\usepackage{booktabs,tikz}
\usepackage{csquotes}
\usepackage{parskip}
\usepackage{threeparttable}
\usepackage{rotating} %

\usepackage{array} %

\usepackage[version=4]{mhchem}
\usepackage{siunitx}
\usepackage{longtable,tabularx}

\newcommand{\m}[1]{${#1}$}
\newcommand{\mbf}[1]{$\mathbf{#1}$}

\newcommand{\textbfit}[1]{\textbf{\textit{#1}}}

\usepackage{./tex-support/jplTitle}
\graphicspath{
{./images/}
{./tex-support/}
}

\titleformat
{\chapter} %
[hang] %
{\bfseries\LARGE} %
{\thechapter } %
{2.5ex} %
{
} %
[
\vspace{-1.5ex}%
\rule{\textwidth}{0.3pt}%
\vspace{-2.5ex}
] %

\def\twodigits#1{%
  \ifnum#1<10 0\fi
  \number#1}

\usepackage[english]{babel}
\usepackage{hyperref}
\hypersetup{
    colorlinks=true,
    linkcolor=blue,
    filecolor=magenta,      
    urlcolor=cyan,
    citecolor=blue,
}
\usepackage{enumitem}

\usepackage{lipsum}

\usepackage{pdflscape}

\usepackage{wrapfig}
\usepackage{floatflt}

\usepackage{caption}
\usepackage{longtable}
\usepackage{multicol}

\usepackage{afterpage}
\usepackage[normalem]{ulem}

\usepackage[capitalize,noabbrev,nameinlink]{cleveref}
\newcommand{\ignore}[1]{}  %
\usepackage{booktabs}
\usepackage{siunitx}
\newcommand{\ra}[1]{\renewcommand{\arraystretch}{#1}}
\usepackage{outlines}
\usepackage{bm}
\usepackage{balance}

\title{Lunar Crater Radio Telescope (LCRT) on the Far-Side of the Moon} 
\subtitle{NASA Innovative Advanced Concepts (NIAC) Phase 2 Report}
\affiliation{NASA Jet Propulsion Laboratory \\ California Institute of Technology}
\distro{\textcopyright $\thinspace$ 2023 California Institute of Technology. U.S. Government sponsorship acknowledged.}

\date{March 4, 2023}

\begin{document}
\frontmatter
\maketitle
\setcounter{secnumdepth}{5}
\setcounter{tocdepth}{5}
\tableofcontents
\chapter{Biography of Authors}

\begin{multicols}{2}

\begin{wrapfigure}{r}{0.15\textwidth}
    \centering
    \vspace{0pt}
    \includegraphics[width=0.145\textwidth]{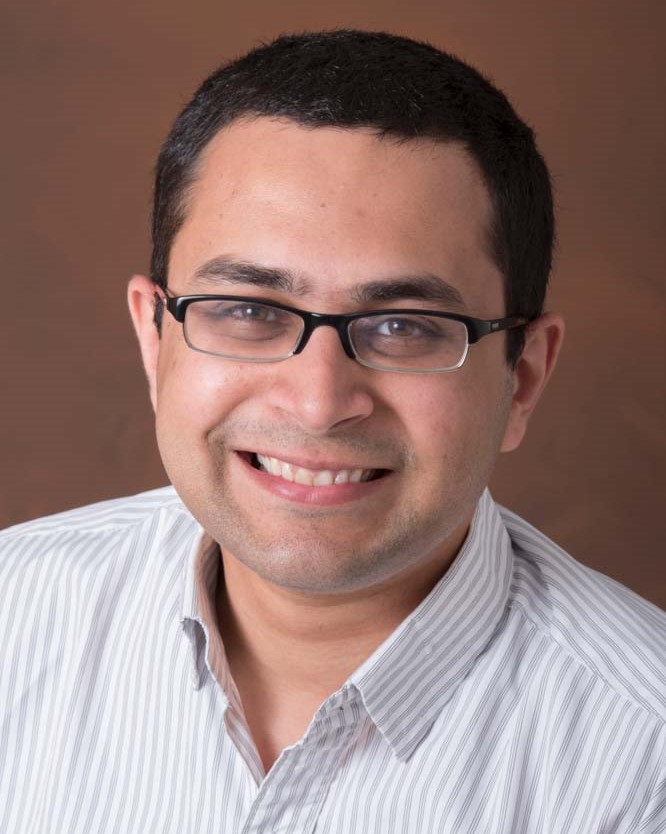}
\end{wrapfigure}
\textbf{Dr. Saptarshi Bandyopadhyay} is a Robotics Technologist at the NASA Jet Propulsion Laboratory, California Institute of Technology, where he develops novel algorithms for future multi-agent and swarm missions. In 2020, he was named a NASA NIAC fellow for his work on the Lunar Crater Radio Telescope on the far-side of the Moon. He received his Ph.D. in Aerospace Engineering in 2016 from the University of Illinois at Urbana-Champaign, USA, where he specialized in probabilistic swarm guidance and distributed estimation. He earned his Bachelors and Masters degree in Aerospace Engineering in 2010 from the Indian Institute of Technology Bombay, India, where as an undergraduate, he co-founded and led the institute’s student satellite project Pratham, which was launched into low Earth orbit in September 2016. His engineering expertise stems from a long-standing interest in the science underlying space missions, since winning the gold medal for India at the 9th International Astronomy Olympiad held in Ukraine in 2004. Saptarshi’s current research interests include robotics, multi-agent systems and swarms, dynamics and controls, estimation theory, probability theory, and systems engineering. He has published more than 70 papers in journals and refereed conferences.
In 2006 summer, he performed research in radio astronomy at the Giant Metrewave Radio Telescope (GMRT), Pune, India.

\begin{wrapfigure}{r}{0.15\textwidth}
    \centering
    \vspace{-10pt}
    \includegraphics[width=0.145\textwidth]{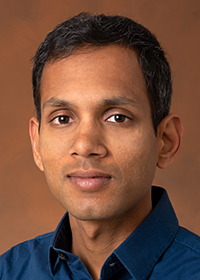}
\end{wrapfigure}
\textbf{Dr. Ashish Goel} is a Robotics Technologist at the Jet Propulsion Laboratory in the Robotic Surface Mobility group. Ashish received his Masters and PhD in Aeronautics and Astronautics from Stanford University where he worked with Prof. Sigrid Close, developing sensors and techniques for the detection and characterization of meteoroid and orbital debris impacts in space. He received his bachelor’s degree in Engineering Physics from Indian Institute of Technology Bombay. Prior to joining JPL, Ashish also worked as a postdoctoral researcher with Prof. Sergio Pellegrino in the Graduate Aerospace Laboratories at Caltech. He developed optimized trajectories for a planar formation of space solar power satellites. He also served as a systems engineer and worked on the design of flight electronics for the Autonomous Assembly of a Reconfigurable Space Telescope (AAReST) project.

\begin{wrapfigure}{r}{0.15\textwidth}
    \centering
    \vspace{-10pt}
    \includegraphics[width=0.145\textwidth]{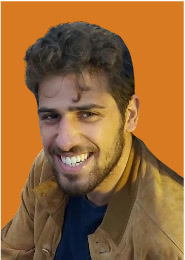}
\end{wrapfigure} \textbf{Mr. Dario Pisanti} is a PhD student in the Cosmology, Space Science and Space Technology program, at Scuola Superiore Meridionale (Naples, Italy). His research interests include autonomous robotic systems in space science and exploration, and data analysis techniques for observational and theoretical 21-cm cosmology. Dario received his M.Sc. and B.Sc. in Aerospace Engineering at University of Naples Federico II. After an internship at the Microgravity Research Centre of the Université Libre de Bruxelles (Belgium) focusing on experimental investigation of thermal control systems in microgravity, he participated in the European Space Agency’s 72nd Parabolic Flight Campaign in Bordeaux (France) to test artificial self-emulsification of chemical systems in low gravity conditions. Dario joined the Jet Propulsion Laboratory, California Institute of Technology in October 2021 as Visiting Student Researcher to work in the science team of the Lunar Crater Radio Telescope project. 

\begin{wrapfigure}{r}{0.15\textwidth}
    \centering
    \vspace{-10pt}
    \includegraphics[width=0.145\textwidth]{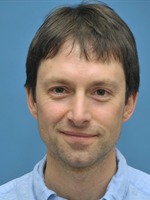}
\end{wrapfigure}
\textbf{Dr. Joseph Lazio} is Chief Scientist of the Interplanetary Network Directorate at the Jet Propulsion Laboratory, California Institute of Technology.  The Interplanetary Network Directorate manages the Deep Space Network for NASA's Space Communications and Navigation (SCaN) Division. He received his Ph.D. from Cornell University, was a U.S. National Research Council Research Associate at the U.S. Naval Research Laboratory, and was a Radio Astronomer on the staff of the U.S. NRL, before joining JPL.  He is the Project Scientist for the Sun Radio Interferometer Space Experiment and was the Deputy Principal Investigator for the proposed Dark Ages Radio Explorer (DARE).  He has served as Project Scientist for the Square Kilometre Array (SKA); the Deputy Director of the Lunar University Network for Astrophysics Research (LUNAR); and as Project Scientist for the U.S. Virtual Astronomical Observatory.  He also observes routinely with the world's premier ground based radio telescopes, including the Expanded Very Large Array, the Very Long Baseline Array, the Green Bank Telescope, the Giant Metrewave Radio Telescope, and the Australia Telescope Compact Array.

\begin{wrapfigure}{r}{0.15\textwidth}
    \centering
    \vspace{-10pt}
    \includegraphics[width=0.145\textwidth]{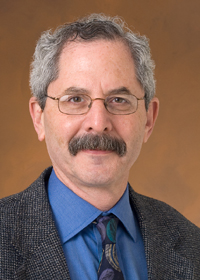}
\end{wrapfigure}
\textbf{Dr. Paul Goldsmith} is Senior Research Scientist and Group Supervisor at JPL. His recent work has focused on determining time scales of processes associated with the formation of molecular clouds and young stars. This has included use of atomic hydrogen in molecular clouds as a tracer of their evolution and history. Goldsmith has also worked on determining the conditions for formation of massive stars by using molecular line and dust continuum emission. He has also been using specific tracers of chemistry in the interstellar medium to assess the impact of star formation on surrounding molecular cloud material via heating of dust, shock waves, and other processes. Goldsmith is the Project Scientist for GUSTO, a NASA Balloon mission that will map the Milky Way in three critical fine structure lines following its launch in 2021.

\begin{wrapfigure}{r}{0.15\textwidth}
    \centering
    \vspace{-10pt}
    \includegraphics[width=0.145\textwidth]{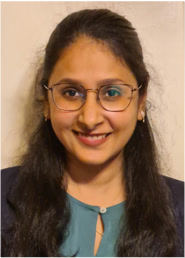}
\end{wrapfigure}
\textbf{Dr. Gaurangi Gupta} has been working as a post-doctoral researcher at the NASA Jet Propulsion Laboratory (JPL), California Institute of Technology, USA since August 2021. She is currently working on the antenna development for the missions involving radio telescope, radars and satellite communication. She completed her Masters and PhD in Electrical Engineering from the Indian Institute of Technology (IIT) Kanpur, India in 2014 and 2020, respectively. During her PhD, she worked on the design and development of low-profile antennas with meta-surface reflectors. She worked as a research associate at IIT Kanpur during 2020-2021, where she worked on phased array antennas for satellite on the move application in collaboration with Honeywell India. She was awarded the Indo-US Fellowship during 2018-2019, to work as a visiting scholar at the Remote Sensing Center, University of Alabama. She developed low-profile antennas and contributed to the ongoing radar development for glacial ice imaging. She has published 30+ papers in journals and conferences, and is a recipient of multiple best paper awards and travel grants in IEEE conferences. She also received the JPL Team Award for Mars Helicopter Operations for enabling rapid and highly accurate communication link accounting for Mars surface topology.

\begin{wrapfigure}{r}{0.15\textwidth}
    \centering
    \vspace{-10pt}
    \includegraphics[width=0.145\textwidth]{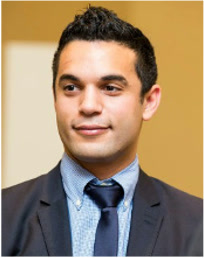}
\end{wrapfigure}
\textbf{Dr. Nacer Chahat} received the Master’s degree in electrical engineering from the Ecole Supérieur d’ingénieurs de Rennes (ESIR), Rennes, France, in 2009; the Master’s degree in telecommunication and the Ph.D. degree in signal processing and telecommunications from the Institute of Electronics and Telecommunications of Rennes (IETR), University of Rennes 1, Rennes, France, in 2009 and 2012, respectively. He is a Senior Antenna/Microwave Engineer with the National Aeronautics and Space Administration (NASA) Jet Propulsion Laboratory (JPL), California Institute of Technology, Pasadena, CA. Since 2013, he has been a Microwave/Antenna Engineer with NASA’s Jet Propulsion Laboratory and he has been Technical Section Staff. He is currently the Payload System Engineer lead on the SWOT mission. 
He has authored and coauthored more than 100 technical journal articles and conference papers, has written four book chapters, and also holds several patents. His research interests include deployable antennas for CubeSat and small satellites, spacecraft antennas for telecommunications, RADAR, imaging systems, metasurface antennas and metasurface beam steering antennas.

\begin{wrapfigure}{r}{0.15\textwidth}
    \centering
    \vspace{-10pt}
    \includegraphics[width=0.145\textwidth]{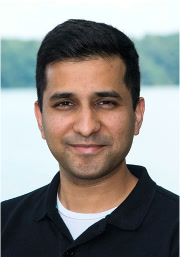}
\end{wrapfigure}
\textbf{Dr. Vinod Gehlot} is JPL Postdoctoral Fellow in the Maritime and Multi-Agent Autonomy Group. At JPL, he has contributed to the following: Quantum algorithm development for robotics, Anchor development and deployment for the Lunar Crater Radio Telescope, Message Passing Software stack for Vision-based multi-agent simulations. Currently at JPL he is involved inthe Guidance, Navigation and Control (GNC) and Dynamics of MSR’s Sample Recovery Helicopters (SRH). He received his Bachelor of Science and Master of Science degrees in aerospace engineering from Embry-Riddle Aeronautical University in Daytona Beach, Fl, and his Ph.D. from the University of Tennessee, Knoxville, under Dr. Mark J. Balas. Before JPL, Vinod worked as a Research Engineer in the Mechanical Engineering Department at Texas A\&M Engineering Experiment Station (TEES). Besides his publications in Quantum and Multi-agent systems and Control, Vinod has also published three patents (two issued) on mechanical mechanisms for the counter-rotation of axial compressors in gas turbine engines.

\columnbreak

\begin{wrapfigure}{r}{0.15\textwidth}
    \centering
    \vspace{0pt}
    \includegraphics[width=0.145\textwidth]{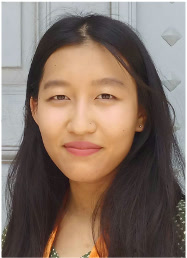}
\end{wrapfigure}
\textbf{Ms. Rebecca Wang} is a Ph.D. student in the Department of Aeronautics and Astronautics at Stanford University. Previously, she received her B.S. in Aerospace Engineering and B.A. in Mathematics at The University of Texas at Austin. She has engineering internship experiences at various organizations across startups, private companies, and federal organizations. She conducted device fabrication research during undergrad in a wearable electronics lab and now has interests in navigation, robotics, and autonomous systems in graduate school.

\begin{wrapfigure}{r}{0.15\textwidth}
    \centering
    \vspace{-10pt}
    \includegraphics[width=0.145\textwidth]{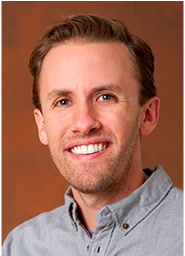}
\end{wrapfigure}
\textbf{Dr. Patrick McGarey} is a Sr. Mechanical Engineer at Blue Origin within the Space Resources Program. Patrick received his PhD in Aerospace Engineering from the University of Toronto, where he was a visiting Fulbright Scholar. Prior to his current role, Patrick was a Robotics Technologist for NASA's Jet Propulsion Laboratory specializing in tethered systems, instruments, and mobile robotics. His current research is focused on the development of new technologies to enable a future where millions of people live and work in Space for the benefit of Earth.

\begin{wrapfigure}{r}{0.15\textwidth}
    \centering
    \vspace{-10pt}
    \includegraphics[width=0.145\textwidth]{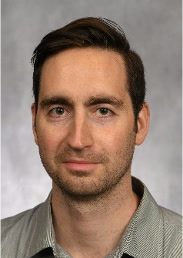}
\end{wrapfigure}
\textbf{Dr. Benjamin Byron} is a postdoctoral scholar in the Planetary Interiors and Geophysics group at the NASA Jet Propulsion Laboratory, where he investigates the thermophysical properties of the lunar surface as a member of the LRO Diviner team. He received a PhD in Physics from the University of Texas at San Antonio, where his research focused on lunar regolith physical properties and surface alteration processes using ultraviolet data from the LRO LAMP instrument. Benjamin additionally holds an M.S in Physics from the University of Texas at San Antonio and a B.S. in Physics from the University of Texas at Dallas. His research involves 1D heat flow modeling and making model-data comparisons using orbital remote sensing observations to investigate the material properties of the lunar regolith.

\columnbreak

\begin{wrapfigure}{r}{0.15\textwidth}
    \centering
    \vspace{0cm}
    \includegraphics[width=0.145\textwidth]{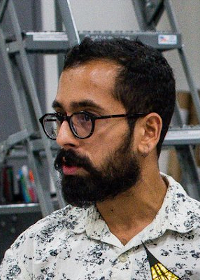}
\end{wrapfigure}
\textbf{Prof. Manan Arya} directs the Morphing Space Structures Lab at Stanford University, focusing on developing and maturing novel concepts for high-performance lightweight shape-changing spacecraft structures. Prof. Arya has published 20+ journal papers, conference papers, book chapters, and holds 5 US patents related to deployable spacecraft structures. Prior to joining Stanford, he was a Technologist in the Advanced Deployable Structures Group at the Jet Propulsion Laboratory, California Institute of Technology, where he led the development of deployable lightweight reflectarrays and unfolding structures for the Starshade Technology Development effort. He has extensive experience in the design, simulation, fabrication, metrology, and testing of precision deployable and composite structures. He received his PhD from the California Institute of Technology, working with Prof. Sergio Pellegrino on novel packaging methods for large spacecraft structures for space-based solar power.

\begin{wrapfigure}{r}{0.15\textwidth}
    \centering
    \vspace{-10pt}
    \includegraphics[width=0.145\textwidth]{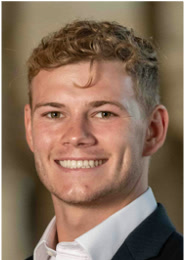}
\end{wrapfigure}
\textbf{Mr. J. T. Herrscher} is an Undergraduate Researcher in the Morphing Space Structures Laboratory at Stanford University under Manan Arya. At Stanford, he is pursuing a Bachelor’s degree in Aeronautics/Astronautics and a Master’s degree in Management Science \& Engineering. His research/academic interests include structures, propulsion, and mission design. He is also president of Stanford’s Tau Beta Pi engineering honors society and a varsity pole vaulter. 

\begin{wrapfigure}{r}{0.15\textwidth}
    \centering
    \vspace{-10pt}
    \includegraphics[width=0.145\textwidth]{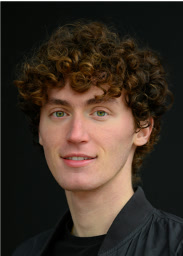}
\end{wrapfigure}
\textbf{Mr. Alessandro Verniani} is a graduate student at the University of Colorado, Boulder studying Aerospace Engineering and Bioastronautics. He worked on deployable parabolic reflector design for LCRT as an intern at the NASA Jet Propulsion Laboratory and conducted research on self-deploying origami structures as an undergraduate in the Morphing Structures Lab at the University of California, Irvine. Alessandro previously interned at SpaceX, Virgin Galactic, ThinkOrbital, Northrop Grumman, and Relativity Space.

\newpage

\begin{wrapfigure}{r}{0.15\textwidth}
    \centering
    \vspace{0cm}
    \includegraphics[width=0.145\textwidth]{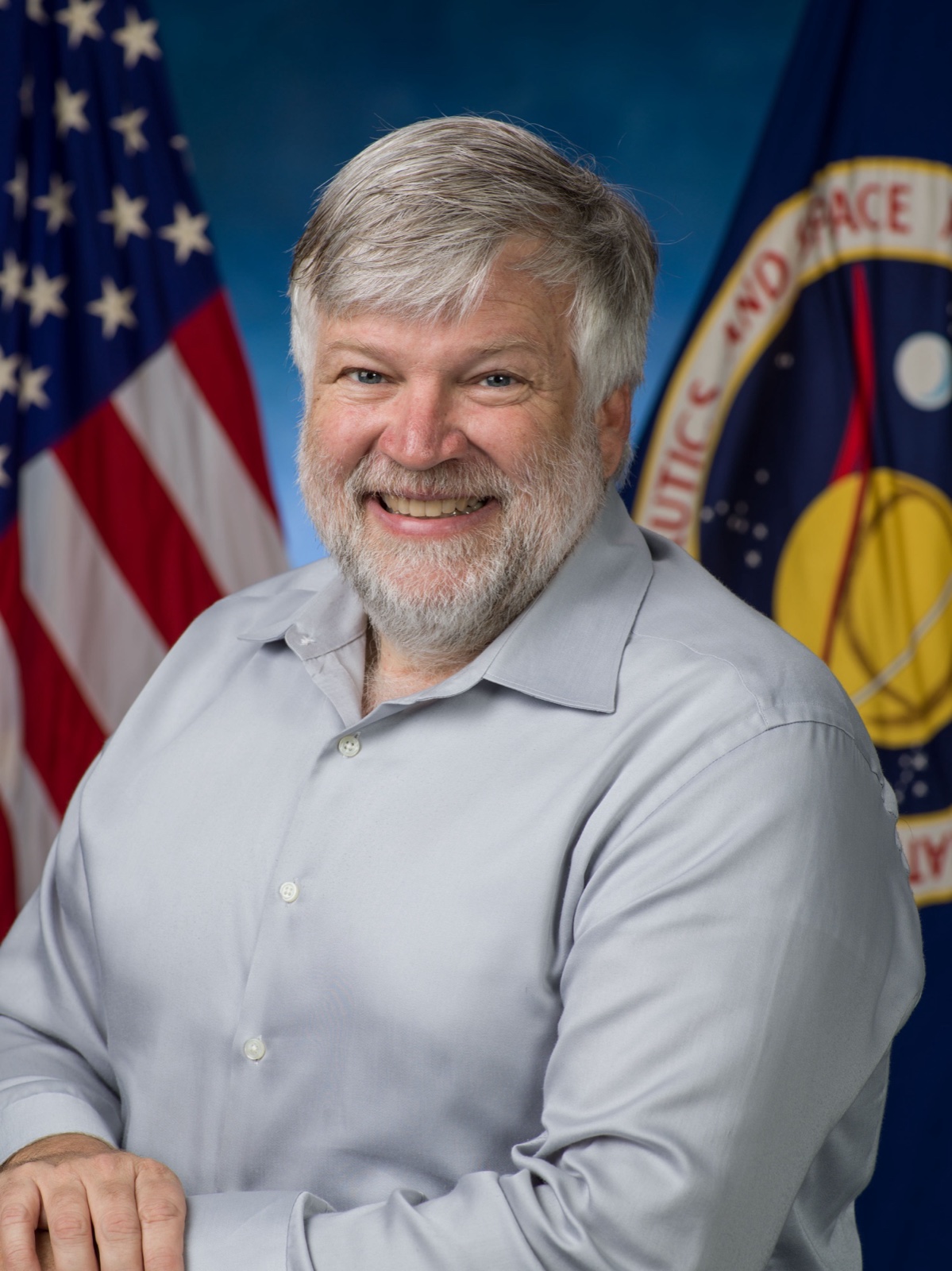}
\end{wrapfigure}
\textbf{Mr. Kenneth Jenks} has over three decades of experience at NASA. He conducts research in cable-crawler robotics. He wrote software for the Space Shuttle Remote Manipulator System (RMS), including the RMS Situation Awareness Display (RSAD) and the Bird’s Eye View (BEV) prototype, the first Virtual Reality application flown in space. He contributed to NASA artificial intelligence software for Mission Control and to the development of Robonaut R1A, a humanoid robot, part of a development project conducted by the Dexterous Robotics Laboratory at NASA's Johnson Space Center.

\begin{wrapfigure}{r}{0.15\textwidth}
    \centering
    \vspace{-10pt}
    \includegraphics[width=0.145\textwidth]{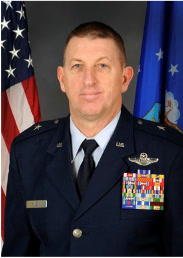}
\end{wrapfigure}
\textbf{Brigadier General Ronald W. Wilson (Ret.)} served as the Director of the Joint Staff for the Michigan National Guard. In this role, General Wilson oversaw the coordination and integration of Army and Air assets to support Michigan in the domestic operations enterprise. As Director of the Joint Staff, he versed the coordination and integration of Army and Air Force forces in supporting Michigan’s role in protecting the homeland.  He also assisted the Michigan Air National Guard Commander in the administration of units located at Selfridge ANG Base, Battle Creek Air National Guard Base and the Combat Readiness Training Center in Alpena, Michigan.
General Wilson received his commission as a second lieutenant in 1983 through the University of Wisconsin-Superior Reserve Officer Training Corps Program. He served eight years on active duty primarily as an A-10 pilot before joining the Michigan Air National Guard.  He has served in numerous assignments in both flying and operations, as well as command positions from the squadron through wing level. General Wilson has deployed in support of multiple operations including Operations Southern Watch, Allied Force, Iraqi Freedom, and Enduring Freedom. Prior to assuming his military position as Director of the Joint Staff, General Wilson was Commander, 110th Attack Wing, Battle Creek Air National Guard Base, Michigan.
General Wilson has brought his many years of experience to the LCRT team.  General Wilson has spent the last several years in a master’s program at American Public University, gaining a master’s degree in Space Studies, with a concentration on astronomy.  His thesis, culminating his master’s degree is exploring the utilization of active surface being applied to the LCRT. To include active surface General Wilson has been also exploring lunar dust and laser mitigation technology for LCRT.

\columnbreak

\begin{wrapfigure}{r}{0.15\textwidth}
    \centering
    \vspace{0cm}
    \includegraphics[width=0.145\textwidth]{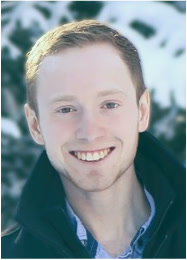}
\end{wrapfigure}
\textbf{Mr. Robert Miller} is a Systems Engineer in the Advanced Design Engineering group at the NASA Jet Propulsion Laboratory, California Institute of Technology. In this role, he works on mission formulation, proposals, and flight projects. Robert has previously worked on the Lunar Flashlight and Lunar Trailblazer missions as a Systems Engineer. He also develops new models and tools used to rapidly explore the mission trade space. Robert holds an M.S. in Astronautical Engineering from the University of Southern California and a B.S. in Mechanical Engineering from the University of Alaska Fairbanks.

\begin{wrapfigure}{r}{0.15\textwidth}
    \centering
    \vspace{-10pt}
    \includegraphics[width=0.145\textwidth]{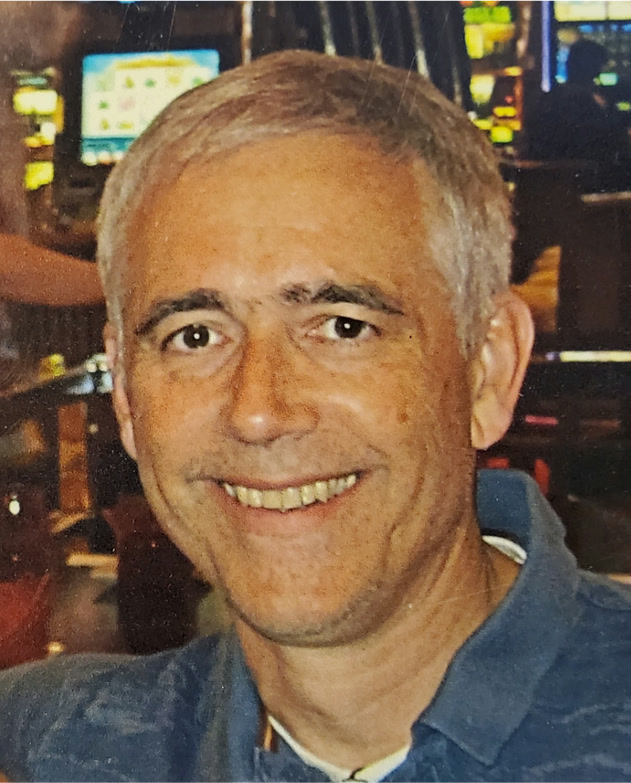}
\end{wrapfigure}
\textbf{Mr. David C Bugby} has developed a variety of thermal switching devices/systems for flight that include the Mars Curiosity SAM instrument normal-operation DTE thermal switch, the Mars Reconnaissance Orbiter CRISM instrument methane cryogenic diode heat pipe, and the upcoming Farside Seismic Suite (FSS) instrument reverse-operation DTE thermal switch/propylene mini-LHP; over the last four decades with SAIC, TRW, ATK/Swales, and JPL. On-going JPL technology development projects include the ARTEMIS-T project, which is developing lunar night survivable designs for magnetometers, seismometers, and IR spectrometers, the Extended Stroke and Miniaturized ROD-TSW projects, which extend the applicability of the 2500:1 ON/OFF ratio ROD-TSW thermal switch, a device developed by Mr. Bugby at JPL in 2017, and the NASA/GCD-funded PALETTE project, which is developing thermal technologies to enable lunar/planetary instruments to survive for extended periods in extreme environments without radioisotopes.

\begin{wrapfigure}{r}{0.15\textwidth}
    \centering
    \vspace{-10pt}
    \includegraphics[width=0.145\textwidth]{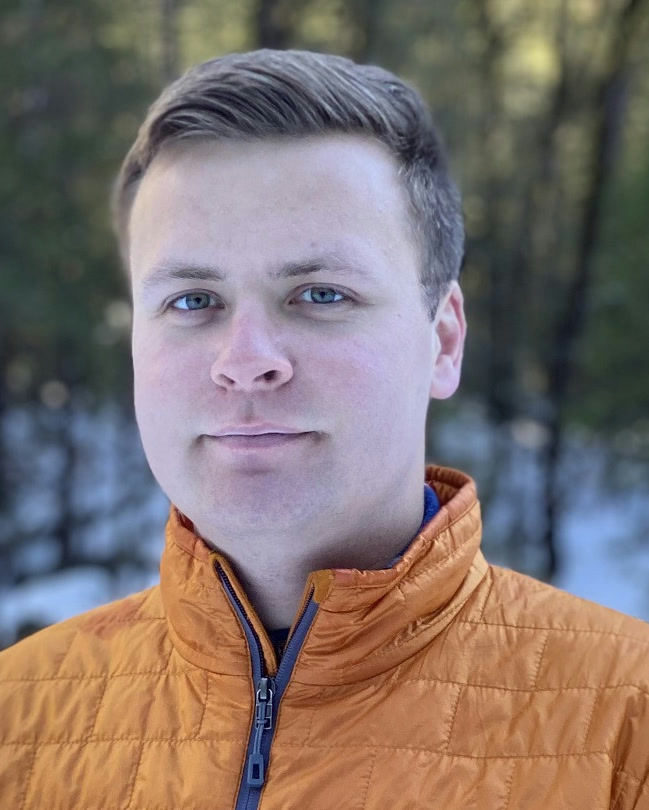}
\end{wrapfigure}
\textbf{Mr. Kurt Gonter} is a Systems Engineer in the Advanced Thermal Modeling and Concepts group at NASA’s Jet Propulsion Laboratory. He received his B.S. in Aerospace Engineering from The University of Maryland and M.S. in Astronautical Engineering from the University of Southern California. At JPL, he worked as a Tactical Downlink Lead on the Mars Science Laboratory mission and lead the effort to deliver improved thermal models to reduce rover energy usage on Mars. On the Mars 2020 mission, he supported thermal hardware fabrication, testing, integration, and mission operations from launch through landing. In recent years he has performed thermal analysis for a number of lunar mission concepts including Moon Diver and Intrepid, and he currently leads the thermal design and implementation for two CLPS missions, Far-side Seismic Suite and Pilot Excavator, both of which implement novel thermal technologies to survive the extreme lunar surface environment. His professional interests include advanced thermal modeling techniques, technologies enabling lunar environment survival, dust mitigation, and data visualization.

\begin{wrapfigure}{r}{0.15\textwidth}
    \centering
    \vspace{-10pt}
    \includegraphics[width=0.145\textwidth]{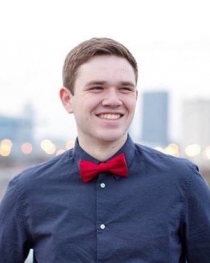}
\end{wrapfigure}
\textbf{Dr. Preston Culbertson} is a postdoctoral scholar in the AMBER Lab at Caltech, researching safe methods for robot planning and control using onboard vision. Preston completed his PhD at Stanford University, working under Prof. Mac Schwager, where his research focused on collaborative manipulation and assembly with teams of robots. In particular, Preston's research interests include integrating modern techniques for computer vision with methods for robot control and planning that can provide safety guarantees. Preston received the NASA Space Technology Research Fellowship (NSTRF) and the "Best Manipulation Paper" award at ICRA 2018.

\begin{wrapfigure}{r}{0.15\textwidth}
    \centering
    \vspace{-10pt}
    \includegraphics[width=0.145\textwidth]{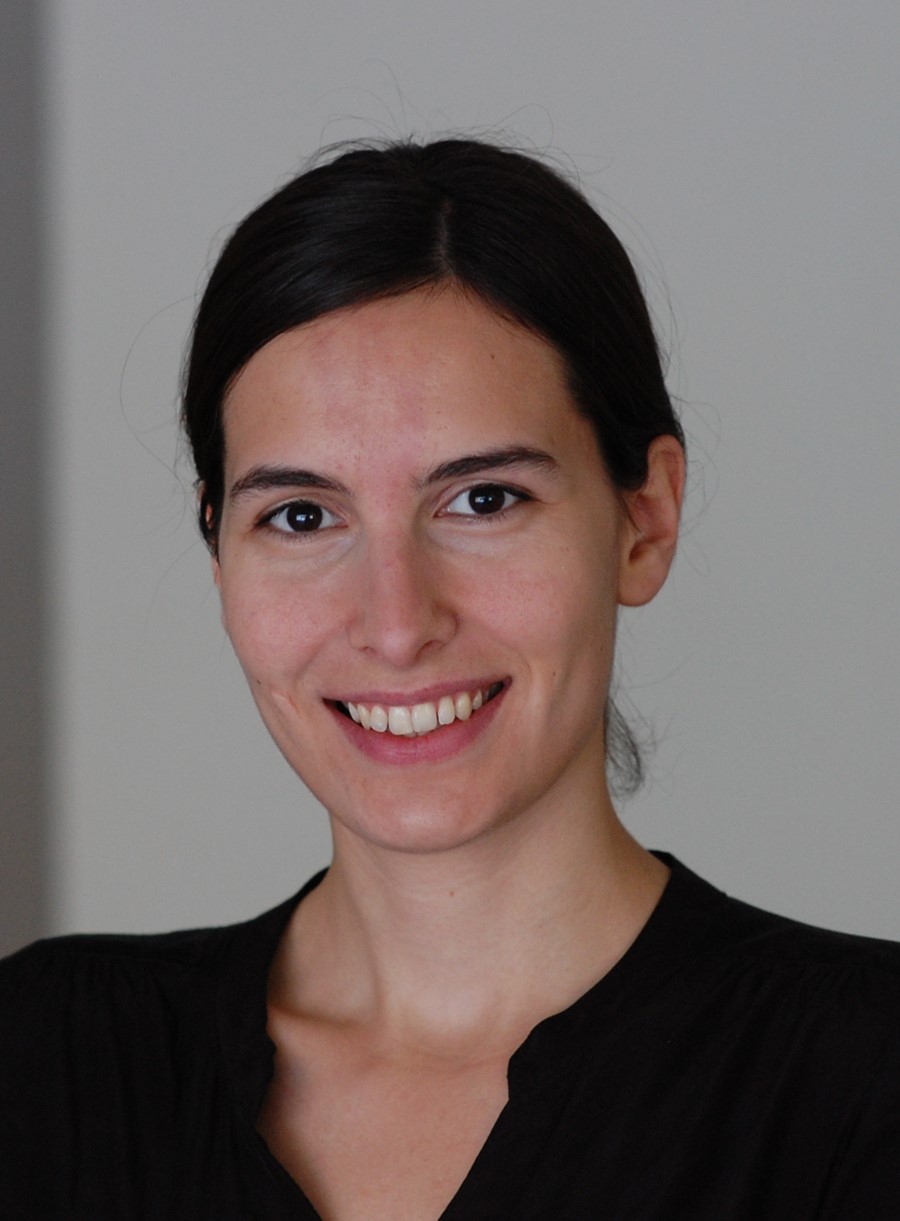}
\end{wrapfigure}
\textbf{Dr. Melanie Delapierre} is a Product Design FEA engineer at Apple Inc and was formerly a Postdoctoral Scholar in the Dynamics and Structures group at the Jet Propulsion Laboratory. She received her PhD in Space Engineering from the California Institute of Technology, where she studied the dynamics and stability of spinning membranes as novel space structures. She holds a Master’s degree in Space Engineering from Caltech and a Bachelor’s degree in Mechanical Engineering from Ecole Polytechnique in France. Her research interests include deployment of lightweight structures,  topology optimization, and dynamic simulations.

\begin{wrapfigure}{r}{0.15\textwidth}
    \centering
    \vspace{-10pt}
    \includegraphics[width=0.145\textwidth]{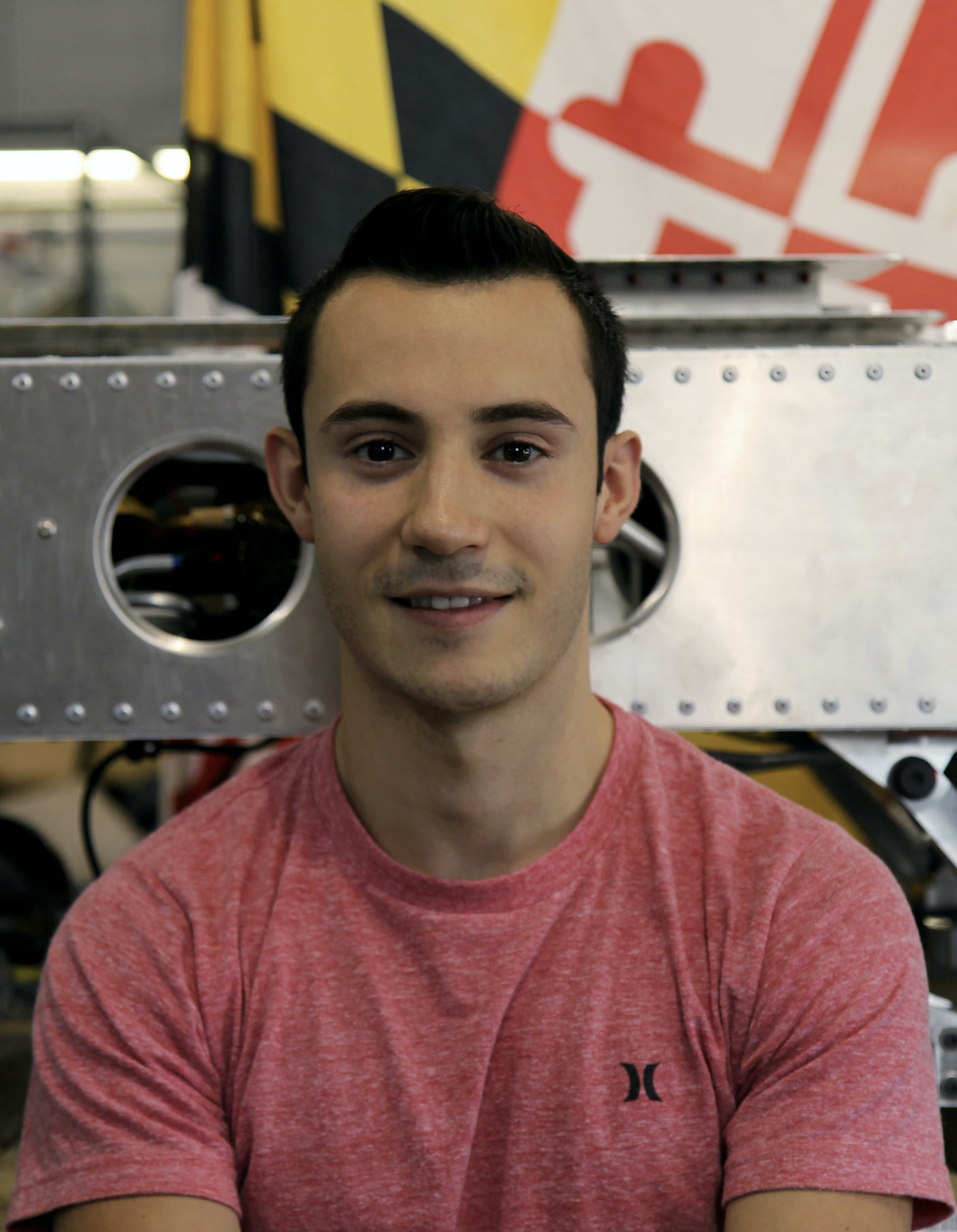}
\end{wrapfigure}
\textbf{Mr. Ramin Rafizadeh} is a Systems Engineer at the Jet Propulsion Laboratory in the Systems Integrations and Test group working on Assembly, Test, and Launch Operations (ATLO) for the Europa Clipper mission. He graduated with Honors in Aerospace Engineering from the University of Maryland College Park, Clark School of Engineering. His primary research focus was centered around autonomous space robotics where he had key roles in multiple labs such as the Space Systems Laboratory (SSL) and the Collective Dynamics and Control Lab (CDCL). Prior to joining JPL, he was also a member of the Engineering and Robotics Laboratory at the National Institute of Standards and Technology (NIST) where he researched cybersecurity implementation for Industrial Control Systems and produced guidelines implementing specific measures in order to create a safer environment. He has completed two internships with NASA’s Jet Propulsion Laboratory. During his first internship, he supported the Mars Science Laboratory’s Curiosity Rover sampling system team. The following year he was invited back to serve as a Co-Investigator on this study and supported CubeSat R\&D in the Mobility and Robotic Systems Multi-Agent Autonomy group which demonstrated novel technologies never flown before. 

\begin{wrapfigure}{r}{0.15\textwidth}
    \centering
    \vspace{-10pt}
    \includegraphics[width=0.145\textwidth]{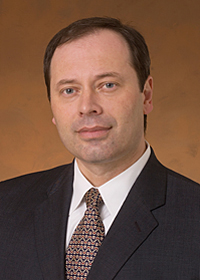}  
\end{wrapfigure}
\textbf{Dr. Adrian Stoica} has thirty years of R\&D experience in autonomous systems, developing novel adaptive, learning and evolvable hardware techniques and embedding them into electronics and intelligent information systems, for applications ranging from measurement equipment to space avionics to robotics. He has done pioneering work in humanoid robot learning by imitation, hardware security including anti-tamper, brain-computer interfaces including multi-brain fusion for joint decision making, shadow biometrics, shape-changing robots, human-oriented robotics. He is a member of the board of Governors of IEEE Systems, Man, and Cybernetics Society (since 2015). He founded 3 conferences: NASA/ESA Conference on Adaptive Hardware and Systems (AHS, since 1999), Emerging Security Technologies (since 2006) and the AT-EQUAL series (Advanced Technologies for Enhanced Quality of Life) which included the HUMASCEND conference (Human-Machine Systems, Cyborgs and Enhancing Devices 2011-2014). 
He is currently the Group Supervisor of the Robotic Systems Estimation, Decision, and Control Group at JPL, Caltech and a NIAC Fellow in 2013 and 2015.

\begin{wrapfigure}{r}{0.15\textwidth}
    \centering
    \vspace{-10pt}
    \includegraphics[width=0.145\textwidth]{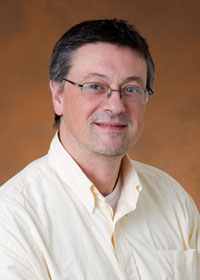}
\end{wrapfigure}
\textbf{Dr. Marco Quadrelli} has been at the Jet Propulsion Laboratory, California Institute of Technology since 1997, where he has worked as Research Technologist in the Mobility and Robotic Systems Section and in the Guidance and Control Section. He has been a visiting scientist at the Harvard-Smithsonian Center for Astrophysics, did post-doctoral work in computational micro-mechanics at the Institute of Paper Science and Technology in Atlanta, and has been a Lecturer in Aerospace Engineering both at JPL and at the Caltech Graduate Aeronautical Laboratories. He has been involved in spacecraft stability, dynamics and control of tethered space systems, formation flying, 

\newpage
distributed spacecraft and robots, inflatable apertures, hypersonic entry and aero-maneuvering, 
precision landing with controlled decelerators, adaptive structures for planetary sampling, and guidance, navigation and control of spacecraft swarms.

\begin{wrapfigure}{r}{0.15\textwidth}
    \centering
    \vspace{-10pt}
    \includegraphics[width=0.145\textwidth]{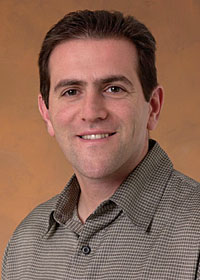}
\end{wrapfigure}
\textbf{Dr. Issa Nesnas} is a principal technologist and the supervisor of the Robotic Mobility group at the Jet Propulsion Laboratory with over two decades of research in space robotics and industrial automation. He leads research in autonomy and mobility with a focus on extreme terrain access and microgravity mobility.  He contributed to the development of autonomous rover navigation and visual target tracking and participated in the development of the Curiosity and Mars 2020 rovers.  Dr. Nesnas served on NASA’s Capability Leadership Team for Autonomy and was the co-chair for NASA’s Technology Roadmaps for Robotics and Autonomous Systems.  He holds several patents and has over fifty publications in this field. He holds a B.E. degree in Electrical Engineering from Manhattan College and a M.S. and Ph.D. in Mechanical Engineering with a specialization in robotics from the University of Notre Dame.

\columnbreak

\begin{wrapfigure}{r}{0.15\textwidth}
    \centering
    \vspace{0pt}
    \includegraphics[width=0.145\textwidth]{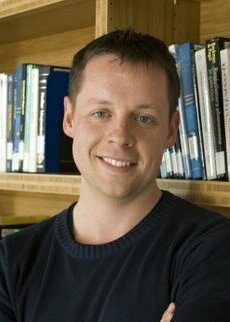}
\end{wrapfigure}
\textbf{Dr. Gregg Hallinan} is Professor of Astronomy at Caltech, and Director of the Owens Valley Radio Observatory (OVRO), a new radio telescope that images the entire sky continuously searching for radio emission from extrasolar planets, imaging Cosmic Dawn, monitoring of the Sun and Jupiter, and ionospheric studies. He is PI of the DSA FRB Experiment. His primary interests are the magnetic fields of exoplanets, brown dwarfs and stars and all sources of transient radio emission.

\begin{wrapfigure}{r}{0.15\textwidth}
    \centering
    \vspace{-10pt}
    \includegraphics[width=0.145\textwidth]{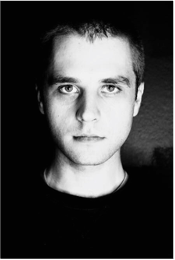}
\end{wrapfigure}
\textbf{Volodymyr Vustyansky} is a Ukrainian Computer Graphics Artist who specializes in creating representational images and videos for architectural projects of various scales. Even before he got his bachelor's degree in architecture from Kyiv National University of Construction and Architecture in 2017, he started his career working in architecture and design studios. With experience working in well-known architecture visualization studios such as Doug and Wolf, he is currently working on the most ambitious architectural projects from different parts of the world as a senior artist in Playtime Studio in Barcelona, Spain. In addition to working in the studio, Volodymyr works on personal projects, experimenting with color and composition affecting the viewer, and projects outside the architectural industry, such as the NASA NIAC LCRT project.

\end{multicols}

\chapter{Acknowledgment}

This research was carried out at the Jet Propulsion Laboratory, California Institute of Technology, under a contract with the National Aeronautics and Space Administration. \copyright 2023 All rights reserved.
This research was funded by the NASA Innovative Advanced Concepts (NIAC) Phase 2 program. 

Cost disclaimer: The cost information contained in this document is of a budgetary and planning nature and is intended for informational purposes only. It does not constitute a commitment on the part of JPL and/or Caltech.

The authors would also like to thank the following people for their invaluable feedback and for lending their scientific and technical expertise to this study:
\begin{itemize}

\item NIAC Program managers Michael R. Lapointe (NASA MSFC), John Nelson (NASA HQ), Ron Turner (NASA HQ), Frank A. Spellman (NASA HQ), Katherine M. Reilly (NASA HQ) and NIAC-appointed reviewers Shaun Azimi (NASA JSC), Jack Burns (University of Colorado Boulder) for excellent feedback during the reviews, 

\item Amir Rahmani (JPL), Cecile Jung-Kubiak (JPL), Alfred Nash (JPL, Team X), Valerie Scott (JPL, Team X), Tilman Spohn (International Space Science Institute), Bruce McClintock (Rand Corporation) for overall discussions about the project

\item Jack Burns (University of Colorado Boulder), Amit Vishwas (Cornell University), David Bacon (University of Portsmouth), Adam Amara (University of Portsmouth), Adrian Liu (University of Toronto), David Rapetti (NASA Ames Research Center/USRA), Yashwant Gupta (Tata Institute of Fundamental Research), Sue Heatherly (Green Bank Observatory), John Rather (Oakridge National Laboratory), Michelle Creech-Eakman (New Mexico Tech), John Mather (NASA GSFC) for science discussions

\item Paolo Focardi (JPL), Joseph Vacchione (JPL), Jan Tauber (ESA Moonlight) for RF discussions

\item Mac Schwager (Stanford), Colby Barritt (Hexagon Company), Kargl Gunter (Max-Planck Institute), Greg Jimmerson (Tethers Unlimited), Paul van Susante (Michigan Technology University), Kevin DuPriest (Planetoid Mines) for robotics and anchors

\item Katherine M. Reilly (NASA HQ), Lt Col Bruce Medaugh (Battle Creek ANG Star Base) for outreach
\end{itemize}

\mainmatter
\chapter{Executive Summary}

An ultra-long-wavelength radio telescope on the far-side of the Moon has significant advantages compared to Earth-based and Earth-orbiting telescopes, including: 
\begin{itemize}
    \item Enabling observations of the early Universe at wavelengths longer than 10~meters (i.e., frequencies below 30~MHz), at which critical cosmological signatures from the ``Dark Ages'' are predicted to appear~\cite{Ref:Furlanetto2019_Astro_White_paper}. 
    These wavelengths cannot be observed from Earth-surface or Earth-orbit, due to ionospheric absorption and reflection \cite{Ref:Datta2016_Ionosphere,Ref:Shen2020_Ionospheric}.
    \item  The Moon acts as a physical shield, isolating a lunar surface telescope from radio interference or noise sources from the Earth's surface, the ionosphere, Earth-orbiting satellites, and the Sun's radio emission during the lunar night~\cite{bassett2020RFI}.
\end{itemize}

\begin{figure}[!h]
	\centering
	\includegraphics[width=0.95\textwidth]{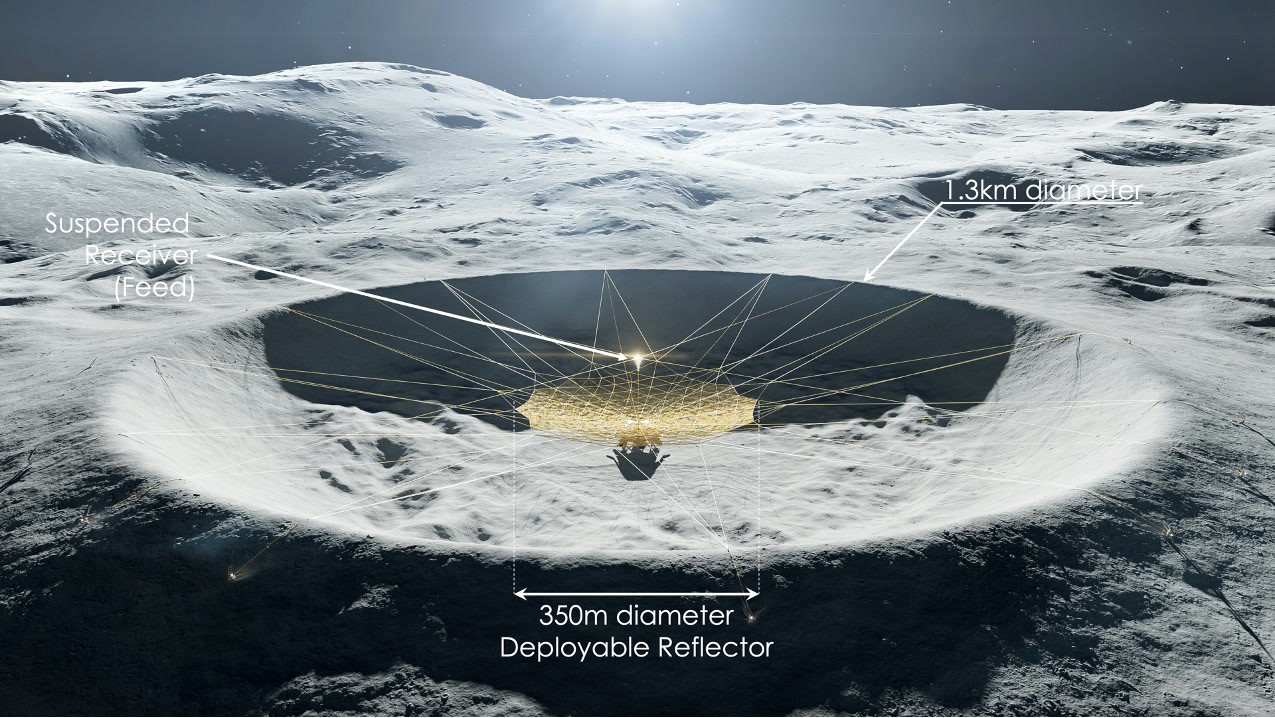}
	\caption{Concept art of LCRT (artist Volodymyr Vustyansky)} 
	\label{fig:LCRT_Concept_Art}
\end{figure}

We propose to design a Lunar Crater Radio Telescope (LCRT) on the far side of the Moon.
We will deploy a wire-mesh in a 1.3~km diameter lunar crater on the far side, with suitable depth-to-diameter ratio, to form a parabolic reflector with a 350~m diameter (See Fig.~\ref{fig:LCRT_Concept_Art}). 
LCRT will be one of the largest filled-aperture radio telescope in the Solar System; larger than the former Arecibo telescope (305~m diameter, 3~cm--1~m wavelength band, 0.3~GHz--10~GHz frequency band)~\cite{Ref:Giovanelli05} 
but smaller than the Five-hundred-meter Aperture Spherical radio Telescope (FAST) (500~m diameter, 0.1--4.3~m wavelength band, 60~MHz--3000~MHz frequency band)~\cite{Ref:Nan06} on Earth.
LCRT would enable important scientific discoveries in the field of cosmology by observing the early Universe in the 6--64~m wavelength band (i.e. 4.7--47~MHz frequency band), which has not been explored for cosmological observations to date.

\section{NIAC Phase II Key Findings \label{sec:Phase1_findings}}

Here we summarize the key findings from the NIAC Phase~II study, which are explained in detail in this report and our recent publications (Ref.~\cite{Ref:Wang23_LCRT,Ref:Arya23_LCRT,Ref:Goel22_LCRT,Ref:Gupta22_LCRT,Ref:Culbertson22_LCRT}).
In this report, we do not restate the results from our NIAC Phase I study \cite{Ref:Bandyopadhyay2021_NIAC_Phase1_Report}.

\begin{figure}[!h]
	\centering
	\includegraphics[width=\textwidth]{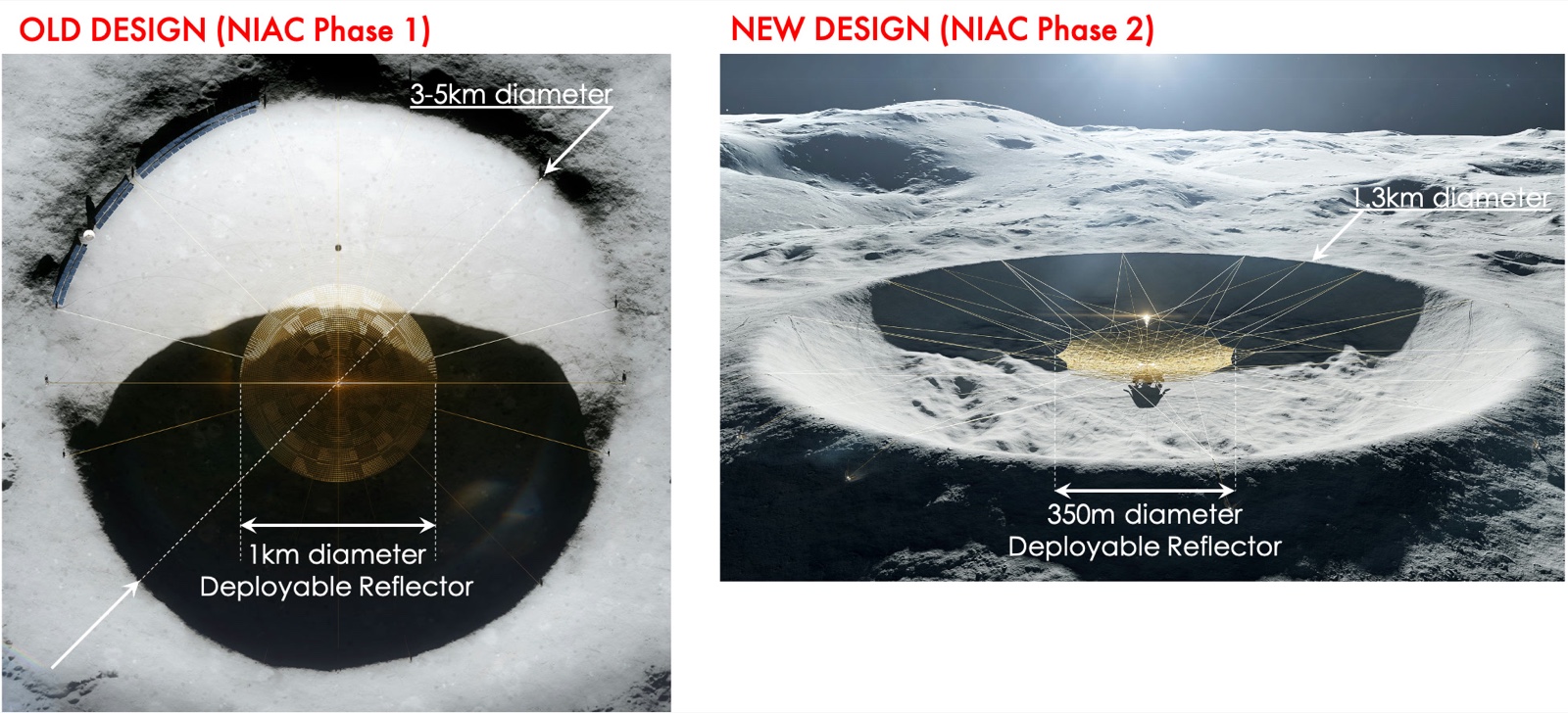}
	\caption{LCRT size change from 1~km-diameter to 350~m-diameter} 
	\label{fig:LCRT_resize}
\end{figure}

\noindent \textcolor{magenta}{\textbf{Key Finding 1:}} We changed the size of LCRT from 1~km-diameter (during NIAC Phase 1) to 350~m-diameter (during NIAC Phase 2), as shown in Fig.~\ref{fig:LCRT_resize}. The reasons are as follows: 

\begin{itemize}

\item \textit{Science Justification}: First, we show in Section~\ref{sec:Science_obj_Global_signal} that LCRT can only measure the global 21~cm signal from the Dark Ages, and not the spatial frequencies hidden inside the global signal. 
We believe that measuring only the global 21~cm signal is a sufficiently challenging scientific goal for LCRT (which is analogous to the global Cosmic Microwave Background Radiation (CMBR) signal measured by Penzias and Wilson in 1965 \cite{Ref:Penzias1965measurement}). 
Hence LCRT's Science Traceability Matrix (STM) in Table~\ref{tab:Science_Traceability_Matrix} focuses on this science objective.
 
Once the global 21~cm signal is well understood, then future interferometry telescopes will focus on the the spatial frequencies hidden inside the global signal (which is analogous to the faint anisotropy in CMBR measured by Cosmic Background Explorer (COBE) spacecraft in 1990s and Wilkinson Microwave Anisotropy Probe (WMAP) spacecraft in 2000s). 

\item \textit{RF Justification}: Next, we provide RF-based reasoning for LCRT's new size in Section~\ref{sec:RF_LCRT_size_350m}. In Table~\ref{tab:RF_sidelobe_suppression}, we show that the side lobe suppression and angular resolution of the 350~m-diameter telescope across all frequencies in 4.7--47~MHz is adequate for achieving a signal-to-noise ratio of 5--10. 
This was deemed sufficient for achieving the science objectives, after accounting for other losses during the construction/deployment process as shown in the science error budget in Fig.~\ref{fig:science_error_budget}. 

\end{itemize}

\noindent \textcolor{magenta}{\textbf{Key Finding 2:}} We selected a 1.3~km-diameter crater on the far-side of the Moon, for building LCRT (see Section~\ref{sec:LCRT_selected_crater}). 
Lunar Reconnaissance Orbiter (LRO) spacecraft took images of our selected crater and provided us a 1~meter/pixel resolution Digital Elevation Model (DEM), as shown in  Fig.~\ref{fig:Selected_crater_LROC_NAC}.
We also studied the mechanical and electromagnetic properties of the regolith and subsurface around this selected crater, and used it for anchor design in Section~\ref{sec:Anchoring} and simulating the RF performance of LCRT inside the crater in Section~\ref{sec:RF_lunar_crater}. 

\noindent \textcolor{magenta}{\textbf{Key Finding 3:}} We selected the projectile-based anchor and lift wires deployment over the rover-based deployment options in the Concept of Operations (ConOps) trade-space in Fig.~\ref{fig:conops_tradespace} because: 

\begin{itemize}
\item During NIAC Phase 2, we reduced LCRT's diameter to 350~m-diameter.
The reduced size of the lunar crater (diameter $<$1.6~km) is already within the range of existing projectile-based deployment mechanisms, as shown in Section~\ref{sec:Lit_survey_projectiles}.

\item Simulations with realistic rover travel times in Section~\ref{sec:multi-rover-scheduling} showed that either multiple ($\geq$8) rovers are necessary to construct LCRT during one lunar day (thereby increasing cost); or the rovers have to survive lunar night (thereby increasing technology challenges in rover design). 

\item Projectile-based deployment needs only one lunar lander in the center of the crater. Whereas rover-based deployments need at least one more lander on the lunar crater rim, thereby increasing mission cost and complexity. 

\end{itemize}

Hence, the projectile-based anchor and lift wires deployment is the best strategy for constructing LCRT. 
Further technology details are given in Chapter~\ref{ch:Anchor_and_Deployment}.   
We recognize that this approach is a high-risk high-reward option, hence we plan to mitigate these risks by doing the following:
\begin{itemize}
\item In Section~\ref{sec:Redundancy_to_Failures}, we show that the deployment scheme is robust to at least 1 lift wire deployment failure. 

\item In future designs, we will add multiple anchors per lift wire. 

\item Over this decade, we plan to mature this technology to TRL~6 using the Commercial Lunar Payload Services (CLPS) program.
\end{itemize}

\begin{figure}[!h]
  \centering
    \includegraphics[width=1\textwidth]{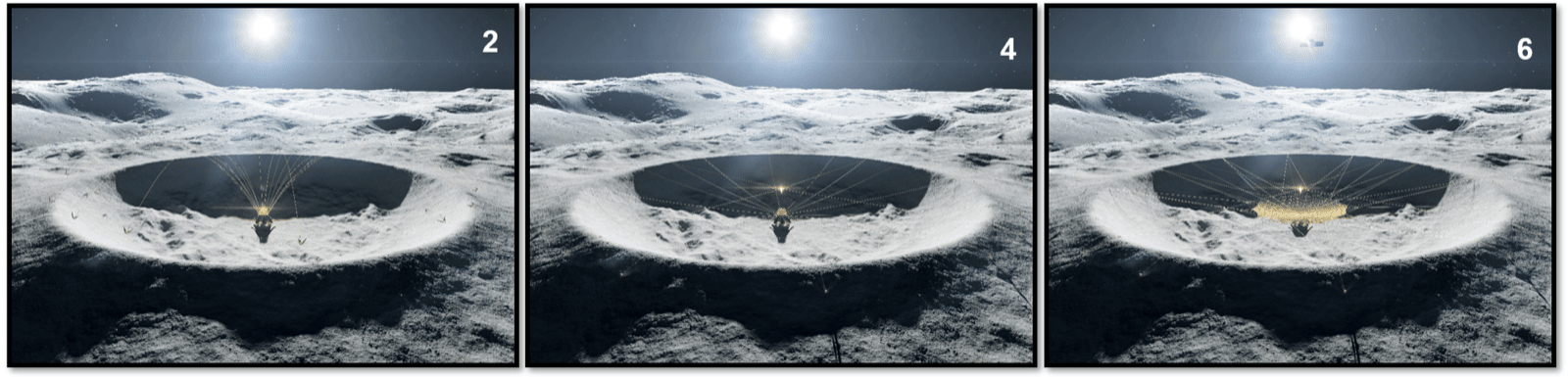}
    \caption{ConOps for building LCRT, shows Phases (2), (4) and (6)}
    \label{fig:Conops-small}
\end{figure}

\noindent \textcolor{magenta}{\textbf{Key Finding 4:}} The six steps in the ConOps shown in Fig.~\ref{fig:Conops-small}, which utilizes only one lunar lander and projectile-based anchor and lift wire deployment to build the 350~m-diameter LCRT inside the selected crater, are as follows:\footnote{See deployment video here: \url{https://youtu.be/MDYkL0krPmw?t=495}}
\begin{enumerate}

    \item A single lunar lander lands at the center of the chosen crater, carrying all the components necessary for building LCRT. See potential lunar landers in Section~\ref{sec:Potential_Lunar_Landers}, LCRT's mass and volume budget in Section~\ref{sec:Mass_Volume_Budget}, and launch configuration Computer-Aided Design (CAD) in Section~\ref{sec:Launch_Config}.

    \item Sixteen projectile-based anchors and lift wires are fired in pairs from the lunar lander using a compressed-gas launcher system. Twelve of these are for the reflector and four for the feed. The design of these anchors and projectile-based deployment mechanism are discussed in Sections~\ref{sec:Anchoring} and \ref{sec:Deployment} respectively. 
    
    \item Once all the anchors have landed on the rim of the crater, the lander slowly starts reeling in each lift wire connected to anchor until the anchor has dug into the regolith such that it can support the necessary loads. 
    
    \item Active, motorized pulley systems are reeled out along the length of the feed anchor lines. The feed along with receiver electronics is then lifted above the lander by a distance of 175~m to position it at the focus of the reflector. 

    \item Similar active pulley systems are used to unfurl the stowed reflector along twelve radially symmetric anchor lines into a 350~m diameter paraboloid shape. These active pulley systems, deployment and robustness to failures are discussed in Section~\ref{sec:Active_Pulley}.
    
    \item The telescope is calibrated using on-board metrology systems, and an orbital beacon satellite to commission it for science operations. An electrical cable running from the lander to the feed supplies power and relays digitized data from the receiver. The power and data budgets are shown in Sections~\ref{sec:Power_Budget} and \ref{sec:Data_Budget} respectively.
    
\end{enumerate}

Note that all the above steps are completed during one lunar day, after which, the telescope has no moving parts. 
Science operations are only carried out during the lunar night, when the temperature is relatively stable (varying within $100\pm10$~K).
LCRT's cost estimate of \$2.6~billion is discussed in Section~\ref{sec:Cost_Estimate}.

\newpage
\noindent \textcolor{magenta}{\textbf{Key Finding 5:}}
We believe the LCRT concept as a whole is currently at Concept Maturity Level (CML)~3. 
The individual component technologies are at Technology Readiness Level (TRL)~3. 
For example, we show:
\begin{itemize}

\item In Chapter~\ref{ch:Anchor_and_Deployment}, we present designs and detailed analysis of the anchors, projectile-based deployment system, lift wires, and active pulleys. We also demonstrate proof of concept using an experimental anchor prototype being tested in lunar regolith simulant in Fig.~\ref{fig:exp_anchor}.

\item  In Chapter~\ref{sec:Reflector_wire_mesh}, we present detailed analysis of the structural design of the reflector and feed, and demonstrate proof of concept using a 1~m subscale reflector prototype in Fig.~\ref{fig:test_article_ab}.

\item In Chapter~\ref{sec:RF_performance}, we present designs and detailed analysis of the RF performance of the reflector and feed, including RF performance of LCRT inside the lunar crater environment in Section~\ref{sec:RF_lunar_crater}.  

\end{itemize} 

\begin{figure}[h!]
\centering
\includegraphics[width=1\linewidth]{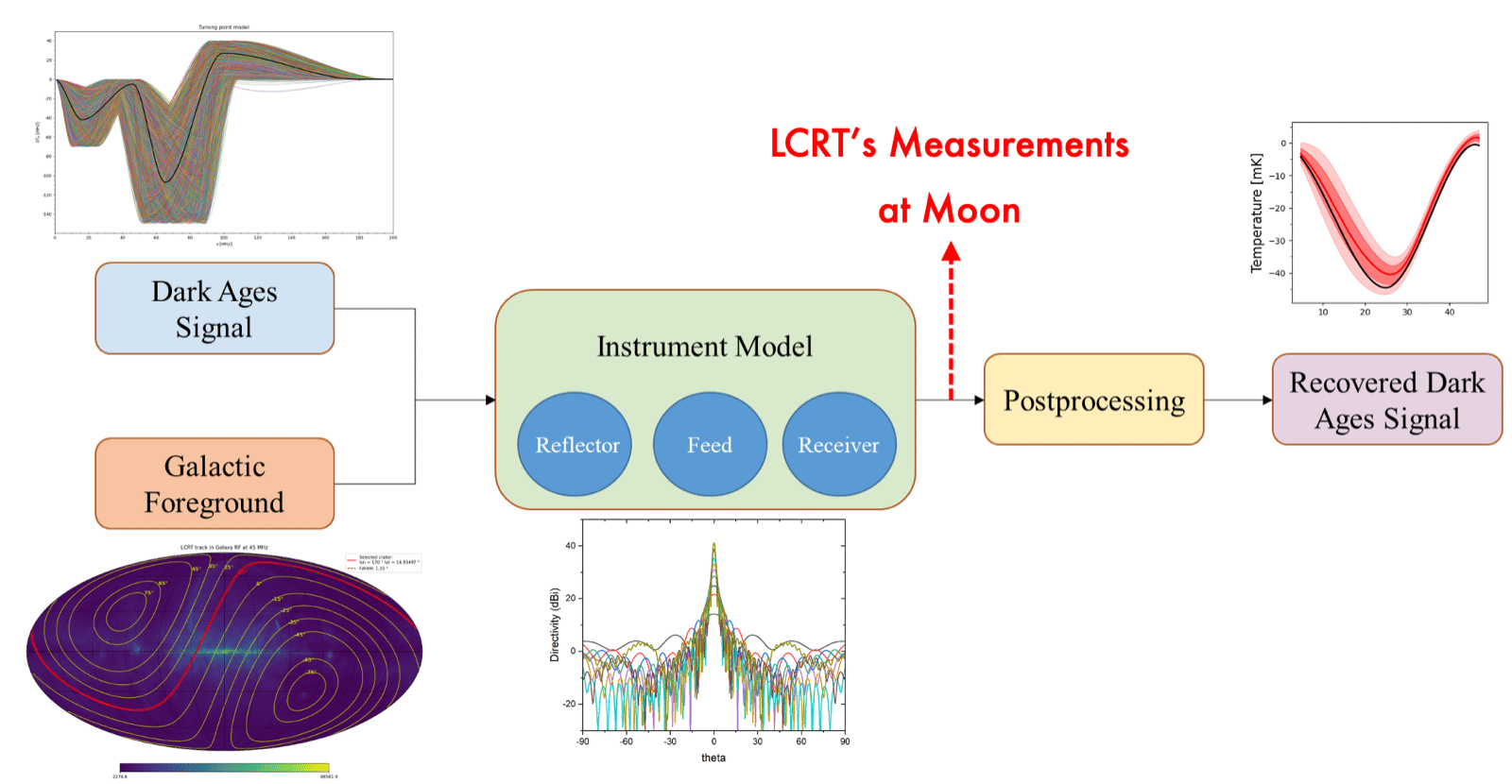}
\caption{Schematic of the LCRT Science Forward Model.}
\label{fig:sfm_with_pics}
\end{figure}

\noindent \textcolor{magenta}{\textbf{Key Finding 6:}}
We show that LCRT can indeed achieve the science objective of measuring the global 21~cm signal from the Dark Ages: 
\begin{itemize}

\item First, we present LCRT's Science Traceability Matrix (STM) in Table~\ref{tab:Science_Traceability_Matrix}.

\item Next, we developed a Science Forward Model, shown in Fig.~\ref{fig:sfm_with_pics} and discussed in Section~\ref{sec:SFM}, to recreate LCRT's measurements on the Moon; which is a convolution of the true Dark Ages Signal (Section~\ref{sec:Dark_Ages_Signal}), the Galactic Foreground Noise (Section~\ref{sec:Galactic_Foreground_Noise}), and the errors introduced by LCRT's instrument model (Fig.~\ref{fig:science_error_budget}) which includes regolith dielectric effects, feed blockage, feed alignment errors and reflector shape errors. 

\item Finally, we developed a postprocessing step combining Maximum Likelihood Estimation and pattern recognition techniques, that recovers the Dark Ages signal, using various models about the noise sources. 
In Fig.~\ref{fig:sfm_CDFbiasRMS_BinsEffect_1yr}, we bound our confidence in the recovered Dark Ages signal as a function of LCRT's mission duration, which has been varied from 1~year to 20~years.

\end{itemize}

As shown in Section~\ref{sec:Astro_Decadal}, the 2020 Astrophysics Decadal Survey \cite{Ref:NAP26141} recommended an Early Universe Cosmology and Fundamental Physics Probe mission (cost cap \$1.5 Billion) for the next decade (2030--2040). We believe LCRT is the leading candidate for this probe-class mission! 

Moreover, a complementary strategy to build LCRT with the Artemis mission is discussed in Chapter~\ref{ch:Synergy_with_Artemis}.

\begin{figure}[!h]
    \centering
    \includegraphics[width=0.6\textwidth]{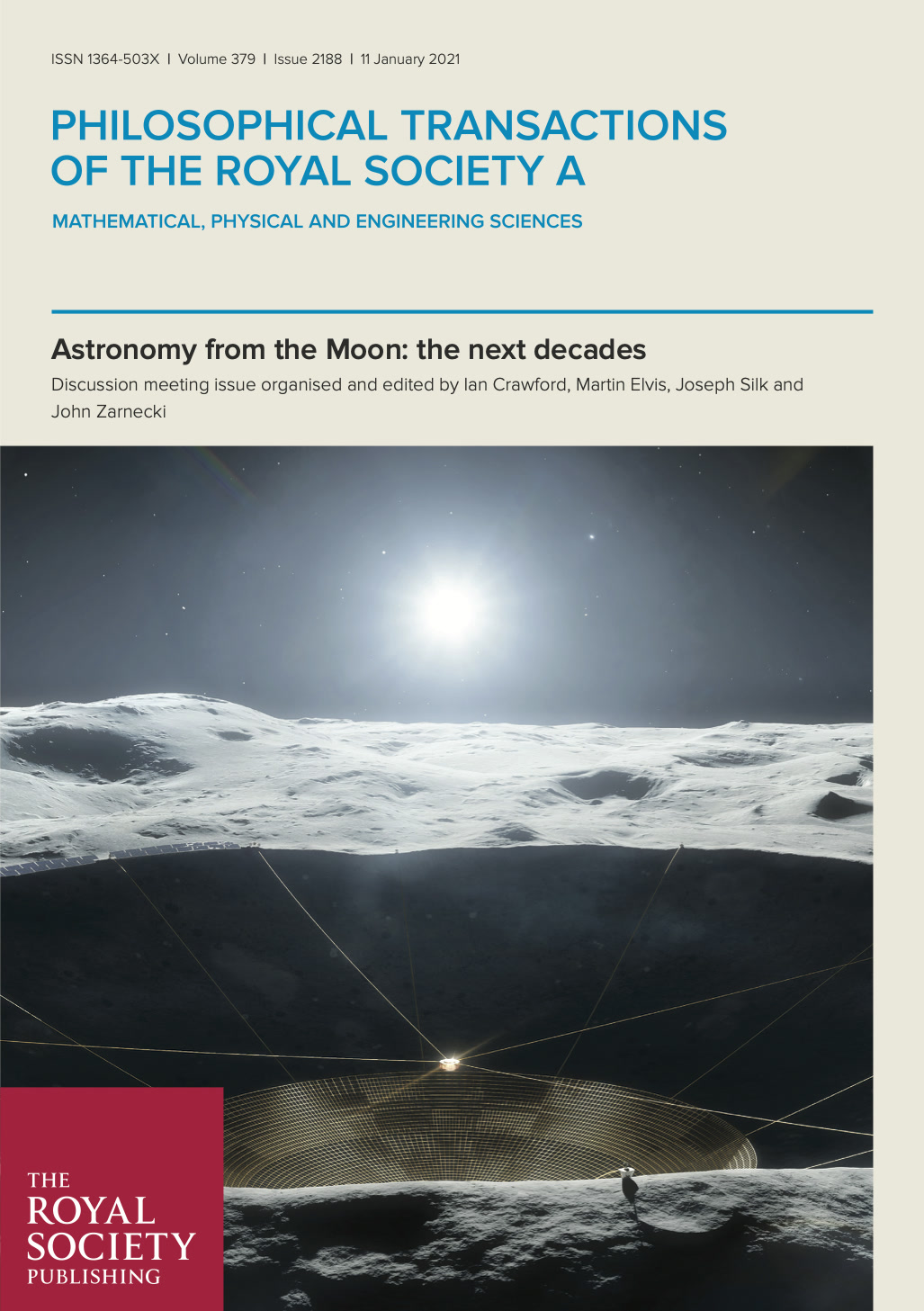}
  \caption{LCRT is the cover image of the journal \textit{Philosophical Transactions of the Royal Society A}'s special issue on \textit{Astronomy from the Moon: the next decades}.}
  \label{fig:LCRT_Cover_Image}
\end{figure}

\chapter{Science Objectives \label{sec:Science-Objectives}}

LCRT’s science objective is to track the evolution of the neutral intergalactic medium (IGM) before and during the formation of the first stars, which is consistent with priorities identified in the decadal survey \cite{Ref:Astronomy10_Decadal,Ref:Kouveliotou14}.  
These observations are difficult, if not impossible, to conduct from Earth due to ionospheric absorption and reflection \cite{Ref:Datta2016_Ionosphere,Ref:Shen2020_Ionospheric}. 

\begin{figure}[!h]
    \centering
    \includegraphics[width=\textwidth]{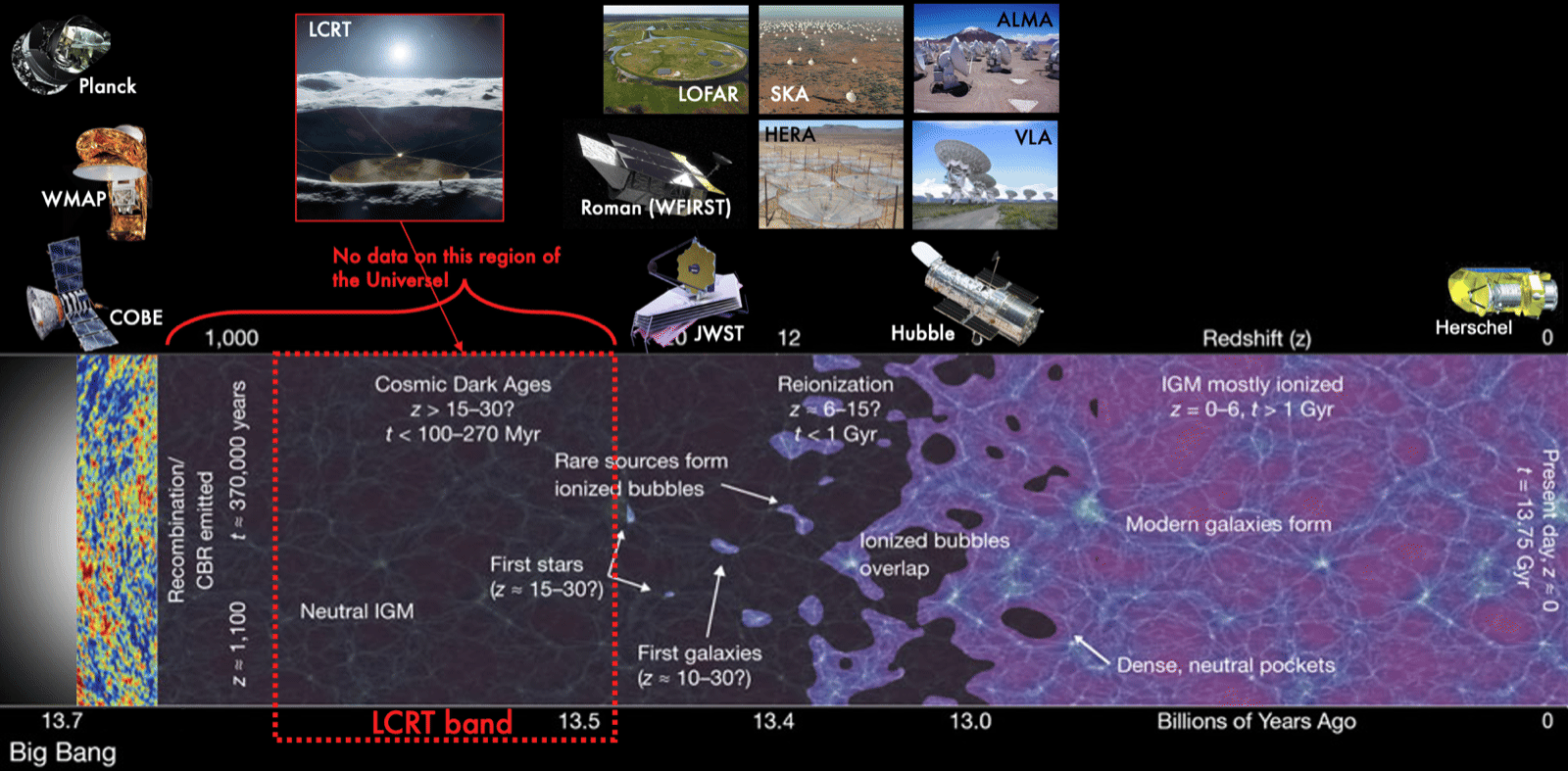}
    \caption{Evolution of the Universe (adapted from Ref.~\cite{Ref:Robertson2010_Universe}). Also shows the spacecraft and ground telescopes collecting data at different redshifts.}
    \label{fig:Evolution_Universe_new}
\end{figure}

\section{Dark Ages and Cosmic Dawn \label{sec:Dark_Ages_Signal}}
The 2010 Decadal Survey \cite{Ref:Astronomy10_Decadal} identified ``Cosmic Dawn'' as one of three key science objectives, and a Cosmic Dawn Mapper aimed at exploring these epochs was identified in the Astrophysics roadmap \cite{Ref:Kouveliotou14}.  
Following recombination (redshift $z \approx 1100$), the Universe entered a largely neutral state in which neutral hydrogen (H{\scriptsize I}) was the dominant baryonic component of the intergalactic medium (IGM). 
The highly redshifted hyperfine transition of H{\scriptsize I} ($\lambda = 21$ cm, $\nu = 1420$ MHz) provides unique information about the state of the IGM and large-scale structures during the formation of the first stars and potentially can probe the IGM prior to their formation.  Multiple epochs can be identified \cite{Ref:Furlanetto06,Ref:Pritchard2012} associated with the true ``Dark Ages,'' the epoch of the formation of the first stars, the epoch of first heating (likely from accreting black holes), and the Epoch of Reionization.
A crucial feature of this H{\scriptsize I} signal is that it allows the evolution of the Universe to be tracked by studying the signal at different redshifts. 
In contrast, the cosmic microwave background is a continuum measurement at essentially a single redshift, providing a single snapshot view of the Universe \cite{Ref:Srianand2000cosmic}.
There are emerging constraints on the evolution of the IGM during First Heating and the Epoch of Reionization \cite{Ref:Pober15,Ref:Ali15,Ref:Monsalve17}, but the Dark Ages ($z \approx 70$; $\nu \approx 20$  MHz) and the First Stars ($z \approx 40$; $\nu \approx 35$ MHz) epochs remain both exciting and unlikely to be constrained significantly from the ground.

\begin{figure}[!h]
    \centering
    \includegraphics[width=0.55\columnwidth]{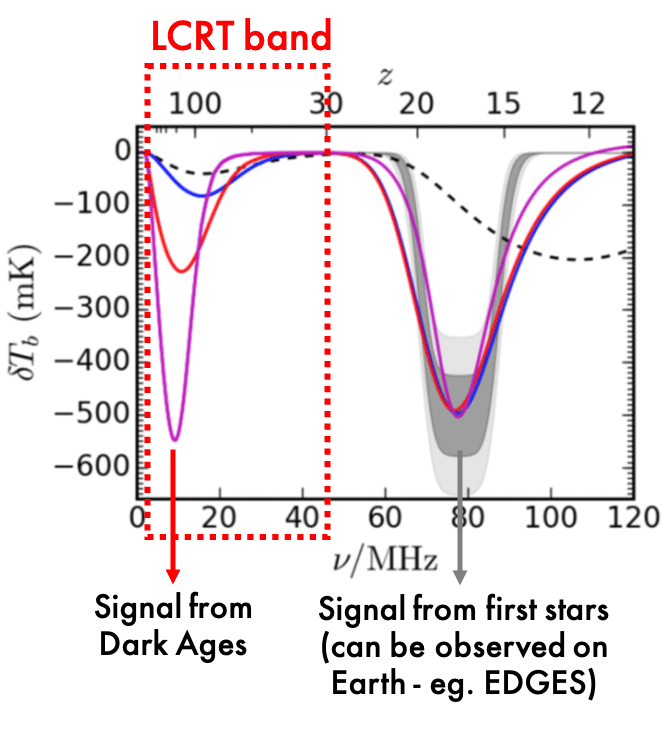}
    \caption{Signals from Dark Ages and First Stars ``Cosmic Dawn'' (image credit:~\cite{Ref:Furlanetto2019_Astro_White_paper}) }
    \label{fig:Furlaneto_signal}
\end{figure}

During the Dark Ages, the Universe was considerably simpler, consisting mainly of neutral hydrogen, photons, and dark matter. It therefore serves as an excellent laboratory for testing our fundamental understanding of cosmology, dark matter physics and inflation. 
Due to cosmological redshift, this 21cm signal from the Dark Ages is currently visible at ultra-long radio wavelengths of 10m or more. 
Fig.~\ref{fig:Furlaneto_signal} shows our best understanding of the 21cm line, as a function of  cosmological redshift or frequency ~\cite{Ref:Furlanetto2019_Astro_White_paper}. 
Going towards the left in this plot is equivalent to going further back in time.
The signals from the Dark Ages ($<20$ MHz) and First Stars (60--100 MHz) arrive at different frequencies. The dotted line is based on a theoretical cosmological model of the early Universe, without any astronomical sources like stars or galaxies. Recent measurements using the EDGES instrument in Australia have constrained the signals from the first stars~\cite{Ref:Monsalve17,Ref:Bowman2018_EDGES}. This region is highlighted in gray. Different phenomenological models (shown in different colors) have been proposed to match the EDGES signal which leads to large variations in their prediction of the absorption trough corresponding to the signal from the Dark Ages. LCRT will collect data about Dark Ages to constrain these models. It is worth noting that there is a significant amount of uncertainty in the measurements made by the EDGES instrument and other efforts have failed to replicate this result \cite{Ref:SARAS}. One of the bigger sources of uncertainty stems from the fact that the EDGES instrument used a dipole antenna and the ground interactions of that antenna may not have been adequately understood, leading to instrument artifacts in the reported signal. While the measurement made by EDGES were in the 60-100~MHz band, this challenge gets exacerbated further with higher redshifts and lower frequencies for the Dark Ages signal. This only emphasizes the need for a well calibrated instrument, with a large reflector isolating the antenna from surface interactions, in an environment free from ionospheric and terrestrial RF disturbances. 

LCRT’s data will help constrain or bound our understanding of fundamental aspects of the Universe, like: 
(i) State of the intergalactic medium,
(ii) Large-scale structures during formation of first stars, and
(iii) Dark matter physics and inflation.

At redshifts higher than $z=300$ (frequencies $<4.7$~MHz), the neutral hydrogen signal is expected to disappear because the early Universe was sufficiently dense, hence the hyperfine H{\scriptsize I} state was in equilibrium with the cosmic microwave background due to residual ionization and collisions. \cite{Ref:Furlanetto06} 
Hence a maximum wavelength of $64$ m (minimum frequency of $4.7$ MHz) is appropriate for LCRT.

\newpage
\subsection{Narrower Science Objectives of LCRT \label{sec:Science_obj_Global_signal}}
There are two main science questions associated with the evolution of the Dark Ages signal
\begin{enumerate}
    \item The absorption spectrum of the sky-averaged or global 21~cm signal 
    \item The spatial fluctuations or the power spectrum of the 21~cm signal
\end{enumerate}

\begin{figure}[!h]
    \centering
    \includegraphics[width=\columnwidth]{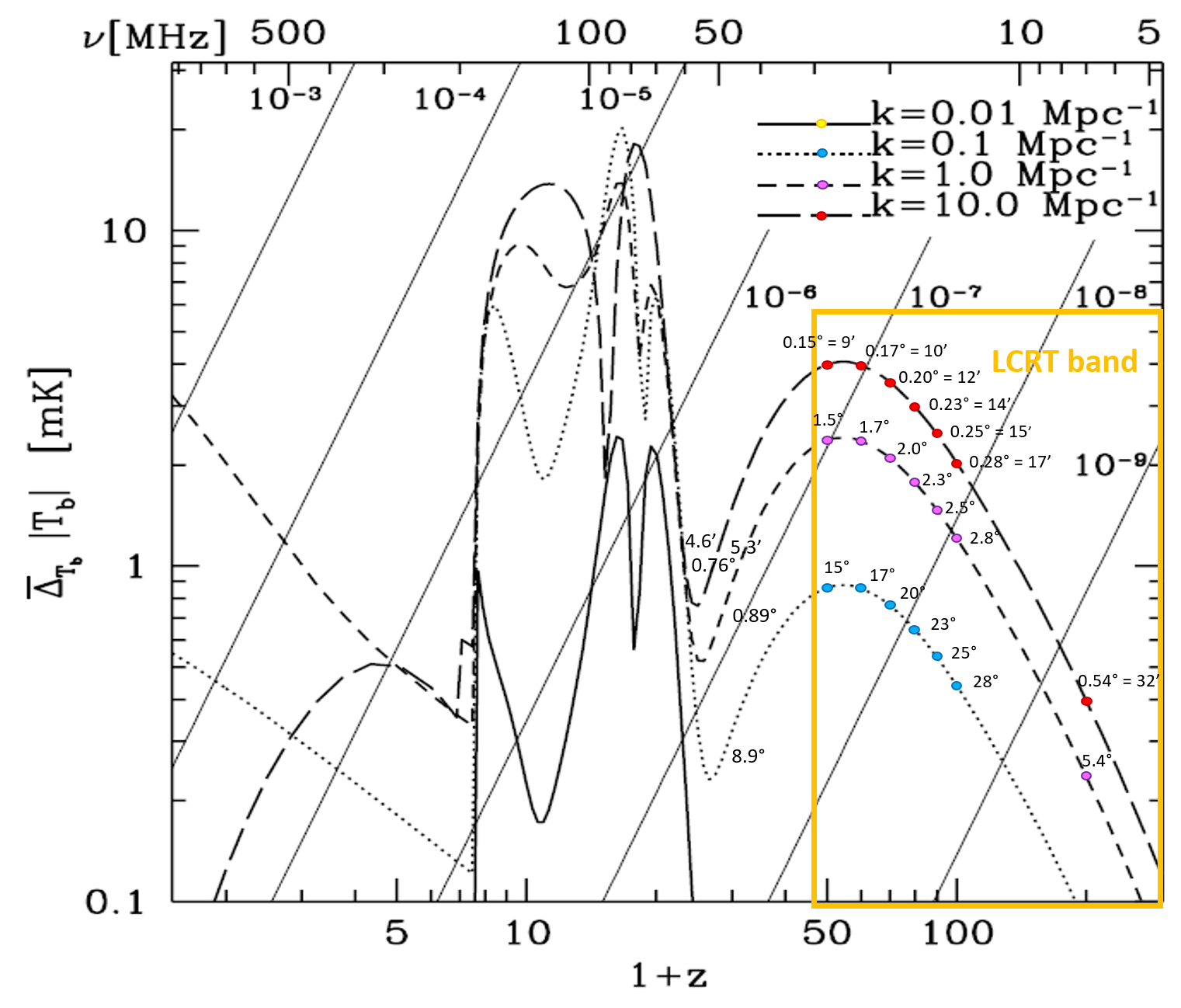}
    \caption{Anticipated power spectrum of the 21~cm signal, adapted from \cite{Ref:Pritchard2012}. The yellow box highlights LCRT band and a few of the data points have been converted to angular scale for reference.}
    \label{Fig.PowerSpectrum}
\end{figure}

These features reveal different aspects of the cosmological evolution of the Universe during the Dark Ages. The anticipated global signal as per the $\Lambda$CDM model and other models of dark matter has already been illustrated in Fig.~\ref{fig:Furlaneto_signal}. The depth of the absorption trough, which is the main feature of interest, can vary from 50~mk to 300~mK. On the other hand, the anticipated power spectral density as per standard cosmological models is shown in Fig.~\ref{Fig.PowerSpectrum}. In this figure, the various values of `$k$' represent different spatial scales. They have been mapped to angular scales in the LCRT band highlighted in yellow. Given the angular resolution of LCRT it would only be feasible to capture spatial scales with $k < 1$ and the anticipated strength of the signal for those $k$ values is on the order of 1~mK. This would require a measurement noise better than 0.2~mK to maintain a signal-to-noise ratio (SNR) or at least 5. 

The measurement accuracy ($\sigma$) of the antenna can be estimated using the radiometer equation

\begin{equation}
    \sigma = \frac{T_{sys}}{\sqrt{Bt}}
\end{equation}

where
$T_{sys}$ is the system noise temperature, which for this measurement is dominated by the foreground sky temperature ($\approx10^5 K$); 
$B$ is the channel bandwidth, which can be assumed to be 1~MHz; and
$t$ is the integration time or observation duration.

\begin{figure}[!h]
    \centering
    \includegraphics[width=0.8\columnwidth]{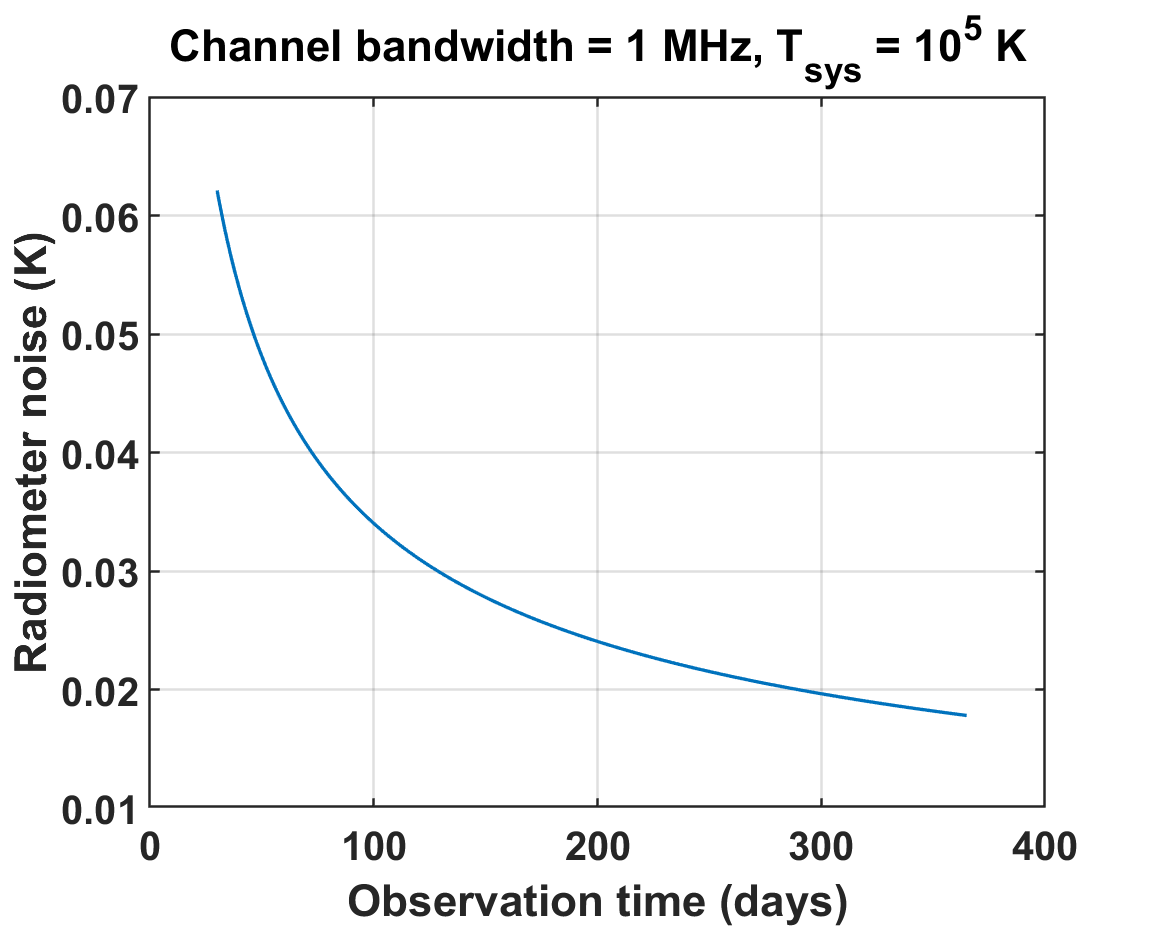}
    \caption{Radiometer noise as a function of integration time, assuming channel bandwidth of 1~MHz and system temperature equal to the foreground sky temperature of $10^5$~K.}
    \label{Fig.RadiometerNoise}
\end{figure}

The variation of radiometer noise as a function of observation time for LCRT is shown in Fig. \ref{Fig.RadiometerNoise}. We can see that even after integrating the signal for one year, we are only able to reach noise levels on the order of 10-20~mK, which would be sufficient for resolving the global signal's absorption trough but does not let us capture the power spectrum of the 21~cm signal. Several hundreds of antennas will be needed to allow the system to reach sub-mK noise levels. Therefore, the LCRT team decided to focus primarily on capturing the global 21~cm signal through our science traceability matrix. 

\subsection{Dark Ages Science in 2020 Astrophysics Decadal Survey \label{sec:Astro_Decadal}}

The 2020 Astrophysics Decadal Survey recommended Dark Ages as discovery area for the next decade~\cite[p.258]{Ref:NAP26141}:\\
``\textit{The panel [on Cosmology] sees 21 cm and molecular line intensity mapping of the Dark Ages and reionization era as both the discovery area for the next decade and as the likely future technique for measuring the initial conditions of the universe in the decades to follow.}'' 

The Report of the Panel on Cosmology explicitly stated the need for global single-receiver measurements \cite[p.258]{Ref:NAP26141}: \\
``\textit{Unlocking this cosmological window will require advances in both measurements and theory, but it appears attainable in the coming decade. A goal for the coming decade is reconnaissance across a wide range of redshift, primarily with next-generation interferometric mapping supported by \textbf{global single-receiver measurements}, in order to map the temperature history of the intergalactic gas. While small changes in the timing of galaxy formation can be caused by astrophysical details, large changes in when structure formed would be a hallmark of new physics in the dark sector. As our understanding of reionization and the late Dark Ages improves, we will increasingly be able to disentangle the astrophysics of reionization from effects of cosmology.
}''

\begin{figure}[!h]
    \centering
    \includegraphics[width=1\columnwidth]{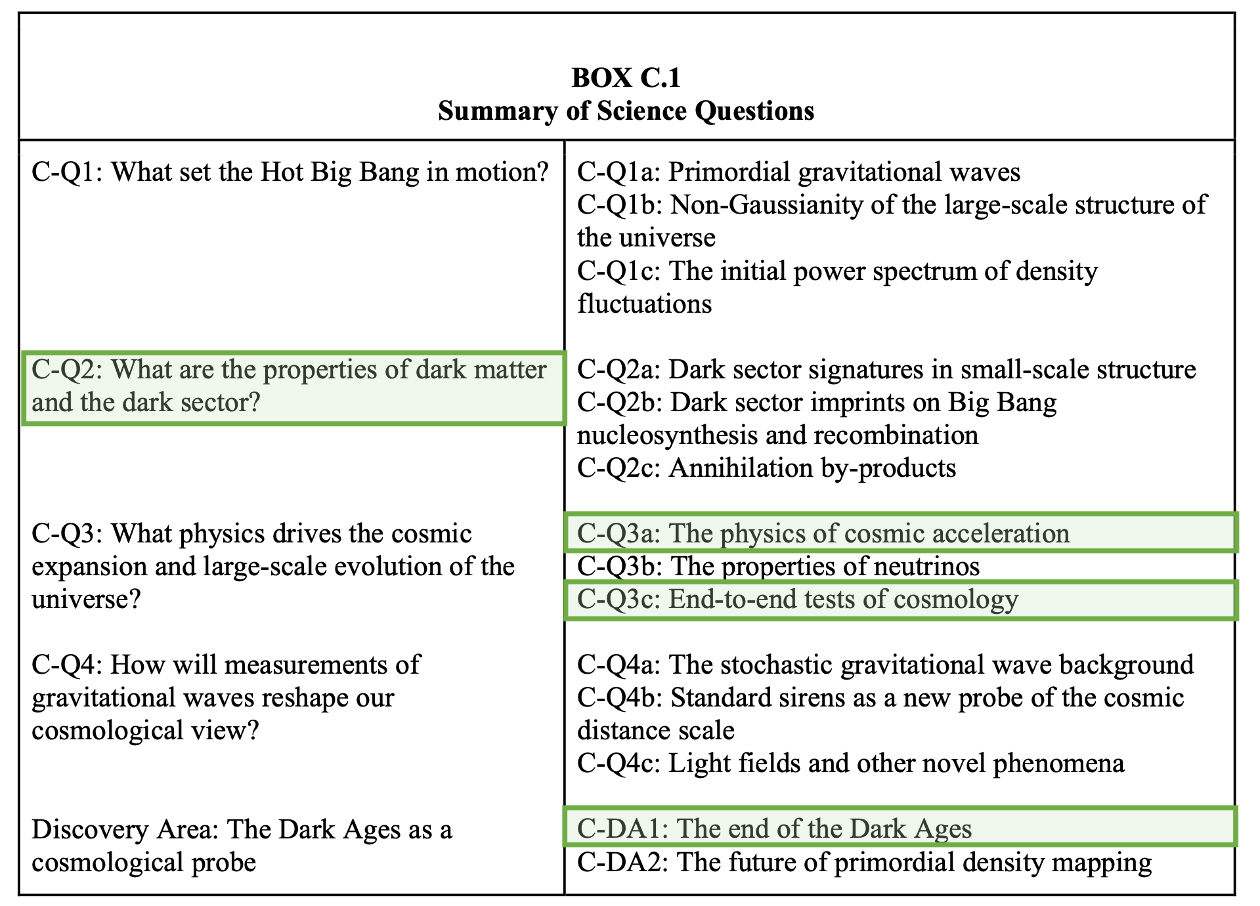}
    \caption{LCRT's science goals (shown in green) overlap with the Report of the Panel on Cosmology's Summary of Science Questions \cite[p.261]{Ref:NAP26141}}
    \label{fig:Astro_decadal_questions_LCRT}
\end{figure}

Moreover, it recommended an Early Universe Cosmology and Fundamental Physics Probe mission (cost cap \$1.5 Billion) for the next decade (2030--2040). 
It stated that \cite[p.200]{Ref:NAP26141}: \\
``\textit{\textbf{7.5.3.5 An Early Universe Cosmology and Fundamental Physics Probe}
As detailed in the report of the Panel on Cosmology, studies of the cosmic microwave background continue to provide data that address profound and fundamental questions about the universe on the largest scales and during its earliest moments. As noted by the EOS-2 panel report, “space observations will unquestionably be needed for the best foreground separation and the lowest systematic errors on all angular scales, and especially on angular scales of greater than about ten degrees.” With investment in technologies this decade, combined with ground-measurements, cosmic microwave background (CMB) probe mission could potentially be a compelling candidate for the future probe call in the 2030’s, complementing the survey’s ground-based CMB-S4 recommendation.}''

We believe LCRT is the leading candidate for this probe-class mission! 

\newpage
\section{Galactic Foreground Noise \label{sec:Galactic_Foreground_Noise}}

\begin{figure}[!h]
    \centering
    \includegraphics[width=0.6\columnwidth]{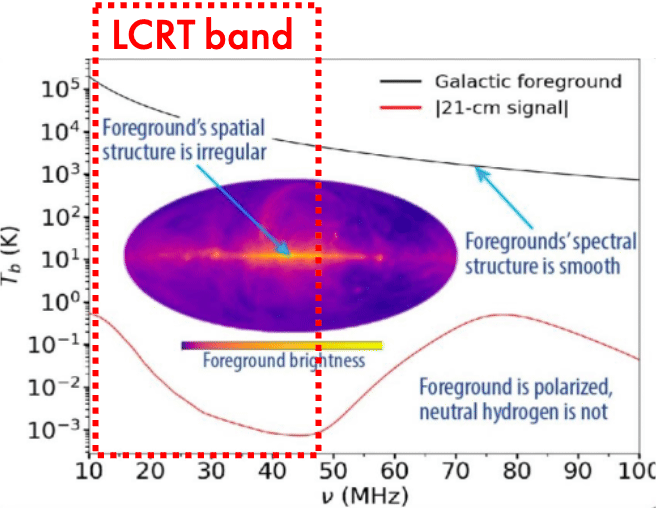}
    \caption{Galactic foreground is 5 orders of magnitude stronger than the Dark Ages signal (image credit: \cite{burns2019dark}) }
    \label{fig:Galactic_foreground_signal}
\end{figure}

One of the main challenges in collecting data at such low frequencies is the synchrotron radiation from our own Milky Way galaxy, referred to as the Galactic foreground. 
This foreground is five orders of magnitude stronger than the Dark Ages signal in the LCRT band, as shown in Fig.~\ref{fig:Galactic_foreground_signal}. 
However, we know the spatial structure, spectral shape, and polarization of the Galactic foreground signal. 
We will use these properties to separate the strong Galactic foreground signal from the weak Dark Ages signal.

\begin{figure}[!h]
    \centering
    \includegraphics[width=0.8\columnwidth]{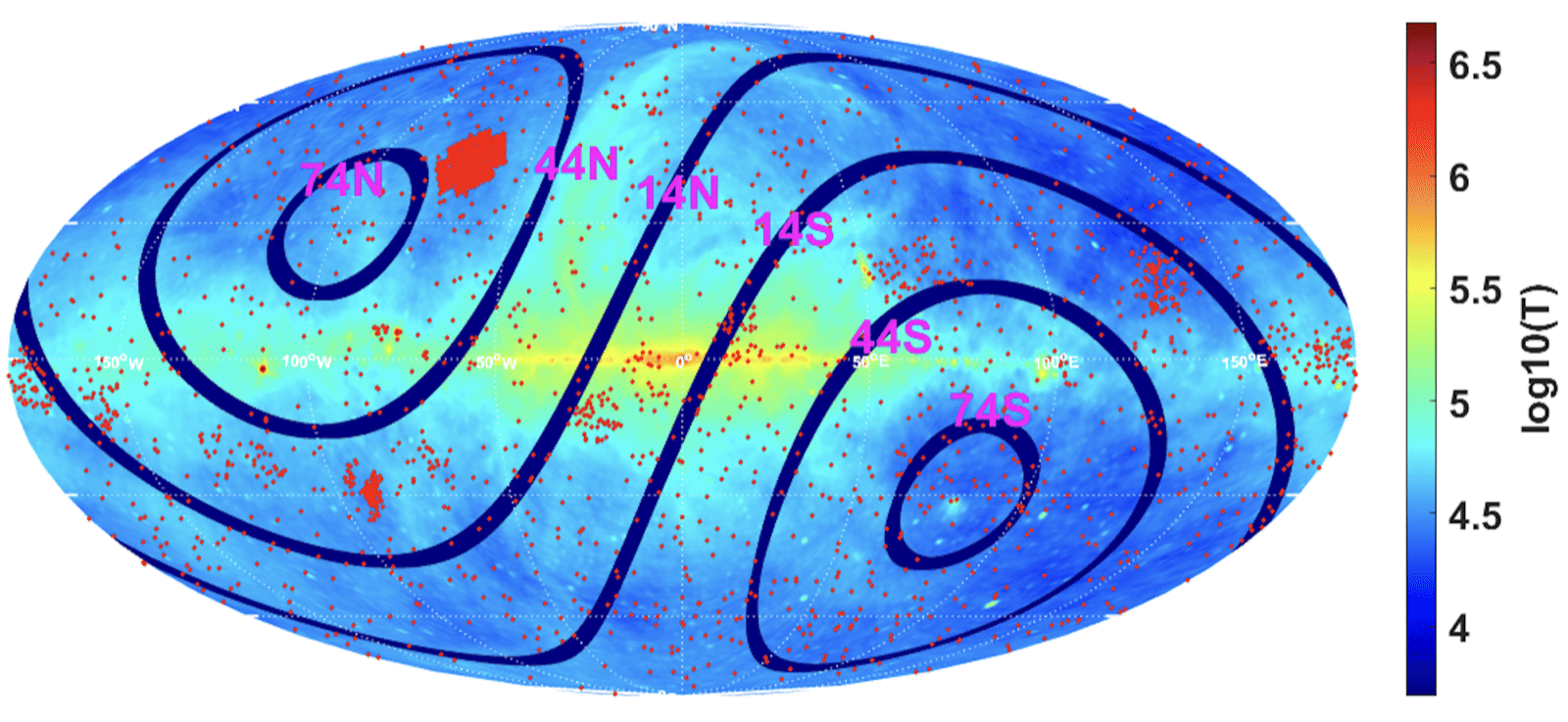}
    \caption{The footprint of LCRT at 20~MHz as a function of Lunar latitude, with known Exoplanets.}
    \label{fig:Galactic_foreground_lunar_latitude}
\end{figure}

Fig.~\ref{fig:Galactic_foreground_lunar_latitude} shows the Galactic foreground signal in the Galactic reference frame. 
The lines show the region of the sky that LCRT would see, with appropriate beam-width and no steering, if it were located at different latitudes on the Moon. 
We would like to avoid the strong signals from the center of the Milky Way Galaxy, while also covering different sections of the sky. We hence choose to select lunar craters near $20^{\circ}$N latitude. 

\begin{figure}[!h]
    \centering
    \includegraphics[width=0.6\columnwidth]{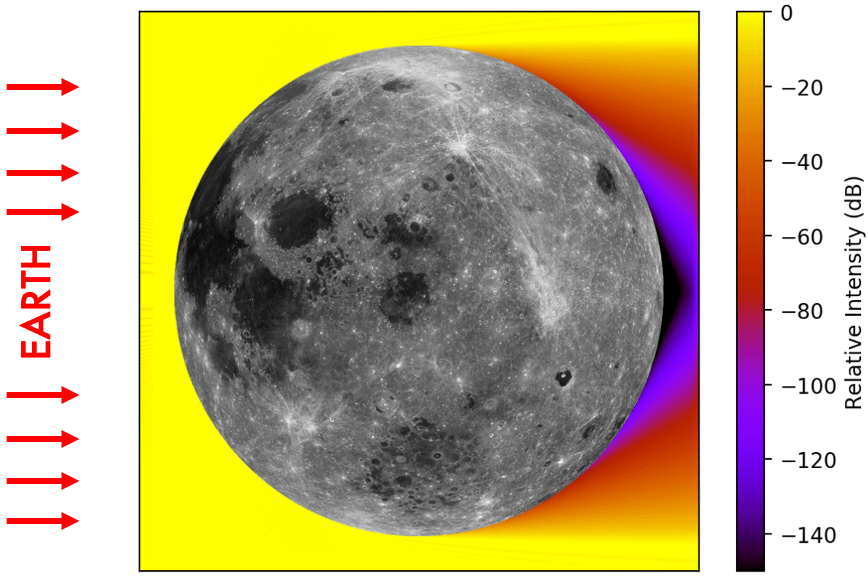}
    \caption{Simulation results at 30 kHz showing how RFI incident from the left is attenuated behind the Moon on the right (image credit: \cite{bassett2020RFI}) }
    \label{fig:RFshielding}
\end{figure}

In terms of longitude, the ideal location for LCRT would be close to the $180^{\circ}$ longitude to minimize the likelihood of interference from terrestrial RF sources. This is illustrated by Fig.~\ref{fig:RFshielding} from Ref. \cite{bassett2020RFI} which shows simulation results at 30 kHz describing how RFI incident from the left is attenuated behind the Moon on the right. The dispersion of the signal is higher at 30~kHz, which is two orders of magnitude lower than the lowest target frequency of LCRT i.e. 3~MHz. Hence, LCRT is less sensitive to the longitudinal location than what is indicated by this figure. But in general, this figure illustrates clearly, the importance of placing the lunar telescope on the far side of the Moon for shielding from terrestrial noise sources. 

\subsection{Moon's Motion in Galactic Reference Frame}

\begin{figure}[!h]
    \centering
    \includegraphics[width=0.8\columnwidth]{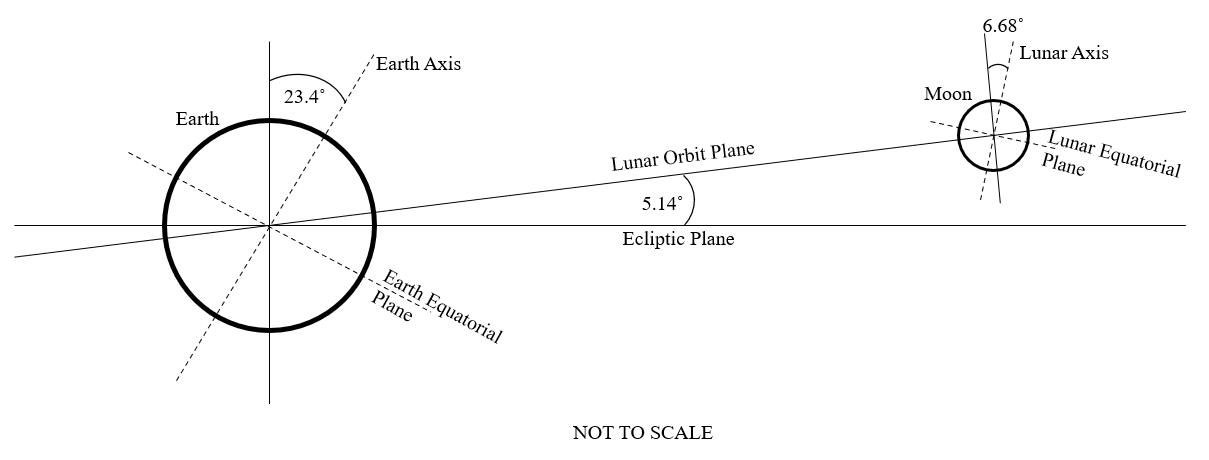}
    \caption{Relative orientation of the Earth and Moon and their respective orbits.}
    \label{fig:earth_lunar_orbit_params}
\end{figure}

While Fig.~\ref{fig:Galactic_foreground_lunar_latitude} shows the galactic trace of the LCRT over one rotation of the Moon. The proposed LCRT operational life of 1 year necessitates the need to consider further motion of the Moon, namely precession. The Moon experiences three types of precession: apisidal, nodal, and axial. By considering the interaction of these motions, we gain an insight into the galactic coverage of the LCRT over it's operational lifetime. 

\textbf{Apisidal precession} is a form of orbital precession which leads to rotation of the major axis of the the Moon's orbit. This occurs with a period of 8.85 years, however as it happens in the plane of the Moons orbit, there is no impact on the orientation of the Moon with respect to the ecliptic, and by extension the galactic foreground. As such, it causes no change to the coverage of the LCRT.

\begin{figure}[!h]
    \centering
    \includegraphics[width = 0.8\linewidth]{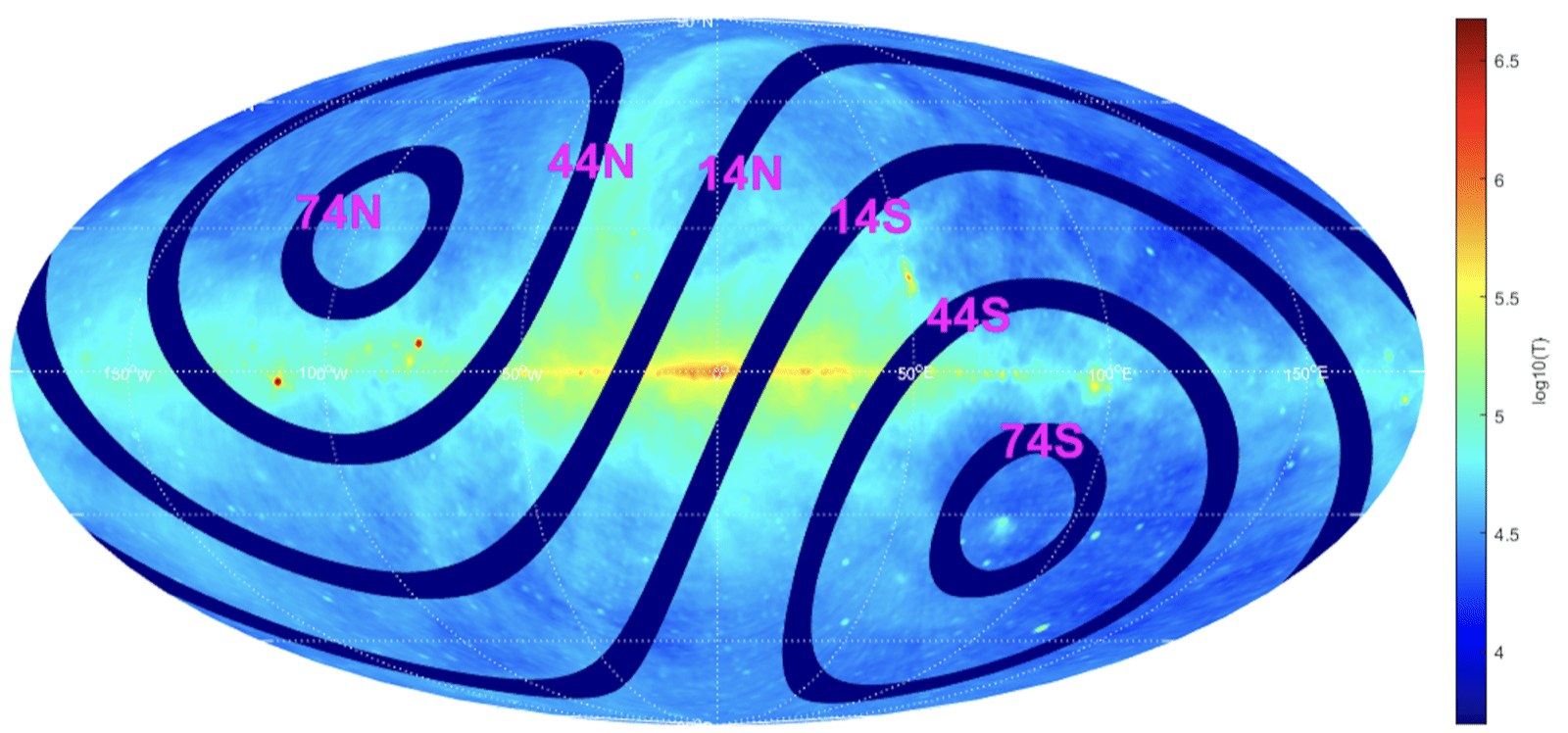}
    \caption{The footprint of LCRT at 20~MHz as a function of Lunar latitude over 18.6 years, showing the effect of precession on LCRT's coverage.}
    \label{fig:galactic_foreground_precession}
\end{figure}

\textbf{Nodal precession} is also a form of orbital precession, however, unlike apisidal precession it acts in the ecliptic and thus has an impact on the coverage of the LCRT. Nodal precession is the rotation of the ascending node of the lunar orbit due to the non-spherical gravity field of the Earth. The lunar nodal precession has a period of 18.6 years, due to the inclination of the lunar orbit to the ecliptic of $5.145^{\circ}$, this leads to a $10.29^{\circ}$ change in the lunar orbital plane.

The effect of Nodal precession is limited due to the Moon's \textbf{axial precession}. This is precession of the Moon's rotation pole, relative to the ecliptic. The Moon has an obliquity (angle to it's orbital plane) of $6.68^{\circ}$, and an axial precession period of 18.6 years. Not only is the period of axial and nodal precession equal, they are also offset by half a period. This leads to a drastic decrease in the effect of precession on the coverage of the LCRT.

Due to the $5.145^{\circ}$ orbital inclination and the $6.68^{\circ}$ obliquity, at anytime the obliquity of the Moon to the ecliptic is: $6.68^{\circ}-5.145^{\circ} = 1.535^{\circ}$. This angle to the ecliptic precesses with a period of 18.6 years due to the synchronization of nodal and axial precession, resulting in a $3.07^{\circ}$ change in the galactic latitude of the LCRT every 9.3 years. This effect is shown in Fig.~\ref{fig:galactic_foreground_precession}, where the difference from Fig.~\ref{fig:Galactic_foreground_lunar_latitude} is clear. The effective galactic trace width is $4.1^{\circ}$.

\begin{figure}[!h]
    \centering
    \includegraphics[width=0.6\textwidth]{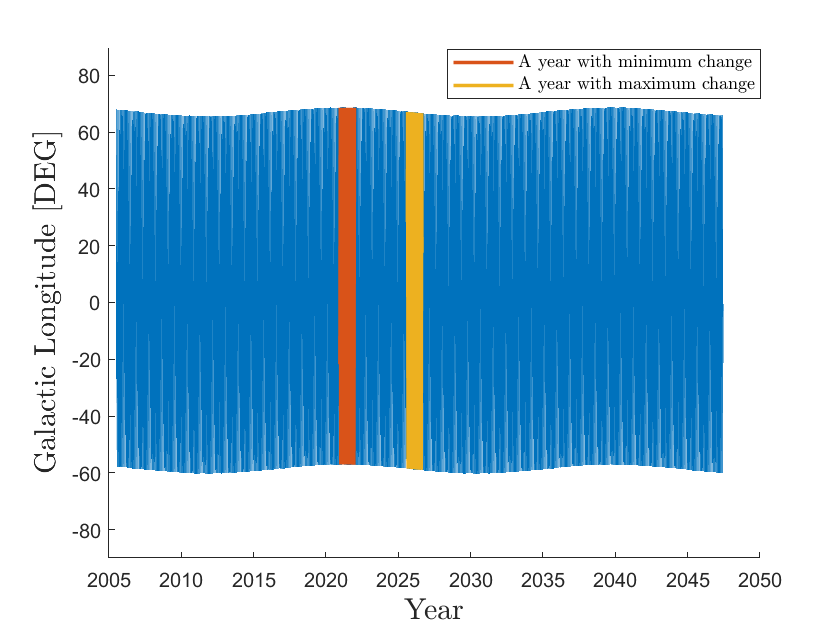}
    \caption{Variation in galactic latitude due to precession as a function of time. One year periods of minimal and maximal change are shown.}
    \label{fig:precession_yearly_change}
\end{figure}

Due to the 1 year operational life of the LCRT, we primarily consider the effect of lunar precession over that period, rather than the full 18.6 year period. Due to the circular motion of the lunar pole, the galactic latitude of the LCRT has a sinusoidal variation. As a result the yearly change varies depending on the stage of the lunar precession period, as shown in Fig.~\ref{fig:precession_yearly_change}. In a year with maximum change the galactic coverage varies by $0.52^{\circ}$. This is compared to a variation of $0.02^{\circ}$ for a year with minimal change.

\newpage
\section{Solar System Noise Sources \label{sec:Solar_System_Noise}}

Detection of radio emission at $22$ MHz from Jupiter was identified quickly as being due to its planetary-scale magnetic field \cite{Ref:Burke55,Ref:Franklin56}.  
Subsequent spacecraft investigations have revealed that many of the planets, and even some Moons, either have or have had a planetary-scale magnetic field.  
The emission process is due to accelerated electrons streaming down the planet's magnetic field toward its magnetic poles.  
All ``magnetic'' planets show a sharp truncation in their radiated powers at an upper frequency determined by where the local cyclotron frequency (determined by the strength of the planet's magnetic field) drops below the local plasma frequency (determined by the atmospheric density).  
For Jupiter, this cutoff frequency is near $40$ MHz. %

\begin{figure}[!h]
    \centering
    \includegraphics[width=0.6\columnwidth]{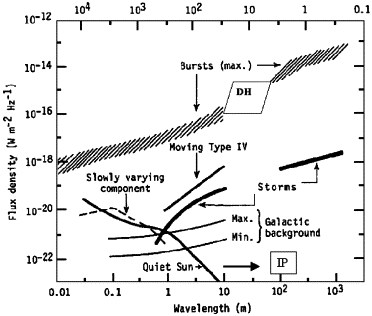}
    \caption{Schematic diagram showing the flux densities of various radio phenomena 0.01 m to $>$1 km. In the top, the corresponding frequencies are marked in MHz. The gap between 10 and 100 m (decameter to hectometer wavelengths, or DH for short) was due to the wavelengths employed by ground-based and space-based radio observations. This gap was filled by the launch of Wind/WAVES experiment as indicated by the parallelogram ``DH''. Radio emission at wavelengths longer than 10 m are considered interplanetary (IP). The flux density of types II and III radio bursts is the largest at all wavelengths, as marked by ‘Bursts (max.)’. The maximum and minimum observed flux densities of the Galactic background are also shown. The Galactic background rises a bit more and peaks around 100 m with a flux density of $10^{-9}$ W m$^{-2}$ Hz$^{-1}$. The quiet Sun emission falls below the Galactic background, but the type III storms and interplanetary radio bursts of types III and IV are much brighter than the Galactic background. (Reproduced from \cite{Ref:Gopalswamy2004recent})}
    \label{fig:radio_Sun}
\end{figure}

The Sun is also a strong noise source in these wavelengths, especially during coronal mass ejections \cite{Ref:Alibay2017_SunRISE}, as shown in Fig.~\ref{fig:radio_Sun}.
A number of single dipole measurements have been carried out by the following instruments:
\begin{itemize}
    \item WAVES instrument on the Wind spacecraft \cite{Ref:Kaiser1996_Wind}
    \item S/WAVES instrument on the STEREO mission \cite{Ref:Bougeret2008_STEREO}
\end{itemize}
Due to their poor angular resolution, these instruments had essentially no sensitivity to astronomical sources outside of the solar system.

\newpage
\section{Science Traceability Matrix \label{sec:STM}}

As mentioned in Sec.~\ref{sec:Galactic_Foreground_Noise}, the Galactic foreground is several orders of magnitude stronger than the signal of interest. Based on recent analyses presented by Rapetti et. al. \cite{Ref:Rapetti2020_21cm}, Tauscher et. al. \cite{Ref:Tauscher2018} and Rao et. al. \cite{rao2017}, the foreground removal process does not introduce a large systematic error in the synthesis of the 21-cm signal from simulated data. Therefore, first order estimates of the observation duration ($\tau$) can be estimated from the radiometer equation:
\begin{equation}
\sigma = \frac{T_{sys}}{\sqrt{\Delta\nu\tau}}
\end{equation}
where $\sigma$ is the noise, and $\Delta\nu$ is the bandwidth of each frequency channel or the spectral resolution desired in the derived signal.
$T_{sys}$ is the sum of the radio sky temperature and the receiver noise temperature, which is dominated at LCRT wavelengths by the radio sky.
For a system temperature of $10^5$~K and $\Delta\nu$ of 1~MHz, the variation of noise as a function of integration time is shown in Fig.~\ref{Fig.RadiometerNoise}. This figure shows that with roughly half a year of observation time, we would reach noise levels close to 25~mK, which would satisfy the requirement in Table~\ref{tab:Science_Traceability_Matrix}.

\begin{figure}[!h]
     \centering
     \begin{subfigure}[b]{0.48\textwidth}
         \centering
         \includegraphics[width=\textwidth, trim=0 0 1170 0, clip]{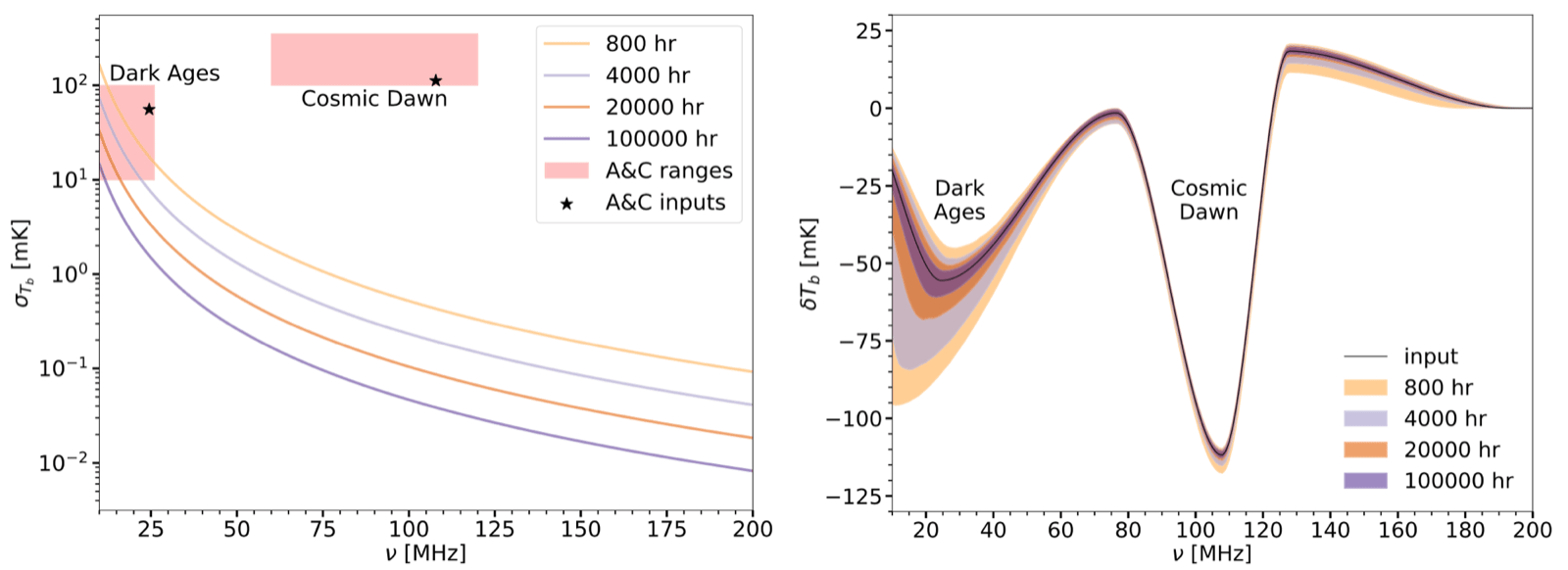}
     \end{subfigure}
     \hfill
     \begin{subfigure}[b]{0.48\textwidth}
         \centering
         \includegraphics[width=\textwidth, trim=1170 0 0 0, clip]{images/Rapetti_Integration_Time.png}
     \end{subfigure}
     \caption{\textit{(left)} $1\sigma$ noise levels for different integration times at different frequencies. The red boxes and the black stars within them represent estimates of the ranges of temperatures and frequencies corresponding to the signals from the Dark Ages and Cosmic Dawn. \newline \textit{(right)} Estimates of total uncertainty in reconstruction of the 21-cm signal for different integration times. (Image credit: \cite{Ref:Rapetti2020_21cm})}
    \label{fig:Integration_time_requirements}
\end{figure}

A more detailed analysis along these lines was carried out by Rapetti et. al. \cite{Ref:Rapetti2020_21cm}. The plots from their paper, reproduced in Fig.~\ref{fig:Integration_time_requirements}, show that as the duration of telescope operation increases, the uncertainty in our estimation of the absorption curve (Ref. Fig.~\ref{fig:Furlaneto_signal})) decreases. Just 800 hours into the observation cycle, we can start deciphering the shape of the absorption profile and by the time we reach observation times close to half a year, we start narrowing the uncertainties sufficiently to start distinguishing among the various models that predict the shape of the dark ages absorption trough. 

LCRT's technical requirements and other parameters for achieving the above science objectives are shown in Table~\ref{tab:Science_Traceability_Matrix}.

\begin{landscape}
\begin{table}
\centering
\footnotesize
\caption{LCRT's Science Traceability Matrix (STM)}
\label{tab:Science_Traceability_Matrix}
\begin{tabular}{|p{1.5in}|p{1.25in}|p{1.75in}|p{2in}|p{1.75in}|}
\hline
\textbfit{Science Goals from 2020 Astro Decadal \cite{Ref:NAP26141} } & \textbfit{Science \newline Objectives} & \textbfit{Scientific Measurement \newline Requirements} & \textbfit{Instrument Performance Requirements} & \textbfit{Mission \newline Requirements}  \\
\hline
\hline
 
\textbf{Goal 1:} Understand the cooling profile of the Universe during the Cosmic Dark Ages and the role of dark matter in the transition from a gas comprising mostly neutral hydrogen, to the formation of first stars and galaxies (Cosmic Dawn).
\newline \thinspace
\newline \thinspace
\textbf{Goal 2:} Establish the role of dark energy in the early evolution and growth in the scale of the Universe.
\newline \thinspace
\newline \thinspace
\newline From 2020 Astro Decadal : 
\newline - \textbfit{C-Q2} \cite[p.252]{Ref:NAP26141}
\newline - \textbfit{C-Q3a} \cite[p.254]{Ref:NAP26141}
\newline - \textbfit{C-Q3c} \cite[p.256]{Ref:NAP26141}
\newline - \textbfit{C-DA1} \cite[p.258]{Ref:NAP26141}

& 

\textbf{Objective 1:} Ascertain which cosmological model (cold dark matter, warm dark matter etc.) can explain the cooling behavior of the Universe during the Dark Ages
\newline \thinspace
\vspace{38pt}
\newline \textbf{Objective 2:} To provide an independent measurement of the Hubble constant and settle the discrepancy in our current estimates of one of the most critical and fundamental parameters in Cosmology.

&

Measure the global spectral profile of the highly-redshifted H{\scriptsize I} transition ($21$cm, $1420$MHz) with \cite{Ref:Furlanetto2019_Astro_White_paper}:
\newline (i) Frequency range of $4.7$--$47$~MHz, 
\newline (ii) Spectral resolution of $1$~MHz, 
\newline (iii) Noise temperature less than $15$~mK,
\newline - Wavelengths $>10$~m not observable from Earth due to ionospheric effects \cite{Ref:Datta2016_Ionosphere,Ref:Shen2020_Ionospheric}
\newline - H{\scriptsize I} signal expected to disappear below 4.7~MHz due to opacity of early Universe \cite{Ref:Furlanetto06}

&

\textbf{Frequency Range:} 
\newline $4.7-47$~MHz 
\newline \thinspace
\newline \textbf{Detector Requirements:}
\newline - System temperature $<1000$~K
\newline - Antenna directivity: $>35.2$~dBi at $47$~MHz (beamwidth $<2.0 \degree$), $>17.7$~dBi at $4.7$~MHz (beamwidth $<12.0 \degree$)
\newline - Galactic foreground suppression better than $10^{-8}$ 
\newline - Parabolic reflector, stationary feed
\newline - Focal length to diameter ratio (F/D) $\approx 0.5$
\newline \thinspace
\newline \textbf{Reflector Requirements:}
\newline - Diameter $\geq 350$~m
\newline - Resistivity $<0.5\Omega$/m
\newline - Surface RMS error from desired parabolic shape $\leq 0.64$~m
\newline - Mesh Spacing $\geq 0.04$ openings per inch (OPI)
\newline \thinspace
\newline \textbf{Feed Requirements:}
\newline - Polarization measurement with cross polarization levels $<20$~dB
\newline - Spectral resolution: $1$~MHz
\newline \thinspace

&

\textbf{Location on Moon:} 
\newline - Latitude: $15^{\circ}\pm20^{\circ}$N 
\newline - Longitude: $180^{\circ}\pm45^{\circ}$E, to avoid Earth's RFI \cite{bassett2020RFI}
\newline - \textit{Selected Crater}: $14.9^{\circ}$N, $170^{\circ}$E 
\newline \thinspace
\newline \textbf{Preferred Observation Time:} Lunar night, to avoid Sun’s radio emissions \cite{Ref:Gopalswamy2004recent,Ref:Alibay2017_SunRISE}
\newline - Operating temperature range: $90$--$100$~K
\newline - Survivability temperature range: $90$--$400$~K
\newline \thinspace
\newline \textbf{Data generation rate:} 10 kbit/sec during night time operation
\newline \thinspace
\newline \textbf{Mission duration} 
\newline $\approx1$~year
\newline \cite{Ref:Bandyopadhyay2021_LCRT,Ref:Rapetti2020_21cm}

\\
\hline
\end{tabular}
\end{table}
\end{landscape}

\newpage
\section{Science Forward Model Simulations \label{sec:SFM}} 

\begin{figure}[h!]
\centering
\begin{subfigure}[b]{0.7\textwidth}
   \includegraphics[width=1\linewidth]{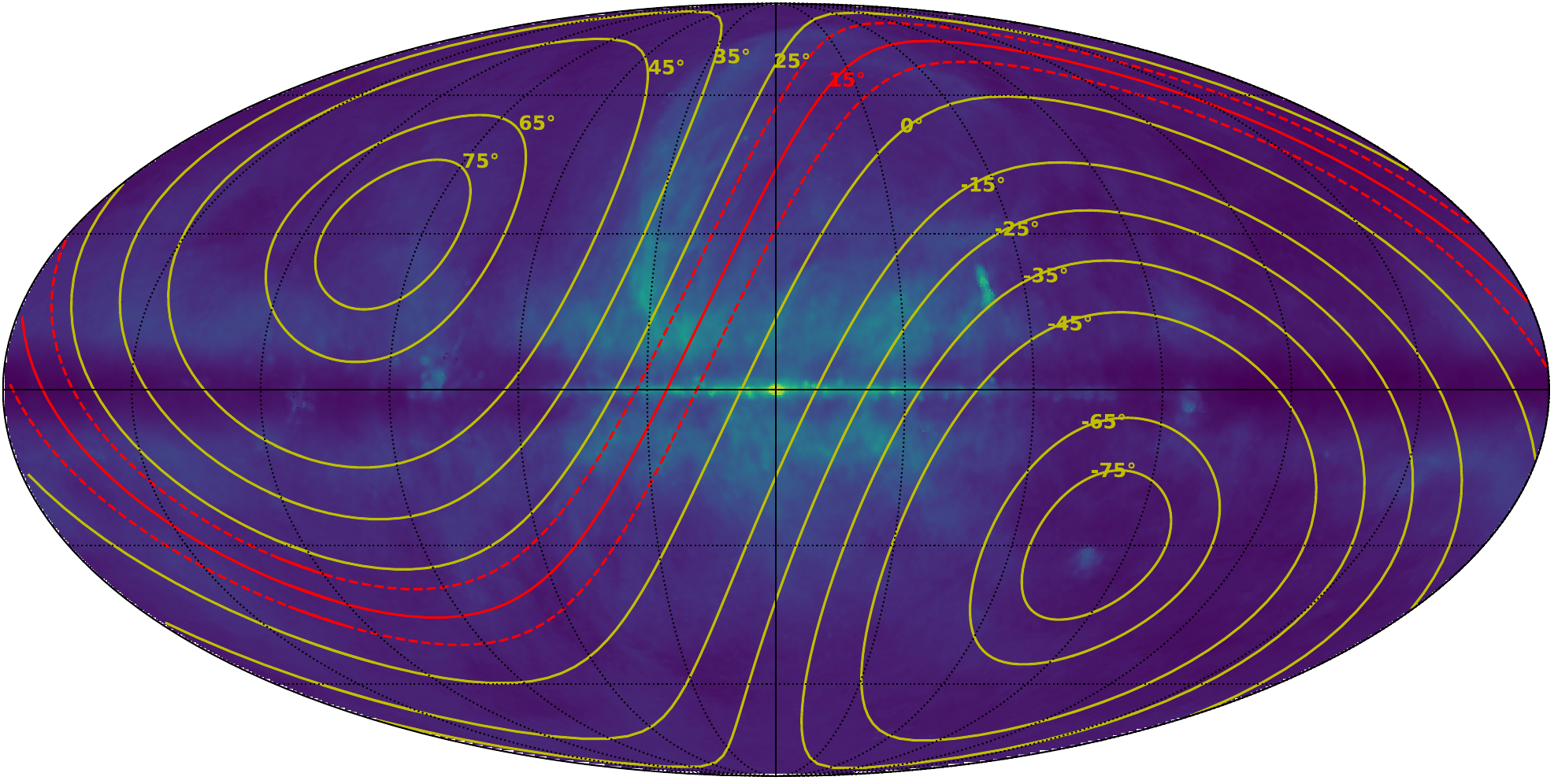}
   \caption{}
   \label{subfig:LCRT_trak_4_7MHz} 
\end{subfigure}

\begin{subfigure}[b]{0.7\textwidth}
   \includegraphics[width=1\linewidth]{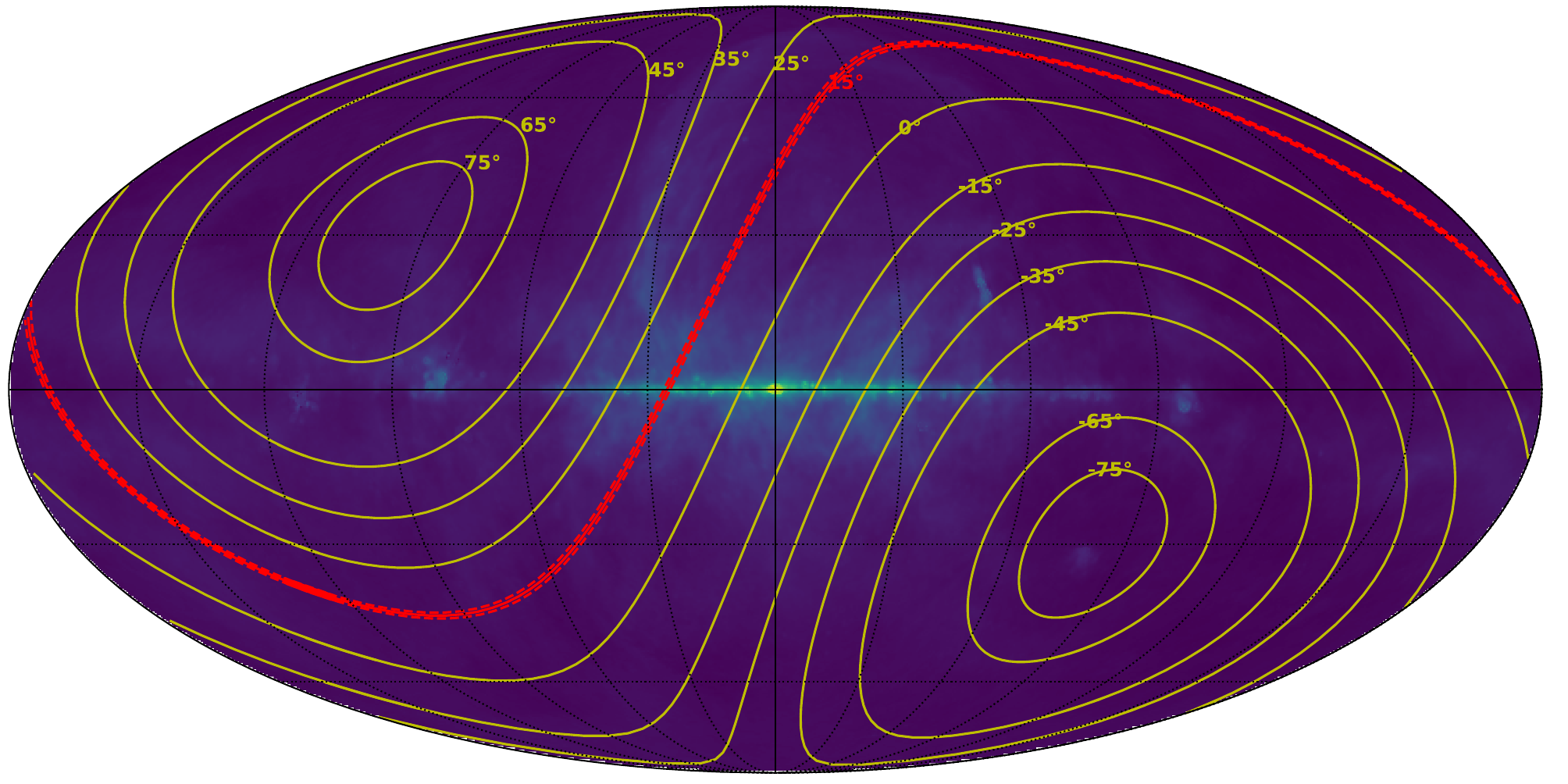}
   \caption{}
   \label{subfig:LCRT_trak_47MHz}
\end{subfigure}

\caption{LCRT tracks on the sky map in the Galactic reference frame at $4.7 \; MHZ$ (a) and $47 \; MHz$ (b) during one lunar sidereal month, for different lunar latitudes and fixed longitude of $170^{\circ}$. The solid red line indicates the imprinted track at the selected crater location $( 170.05^{\circ} \, E, \; 14.94^{\circ}\, N)$; the dashed red lines represent the boundaries of the antenna FWHM at the corresponding frequencies.}
\label{fig:LCRT_track}
\end{figure}

One of the main challenges in detecting the global Dark Ages signal consists in separating it from the Galactic foreground emission, that is $\sim 10^4-10^6$ orders of magnitude stronger than the expected 21-cm signal in the LCRT band. The foreground is largely made of the continuous synchrotron radiation from our Milky Way, and it is characterized by irregular spatial structures and a spectral shape following a power law distribution. Figure  \ref{subfig:LCRT_trak_4_7MHz} and Figure  \ref{subfig:LCRT_trak_47MHz} show the brightness temperature of the sky in the Galactic Reference Frame at the frequencies $\nu = 4.7 \, MHz $ and $\nu = 47 \, MHz $, respectively obtained by scaling each pixel of the observed $408 \, MHz$ Haslam map \cite{Ref:Haslam1982} with the power law $[\nu / (408 \, MHz)]^{\beta}$, where a spectral index of $\beta = -2.5$ is used. Both the figures report the tracks imprinted on the sky map by the antenna boresight axis of LCRT during its motion in the Galactic reference frame in one lunar sidereal month, as if it were located at different latitudes and fixed $170^{\circ}$ longitude on the Moon. The solid red line indicates the track of LCRT located at the latitude of the selected crater while the dashed ones identify the boundaries of the antenna beam Full Width Half Maximum (FWHM) at the corresponding frequencies. Both the figures clearly shows that the selected crater location combined with the LCRT beam width allows to avoid the noisy structures from the galactic center, thus helping the Dark Ages signal extraction. 

One extraction approach could exploit the expected smooth spectral behavior of the foreground, by fitting a smooth function modeling the foreground, but not the 21-cm signal, that is predicted to be much less spectrally smooth. This task could be addressed with polynomial or log-polynomial functions \cite{Ref:rao2017, Ref:Monsalve17, Ref:Bowman2018_EDGES}. However, the spectral behavior of the antenna beam combined with and the environmental effects of the observation site and operation scenarios couple with the magnitude and spectral index anisotropies of the brightness temperature across the sky, imprinting additional spectral features in the beam-weighted foreground. Such spectral \textit{artefacts} in the collected data are degenerate with the Dark Ages signal spectrum, leading to false or highly-uncertain signal detection. In this framework, \cite{Ref:Tauscher2020} provided a set of assumptions required to retrieve the global 21-cm signal with rigorous uncertainties, that we report as follows:
\begin{enumerate}
    \item The instrument must be well calibrated so that the collected sky-averaged data contains just two components corresponding to the global signal and the beam-weighted foreground.
    \item A known or estimated distribution of the noise level in the data is available.
    \item The chosen foreground model must fit the true beam-weighted foreground to well below the noise level of the data
    \item A specific form of the global signal spectrum should be assumed.
\end{enumerate}

\begin{figure}[h!]
\centering
\includegraphics[width=1\linewidth]{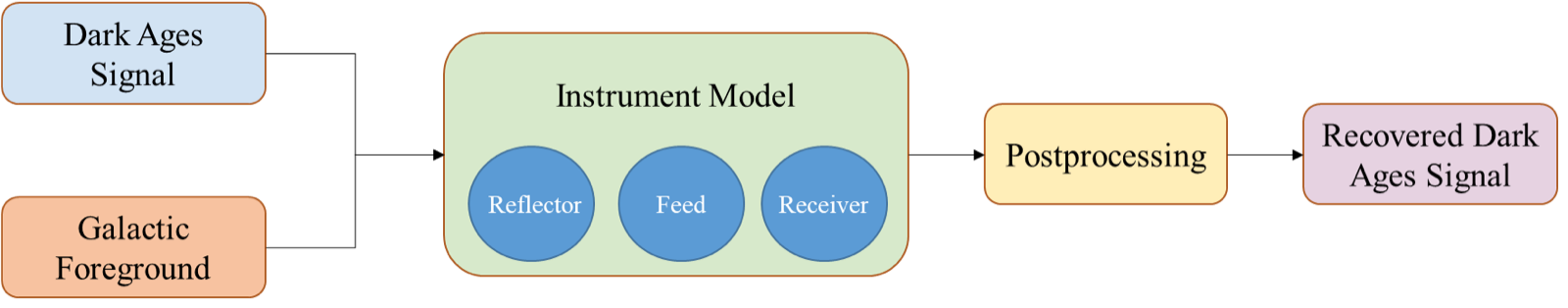}
\caption{Schematic of the LCRT Science Forward Model.}
\label{fig:sfm}
\end{figure}

\begin{figure}[h!]
\centering
\includegraphics[width=1\linewidth]{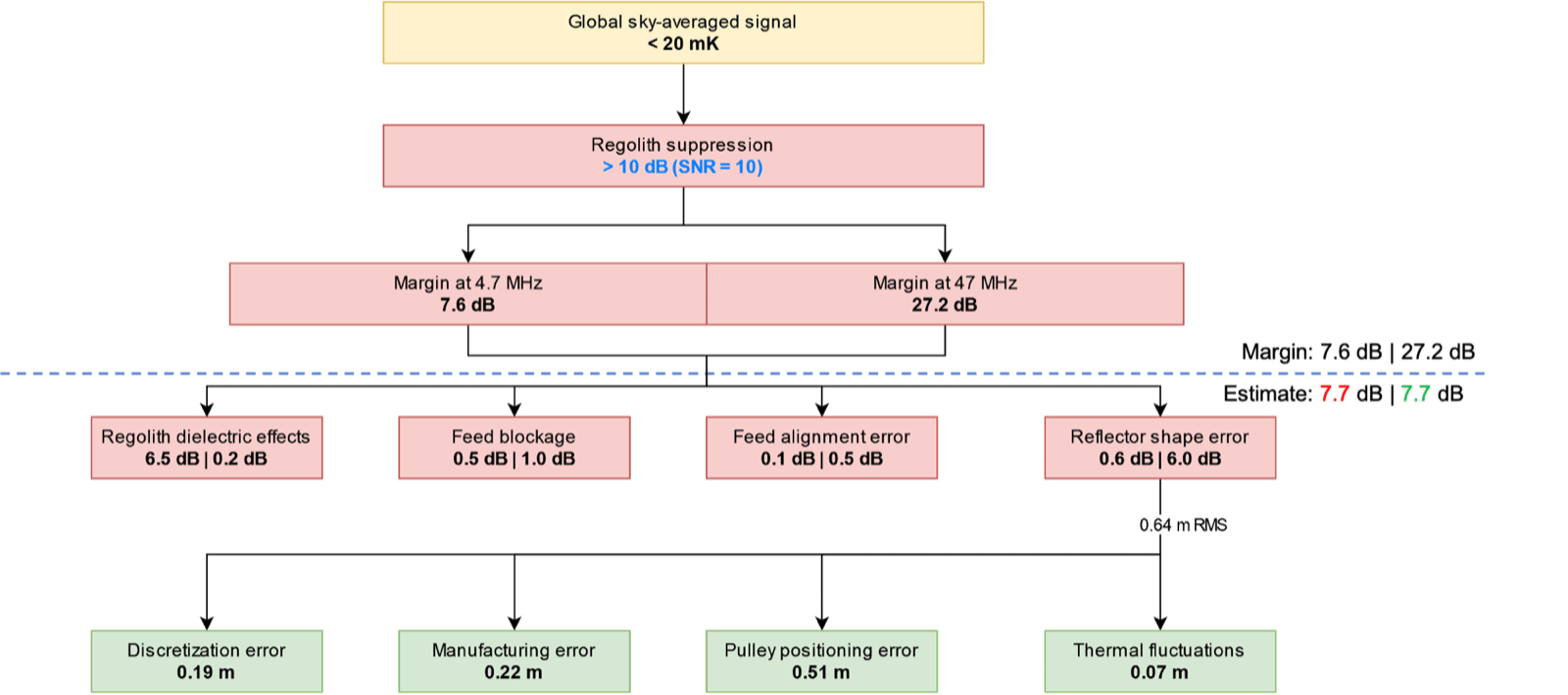}
\caption{Telescope Error Budget for all sources}
\label{fig:science_error_budget}
\end{figure}

To generate a high-fidelity STM and thus demonstrate that LCRT can fulfill its science measurement goals, we built a science forward model (Figure \ref{fig:sfm}) capable of retrieving the Dark Ages signal with certain confidence level, according to the set of assumptions reported above. The \textit{Dark Ages Signal} module aims at modeling the spectrum of the sky-averaged global signal in the LCRT frequency band, as theoretically predicted from chosen cosmological models of interest. The \textit{Galactic Foreground} component provides with information on the brightness temperature of the sky in the LCRT frequency band, which will be convolved with the Dark Ages Signal. These data are obtained from existing open-source maps of the Galactic emission that have been built from all-sky radio surveys. The \textit{Instrument Model} of the reflector and the feed incorporates LCRT's beam pattern, its location on the Moon and its motion in the Galactic Reference Frame, info on the shape of the selected crater along with lunar regolith effects. The \textit{Post-processing and Science Signal Recovery} module receives the convolved output of signal, foreground and instrument models, which represents the raw data we expect to receive when LCRT becomes operational. The raw data is subjected to a foreground removal technique to extract the Dark Ages signal. This post-processed result is compared with the original signal to provide an end-to-end performance evaluation of the extraction strategy, through rigorous statistical analysis.

Among the possible techniques to accomplish this task, we adopted the strategy developed in \cite{Ref:Tauscher2018, Ref:Tauscher2020III}. Their approach combines maximum likelihood estimation with pattern recognition techniques and Information Criteria. Specifically, instead of assuming a particular foreground model, it uses multiple simulated spectra of the beam-weighted foreground expected to be collected by the instrument as to form a \textit{foreground training set}, whose generating parameters vary in boundaries corresponding to realistic uncertainties. The same procedure is applied to generate a \textit{Dark Ages signal training set}, based on cosmological models of interest and possible available info on signal models uncertainties. Singular Value Decomposition (SVD) is performed on both the training sets simultaneously to extract orthogonal linear basis functions forming models of signal and  the foreground systematics, thus capturing the variability intrinsically emerging from the training sets. These models are simultaneously used to fit the raw spectral data collected by the instrument, by means of Maximum Likelihood Estimation techniques. The truncation of SVD - and thus the number of modes extracted for each data component - is established by minimizing an Information Criterion (IC) based on the competition between the goodness of the fit and a complexity contribution that penalizes the number of fitting parameters. The extracted signal basis functions and the corresponding fitting parameters are then used to generate confidence intervals on the the Dark Ages signal. The intervals uncertainty mainly depends on the noise level of the data and the overlap between signal and foreground basis functions. \cite{Ref:Tauscher2020III} showed that is possible to mitigate such overlap by employing time dependent drift-scan measurements of the sky. The opportunity to efficiently exploit these extra data features allows to increase the constraining power in the signal extraction. To accomplish these tasks we mainly based our pipeline on the methods included in \verb|pylinex|, a publicly available python package for linear extraction of signals from data that is introduced and described in the series of papers \cite{Ref:Tauscher2018, Ref:Rapetti2020_21cm, Ref:Tauscher2020III, Ref:Tauscher2021IV}. A more detailed review of the \verb|pylinex| framework is presented in Section \ref{sec:sfm_methodology}. The pipeline simulations are discussed in Section \ref{sec:sfm_simulations}, where the instrument modeling, the generation of the Dark Ages signal and beam-weighted foreground training sets are described in  Section \ref{subsec:sfm_instrument}, Section \ref{subsec:sfm_signal} and Section \ref{subsec:sfm_foreg}, respectively. The results are presented in Section \ref{sec:sfm_results}

\subsection{Methodology}\label{sec:sfm_methodology}

\begin{figure}[h!]
\centering
\includegraphics[width=1\linewidth]{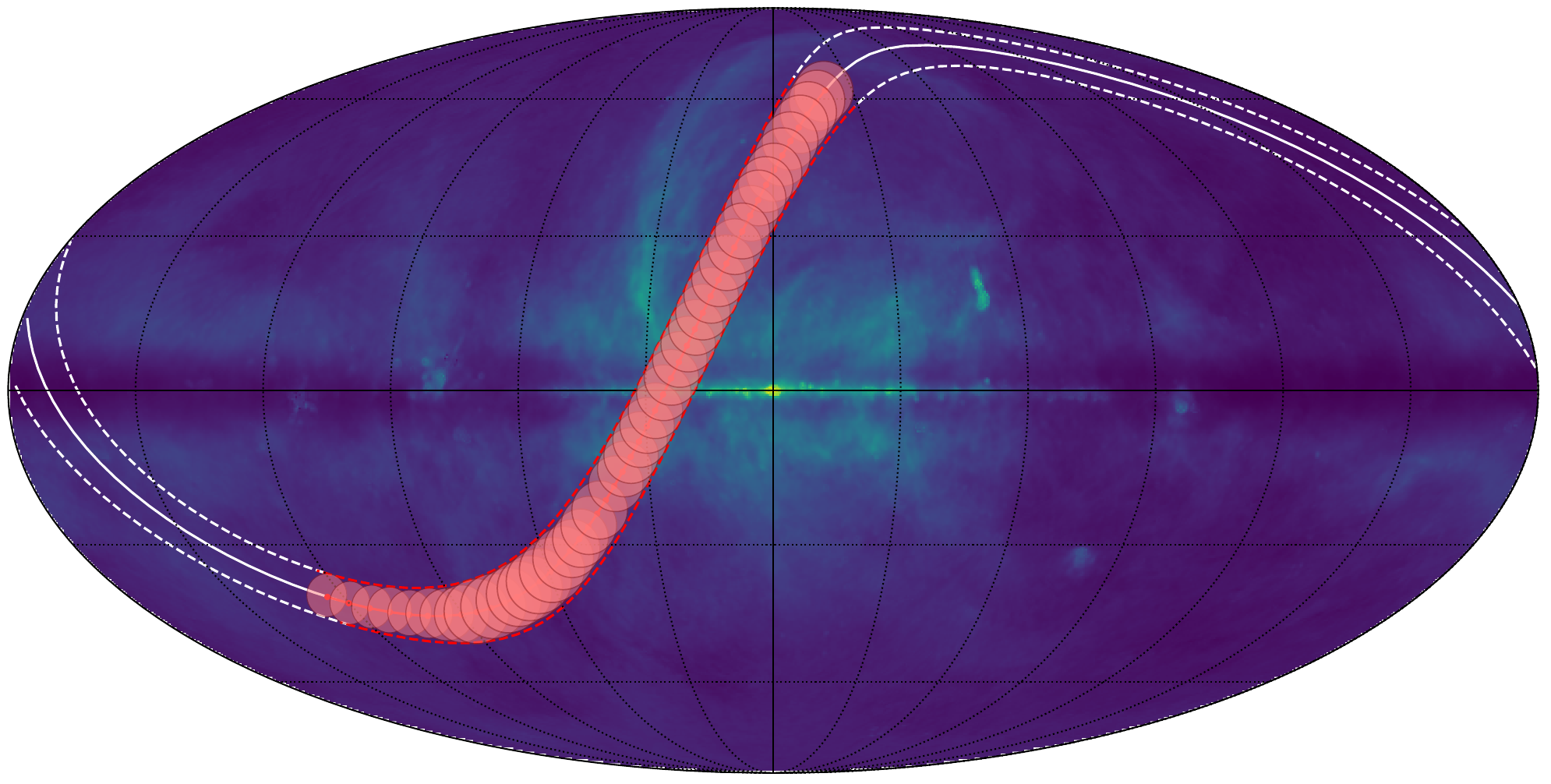}
\caption{LCRT track on a $4.7 \; MHz$ sky map in the Galactic reference frame during a lunar night with $n_b = 50$ time bins evenly spaced throughout the lunar night. The solid red line indicates the imprinted track during one lunar night, while the white one refers to the lunar day. The dashed lines represent the boundaries of the antenna FWHM at $4.7 \; MHz$. Each time bin is identified by the circular footprint of the antenna FWHM.}
\label{fig:LCRT_track_with_bins}
\end{figure}

A key feature of the foreground removal strategy in \cite{Ref:Tauscher2020III} and adopted in the LCRT pipeline consists in simulating \textit{drift-scan measurements} for the generation of the beam-weighted foreground training set. With this measurement strategy we plan to split our observation time window in $n_b$ evenly spaced time bins. Figure \ref{fig:LCRT_track_with_bins} shows the track (in red) followed by the LCRT antenna boresight axis in the Galactic reference frame during an observation window corresponding to a lunar night, where $n_b = 50$ time bins are identified by the the circular footprints of the antenna FWHM on a $4.7 \; MHz$ sky map. In each of these \textit{scans}, the radio telescope collects data from the observed sky within that time bin and produces a spectrum of the sky brightness temperature, for a total of 50 spectra generated per lunar night. 

By knowing the location of the crater site in the Moon Principal Axis reference frame and the Moon ephemerides during the mission operation scenario, we can generate a sky brightness temperature map $T(\theta, \phi, \nu, t)$ as seen from the LCRT location, with antenna boresight axis pointing at zenith, as function of the sky position (given in terms of co-latitude angle $\theta$ and azimuth angle $\phi$), frequency, $\nu$, and time, $t$. Within an observation window of a lunar night, the effective foreground seen by the antenna in the $i-th$ time bin characterized by the time interval $\Delta t_b = t_B - t_A$) is a smeared version of the foreground given by the integral

\begin{equation}
T_{sky_{eff.}}^i(\theta, \phi, \nu, \Delta t_b) = \frac{1}{\Delta t_b} \int_{t_A}^{t_B} T_{sky}^i(\theta, \phi, \nu, t) dt  
\label{eq:sfm_T_eff_bin}
\end{equation}

By averaging over the antenna gain $B$ , we get the spectrum of the effective brightness temperature of the sky from the $i-th$ time bin, as follows

\begin{equation}
T_{av-sky_{eff.}}^i(\nu, \Delta t_b) = \frac{\int_{4\pi} T_{sky_{eff.}}^i(\theta, \phi, \nu, \Delta t_b) \, B(\theta, \phi, \nu) d\Omega }{\int_{4\pi} B(\theta, \phi, \nu) d\Omega } 
\label{eq:sfm_T_eff_averaged_bin}
\end{equation}
This process will be described in greater details in Section \ref{subsec:sfm_foreg}.
If the LCRT instrument is assumed to be well calibrated, the input data are expected to be mainly made of the true beam-weighted foreground, the 21-cm signal, and the instrument noise. Due to its strong spatial structures, the foreground will vary across the time bins. In addition, the overlaps between the antenna FWHM projections across adjacent bins (as clearly shown in Figure \ref{fig:LCRT_track_with_bins}) guarantee that the beam-weighted foreground snapshots are correlated in time. On the contrary, the spatial anisotropies in the cosmological signal can be reasonably ignored, since they have been shown to be negligible on angular scales larger than $\sim 1^{\circ}$ to $2^{\circ}$ \cite{Ref:Liu13global}, that is approximately the case of LCRT. Indeed, the antenna FWHM varies from $1.27^{\circ}$ to $12.7^{\circ}$ in the LCRT frequency band. Therefore, the 21-cm signal can be assumed to exist equally in every spectrum produced in a drift-scan measurement strategy. By combining the time correlations encoded in the foreground spectra with the fact that the signal must be identical from spectrum the spectrum, the drift-scan measurement strategy increases the constraining power in separating the Dark Ages signal from the foreground, resulting in a more accurate signal extraction. 
For the remaining of this section, we will briefly describe the signal extraction methodology reported in \cite{Ref:Tauscher2018, Ref:Tauscher2020III} and modified for the LCRT mission scenario, adopting the mathematical formalism in \cite{Ref:Tauscher2020III}. Given $n_{\nu}$ frequency channels available, the data vector, $\textbf{y}$, that will be used as input of the LCRT science forward model is a $n_b \, n_{\nu}$-dimensional vector built from the concatenation of the individual $n_b$ spectra of the expected sky brightness temperature, and it can be expressed as follows,

\begin{equation}
\textbf{y} = \textbf{y}_{fg} + \mathbf{\Psi}_{21} \textbf{y}_{21} + \textbf{n}
\label{eq:sfm_data_vector_component}
\end{equation}
where $\textbf{y}_{fg} $ and $\textbf{y}_{21}$ are the beam-weighted foreground and 21-cm signal vectors, respectively, $\textbf{n} $ is a random Gaussian noise vector with covariance $\textbf{C}$. $\textbf{y}$,  $\textbf{y}_{fg}$, and $\textbf{n}$ are vector of length $n_b n_{\nu}$. Since the 21-cm signal is represented by a single spectrum, i.e. a vector of length $n_{\nu}$, we need to expand it in the full space of  $\textbf{y}$. This is accomplished by the signal expansion matrix $\mathbf{\Psi}_{21}$, of dimension $n_b n_{\nu} \times n_{\nu}$. Since $\textbf{y}_{21}$ is identical in each of the $n_b$ time bins, the expansion matrix is
\begin{equation}
\mathbf{\Psi}_{21}^T = \underbrace{[\; \mathbf{I} \; \mathbf{I} \; ... \; \mathbf{I} \; ]}_\text{$n_b \; \mathbf{I}$'s}
\label{eq:sfm_signal_expansion_matrix}
\end{equation}
where $\mathbf{I}$ is the identity matrix. The next step is to provide models of foreground and 21-cm signal that we can use to fit the data by means of a Maximum Likelihood Estimation (MLE) method. We can model both the data components using weighted combinations of some basis vectors contained in the matrices $\textbf{F}_{fg}$ and $\textbf{F}_{21}$ as columns. Thus, the model of the data in \ref{eq:sfm_data_vector_component} can be expressed as

\begin{equation}
\mathbf{\mathcal{M}}(\mathbf{x}_{fg}, \, \mathbf{x}_{21}) = \mathbf{F}_{fg}\mathbf{x}_{fg} + \mathbf{\Psi}_{21} \mathbf{F}_{21} \mathbf{x}_{21}
\label{eq:sfm_data_model}
\end{equation}
where $\mathbf{x}_{fg}$ and $\mathbf{x}_{21}$ are weighting coefficients for the foreground and signal basis vectors, respectively, and assumed as model parameters. We can arrange the expression above as $\mathbf{\mathcal{M}} = \mathbf{G}\mathbf{x}$, where $\mathbf{G}=[ \mathbf{F}_{fg} \; \mathbf{\Psi}_{21} \mathbf{F}_{21}]$ and $\mathbf{x}^T = [\mathbf{x}_{fg}^T, \; \mathbf{x}_{21}^T]$. With the assumption of Gaussian noise, the likelihood is given, up to a constant, by
\begin{equation}
\mathcal{L}(\mathbf{x}) \propto exp \ \Biggl\{- \frac{1}{2}[\mathbf{y} - \mathbf{G}\mathbf{x}]^T \mathbf{C}^{-1} [\mathbf{y} - \mathbf{G} \mathbf{x}] \Biggl\}
\label{eq:sfm_likelihood}
\end{equation}
By setting the further assumption of a uniform prior parameter distribution, the posterior distribution of $\mathbf{x}$ is proportional to the likelihood function, so it is a Gaussian distribution with covariance $\mathbf{S}$ and mean $\mathbf{\xi}$ of the form

\begin{subequations}
\begin{equation}
\mathbf{S} = (\mathbf{G}^T \mathbf{C}^{-1} \mathbf{G})^{-1}
\label{eq:sfm_model_parameter_covariance}
\end{equation}
\begin{equation}
\boldsymbol{\xi} = \mathbf{S}\mathbf{G}^T \mathbf{C}^{-1} \mathbf{y}
\label{eq:sfm_model_parameter_mean}
\end{equation}
\end{subequations}

The extracted 21-cm signal, $\boldsymbol{\gamma}_{21}$, corresponding to the maximum likelihood estimation of the $\mathbf{y}_{21}$, and its channel covariance, $\mathbf{\Delta}_{21}$, are
\begin{subequations}
\begin{equation}
\boldsymbol{\gamma}_{21} = \mathbf{F}_{21} \boldsymbol{\xi}_{21}
\label{eq:sfm_retrieved_signal}
\end{equation}
\begin{equation}
\mathbf{\Delta}_{21} = \mathbf{F}_{21} \mathbf{S}_{21} \mathbf{F}_{21}^T 
\label{eq:sfm_channel_covariance}
\end{equation}
\end{subequations}
where $\mathbf{\xi}_{21}$ is the portion of $\mathbf{\xi}$ including the signal parameters and $\mathbf{S}_{21}$ is the diagonal block of $\mathbf{S}$ corresponding to those parameters.
The methodology described so far is valid for any choice of the basis vectors in $\mathbf{F}_{fg}$ and $\mathbf{F}_{21}$. However, to provide meaningful constraints in  separating the respective data components and retrieve the Dark Ages signal within acceptable confidence level, a reasonable strategy consists in finding sets of basis vectors that possibly capture the variability of both foreground and signal. To this end, we can simulate a set of $N_a^{fg}$ curves $\mathbf{a}_i^{fg}$ with $i \in \{1, \, 2, \, ..., \, N_a^{fg}\}$, each of them corresponding to a $n_b n_{\nu}$-vector of concatenated beam-weighted foreground spectra, so that, together, they can characterize the variability of $\mathbf{y}_{fg}$.  The set can be arranged in an $n_b n_{\nu} \times N_a^{fg}$ matrix, $\mathbf{A}_{fg}$, with the curves $\mathbf{a}_i^{fg}$ as columns. $\mathbf{A}_{fg}$ will be denoted as \textit{beam-weighted foreground training set}. We can do the same operation for the 21-cm signal data component, by generating the \textit{Dark Ages signal training set}. Section \ref{subsec:sfm_foreg} and Section \ref{subsec:sfm_signal} will describe in details how we built the training sets. A way to find the bases $\mathbf{F}_{fg}$ and $\mathbf{F}_{21}$ encoding the fundamental modes of variation of the respective training sets consists in applying a weighted $SVD$ to $\mathbf{A}_{fg}$ and $\mathbf{A}_{21}$ separately, with a given truncation. In that case, $\mathbf{F}_{fg}$ and $\mathbf{F}_{21}$ contain the singular eigenvectors of $\mathbf{A}_{fg}$ and $\mathbf{A}_{21}$, respectively, with the following normalization
\begin{subequations}
\begin{equation}
\mathbf{F}_{fg}^T \mathbf{C}^{-1} \mathbf{F}_{fg} = \mathbf{I}
\label{eq:sfm_svd_constraint_1}
\end{equation}
\begin{equation}
\mathbf{F}_{21}^T \mathbf{\Psi}_{21}^T \mathbf{C}^{-1} \mathbf{\Psi}_{21}^T \mathbf{F}_{21} = \mathbf{I}
\label{eq:sfm_svd_constraint_2}
\end{equation}
\end{subequations}
where $\mathbf{I}$ is the identity matrix (refer to Appendix B of \cite{Ref:Tauscher2018} for further details on weighted SVD implementation). Applying SVD to a training set with the normalization conditions defined above is equivalent to minimizing the Total Square Error (TSE) of the fits to all curves in that set. Taking the foreground training set as an example, the correspondent TSE from the fits to its curves is given by
\begin{equation}
TWSE_{fg} = \sum_{i=1}^{N_a^{fg}} {\mathbf{a}_i^{fg}}^T \mathbf{\Phi}^T \mathbf{C}^{-1} \mathbf{\Phi} \mathbf{a}_i^{fg} = Tr(\mathbf{A}_{fg}^T \mathbf{\Phi}^T \mathbf{C}^{-1} \mathbf{\Phi} \mathbf{A}_{fg})
\label{eq:sfm_TWSE_fg}
\end{equation}
where $\mathbf{\Phi} = \mathbf{I} - \mathbf{F}_{fg}\mathbf{F}_{fg}^T\mathbf{C^{-1}}$ is the matrix that projects the curve vectors $\mathbf{a}_i^{fg}$ in the left null space of $\mathbf{F}_{fg}$ or, equivalently, is the linear operator that transforms $\mathbf{a}_i^{fg}$ in the unweighted residual $\boldsymbol{\delta}_i^{fg} = \mathbf{\Phi} \mathbf{a}_i^{fg} $ of the curve fit. It is worth noting that applying SVD to a training set whose individual curves are concatenations of foreground time-binned spectra allows to model the correlations between the spectra themselves, thus fully benefiting from the adopted drift-scan measurement strategy.
To perform an optimal choice of SVD truncation and thus the number of eigenmodes, \cite{Ref:Tauscher2018} tested figures of merits, known as information criteria, that account for the competition between a goodness-of-fit term, which measures the bias in the fit to the pipeline input data, and a complexity term penalizing the number model parameters used in that fit. We considered the BPIC information criterion in \cite{Ref:Ando2007}, that in assumption of a likelihood function like in Equation \ref{eq:sfm_likelihood} is defined as:

\begin{equation}
BPIC = \boldsymbol{\delta}^T \mathbf{C}^{-1} \boldsymbol{\delta} + N_p + 2 Tr(\mathbf{C}^{-1} \mathbf{\Delta} \mathbf{C}^{-1} \mathbf{D})
\label{eq:sfm_BPIC}
\end{equation}
where $N_p$ is total number of eigenmodes chosen in the SVD truncation for both the training sets, $\mathbf{\Delta} = \mathbf{G} \mathbf{S} \mathbf{G}^T$, $\boldsymbol{\delta} = \mathbf{G} \boldsymbol{\xi} - \mathbf{y}$, and $\mathbf{D} = [diag(\boldsymbol{\delta})]^2$. The \verb|pylinex| package includes modules that minimize the BPIC while varying the numbers of foreground and signal eigenvectors, corresponding to different SVD truncation, in pre-selected ranges.
The mathematical formalism and methods described in this section are entirely implemented in \verb|pylinex|.

\subsection{Simulations}\label{sec:sfm_simulations}
To perform science forward model simulations of LCRT, we need to integrate the signal extraction approach described above with a model of the LCRT instrument and its surrounding environment (Section \ref{subsec:sfm_instrument}). Then, we have to include models of the Dark Ages signal and the beam-weighted foreground informed by the respective training sets (Section \ref{subsec:sfm_signal} and Section \ref{subsec:sfm_foreg}), within the LCRT mission scenario. In Section \ref{subsec:sfm_input}, we address the generation of the input data set that is used to carry out statistical analysis on the pipeline performance.

\subsubsection{LCRT instrument model}\label{subsec:sfm_instrument}
\begin{figure}[h!]
\centering
\begin{subfigure}[t]{0.45\textwidth}
   \caption{$4.7 MHz$}
   \includegraphics[width=\textwidth]{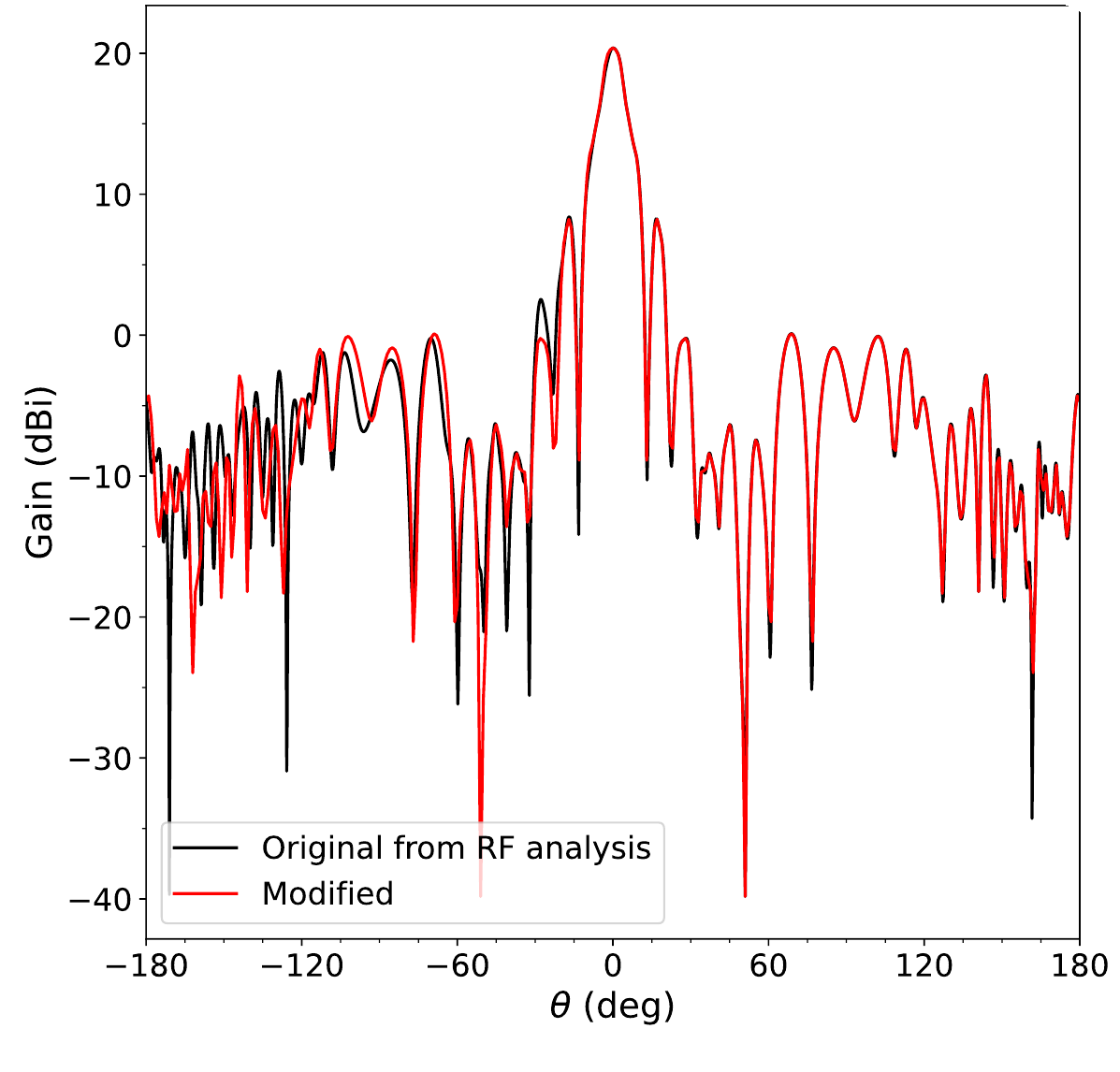}
   \label{subfig:sfm_antenna_gain_pattern_4_7MHz} 
\end{subfigure}
\begin{subfigure}[t]{0.45\textwidth}
   \caption{$10 MHz$}
   \includegraphics[width=\textwidth]{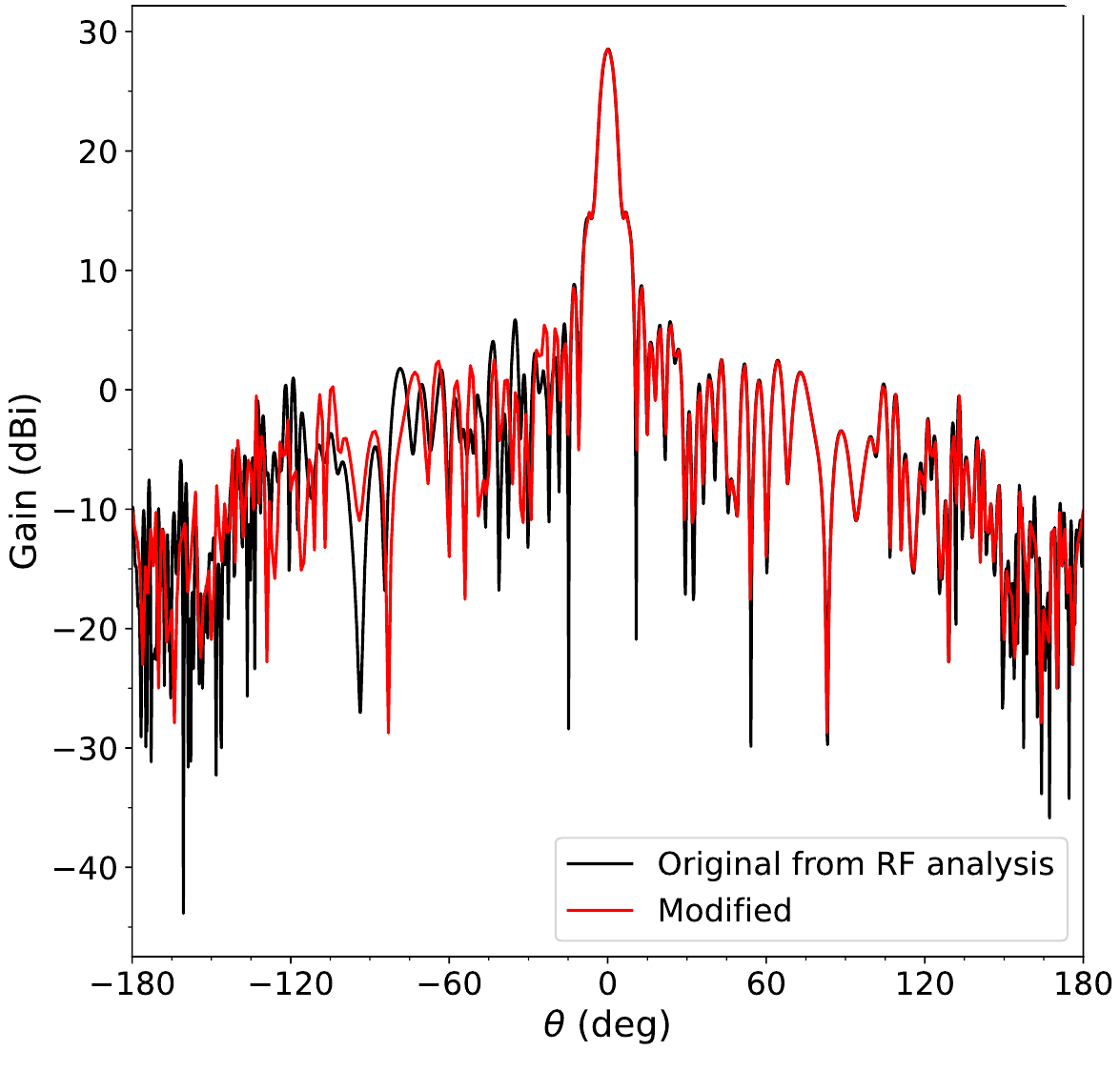}
   \label{subfig:sfm_antenna_gain_pattern_10MHz} 
\end{subfigure}
\begin{subfigure}[t]{0.45\textwidth}
   \caption{$30 MHz$}
   \includegraphics[width=\textwidth]{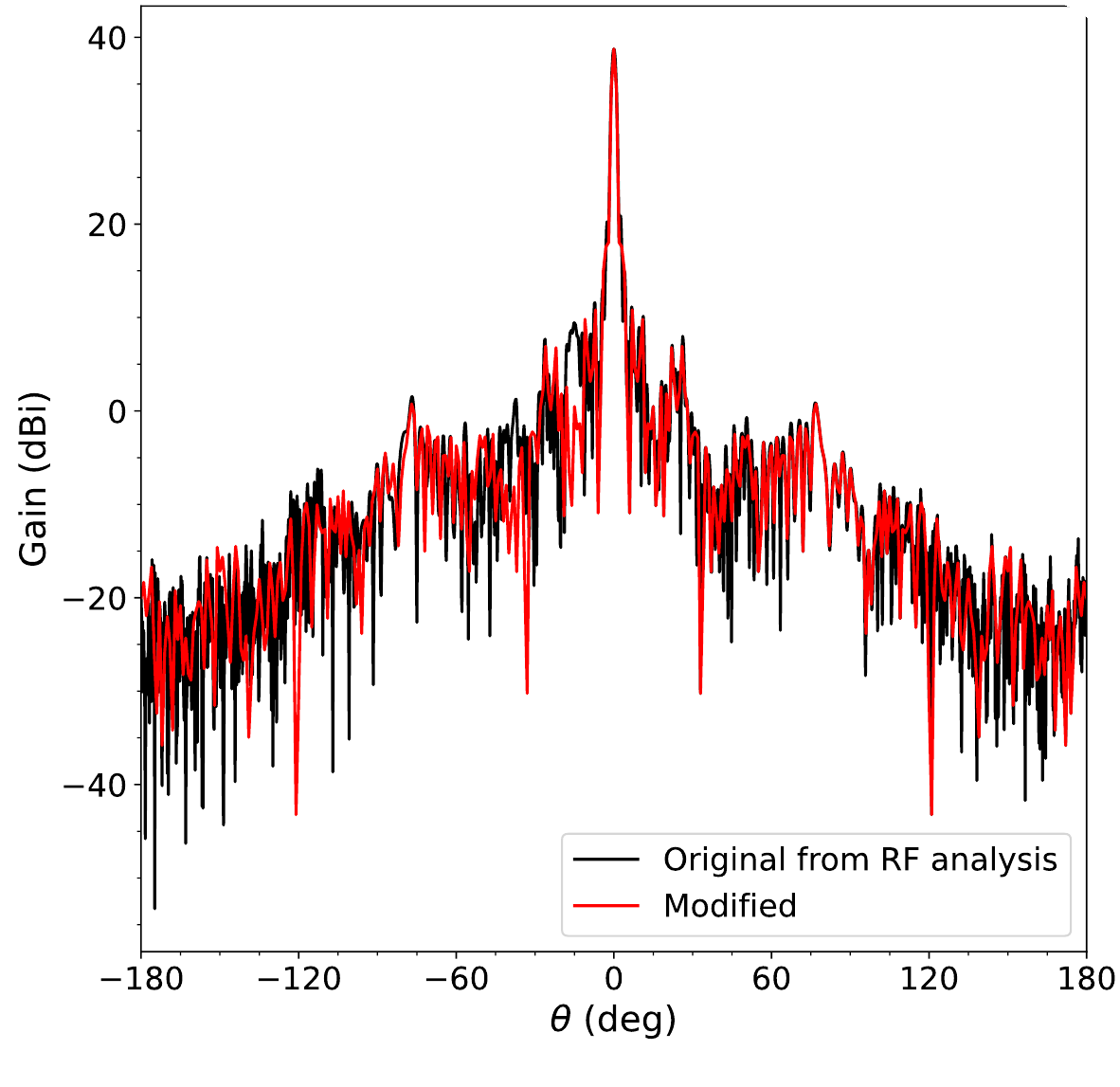}
   \label{subfig:sfm_antenna_gain_pattern_30MHz} 
\end{subfigure}
\begin{subfigure}[t]{0.45\textwidth}
    \caption{$47 MHz$}
   \includegraphics[width=\textwidth]{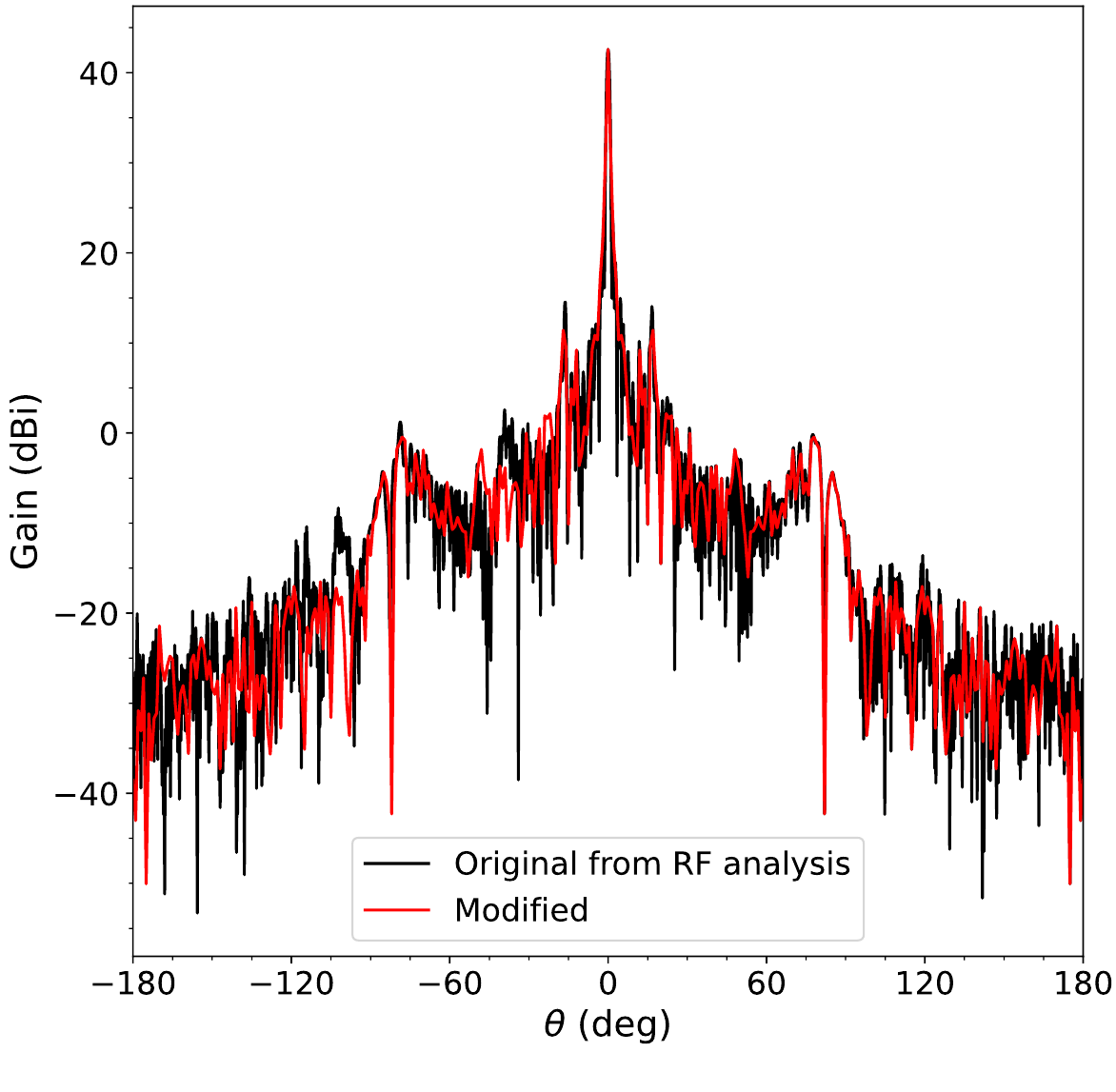}
   \label{subfig:sfm_antenna_gain_pattern_47MHz} 
\end{subfigure}

\caption{Comparison of the antenna gain pattern of the original model from the RF analysis with $0.2^{\circ}$ resolution in co-latitude angle, $\theta$ (measured from the antenna boresight axis), and non-uniformity in the azimuth angle $\phi$ (in black) with the modified one characterized by $1^{\circ}$ resolution in $\theta$ and uniformity in $\phi$ (in red), at four different frequencies within the LCRT band.}
\label{fig:sfm_antenna_gain_patterns}
\end{figure}

The RF model of the feed, reflector and lunar crater simulated in GRASP and presented in Section~\ref{sec:RF_lunar_crater} has been considered as the starting point for the LCRT instrument model integration in the signal extraction pipeline. It includes information on the available DEM of the selected crater, and  on the lunar regolith dielectric constant and loss tangent values as measured by \textit{Chang'E 4} lunar lander. The resulting antenna beam pattern in the LCRT frequency band is characterized by a non-uniformity in the azimuth angle $\phi$ and an angular resolution of $0.2^{\circ}$ in the co-latitude angle $\theta$ (measured from the antenna boresight axis), where $\phi$ and $\theta$ refer to the an antenna spherical coordinates reference frame. When building the beam-weighted foreground training sets, this antenna beam model needs to be convolved with foreground sky maps projections generated with the HEALPix pixelisation algorithm \cite{Ref:HEALPix2005}. The resolution of a HEALPix map is defined by the $NSIDE$ parameter, which is generally a power of 2. To capture the angular resolution in the antenna beam co-latitude we would need maps with $NSIDE \geq 512$, which corresponds to an average angular resolution per pixel $\leq 0.11^{\circ}$. However, generating a training set of foregrounds maps with such relatively high values of $NSIDE$ would require prohibitive computational and time resources. To keep the pipeline computationally efficient, we choose $NSIDE = 64$, with a map average angular resolution per pixel of $0.92^{\circ}$. With this setting, a resolution of $1^{\circ}$ in the co-latitude angle of the antenna beam pattern will be enough for our analysis. We also make the further assumption of uniformity in the azimuth angle $\phi$, by considering an antenna beam pattern generated from an equivalent crater which can be obtained from the revolution of the cross section of the crater DEM at $\phi=0^{\circ}$, around the antenna boresight axis. Future studies will include the azimuth information of the crater DEM. Four gain patterns of the resulting modified antenna at four different frequencies in the LCRT band are shown in Figure \ref{fig:sfm_antenna_gain_patterns}, where they are compared with the original ones from the RF analysis.

\begin{figure}[h!]
\centering
\begin{subfigure}[t]{0.47\textwidth}
   \caption{$4.7 MHz$}
   \includegraphics[width=\textwidth]{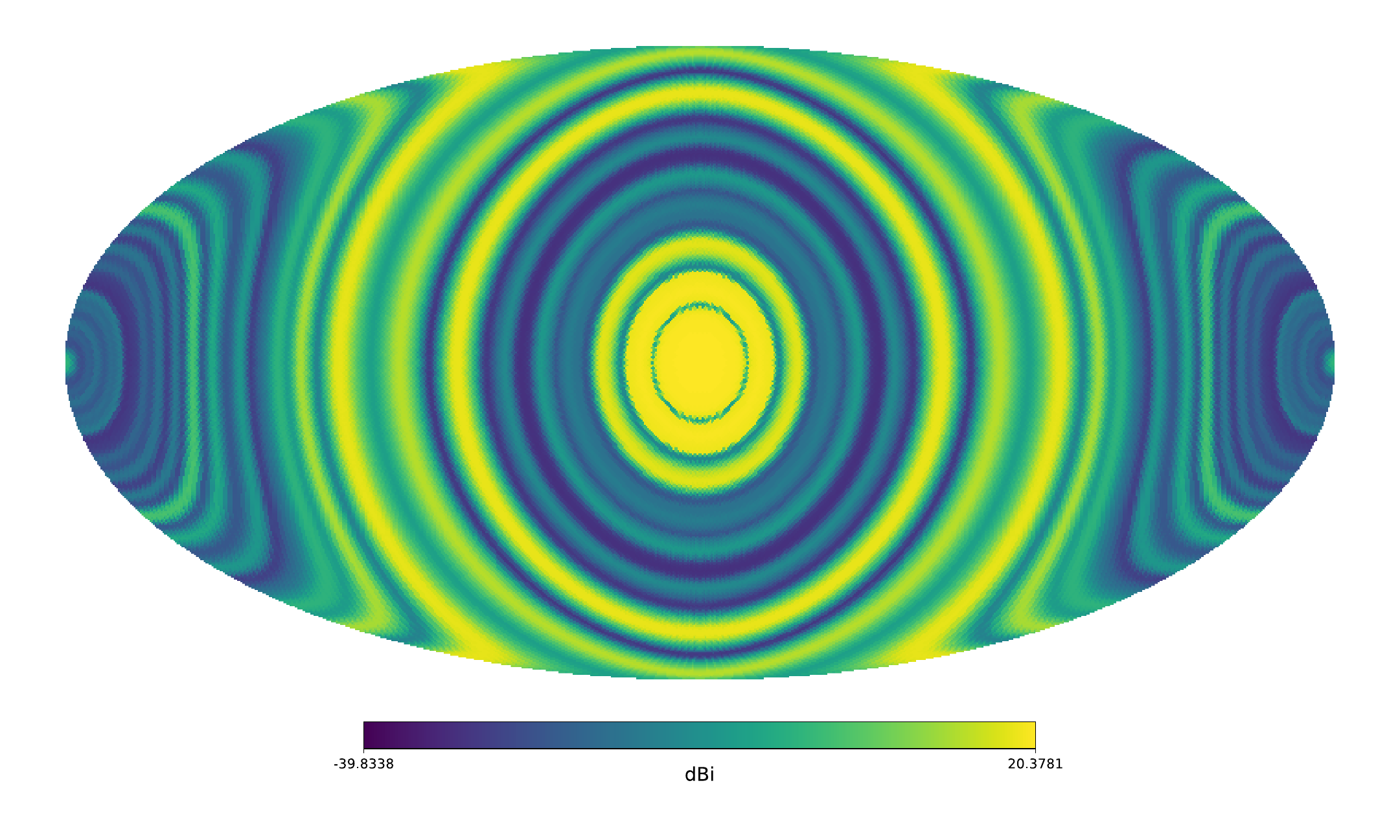}
   \label{subfig:sfm_antenna_beam_2Dmap_4_7MHz} 
\end{subfigure}
\begin{subfigure}[t]{0.47\textwidth}
   \caption{$10 MHz$}
   \includegraphics[width=\textwidth]{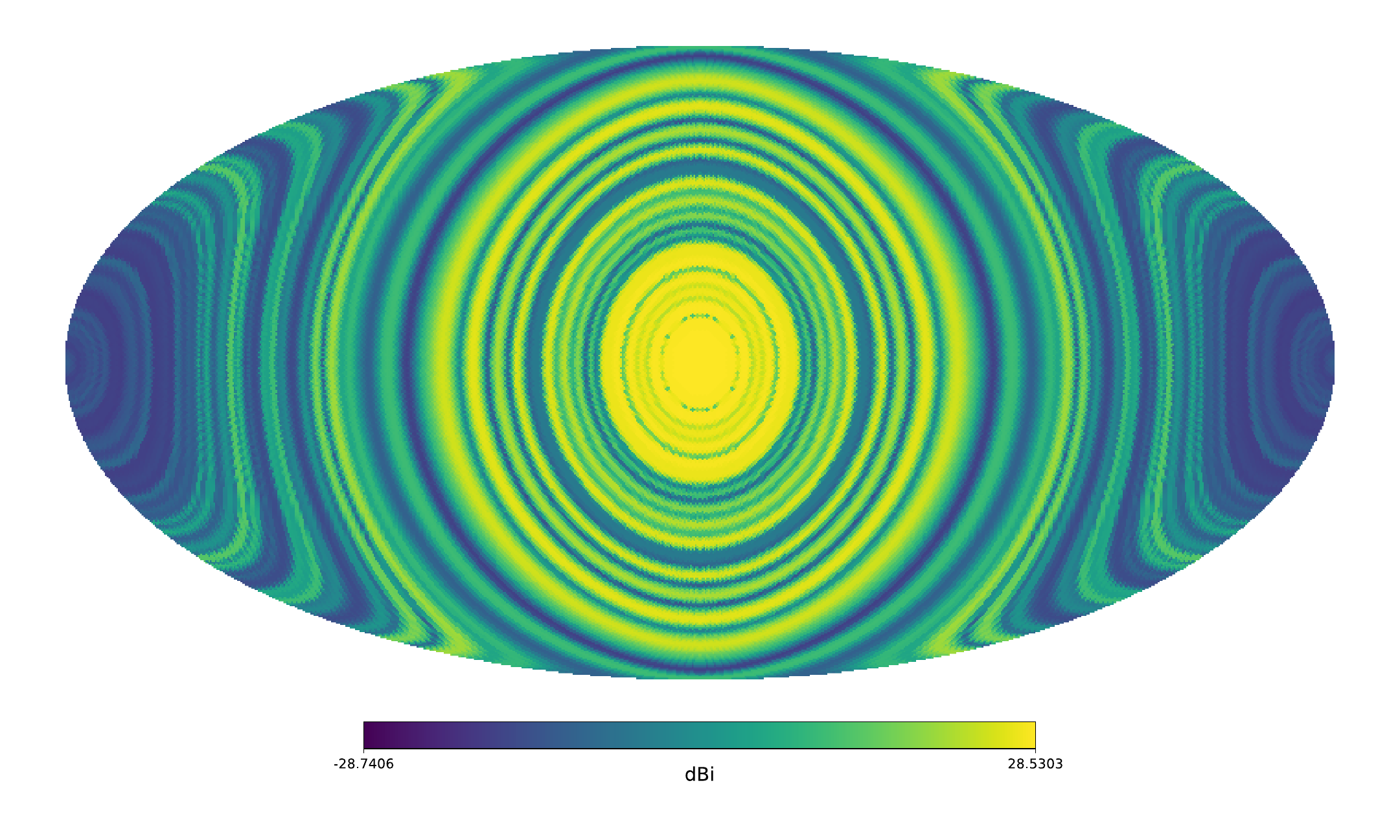}
   \label{subfig:sfm_antenna_beam_2Dmap_10MHz} 
\end{subfigure}
\begin{subfigure}[t]{0.47\textwidth}
   \caption{$30 MHz$}
   \includegraphics[width=\textwidth]{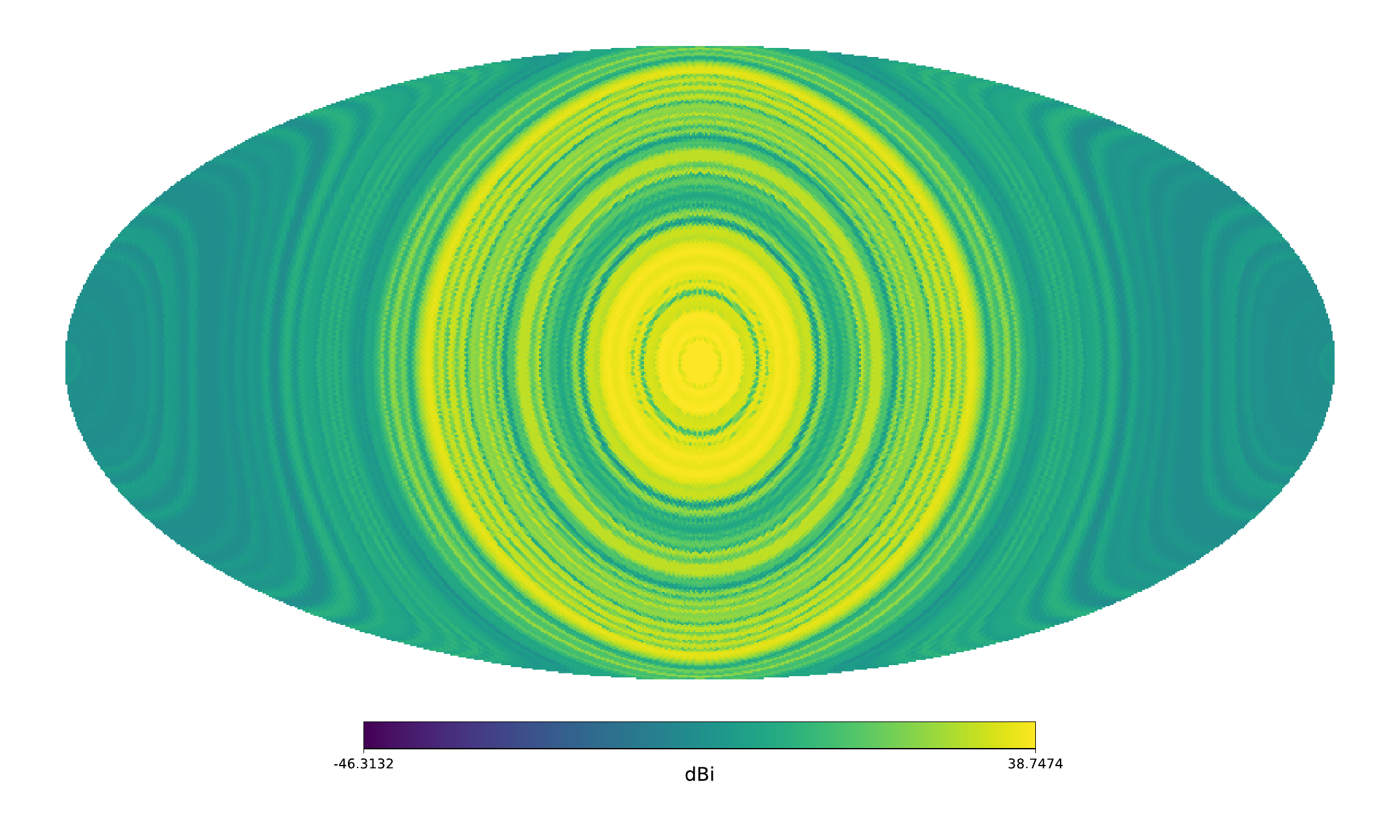}
   \label{subfig:sfm_antenna_beam_2Dmap_30MHz} 
\end{subfigure}
\begin{subfigure}[t]{0.47\textwidth}
    \caption{$47 MHz$}
   \includegraphics[width=\textwidth]{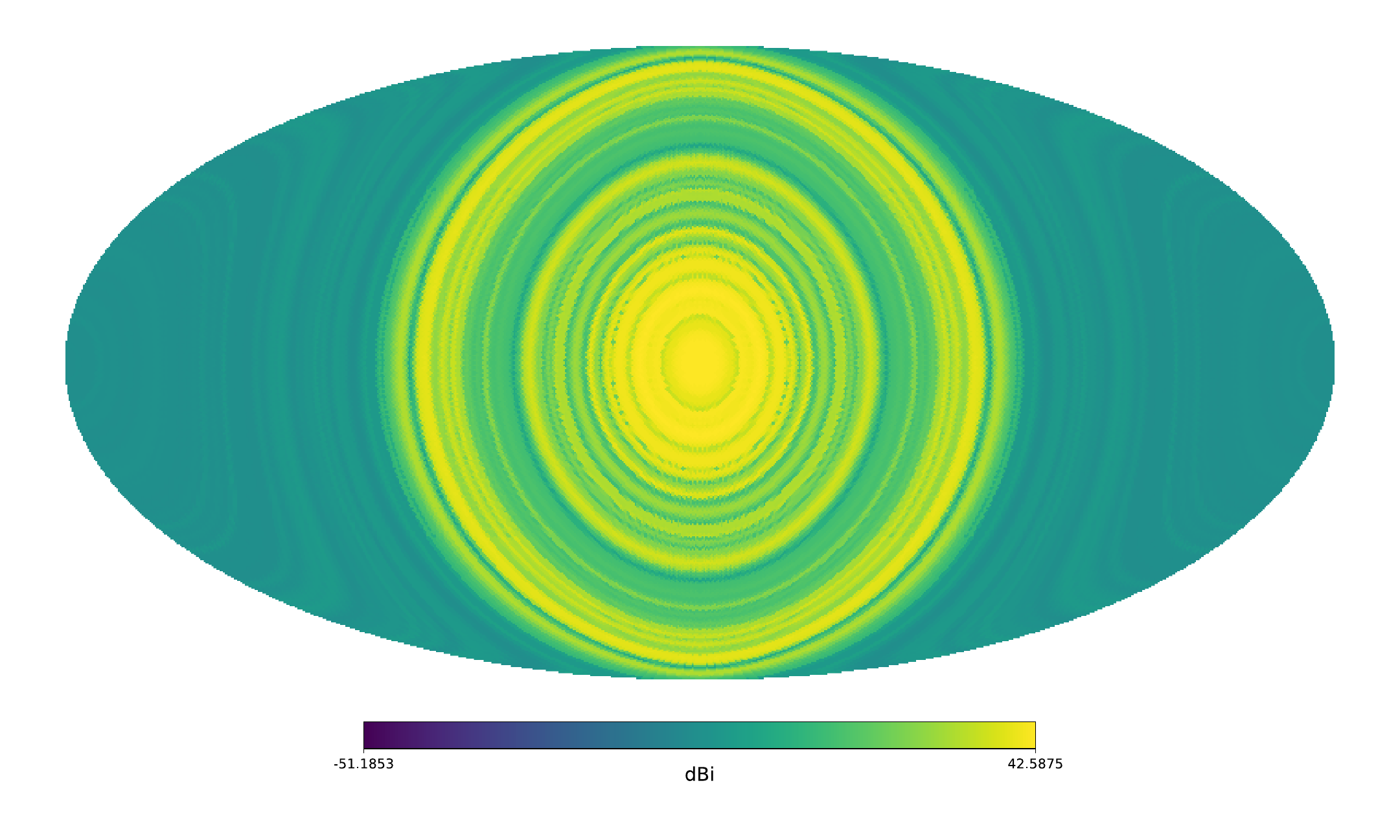}
   \label{subfig:sfm_antenna_beam_2Dmap_47MHz} 
\end{subfigure}

\caption{LCRT antenna beam patterns with  $1^{\circ}$ resolution in co-latitude angle, $\theta$ (measured from the antenna boresight axis), and uniformity in the azimuth angle, $\phi$, projected on HEALPix maps with $NSIDE = 64$ at four different frequencies within the LCRT band. The maps have $0.92^{\circ}$ average angular resolution per pixel. The center of each map coincides with the antenna boresight direction.}
\label{fig:sfm_antenna_beam_2Dmaps}
\end{figure}

\begin{figure}[h!]
\centering
\begin{subfigure}[t]{0.49\textwidth}
   \caption{$4.7 MHz$}
   \includegraphics[width=\textwidth]{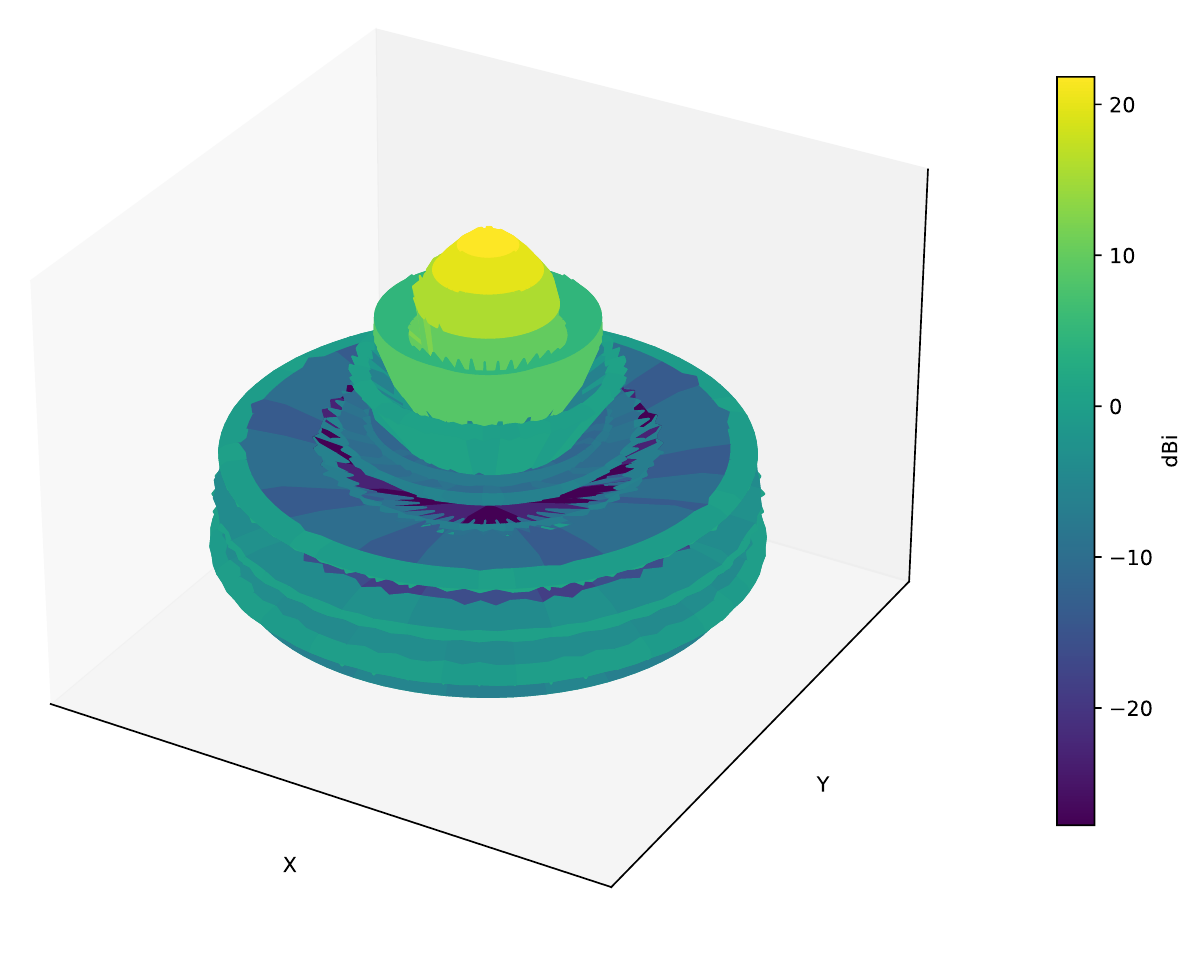}
   \label{subfig:sfm_antenna_beam_3Dmap_4_7MHz} 
\end{subfigure}
\begin{subfigure}[t]{0.49\textwidth}
   \caption{$10 MHz$}
   \includegraphics[width=\textwidth]{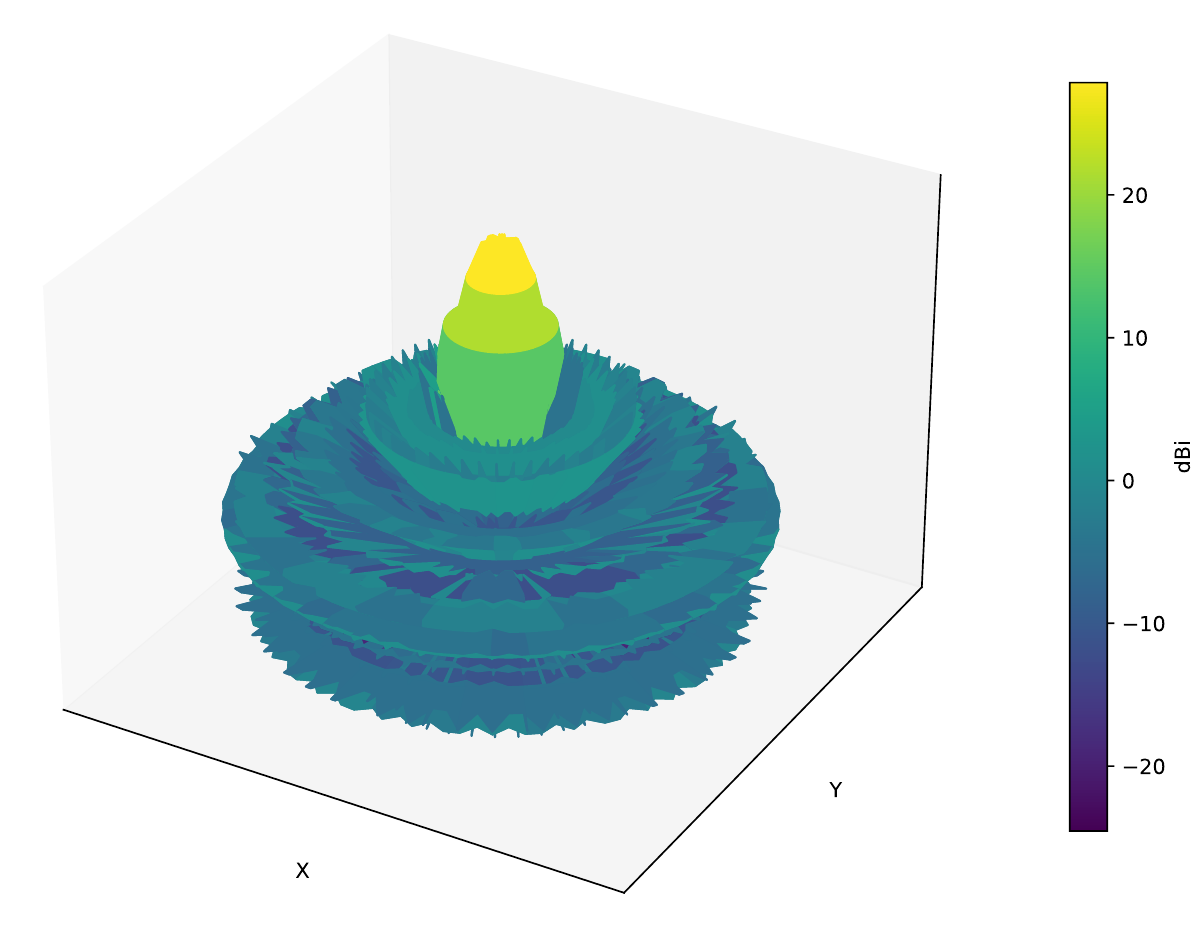}
   \label{subfig:sfm_antenna_beam_3Dmap_10MHz} 
\end{subfigure}
\begin{subfigure}[t]{0.49\textwidth}
   \caption{$30 MHz$}
   \includegraphics[width=\textwidth]{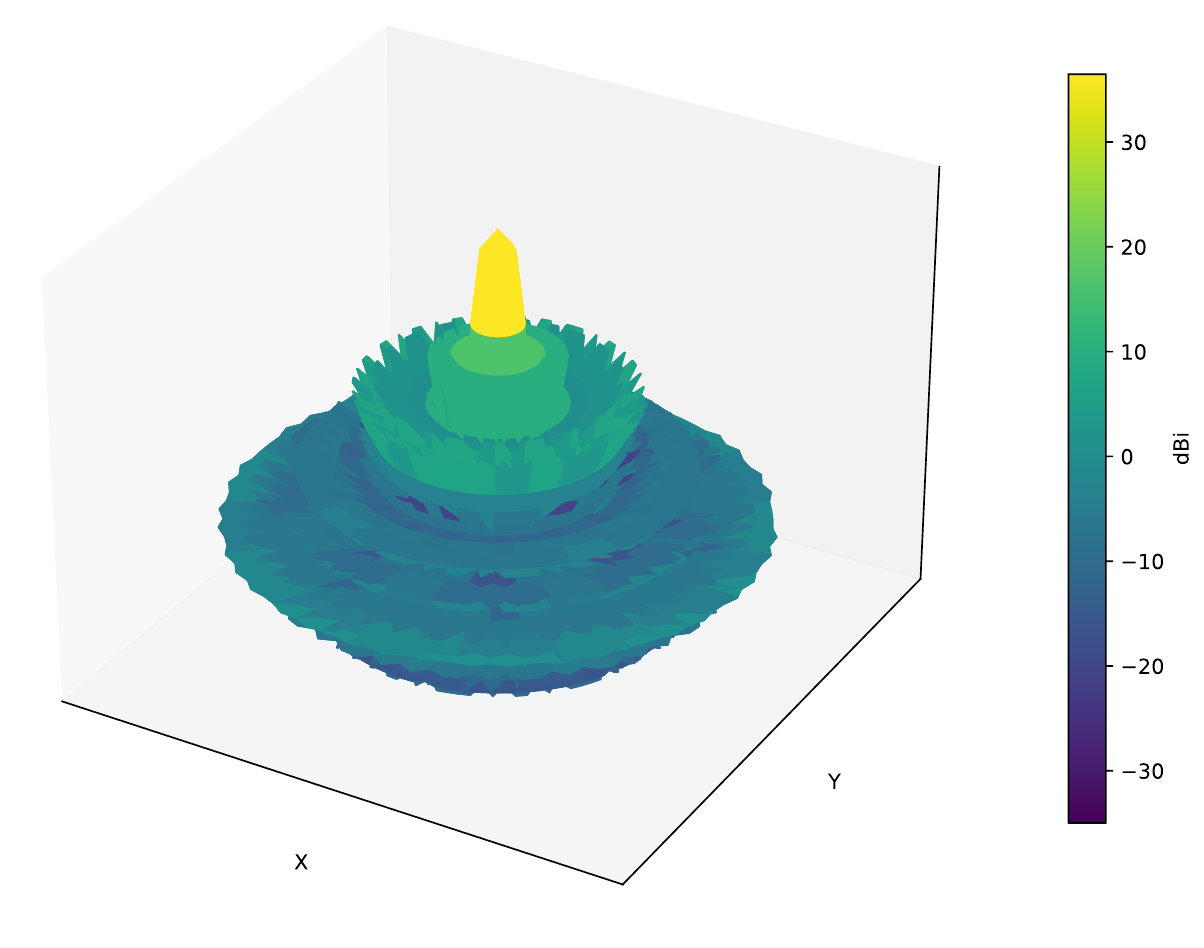}
   \label{subfig:sfm_antenna_beam_3Dmap_30MHz} 
\end{subfigure}
\begin{subfigure}[t]{0.49\textwidth}
    \caption{$47 MHz$}
   \includegraphics[width=\textwidth]{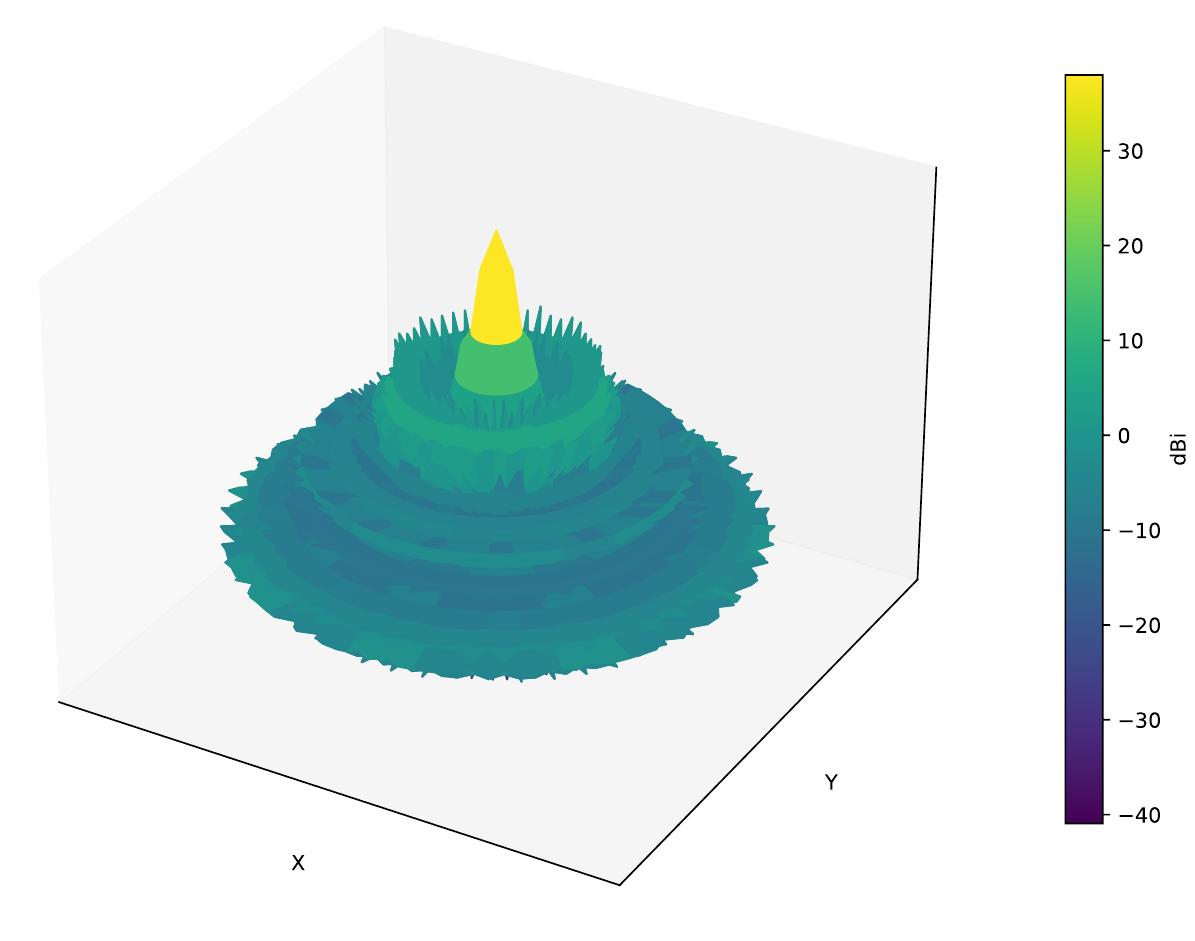}
   \label{subfig:sfm_antenna_beam_3Dmap_47MHz} 
\end{subfigure}
\caption{3D plots of the LCRT antenna beam patterns with  $1^{\circ}$ resolution in the co-latitude angle, $\theta$ (measured from the antenna boresight axis), and uniformity in the azimuth angle, $\phi$, at four different frequencies within the LCRT band.}
\label{fig:sfm_antenna_beam_3Dmaps}
\end{figure}

The modified antenna model is imported in the signal extraction pipeline by generating several HEALPix maps of the beam pattern projections at multiple frequencies in the LCRT band, which will be convolved with HEALPix foregorund sky maps at the same frequencies to form the simulated beam-weighted foregrounds in the corresponding training set. We accomplished this task by using the modules included in the Pre-EoR Signal Extraction Software (\verb|perses|) \cite{PERSES}, a python package designed to fit global 21-cm data sets. Four beam pattern HEALPix projections are shown in Figure \ref{fig:sfm_antenna_beam_2Dmaps} at $4.7$, $10$, $30$, and $47 MHz$. 3D maps of the beam patterns at the same frequencies are shown in Figure \ref{fig:sfm_antenna_beam_3Dmaps} 

\subsubsection{Beam-weighted Foreground Training Set generation}\label{subsec:sfm_foreg}
The beam-weighted foreground training set for the LCRT science forward model is created by convolving the antenna beam model described in the previous section with 100 different simulated foreground emissions as seen from the selected lunar crater's location. The training set is, therefore, made of $N_{fg} = 100$ curves aimed at encoding the uncertainties in the foreground physical modeling, and constituted by the concatenated spectra of the brightness temperatures measured by the instrument across the time bins. To generate the set we developed a procedure that extends the approach used in \cite{Ref:Tauscher2020III} to observation from the Moon, and whose main steps can be summarized as follows:

\begin{enumerate}
    \item simulation of foreground sky maps in the LCRT band from observed data. 
    \item Coordinates transformation from the Galactic Reference Frame (GRF) to the Moon Principal Axes (MPA) reference system, a lunar body-fixed rotating coordinate frame whose axes are defined by the principal axes of the Moon, where the $Z-$axis points at the north pole, and the $X-$axis is defined by the mean Earth's direction.
    \item Generation of effective power maps by smearing the sky maps as seen from the MPA across the time bins, as the Moon rotates around its axis during LCRT operations. 
    \item Transforming the smeared maps in the MPA frame to a lunar topocentric reference frame - dubbed \textit{LCRT frame} - with the origin at the LCRT location, the $Z$-axis pointing at the zenith, $Y$-axis pointing at the lunar north pole of the MPA, and the $X$-axis completing the orthogonal set.
    \item Convolution of the resulting smeared maps with the antenna beam pattern, and generation of the beam-weighted foreground time-binned spectra. 
\end{enumerate}

As mentioned at the begin of this chapter, in the low frequency ranges of our interest, the foreground emission is mainly constituted by the galactic synchrotron radiation , that can be modeled by the power law \cite{Ref:Condon2016}

\begin{equation}
T_{sky}(\nu, \theta, \phi) = T_{ref}(\theta, \phi) \left(\frac{\nu}{\nu_{ref}}\right)^{\beta(\theta, \phi, \nu)}
\label{eq:sfm_foreg_power_law}
\end{equation}
where $\beta $ is the spectral index, which can vary in space and frequency, $\nu_{ref}$ is a reference frequency, and $T_{ref}$ is a reference sky brightness temperature map as function of the galactic co-latitude, $\theta$, and longitude, $\phi$, at $\nu_{ref}$. We use the Haslam map at $408 \; MHz$ as reference, so that Equation \ref{eq:sfm_foreg_power_law} modifies as

\begin{equation}
T_{sky}(\nu, \theta, \phi) = T_{408 \, MHz}(\theta, \phi) \left(\frac{\nu}{408 \; MHz}\right)^{\beta(\theta, \phi, \nu)}
\label{eq:sfm_foreg_power_law_Haslam}
\end{equation}
The variation in the foreground training set is then seeded by generating a random spatial distribution of the spectral index $\beta$ in the Galactic Reference Frame, as proposed by \cite{Ref:Hibbard2020}. One of their approaches consists in modeling just the spatial variation of $\beta$ as an azimuthally-symmetric Gaussian function of $\theta$ centered at the galactic plane, given by

\begin{subequations}
\begin{equation}
\beta(\theta) = O + M \, exp \Biggl\{-\frac{(\theta - \pi/2)^2}{2\sigma^2}\Biggl\}
\label{eq:sfm_foreg_beta_model}  
\end{equation}
\begin{equation}
 O = \beta_{pole} \, , \; \; \;   
 M = |\beta_{plane} - \beta_{pole}|
\label{eq:sfm_foreg_beta_model_params}  
\end{equation}
\end{subequations}
where $\sigma$ is the scale of the Gaussian width and it is set to $5^{\circ}$, $O$ is the constant term of distribution, which is equal to the spectral index at the galactic pole, $\beta_{pole}$, and $M$ is the magnitude of variation term, which is given by the spectral index range $\beta_{pole} - \beta_{plane}$, with $\beta_{plane}$ being the spectral index at the galactic plane. By assuming mean values for $\beta_{pole}$ and $\beta_{plane}$ equal to $-2.5$ and $-2.1$, respectively, we can approximate $O$ as extracted from a normal distribution with mean, $\overline{O} = -2.5$, and standard deviation $\sigma_O = 0.07$, while $M$ is taken from a truncated normal distribution of mean, $\overline{M} = 0.4$, and standard deviation, $\sigma_M = 0.1$, with truncation at the minimum value $M_{min} = 0$. The distributions parameters are summarized in Table \ref{tab:sfm_fore_model_params_distr}. Once we get $N_{fg}$ extractions of $\beta$, we obtain $N_{fg}$ realizations of the model in Equation \ref{eq:sfm_foreg_power_law_Haslam}. If we assume to measure the sky brightness temperature in the range $[4, 47] \; MHz$ with a channel width of $1 \; MHz$, we have $n_{\nu} = 43$ available frequency channels. For each extracted value of $\beta$, i.e. each realization of the foreground emission, we generate HEALPix maps with in the GRF with $NSIDE=64$, and at $n_{\nu}$ different frequencies values, according to Equation  \ref{eq:sfm_foreg_power_law_Haslam}. 

\begin{table}[h!]
 \caption{Distribution parameters of the constant term, $O$, and the magnitude variation term, $M$, in the spectral index model defined in Equation \ref{eq:sfm_foreg_beta_model}}
\begin{center}
\begin{tabular}{ c c c l}
 \hline
 \hline
 Term & Mean & Standard & Distribution Type \\
 & & Deviation &\\ 
 \hline
 \hline\\
 $O$ & $-2.5$ & $0.07$ & Gaussian \\  
$M$ & $0.4$ & $0.1$ & Truncated Gaussian ($M_{min} = 0$)\\
 & & &\\  
\hline
\end{tabular}
\end{center}
\label{tab:sfm_fore_model_params_distr}
\end{table}

\begin{figure}[h!]
\centering
\begin{subfigure}[t]{0.3\textwidth}
   \caption{2005 July 01 - 00:00:00 UTC}
   \includegraphics[width=\textwidth]{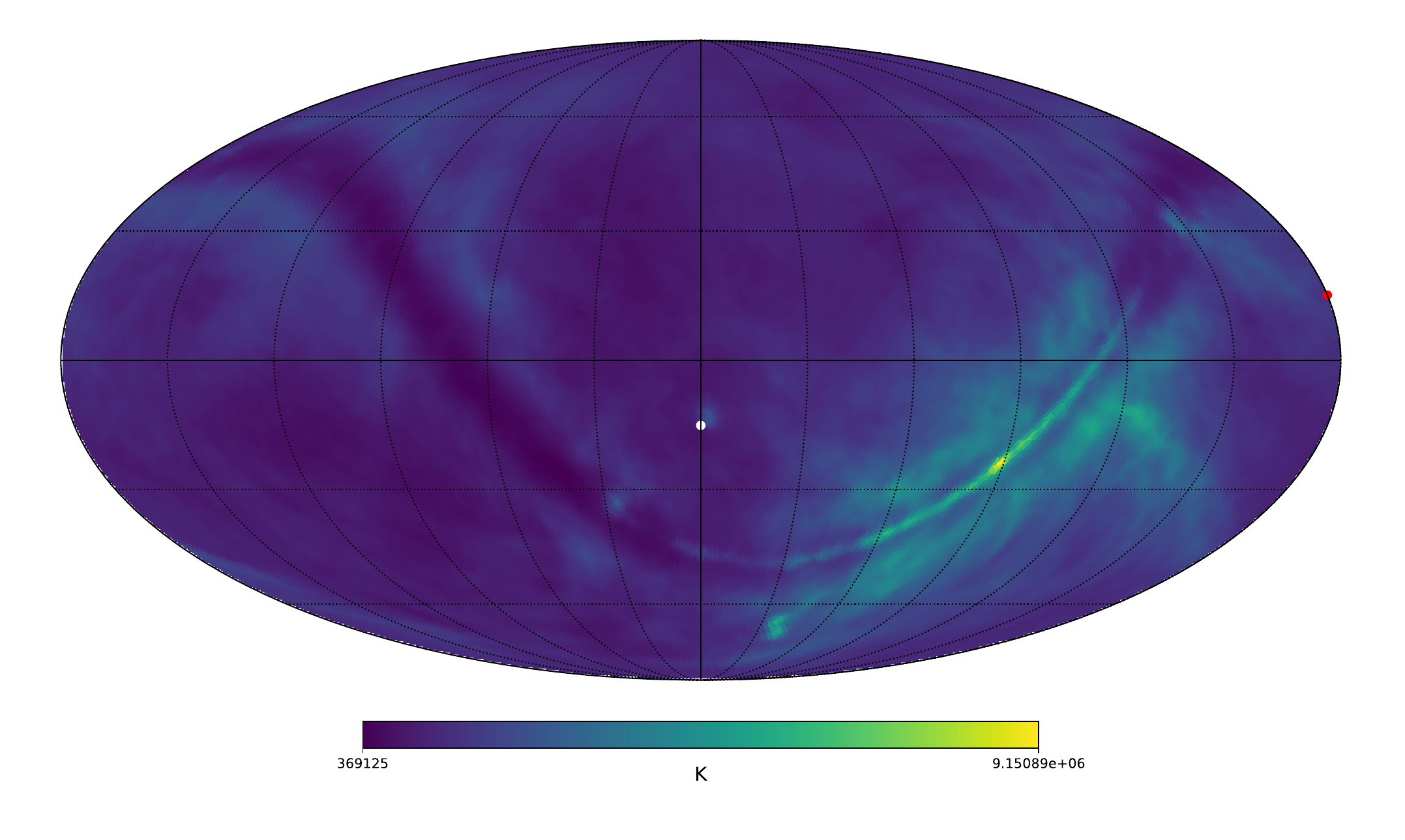}
   \label{subfig:sfm_map_LCRTRF_tb1} 
\end{subfigure}
\quad
\begin{subfigure}[t]{0.3\textwidth}
   \caption{2005 July 02 - 03:19:18 UTC}
   \includegraphics[width=\textwidth]{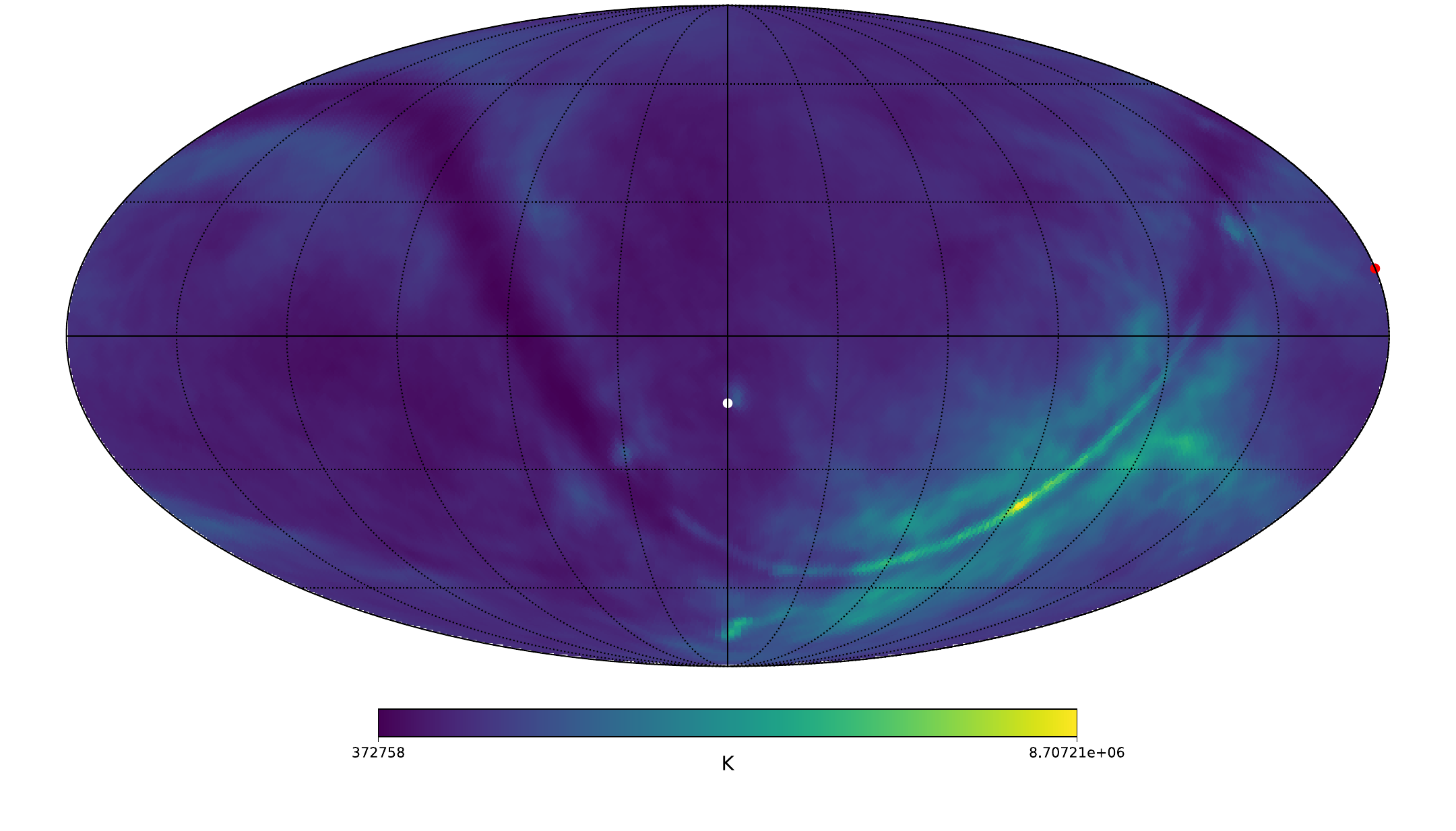}
   \label{subfig:sfm_map_LCRTRF_tb2} 
\end{subfigure}
\quad
\begin{subfigure}[t]{0.3\textwidth}
   \caption{2005 July 03 - 06:38:36 UTC}
   \includegraphics[width=\textwidth]{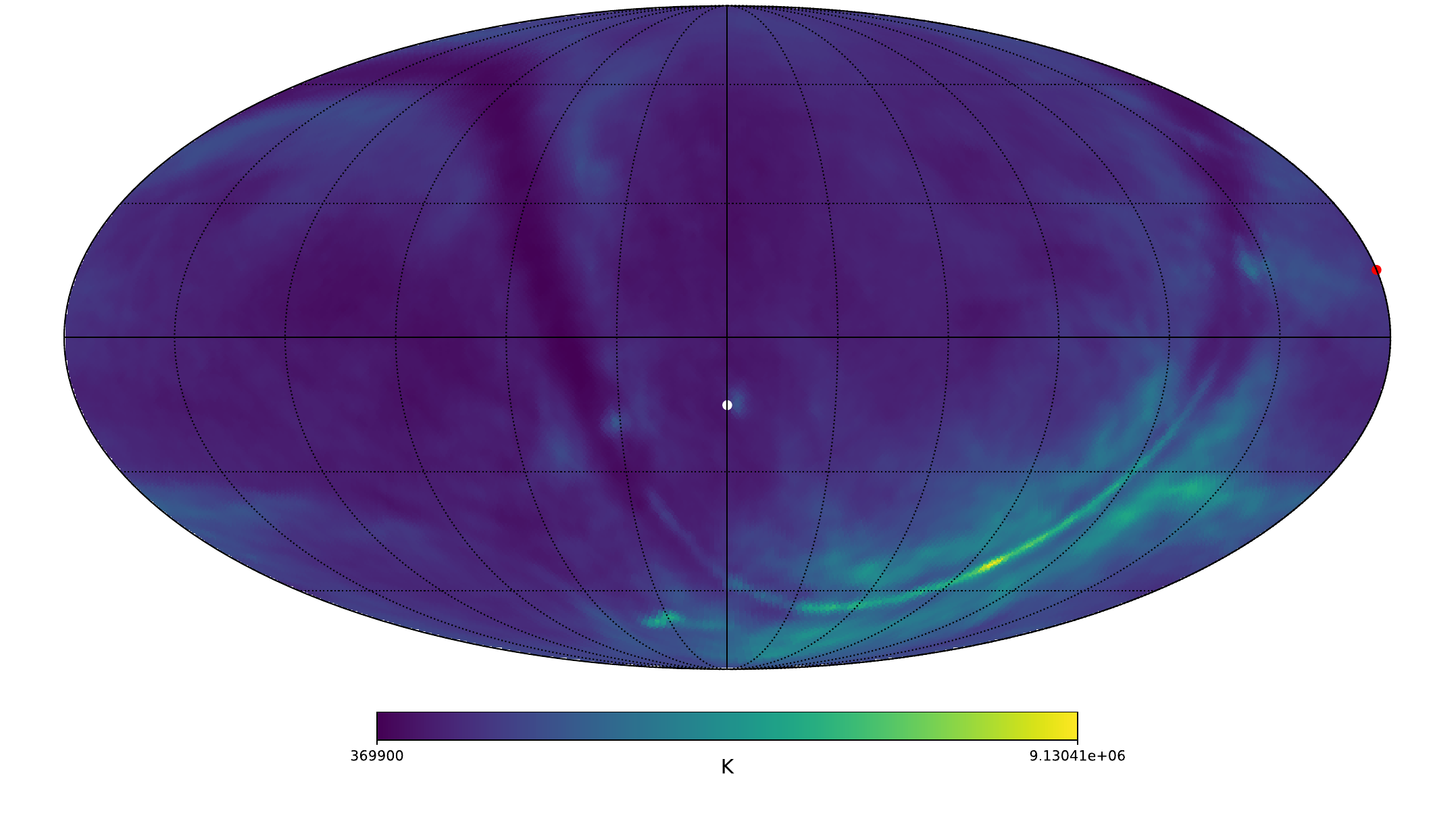}
   \label{subfig:sfm_map_LCRTRF_tb3} 
\end{subfigure}
\quad
\begin{subfigure}[t]{0.3\textwidth}
   \caption{$1^{st}$ bin from July 01 00:00:00 to July 02 06:38:36 UTC}
   \includegraphics[width=\textwidth]{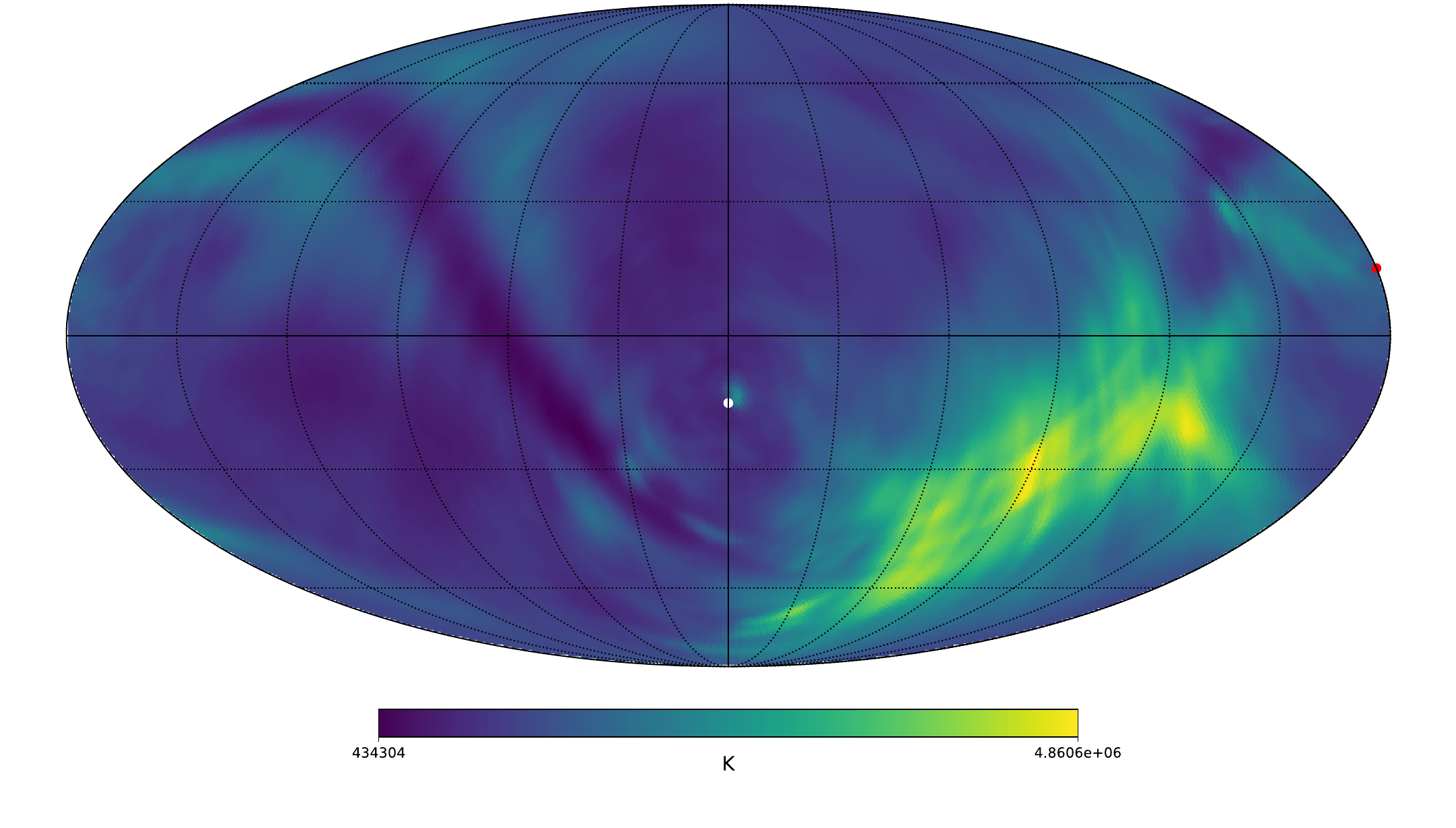}
   \label{subfig:sfm_map_smeared_LCRTRF_tb1} 
\end{subfigure} 
\quad
\begin{subfigure}[t]{0.3\textwidth}
   \caption{$2^{nd}$ bin from July 02 06:38:36 to July 03 - 06:38:36 UTC}
   \includegraphics[width=\textwidth]{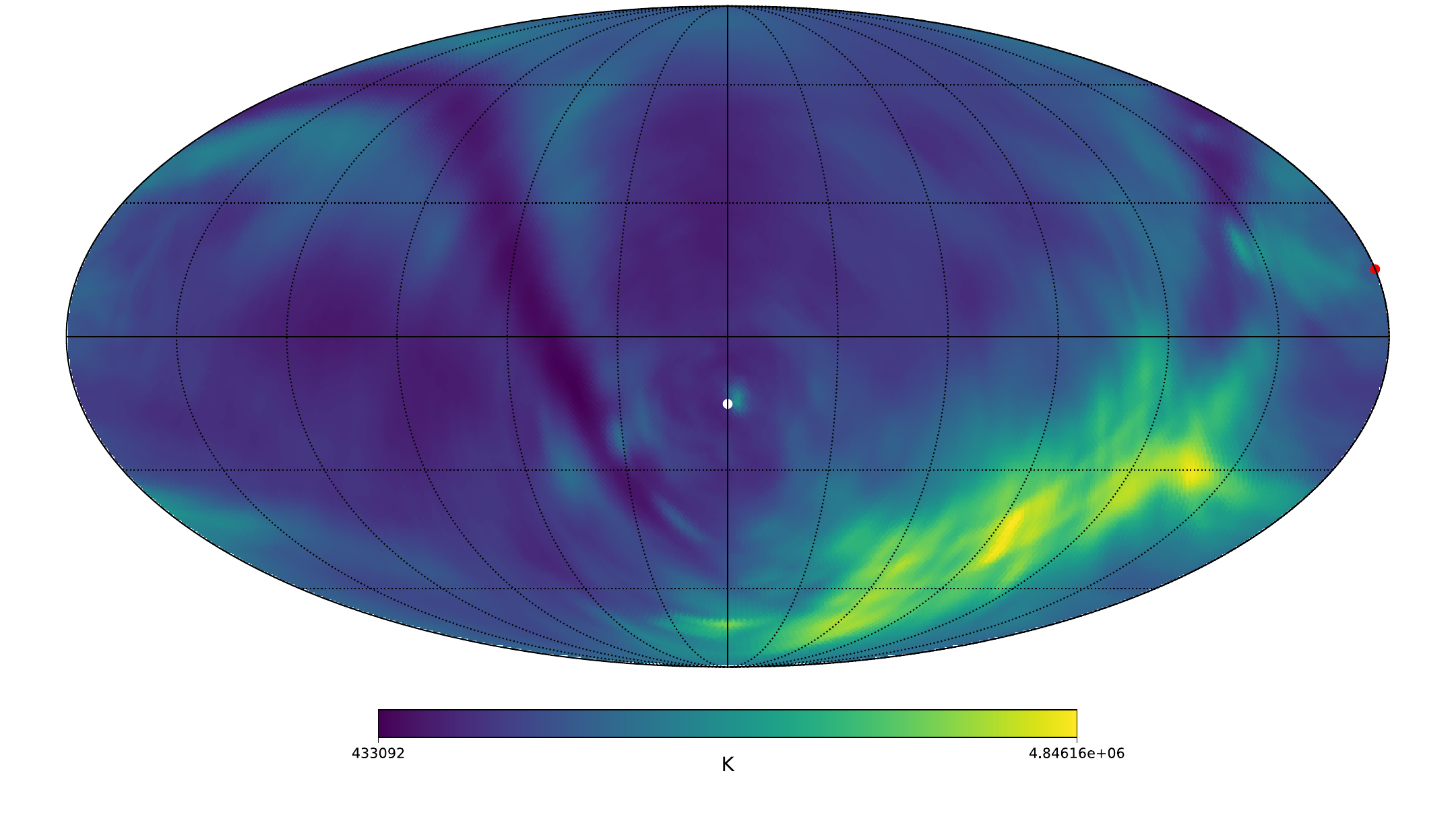}
   \label{subfig:sfm_map_smeared_LCRTRF_tb2} 
\end{subfigure}
\caption{Haslam sky maps scaled to $\nu = 5 MHz$ with a spectral index, $\beta = -2.5$, shown with the zenith from the LCRT location on the Moon $( 170.05^{\circ} \, E, \; 14.94^{\circ}\, N)$ as the uppermost point. The top panels show the cases at three different UTC times corresponding to the edges of two consecutive time bins, in a lunar night covered by a total of $n_b = 12$ bins. The lower panels show the smeared versions of the maps in the respective time bin intervals. In all the panels, the North and South Lunar poles are marked with a red and white dots, respectively. A HEALPix pixelisation with $NSIDE=64$ is used.}
\label{fig:sfm_maps_LCRTRF}
\end{figure}

\begin{figure}[h!]
\centering
\begin{subfigure}[t]{0.3\textwidth}
   \caption{Bin 1 starting on 2005 July 01 00:00:00 - $n_b = 12$}
   \includegraphics[width=\textwidth]{images/ScienceForwardModel/LCRTRF_map_smeared_12nbins_tb1_2005JUL01_000000_5MHz_cropped.pdf}
   \label{subfig:sfm_map_smeared1_LCRTRF_12bins} 
\end{subfigure}
\begin{subfigure}[t]{0.3\textwidth}
   \caption{Bin 4 starting on 2005 July 04 09:57:54 - $n_b = 12$}
   \includegraphics[width=\textwidth]{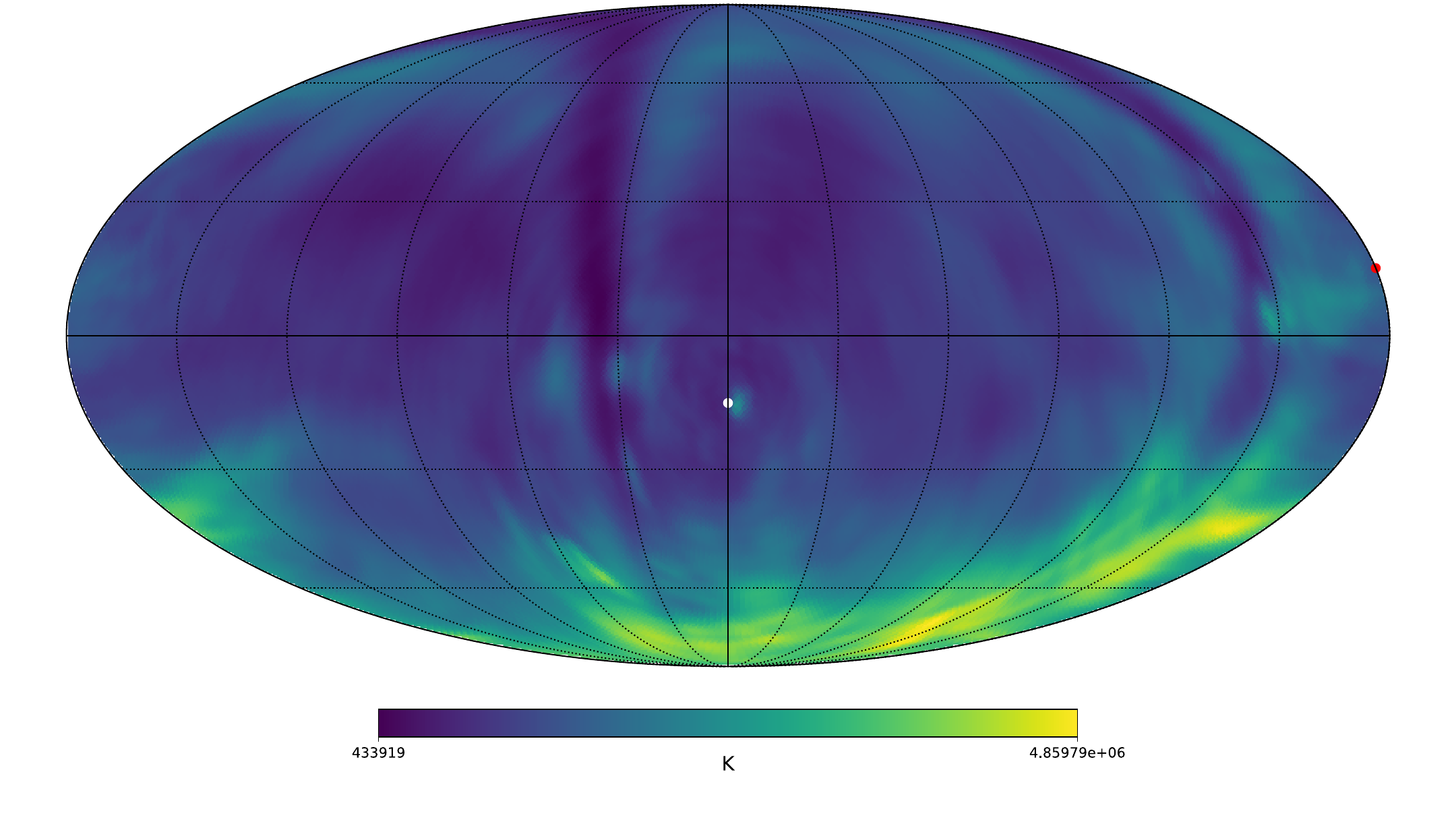}
   \label{subfig:sfm_map_smeared2_LCRTRF_12bins} 
\end{subfigure}
\begin{subfigure}[t]{0.3\textwidth}
   \caption{Bin 7 starting on 2005 July 07 19:55:48 - $n_b = 12$}
   \includegraphics[width=\textwidth]{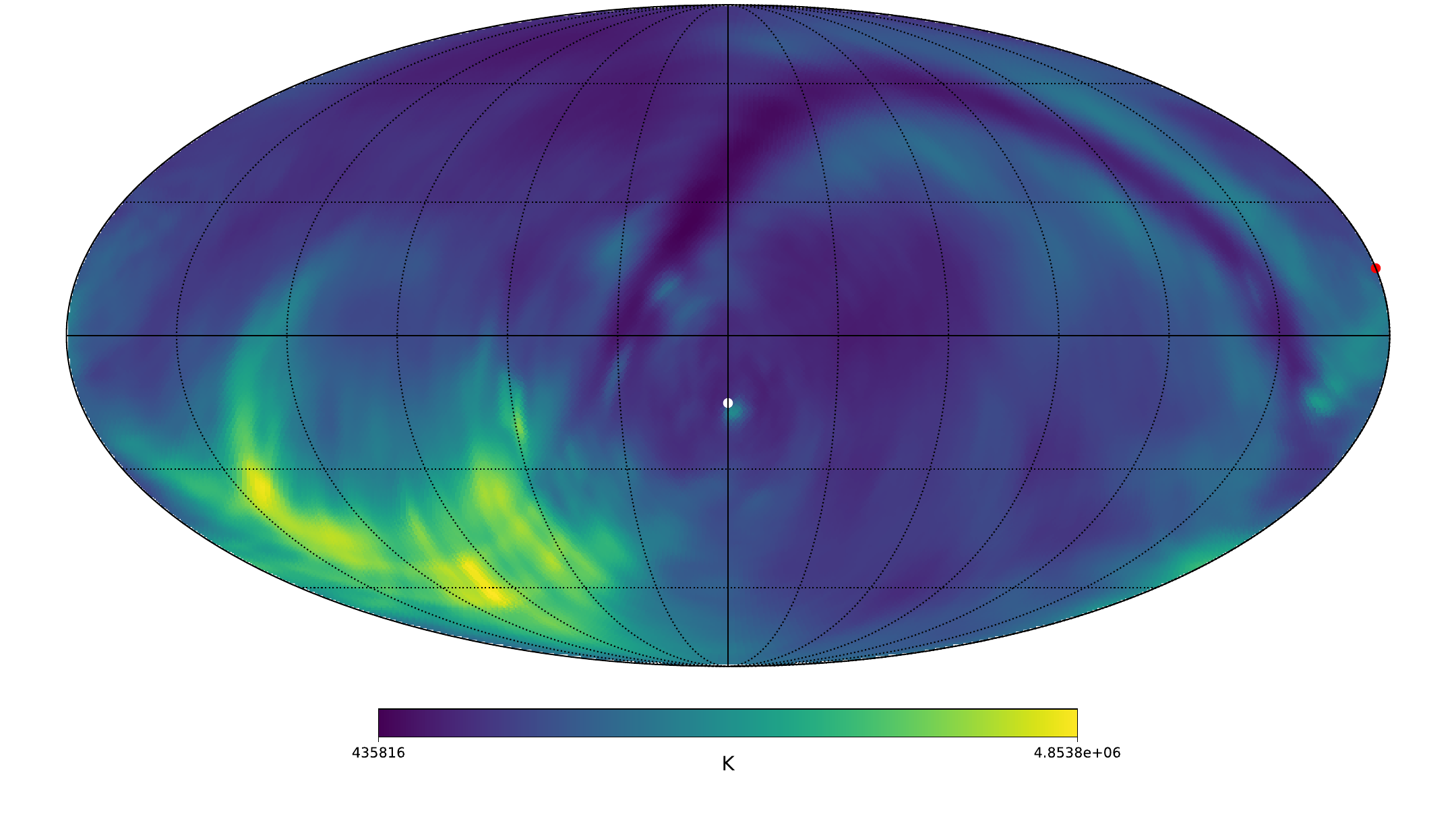}
   \label{subfig:sfm_map_smeared3_LCRTRF_12bins} 
\end{subfigure}
\begin{subfigure}[t]{0.3\textwidth}
   \caption{Bin 1 starting on 2005 July 01 00:00:00 - $n_b = 36$}
   \includegraphics[width=\textwidth]{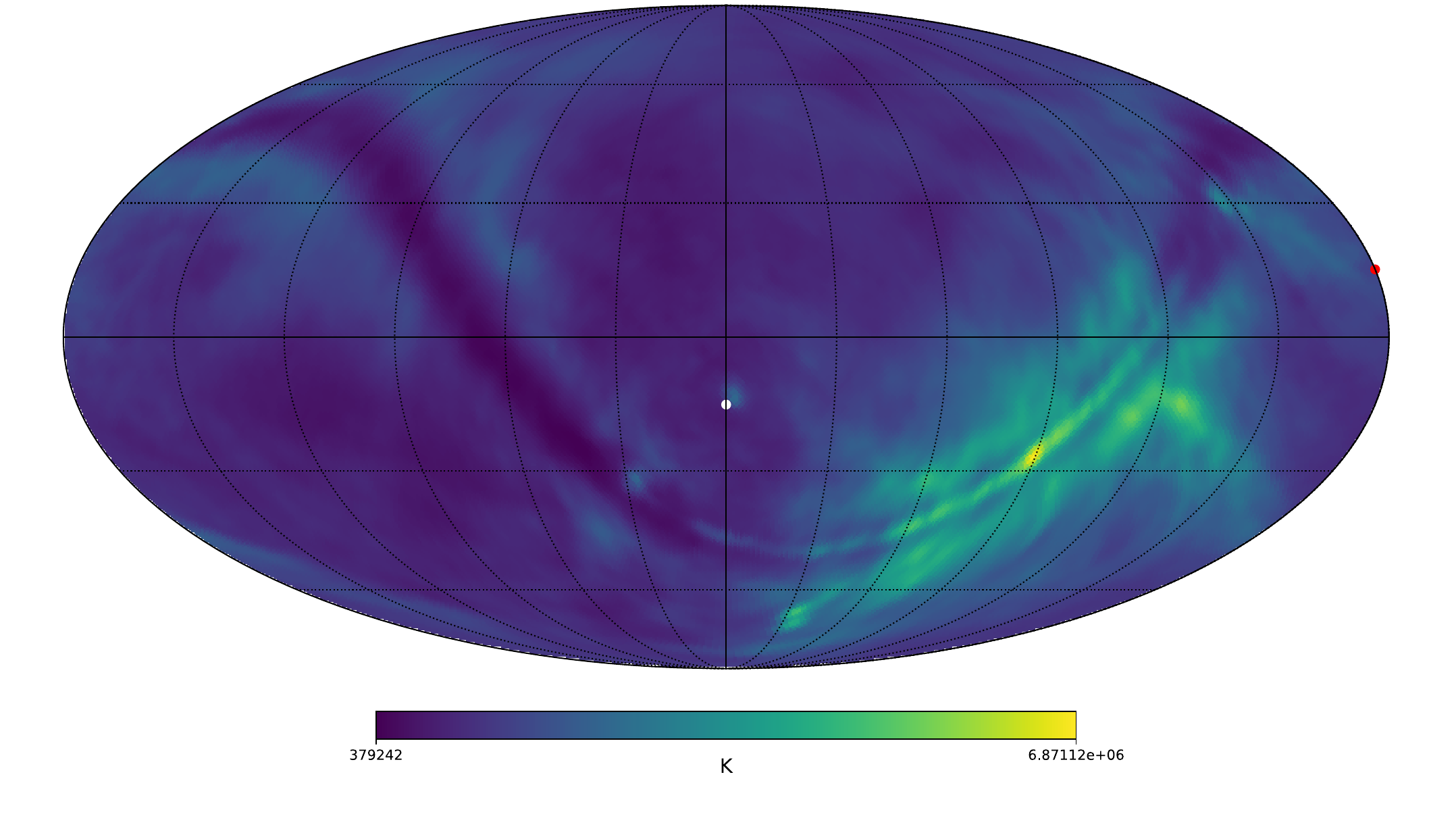}
   \label{subfig:sfm_map_smeared1_LCRTRF_36bins} 
\end{subfigure}
\begin{subfigure}[t]{0.3\textwidth}
   \caption{Bin 10 starting on 2005 July 04 09:57:54 - $n_b = 36$}
   \includegraphics[width=\textwidth]{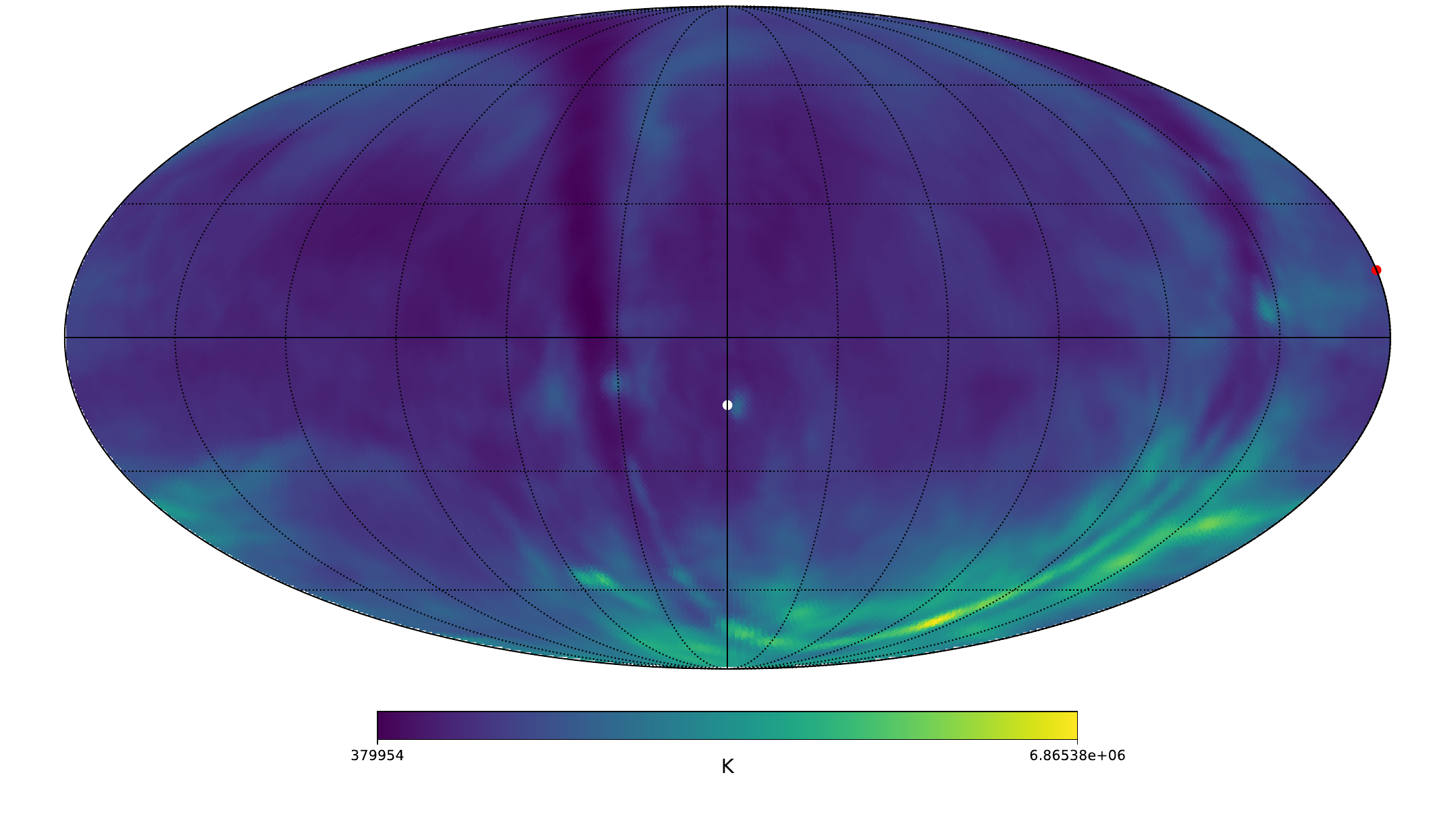}
   \label{subfig:sfm_map_smeared2_LCRTRF_36bins} 
\end{subfigure}
\begin{subfigure}[t]{0.3\textwidth}
   \caption{Bin 19 starting on 2005 July 07 19:55:48 - $n_b = 36$}
   \includegraphics[width=\textwidth]{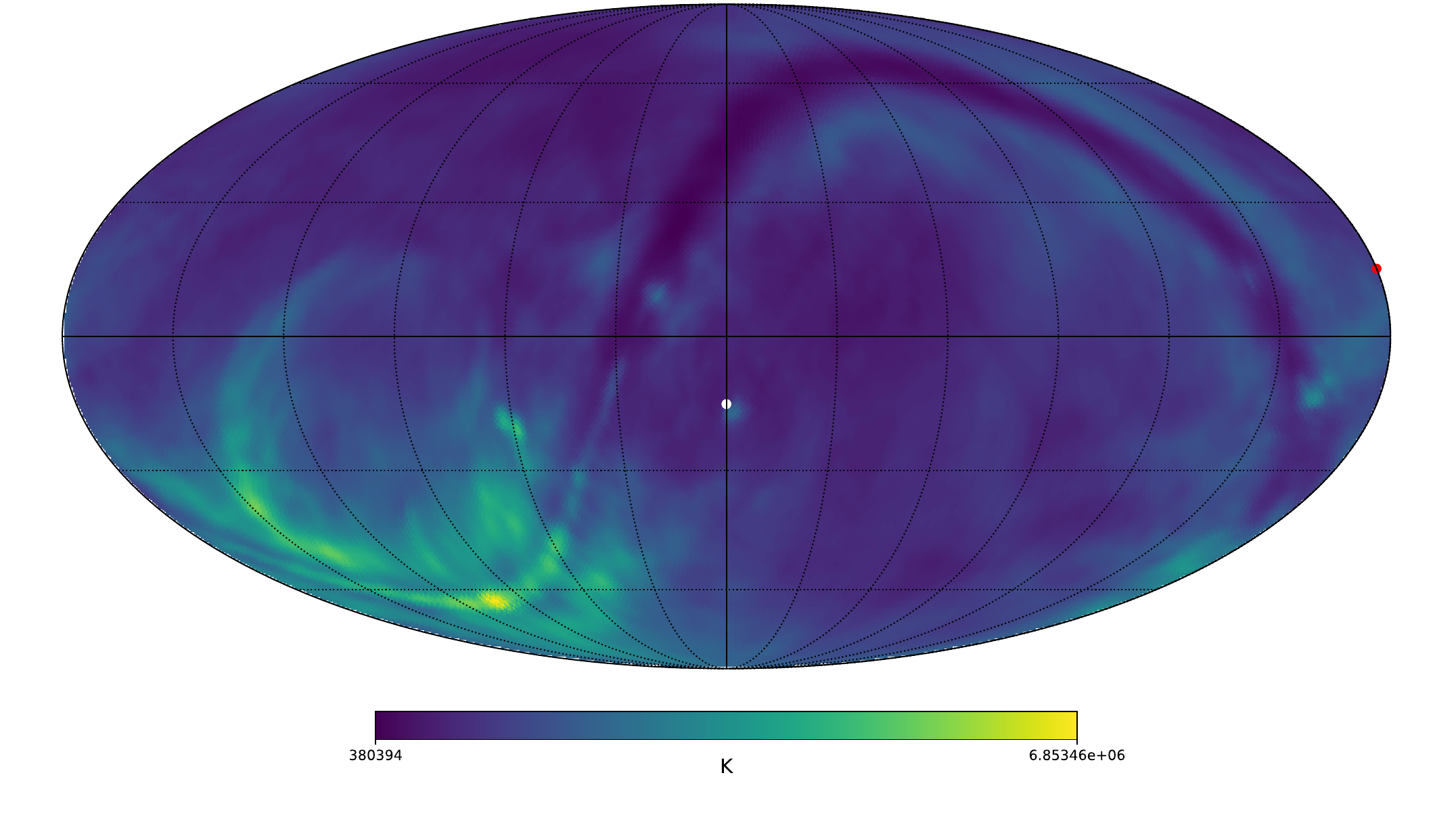}
   \label{subfig:sfm_map_smeared3_LCRTRF_36bins} 
\end{subfigure}
\caption{Haslam sky maps scaled to $\nu = 5 MHz$ with a spectral index, $\beta = -2.5$, shown with the zenith from the LCRT location on the Moon $( 170.05^{\circ} \, E, \; 14.94^{\circ}\, N)$ as the uppermost point, and smeared in there different time non-consecutive bin intervals, starting at three fixed UTC times. The top panels show the cases with a total of $n_b = 12$ bins, per lunar night. The lower panels show the cases with $n_b = 36$. In all the panels, the North and South Lunar poles are marked with a red and white dots, respectively. A HEALPix pixelisation with $NSIDE=64$ is used.}
\label{fig:sfm_maps_LCRTRF_smeared}
\end{figure}

The next step consists in applying a coordinate transformation to these maps, from the GRF to the MPA reference frame, and smear them through the time bins within an observation window of one lunar night. To address this step, we modified the \verb|Driftscan|, \verb|DriftscanSetCreator|, and \verb|UniformDriftscanSetCreator| classes of the \verb|perses| software, simulating the drift-scan measurements, by incorporating the \verb|SPICE Toolkit|, the information system developed by the Navigation and Ancillary Information Facility of the Jet Propulsion Laboratory to provide access planetary and spacecraft ephemerides and ancillary engineering information \cite{Ref:Acton1996, Ref:Acton2017}. With this add-on, the drift-scan strategy can benefit from accurate information on the LCRT site motion in the GRF at any epoch in a realistic mission operation scenario. The implementation in \verb|perses| has been realized through the \verb|SpiceyPy| Python wrapper \cite{Ref:Annex2020}. After setting the start date of the LCRT mission, we divide the 1st lunar night in $n_b$ evenly spaced time bins. Although the nominal mission duration is 1 year, we focus our analysis on just one lunar night, and make the reasonable $1^{st}$-order assumption that the observed sky - and its effect on the signal extraction performance - will be similar during the following nights. For each time bin interval $\Delta t_b$, we can define an initial time, $t_A$, and a final one, $t_B$, at which we can compute the Moon ephemerides with the \verb|SPICE Toolkit|. These info are used to rotate the sky maps available at $n_{\nu}$ frequency channels from the GRF to the MPA reference frame, at $t_A$ and $t_B$. Then, the sky maps as observed from the MPA frame are smeared through the interval $\Delta t_b$, as the Moon rotates around its rotation axis from $t_A$ to $t_B$. Similarly to as anticipated in Equation \ref{eq:sfm_T_eff_bin}, the smearing process is theoretically performed with the following time:
\begin{equation}
T_{eff}^i(\theta, \phi, \nu_j, t_A \rightarrow t_B) = \frac{1}{t_B - t_A} \int_{t_A}^{t_B} T^i(\theta, \phi, \nu_j, t) dt  
\label{eq:sfm_T_smeared_bin}
\end{equation}
where $\nu_j$ belongs to the frequency channels set $\{\nu_j \, | \, j \in 1, \, 2, \, ..., \, n_\nu\}$, and $T^i$ is a particular realization of the foreground model in Equation \ref{eq:sfm_foreg_power_law_Haslam} belonging to the set $\{T^i(\theta, \phi, \nu_j, t) \, | \,i \in 1, \, 2, \, ..., \, N_{fg}\ , j \in 1, \, 2, \, ..., \, n_\nu\}$ . In practice, the interval $\Delta t_b$ is split in further $n+1$ time snapshots, so that we can compute the smeared maps as the finite Riemann integral
\begin{equation}
T_{eff}^i(\theta, \phi, \nu_j, t_A \rightarrow t_B) = \frac{1}{n +1 } \sum_{k=0}^{n} T^i(\theta, \phi, \nu_j, t_k)  
\label{eq:sfm_T_smeared_bin_Riemann}
\end{equation}
where $t_k = t_A + \frac{k}{n}(t_B - t_A)$. 
The smeared maps are finally rotated from the MPA to the LCRT reference frame, so that they appear as observed from the the radio telescope.
The entire process is repeated for all the bins, so that we get a total of $n_b$ smeared maps in the MPA frame, in a given frequency, $\nu_j$, and for a given realization, $\beta_i$ of the spectral index. Figure \ref{fig:sfm_maps_LCRTRF} allows to visualize the smearing process inside two consecutive time bins, whose edges correspond to three UTC times, when $n_b = 12$ is chosen. Figure \ref{fig:sfm_maps_LCRTRF_smeared} compares a sequence of smeared maps in three different time bins, but starting at the same UTC times, for $n_b = 12$  and $n_b =36$. We can clearly see that by increasing the number of bins, we gain more information on the spatial structure of the foreground, thus reducing the possible overlaps between the signal and foreground eigenbases. However, the available observation time per bin decreases, resulting in a less integration time for measurement noise mitigation (see Section \ref{subsec:sfm_input}).

The final step in the signal training set generation consists in convolving the smeared maps of the types shown in Figure \ref{fig:sfm_maps_LCRTRF_smeared} with the LCRT antenna beam patterns as shown in Figure \ref{fig:sfm_antenna_beam_2Dmaps}, at each time bin interval $\Delta t_b$, so that the $i-th$ realization of the beam-weighted foreground brightness temperature spectrum $\mathbf{T}^i$ is given by:  

\begin{equation}
\mathbf{T}^i(\nu, \Delta t_b) = \frac{\int_{4\pi} \mathbf{T}_{eff}^i(\theta, \phi, \nu, \Delta t_b) \, \mathbf{B}(\theta, \phi, \nu) d\Omega }{\int_{4\pi} \mathbf{B}(\theta, \phi, \nu) d\Omega } 
\label{eq:sfm_T_beam_weighted_spectrum}
\end{equation}

where $\mathbf{B}$ is the antenna gain. Figure \ref{fig:sfm_antenna_gain_patterns} shows the beam-weighted foreground training set in the first time bin.

\begin{figure}[h!]
\centering
\includegraphics[width=0.7\linewidth]{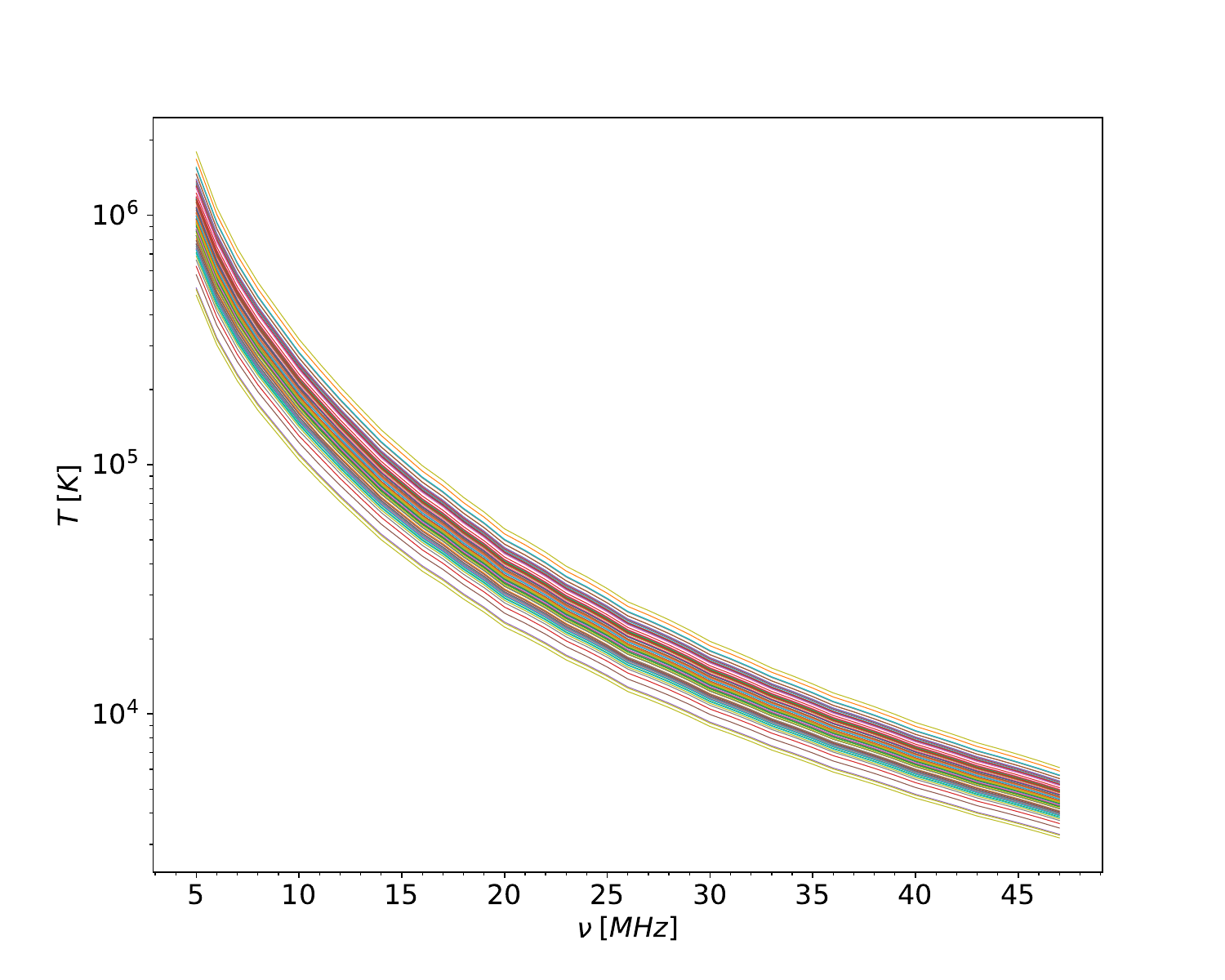}
\caption{Beam-weighted foreground training set in the first time bin.}
\label{fig:sfm_foreg_set}
\end{figure}

\subsubsection{Dark Ages Signal Training Set generation}\label{subsec:sfm_signal}
\begin{figure}[h!]
\centering
\includegraphics[width=0.5\textwidth]{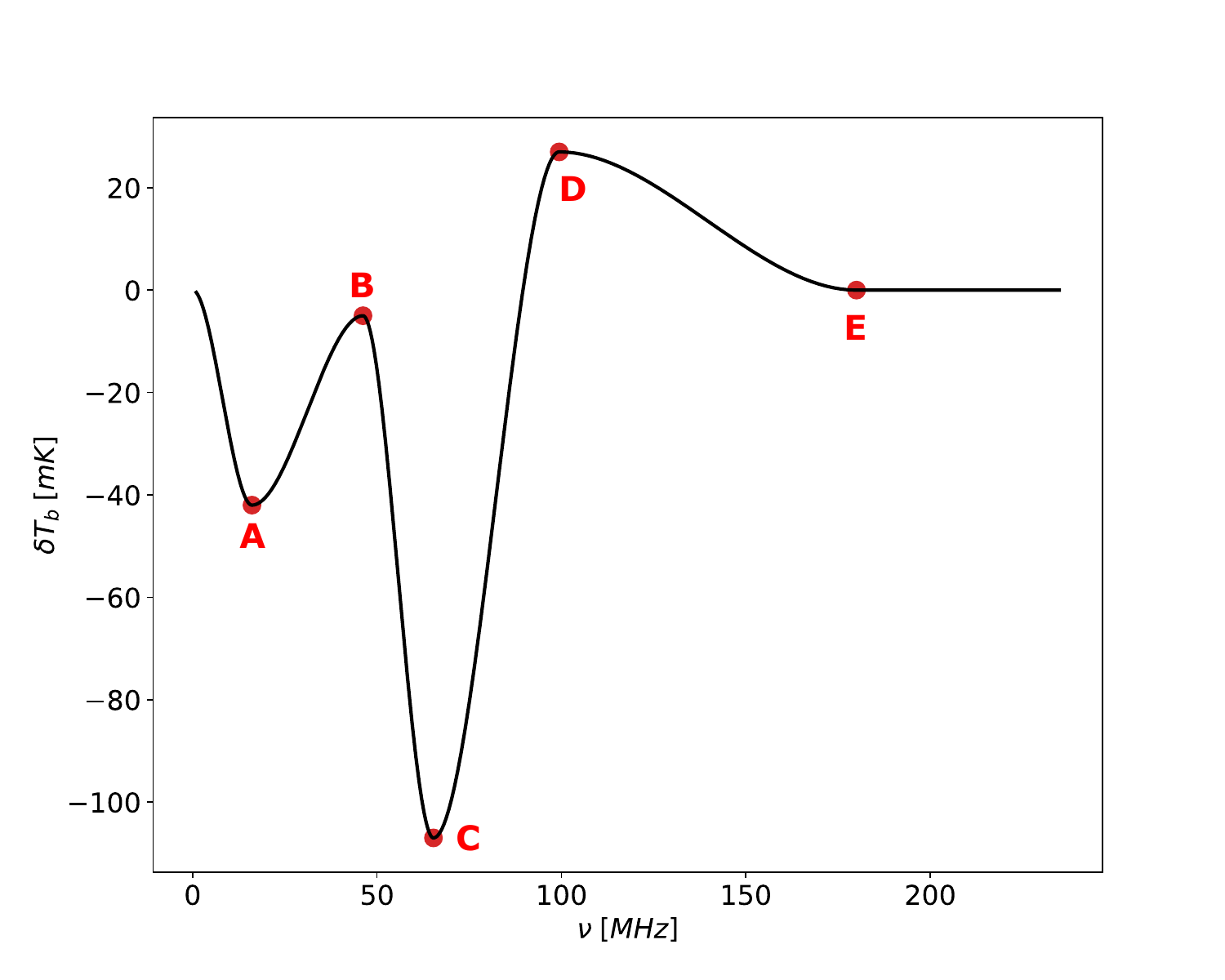}
\caption{Turning point model of the 21-cm global signal spectrum as predicted by the $\Lambda CDM$ cosmological model, with the standard set of values $\Omega_m = 0.3$, $\Omega_{\Lambda} = 0.7$, $\Omega_{b} = 0.046$, $H = 100 h \, km \, s^{-1} \, Mpc^{-1}$ (with $h=0.7$), $n_s=0.95$, and $\sigma_8 = 0.8$ \cite{Ref:Pritchard2010, Ref:Komatsu2009}. The model free parameters are reported in Table \ref{tab:sfm_turning_points_params}. }
\label{fig:sfm_turning_point_model}
\end{figure}

To generate the training set we model the global 21-cm signal in terms of extrema in its spectral shape, known as turning points \cite{Ref:Pritchard2010}. These are observable physical features marking the milestones of the evolution of the IGM across its cosmic history, which we briefly report here. The signal that we aim at measuring is the contrast between the highly redshifted 21-cm signal from neutral hydrogen clouds and the Cosmic Microwave Background (CMB) \cite{Ref:Furlanetto06}, and it is given by the differential brightness temperature

\begin{equation}
\delta T_b(\nu) = \frac{T_S - T_{CMB}(z)}{1+z} (1-e^{-\tau_{\nu_0}})  \; 
\label{eq:sfm_21cm_T_diff}
\end{equation}
where $T_S$ is the 21-cm spin temperature, which quantifies the relative densities of hydrogen atoms in the \textit{excited} and \textit{ground} hyperfine levels, and thus can be associated to the brightness temperature of the 21-emission from the cloud. $T_{CMB}$ is the brightness temperature of the CMB, $z$ is the cosmological redshift, and $\tau_{\nu_0}$ is the optical depth of the hydrogen cloud. If $T_S > T_{CMB}$ the signal appear in emission, if $T_S > T_{CMB}$ it is in absorption, while it is not visible if $T_S = T_{CMB}$. After recombination, the Compton scattering between the CMB and the residual electron dominates so that 21-cm spin temperature, the brightness temperature of the CMB and the kinetic temperature of the IGM, $T_K$, are all coupled, so that that $T_S \rightarrow T_K \simeq T_{CMB} \propto z +1$ resulting in an invisible signal. Around $z \sim 150$, the efficiency of of Compton scattering decreases with cosmic time and the IGM thermally decouples from CMB and expands adiabatically with $T_K \propto (z+1)^2$. At these redshifts, the gas is still so hot that the collision between the hydrogen couples the 21-cm spin temperature with the gas on so that $T_S \rightarrow T_K < T_{CMB}$: the signal is in absorption. As the density of the IGM decreases due to its expansion, the collision coupling becomes less effective and the 21-cm spin temperature is driven again towards the CMB, until $T_S$ and $T_{CMB}$ are totally coupled and the signal becomes invisible again. This process leads to the characteristic Dark Ages through, whose minimum point constitutes the turning point, $A$. During the Cosmic Dawn ages, the Ly$\alpha$ photons emitted by the first galaxies let the Wouthusyen-Field effect to couple the spin temperature with the gas temperature, that is lower than $T_{CMB}$ and still decreasing with redshift at a higher rate than the CMB. Therefore, the 21cm signal is in absorption and this transition from the Dark Ages to the Ly$\alpha$ pumping regime is marked by the turning point $B$.
 At a certain $z$, an absorption minimum is reached - turning point $C$ - due to the X-rays from galaxies and quasars heating the IGM. This process causes an increasing in $T_K$, forming the characteristic Cosmic Dawn through in the signal spectra shape, until it overcomes the CMB temperature, while the 21-cm spin temperature is still coupled with the gas, so that $T_S \sim T_K > T_{CMB}$: the 21cm signal is in emission. An emission maximum - turning point $D$ - is then reached due to the begin of the reionization epoch, where the fraction of neutral hydrogen starts to decrease, leading to a lower signal intensity, until it completely vanishes when reionization ends, providing a fifth turning point $E$. The differential brightness temperature goes to zero for $z \rightarrow 0$ and $z \rightarrow \infty$. 
The signal model is parametrized with the frequencies and brightness temperatures at the turning points, except for $E$, whose temperature is fixed to 0, for a total of 9 free parameters. Then, the signal is modeled with a cubic spline between the turning points with the derivative set to be zero at them, and 2 spline knots symmetrically placed around each point frequency with $\pm 10 \, kHz$ offsets and with same temperatures. Figure \ref{fig:sfm_turning_point_model} shows the turning point model of the 21-cm differential brightness temperature spectrum and whose parameters are shown in Table \ref{tab:sfm_turning_points_params} as predicted by the $\Lambda CDM$ cosmological model, with the standard set of values 
$\Omega_m = 0.3$, $\Omega_{\Lambda} = 0.7$, $\Omega_{b} = 0.046$, $H = 100 h \, km \, s^{-1} \, Mpc^{-1}$ (with $h=0.7$), $n_s=0.95$, and $\sigma_8 = 0.8$, consistent with the measurements in case \cite{Ref:Komatsu2009}.

\begin{figure}[h!]
\centering
\begin{subfigure}[t]{0.49\textwidth}
   \caption{Cosmic history}
   \includegraphics[width=\textwidth]{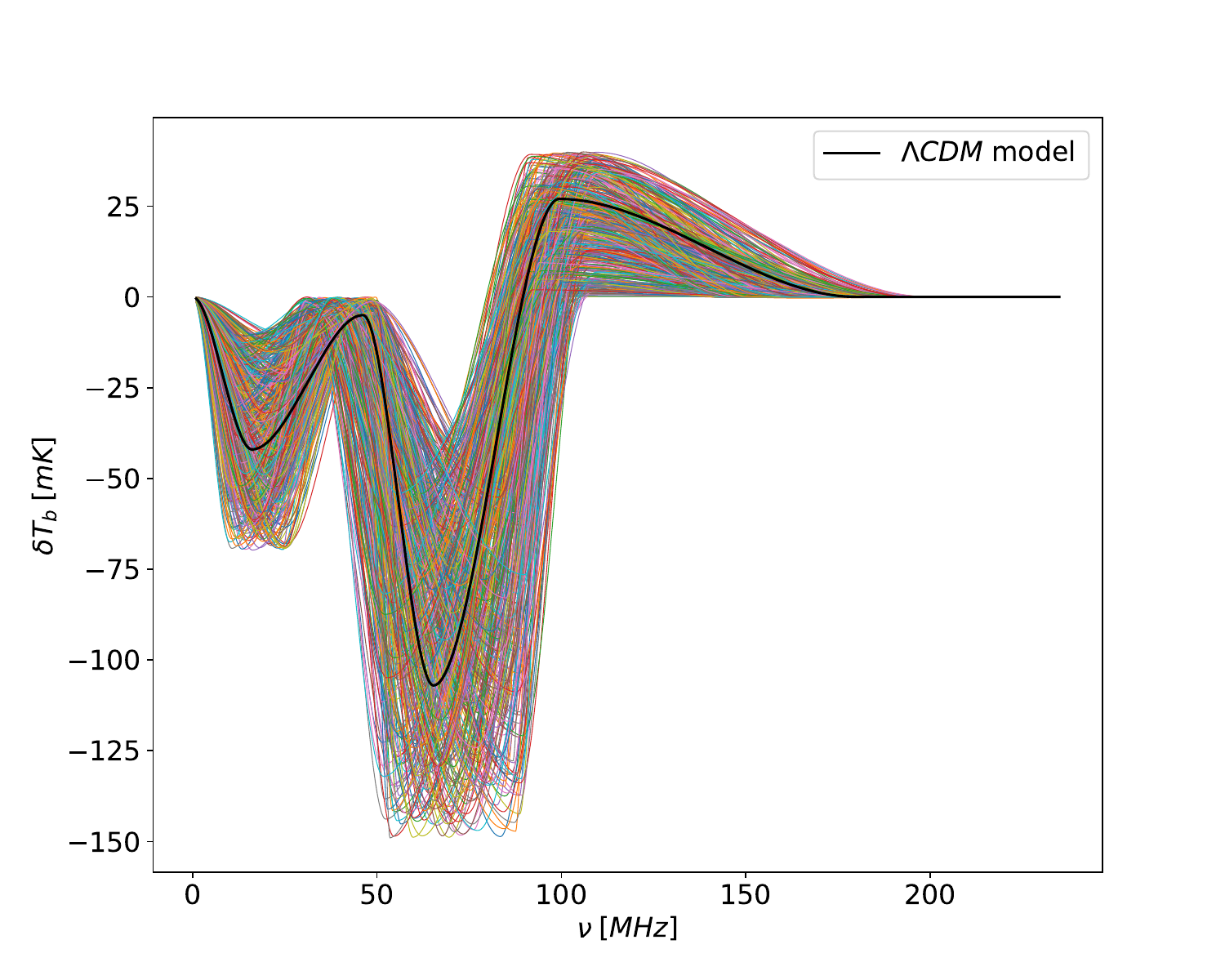}
   \label{subfig:sfm_signal_set} 
\end{subfigure}
\begin{subfigure}[t]{0.49\textwidth}
   \caption{Dark Ages (LCRT band)}
   \includegraphics[width=\textwidth]{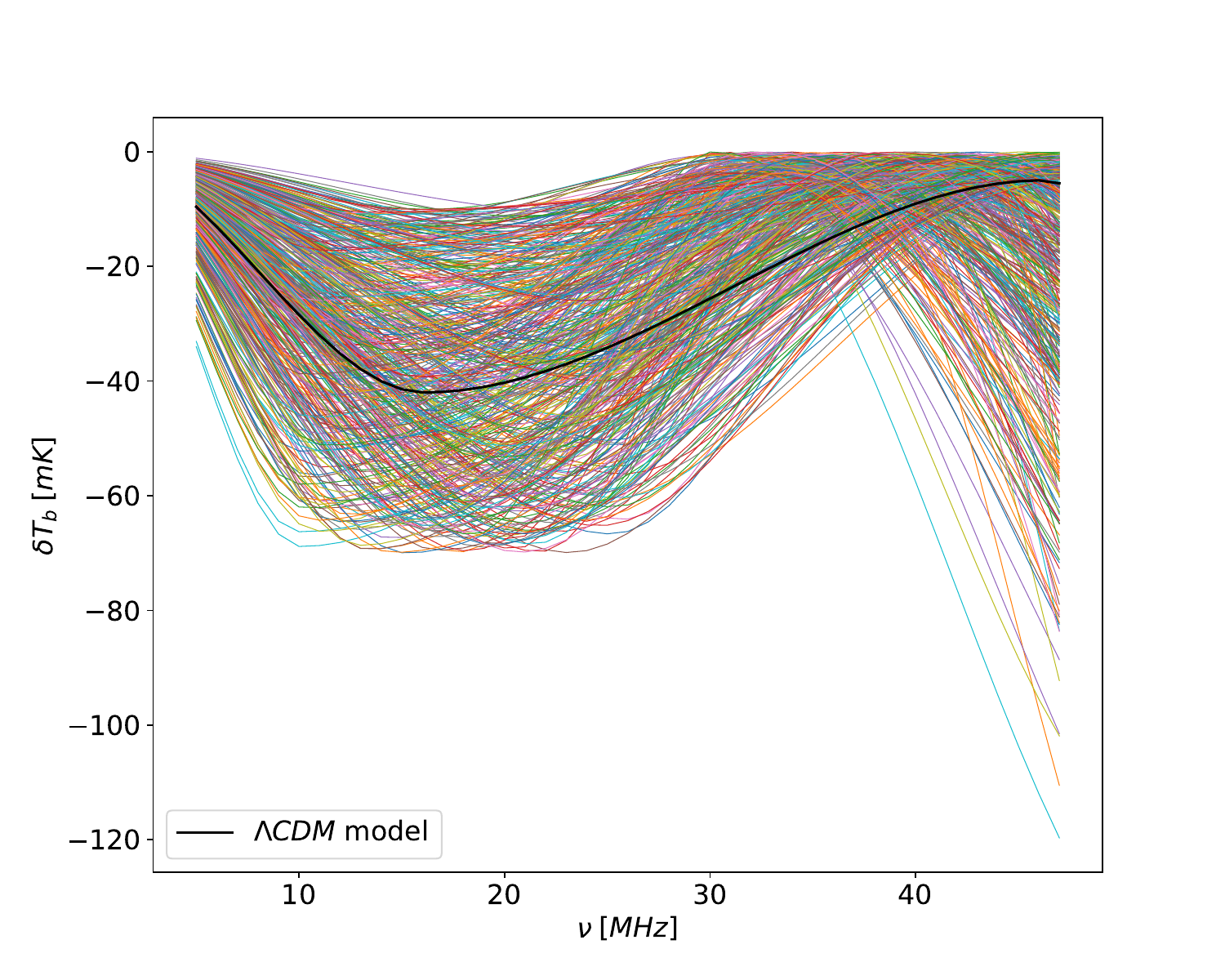}
   \label{subfig:sfm_signal_set_LCRT} 
\end{subfigure}
\caption{Dark Ages signal training set generated by seeding the turning point model free parameters with the distributions reported in Table \ref{tab:sfm_turning_points_params}. The left panel shows the signal through the entire cosmic history; the right one focuses on the Dark Ages.}
\label{fig:sfm_signal_training_set}
\end{figure}

As proposed also in \cite{Ref:Rapetti2020_21cm}, the signal training used in the LCRT pipeline is seeded with uniform distributions of the free parameters underlying the signal turning point model described above. Differently from \cite{Ref:Rapetti2020_21cm} where exotic physics scenarios are captured based on the EDGES experiment observation, we built the training set around the 21-cm signal as predict by the standard cosmology (Figure \ref{fig:sfm_signal_training_set}). It consists of $10^6$ curves whose parameter distributions are shown in Table \ref{tab:sfm_turning_points_params}. 

\begin{table}[h!]
\caption{Turning point signal model parameters for the $\Lambda CDM$ cosmological model and the training set distributions.}
\begin{center}
\begin{tabular}{ c c c c c}
\\
 \hline
 \hline
 Parameter & Unit & $\Lambda CDM$ & Training Set Distribution\\
 \hline
 \hline\\
 $\nu_A$ & $ MHz $ & $16.1$ & Unif(10, 26) \\  
 $T_A$ & $ mK $ & $-42$ & Unif(-70, -10) \\
 $\nu_B$ & $ MHz $ & $46.2$ & Unif(30, 50) \\  
 $T_B$ & $ mK $ & $-5$ & Unif(-5, 0) \\
$\nu_C$ & $ MHz $ & $65.3$ & Unif(51, 90) \\  
 $T_C$ & $ mK $ & $-107$ & Unif(-150, -50) \\
 $\nu_D$ & $ MHz $ & $99.4$ & Unif(91, 110) \\  
 $T_D$ & $ mK $ & $-37$ & Unif(0, 40) \\
 $\nu_E$ & $ MHz $ & $180$ & Unif(141, 200) \\ 
 & & &\\  
\hline
\end{tabular}
\end{center}
\label{tab:sfm_turning_points_params}
\end{table}

\subsubsection{Input data set generation}\label{subsec:sfm_input}
\begin{figure}[h!]
\centering
\begin{subfigure}[t]{0.5\textwidth}
   \caption{$Method \; A$}
   \includegraphics[width=\textwidth]{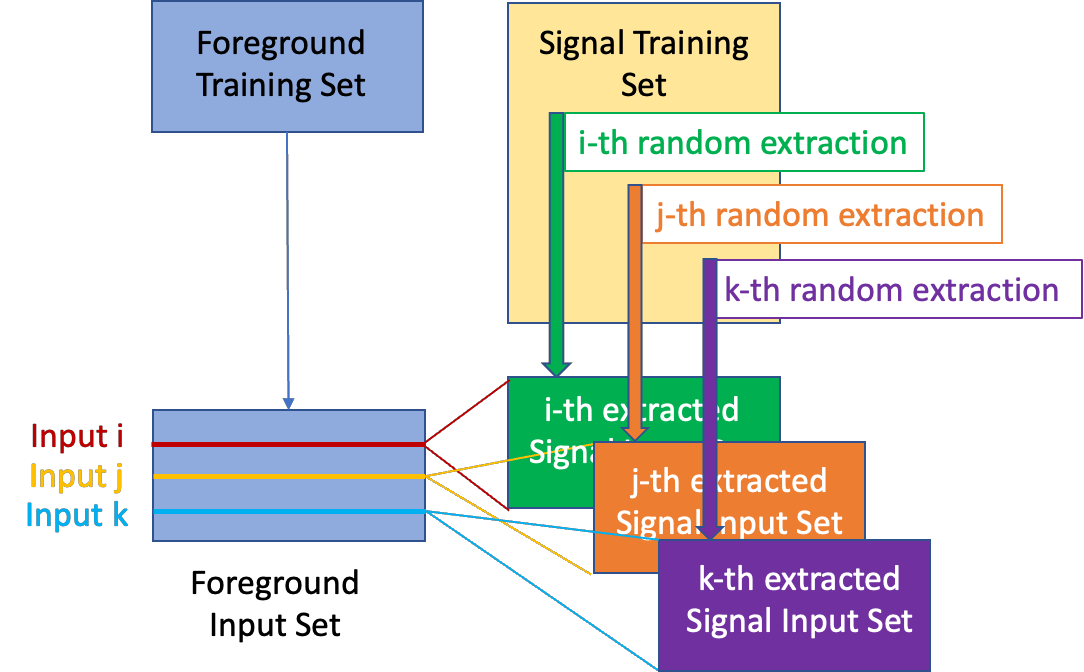}
   \label{subfig:sfm_signal_sampling_method1} 
\end{subfigure}
\begin{subfigure}[t]{0.4\textwidth}
   \caption{$Method \; B$}
   \includegraphics[width=\textwidth]{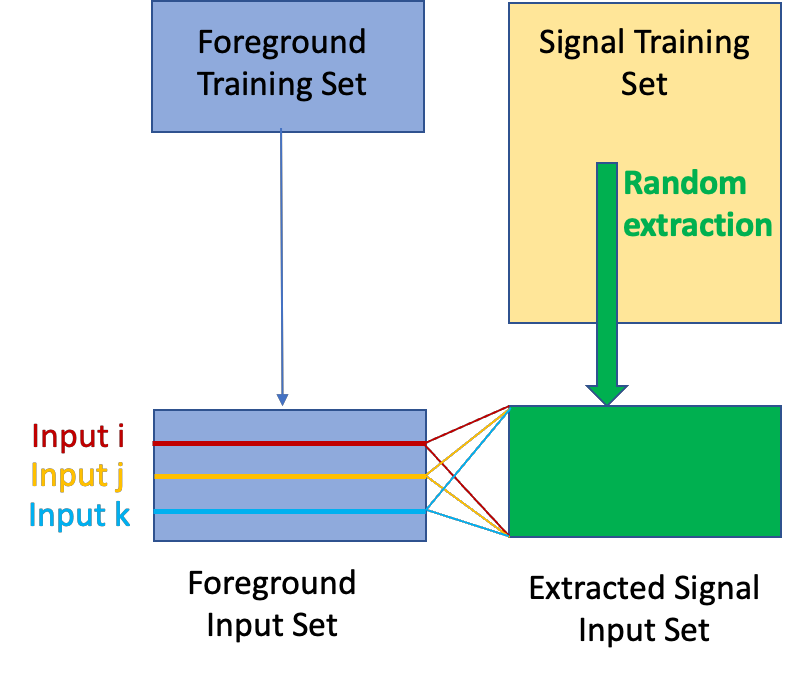}
   \label{subfig:sfm_signal_sampling_method2} 
\end{subfigure}
\caption{Schematics of the two analyzed methodologies for the generation of the LCRT pipeline input data set. With the approach on the left panel, $Method \; A$, each curve of the input foreground set is combined with the samples of a different input signal set randomly extracted from the much larger input foreground training set. With the strategy on the right panel, $Method \; B$, the signal input data set is extracted just once.}
\label{fig:sfm_signal_sampling_methods}
\end{figure}

In order to assess the performance of the signal extraction strategy, we run statistical analysis on the signals extracted by fitting an input data set of simulated data vectors $\mathbf{y}$ - formed by the concatenation of $n_b$ time-binned spectra -  and built by summing the data components as in Equation \ref{eq:sfm_data_vector_component}, reported below. 

\begin{equation*}
\mathbf{y} = \mathbf{y}_{fg} + \mathbf{\Psi}_{21} \mathbf{}{y}_{21} + \mathbf{n}
\end{equation*}
We combined all the 100 curves, $\mathbf{y}_{fg}$, from the beam-weighted foreground training set with 100 signal curves, $\mathbf{y}_{21}$ randomly extracted from the Dark Ages signal data set (made of $10^6$ instances), for a total of $100 \times 100 = 10^4$ input data curves, $\mathbf{y}$. The noise vector component, $\mathbf{n}$, is sampled from a Gaussian distribution with zero mean and noise covariance $\mathbf{C}$. We assume that the noise in each frequency channel is independent and uncorrelated, with a standard deviation given by

\begin{equation}
\boldsymbol{\sigma}_n =  \frac{\mathbf{y}_{fg}}{\sqrt{\Delta\nu \, \Delta t_b}}
\label{eq:sfm_noise_level}
\end{equation}
where $\Delta\nu$ is the frequency channel width, assumed to be equal to $1 \, MHz$, and $\Delta t_b$ is the integration time per bin, obtained by dividing the lunar night by the number of bins, $n_b$, and multiplying by the number of lunar nights in a given mission duration scenario. With these assumptions, $\mathbf{C}$ is a diagonal matrix with the element of $\boldsymbol{\sigma}_n$ on its diagonal.
The signal extraction performance may depend on the input signal samples randomly extracted from the much larger signal training set, thus leading to a certain level of stochasticity in whatever performance indicator we might choose to consider. Therefore, we investigated this effect by analyzing two possible methodologies, $Method \; A$ and $B$ of input signal sampling, summarized in the schematics in Figure \ref{fig:sfm_signal_sampling_methods}. 

As a first basic method (Figure \ref{subfig:sfm_signal_sampling_method2}), we can extract the signal input set from the signal training set just once, and combine each of its 100 samples with each of the 100 samples in the foreground input set, that coincides with the foreground training set. However, the size of the input signal set used in the pipeline is 100 times smaller than the pool we are sampling from, thus risking to make the pipeline performance strongly dependent on the particular input signal sampling. A better strategy can be used by applying the method summarized in Figure \ref{subfig:sfm_signal_sampling_method1}, where for each sample of the input foreground set we make a new extraction of the signal input set, whose curves are then combined with that foreground input sample. Therefore, we have a total of 100 different randomly extracted input signal sets, thus considerably increasing the number of signal curves used as input. This strategy is theoretically much more robust to the input signal sampling and it is the one adopted for the LCRT pipeline. In the results section we test and compare the performance of the two techniques.

\subsection{Results}\label{sec:sfm_results}
\begin{figure}[h!]
\centering
\includegraphics[width=0.7\textwidth]{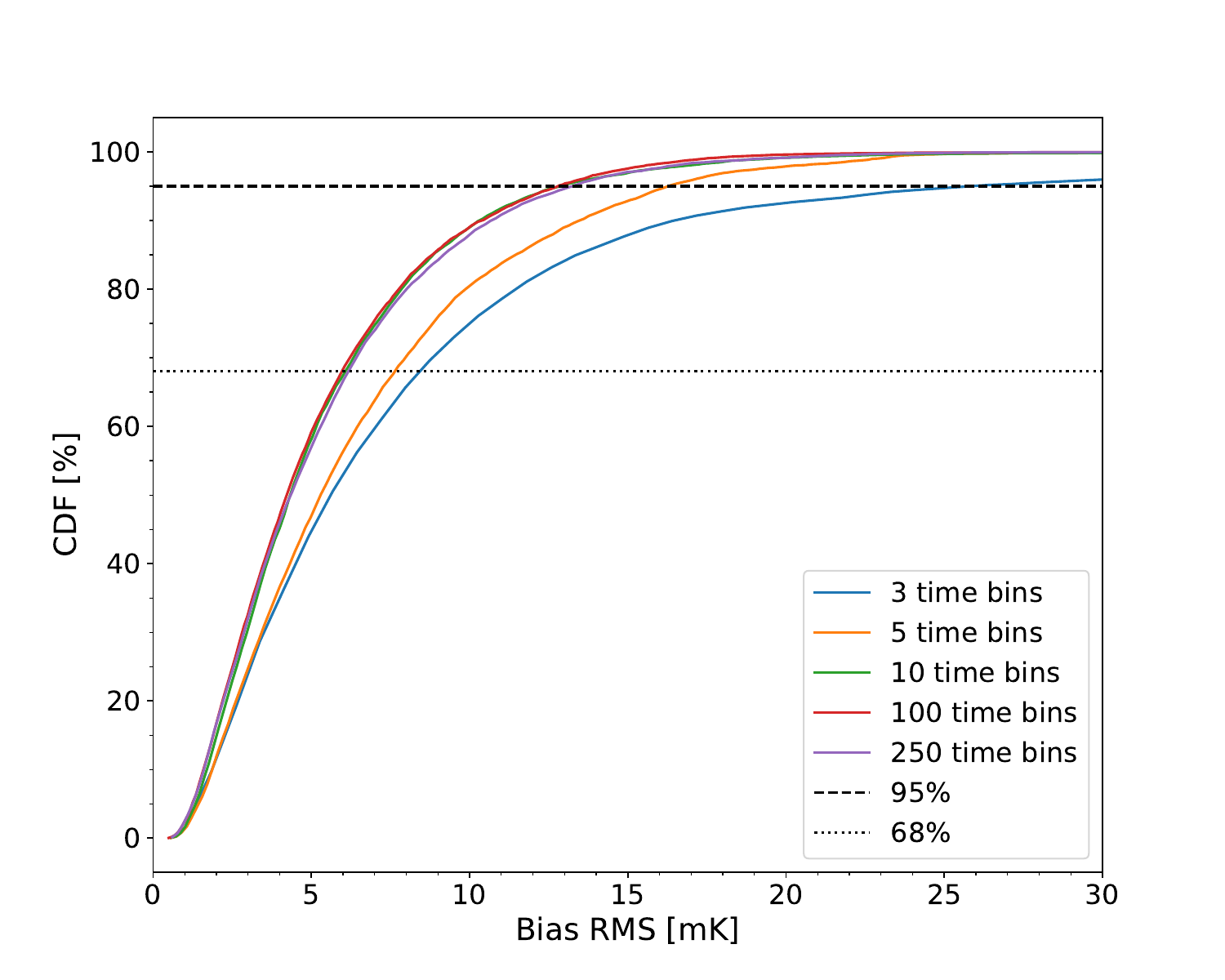}
\caption{CDFs of the RMS uncertainty level in the Dark Ages signal extraction for different numbers of time bins in 1 year of LCRT operation, where $10^4$ simulated input data have been fitted for each case. The pipeline has been trained on 100 simulated beam-weighted foreground and $10^4$ signal curves. $Method \; A$ in Figure \ref{subfig:sfm_signal_sampling_method1} has been adopted for the generation of the input data set.}
\label{fig:sfm_CDFbiasRMS_BinsEffect_1yr}
\end{figure}

We simulated the Science Forward Model described in the previous sections to investigate the effect of the number of time bins, mission duration, and antenna beam width on the Dark Ages signal retrieval, by fitting an input data set. To assess the behavior of the signal extraction pipeline, we can consider several statistical measures of the uncertainty in the signal retrieval from fits on an input data set made of $10^4$ curves. We chose to consider the \textit{bias RMS}, defined as the RMS - over the $n_{\nu}$ frequency channels - of the bias between the extracted 21-cm signal and the one given as input

\begin{equation}
Bias \; RMS = \sqrt{\frac{1}{n_{\nu}}\sum_{i=0}^{n_{\nu}}[(\boldsymbol{\gamma}_{21} - \mathbf{y}_{21})_i]^2}
\label{eq:sfm_bias_rms}
\end{equation}
where $\boldsymbol{\gamma}_{21}$ is the extracted Dark Ages signal as defined in Equation \ref{eq:sfm_retrieved_signal}, and $\mathbf{y}_{21}$ is input signal.
Computing the values of the Bias RMS for each of the $10^4$ fits, we can build a Cumulative Distribution Function (CDF) as
\begin{equation}
CDF(x) = Pr[Bias \; RMS < x]
\label{eq:sfm_CDFbias_rms}
\end{equation}
We can interpret the CDF values as confidence levels for future experimental data fits in which $\mathbf{y}_{21}$ is unknown.
Figure \ref{fig:sfm_CDFbiasRMS_BinsEffect_1yr} shows the CDFs of the Bias RMS for 5 different numbers of time bins in a drift-scan measurement strategy simulated during lunar night observations, with a mission duration of 1 year. We observe that the signal extraction performance already saturates at 10 bins, with $68\%$ and $95\%$ confidence levels equal to $6 \; mK$ and $13 \; mK$ on the signal bias RMS, compared to the relatively bad behavior at 3 bins, where the $95\%$ confidence level is doubled (see Table \ref{tab:sfm_biasRMS_confidence_levels_vs_bins} for further details). Fixing the number of time bins to 250, which ensures that the angular extension of each bin in the sky is approximately equal to half the minimum antenna beam width of $1.27^{\circ}$ at $\nu = 47 \; MHz$, Figure \ref{fig:sfm_CDFbiasRMS_BinsEffect_1yr} shows the effect of increasing LCRT mission duration on the signal extraction. By extending the nominal LCRT mission duration up to 5 years we already observe a consistent improvement, with a $95\%$ confidence level of $8 \; mK$ in the signal bias RMS. The $68\%$ and $95\%$ levels for the other values are reported in Table \ref{tab:sfm_biasRMS_confidence_levels_vs_bins}, with one significant digit.

\begin{table}[h!]
\caption{Confidence levels for the Dark Ages signal bias RMS, for different numbers of time bins in 1 year of LCRT operation during lunar nights. }
\begin{center}
\begin{tabular}{ c c c}
 \hline
 \hline\\
 Bins & $68\%$  & $95\%$ \\
  & (mK)  & (mK) \\
 \\
 \hline
 \hline\\
 3 & 8 & 26 \\  
 5 & 8 & 16\\
 10, 100, 250 (saturation) & 6 & 13\\
 \\
\hline\\
\end{tabular}
\end{center}
\label{tab:sfm_biasRMS_confidence_levels_vs_bins}
\end{table}

\begin{figure}[h!]
\centering
\includegraphics[width=0.7\textwidth]{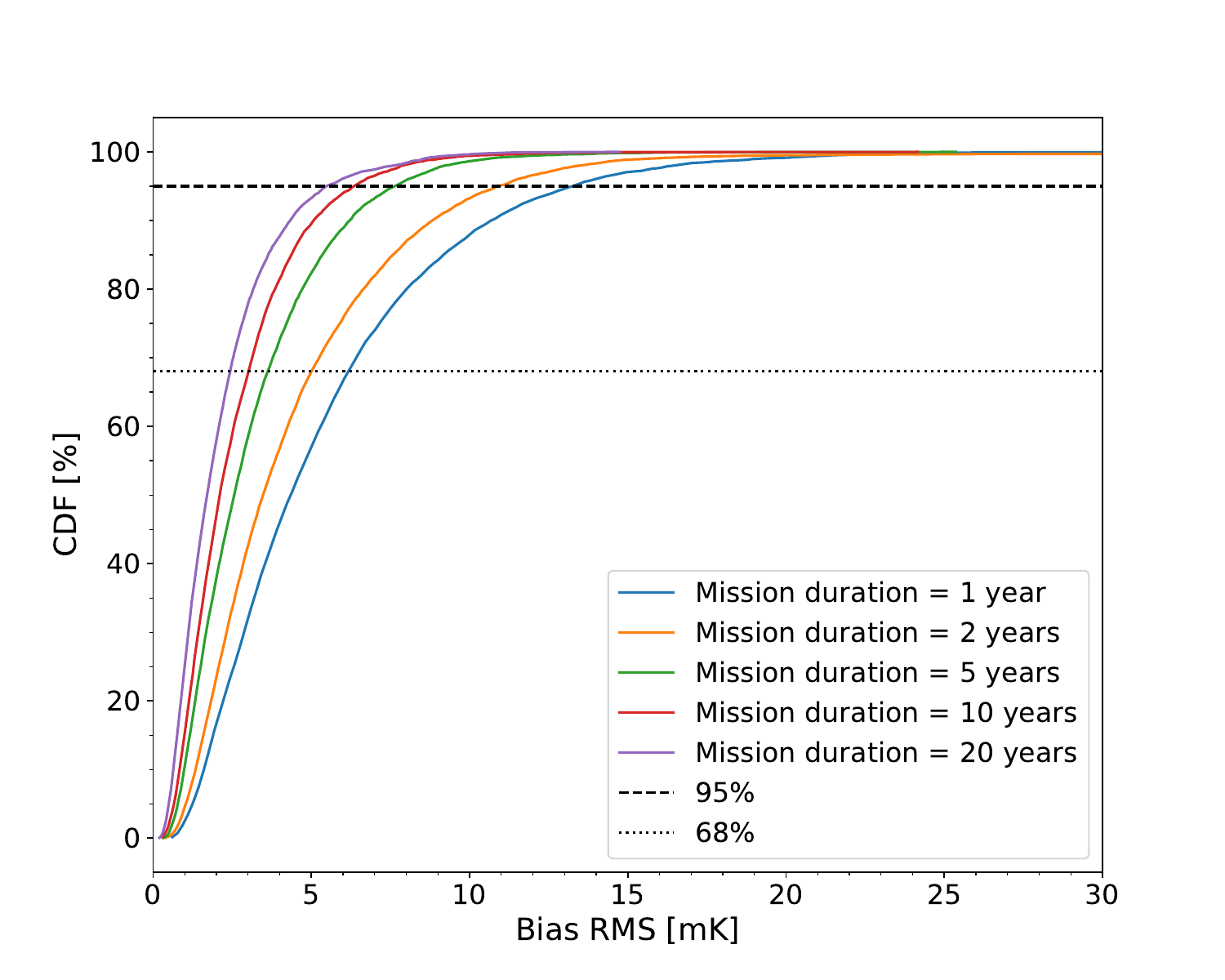}
\caption{CDFs of the RMS uncertainty level in the Dark Ages signal extraction for different numbers of years of LCRT mission duration, with 250 time bins, where $10^4$ simulated input data have been fitted for each case. The pipeline has been trained on 100 simulated beam-weighted foreground and $10^4$ signal curves. $Method \; A$ in Figure \ref{subfig:sfm_signal_sampling_method1} has been adopted for the generation of the input data set.}
\label{fig:sfm_CDFbiasRMS_DurationEffect_250bins}
\end{figure}

\begin{table}[h!]
\caption{Confidence levels for the Dark Ages signal bias RMS, for different years of LCRT mission duration, with observation during lunar nights with 250 time bins. }
\begin{center}
\begin{tabular}{ c c c}
 \hline
 \hline\\
 Mission duration  & $68\% $  & $95\% $ \\
 (years) & (mK)  & (mK) \\
 \\
 \hline
 \hline\\
 1 & 6 & 13 \\  
 2 & 5 & 11\\
 5 & 4 & 8\\
 10 & 3 & 6\\
 20 & 2 & 5 \\
 \\
\hline\\
\end{tabular}
\end{center}
\label{tab:sfm_biasRMS_confidence_levels_vs_duration}
\end{table}

\begin{figure}[h!]
\centering
\begin{subfigure}[t]{0.49\textwidth}
   \caption{Method A}
   \includegraphics[width=\textwidth]{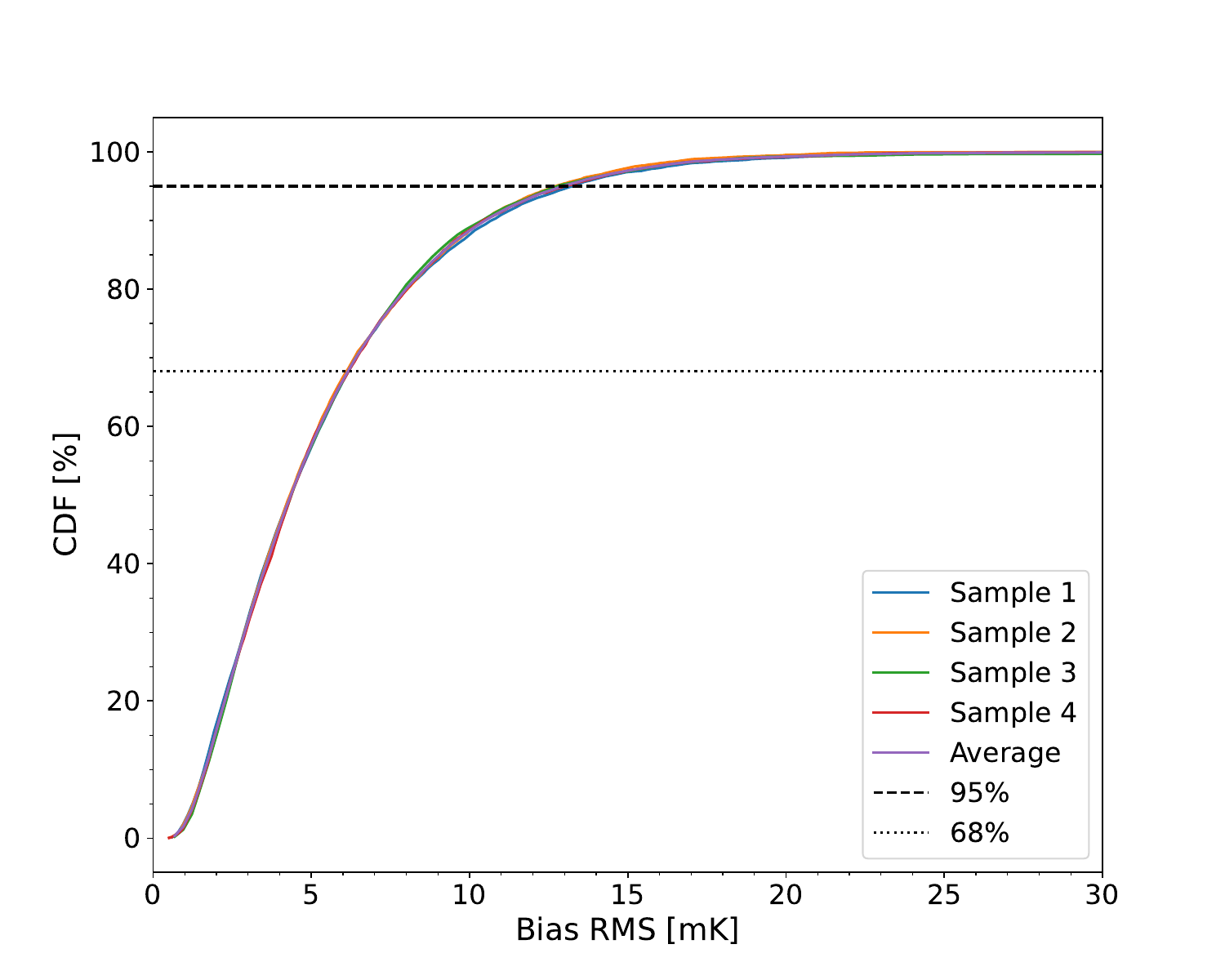}
   \label{subfig:sfm_CDFbiasRMS_repeatabilityM1} 
\end{subfigure}
\begin{subfigure}[t]{0.49\textwidth}
   \caption{Method B}
   \includegraphics[width=\textwidth]{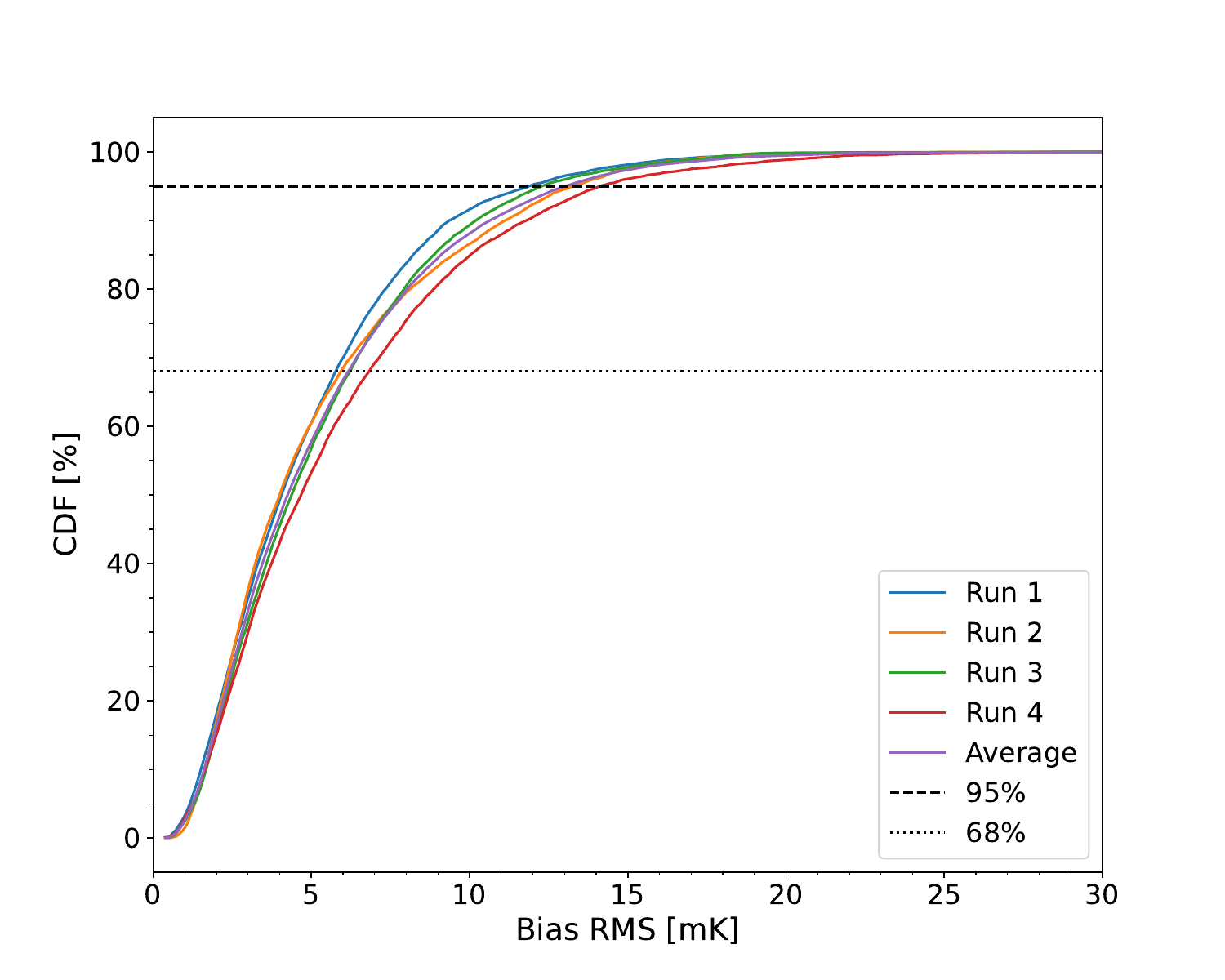}
   \label{subfig:sfm_CDFbiasRMS_repeatabilityM2} 
\end{subfigure}
\caption{CDFs of the RMS uncertainty level in the Dark Ages signal extraction with 250 time bins and 1 year of LCRT mission duration, for different runs of the pipeline, where $10^4$ simulated input data have been fitted for each run. The left panel show the case where the sampling method A (Figure \ref{subfig:sfm_signal_sampling_method1}) has been used to generate the input data set. The right panel shows the case for the sampling method B (Figure \ref{subfig:sfm_signal_sampling_method2}). Both the panels show the CDF obtained by averaging on the runs.}
\label{fig:sfm_CDFbiasRMS_repeatability}
\end{figure}

\begin{figure}[h!]
\centering
\begin{subfigure}[t]{0.35\textwidth}
   \includegraphics[width=\textwidth]{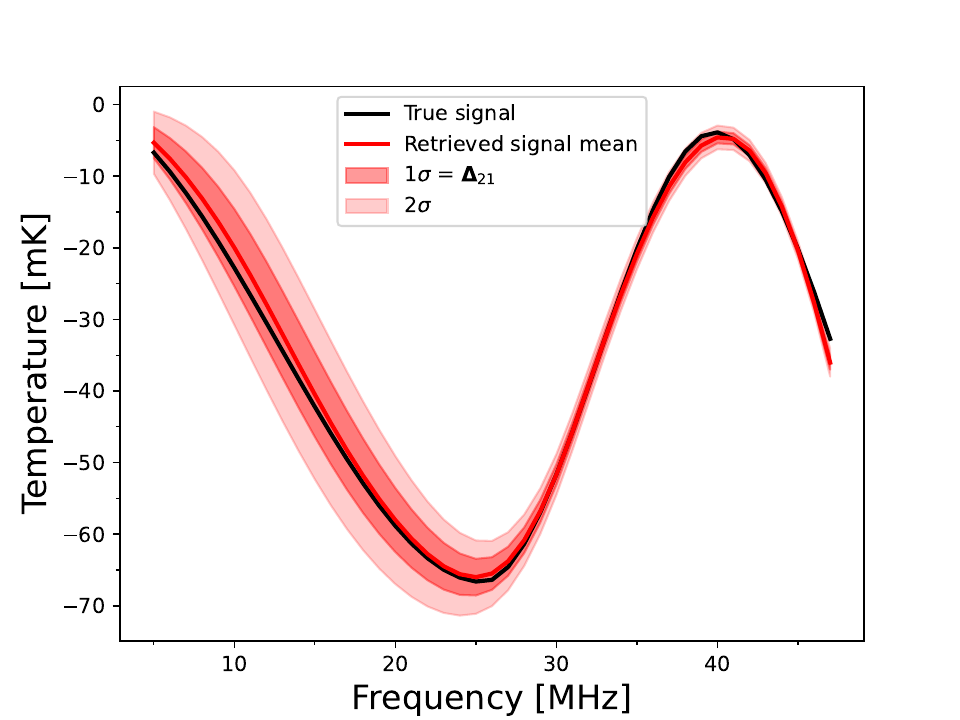}
   \label{subfig:sfm_fitDelta_1} 
\end{subfigure}
\begin{subfigure}[t]{0.35\textwidth}
   \includegraphics[width=\textwidth]{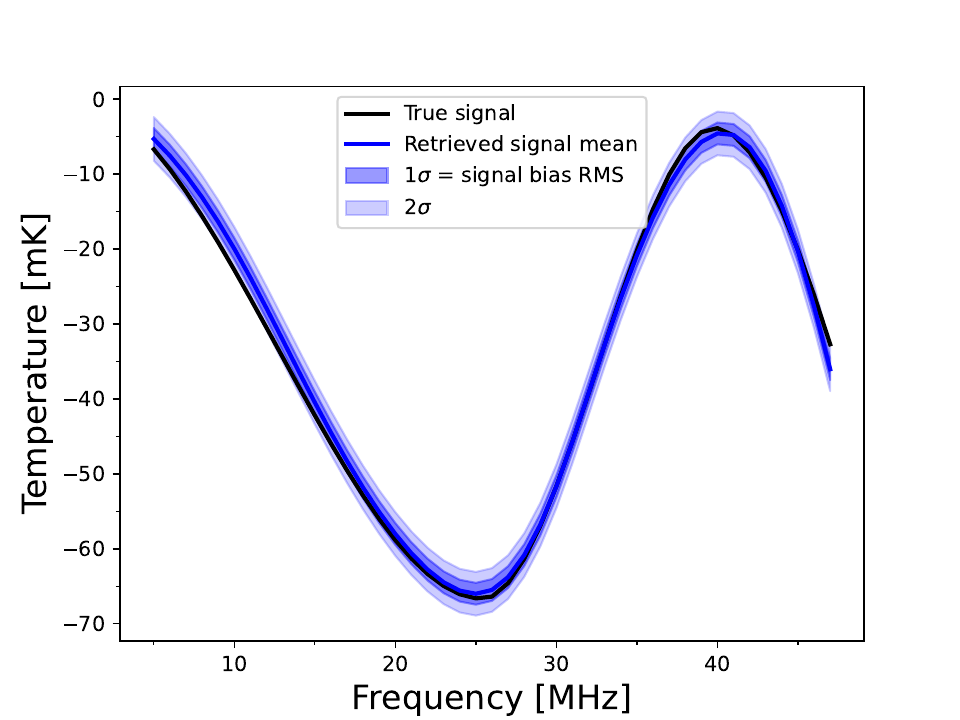}
   \label{subfig:sfm_fitRMS_1} 
\end{subfigure}
\begin{subfigure}[t]{0.35\textwidth}
   \includegraphics[width=\textwidth]{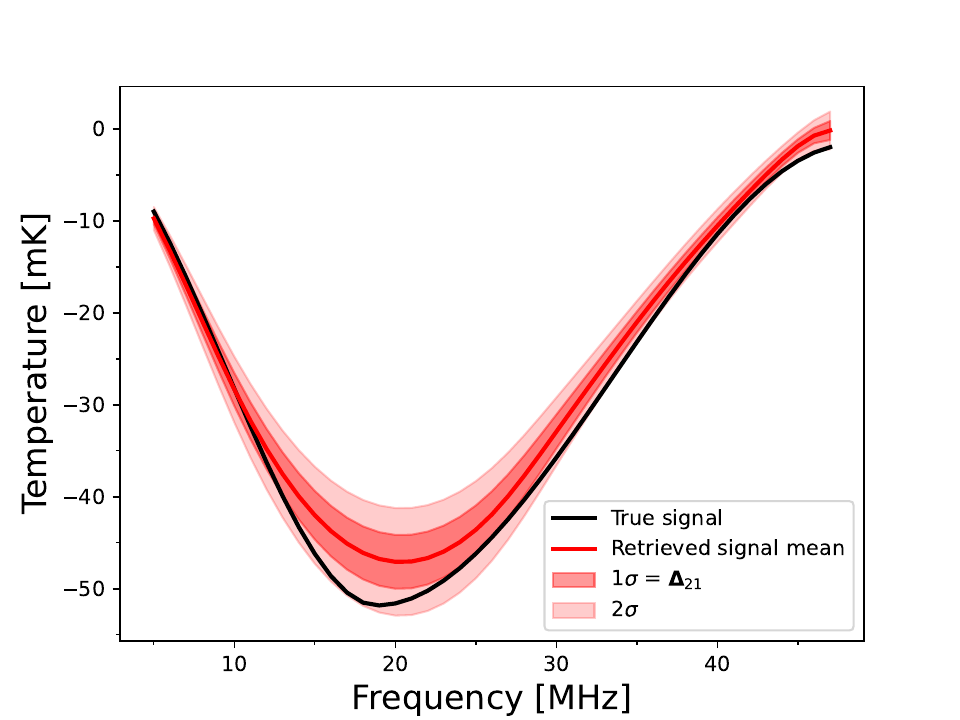}
   \label{subfig:sfm_fitDelta_2} 
\end{subfigure}
\begin{subfigure}[t]{0.35\textwidth}
   \includegraphics[width=\textwidth]{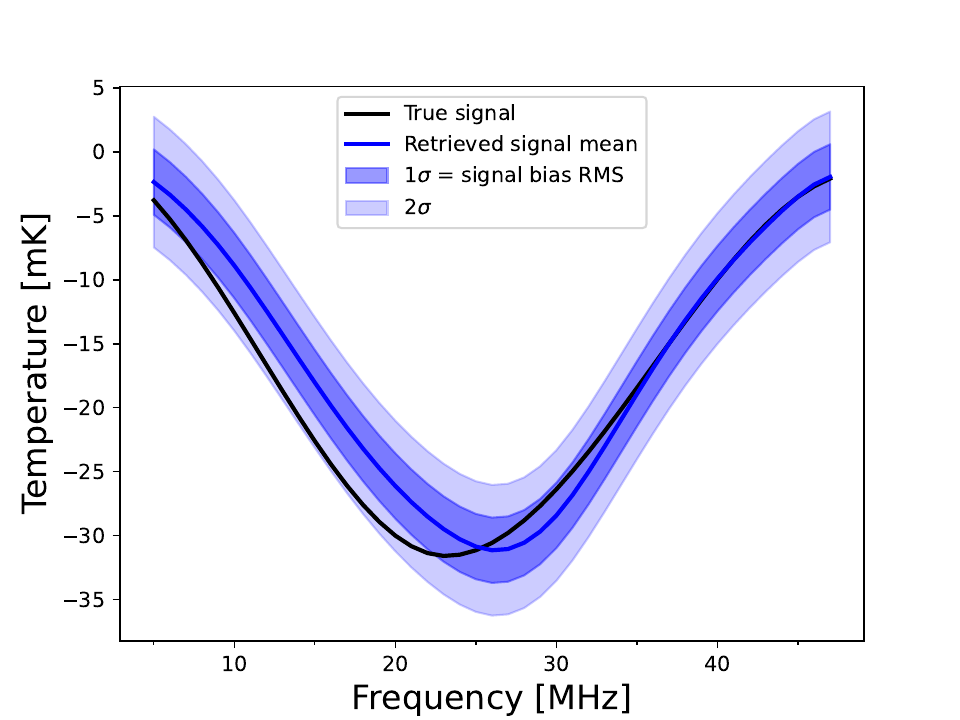}
   \label{subfig:sfm_fitRMS_2} 
\end{subfigure}
\begin{subfigure}[t]{0.35\textwidth}
   \includegraphics[width=\textwidth]{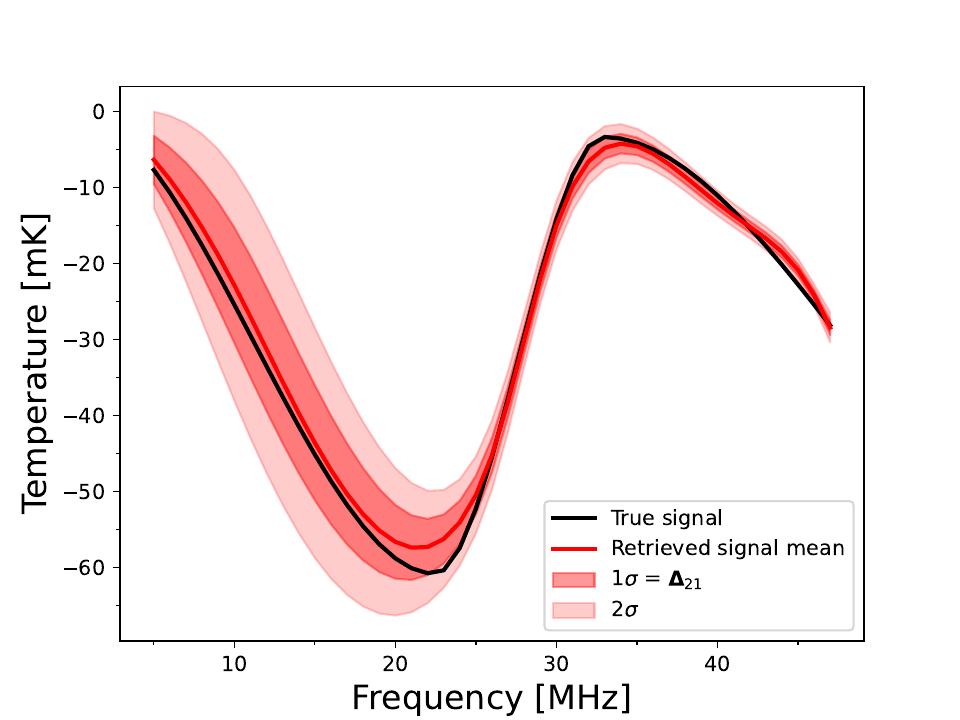}
   \label{subfig:sfm_fitDelta_3} 
\end{subfigure}
\begin{subfigure}[t]{0.35\textwidth}
   \includegraphics[width=\textwidth]{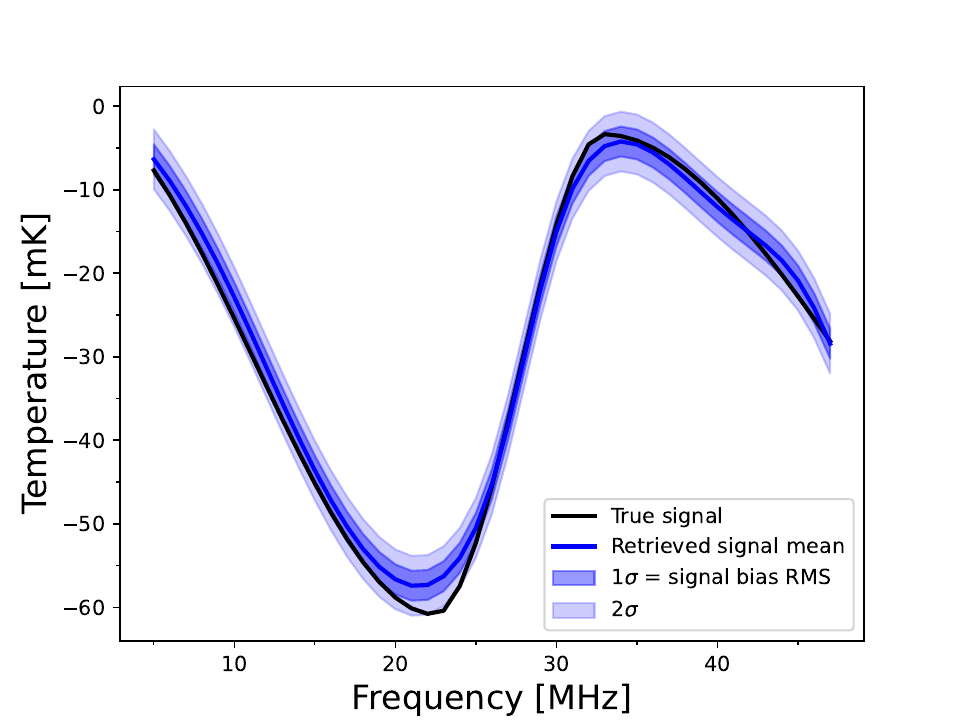}
   \label{subfig:sfm_fitRMS_3} 
\end{subfigure}
\begin{subfigure}[t]{0.35\textwidth}
   \includegraphics[width=\textwidth]{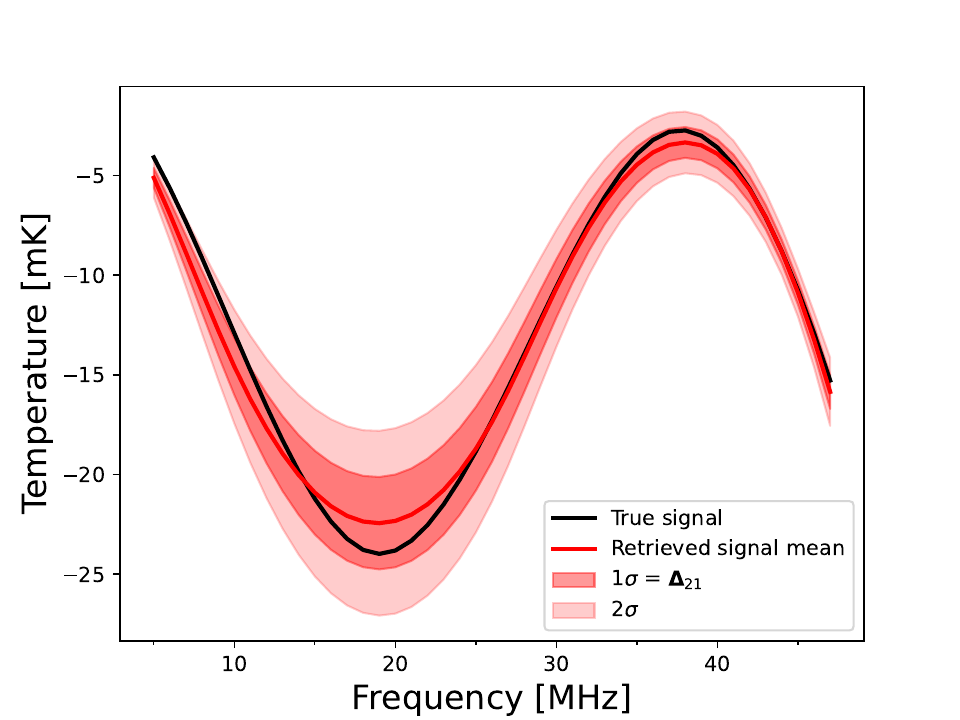}
   \label{subfig:sfm_fitDelta_4} 
\end{subfigure}
\begin{subfigure}[t]{0.35\textwidth}
   \includegraphics[width=\textwidth]{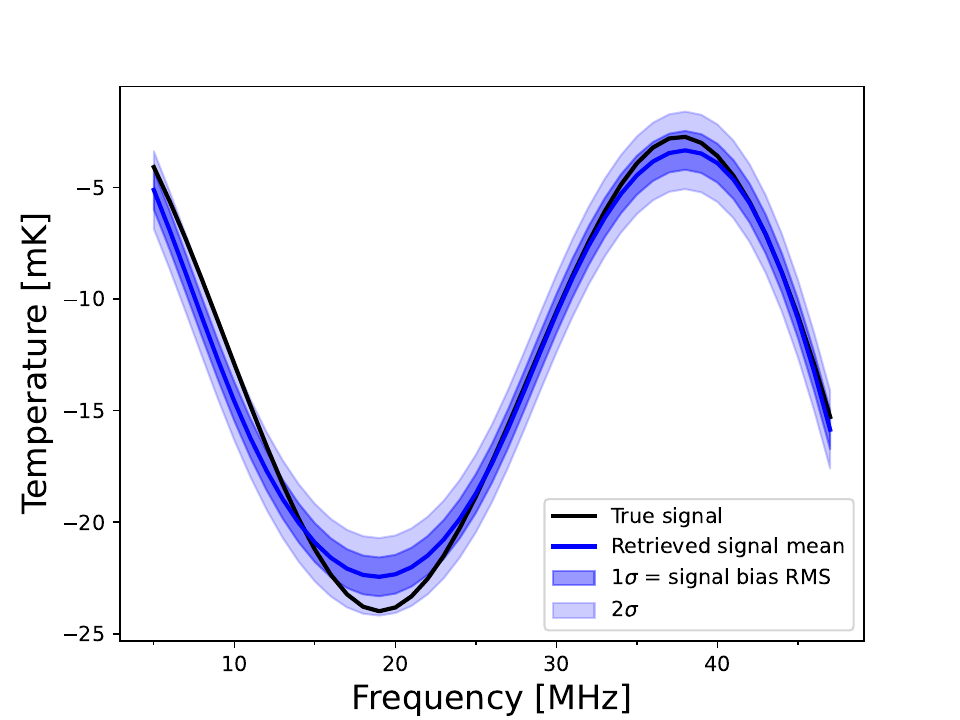}
   \label{subfig:sfm_fitRMS_4} 
\end{subfigure}

\caption{Dark Ages signals retrieved by the LCRT Science Forward Model from simulated observations across 250 evenly spaced time bins during the lunar night , with 1 year of mission duration. The black curves show the different input signals sampled from the signal training set. The red curves represent the means of the corresponding signal estimates. The dark (light) red bands represent the $1\sigma$ ($2\sigma$) confidence intervals. In the panels on the left, $sigma$ is the channel covariance as defined in \ref{eq:sfm_channel_covariance}. The same signal estimates are shown on the right with $sigma$ equal to the bias RMS as defined in Equation \ref{eq:sfm_bias_rms}}
\label{fig:sfm_fits}
\end{figure}

As mentioned in Section \ref{subsec:sfm_input}, the accuracy in the signal extraction may depend on the particular methodology used in building the input data set, where a signal input data set is randomly sampled from a signal training set which is much larger in size. Therefore, the $68\%$ and $95\%$ confidence levels of the signal bias RMS, for a given case study, are random variables themselves. We investigated such stochastic effects by performing multiple runs of the pipeline with different random signal input data sets, for both the input signal sampling methodologies $A$ and $B$ in Figure \ref{fig:sfm_signal_sampling_methods} and described in Section \ref{subsec:sfm_input}. The simulations have been carried out with 250 time bins and 1 year of mission duration. Figure \ref{fig:sfm_CDFbiasRMS_repeatability}, compares the two methods by reporting the CDFs of the signal bias RMS for 4 different pipeline runs per method. An averaged CDF is also shown for both the methods. The mean and standard deviation of the $68\%$ and $95\%$ confidence levels are computed for each method and reported in Table \ref{tab:sfm_confidence_levels_repeatability}. The method \textit{A} with multiple signal set extractions performs much better than \textit{B} with single set extraction, as expected, resulting more robust to the stochasticity of the input signal sampling. We concluded that using a drift-scan measurement strategy with 250 time bins uniformly distributed during an observation time window of a lunar night in a 1-year mission scenario can provide a good design point for LCRT. Indeed, we proved that with these settings our Science Forward Model is able to retrieve the Dark Ages signal from the expected raw data with a $95\%$ confidence level of $13 \; mK \; \pm \; 1\sigma=0.50 \; mK$, thus meeting the signal extraction accuracy in the STM. Figure \ref{fig:sfm_fits} reports four Dark Ages signal estimates with $1\sigma$ and $2\sigma$ error bounds, with $\sigma$ equal to the signal channel covariance $\Delta_{21}$ (Equation \ref{eq:sfm_channel_covariance}), in the left panels, and $\sigma = Bias \; RMS$ in the right panels.

\begin{table}[h!]
\caption{The mean and standard deviation of the $68\%$ and $95\%$ confidence levels in the Dark Ages signal bias RMS on multiple pipeline runs with 250 time bins and 1 year of mission duration, for input signal sampling \textit{Method A} and \textit{B} of Figure \ref{fig:sfm_signal_sampling_methods}.}
\begin{center}
\begin{tabular}{ c c c}
 \hline
 \hline\\
  Confidence level &       Method A         &          Method B \\
  & \begin{tabular}{ c c } Mean & Std \\(mK) & (mK) \end{tabular} &   \begin{tabular}{ c c } Mean & Std \\(mK) & (mK)\end{tabular}
 \\
 \hline
 \hline\\
 $68\%$ & \begin{tabular}{ c c } 6.12 & 0.26 \end{tabular} & \begin{tabular}{ c c } 6.18 & 0.78 \end{tabular} \\  
$95\%$ & \begin{tabular}{ c c } 12.93 & 0.50 \end{tabular} & \begin{tabular}{ c c } 12.88 & 1.70 \end{tabular} \\  
 \\
\hline\\
\end{tabular}
\end{center}
\label{tab:sfm_confidence_levels_repeatability}
\end{table}

\begin{figure}
\centering
\begin{subfigure}[t]{0.49\textwidth}
   \caption{FWHM spectra}
   \includegraphics[width=\textwidth]{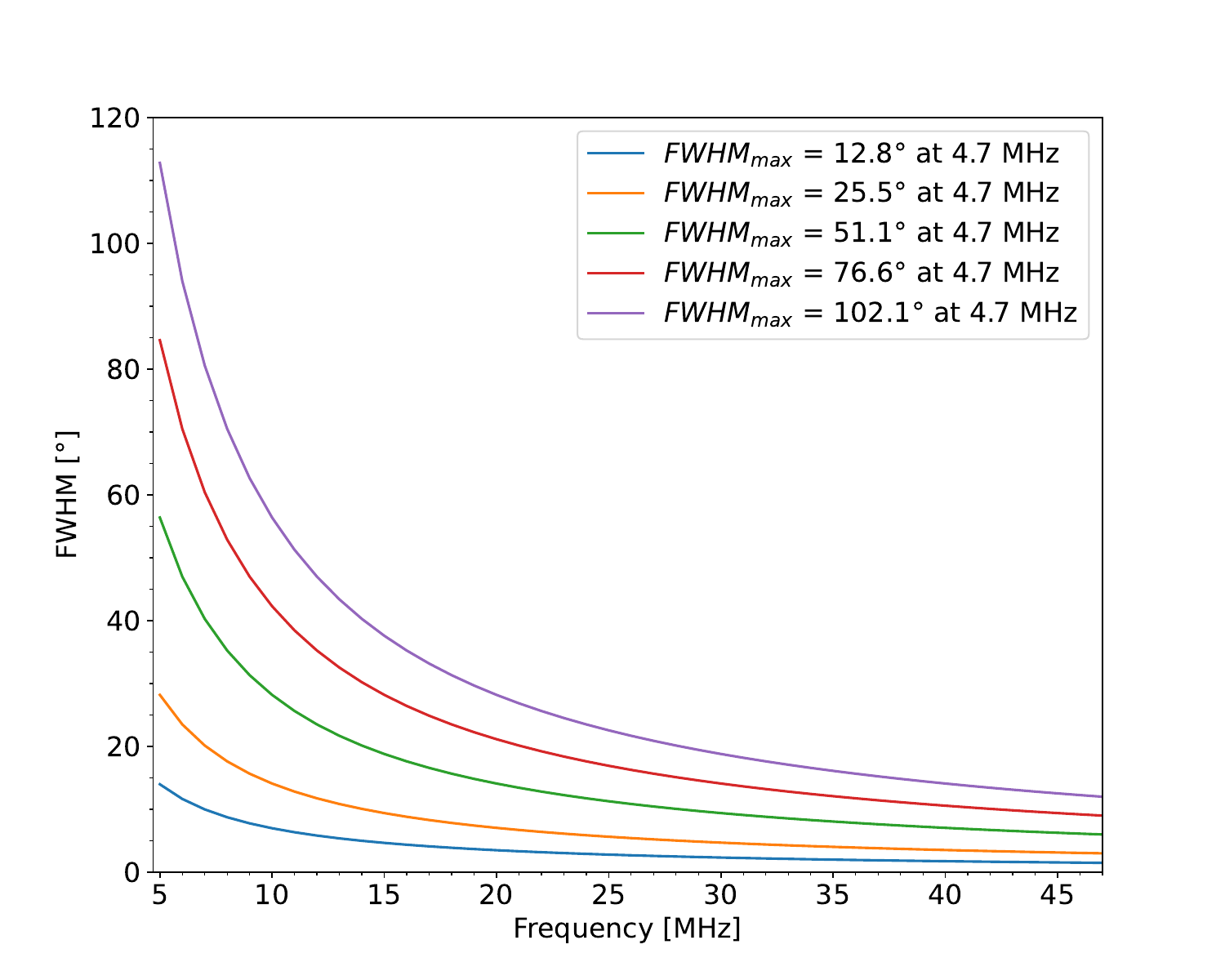}
   \label{subfig:sfm_GaussianBeamFWHM_vs_freq} 
\end{subfigure}
\begin{subfigure}[t]{0.49\textwidth}
   \caption{Signal extraction accuracy}
   \includegraphics[width=\textwidth]{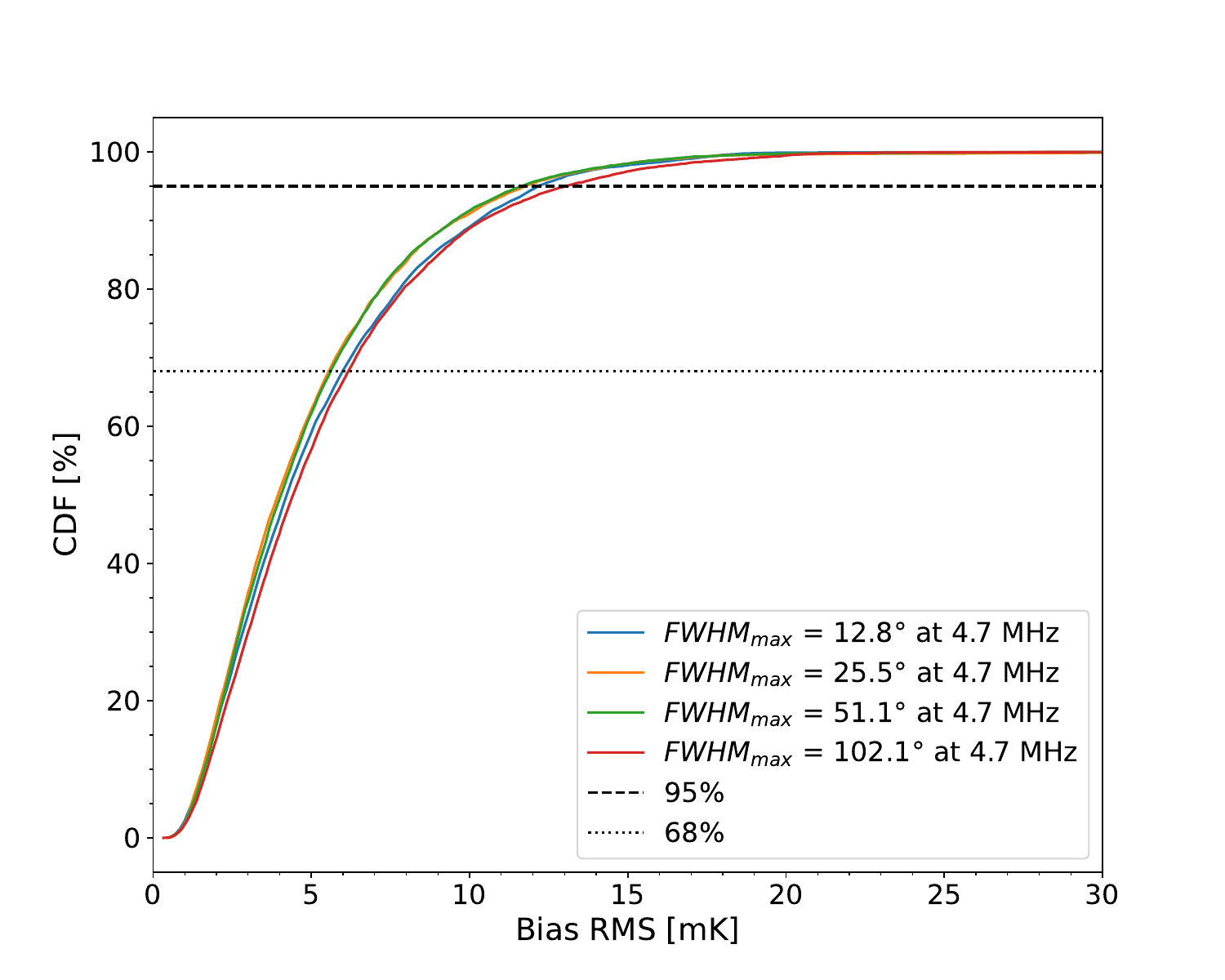}
   \label{subfig:sfm_CDFbiasRMS_beam_effect} 
\end{subfigure}
\caption{Effect of the FWHM of ideal Gaussian antennas, located in the LCRT crater, on the signal extraction performance. The left panel shows the spectral shapes of four ideal beams characterized by different values of $FWHM$ at $\nu = 4.7 MHz$. The right panel shows the correspondent CDFs of the RMS uncertainty level in the Dark Ages signal extraction with 250 time bins and 1 year of LCRT mission duration, where $10^4$ simulated input data have been fitted for each case.}
\label{fig:sfm_beam_effect}
\end{figure}

A further analysis on the antenna beam width influence on the Dark Ages signal extraction has been carried out. We considered ideal antennas with single parabolic reflectors,  characterized by Gaussian beams of different widths, i.e. corresponding to different sizes of the antenna dish. The FWHM of each antenna beam has been characterized with a spectral shape given by 

\begin{equation}
FWHM(\nu) = 1.22 \frac{c}{\nu D}
\label{eq:sfm_FWHM}
\end{equation}
where $D$ is the diameter of the parabolic reflector, and $c$ is the light speed constant. For the LCRT diameter $D=350 \, m$, the spectral shape of the ideal Gaussian beam is very similar to the one characterizing the actual LCRT antenna in the frequency range $4.7-47 \; MHz$.
By picking four different values of FWHM at $\nu = 4.7 MHz$, $FWHM_{max}$, we generated four FWHM spectra (Figure \ref{subfig:sfm_GaussianBeamFWHM_vs_freq}) which correspond to four different antennas. The effect of the antenna beam widths' spectral shapes on the performance of our signal extraction techniques has been investigated by simulating several realizations of beam-weighted foreground spectra, resulting from the convolution of the foreground sky maps used so far with the ideal Gaussian antennas just described. This set of realizations constitutes the foreground training set to be used in our pipeline. Figure \ref{subfig:sfm_CDFbiasRMS_beam_effect} shows the CDFs of the signal bias RMS for the antenna characterized by the four different $FWHM_{max}$ values.

\newpage
\thinspace .
\newpage
\section{Potentially Secondary Science Objectives}

In addition to the primary science objectives discussed above, LCRT could also potentially enable the following secondary science objectives. 

\subsection{Radio Emissions from Extrasolar Planets}
There is a long history of both predictions of and searches for extrasolar magnetospheric radio emissions \cite{Ref:Lazio17,Ref:Lazio16_KISS}.
As discussed in Sec.~\ref{sec:Solar_System_Noise}, the radio emission process are due to accelerated electrons streaming down the planet's magnetic field toward its magnetic poles.  
Generated by dynamo processes within the planet, planetary-scale magnetic field are a remote-sensing method to constrain the properties of a planet's interior, and it may be possible to measure the magnetic fields of extrasolar planets.  
If this proves possible, it will offer one of the few means of understanding the potential diversity of planetary interiors.  In the case of the Earth, its magnetic field has also been speculated to be partially responsible for its habitability.  
Thus, knowledge of the magnetic field of an extrasolar planet may be a necessary component of assessing its habitability, or understanding an absence of life on an otherwise potentially habitable planet.  
All of the giant planets in the solar system and the Earth generate radio emission via the electron cyclotron maser instability, which results from an interaction between the solar wind and the planetary magnetosphere.  

The LCRT's beam might serendipitously pass across some of the known extrasolar planets, as shown in Fig.~\ref{fig:Galactic_foreground_lunar_latitude}, and LCRT might be able to observe these radio emissions. 
LCRT won't have the necessary angular resolution to resolve these targets. 

\subsection{Extend LCRT's Wavelength/Frequency Range}
It might be possible to increase LCRT's wavelength (frequency) range to include the 1--5~m wavelength band (i.e., 30--150~MHz frequency band) with an upgrade to the reflector's design and an additional set of receivers for these frequencies. 
The high-density mesh could be added only to the sections closer to the center, thereby not incurring a massive weight penalty. 

This would open the door to calibrating LCRT using observations of the same astronomical sources that are visible from Earth and further refine the ionospheric models that are the main limiting factor in conducting observations from Earth in these frequency bands. 
For example, the EDGES data~\cite{Ref:Monsalve17,Ref:Bowman2018_EDGES} shown in Fig.~\ref{fig:Furlaneto_signal} has come under considerable scrutiny due to their ionospheric corrections. 

Finally, this would also enable very large baseline interferometry (VLBI) between LCRT and Earth-based radio telescopes.
This might open to door to high-resolution imagery of first stars and early galaxies in these ultra-long wavelength bands. 

\newpage
\section{Comparison with other Mission Concepts \label{sec:Comparison_other_Mission_Concepts}}

\begin{figure}[!h]
     \centering
     \begin{subfigure}[b]{0.48\textwidth}
         \centering
         \includegraphics[width=\columnwidth]{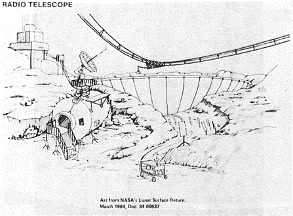}
        \caption{Arecibo-type lunar-crater-telescope concept from 1990s}
        \label{fig:Arecibo-type_concept}
     \end{subfigure}
     \hfill
     \begin{subfigure}[b]{0.48\textwidth}
         \centering
         \includegraphics[width=\columnwidth]{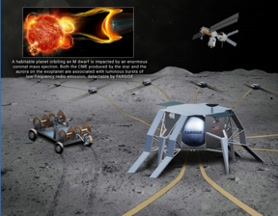}
        \caption{FARSIDE mission concept~\cite{Ref:Burns2019farside}}
        \label{fig:FARSIDE_concept}
     \end{subfigure}
        \caption{Other Mission Concepts}
\end{figure}

Arecibo-type lunar-crater-telescope concepts were first proposed in the 1960s (Fig.~\ref{fig:Arecibo-type_concept}) \cite{Ref:Arecibo_LCRT_Astronomy,Ref:Burns90,johnson_1988}.
As shown in Table~\ref{tab:LCRT_innovations}, LCRT innovatively solves the technical challenges raised in Ref.~\cite{johnson_1988} from 1990. 

\begin{table}[!h]
\centering
\begin{tabular}{ |p{2in}||p{4in}|  }
\hline
\textbf{Technical challenges in lunar-telescope concept}~\cite{johnson_1988} & \textbf{Our innovations for enabling LCRT} \\
\hline
\hline
(i) Selection of existing lunar crater is difficult 
& 
Using LRO's high-resolution lunar maps, we selected LCRT's crater in Sec.~\ref{sec:lunar_crater_selection}. \\
\hline
(ii) Arecibo-type foundation elements, support structures, and tension/shear resistant anchors for cables are too heavy,  
\newline (iii) Design of thermal strain compensation system is difficult
&
Leveraging Moon’s low gravity, we are designing a parabolic reflector using variable-thickness wire-mesh which passively maintains the desired parabolic shape during lunar night, and survives large thermal fluctuations ($100^\circ$C to $-173^\circ$C) over a lunar day.   
The entire telescope is suspended inside the crater. LCRT has no moving parts and needs no foundation elements or support structures. \\
\hline
(iv) Rim to floor transportation is difficult
&
Use projectiles to fire anchors to the crater rim, which passively dig into the lunar regolith. \\
\hline
\end{tabular}
\caption{Key Innovations of the LCRT mission concept}
\label{tab:LCRT_innovations}
\end{table}

\subsection{Sparse Dipole Array Concepts}
These comprise of multiple dipoles separated over large distances, are widely used on Earth. 
Every dipole antenna has two halves, a conductive element and the ground plane. 
On Earth, the atmosphere's dielectric is sufficient to complete the circuit between these two halves.  
In space and on the lunar surface, there is no atmosphere, hence the ground plane has to be explicitly constructed/deployed and connected to the conductive element. 
Since these target wavelengths are very long ($>10$ m), the ground plane is large ($>100$ m$^2$) and the conductive element of the antenna has to be sufficiently far away (a few wavelengths distance) from this ground plane. 
Deploying such large ground planes and mounting the antenna were the main technical bottlenecks for sparse dipole array concepts like 
VLFA (Very Low Frequency Array)~\cite{Ref:Bely97}, ROLSS (Radio Observatory for Lunar Sortie Science)~\cite{Ref:Lazio11_ROLSS}, and DALI (Dark Ages Lunar Interferometer)~\cite{Ref:Lazio09_DALI}.

\begin{figure}[!h]
     \centering
     \begin{subfigure}[b]{0.45\textwidth}
         \centering
         \includegraphics[width=\columnwidth]{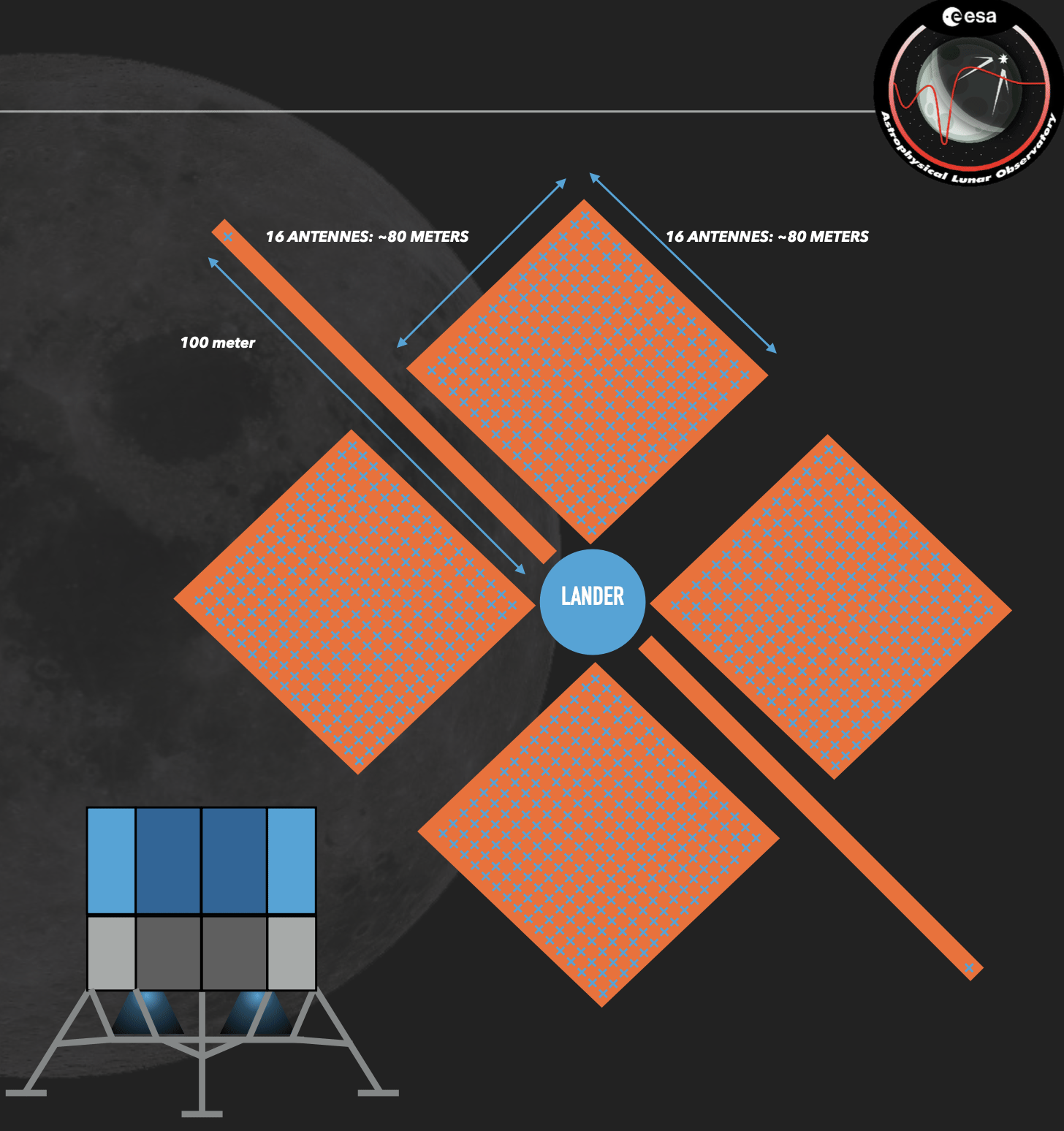}
        \caption{ESA's Astronomical Lunar Observatory concept~\cite{Ref:ALO}}
        \label{fig:ALO}
     \end{subfigure}
     \hfill
     \begin{subfigure}[b]{0.53\textwidth}
         \centering
         \includegraphics[width=\columnwidth]{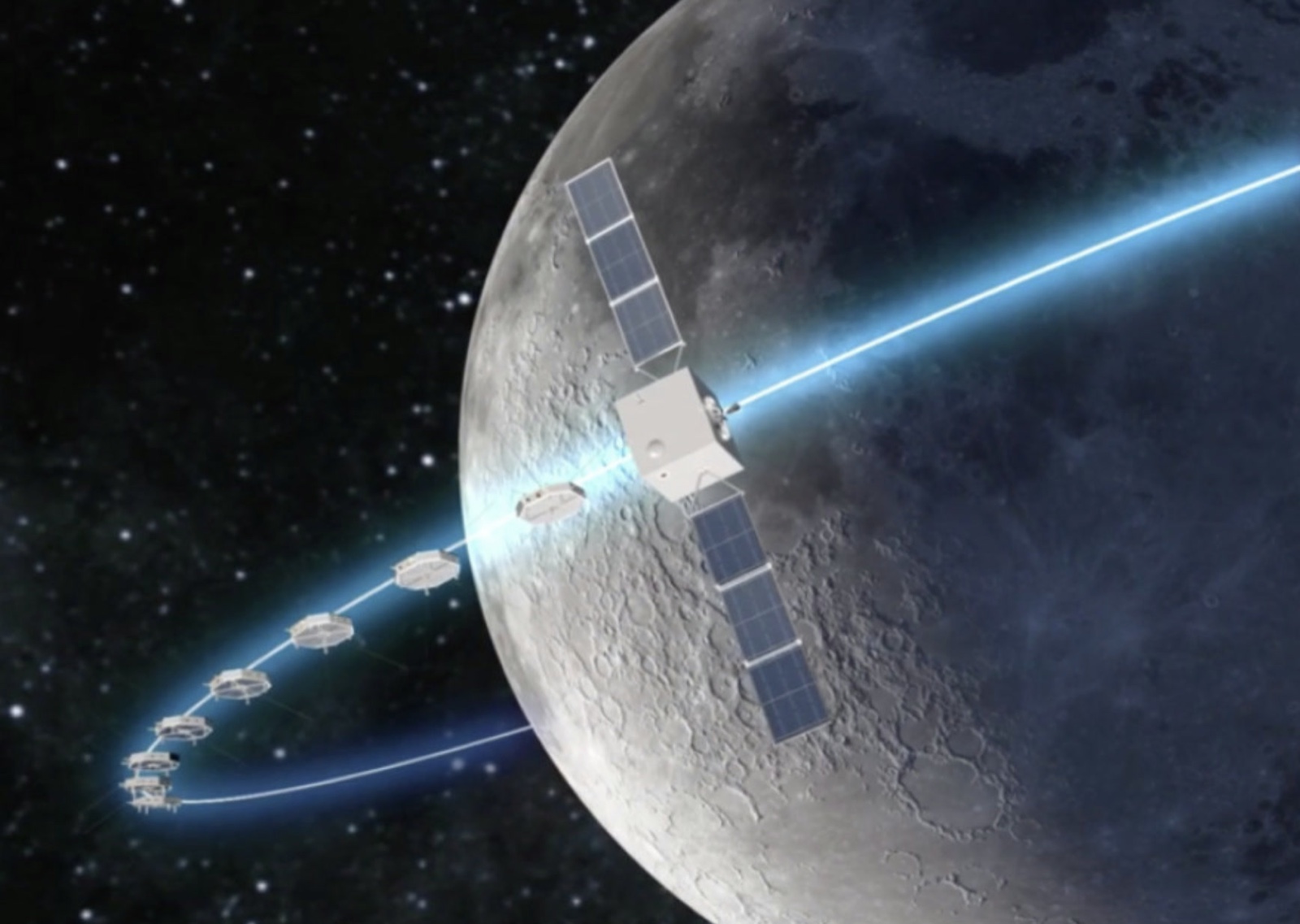}
        \caption{China’s Hongmeng project ~\cite{Ref:Hongmeng}}
        \label{fig:Chinese_Hongmeng}
     \end{subfigure}
        \caption{Other Mission Concepts}
\end{figure}

The FARSIDE (Farside Array for Radio Science Investigations of the Dark ages and Exoplanets) concept~\cite{Ref:Burns2019farside} consists of 128 dual polarization antennas deployed across a 10~km area (Fig.~\ref{fig:FARSIDE_concept}).
Similarly, ESA's Astronomical Lunar Observatory (ALO) concept~\cite{Ref:ALO} aims to deploy a large number of crossed dipoles on the Moon (from $4 \times 4$ to $128 \times 128$) as shown in Fig.~\ref{fig:ALO}.

These concepts donot construct a ground plane for each antenna, instead the conductive elements are directly placed on the lunar regolith. 
Lunar regolith has higher dielectric constant ($\varepsilon_r \approx$ 2--5) than the lunar atmosphere (vacuum, $\varepsilon_r = 1$)\cite{Ref:Gong2014inversion} for long-wavelength radio waves, the dipole’s antenna gain is directed downwards \cite{Ref:Mo2015simulations}.
Due to the complex nature and higher response of lunar regolith and the unknown depth of the lunar bedrock \cite{Ref:French1991lunar,Ref:Grimm2018new} and recent discoveries of subsurface water in the lunar regolith,\cite{Ref:Honniball2020molecular} the conductive element on the lunar surface experiences an amplified phase-shifted response to the incident wave, 
which could dramatically affects the antenna’s capabilities due to uncertainties in the propagation path \cite{Ref:Mo2015simulations}.

The FARSIDE mission intends to use a lunar satellite with a beacon, as a known source to calibrate the effect of the lunar regolith and bedrock interactions. 
In contrast, LCRT's feed is shielded from the lunar regolith and bedrock by its 350~m-diameter reflector. 

It has been shown in multiple studies in radio astronomy that both LNSD (Large Number Small Diameter, like sparse array) and SNLD (Small Number Large Diameter, like LCRT) options are capable of meeting the scientific requirements \cite{Ref:Lazio16_KISS,Ref:Schilizzi2007preliminary}.
But, during operations, LCRT consolidates the sensitive equipment that needs to be protected from the harsh lunar environment:
\begin{enumerate}[leftmargin=*,label=(\alph*)]
    \item Every antenna in the sparse array has to be thermally regulated and powered. 
    For LCRT, only the single feed needs to be thermally regulated and powered, which is a great simplification. %
    LCRT's reflector passively maintains its shape during nominal operations.  
    \item The data from every antenna has to be transported to a central hub, either using thermally-shielded and micrometeorite-resistant wires or using some lunar surface communication. In LCRT, the data directly appears at the feed, i.e. the data transport is happening in analog sense due to the design of the reflector. 
\end{enumerate}

\subsection{Satellite Concepts}

\textit{Lunar-orbiting mission concepts} like LORAE\cite{Ref:Burns90lunar} and DARE\cite{Ref:Burns11_DARE} 
experience rapid thermal cycles while orbiting the Moon, which will increase the system noise and cause performance-degradation. 
In contrast, the LCRT only operates during the lunar nights ($\approx 14$ Earth days) when the entire system is in thermal equilibrium. 
Recently, China’s Hongmeng project \cite{Ref:Hongmeng} plans to send an array of 9 microsatellites in approx 300~km altitude lunar orbits, as shown in Fig.~\ref{fig:Chinese_Hongmeng}. 
The main issue with all lunar-orbiting mission concepts is that the time spent in the radio quiet zone is quite limited ($\approx$20\% per orbit \cite{Ref:Bandyopadhyay2018_LCRT}), hence these missions need to be aleast 4--5 times more time to collect the same amount of data as a telescope on the lunar surface. 

\textit{Mission concepts at the Earth-Moon L2 Lagrange point} like ALFA\cite{Ref:Jones98astronomical}, FIRST\cite{Ref:Bergman09first}, and OLFAR\cite{Ref:Rajan16space} 
are not shielded by the Moon from radio noise generated by Earth-orbiting satellites \cite{Ref:Bandyopadhyay2018_LCRT}.
The main issue with all satellite-based concepts is that it is extremely difficult, if not impossible, to shield the satellite's omnidirectional antenna from the strong noise sources near the galactic center (Sec.~\ref{sec:Galactic_Foreground_Noise}) and the even stronger noise sources inside the Solar System (Sun,\cite{Ref:Gopalswamy2004recent,Ref:Alibay2017_SunRISE} Jupiter\cite{Ref:Burke55,Ref:Franklin56}).
Therefore, single dipole measurements by the WAVES instrument on the WIND spacecraft\cite{Ref:Kaiser1996_Wind} and the S/WAVES instrument on the STEREO mission\cite{Ref:Bougeret2008_STEREO} have no sensitivity to astronomical sources outside of the solar system.
Construction and deployment of directional antenna of the size of LCRT onboard a satellite is extremely difficult, and has not yet been proposed. 

Thus, LCRT has significant advantages over competing mission concepts.
In what follows, we present a cost- and mass-effective strategy for building LCRT on the Moon.

\chapter{Lunar Crater Selection \label{sec:lunar_crater_selection}}	

\begin{figure}[!h]
\centering
\includegraphics[width=\textwidth]{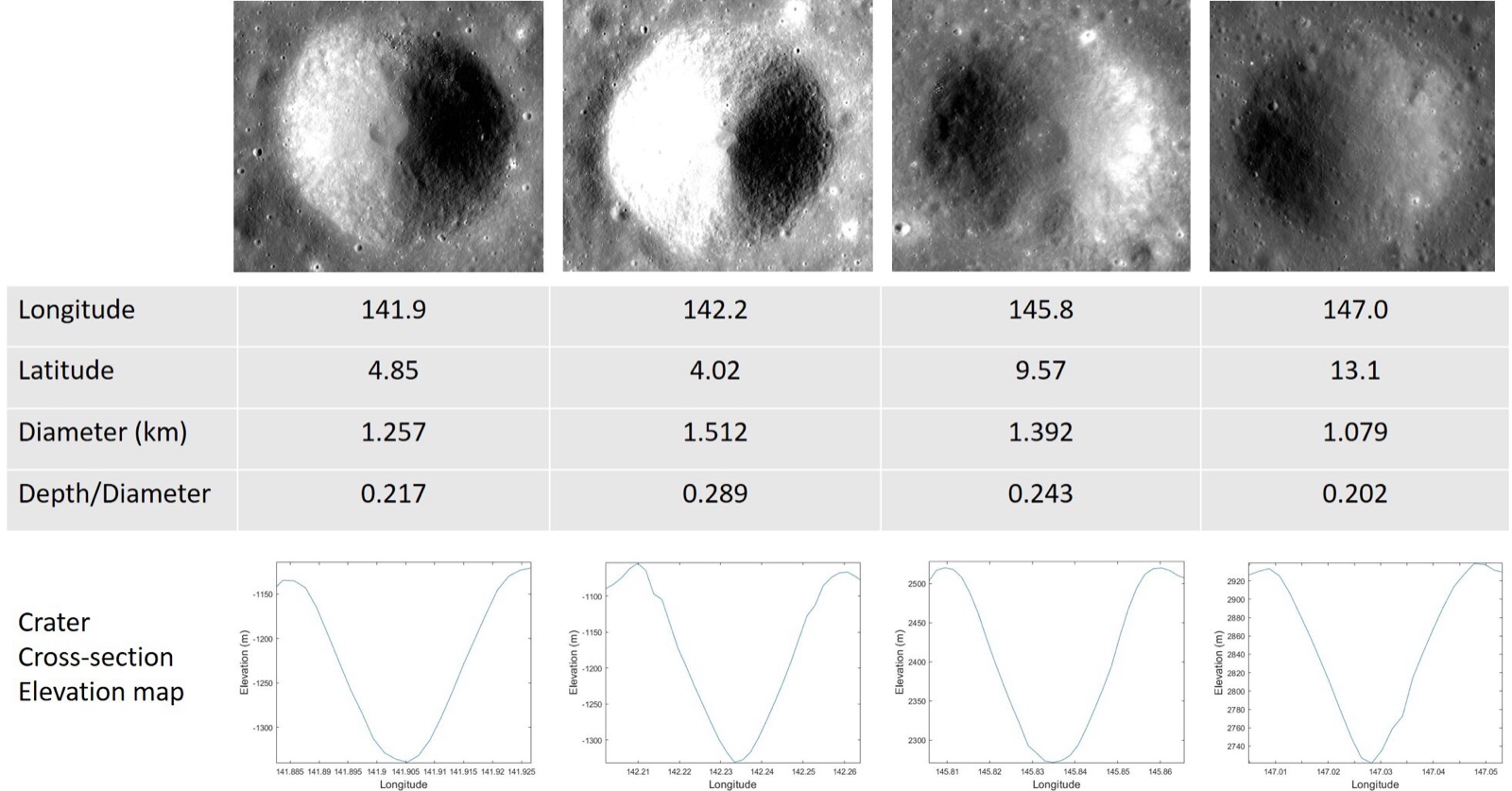}
\caption{Four potential lunar-craters for LCRT}
\label{fig:Sample_craters_table}
\end{figure}

The Lunar Reconnaissance Orbiter (LRO) mission has generated high-resolution imagery of the Moon.
The LRO Camera crater database~\cite{Ref:Robbins2019} is the most comprehensive list of lunar impact craters, and contains information on crater location, diameter, ellipticity, etc. for >2 million craters larger than 1 km in diameter. There are over 800,000 craters in the 1--2 km diameter range that are excellent candidate craters for LCRT. See examples in Fig.~\ref{fig:Sample_craters_table}.

\begin{figure}[!h]
     \centering
     \begin{subfigure}[b]{0.6\textwidth}
        \centering
        \includegraphics[trim={380.5 0 142.7 0},clip,width=\textwidth]{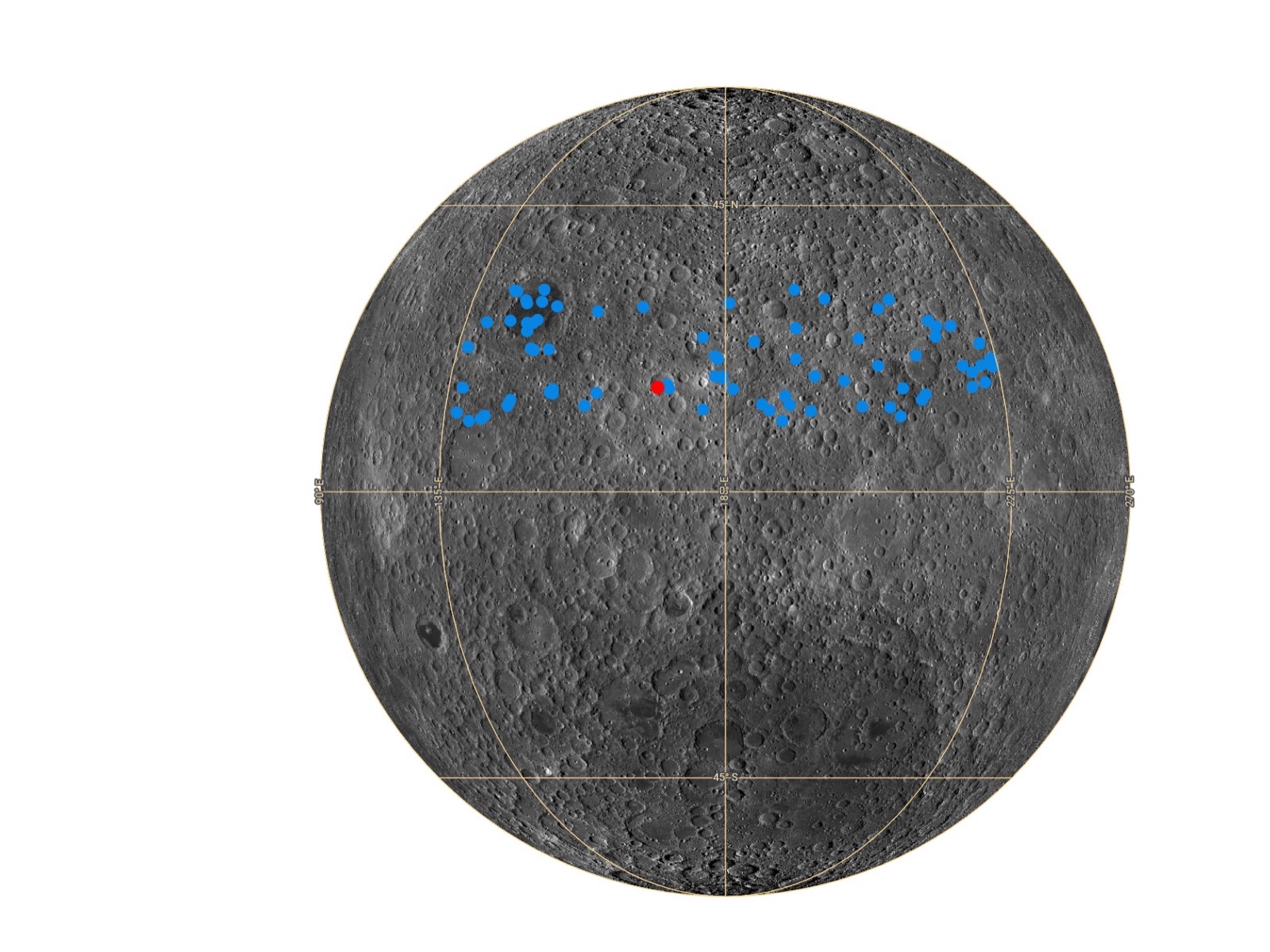}
    	\caption{A number of candidate craters}
    	\label{fig:Farside_craters_location}
     \end{subfigure}
     \hfill
     \begin{subfigure}[b]{0.45\textwidth}
         \centering
         \includegraphics[width=\textwidth]{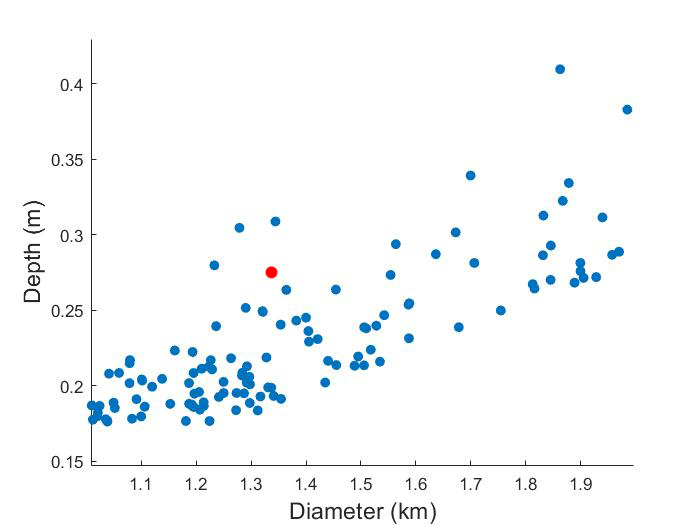}
    	\caption{Candidate craters' depth vs diameter}
    	\label{fig:Farside_craters_depth_diameter}
     \end{subfigure}
     \hfill
     \begin{subfigure}[b]{0.45\textwidth}
         \centering
         \includegraphics[width=\textwidth]{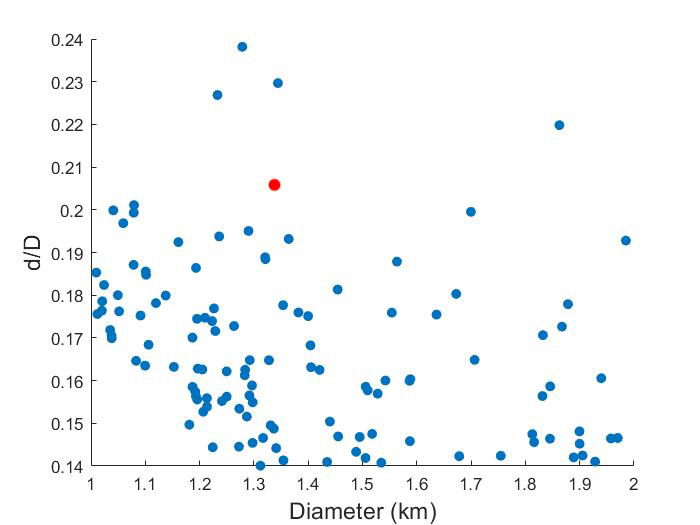}
    	\caption{Candidate craters' depth-to-diameter ratio (d/D) vs diameter}
    	\label{fig:Farside_craters_d_by_D_diameter}
     \end{subfigure}
	\caption{Candidate craters}
	\label{fig:Farside_craters}
\end{figure}

Given the updated size of the LCRT reflector mesh (350 m diameter), a new set of craters with suitable characteristics was selected. The Robbins crater database \cite{Ref:Robbins2019} is the most comprehensive list of lunar impact craters, and contains information on crater location, diameter, ellipticity, etc. for ~2 million craters larger than ~1 km in diameter. We first trimmed down the list of craters in the database based on crater location, diameter, and ellipticity. 
The requirements on the crater are: 
\begin{itemize}
    \item Crater diameter $\leq$ 1.6~km
    \item Location on farside between $135^{\circ}$ and $225^{\circ}$ E longitude and $10^{\circ}$ and $30^{\circ}$ N latitude.
    \item Minimum crater depth of 175 m, so that both reflector and feed are suspended inside the crater. 
    \item Crater ellipticity $\leq$ 1.1 (i.e., major axis $\le$ 10\% larger than minor axis). The ellipticity restriction is to ensure that the selected crater is symmetric and has a uniform circular shape.
    
    \item Relatively few boulders or outcrops, that could cause difficulty while deploying the reflector
    \item Complete crater rim for uniform deployment of lift wires and anchors along all directions. 
    \item Level surface in the crater floor for landing site, at least 50-100 m in size.
\end{itemize}

The next step was to create local area elevation maps for each of the craters in the trimmed down list. We did this using the SELENE-LOLA Digital Elevation Model \cite{Ref:Barker2016}, which is a publicly available product at the Planetary Data System (PDS) with up to 512 pixels per degree ($\sim$50-60 m/pixel) resolution. We further trimmed down the list of craters by extracting two elevation profiles for each crater (one running E-W and one N-S) using the local area DEMs, and excluding craters in which the crater rim elevation changes by $\ge$ 30 m in each profile. This was to ensure that the final crater has a relatively level rim. Next, we calculated depth for each crater by subtracting the crater floor elevation from the crater rim elevation for each profile, and averaging the two values. We then excluded craters with depth less than 175 m (the necessary height to suspend the receiver feed above the reflector). At this point the number of craters that fit all of these criteria was on the order of $\sim$100, as shown in Fig.~\ref{fig:Farside_craters}, and trimming down this list further to find only the most suitable craters required visual inspection of images from the Lunar Reconnaissance Orbiter Camera (LROC).

Additional criteria for final crater selection included having a relatively flat ($\le$ 10° slope) landing site in the crater floor at least 50-100 m in size and having relatively few boulders ($\ge$ 1-2 m) on both the crater floor and rim. Both of these criteria are important for landing and deployment/anchoring purposes. Using the LROC Quickmap tool \cite{Ref:LROC_Quickmap}, we analyzed high resolution ($\sim$1-2 m/pixel) LROC Narrow Angle Camera (NAC) images of each of the remaining craters. Craters with degraded rims, without flat landing areas in the floor, or that were excessively rocky were quickly dismissed. After visual inspection of each of the craters, the list of most suitable craters was trimmed down to $\sim$10. 

The final selected crater is located at $170.05^{\circ}$E $14.94^{\circ}$N, has a diameter of 1.33~km, and has a depth of 275~m. It was selected due to its favorable location, large flat crater floor, and relative lack of exposed boulders on the crater rim.

\begin{figure}[!h]
	\centering
	\includegraphics[width=0.9\textwidth]{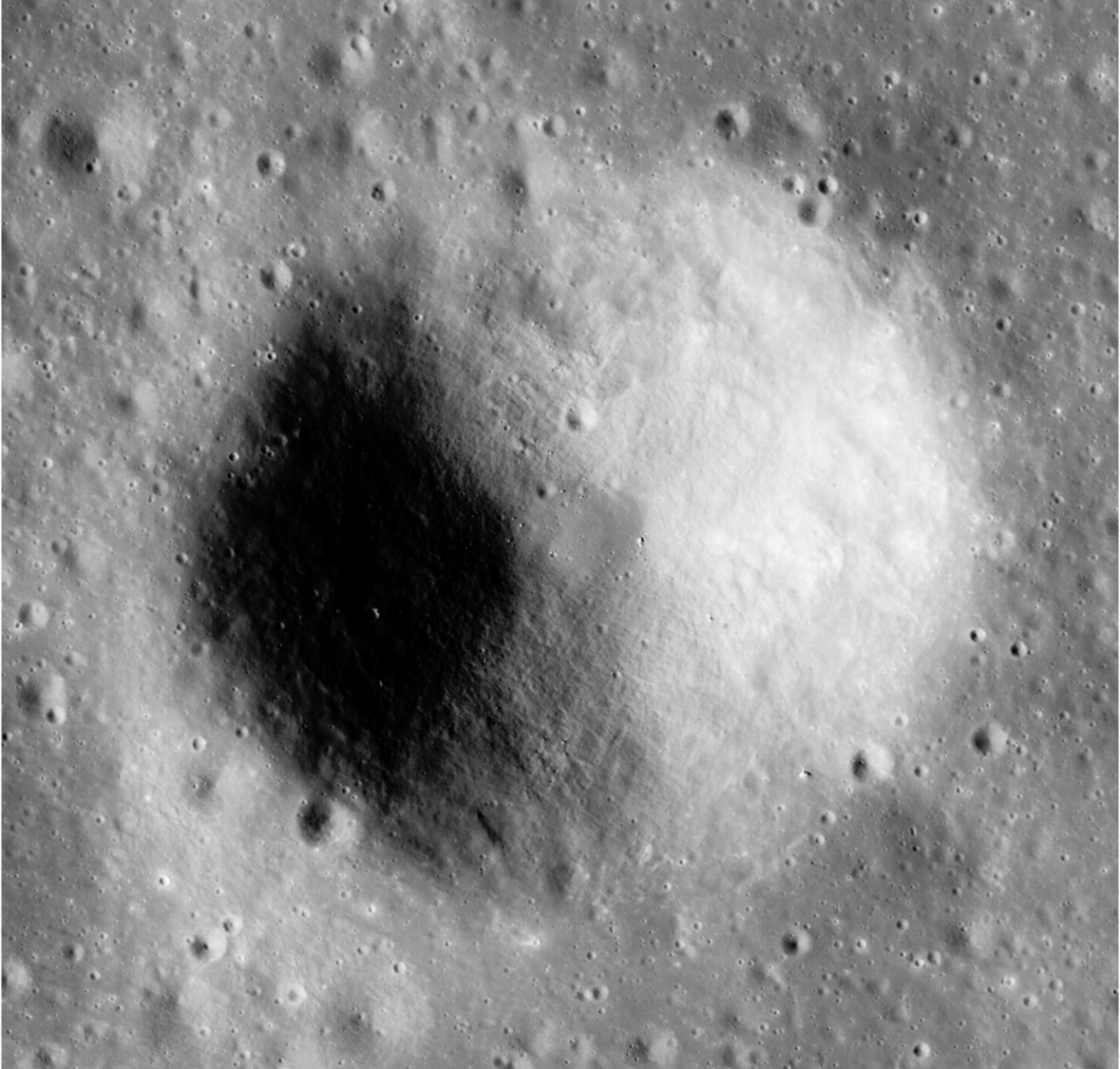}
	\caption{LROC NAC image of LCRT’s selected crater with Digital Elevation Model (DEM) resolution of $1$~meter/pixel}
	\label{fig:Selected_crater_LROC_NAC}
\end{figure}

\section{LCRT's Selected Crater \label{sec:LCRT_selected_crater}}

The best crater is shown in Fig.~\ref{fig:Selected_crater_LROC_NAC}  and it has the following parameters:
    \begin{itemize}
        \item Location:  $14.93497^{\circ}$N Latitude, $170.05050^{\circ}$E Longitude
        \item Diameter: $1.33$ Km
        \item Depth: $275$ m
        \item Depth to diameter (d/D) ratio: $0.205$
        \item Digital Elevation Model (DEM) resolution: $1$~meter/pixel\footnote{LRO spacecraft specifically took images of this crater for LCRT project.}
    \end{itemize}

\begin{figure}[!h]
	\centering
	\includegraphics[width=\textwidth]{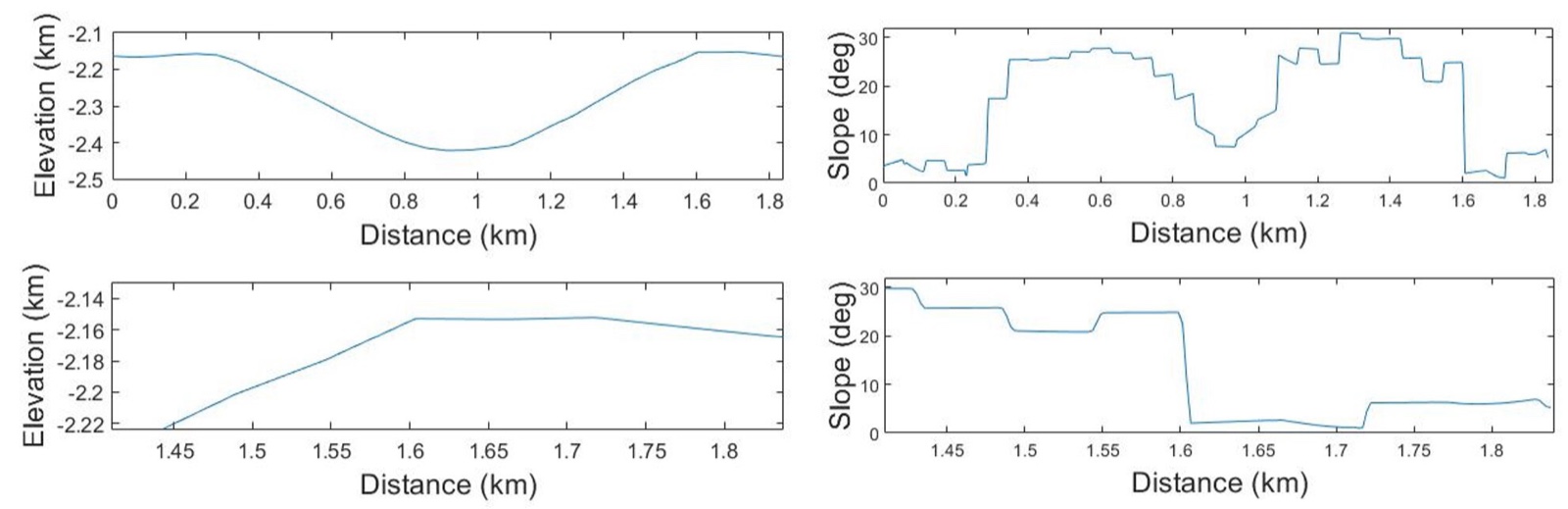}
	\caption{Elevation and Slope profiles of LCRT’s selected crater}
	\label{fig:Selected_crater_Slopes}
\end{figure}

This crater has a high d/D ratio, with a relatively small diameter.
Such a high d/D ratio is usually seen in much larger craters~\cite{Ref:Robbins2019}. 
Additionally, this crater has a flat and continuous rim, uniform circular shape, uniform crater walls on all directions, and no boulders or outcrops. 
The slope of the crater shown in Fig.~\ref{fig:Selected_crater_Slopes}, both inside and outside was analyzed, to confirm that our ConOps is possible within this crater.

\section{Crater Subsurface Properties}

\begin{figure}[!h]
     \centering
     \begin{subfigure}[b]{0.7\textwidth}
         \centering
         \includegraphics[width=\textwidth]{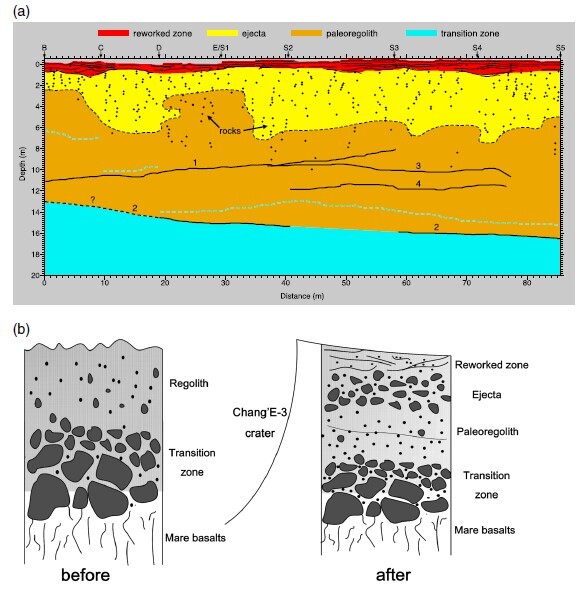}
		\caption{Interpretation of the lunar subsurface near the rim of a $\sim$450 m crater at the Chang'e 3 landing site from Lunar Penetrating Radar data (500 Mhz). The top $\sim$0.5--1 m consists of a ``reworked zone'' that is fine-grained and rock-poor. Figure from \cite{Ref:Fa2015regolith}}
		\label{fig:Selected_crater_subsurface}
     \end{subfigure}
     \hfill
     \begin{subfigure}[b]{0.45\textwidth}
         \centering
         \includegraphics[width=\textwidth]{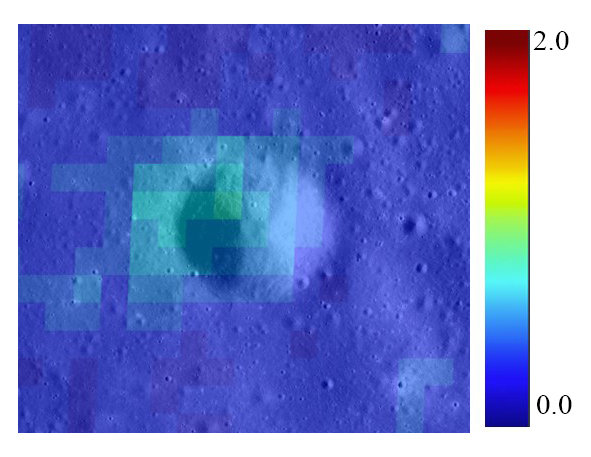}
		\caption{LRO Diviner Rock Abundance Map (\%) for LCRT’s selected crater}
		\label{fig:Selected_crater_rock}
     \end{subfigure}
     \hfill
     \begin{subfigure}[b]{0.45\textwidth}
         \centering
         \includegraphics[width=\textwidth]{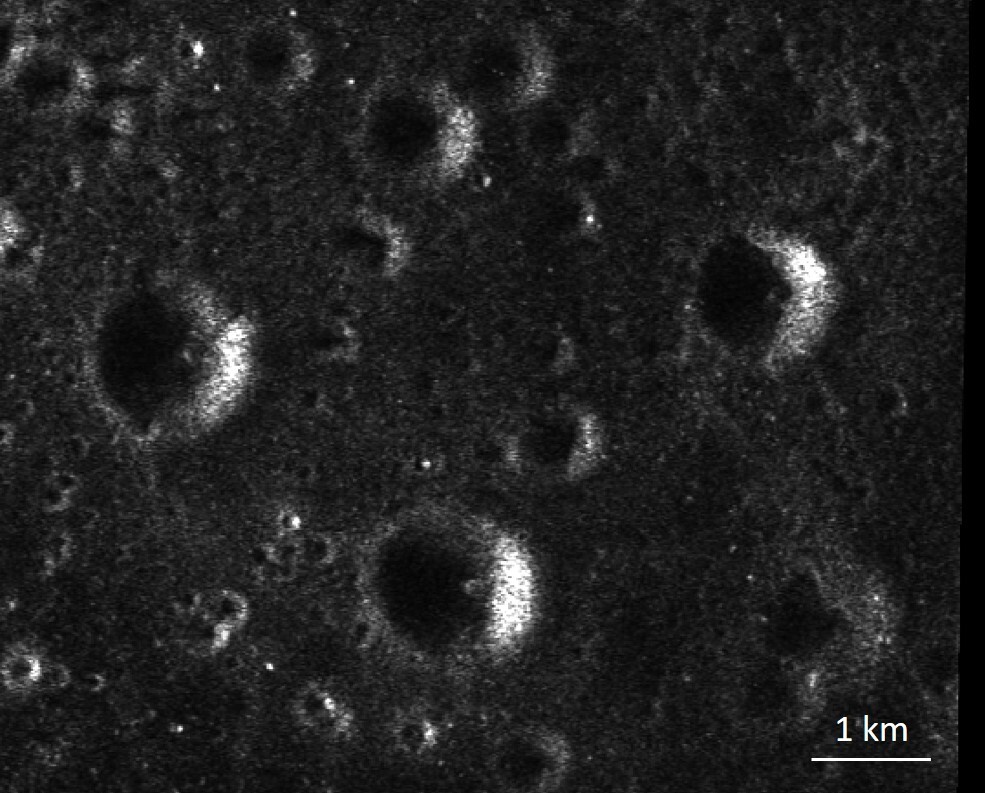}
		\caption{LRO Mini-RF S-band backscatter image showing a number of craters with similar size and geologic setting as LCRT’s selected crater.}
		\label{fig:Selected_crater_RF}
     \end{subfigure}
        \caption{Subsurface properties of selected crater}
\end{figure}

The surface and subsurface physical properties of the regolith at the crater rim are important to understand as well, as the presence of a large number of obstacles (i.e., large rocks) could affect the anchoring of LCRT. The best subsurface measurements from the rim of a lunar crater come from the Chang’e 3 mission, which landed beside a $\sim$450 m crater in 2015 and included a rover with a Lunar Penetrating Radar (LPR) instrument \cite{Ref:Fa2015regolith}. 
Data from the LPR (at 500 Mhz) showed that the top $\sim$0.5-1 m of the regolith at the crater rim consists of a ``reworked zone'' that is relatively fine-grained and rock-poor (Fig.~\ref{fig:Selected_crater_subsurface}). We expect the near-subsurface at the rim of our selected crater to show similar physical properties, however we make use of additional orbital datasets in order to provide more confidence in this assertion. 

Data from the Diviner Lunar Radiometer and Mini-RF instruments onboard LRO provide additional context for surface/near-subsurface physical properties. Rock Abundance (RA) maps from Diviner \cite{Ref:Bandfield2011lunar} represent the areal fraction of each pixel that is covered by large (>0.5 m) rocks, and S-band (12.6 cm) radar backscatter maps from Mini-RF can be useful in determining if subsurface scatterers (i.e., rocks) are present \cite{Ref:Cahill2014miniature}. The RA map for our selected crater (Fig.~\ref{fig:Selected_crater_rock}) shows that the crater wall and northwestern crater rim are rockier than surrounding regions. However, even the rockiest regions of the crater show RA values < 1\%, suggesting that there will be few large obstacles for anchoring at the crater rim. Mini-RF unfortunately does not have coverage over our selected crater. However, we show a backscatter image of a nearby area containing a number of similar-sized (1-2 km) craters (Fig.~\ref{fig:Selected_crater_RF}). This image shows the rims of the craters are slightly rocky, but slightly beyond the rim of the craters the regolith appears radar dark, indicating a lack of subsurface scatterers.

\chapter{Concept of Operations (ConOps) and Mission Design \label{sec:Mission-Context}}

In this chapter, we discuss the ConOps for constructing LCRT on the Moon, and the various budgets (mass, power, data, etc.) necessary for this mission. 

\section{ConOps Trade-space for constructing LCRT}

\begin{figure}[!h]
    \centering
    \includegraphics[width=\textwidth]{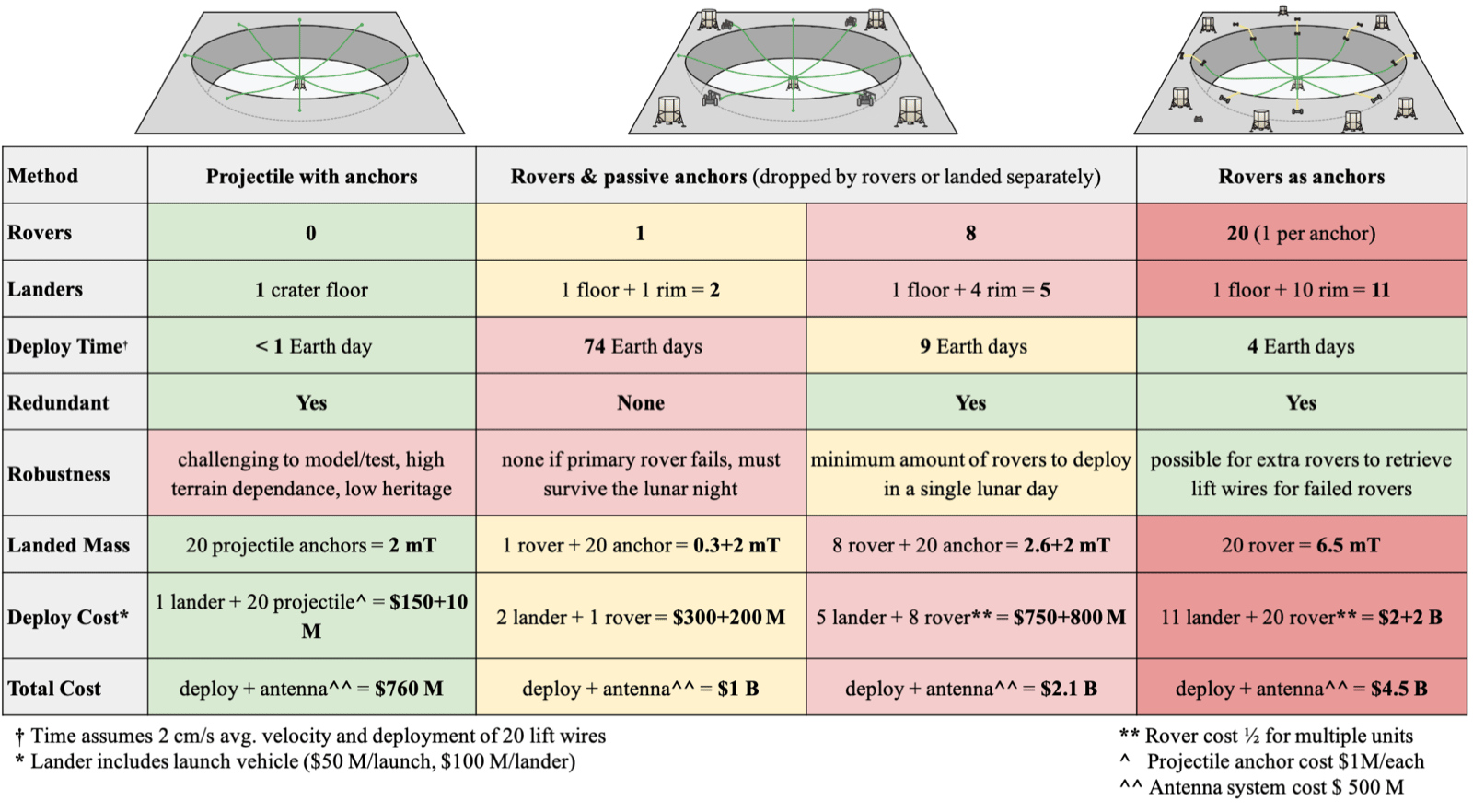}
    \caption{Concept of Operations (ConOPs) Trade-space for 1~km-diameter LCRT (from NIAC Phase 1)
    \newline (\textit{Disclaimer:} The cost information contained in this document is of a budgetary and planning nature and is intended for informational purposes only. It does not constitute a commitment on the part of JPL and/or Caltech.) }
    \label{fig:conops_tradespace}
\end{figure}

A trade-space analysis performed during NIAC Phase~1 for 1~km-diameter LCRT in Fig.~\ref{fig:conops_tradespace} shows that there is a wide variety of alternative ConOPs strategies, ranging from a single lander (moderate-risk mission, costs below \$1~Billion) to multiple landers with rovers (low-risk mission, costs up to \$5~Billion and could be launched with existing present-day technology).
Here we discuss in detail the two broad approaches using projectiles and rovers.

Projectile-based approach (left-most column in Fig.~\ref{fig:conops_tradespace}) involves shooting multiple projectiles from the lander in the crater floor, and these projectile heads would passively anchor into the crater rim (e.g. ARACMO anchor by Tethers Unlimited \cite{Ref:ARACMO_Anchor}).
This is a low-cost/low-mass option using a single lunar lander, with high redundancy (i.e. multiple projectiles will be launched and the best will be chosen for the next stage of deployment). 
This is a medium-risk option, with the potential of reducing the mission cost with one lunar lander. 

\begin{figure}[!h]
\centering
\includegraphics[width=\columnwidth]{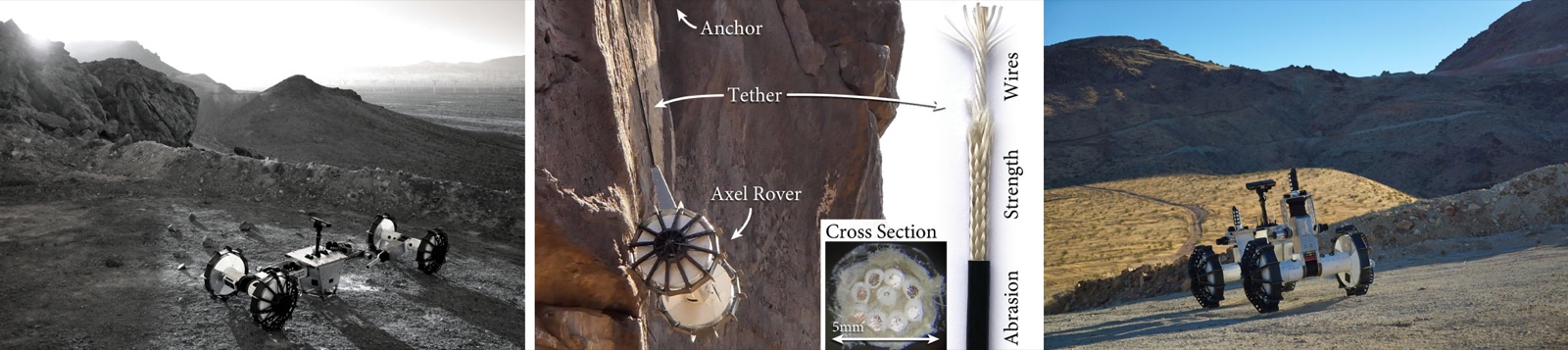}
\caption{Axel and DuAxel rovers are being field-tesed for climbing steep terrains and cliff faces. DuAxel, which leverages twin Axel rovers for 4-wheel driving is shown undocking (left). A single Axel rover descends a vertical surface (middle) supported by DuAxel from above. 
Electromechanical cable used to provide power, communication, and support on steep terrain to the Axel rover. Axel spools tether on board in order to prevent dragging the cable across the surface.}
\label{fig:DuAxel_robots}
\end{figure}

Rover-based approach involves additionally landing one/eight/twenty rovers on the crater rim using single/multiple landers. 
The Axel and DuAxel rovers, shown in Fig.~\ref{fig:DuAxel_robots},  have been advanced over the past two decades and provide a mature solution for egressing down steep, crater walls and could be retro-fitted to fetch lift wires and deploy the LCRT antenna. 
The DuAxel rover system is comprised of twin Axel rovers, which can each detach to explore steep terrains, leaving the remaining Axel (as spare) and Central Module to provide power and coms from the surface to in-crater assets over a supportive electromechanical cable \cite{Ref:Mcgarey2019_DuAxel}.

\begin{figure}[!h]
\centering
\includegraphics[width=\textwidth]{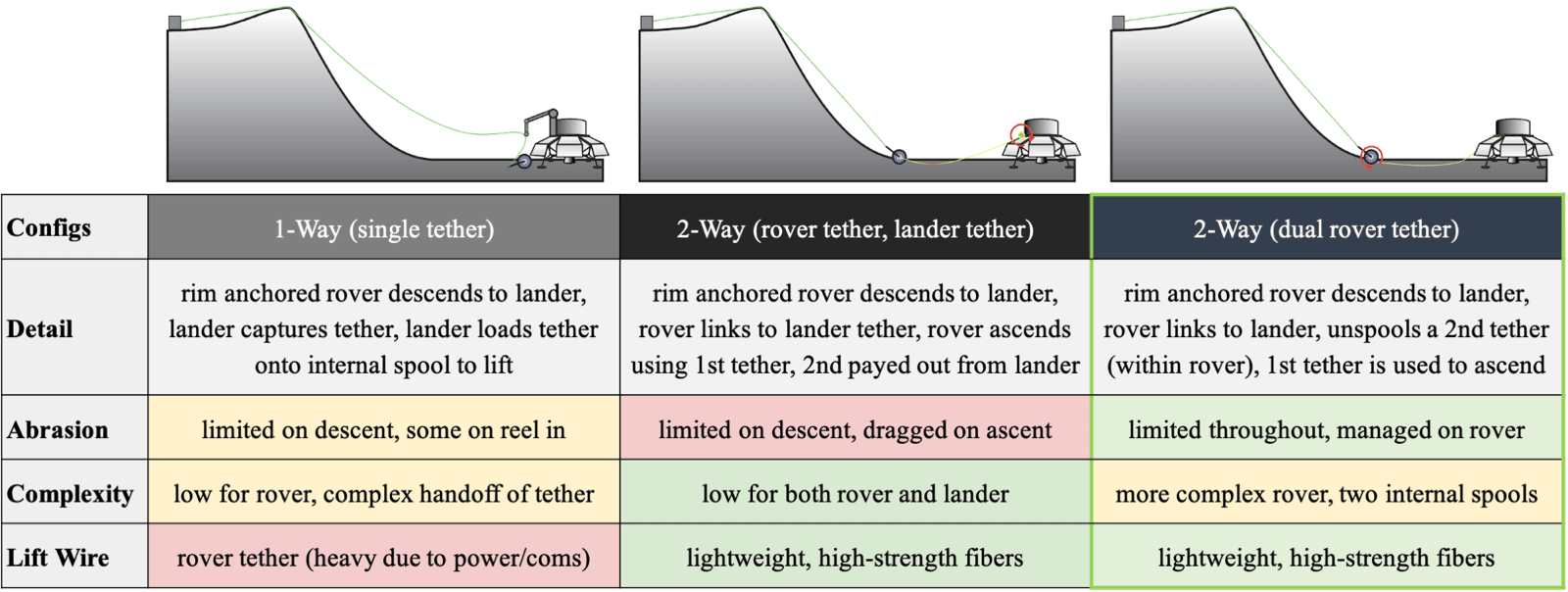} 
\caption{Comparison of different types of tethered rovers}
\label{fig:tethered_rovers}
\end{figure}

In the rover-based ConOps, we assume that a number of DuAxel rovers delivered to the crater rim to aid in deployment. 
Subsequently, groups of DuAxels (quantity shown in Fig.~\ref{fig:conops_tradespace}) deploy single Axel(s) into the crater to retrieve lift wires, which are brought to rim and linked to surface anchors. 
The different options for tethered rovers (like Axel and DuAxel) are shown in Fig.~\ref{fig:tethered_rovers}.
In order to reduce dragging on both the rover tether and lift wire a dual spool system is preferred. 

The 20 rover option is the highest-cost/lowest-risk option where all the rovers act as anchors. 
Moreover, the high-TRL DuAxel rovers \cite{Ref:Nesnas12axel,Ref:Mcgarey2019_DuAxel} do not need to survive the lunar night, which is not within their current capabilities. 
The single rover option will require some form of thermal management (e.g. the lunar lander could serve as a thermal cocoon for the rover during the lunar night). 
Both the one/eight rover options will require anchoring techniques that are compatible with the rover, proper scheduling of lift-wire carrying trips to ensure adequate visibility of the terrain during the lunar day and adequate margin to reach safe area before nightfall (as discussed in Section~\ref{sec:multi-rover-scheduling}), and lunar-night survivable rover designs.  
But multiple lunar landers will increase the mission cost. 

We selected the projectile-based anchor and lift wires deployment over the rover-based deployment options in the Concept of Operations (ConOps) trade-space in Fig.~\ref{fig:conops_tradespace} because: 

\begin{itemize}
\item During NIAC Phase 2, we reduced LCRT's diameter to 350~m-diameter.
The reduced size of the lunar crater (diameter $<$1.6~km) is already within the range of existing projectile-based deployment mechanisms, as shown in Section~\ref{sec:Lit_survey_projectiles}.

\item Realistic simulations with rover travel times in Section~\ref{sec:multi-rover-scheduling} showed that either multiple ($\geq$8) rovers are necessary to construct LCRT during one lunar day (thereby increasing cost); or the rovers have to survive lunar night (thereby increasing technology challenges in rover design). 

\item Projectile-based deployment needs only one lunar lander in the center of the crater. Whereas rover-based deployments need at least one more lander on the lunar crater rim, thereby increasing mission cost and complexity. 

\end{itemize}

Hence, the projectile-based anchor and lift wires deployment is the best strategy for constructing LCRT. Further technology details are given in Chapter~\ref{ch:Anchor_and_Deployment}.  
We recognize that this approach is a high-risk high-reward option, hence we plan to mitigate these risks by doing the following:
\begin{itemize}
\item In Section~\ref{sec:Redundancy_to_Failures}, we show that the deployment scheme is robust to at least 1 lift wire deployment failure. 

\item Over this decade, we plant to mature this technology to TRL~6 using the Commercial Lunar Payload Services (CLPS) program.
\end{itemize}

\section{ConOps using Projectile-based approach}

\begin{figure}[!h]
  \centering
    \includegraphics[width=1\textwidth]{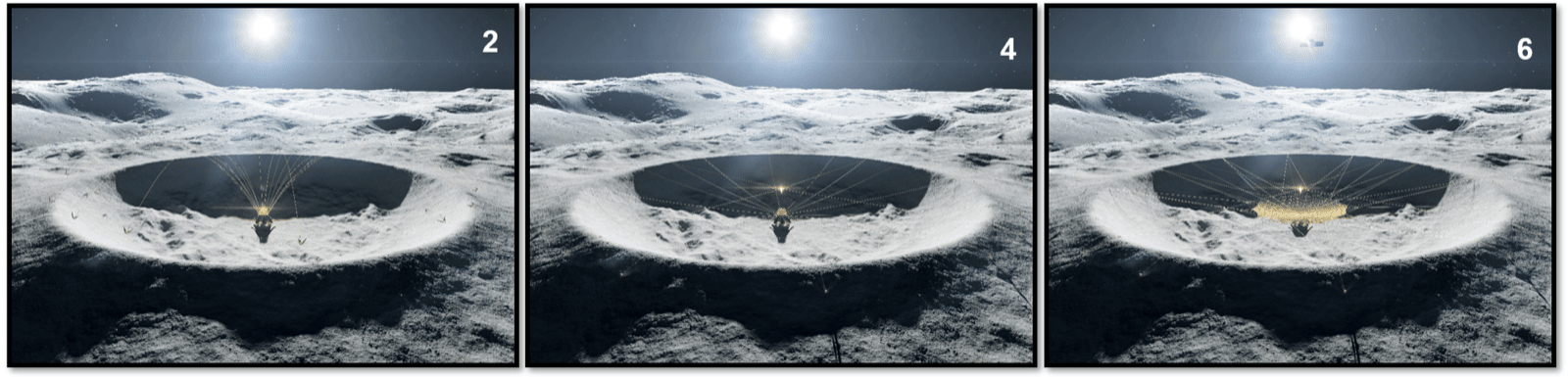}
    \caption{ConOps for building LCRT, shows Phases (2), (4) and (6)}
    \label{fig:Conops-image}
\end{figure}

LCRT will be deployed on the surface of the Moon in a series of six steps outlined in Fig.~\ref{fig:Conops-image}.\footnote{See deployment video here: \url{https://youtu.be/MDYkL0krPmw?t=495}}

\begin{enumerate}
    \item A single lunar lander lands at the center of the chosen crater, carrying all the components necessary for building LCRT. See potential lunar landers in Section~\ref{sec:Potential_Lunar_Landers}, LCRT's mass and volume budget in Section~\ref{sec:Mass_Volume_Budget}, and launch configuration CAD designs in Section~\ref{sec:Launch_Config}.
    \item Sixteen projectile anchors are fired in pairs from the lunar lander using a compressed gas system. Twelve of these are for the reflector and four for the feed. The design of these anchors and projectile deployment mechanism are discussed in Sections~\ref{sec:Anchoring} and \ref{sec:Deployment} respectively. 
    \item Once all the anchors have landed on the rim of the crater, the lander slowly starts reeling in each lift wire connected to anchor until they have dug into the regolith and anchored to a point where they can support the necessary loads. 
    \item Active, motorized pulley systems are reeled out along the length of the feed anchor lines. The feed along with receiver electronics is then lifted above the lander by a distance of 175~m to position it at the focus of the reflector. 
    \item Similar active pulley systems are used to unfurl the stowed reflector along twelve radially symmetric anchor lines into a 350~m diameter paraboloid shape. These active pulley systems, deployment and robustness to failures are discussed in Section~\ref{sec:Active_Pulley}.
    \item The telescope is calibrated using on-board metrology systems, and an orbital beacon satellite to commission it for science operations. An electrical cable running from the lander to the feed supplies power and relays digitized data from the receiver. The power and data budgets are shown in Sections~\ref{sec:Power_Budget} and \ref{sec:Data_Budget} respectively.
\end{enumerate}
Note that all the above steps are completed during one lunar day, after which, the telescope has no moving parts. 
Science operations are only carried out during the lunar night, when the temperature is relatively stable (varying within $100\pm10$~K).

\newpage
\section{Mass and Volume Budget \label{sec:Mass_Volume_Budget}}

\begin{figure}[!h]
     \centering
     \begin{subfigure}[b]{0.48\textwidth}
         \centering
	    \includegraphics[width=\textwidth]{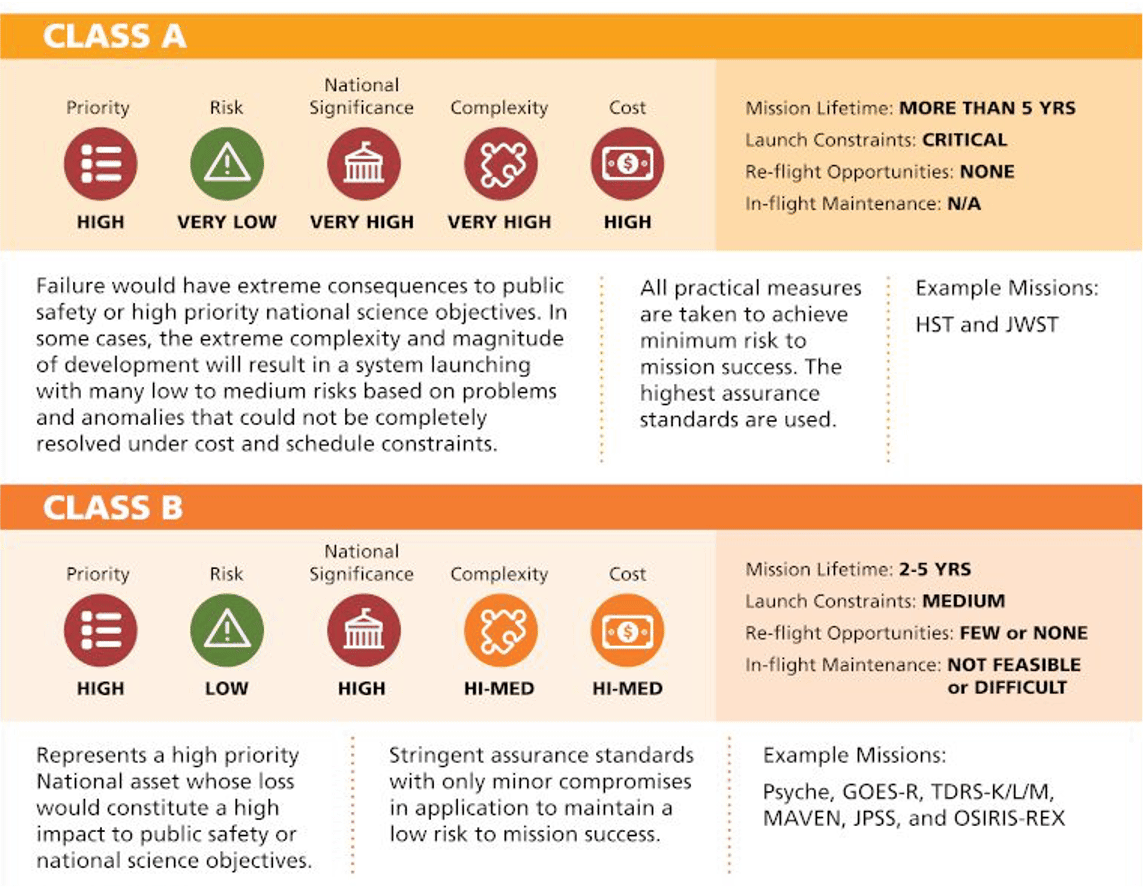}
    	\caption{NASA Risk Classification of Class A and Class B missions \cite{Ref:NASA_Risk_Classification}}
	    \label{fig:Class_AB}
     \end{subfigure}
     \hfill
     \begin{subfigure}[b]{0.48\textwidth}
         \centering
	    \includegraphics[width=\textwidth]{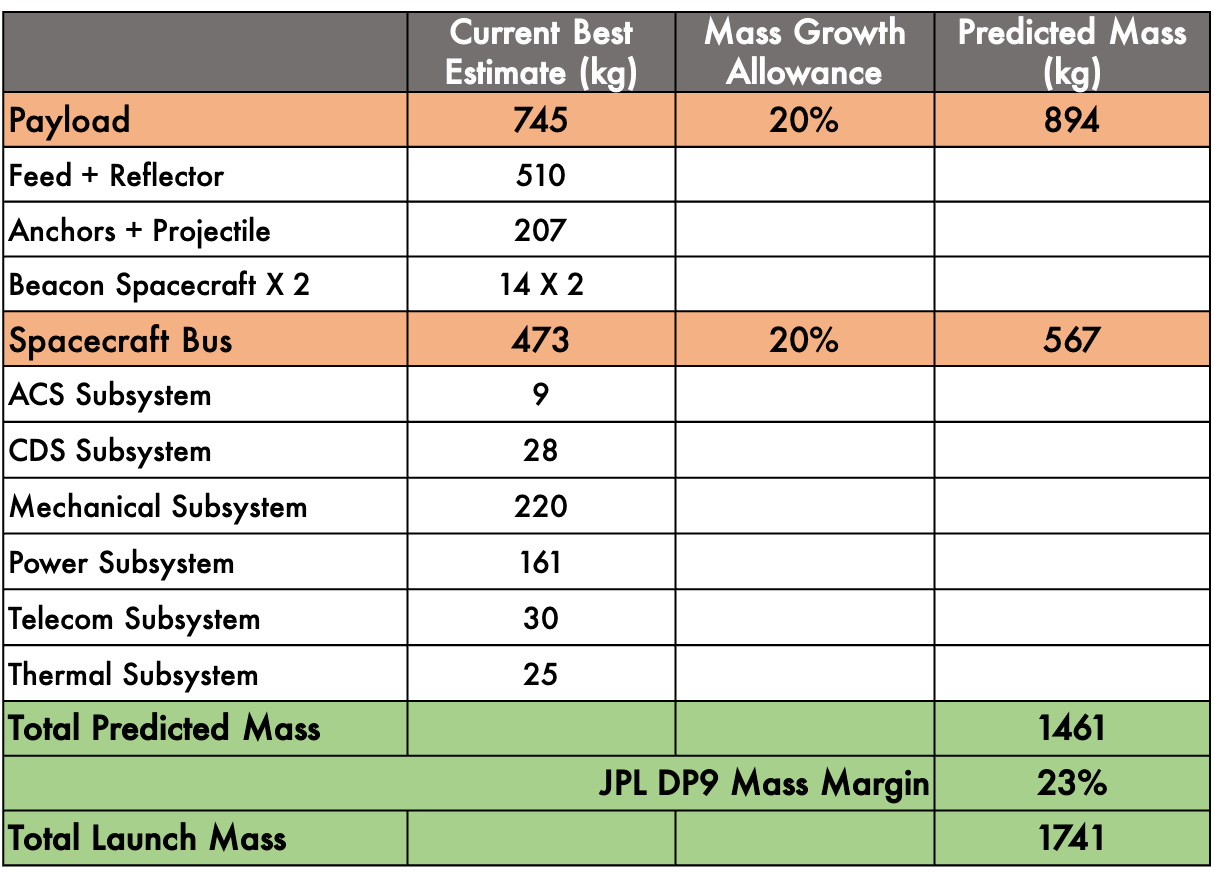}
    	\caption{Summary of the Mass Budget}
	    \label{fig:Mass_Budget_brief}
     \end{subfigure}
        \caption{Risk and Mass Budget Summary}
\end{figure}

We believe LCRT will be a Class A or Class B mission, as shown in Fig~\ref{fig:Class_AB}, hence we have added sufficient margins in all the budgets. 

\begin{figure}[!h]
  \centering
    \includegraphics[width=1\textwidth]{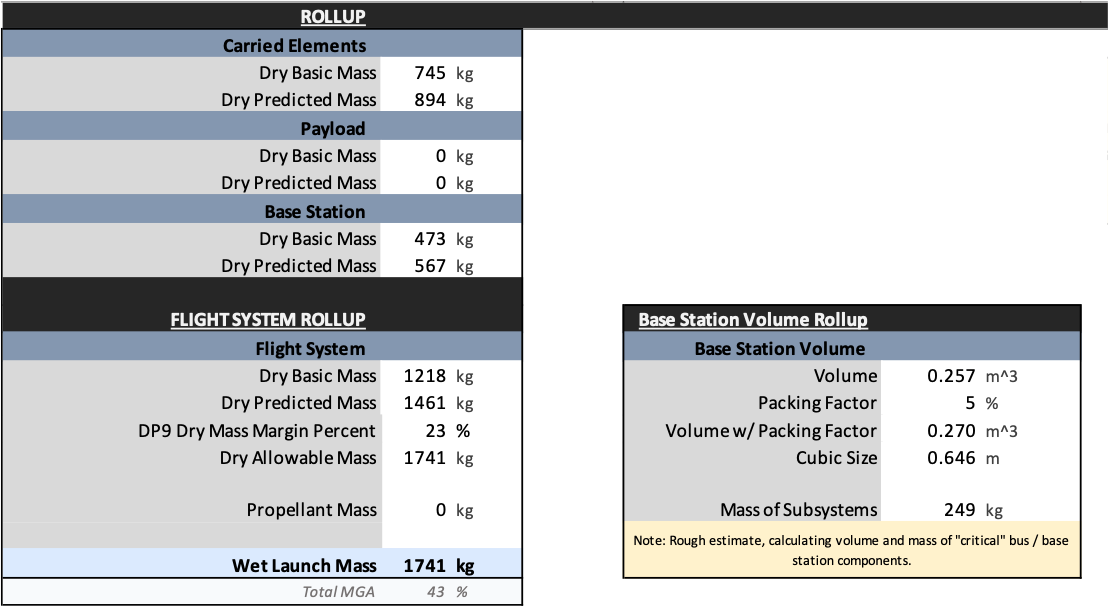}
    \caption{Detailed Mass Budget (Part 1): Cumulative Mass and Volume budget}
    \label{fig:Mass_Budget_detailed_part1}
\end{figure}

\begin{landscape}

\begin{figure}[!h]
  \centering
    \includegraphics[width=1.4\textwidth]{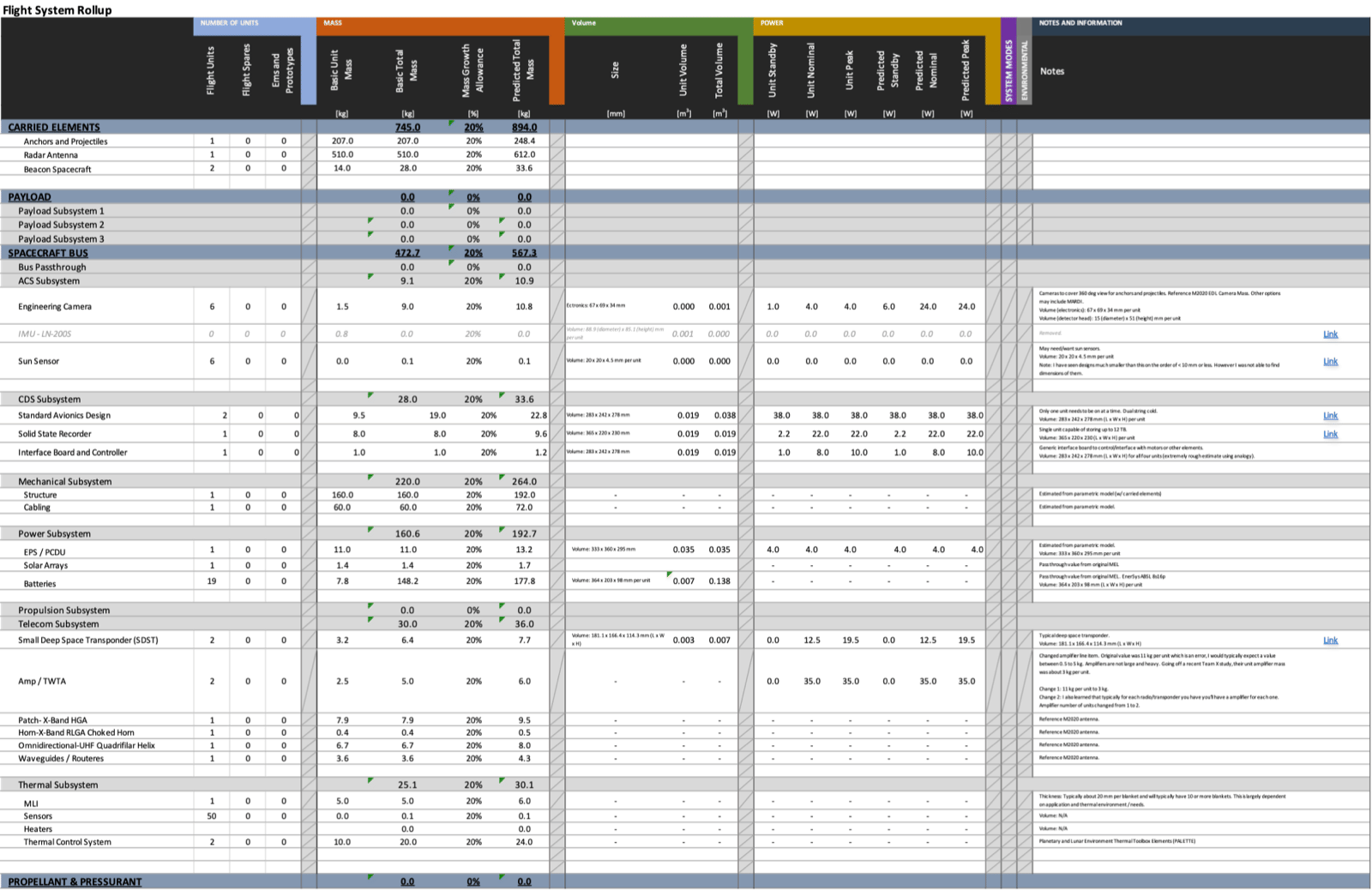}
    \caption{Detailed Mass Budget (Part 2): Spacecraft Bus}
    \label{fig:Mass_Budget_detailed}
\end{figure}

\end{landscape}

\begin{figure}[!h]
  \centering
    \includegraphics[width=1\textwidth]{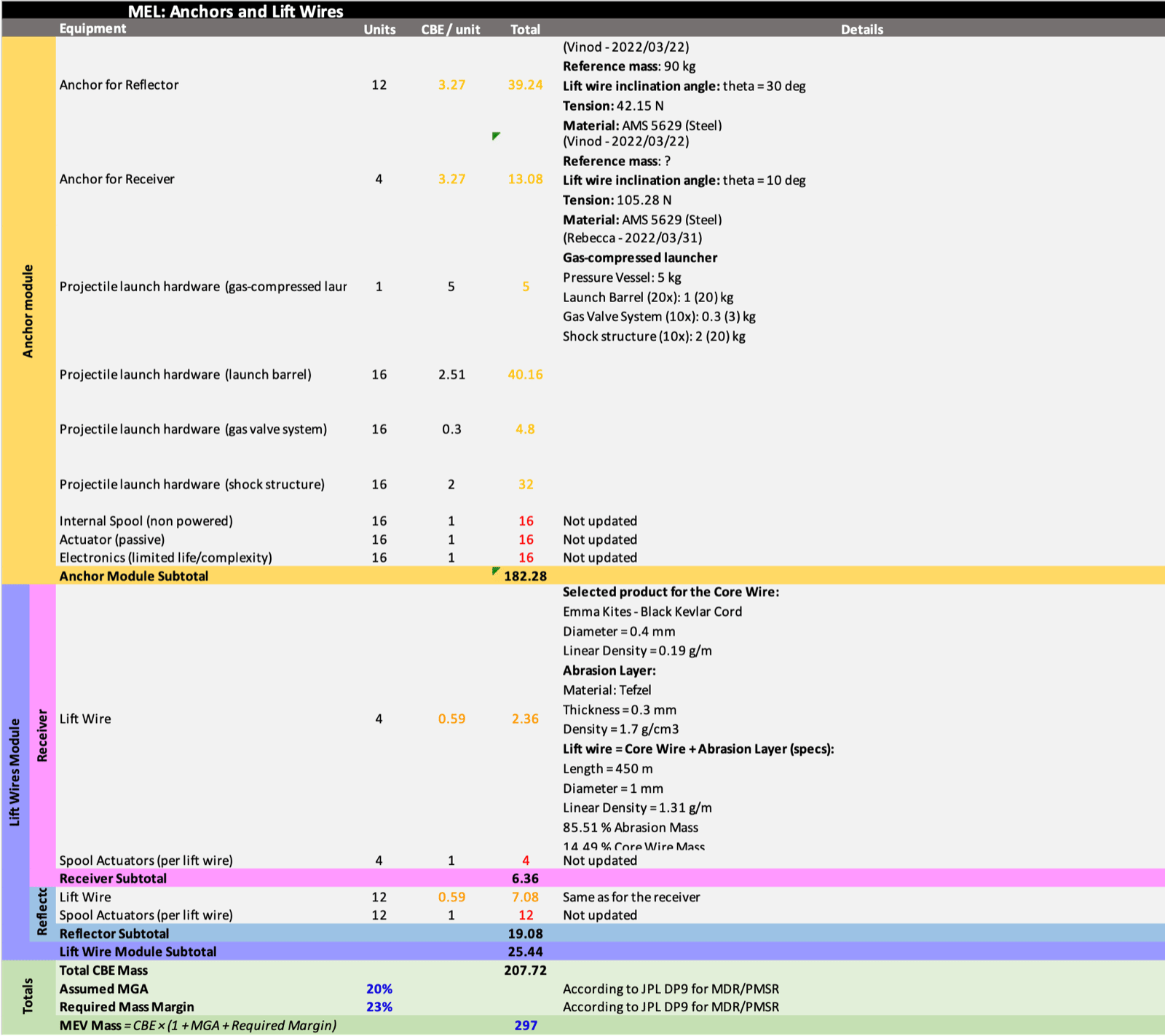}
    \caption{Detailed Mass Budget (Part 3): Anchors, Lift Wire and Deployment System}
    \label{fig:Mass_Budget_detailed_part3}
\end{figure}

\begin{figure}[!h]
  \centering
    \includegraphics[width=1\textwidth]{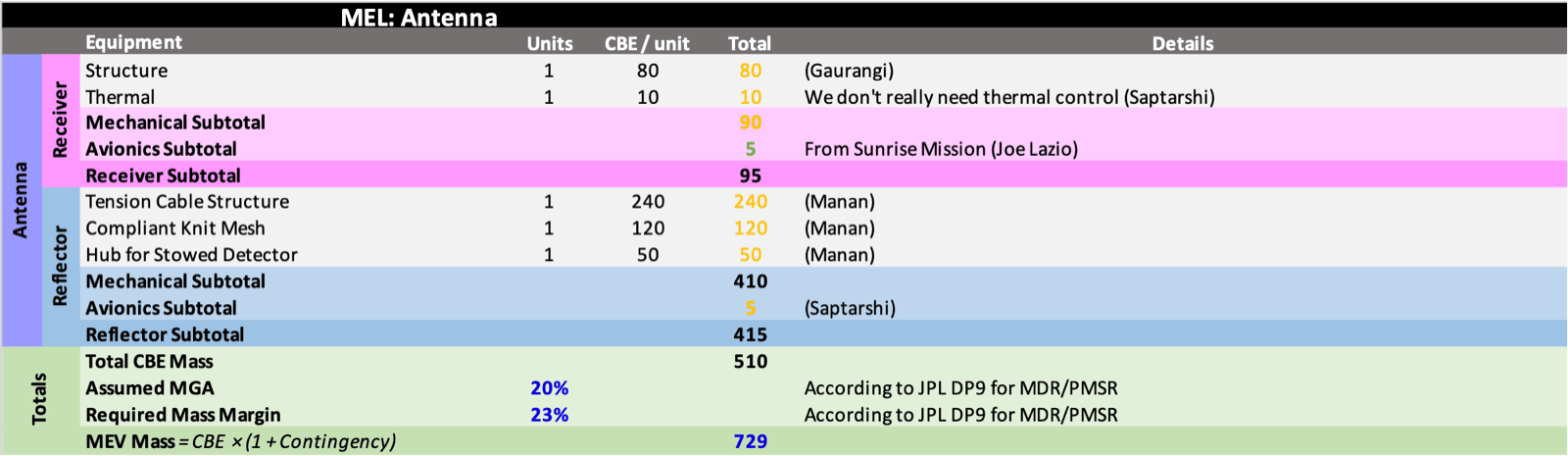}
    \caption{Detailed Mass Budget (Part 4): Reflector and Feed}
    \label{fig:Mass_Budget_detailed_part4}
\end{figure}

Fig.~\ref{fig:Mass_Budget_brief} shows a summary of the Mass Budget and Fig~\ref{fig:Mass_Budget_detailed_part1}--\ref{fig:Mass_Budget_detailed_part4} shows all the details. 
A 43\% mass margin needs to be maintained at this stage of conceptual design, as per NASA and JPL rules. 

\newpage
\section{Launch Configuration \label{sec:Launch_Config}}

\begin{figure}[!h]
     \centering
     \begin{subfigure}[b]{0.48\textwidth}
          \centering
    	\includegraphics[width=\textwidth]{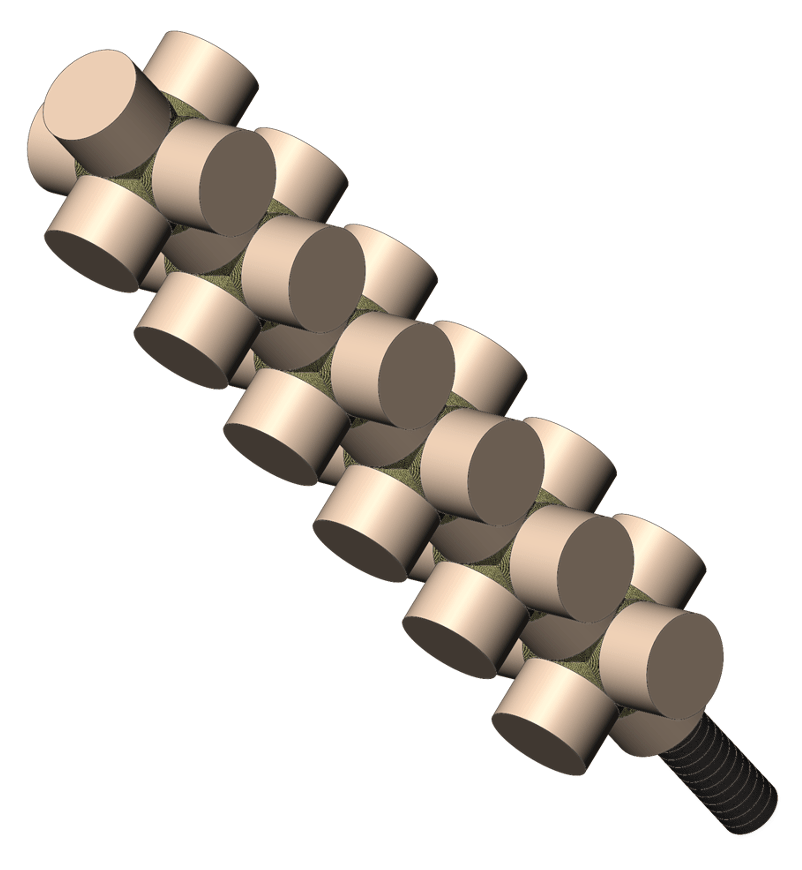}
    	\caption{LCRT feed antenna in stowed configuration.}
    	\label{Fig.StowedFeed}
     \end{subfigure}
     \hfill
     \begin{subfigure}[b]{0.48\textwidth}
         \centering
   		 \includegraphics[width=\textwidth]{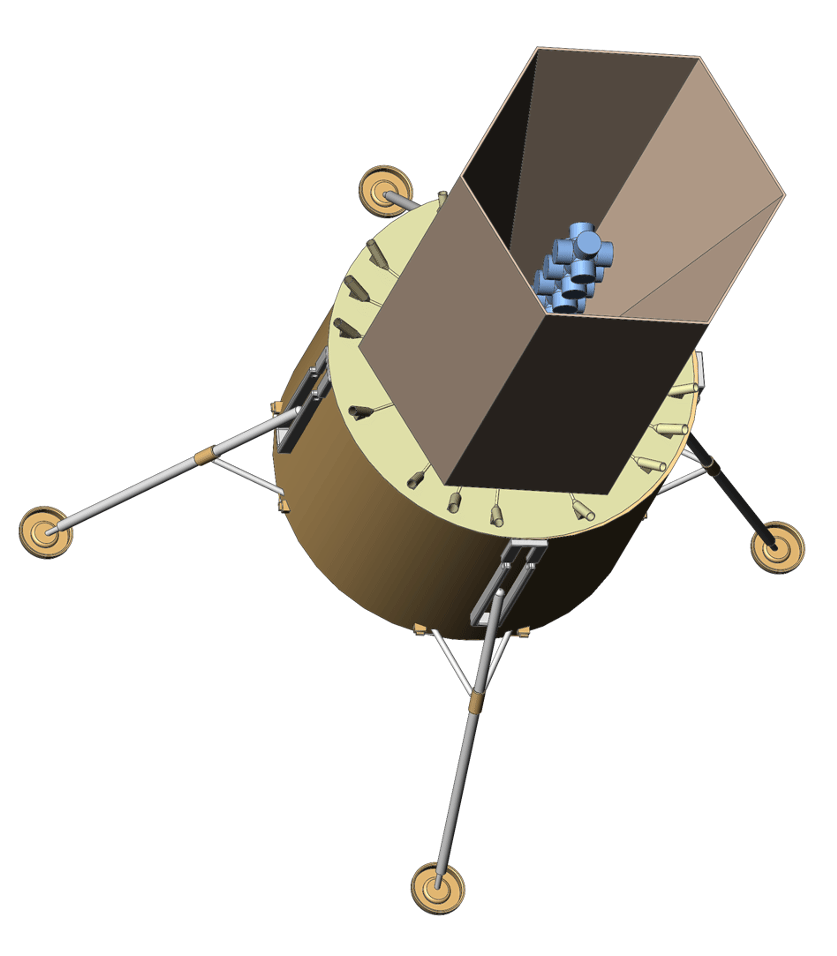}
    	\caption{Top view of the lander showing how the stowed feed fits within the internal volume of the stowed reflector.}
    	\label{Fig.LanderTopView}
     \end{subfigure}
        \caption{LCRT's Feed in Stowed Configuration}
        \label{fig:LCRT_CAD_Feed}
\end{figure}

The launch dimensions of LCRT are primarily driven by the dimensions of the stowed reflector. For this analysis, we conservatively used the spiral wrapping fold pattern since it has the larger stowed dimensions. In this design, the stowed reflector has an outer diameter of 5.39~m and a height of 7.4~m. The stowed feed, illustrated in Fig. \ref{Fig.StowedFeed}, has a total height of 4.88~m and fits perfectly within the internal volume of the stowed reflector, as illustrated in Fig. \ref{Fig.LanderTopView}. 

\begin{figure}[!h]
     \centering
     \begin{subfigure}[b]{0.48\textwidth}
         \centering
    	\includegraphics[width=\textwidth]{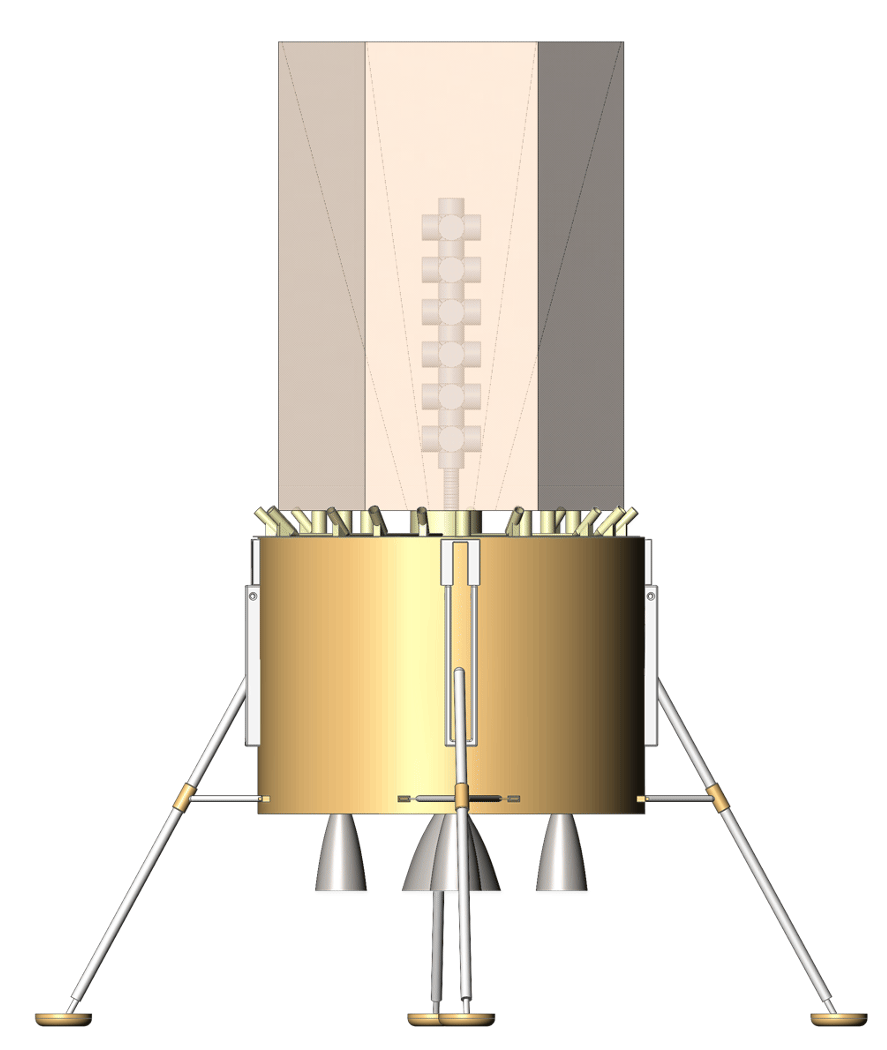}
    	\caption{Complete launch assembly of LCRT, also illustrating the pneumatic assembly with centralized tank and barrels for launching the projectile anchors. The three main components of LCRT (stowed reflector, stowed feed and pneumatic assembly) sit on top of a representative commercial lander. The solar panels, communication antennas etc. are not shown.}
    	\label{Fig.LaunchAssembly}
     \end{subfigure}
     \hfill
     \begin{subfigure}[b]{0.48\textwidth}
    	\centering
    	\includegraphics[width=\textwidth]{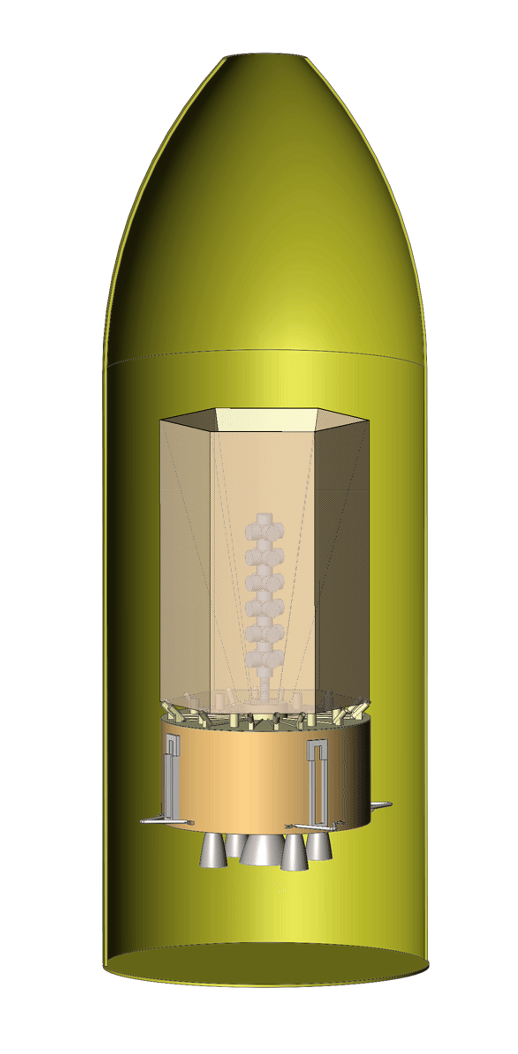}
    	\caption{LCRT assmebly inside the proposed SLS Block 1B cargo rocket's payload fairing. The assembly fits comfortably with a lot of volume to spare.}
    	\label{Fig.PayloadFairing}
	\end{subfigure}
        \caption{LCRT in Launch Configuration}
        \label{fig:LCRT_CAD}
\end{figure}

Immediately below the stowed feed and reflector, we have the pneumatic assembly for launching all the projectile anchors. The dimensions of launch barrels are discussed in detail in Section~\ref{sec:Deployment}. The twelve launch barrels for the reflector anchors are arranged radially symmetrically around the rim of the pneumatic assembly. Four additional launch barrels for the feed are also arranged symmetrically between them, making a total of 16 launch barrels. All 16 barrels are connected by pneumatic lines to a central tank located in the middle of the pneumatic assembly. The space between the barrels and the tank could potentially be used for housing various other electronics and payload sub-systems. 

The pneumatic assembly, stowed reflector and feed sit on top of a representative commercial lunar lander with a landing system. This complete launch assembly is illustrated in Fig. \ref{Fig.LaunchAssembly}. A host of other critical subsystems such as communication antennas, solar panels and batteries are not shown in the visualization. Fig. \ref{Fig.PayloadFairing} shows the assembly manifested inside the payload fairing of a future SLS Block IB cargo rocket. Given the large fairing diameter of 8.4~m, the 5.4~m diameter LCRT assembly can be conveniently accommodated. SpaceX's Starship is expected to have a payload fairing diameter of 9~m and Blue Origin's New Glenn's payload fairing diameter goes up to 6.35~m. 
Future research could also focus on squeezing LCRT within the 5.2~m diameter of SpaceX's Falcon Heavy. 
Therefore, the LCRT design is compatible with several launch vehicles. 

\begin{landscape}

\subsection{Potential Lunar Landers \label{sec:Potential_Lunar_Landers}}

A number of potential lunar landers are shown in Fig.~\ref{fig:Lunar_Landers}, with payload mass, cost, power, and data rate availability. 
The potential lunar landers that satisfy LCRT's mass requirements are:
\begin{itemize}
\item McCandless Lunar Lander by Lockheed Martin
\item Blue Moon	by Blue Origin
\item Starship	by Space X
\item Nova-D/Nova-M by Intuitive Machine
\item XL-2/Xeus by Masten Aerospace
\end{itemize}

\begin{figure}[!h]
  \centering
    \includegraphics[width=1.4\textwidth]{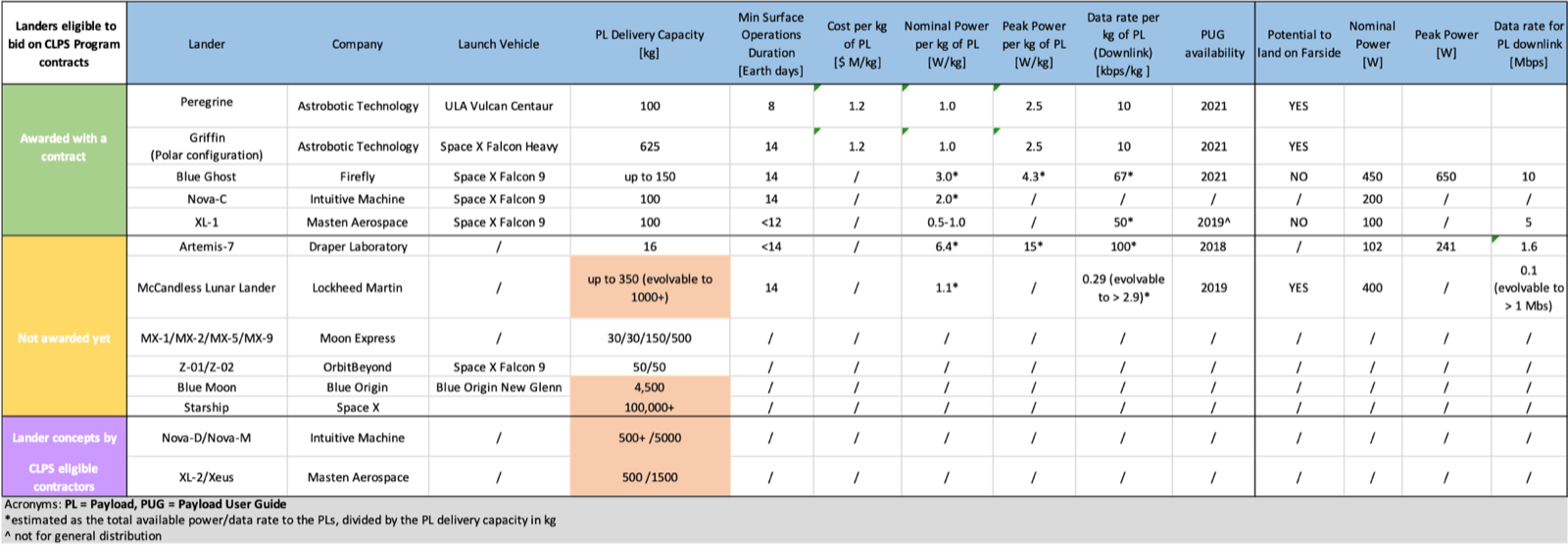}
    \caption{Potential Lunar Landers}
    \label{fig:Lunar_Landers}
\end{figure}

\end{landscape}

\newpage
\section{Power Budget \label{sec:Power_Budget}}

\begin{figure}[!h]
  \centering
    \includegraphics[width=1\textwidth]{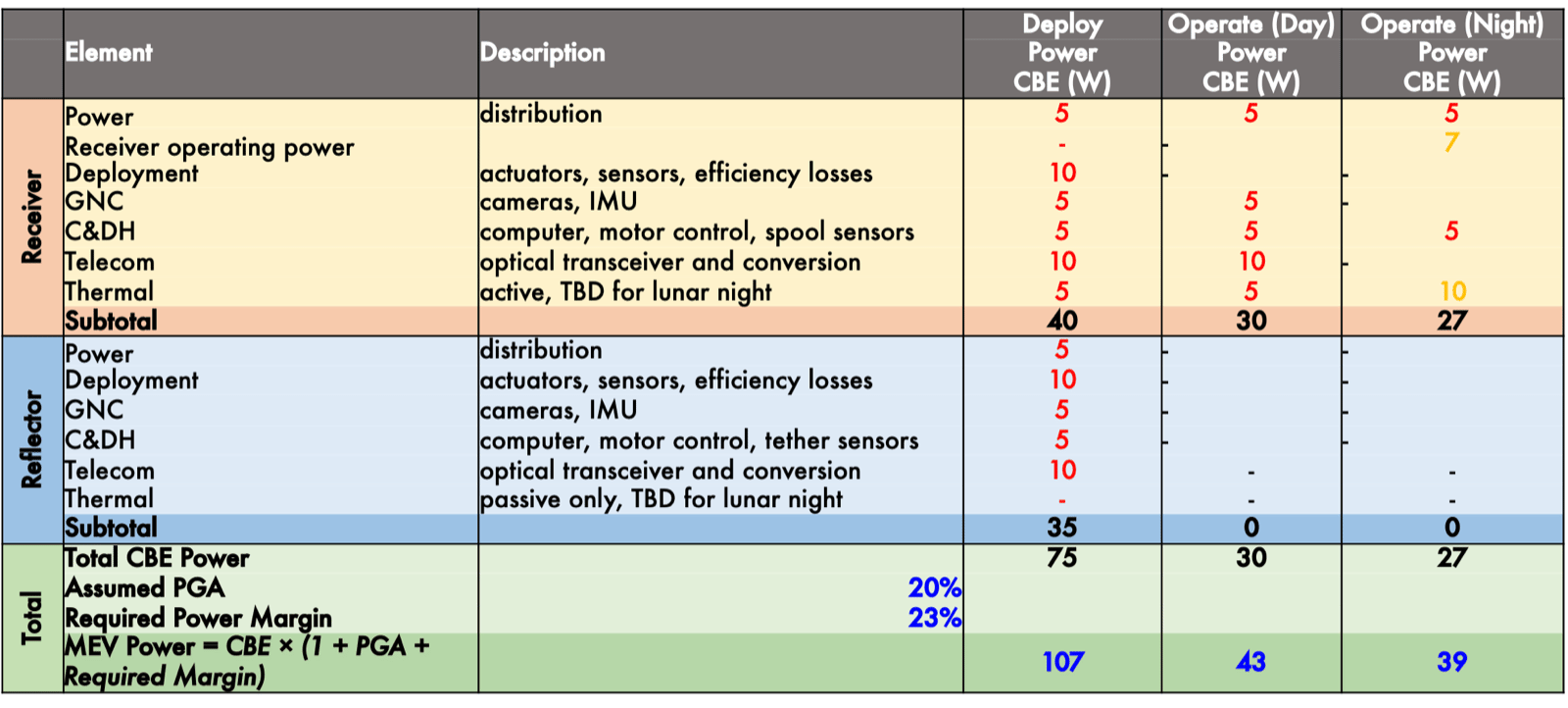}
    \caption{LCRT's Power Budget}
    \label{fig:Power_Budget}
\end{figure}

The power budget during deployment, and nominal operations during lunar day and night are shown in Fig.~\ref{fig:Power_Budget}.
A 43\% power margin needs to be maintained at this stage of conceptual design, as per NASA and JPL rules. 

\begin{figure}[!h]
  \centering
    \includegraphics[width=1\textwidth]{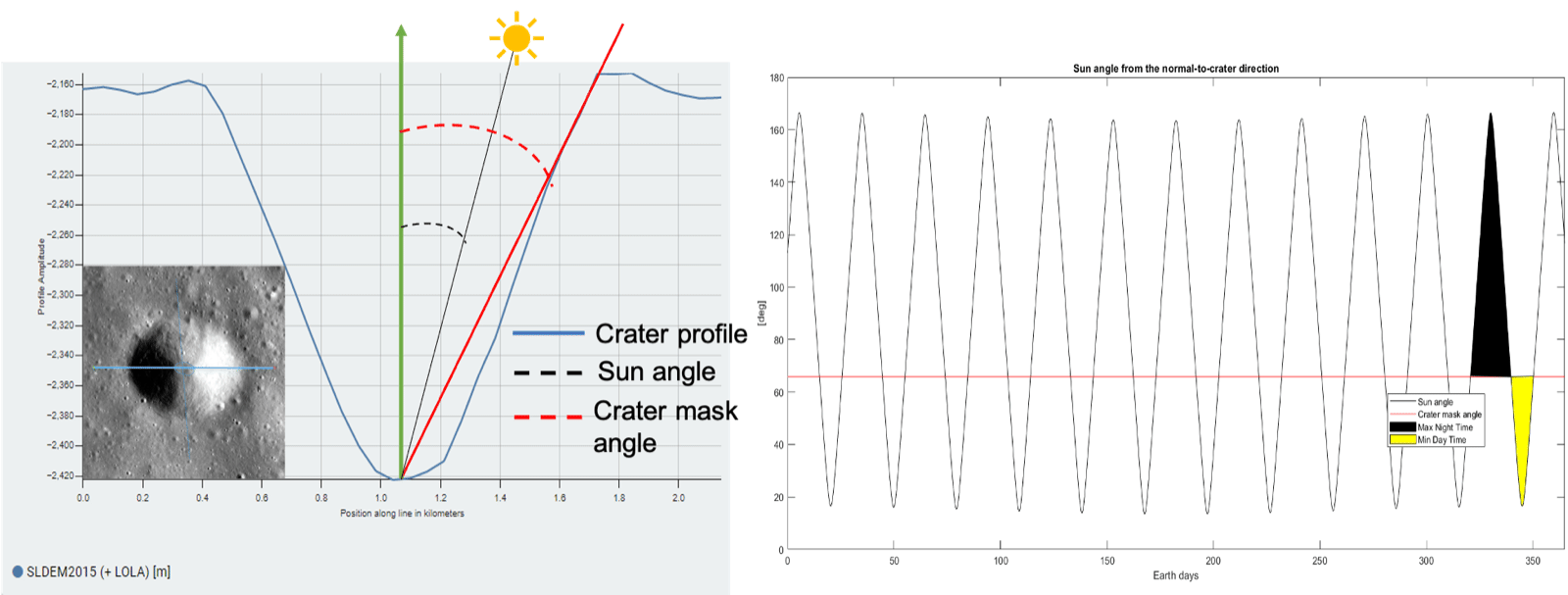}
    \caption{Sun Angle at LCRT's Crater}
    \label{fig:Power_Sun_Angle_at_Crater}
\end{figure}

We chose to go for a solar powered spacecraft since the design closes, and we can avoid the additional overheads of a Radioisotope Thermoelectric Generator (RTG).
Therefore, next we need to calculate the size of the battery to sustain the night-time operations. 
First, analysis of the sun angle at the base of the selected crater, in Fig.~\ref{fig:Power_Sun_Angle_at_Crater}, shows that the minimum daytime (when the Sun shines on the solar panels at the crater floor) is 10 Earth days, and the maximum nighttime is 19 days.  

\begin{figure}
     \centering
     \begin{subfigure}[b]{0.6\textwidth}
         \centering
         \includegraphics[width=\textwidth]{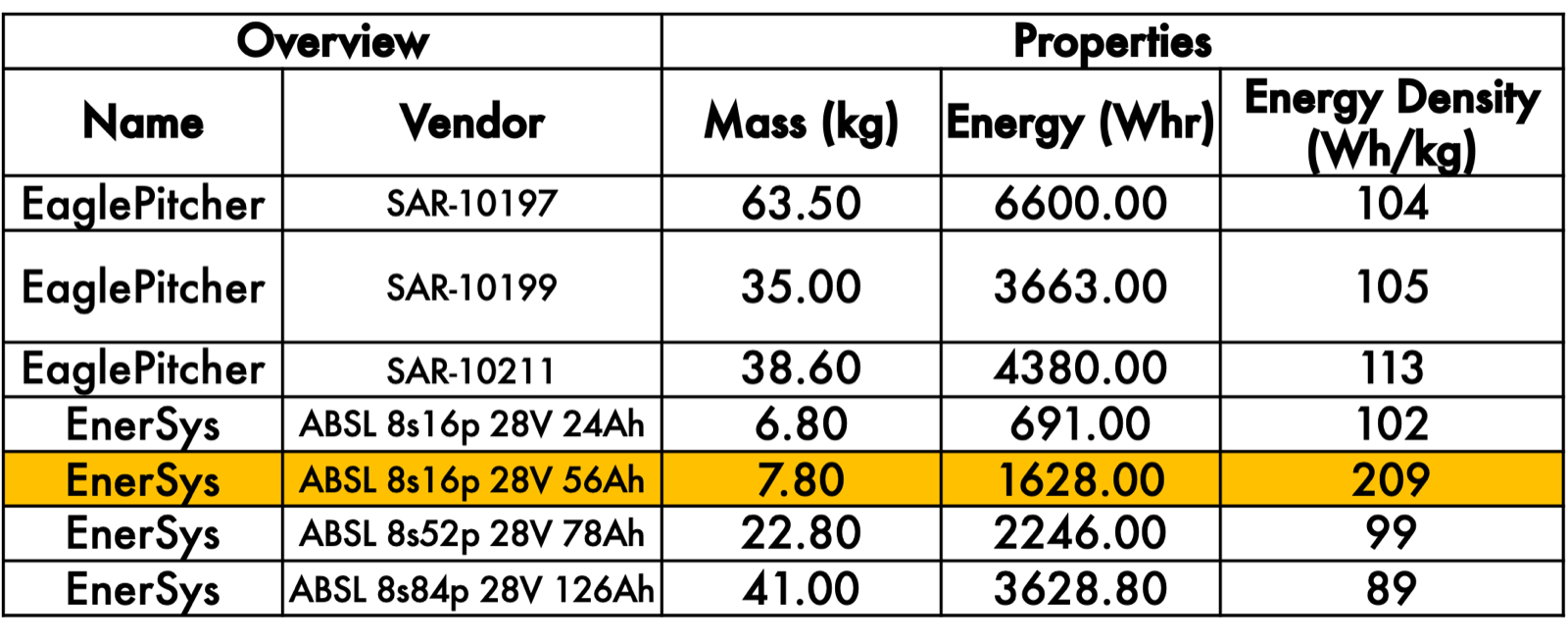}
    	\caption{Energy Density of different Batteries}
    	\label{fig:Power_Battery_Density}
     \end{subfigure}
     \hfill
     \begin{subfigure}[b]{0.35\textwidth}
         \centering
         \includegraphics[width=\textwidth]{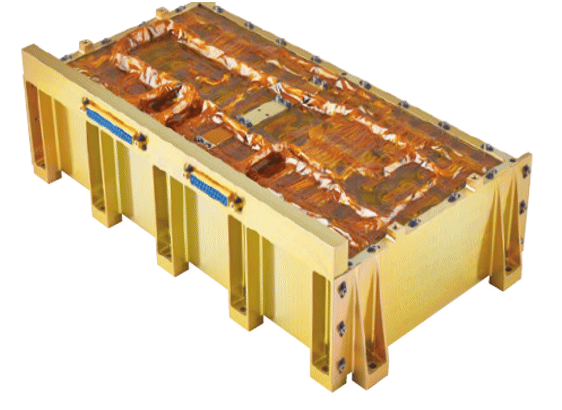}
    	\caption{Selected Battery}
    	\label{fig:Power_Battery_part1}
     \end{subfigure}
     \hfill
     \begin{subfigure}[b]{0.6\textwidth}
         \centering
         \includegraphics[width=\textwidth]{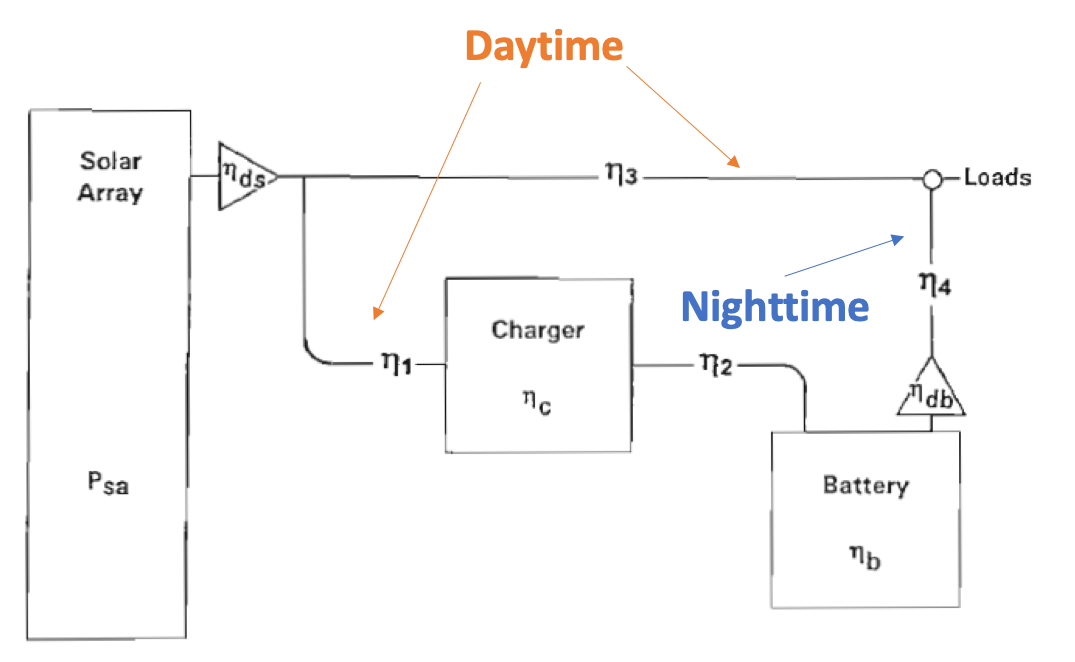}
         \caption{Direct energy transfer architecture for charging/discharging batteries}
         \label{fig:Power_Architecture}
     \end{subfigure}
     \hfill
     \begin{subfigure}[b]{0.35\textwidth}
         \centering
         \includegraphics[width=\textwidth]{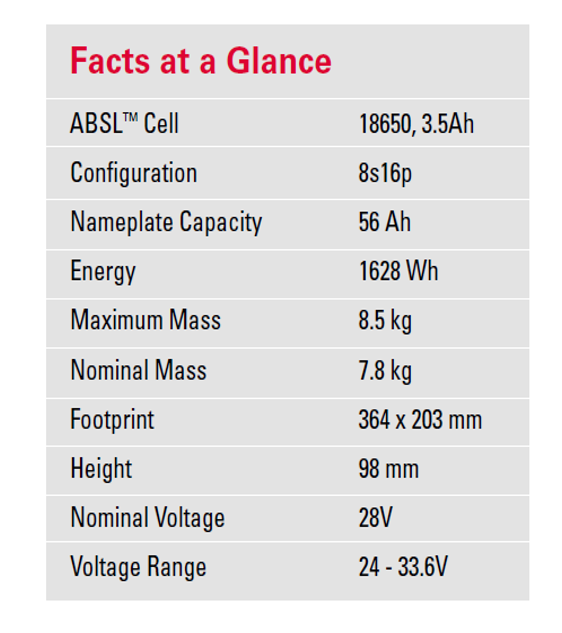}
    	\caption{Properties of Selected Battery}
    	\label{fig:Power_Battery_part2}
     \end{subfigure}
     \hfill
     \begin{subfigure}[b]{0.48\textwidth}
         \centering
         \includegraphics[width=\textwidth]{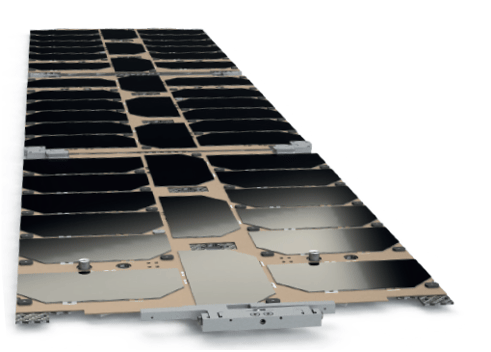}
         \caption{Selected Solar Panels: NanoPower TSP 2030-3P}
         \label{fig:Power_Solar_Panels}
     \end{subfigure}
        \caption{Components in LCRT's Power Computation}
        \label{fig:Power_components}
\end{figure}

Next, we selected the battery with the maximum energy density, as shown in Fig.~\ref{fig:Power_Battery_Density}, \ref{fig:Power_Battery_part1}, \ref{fig:Power_Battery_part2}. 
Assuming a maximum Depth of Discharge (DoD) of 70\% and a direct energy transfer architecture shown in Fig.~\ref{fig:Power_Architecture}, with appropriate efficiencies, we need 13 battery modules in parallel resulting in a total mass of 148 kgs. 
We need 12 Solar Panels shown in Fig.~\ref{fig:Power_Solar_Panels}, with combined mass of 9 kgs, to provide the needed power. 

\newpage
\section{Data Budget \label{sec:Data_Budget}}

\begin{figure}[!h]
  \centering
    \includegraphics[width=1\textwidth]{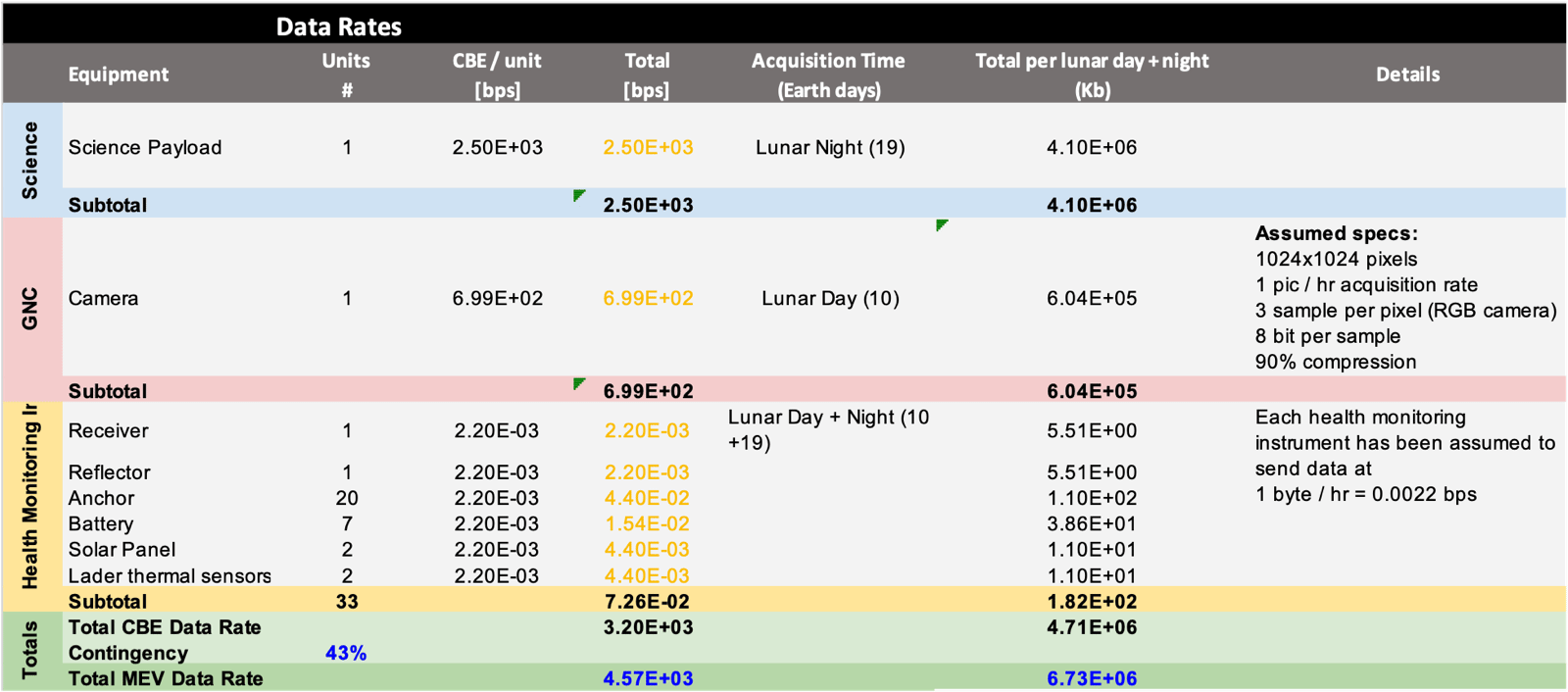}
    \caption{LCRT's Data Budget}
    \label{fig:Data_Budget}
\end{figure}

The Data Busget is shown in Fig.~\ref{fig:Data_Budget}.
LCRT collects $6.73 \times 10^6$ Kbits or $0.84$ GB of data in 1 lunar day+night cycle. 
Assuming a nominal data transfer rate to Earth of 100KB per second, we need 20hr to send 0.84 GB to Earth. 

Since the sky moves very slowly across the sky on the lunar surface, at the rate of 0.54 degrees per Earth hour, given the size of our beam at the highest frequency of 47 MHz, we can easily integrate the data over long periods of time, without effecting our ability to retrieve the signal of interest. We therefore plan to integrate the data over 1-minute long time bins, and capture the raw spectrum over frequency bins spread 100~kHz apart. 
For a spectral bandwidth ($B$) of 100 kHz and temporal averaging over 1 minute ($T$), the fractional fluctuations due to noise (from radiometer equation) come out to $1/\sqrt{BT} = 1.3 \times 10^{-4}$. 
With a bit depth of 16-bits per channel, we have quantization error of 1/64000, which is less than 1.3e-4 and hence sufficient for capturing our signal of interest. This gives us a total data rate of 16 (bits per channel) * 423 (number of channels) / 60 = 112 bits per second. 

\newpage
\subsection{Earth--Moon Communication}

\begin{figure}[!h]
     \centering
     \begin{subfigure}[b]{0.6\textwidth}
         \centering
         \includegraphics[width=\textwidth]{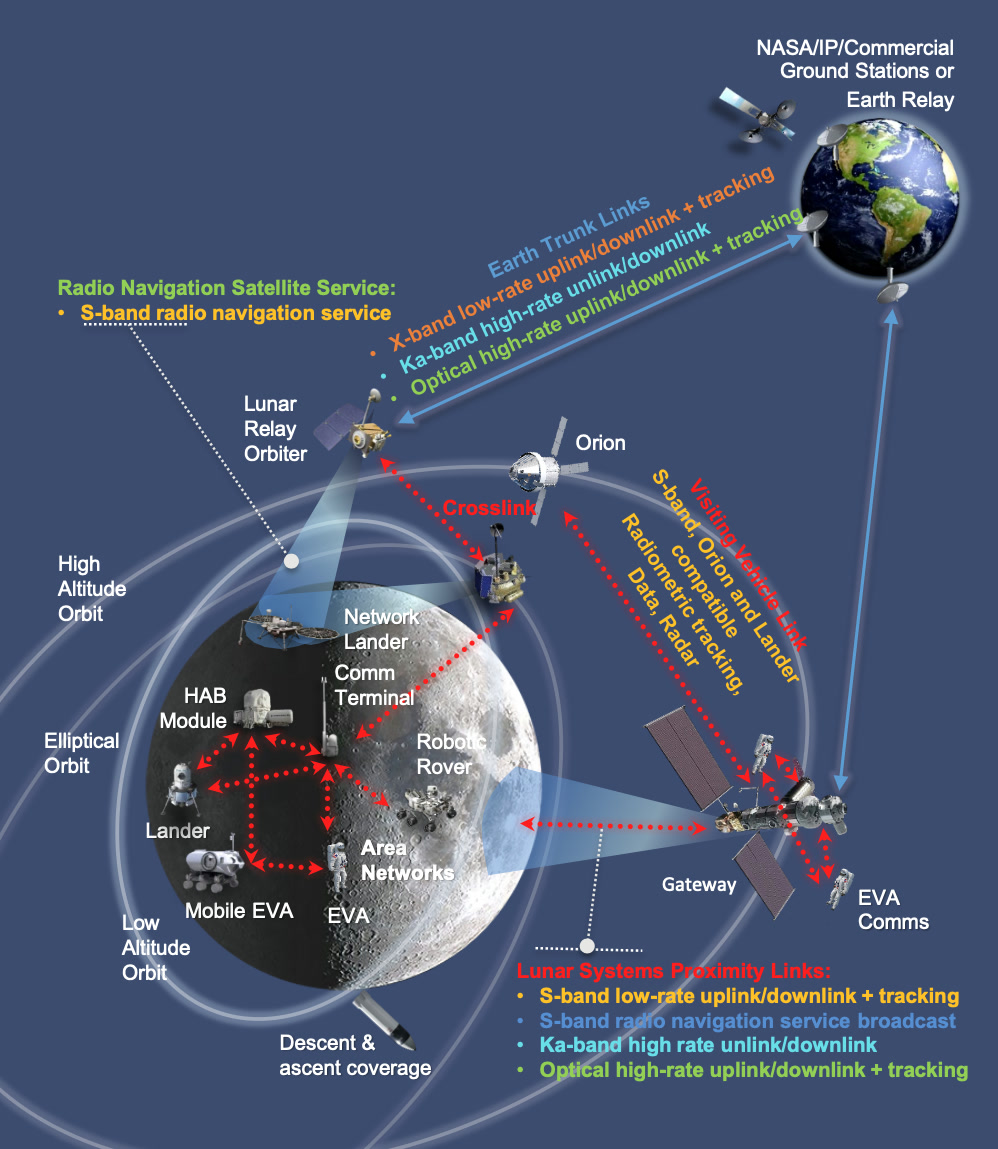}
         \caption{NASA's LunaNet mission}
         \label{fig:LunaNet}
     \end{subfigure}
     \hfill
     \begin{subfigure}[b]{0.38\textwidth}
         \centering
         \includegraphics[width=\textwidth]{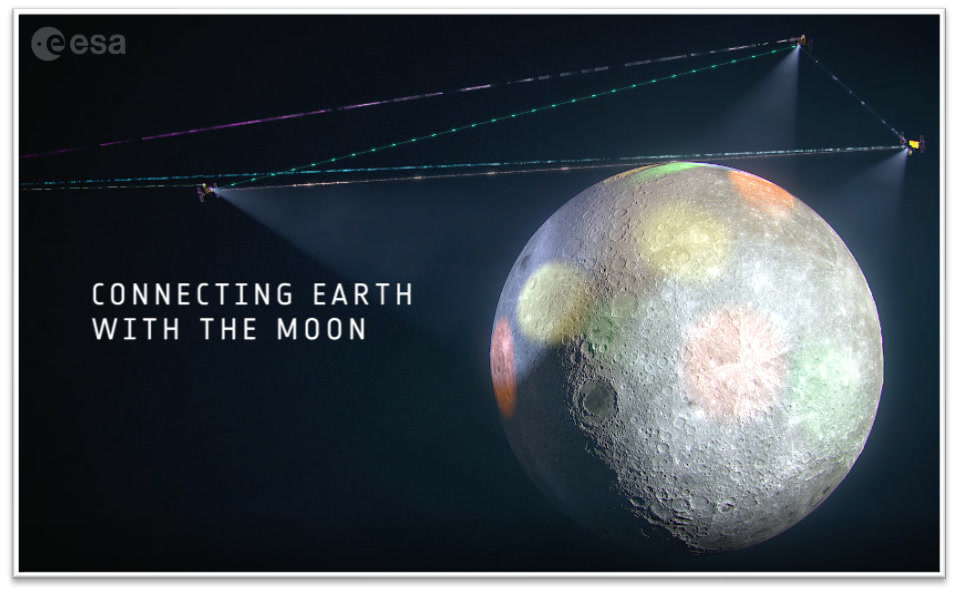}
         \caption{ESA's Moonlight initiative}
         \label{fig:Moonlight}
     \end{subfigure}
        \caption{Earth--Moon Communication missions}
        \label{fig:Earth_Moon_Communication}
\end{figure}

A number of lunar communication missions are currently under development: 

\begin{itemize}

\item NASA's LunaNet mission (Fig.~\ref{fig:LunaNet}) aims to create the lunar Internet using a set of cooperating networked spacecraft providing interoperable communications and navigation services for users on and around the Moon.
Using high-speed Disruption Tolerant Networking (DTN), LunaNet aims to improve Earth--Moon link capacity from 10s~kbps to 10s~Mbps.
As a part of this technology development, Nokia will demonstrate the first 4G/Long Term Evolution (LTE) system in space \cite{Ref:NASA-Nokia-Cellular-Network}.

\item ESA's Moonlight initiative (Fig.~\ref{fig:Moonlight}) aims to develop lunar telecommunication and navigation services \cite{Ref:ESA_Moonlight}.

\item Other concepts include orbiting lunar satellites or a satellites at the Earth–Moon L2 Lagrange point \cite{Ref:Bhasin06lunar}, and relay stations to the near-side of the Moon (e.g., Transformers \cite{Ref:Quadrelli15flexible}).

\end{itemize}

\newpage
\subsection{Beacon spacecraft in Lunar Equatorial Orbit}

To asses the challenge of communication between LCRT (at crater floor) and Beacon spacecraft, we analyze it's visibility.
Moreover, we assess the impact of placing the communication receiver at the crater rim or at the base of the crater.

\begin{figure}[!h]
    \centering
    \includegraphics[width=1\linewidth, trim=0 270 0 0, clip]{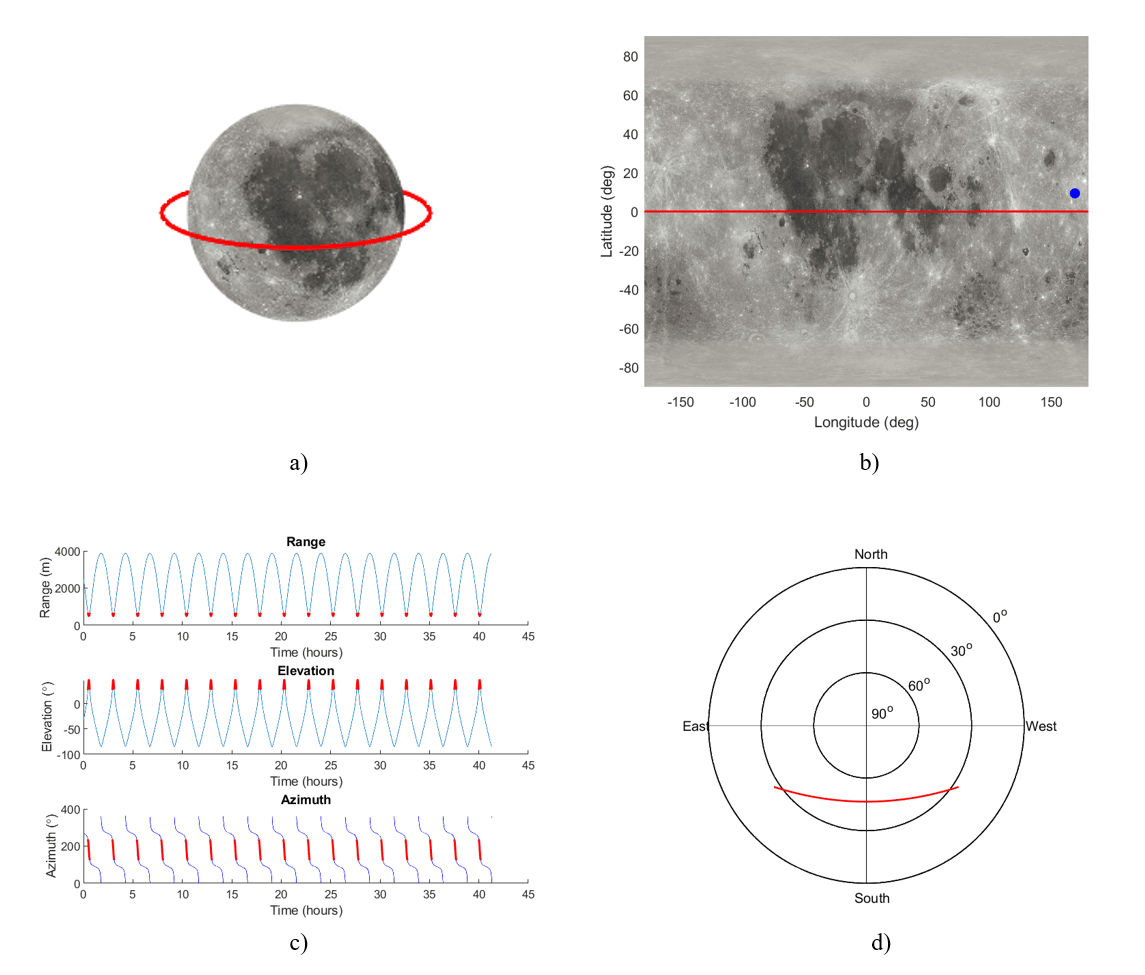}
    \caption{Orbital analysis for a 400~km circular equatorial orbit with the LCRT receiver at the base of the crater. (a) The orbit in the fixed lunar frame, (b) The ground trace of the orbit with the crater marked in blue}
    \label{fig:400kmCombinedPlot}
\end{figure}

\begin{figure}[!h]
    \centering
    \includegraphics[width=1\linewidth, trim=0 25 0 260, clip]{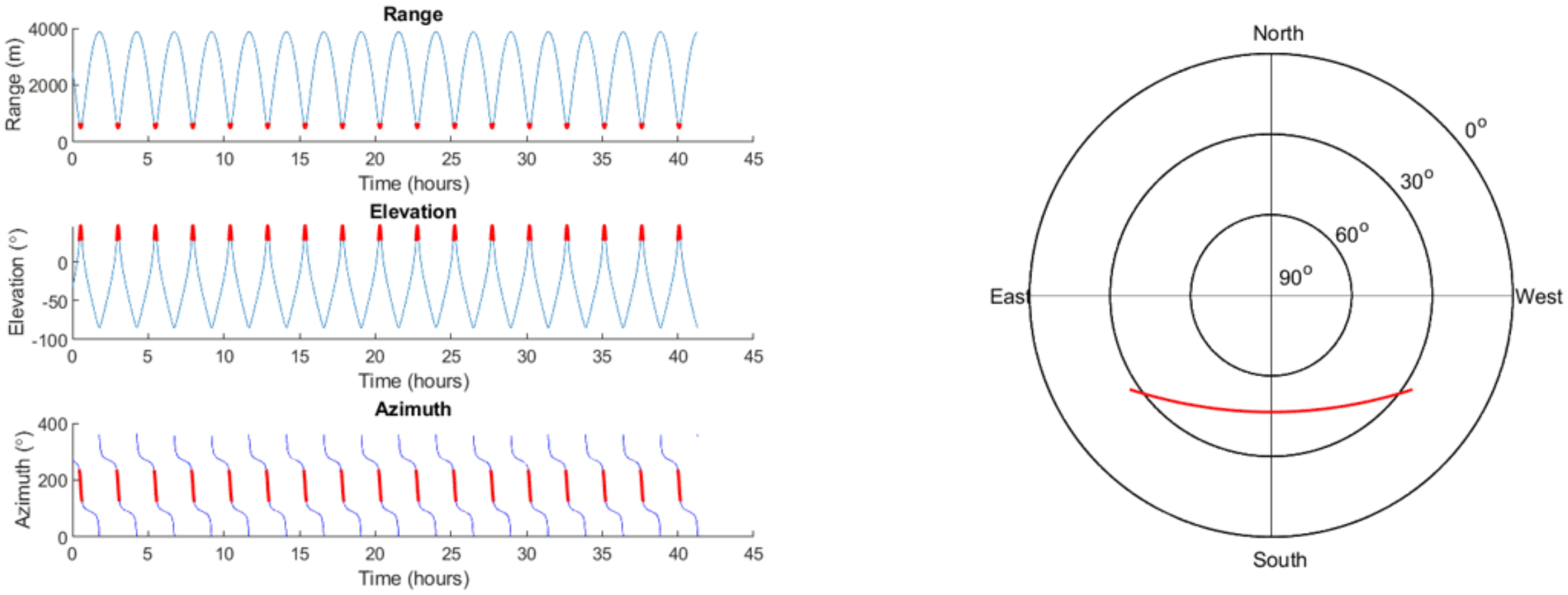}
    \caption{Orbital analysis for a 400~km circular equatorial orbit with the LCRT receiver at the base of the crater. (a) The Range, Elevation, and Azimuth of the spacecraft, with red regions showing when in view, (b) The overhead trace of the spacecraft when it is visible from the base of the crater.}
    \label{fig:400kmCombinedPlot-b}
\end{figure}

\begin{figure}[!h]
    \centering
    \includegraphics[width=0.4\linewidth]{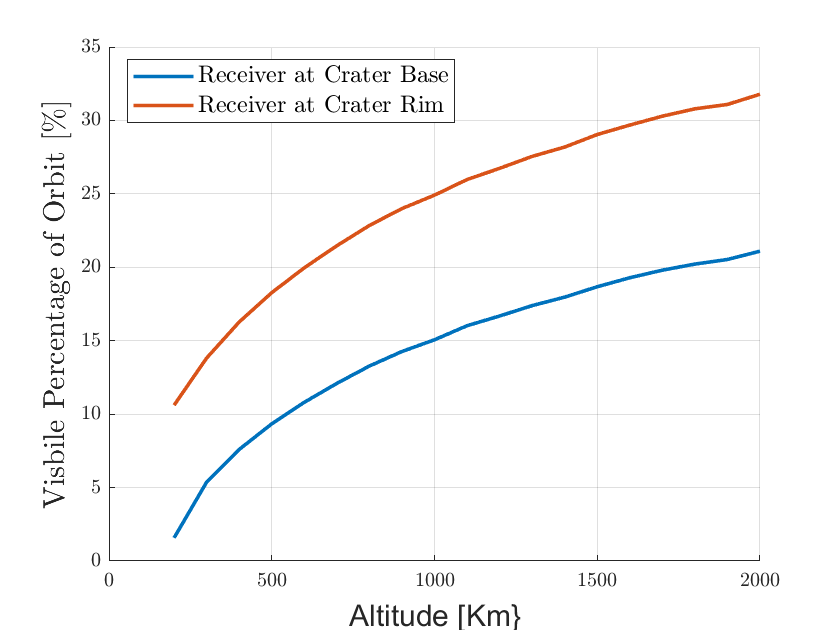}
    \caption{Percentage of orbit visible depending on altitude and placement of the receiver}
    \label{fig:crater_vs_rim_perc}
\end{figure}

\begin{figure}[!h]
    \centering
    \includegraphics[width=0.8\linewidth]{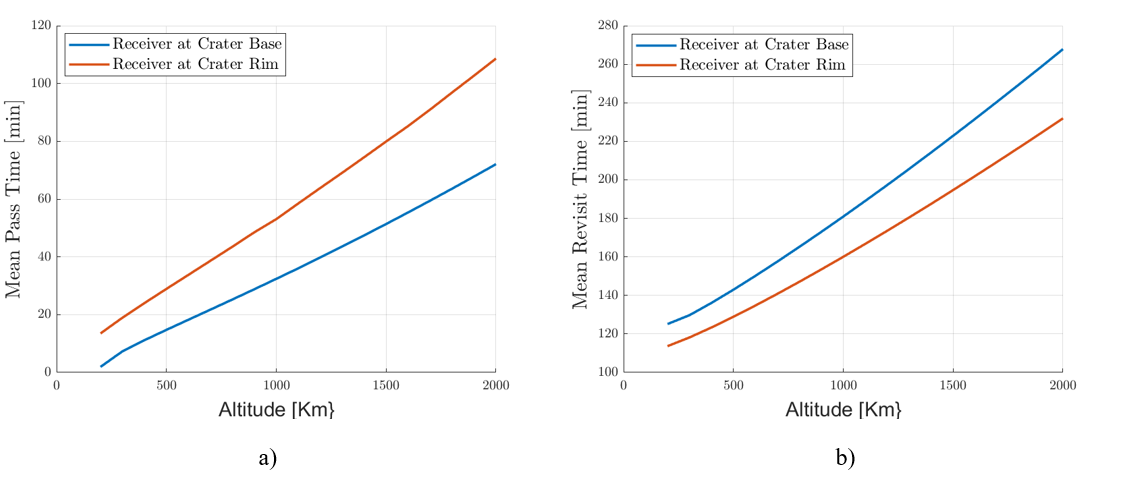}
    \caption{(a) Average duration of a spacecraft flyover depending on altitude and placement of the receiver, (b) Average time between spacecraft flyovers depending on altitude and placement of the receiver}
    \label{fig:crater_vs_rim_comb}
\end{figure}

Many proposed relay satellites for lunar communications focus on highly eccentric and inclined orbits, in order to ensure coverage of the lunar poles. 
As the proposed crater for LCRT is located near the equator with a latitude of $14.9^{\circ}$N, we propose an equatorial lunar orbit. 
This also avoids the effect of satellite orbit precession, allowing consistent coverage for the system lifetime. 
Orbital analysis showing when the satellite is in-view of the spacecraft is shown in Fig.~\ref{fig:400kmCombinedPlot} and \ref{fig:400kmCombinedPlot-b}.

As mentioned we assess the impact of placing the communication receiver at the rim edge and the base of the crater. The effect of this is shown in Fig.~\ref{fig:crater_vs_rim_perc} and \ref{fig:crater_vs_rim_comb}. As expected the spacecraft is more visible when the receiver is placed at the crater rim. It should be noted that we make the assumption that when the receiver is located on the crater rim, the spacecraft is assumed to be visible when it has an elevation greater than $5^{\circ}$.

\newpage
\thinspace .
\newpage
\subsection{Beacon Spacecraft at the Earth--Moon L2 point}

\begin{figure}[!h]
    \centering
    \includegraphics[width=0.9\linewidth]{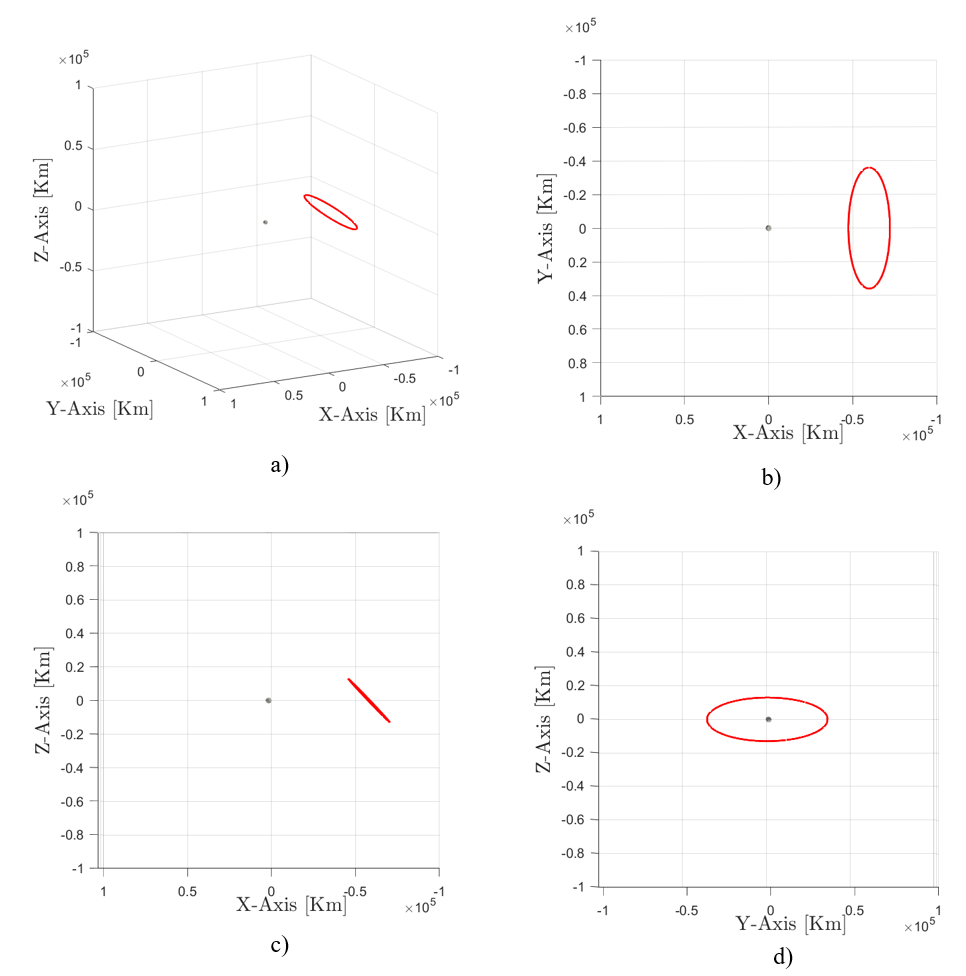}
    \caption{A halo orbit at the earth-moon 2 point (a) The orbit in the fixed lunar frame, (b) The orbit in the XY-plane, (c) The orbit in the XZ-plane, (d) The orbit in the YZ-plane.}
    \label{fig:L2Orbit views}
\end{figure}

\begin{figure}[!h]
    \centering
    \includegraphics[width=0.8\linewidth]{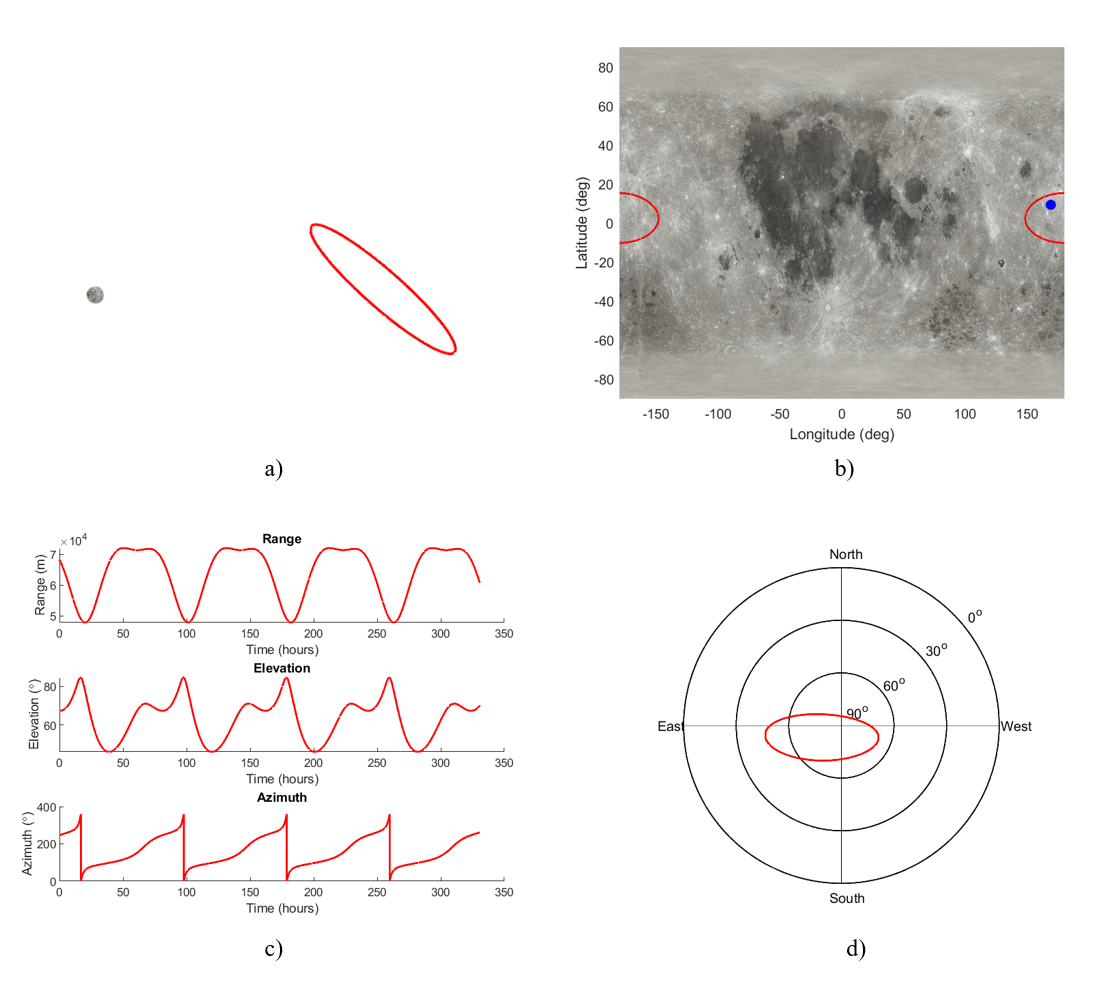}
    \caption{Orbital analysis for a halo orbit at the L2 point a) The orbit in the fixed lunar frame, b) The ground trace of the orbit with the crater marked in blue, c) The Range, Elevation, and Azimuth of the spacecraft, with red regions showing when in view, d) The overhead trace of the spacecraft when it is visible from the base of the crater.}
    \label{fig:L2CombinedPlot}
\end{figure}

As an alternative to the equatorial orbit we consider a halo orbit at the Earth-Moon L2 point. While the halo orbit is more expensive to both reach and maintain, it has the added benefit of maintaining visibility to both the Earth and the LCRT. To achieve stability, the dimensions of halo orbits must satisfy set conditions. The orbit analysed here has axis aligned radii of:
\begin{align}
    r_x &= 12,400 \thinspace \textrm{km} \\
    r_y &= 36,000 \thinspace \textrm{km} \\
    r_z &= 13,000 \thinspace \textrm{km}
\end{align}
This halo orbit and it's position relative to the moon is shown in Fig.~\ref{fig:L2Orbit views}. It should be noted that the distance from the moon to the L2 point changes, due to the distance between the earth and moon changing from the eccentricity of the lunar orbit, but we consider the worst case for LCRT visibility which is $59,800$~km. This is the closest the L2 point gets to the moon, but we consider it the worst-case as this is when the spacecraft could go below the crater rim. However as shown in Fig.~\ref{fig:L2CombinedPlot} the spacecraft in this halo orbit is always visible to LCRT. 

\begin{figure}[!h]
    \centering
    \includegraphics[width=0.8\linewidth]{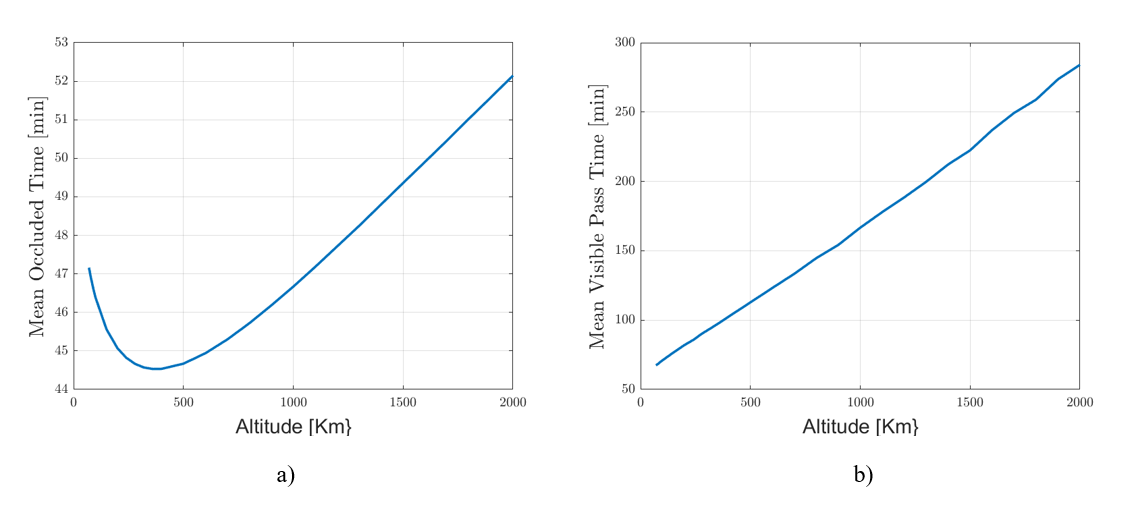}
    \caption{Visibility from Earth analysis of an equatorial orbit satellite at varying altitudes. a) The average time that the spacecraft is occluded by the moon per orbit, b) The average time the spacecraft is visible to Earth per orbit.}
    \label{fig:earthSatVis}
\end{figure}

We also include analysis of the visibility of the spacecraft from Earth in Fig.~\ref{fig:earthSatVis}. This data can be used to perform link budget calculations based on the required down-link of the LCRT and the length of time the spacecraft would be visible from Earth.

\newpage
\section{Cost Estimate \label{sec:Cost_Estimate}}

\begin{figure}[!h]
  \centering
    \includegraphics[width=0.6\textwidth]{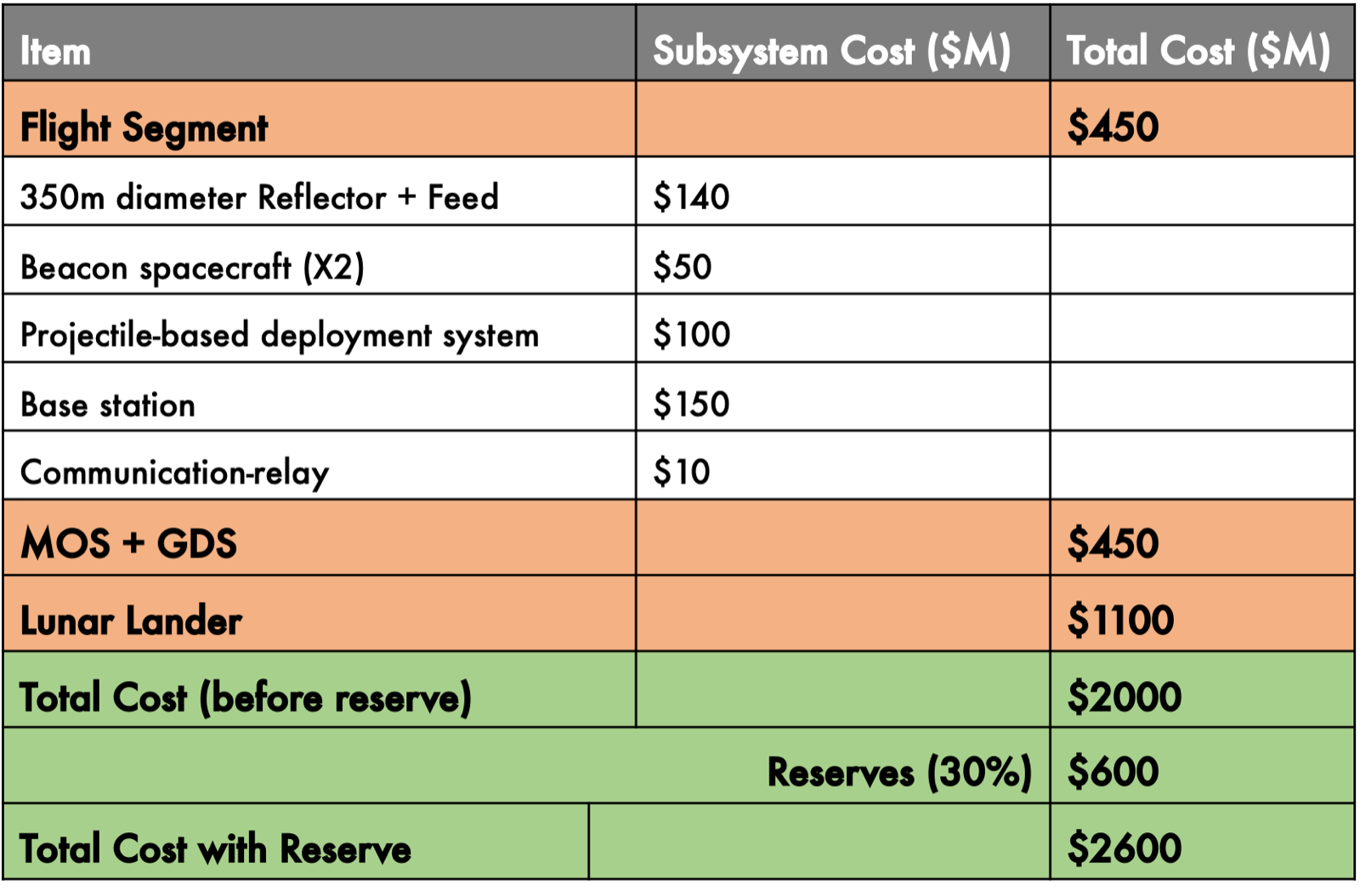}
    \caption{LCRT's Cost Estimate. \\ Cost disclaimer: The cost information contained in this document is of a budgetary and planning nature and is intended for informational purposes only. It does not constitute a commitment on the part of JPL and/or Caltech.}
    \label{fig:Cost_Estimate}
\end{figure}

LCRT's rough cost estimate is shown in Fig.~\ref{fig:Cost_Estimate}. 

The first-order reasoning behind these cost estimates are as follows:
\begin{itemize}

\item Mass and Cost of reflector telescope typically scale as Diameter$^{3/2}$. When completed in 1963, the 305m-diameter Arecibo observatory costed \$9.3~million. In FY 23 dollars the Arecibo observatory would cost \$114.8~million. 
Hence a 350-m diamater reflector and feed for LCRT would cost $\approx$\$140~million. 
Of course, this reasoning does not account for the fact that Arecibo was built on Earth while LCRT will be constructed on the Moon. But that will be accounted by the other components in LCRT's cost estimate. 

\item The two Class-D Mars Cube One (MarCO) spacecraft cost $\approx$\$20~million. Therefore, we estimate the two Class-A Beacon spacecraft to cost $\approx$\$50~million, since they can be built on the MarCO spacecraft heritage and we multiplied the cost by 2 for Class A/B mission (a rough rule of thumb for conversion from Class D to Class A/B).

\item Currently, the $\approx$\$80~million Class D CLPS landers that have 250~kg capacity. Multiplying the cost by 2 (for conversion from Class D to Class A/B) and linearly interpolating for LCRT's mass, we get $\approx$\$1.1~billion for a Class A/B lunar lander for LCRT.

\item Mission Operations and Ground Data Systems (MOS/GDS) costs typically the same as the Flight Segment. 

\item A 30\% cost reserve needs to be maintained at this stage of conceptual design, as per NASA and JPL rules. 

\end{itemize}

\newpage 
\section{Appendix: Multi-rover Assembly Scheduling \label{sec:multi-rover-scheduling}}

To construct the telescope, a team of autonomous DuAxel rovers \cite{Ref:Nesnas12axel,Ref:Mcgarey2019_DuAxel} will be launched to the crater rim with the telescope materials, and work to deploy the lift cables from a central lander. Each rover consists of two tethered robots, which connect to a common base. To fetch each cable, the robots will detach, descend into the crater, attach to the cable, and then ascend to the crater rim using the tether.

\begin{figure}[!h]
    \centering
    \begin{subfigure}{0.5\columnwidth}
        \centering
        \includegraphics[width=0.85\textwidth]{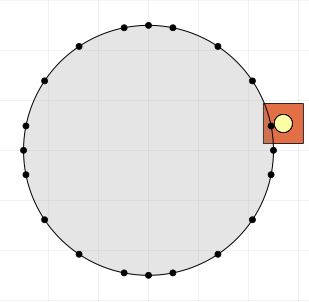}
        \caption{}
    \end{subfigure}%
    \hfill
    \begin{subfigure}{0.5\columnwidth}
        \centering
        \includegraphics[width=0.85\textwidth]{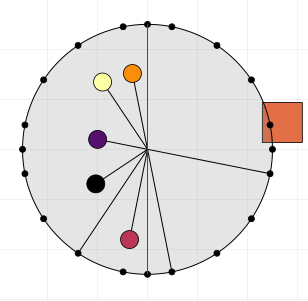}
        \caption{}
    \end{subfigure}
    
    \begin{subfigure}{0.5\columnwidth}
        \centering
        \includegraphics[width=0.85\textwidth]{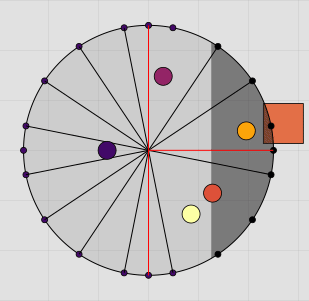}
        \caption{}
        \label{subfig:shadow}
    \end{subfigure}%
    \hfill
    \begin{subfigure}{0.5\columnwidth}
        \centering
        \includegraphics[width=0.85\textwidth]{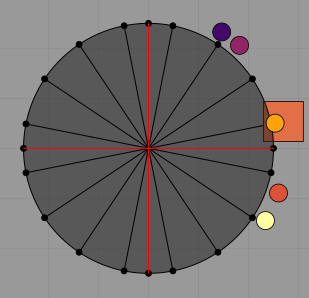}
        \caption{}
    \end{subfigure}
    \caption{A team of five rovers (shown as dots) assemble the Lunar Crater Radio Telescope (LCRT). Using our proposed scheduler, we generate a minimum-time assembly sequence which assign lift (black) and receiver (red) cables to each robot to be retreived from a central lander and anchored on the crater rim. Our scheduler reasons about lighting conditions, such as the partial shadowing seen in \textbf{(c)}, which greatly affect the rovers' travel speeds.}
    \label{fig:LCRT_Assembly_Example}
\end{figure}

However, an important question remains: which cables should be assigned to each rover? Since lunar regolith is abrasive and can easily damage sensitive equipment (such as sensors and actuators essential to basic rover functions), in order to minimize mission risk, we want to find assembly sequences which minimize the total makespan of the telescope. This is difficult for two reasons. First, assembly sequencing is a combinatorial optimization, which is computationally difficult and scales poorly in the number of agents. Second, the parameters of our assembly task (i.e., rover speeds) depend on the lighting conditions of the crater, meaning the time required to tow and anchor a cable depends on whether the job is performed during lunar day or night, or if portions of the route are in shadow.

In this report, we pose the assembly sequencing problem as a mixed-integer linear program, which can be solved effectively using commercial solvers. To capture the illumination effects mentioned previously we model the problem parameters as piecewise-linear functions of time, and demonstrate how these parameters can be incorporated into the planning problem. We also detail how the parameter values themselves can be generated from real data for a specific LCRT construction scenario.
See Figure~\ref{fig:LCRT_Assembly_Example} for a pictorial illustration of this problem statement.

\subsection{Prior Work}
\subsubsection{Scheduling Problems}
Scheduling problems are an important class of combinatorial optimization problems which lie at the heart of operations research, among other fields. While scheduling problems are deeply important, they are also fundamentally difficult, since such problems are $NP$-hard, i.e., at least as hard as the hardest problems in $NP.$ Perhaps the canonical example of such problems is the job shop problem \cite{jones1998}, which seeks to optimally schedule jobs in a machine shop to maximize throughput.

The problem considered in this work is more closely related to the Vehicle Routing Problem (VRP), a multi-vehicle generalization of the well-known Traveling Salesman Problem (TSP) \cite{nemhauser1988,laporte1992b}. The TSP is to find a single minimum-cost tour (i.e. connected, cyclic path between all vertices) of an undirected weighted graph; it remains a canonical example of a combinatorial optimization. The VRP modifies the TSP to seek a set of $N$ tours (for $N$ different agents) which together cover the graph. This variant has also been of deep importance in the operations research community (see \cite{bektas2006a,mor2020} for a comprehensive survey). 

The problem considered in this work is quite similar to the time-dependent variation of the VRP, wherein the distances between nodes depend on the time they are being traversed. While numerous papers \cite{dohn2011a,malandraki1992,andresfigliozzi2012} have considered this variant, most propose heuristic or meta-heuristic solutions to the problem, whereas we pose it as an integer program which can be solved exactly. Further, while most time-varying VRPs model the travel times as step functions, or introduce discrete variables to select ``windows'' for each job to begin/end, we instead model the time-varying parameters as piecewise-linear functions which can be modeled easily in modern solvers. While the job times considered in this work are deterministic, a number of authors \cite{laporte1992a,golden1979a,vandenakker2008a} have considered the stochastic VRP, which remains an interesting direction for future work.

This work is also closely related to robotic assembly planning (see \cite{jimenez2013a} for a survey), another class of combinatorial problems which focuses on sequencing physically-feasible assembly operations for a set of components. \cite{culbertson2019} presents a multi-robot variation of this problem, and shows it can also be posed as a mixed-integer program. \cite{brown2020a} presents a method for multi-robot assembly which combines a high-level A* search with a low-level conflict-based search \cite{honig2018a} to generate optimal assembly sequences. Our work is also related to multi-robot path finding \cite{yu2013b,ma2018a}, although in this work we do not focus on collisions between agents (since the workspace is much larger than the rovers, allowing trivial collision avoidance), and instead concentrate on minimizing overall makespan.

\subsubsection{Mixed-Integer Linear Programming}
A fundamental tool leveraged in this work is mixed-integer linear programming, a variant of linear programming which requires a subset of the decision variables to take on integer values. A mixed-integer linear program (MILP) is given by
\begin{align*}
    \min_{\mathbf{x, z}} &\quad \mbox{$\mathbf{c}$}^T \mbox{$\mathbf{x}$} + \mbox{$\mathbf{d}$}^T \mbox{$\mathbf{z}$}\\
    \text{s.t.} &\quad \mbox{$\mathbf{A} \mathbf{x}$} + \mbox{$\mathbf{B} \mathbf{z}$} \leq 0,\\
    & \quad \mbox{$\mathbf{x}$} \in \mbox{$\mathbb{R}$}^q, \mbox{$\mathbf{z}$} \in \mbox{$\mathbb{Z}$}^p
\end{align*}
where $\mathbf{x}$ are the continuous decision variables and $\mathbf{z}$ are the integer decision variables. This class of problems is quite powerful for modeling decision problems with discrete or logical structure, and have been long-studied in the optimization community. They are commonly solved using branch-and-bound or branch-and-cut techniques (see \cite{nemhauser1988} for an overview), as implemented in a number of open-source and commercial solvers such as Gurobi \cite{gurobi}.

\subsection{Problem Formulation}
\label{sec:formulation}
\begin{figure}[t]
\centering
\includegraphics[width=0.4\textwidth]{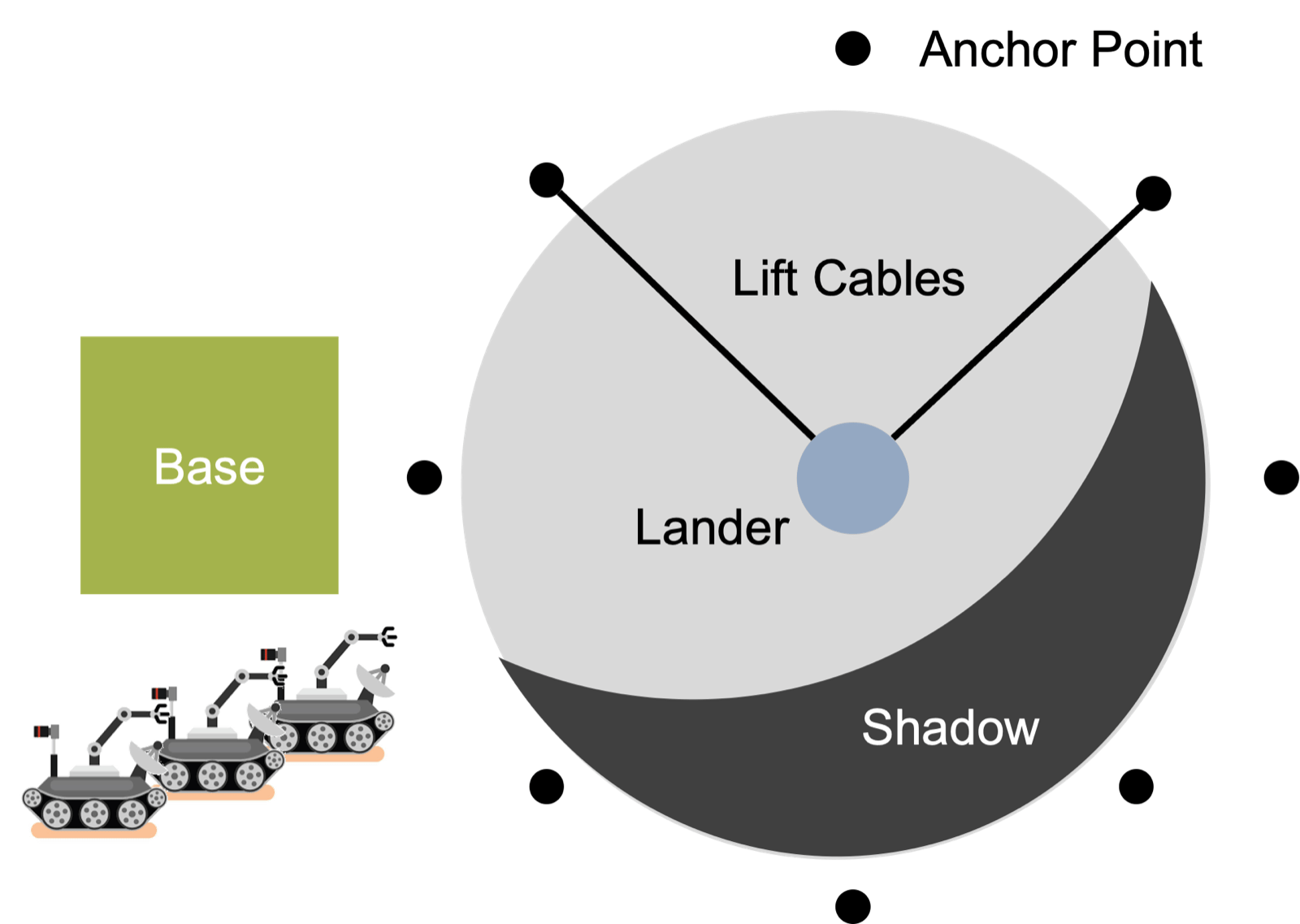}
\caption{A schematic of the assembly planning problem studied in this report. A team of rovers are deployed from a base on the crater rim, and fetch lift cables from a lander at the center of the crater. Each rover must tow the cable along the crater wall, and anchor it onto the rim. Rover travel speeds vary based on lighting conditions, including shadowing within the crater.}
\label{fig:assem_schem}
\end{figure}

In this report, we consider the problem of minimum-time multi-robot assembly sequencing for LCRT. Figure \ref{fig:assem_schem} shows a schematic of the proposed assembly site. A team of $n$ rovers will be used to retrieve, tow, and anchor cables from the central lander. There are a total of $m = m_\ell + m_r$ wires, where $m_\ell$ is the number of lift wires, and $m_r$ is the number of receiver wires. Each wire is to be anchored at a fixed radius $R$ from the crater center, with desired angles $\theta_1, \ldots, \theta_m$.

To model the realistic travel times of each robot, we model their speeds as both lighting- and location-dependent. When on the crater rim, each rover can move with a maximum speed of $v_r^\ell$ in illuminated sections (i.e., during lunar day) and $v_r^d$ in darkness. Intuitively, we will have $v_r^d < v_r^\ell$, since poor lighting conditions will require more conservative movement. The rovers also have speeds $(v_d^\ell, v_d^d)$ while descending along the crater wall, and $(v_a^\ell, v_a^d)$ when ascending while towing the cable. We note here that some portions of the crater can be shadowed during the lunar day, causing movement speeds to be non-uniform within the crater at a given time.

To fully specify the problem, we must also provide data on the crater's dimensions and location, as well as the start time of the planned assembly mission. To this end, we assume the planner has access to a CAD model of the crater (in this work we use a model generated from lunar survey data from the Lunar Reconnaissance Orbiter) which can be used to compute path lengths between anchor points and the crater center. The CAD model is also required to compute lighting conditions and shadowing over the course of assembly.

Using this data, our problem is to generate an assembly plan, which is a map $\mathcal{A}$ from wire indices $\left\{1, \ldots, m\right\}$ to robots $\left\{1, \ldots, n\right\}$, and a pair of start times $s_i$ and end times $f_i$ for each job. We require that each job duration $f_i - s_i$ be at least the time required to retrieve and anchor the cable, under the time- and location-dependent rover speeds discussed previously. Jobs also must not overlap, meaning a rover must complete a job and travel to the next anchor point before starting another. We seek to minimize the makespan of the telescope, which we define to be the time required for all jobs to be completed, and all rovers to return to the base (so they may be stored and protected from lunar conditions). Thus our problem is given by
\begin{align}
    \min_{s_i, \; f_i, \; \mathcal{A}} & \quad \text{LCRT makespan} \label{eq:milp_simple}\\
    \text{s.t.} & \quad \text{job durations,}\nonumber \\
    & \quad \text{travel times} \nonumber
\end{align}
The rest of the report proceeds as follows. Section \ref{sec:milp} presents a mathematical model for our optimization \eqref{eq:milp_simple}, which captures the time-varying travel and job times at the core of our problem. Section \ref{sec:param} details how we generate the problem parameters for the optimization using the physical data provided. Section \ref{sec:results} studies how our method performs on a specific LCRT construction scenario, including how the makespan varies with the number of robots $n$. We conclude in Section \ref{sec:conclusion} with a brief discussion of the method and some next directions for future work.

\subsection{Mathematical Model}
\label{sec:milp}

Here we present the mathematical form of our assembly sequence optimization \eqref{eq:milp_simple}. We model the problem as a mixed-integer linear program (MILP), a common form for scheduling problems. To do so, we introduce two sets of variables, $ \mathbf{z}$ $\in \left\{0,1\right\}^{n \times m \times m},$ which are binary variables with $z^i_{j,k} = 1$ if job $j$ precedes job $k$ for worker $i$, and $\mathbf{t} \in \mbox{$\mathbb{R}$}$$^{n \times m}$ where $t^i_j$ is the start time of job $j$ on worker $i$. 

\subsubsection{Time-Invariant Form}
To begin, we formulate our problem in the case of time-invariant parameters before generalizing to the full problem. For the time-invariant problem, we consider a set of $m$ jobs which have duration $d_j$. Each job will be assigned to exactly one robot, with a fixed travel time $\delta_{j,k}$ required to move from job $j$ to job $k$. We also include $\delta_{0, j}$ and $\delta_{j,0}$ for $j = 1, \ldots m$, which are the travel times from and to the depot, respectively, for each job.

The time-invariant optimization is given by:
\begin{align}
\min & \quad C \nonumber \\
\text{s.t.} & \quad C \geq t^i_j + d_j + \delta_{j, 0} & \quad \forall i, j \label{eq:ti-makespan}\\
& \quad z^i_{j,k} \Rightarrow t^i_k \geq t^i_j + d_j + \delta_{j,k} \quad & \forall i, j, k \label{eq:ti-forward-ordering}\\
& \quad \neg z^i_{j,k} \Rightarrow t^i_j \geq t^i_k + d_k + \delta_{k,j} & \quad \forall i, j, k\label{eq:ti-rev-ordering}\\
& \textstyle \quad \sum_{i, k} z^i_{j, k} = 1 & \quad \forall j \label{eq:ti-complete}\\
& \quad t^i_j \geq \delta_{0,j} & \quad \forall j \label{eq:ti-depot}
\end{align}
We now discuss the constraints in more detail. Equation \eqref{eq:ti-makespan} requires the objective $C$ to be lower-bounded by the termination time of all jobs. Specifically, the objective must be greater than the start time of all jobs, plus their duration, plus the time required to return to the depot. The constraints \eqref{eq:ti-forward-ordering}, \eqref{eq:ti-rev-ordering} define the ordering of the jobs, where we use $\Rightarrow$ to denote an implication constraint (i.e., the constraint is imposed when the logical condition evaluates to true). If $z^i_{j,k} = 1$, then the start of job $k$ on worker $i$ must be greater than the start time of job $j$, plus the duration of job $j$ and travel time from $j$ to $k$. Equation \eqref{eq:ti-rev-ordering} imposes the logical inverse. The constraint \eqref{eq:ti-complete} enforces completeness, i.e., that all jobs are assigned to exactly one worker. Finally, \eqref{eq:ti-depot} requires the start time of each job must be greater than the time required to travel to it from the depot.   

\subsubsection{Piecewise-Linear Modeling}
We now discuss how to integrate time-varying problem data into our formulation. We seek to model the job durations and travel times as piecewise-linear (PWL) functions of time. For example, let us consider a generic PWL function $d = f(t)$ defined by points $(t_1, d_1), \ldots, (t_N, d_N)$. We define the function as
\begin{equation}
    f(t) = \begin{cases} d_1, & t \leq t_1,\\
                         d_i + (t - t_i) \frac{d_{i+1} - d_i}{t_{i+1} - t_i}, & t_i \leq t \leq t_{i+1},\\
                         d_N, & t \geq t_N.
    
    \end{cases}
    \label{eq:pwl-generic}
\end{equation}

Thus, we seek a way to express our problem data as PWL functions. To do so, we will use the concept of Special Ordered Sets (SOS) \cite{beale1969}, a common tool for handling PWL modeling in MILPs. These sets have two varieties; we say a vector $\mathbf{x} \in \mbox{$\mathbb{R}$}^N$ is in SOS(1) if only one of the entries $x_i$ is non-zero. Further, we say $\mathbf{x}$ is in SOS(2) if all entries $x_i$ are non-negative, at most two entries are non-zero, and these entries are adjacent. Support for SOS constraints is commonly included in MILP solver routines, such as Gurobi \cite{gurobi}, which we use to generate the results presented in Section \ref{sec:results}.

Thus, suppose in our problem we have variables $t, d$ which we seek to constrain such that $d = f(t),$ where $f$ is the PWL function \eqref{eq:pwl-generic} given above. To impose this constraint, we introduce an additional set of decision variables $\bm{\lambda} \in \mbox{$\mathbb{R}$}^N$, with constraints
\begin{align*}
    \textstyle \sum_{i=1}^N \lambda_i t_i &=t,\\
    \textstyle \sum_{i=1}^N \lambda_i d_i &= d,\\
    \textstyle \sum_{i=1}^N \lambda_i &= 1,\\
    \lambda_i &\geq 0, & \quad i = 1, \ldots, N,\\
    \bm{\lambda} &\in \text{SOS}(2)
\end{align*}
In short, we can interpret the $\lambda_i$ as interpolation weights between adjacent knot points $(t_i, d_i)$; the SOS(2) constraint is key to ensuring the function is interpolated only between adjacent points, rather than across all knot points. 

\subsubsection{Time-Varying Formulation}
Using this technique, we can now introduce time-varying problem data into our formulation. To do this, we introduce a set of $T$ knot points $\bm{\theta} =[t_1, \ldots, t_T]^T \in \mbox{$\mathbb{R}$}^T$, at which the job durations and travel times will be computed. Let $\mbox{$\mathbf{D}$}_j \in \mbox{$\mathbb{R}$}^T$ denote the vector of durations for job $j$, and $\bm{\Delta}_{j,k} \in \mbox{$\mathbb{R}$}^T$ denote the vector of transfer times between jobs $j$ and $k$. 

We also introduce two sets of non-negative variables, $\bm{\lambda} \in \mbox{$\mathbb{R}$}^{n \times m \times T}$, which are interpolation weights for the job start times, and $\bm{\gamma} \in \mbox{$\mathbb{R}$}^{n \times m \times T}$, which are weights for the job completion times. To conform to the PWL modeling, we impose
\begin{align}
    \sum_{i=1}^n \sum_{t=1}^T \lambda^i_{j,t} & = 1 & \quad \forall j \label{eq:tv-interp-lambda}\\
    \sum_{i=1}^n \sum_{t=1}^T \gamma^i_{j,t} &= 1 & \quad \forall j\\
    \bm{\lambda}^i_{j, 1:T} &\in \text{SOS}(2) &\quad \forall i, j\\ 
    \bm{\gamma}^i_{j, 1:T} &\in \text{SOS}(2) &\quad \forall i, j
\end{align}
Finally, to incorporate the time-varying problem data, we will make $\mathbf{d}, \bm{\delta}$ real-valued decision variables, and impose the constraints 
\begin{align}
    \textstyle \sum_{t=1}^T \lambda^i_{j,t} \theta_t &= t^i_j & \quad \forall i, j \label{eq:tv-time}\\
    \sum_{t=1}^T \sum_{i=1}^N \lambda^i_{j,t} d_t &= d_j &\quad \forall j\\
    \sum_{t=1}^T \sum_{i=1}^N \gamma^i_{j,t} \Delta_{j,k} &= \delta_{j,k} & \quad \forall j, k \label{eq:tv-travel}\\
    \sum_{t=1}^T \lambda^i_{j,t} (\theta_t + D_{j,t}) &= \sum_{t=1}^T \gamma^i_{j,t} \theta_t  & \quad \forall i, j \label{tv-duration}\\
    \sum_{t=1}^T \gamma^i_{j,t} &= \sum_{t=1} \lambda^i_{j,t} & \quad \forall i,j \label{eq:tv-assign-correct}\\
    \sum_{t=1}^T \bm{\lambda}^{1:n}_{j,t} &\in \text{SOS}(1) & \quad \forall j \label{eq:tv-sos-lambda}\\
    \sum_{t=1}^T \bm{\gamma}^{1:n}_{j,t} &\in \text{SOS}(1) &\quad \forall j \label{eq:tv-sos-gamma}
\end{align}
Here the constraints \eqref{eq:tv-time}-\eqref{eq:tv-travel} require $\bm{\lambda}$ to represent the job start time, and impose the interpolation scheme discussed previously for both job and travel times. Further, the constraint \eqref{tv-duration} requires the job completion time (on the RHS) to equal the start time of the job, plus its duration. With \eqref{eq:tv-assign-correct} we impose that jobs may have non-trivial final times iff they have non-trivial start times on the same agent. We note that the final two constraints, \eqref{eq:tv-sos-lambda}, \eqref{eq:tv-sos-gamma}, require the interpolation weights to have non-zero entries for only one agent per job, i.e., that each job is assigned to exactly one agent.

Thus, our full optimization problem is given by the constraints \eqref{eq:ti-makespan}-\eqref{eq:ti-depot} and \eqref{eq:tv-interp-lambda}-\eqref{eq:tv-sos-gamma}. Since $\mathbf{z}$ is a set of binary variables, but all constraints and the objective are linear in the decision variables, the problem is indeed a MILP, for which efficient commercial solvers exist.

\subsubsection{Implementation Details}
We implement our problem in Gurobi \cite{gurobi}, a commercial mixed-integer programming solver, using JuMP \cite{dunning2017}, a modeling package written in Julia. While the formulation described above is correct (i.e., optimal solutions solve the problem described in Section \ref{sec:formulation}), we found empirically that performance could be improved by adding redundant inequalities to our formulation.

Specifically, we introduce a final intermediate variable $\bm{\zeta} \in \mbox{$\mathbb{R}$}$~$^{n \times m \times m \times T}$, and constrain
\begin{equation}
    \sum_{k=1}^m \zeta^i_{j,k,t} = \gamma^i_{j,t} \quad \forall i,j,t
\end{equation}
We also impose the typical PWL constraints on $\bm{\zeta}$, requiring 
\begin{align*}
0 \leq \zeta^{i}_{j,k,t} &\leq 1,\\
\sum_{i=1}^n \sum_{t=1}^T \zeta^{i}_{j,1:m,t} &\in \text{SOS}(1) &\quad \forall j,\\
\sum_{i=1}^n \sum_{t=1}^T \zeta^{i}_{1:m,k,t} &\in \text{SOS}(1) &\quad \forall k,\\
\zeta^i_{j,k,1:T} &\in \text{SOS}(2) &\quad \forall i,j,k
\end{align*}
By introducing these intermediate variables, we can now capture when each robot transfers between specific jobs, allowing us to impose the (redundant) inequality constraints
\begin{align}
    \sum_{j=1}^m \sum_{t=1}^T \left(\lambda^i_{j,t} D_{j,t} + \sum_{k=1}^m \zeta^i_{j,k,t} \Delta_{j,k,t} \right) &\leq C &\quad \forall i
\end{align}
Empirically, we found these strengthening inequalities greatly improved the lower bound used by the solver, since the LP relaxation of the original problem typically had an optimal objective of zero.

\subsection{Parameter Generation}
\label{sec:param}
We now turn to the problem of generating the problem data used in our MILP formulation from the more abstract problem specification described in Section \ref{sec:formulation}. While our MILP formulation generates a schedule from job durations and travel times, our problem specification only includes a layout for the telescope and crater, a start time for the assembly process, and lighting-dependent speeds for the rovers. Thus, we need to compute both job durations (i.e., how much time is required to descend into the crater, retrieve the wire, and anchor it to the crater rim) and travel times between anchor locations. Since these times vary based on the time of day, we will compute them at a fixed set of knot points, and then approximate the true, continuous times as piecewise-linear interpolations between these knot points. 

\subsubsection{Illumination Computation}
Our first problem is to compute the illumination of various points of the crater as a function of time. As mentioned in Section \ref{sec:formulation}, we define starting time for the assembly operation as well as the location (latitude, longitude) of the crater on the Moon. Using this data, we can use the SPICE system \cite{acton2018} to compute the exact position and orientation of the crater with respect to the sun. This allows us to compute a relative direction of the sun from the crater normal, which we assume points outward along the ray from the moon's center to the crater center.

\begin{figure}[!h]
    \centering
    \includegraphics[width=0.6\columnwidth]{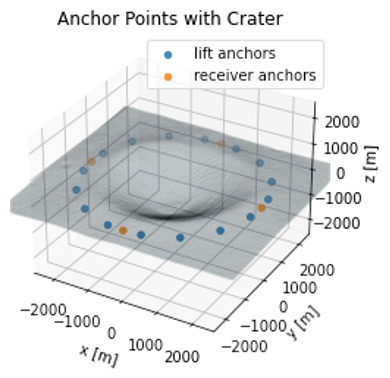}
    \caption{Isometric view of the prospective LCRT crater, with anchor points plotted. We use a ``heat method'' to reason about distances between the points and the crater center, which must be measured along the (curved) crater surface, instead of a straight line.}
    \label{fig:crater_view}
\end{figure}

In this work, we use a coarse illumination model, treating the sun as a directional light source (i.e., a point light at an infinite distance, with all light rays aligned along a single direction). Thus, we say a point on the crater is illuminated if the ray from the point to the sun does not intersect the moon, which would cause the point to be shadowed. Note this neglects variations in light intensity which would arise from reflection and scattering; we believe this coarse lighting model is a good first step for reasoning about navigability.

To implement this illumination model in software, we use the software package \texttt{trimesh} \cite{trimesh} to compute ray-mesh intersections for each point of interest along the ray pointing toward the sun, as generated by SPICE.

\subsubsection{Distance Measurement}
Further, while our problem specification includes lighting-dependent speeds for the rovers, we still must compute relative distances between the anchor points and the crater center to compute travel time (both along the rim, and into the crater). While the distance between anchor points can be easily approximated by the length of a planar arc connecting them, measuring distance to the crater center is more challenging. Because the rovers must travel along the crater surface, which is curved as shown in Figure \ref{fig:crater_view}, when descending into the crater, they will travel a farther distance than simply the Euclidean (or ``straight-line'') distance between the anchor points and crater center. Thus, we seek to measure the ``geodesic distance'' (see \cite{flaherty2013} for a more formal discussion) along the crater surface.

This is a common problem in computational geometry, and there exist fast solvers for measuring geodesic distance on triangle meshes. In particular, for this work we use the ``heat method'' \cite{crane2017}, as implemented in the Python package \texttt{potpourri3d} \cite{potpourri3d}. The heat method uses fast finite-element method to compute geodesic distances along the crater surface, which allows us to generate accurate travel times both along the crater rim and along its walls.

\subsubsection{Travel Time Computation}
Now, since we can compute illumination of and distance between points on the crater, and since we are given illumination-dependent rover velocities, we should be able to compute the travel time between points. 

However, one issue remains: the illumination of points can vary along the path, both as time passes and the rover's location changes (e.g., moving into shadow as it descends into the crater). Thus, the rover's velocity is non-constant along the path, which makes the typical travel time computation $\Delta t = \frac{d}{v}$ inaccurate, where $d$ is the distance traveled, $v$ is the (constant) velocity along the path.

Instead, the rover's position (along the path from its origin to its destination) is governed by a non-autonomous ordinary differential equation (ODE),
\begin{equation}
    \frac{dx}{dt} = v(x,t) = \begin{cases} v^\ell, & \mbox{$\mathcal{I}$} (x, t) = 1,\\
    v^d, &\text{otherwise}.\end{cases}
\end{equation}
where $\mbox{$\mathcal{I}$}(x,t)$ is an indicator function for if the point $x$ is illuminated at time $t$, $v^\ell$ is the velocity of the rover in full illumination, and $v_d$ is the rover velocity in darkness.

Thus, our problem is to solve for $t_f$ such that
\begin{equation*}
    \int_{0}^{t_f} v(x,t) dt = d, 
\end{equation*}
where $d$ is the distance traveled.

To solve this, we use a technique common in optimal control \cite{ascher1981} called ``time rescaling.'' We introduce a scaled time $\tau$, with $t = \alpha \tau$, where we define $x(\tau=0) = 0,$ and $x(\tau=1) = d$, and $\alpha > 0$ is the final time $t_f$.

We can now change variables in our ODE, yielding
\begin{equation*}
    \frac{dx}{d\tau} = \frac{dx}{dt} \frac{dt}{d\tau} = v(x, \alpha \tau) \alpha.
\end{equation*}
By introducing this scaled time, we can now treat the scaling factor $\alpha$ as a state in our ODE, with trivial dynamics $\frac{d\alpha}{dt} = 0$. Thus, we now have a two-point boundary value problem (2PBVP) in $x, \alpha$, which we can solve with numerical routines. 

Thus, to generate the drive times between points, we solve a 2PBVP, with velocities generated by the illumination checking procedure proposed previously. Practically, we sample a fixed number of points along each path, and a fixed number of timesteps at which we compute the illumination, and perform multilinear interpolation (in both position and time) to approximate illumination values. Computing the rim travel times is straightforward using this procedure; for job durations, we compute two 2PBVP solutions (one for descent, another for ascent), and add a constant factor to capture time required to grasp the cable at the lander, and to anchor it at the rim.

\subsection{Results}
\label{sec:results}
We now present numerical results demonstrating our assembly planner on an example LCRT design. Here we plan an assembly sequence for a telescope with $m_\ell = 16$ lift wires and $m_r = 4$ receiver wires, constructed within a 3km-diameter crater selected as a candidate by the LCRT team. Table \ref{tab:params} lists the parameter values used in the simulation, including velocity values for the rovers. To optimize all schedules, we allow the MILP solver to run for at most 10 minutes before returning the best feasible solution. 

\begin{table}[!h]
    \centering
    \ra{1.3}
    \resizebox{0.3\columnwidth}{!}{%
    \begin{tabular}{@{}ll@{}}
        \hline \vspace{-1em}\\
        \textbf{parameter} & \textbf{value} \vspace{0.25em}\\
        \hline\vspace{-1em}\\
        $M_\ell$ & $16$\\
        $M_r$ & $4$\\
        $v_r^\ell$ & \num{1e-1} \si{m/s}\\
        $v_r^d$ & \num{5e-2} \si{m/s}\\
        $v_d^\ell$, $v_a^\ell$ & \num{2e-2} \si{m/s}\\
        $v_d^d$, $v_a^d$ & \num{1e-2} \si{m/s}\\
        $R$ & \num{2.5e3} \si{m} \vspace{0.25em}\\
        \hline\\
    \end{tabular}}
    \caption{Parameter Values for LCRT Construction Scenario}
    \label{tab:params}
\end{table}

\begin{figure}[!h]
    \centering
    \includegraphics[width=0.5\textwidth]{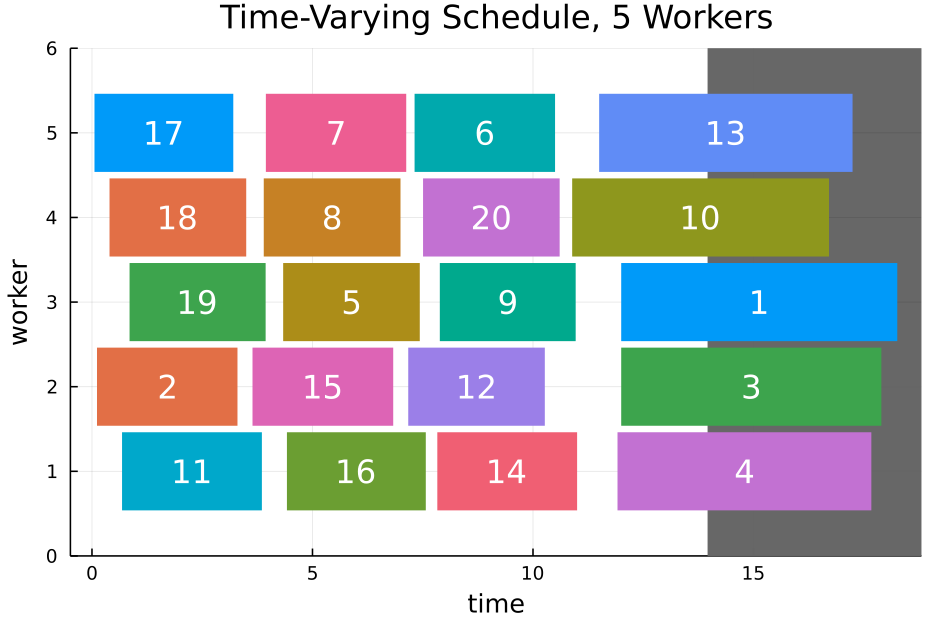}
    \caption{Planned assembly schedule with $n=5$ agents. Each colored bar shows the start time and duration of a specific wire being anchored. The background is shaded according to the lighting of the crater; lunar night is shown with a dark background.}
    \label{fig:schedule}
\end{figure}

Figure \ref{fig:schedule} plots an example schedule sequenced for a team of $n = 5$ rovers. We can see the proposed schedule does not include any overlapping jobs between agents, and that the jobs that occur partially during lunar night have longer durations, as expected. We can also note that the end times of jobs all roughly align; further, the rovers (4 \& 5) which seemingly end early perform jobs at wires located far from the depot (coincident with anchor 1). Thus, the optimized schedule is able to balance workloads effectively across all agents. 

\begin{figure}[!h]
    \centering
    \includegraphics[width=0.8\textwidth]{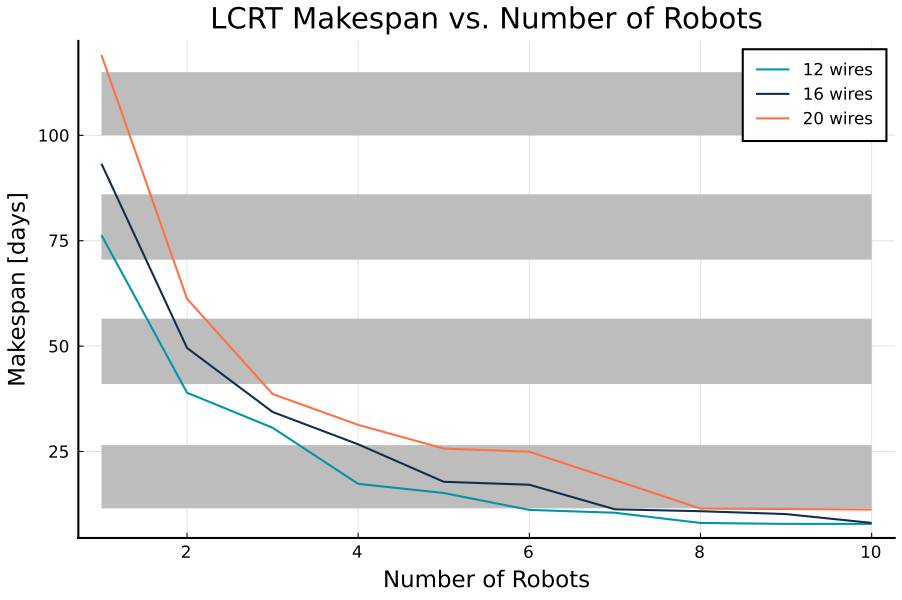}
    \caption{Optimized LCRT makespan plotted for the number of agents $n$ varying between 1 and 10 and a variety of LCRT designs. We can see diminishing returns to the number of agents, with larger marginal speedups when $n$ is small, as expected. Lunar night is represented by the shaded horizontal bars on the plot; teams with $n \geq 8$ can complete construction for all designs over the course of a single lunar day.}
    \label{fig:makespan}
\end{figure}

We further studied how the LCRT makespan returned by our solver varied with the number of rovers; this is an important data point for mission design, since additional rovers yield shorter makespans (and thus lower mission risk), but increase the mission cost. For this case study, we considered LCRT designs with $m_\ell = \left\{12, 16, 20\right\}$ lift wires and $m_r = 4$ receiver wires. Figure \ref{fig:makespan} plots the makespan for $n$ varying between 1 and 10. We can observe diminishing returns to the number of agents, with larger marginal speedups (i.e., speedups from adding one extra rover) when $n$ is small. We can also observe that when $n \geq 8$ the makespan is less than a single lunar day for all designs, meaning the team can complete LCRT in full sunlight. This is an important design point, since it means the assembly robots may not need to be designed to survive lunar night. As expected, the makespan increases with the number of wires for small teams, although the makespan converges to similar values as the number of robots grow, since the team can perform tasks in parallel. 

\subsection{Future Work}
\label{sec:conclusion}
In this report, we have presented a method for multi-robot assembly sequencing for the LCRT. We posed the scheduling problem as a mixed-integer linear program, and demonstrated how to include time-varying data in the problem formulation, by modeling job durations an travel times as piecewise-linear functions of time. We also provided an overview of how to generate this timing data from the realistic data (e.g., crater location and mesh, desired LCRT layout) provided as part of the design specification. Finally, we presented some numerical results of running our solver with some realistic parameter values, and observed that the assembly sequences returned were indeed reasonable, and observed diminishing returns in the number of agents $n$, as expected.

There exist numerous directions for future work. Perhaps the most compelling is finding ways to model stochastic job times and uncertainty in the planning problem. While in this work we considered the job and travel times to be deterministic, and known \textit{a priori}, the real world is uncertain and unpredictable. There has been extensive work on stochastic vehicle routing \cite{golden1979a,laporte1992a} which could provide interesting ways forward on reasoning rigorously about uncertainty inherent in the problem, such as modeling stops by robots when they cannot plan paths forward and require human assistance. Other interesting directions would include tighter formulations of the MILP; we typically terminate the solver before it returns a certificate of optimality for the schedule. Perhaps tighter formulations exist that would speed performance, and allow for replanning or solutions on resource-limited computers. Finally, we are interested in performing higher-fidelity simulation of the assembly task in order to verify our modeling assumptions (especially that our interpolation schemes are appropriate).

\chapter{Anchor Design and Deployment \label{ch:Anchor_and_Deployment}}

\begin{figure}[!h]
\centering
\includegraphics[width=6in]{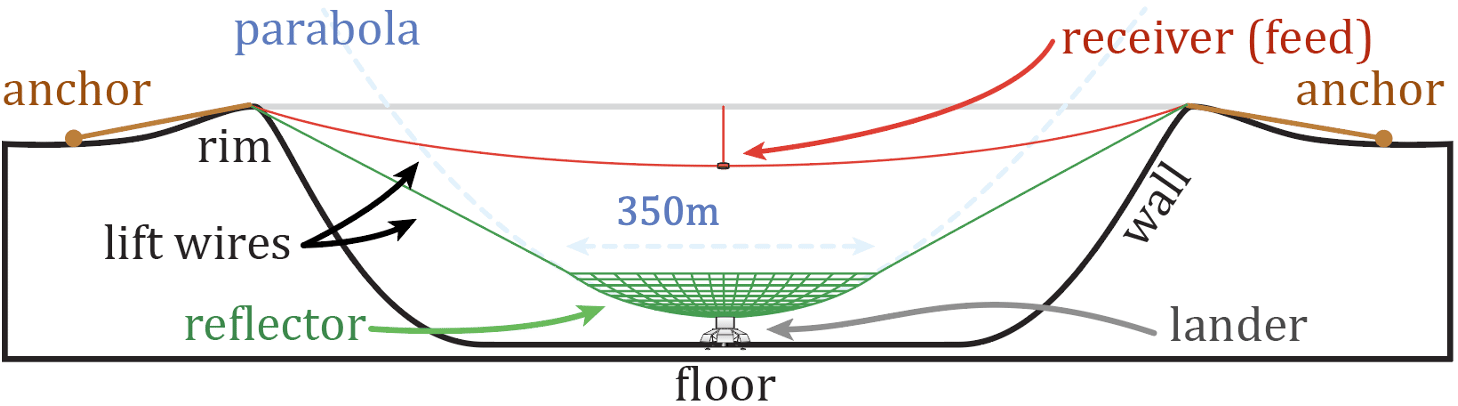}
\caption{Cross-section view of LCRT (not to scale)}
\label{fig:lcrt_cross}
\end{figure}

The LCRT antenna is composed of a 350~m diameter wire mesh reflector and an overhead receiver inside a 1.3~km diameter crater. 
Figure \ref{fig:lcrt_cross} illustrates the placement of the receiver, reflector, and anchors over the lunar crater. Currently, the reflector consists of 12 tethers and the overhead receiver consists of 4 tethers for a total of 16 anchors required on the surface of the Moon. 

The main challenge of this mission is the deployment and anchoring of the receiver and reflector components of the radio telescope. The deployment of a structure of this scale is difficult in space for a number of reasons: an autonomous deployment is required due to the large overhead of a human mission to setup the LCRT, yet an active deployment option using robots, such as pairs of DuAxel robots as proposed by \cite{Ref:McGarey2020_LCRT_Deployment} turns into a difficult problem of cost versus robots required. This problem arises due to the large size and scale of the antenna, lengthening the time required for each anchoring procedure. As robots often rely on solar charging, the risk of the arrival of lunar night before the completion of the anchoring process indicates a larger number of robots required, driving up mass and ultimately cost. 

However, there are still significant technological challenges remaining in the anchoring and deployment of the LCRT, especially for the requirements of a realistic, reliable, and cost effective system. The remainder of this report will focus on the detailed design and analysis conducted to achieve a successful deployment and anchoring of the receiver-reflector components of the LCRT. 

This report discusses LCRT's anchoring method and its deployment approach. The technical discussion in this report is organized into two sections: Anchoring (Section \ref{sec:Anchoring}) and Anchoring Deployment (Section \ref{sec:Deployment}). Each section begins with an overview of the trade study that led to the design choice of the anchoring and deployment approach and follows with a technical discussion on the analytical methods for estimating geometry, mass, and performance parameters. LCRT's system design uses these parameter estimates to guide the investigation of mission feasibility and design the Concept of Operations (ConOps). The results and concepts discussed in this report are from an initial study and, therefore, preliminary and analytical. The anchoring system and its deployment approach are subject to change as the mission concept evolves, and matures, and a deeper technical insight is gained from experimental tests. 

\section{Literature Survey}

The development of a viable anchor system for the Lunar Crater Radio Telescope (LCRT) is a critical element of the principal goal of positioning a radio telescope on the far side of the Moon. One area of concern is that the lunar regolith consistency, depth, and makeup on the far side of the moon is relatively unknown. Research of potential options for anchoring a radio telescope on the extreme lunar surface has generated many new ideas and iterations of proposals. The following is a summary of system options, current industry leaders, and products that were investigated in an effort to arrive at an ideal anchoring system for the LCRT. In the end, our research pointed to the most advantageous anchoring system as one that utilizes both simplicity and a launch and drag system that will prove durable and reliable long-term. This section summarizes the systems and designs that were reviewed in support of the final product.

The consistency and makeup of the lunar regolith poses a particular challenge in the consideration of anchoring systems for a large lunar radio telescope. Regolith and regolith simulant were discussed, researched and are integral to our testing of potential options going forward. While studying regolith and regolith simulant we considered and subsequently researched permafrost in the Artic and Antarctic as this environment is similar in nature to lunar regolith properties. Two of spacecraft that have attempted to penetrate the regolith of celestial bodies are ESA’s Rosetta mission and the USA’s Insight. Both missions were studied in detail for this report, which included a comprehensive review of research papers and literature as well as discussions with scientists and engineers from the beforementioned missions. Our research included an analysis of the Chang E-4 mission currently operating on the far side of the Moon. Physical Earth basic anchors and penetrators were also examined, including a large subset of boat anchors, military penetrators, structural anchoring and even hunting arrows, all of which were considered in the development of the LCRT anchoring system. Additionally, Tethers Unlimited contributed to our research by providing material specific their anchoring systems as well as research into auger drilling robotic rovers that employed lander launching harpoon-type systems. Two ship-to-shore emergency line throwers were investigated for a similar type of launch system in deploying anchors to the crater rims. The lander launching system variations looked at mechanical, compressed gas, and pyro launching systems. The deployment of an anchor was a designed based on the Danforth Fluke anchor.  We were able to re-engineer the anchor to accommodate the extreme environment of the lunar surface.

\subsection{Regolith}
\begin{figure}[!h]
\centering
\includegraphics[width=\textwidth]{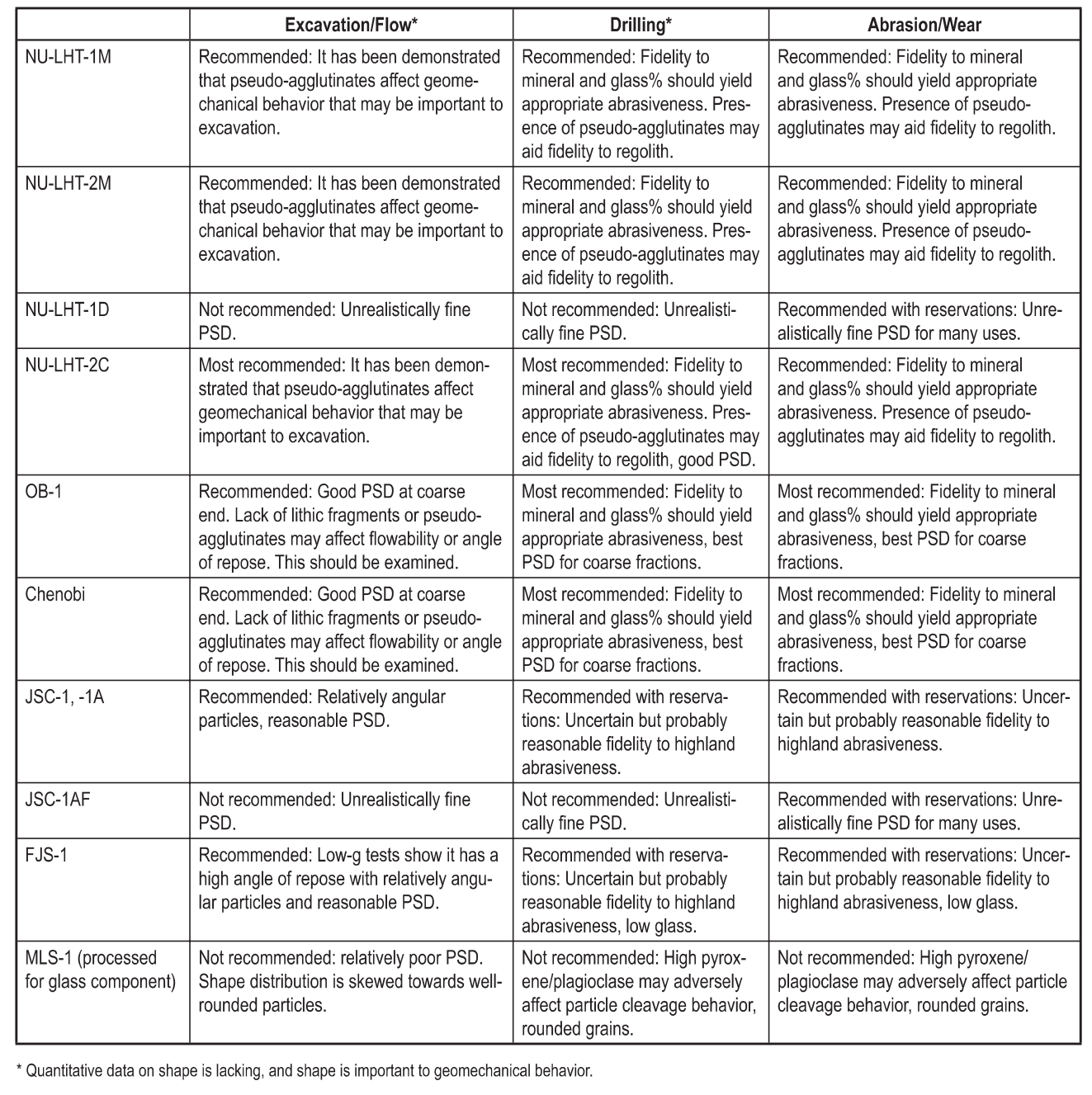} 
\caption{Simulant fit-to-use matrix for excavation/flow, drilling, and abrasion/wear \cite{Ref:Schrader2010lunar}} 
\label{fig:simulant_matrix}
\end{figure}

Not since the Apollo 17 mission in 1972 have we penetrated the lunar regolith or tested its depth. This poses a particular challenge for the Lunar Crater Radio Telescope (LCRT) project as very little is known of what lies below the surface regolith and specifically the obscure regolith of a crater rim on the far side of the moon. The Lunar Source Book, was used extensively during this portion of the LCRT project to better understand the challenge posed by these specific variables \cite{Ref:French1991lunar}. 
A detailed table of different regolith simulants, and their use cases are shown in Fig.~\ref{fig:simulant_matrix} from \cite{Ref:Schrader2010lunar}.

The Chang E-4 mission offers valuable insight into what we can expect when attempting to embed anchors into the regolith. During this mission, a Lunar Penetrating Radar (LPR) aboard the Yutu-2 Rover was able to see to a depth of 40 meters of the lunar regolith.  The rover revealed that to about 10 meters the regolith is generally void of rocks and solid pieces of regolith. But the Yuto-2 primarily focused on penetrating areas that were in a valley or somewhat flat field of regolith \cite{Ref:Zhang2021rock}. In regard to the LCRT, the depth along the edge of a crater is unknown and may offer greater potential for anchoring. 

The study of granular surfaces was also of interest for the LCRT.  A project called Ejecta-Minimizing Protocols for Applications Needing Anchoring of Digging on Asteroids (EMPANADA) used 2D and 3D models to show penetration into regolith. This allows for safe and effective ways to employ anchors on moons, celestial bodies and asteroids.  Advanced studies used the 3D in a Zero Gravity Plane \cite{Ref:Kollmer2021probing}.   

\begin{figure}[!h]
     \centering
     \begin{subfigure}[b]{0.48\textwidth}
         \centering
         \includegraphics[width=\textwidth]{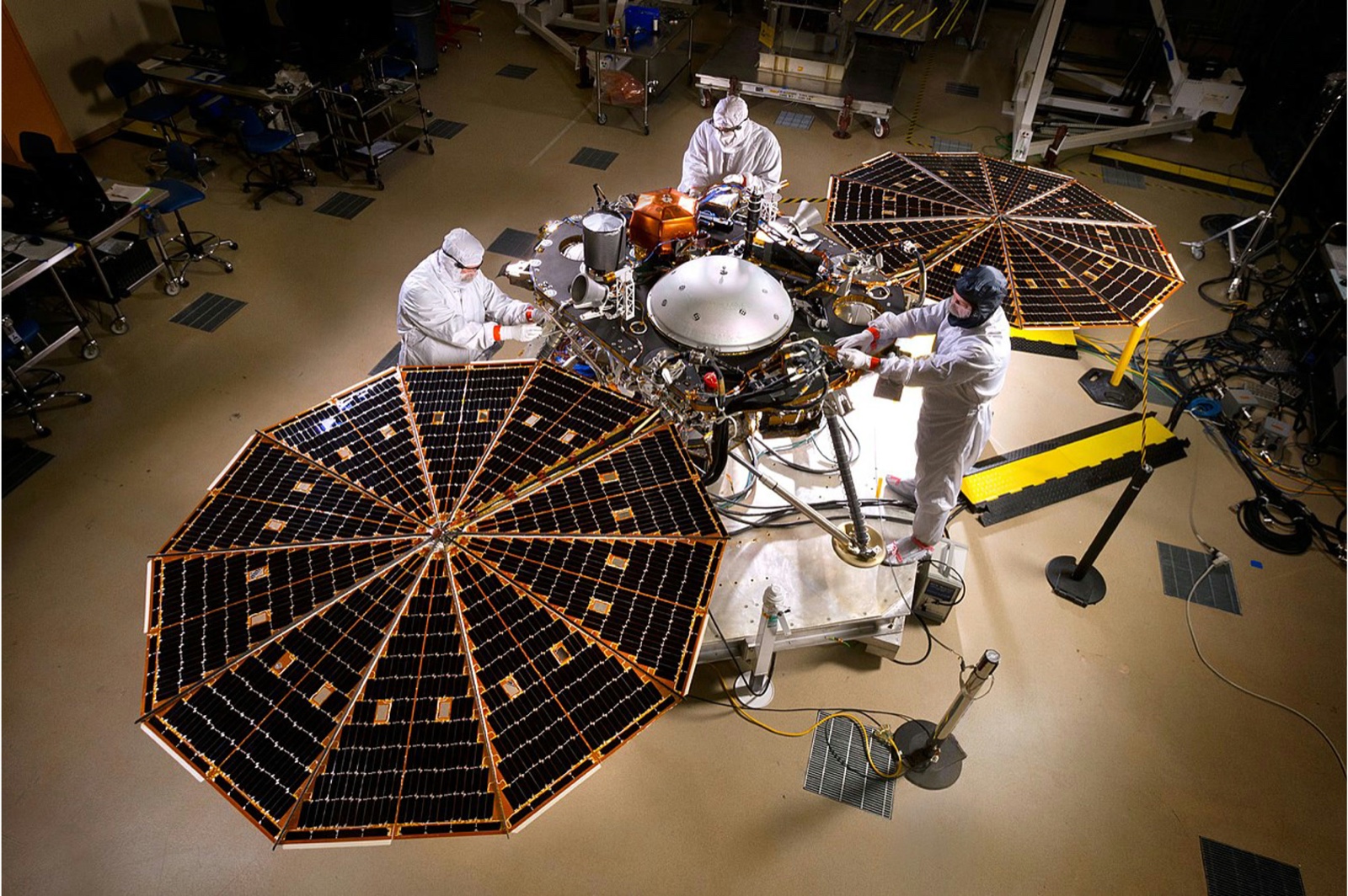}
         \caption{Interior Exploration using Seismic Investigations, Geodesy and Heat Transport (InSight) spacecraft \cite{Ref:InSight}}
         \label{fig:insight}
     \end{subfigure}
     \hfill
     \begin{subfigure}[b]{0.48\textwidth}
         \centering
         \includegraphics[width=\textwidth]{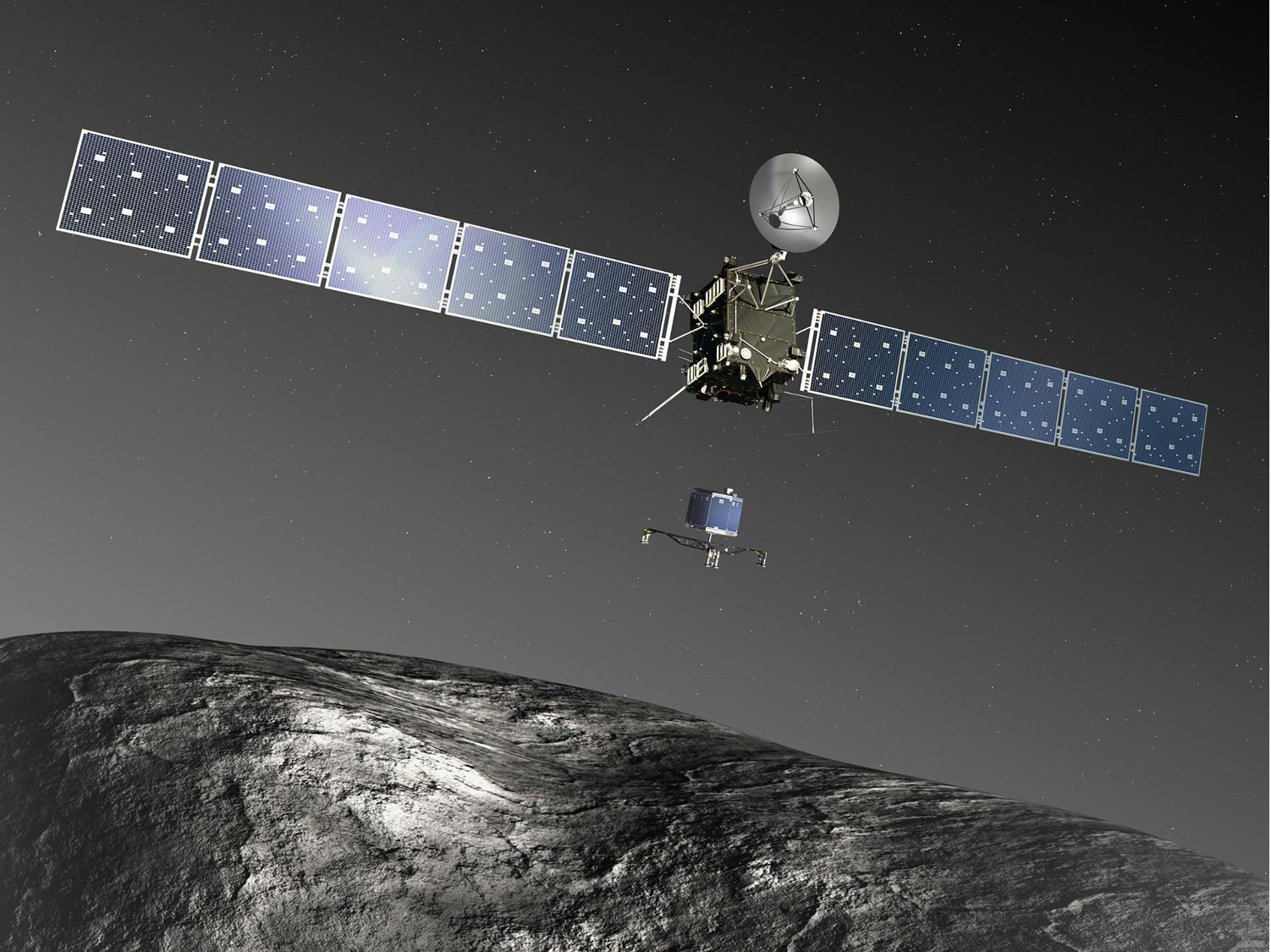}
         \caption{Rosetta spacecraft and Philae lander \cite{Ref:Rosetta}}
         \label{fig:rosetta}
     \end{subfigure}
        \caption{Prior missions that involved drilling into planetary surface}
        \label{fig:prior_missions}
\end{figure}

\subsection{Previous Missions}

From 2004 until its arrival on August 6, 2014, Rosetta and its lander Philae traveled to the comet 67/P Churyumov-Gerasimenko as shown in Fig.~\ref{fig:rosetta}. Philae attempted to land on the comet by penetrating the comet’s regolith with both a harpoon system and an ice drill. Philae was unable to successfully adhere itself to the comet, but this was by no fault of the anchor or drill. Instead the compressed gas had degraded from solar radiation over the 10-year journey.  For our research, we discussed specifics about the Rosetta mission with ESA as well as reviewed many research papers to derive viable solutions for LCRT’s anchoring system.

InSight was the second mission with regolith penetrating equipment, as shown in Fig.~\ref{fig:insight}. The Heat Flow and Physical Properties Package (HP3) was a mole penetrator which used a heated probe and a hammering vibration system to access the depths of the Martian regolith.

We collaborated with other NASA Innovative Advanced Concepts (NIAC) projects specific to anchoring in hopes of enhancing any data that may assist in the anchoring of the LCRT.  One that stood out was the Comet Hitchhiker Project. This NIAC project was proposed to develop a spacecraft that would utilize a harpoon or a tether to attach itself to a comet or asteroid \cite{Ref:Comet_Hitchhiker}. Additional missions that were researched include Osiris-REx, DARE, Hayabusa 2, RASSOR, TGSS, SATM, along with many more. 

\begin{figure}[!h]
\centering
\includegraphics[width=0.8\textwidth]{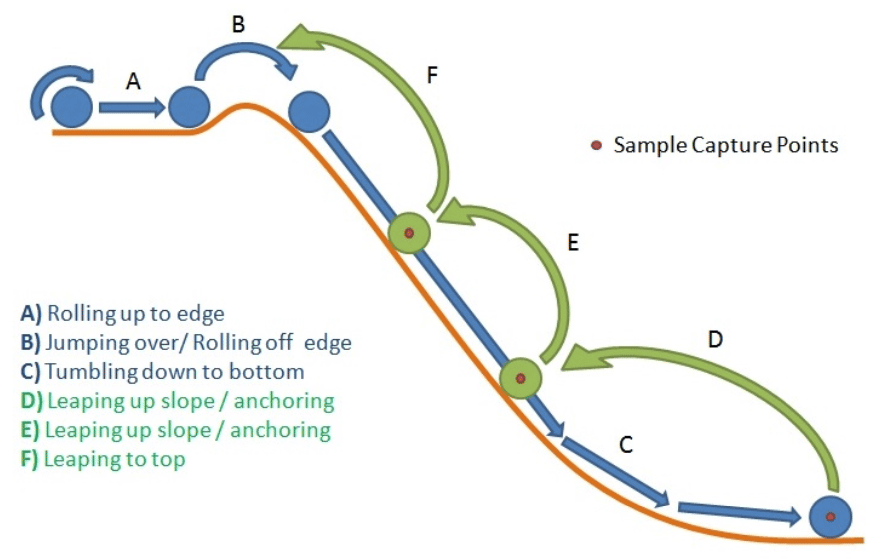} 
\caption{Preliminary Concept of Operations from \cite{Ref:Ebert2017dynamic}} 
\label{fig:ebert_conops}
\end{figure}

\subsection{Anchor Types}

There are numerous ways to anchor an object to a surface. The difficulty specific to anchoring the LCRT is that the regolith properties of the Moon is complex and very little is known about the subsurface of the lunar regolith. The Lunar Source Book was a piece of literature that we used extensively. Other areas of study were from the Apollo missions and current Chang e’ missions. Specific information about the Chang e’ missions was somewhat limited due to the political complexities between the United States and China. A paper written by Tom Ebert called, Dynamic Anchoring in Soft Regolith for Celestial Exploration, went into great detail to explain and then test the basics of anchoring. Some of the challenges that the LCRT faces were also discussed in this paper. Fig.~\ref{fig:ebert_conops} shows different anchoring points along the side of a lunar crater, a challenge specific to the LCRT’s anchoring system \cite{Ref:Ebert2017dynamic}.

Our research also examined anchoring options in use by several space mining companies. One company, Planetoid Mines, uses a razor type rover for placing anchors and digging into the regolith.  Another consideration is anchoring by the process of melting regolith, called Molten Regolith Electolysis, which involves heating regolith to a temperature of 1600 centigrade and clumping regolith together to create a anchor \cite{Ref:Machine_Moon}.  
Similar to the melting anchor theory is an approach called lunar sintering as described in Microwave Sintering of Lunar Soil: Properties, Theory, and Practices, which provides an indepth look at particulates of the lunar proporties along with sintering regolith to form and anchor \cite{Ref:Taylor2005microwave}. The silicate glass size of the lunar particles are favorable to microwave sintering.  Sintering can serve many other purposes in ISRU lunar operations, one of which could be anchoring. 
Helical anchors, or a simple drill sytle anchor, was seriously examined at and part of the intial plan at a point when rovers were proposed to drill anchors into the rim of the crater and then proceed down to lander to deploy mesh telescope.  Numerous types of drilling wer explored with the basic helical motion as out starting point.  Lateral and side force compositions were calculated, shaft and plate sizes were tested in a paper by Earth and Science \cite{Ref:Crabtree2008helical}.

\subsection{Projectile Launch Types \label{sec:Lit_survey_projectiles}}

A critical aspect of anchoring the LCRT to the lunar surface is the launch of projectiles to the rim of a lunar crater to affix and stabilize the mesh telescope dish. Initially, the basic framework considered for this project was based on a study by four mechanical engineering students completing their undergraduate final project at Purdue University called, Talus Low-G Anchoring System Final Design Review. Their experiment was accomplished on a shoestring budget with supplies that the students had found in the Purdue lab, along with other scraps. The students did a great job at the basic penetration and anchoring, which was a great place for us to start our examination of how we would go about anchoring the LCRT \cite{Ref:Anderson2016talus}.

\begin{figure}[!h]
     \centering
     \begin{subfigure}[b]{0.55\textwidth}
         \centering
         \includegraphics[width=\textwidth]{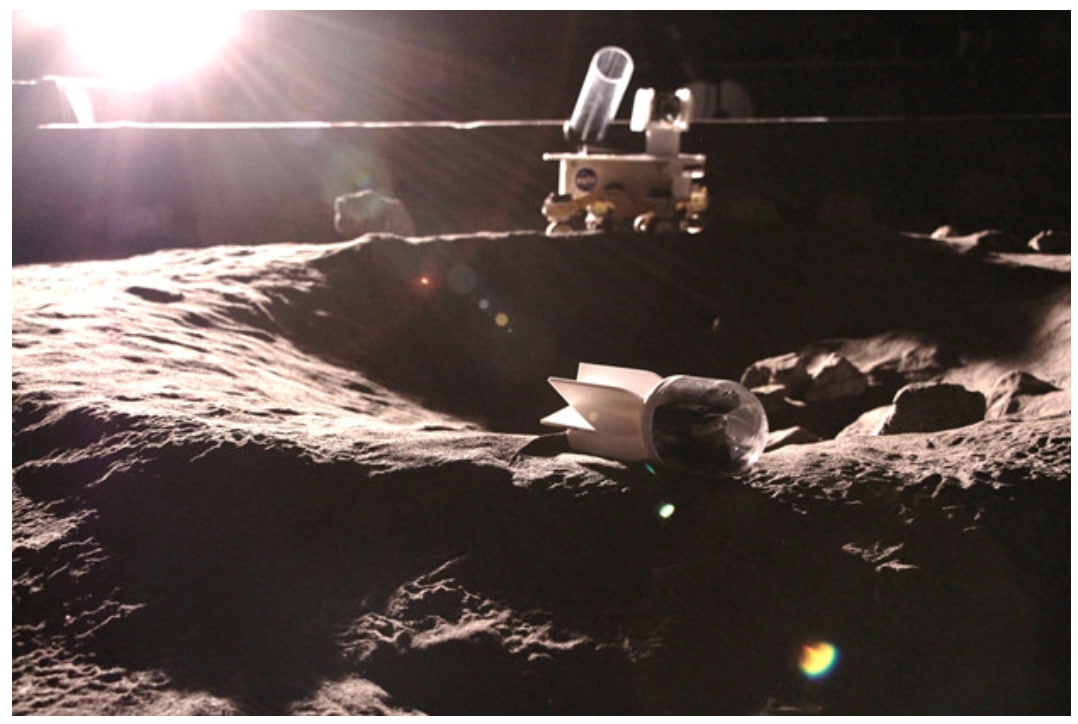}
         \caption{Projectile prototype in lunar simulant sandbox \cite{Ref:Dille2020phalanx}}
     \end{subfigure}
     \hfill
     \begin{subfigure}[b]{0.40\textwidth}
         \centering
         \includegraphics[width=\textwidth]{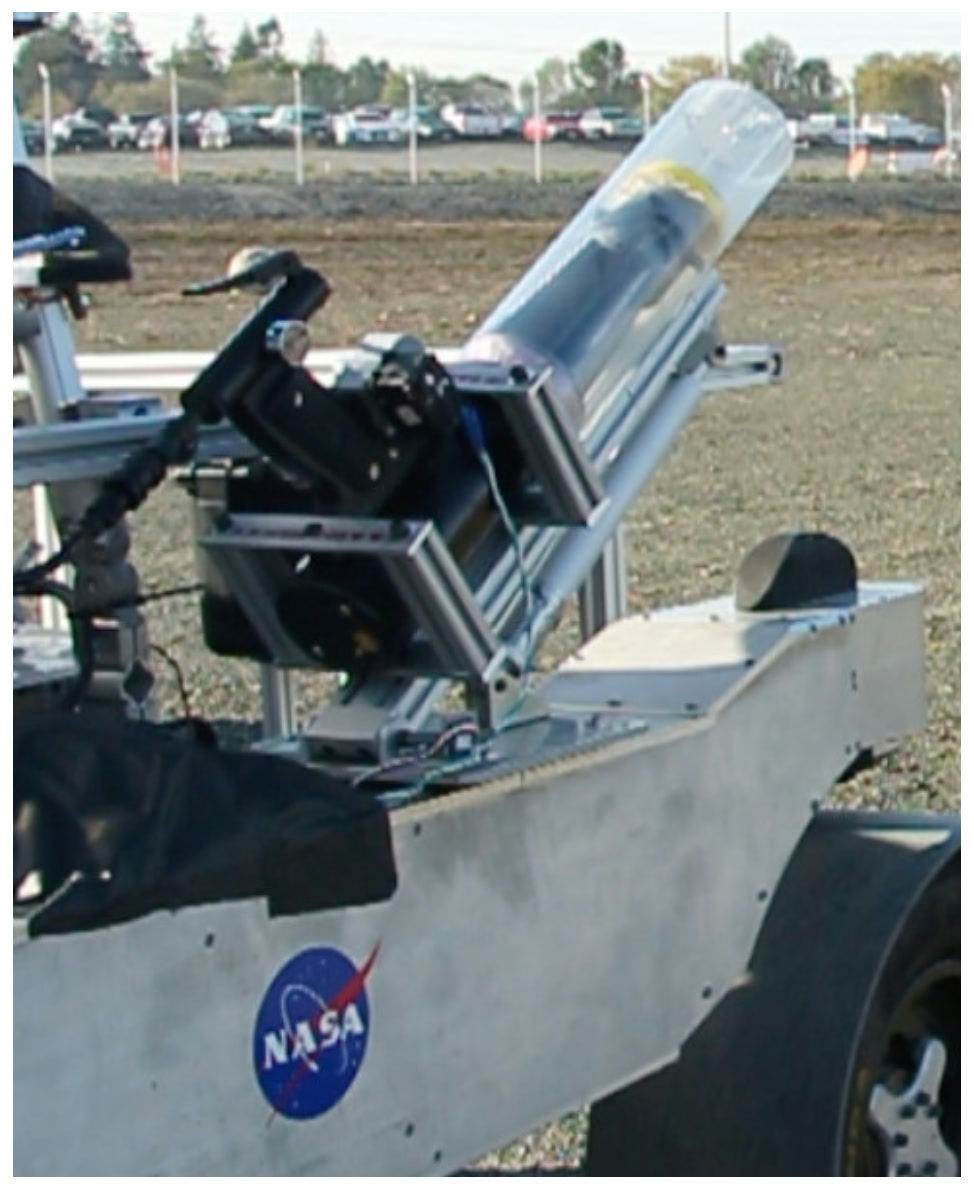}
         \caption{Cold gas propelled projectile launcher \cite{Ref:Dille2020phalanx}}
     \end{subfigure}
        \caption{PHALANX (Projectile Hordes for Advanced Long-term and Networked eXploration) projectile system \cite{Ref:Dille2020phalanx}}
        \label{fig:PHALANX}
\end{figure}

One of the systems studied, chosen due to the similarity of needs as those of the LCRT was the PHALANX system. The PHALANX launched projectiles from a rover utilizing a cold gas projectile system launched from a tube. The PHALANX was primarily a NASA Ames project, along with several universities that worked together to develop a rover that could launch a line across a crater. The project objective was to traverse steep crater walls, lava tubes and challenging terrain features \cite{Ref:Dille2020phalanx}.

The RAM was another project we researched. The RAM was a project developed by Tethers Unlimited, a company based in Bothell, Washington. The RAM was developed as a bridging device for the US Army and involved a projectile with line attached that was launched across a river. The projectile would then land and right itself before drilling into the surface to secure and enable the line to be pulled tightly across the expanse. The RAM is designed to hold up to 4000lbs on its tether line. The RAM had a flight distance of 50 meters, which is much shorter than the distance we were looking to cross. Many of the aspects of the RAM involved multiple pieces, which also could be an anchoring challenge for the LCRT \cite{Ref:SPIDER}. 

\begin{figure}[!h]
\centering
\includegraphics[width=\textwidth]{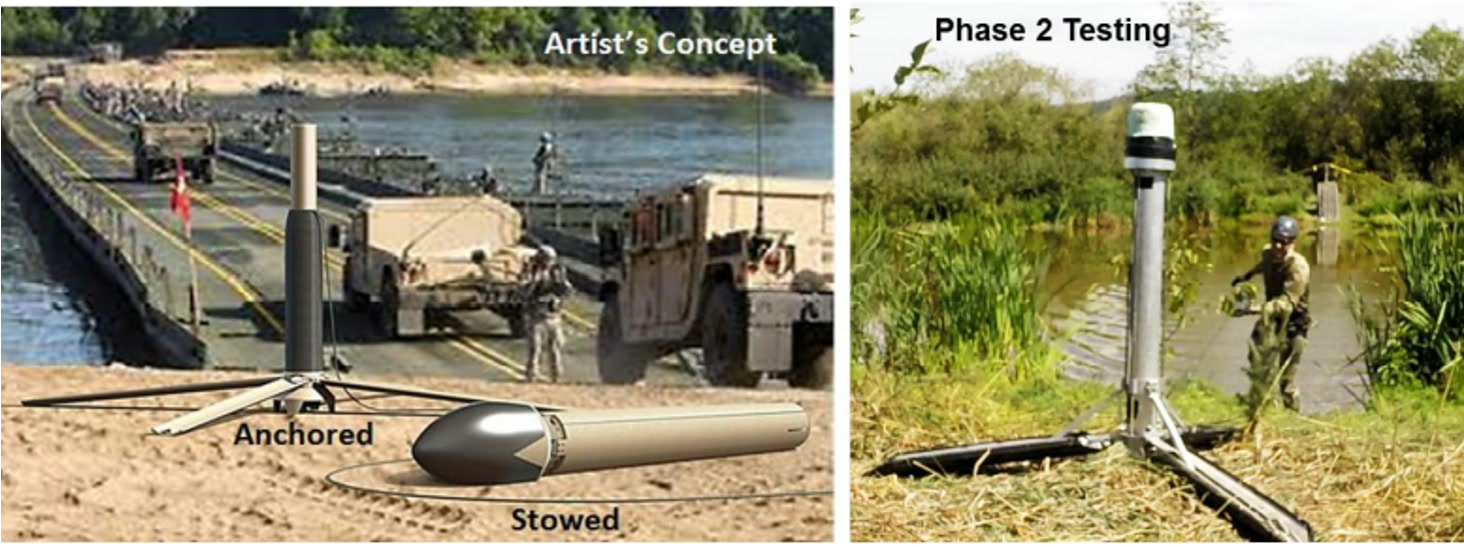} 
\caption{Launch-able Tagline and Remote Anchoring Module (RAM) can be launched across 50m gaps and autonomously anchor a tagline for transporting Army personnel and equipment \cite{Ref:SPIDER}}
\label{fig:RAM}
\end{figure}

Another projectile launch system considered was line throwers used in the shipping industry as an emergency pilot cable to secure adrift ships. Using a rocket launch, this system uses line throwers that can cover several hundred meters to anchor ship to ship or ship to shoreline. The two companies contacted and researched were Pains Wessex in Havant, United Kingdom and Ikaros located in Lindesberg, Sweden.  These line throwers were similar what the LCRT project was attempting for a line and anchor deployment of the mesh dish antenna.

\section{Anchor Design \label{sec:Anchoring}}
The anchor provides structural support for the suspension of the reflector and the receiver in the Lunar crater, which is a critical component of the LCRT infrastructure. There are sixteen anchors: 12 for the reflector and 4 for the receiver/feed. The reflector and receiver's structural design and stability requirements dictate the anchor's cardinality and angular location. We spaced the reflector and the receiver anchors equally around the crater's rim, with a 30-degree angular separation for the twelve reflector anchors and a 90-degree angular separation for the four receiver anchors. We designed the anchor in three sequential steps: First, we determined the loads imposed on the anchor using the mass of the suspended component and its corresponding tension in the lift wires. Next, we conducted a trade study of the various approaches to arrive at the best anchoring method for LCRT. Finally, using the mechanical properties of the Lunar regolith and the anchoring method obtained from the trade study, we produced a preliminary anchor design that satisfies the requirements of LCRT. The following sections will discuss the design step in detail.

\subsection{Loads on the Anchor}

\begin{figure}[hbt!]
    \centering 
    \includegraphics[width=0.5\linewidth]{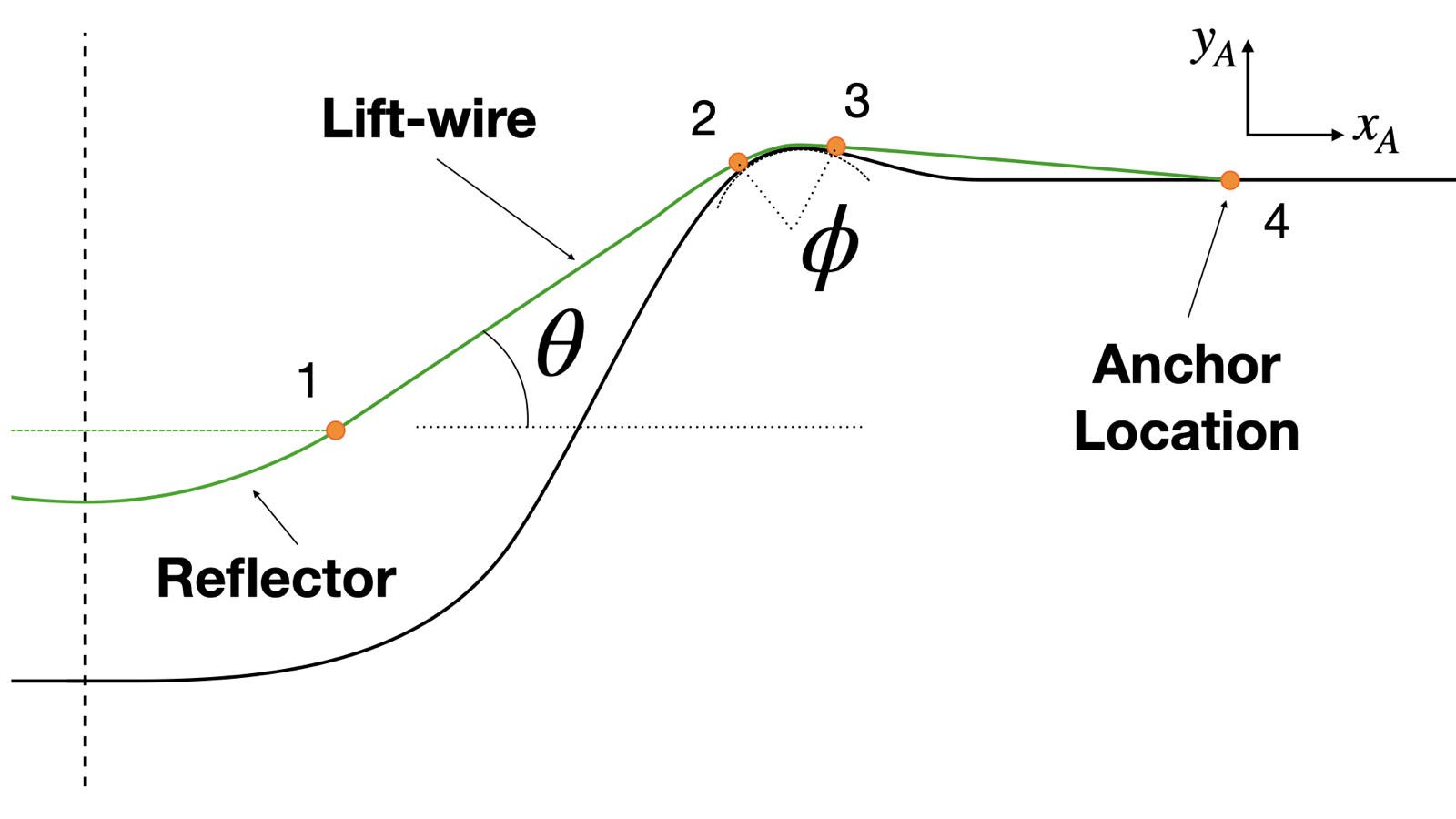}
    \caption{Anchor location and its load parameters.}
    \label{fig:anchor_location_and_parameters}
\end{figure}

Figure \ref{fig:anchor_location_and_parameters} shows locations and parameters specific to the anchoring system. Numbers 1-4 in Fig. \ref{fig:anchor_location_and_parameters} identify locations on the lift-wire that transfers the load imposed by the reflector or receiver system to the anchor. At \textbf{1}, the lift-wire connects to the reflector/receiver system at an angle \m{\theta} with the horizontal --- normal to the surface parallel to the crater's center; between \textbf{2-3}, the lift-wire wraps around the crater rim causing a change in direction by the angle \m{\phi}. The lift-wire terminates at station 4, transferring the tensile load to the anchor. The coordinates \m{\{x_A, y_A\}} defines the anchor's local reference frame. \m{F_t} is the tensile force in the lift-wire. At the anchor's location, we can decompose the tensile force into two components: The horizontal component \m{F_x^A} and the vertical component \m{F_y^A}, and the anchor's location makes \m{F_x^A >> F_y^A}. Equation \ref{eqn:x-force-anchor} and Eq. \ref{eqn:y-force-anchor} show the expression for the horizontal and vertical forces at the anchor. The parameter \m{e^{-\mu |\phi|}} reflects the capstan effect induced by the rim of the crater due to the change in direction \m{\phi}, and albeit small, we include it for completeness.

\begin{subequations}
    \begin{align}
        F_x^A &= -\dfrac{g_{\text{moon}} m_{\text{ref}}}{n \sin(\theta)}  e^{-\mu |\phi|} \cos(\phi + \theta) \label{eqn:x-force-anchor}\\
        F_y^A &= -\dfrac{g_{\text{moon}} m_{\text{ref}}}{n \sin(\theta)} e^{-\mu |\phi|} \sin(\phi + \theta) \label{eqn:y-force-anchor}
    \end{align}
\end{subequations}

The mass and geometry estimates of the reflector and the receiver are inputs to the anchor design. \m{m_{\text{ref}} = } \mbf{415} \m{[\text{kg}]} is the mass of the parabolic reflector and \m{m_{\text{ref}}=} \mbf{90} \m{[\text{kg}]} is the mass of the receiver. Also, \m{\theta = } \mbf{30} \m{[\text{deg.}]} for the reflector and \m{\theta} = \m{10} \m{[\text{deg.}]} for the receiver. And, there are \mbf{12} anchor points for the reflector and \mbf{4} anchor points for the receiver. We arrived at these numbers using detailed design of various components of LCRT. From these numbers we obtain the tension values in the lift-wire: \m{F_t = } \mbf{112.05} \m{ [N]} for the reflector and  \m{F_t =} \mbf{209.91} \m{ [N]} for the receiver, using 
\begin{equation}
    F_t = \sqrt{(F_x^A)^2 + (F_y^A)^2} = \frac{g_{\text{moon}} m_{\text{ref}}}{n \sin(\theta)}e^{-\mu |\phi|} .
\end{equation}
\noindent
The value for the receiver is higher than the reflector due to its shallower angle \m{\theta = } \mbf{10} \m{[\text{deg.}]} \m{ < } \mbf{30} \m{[\text{deg.}]}, and fewer lift wires. Using the tension values of the lift-wires, we can compute the local force components, \m{F^A_x} and \m{F^A_y}, at the anchor's location.

\subsection{Anchor Trade Study}
\begin{figure}[hbt!]
    \centering
    \includegraphics[width=\linewidth]{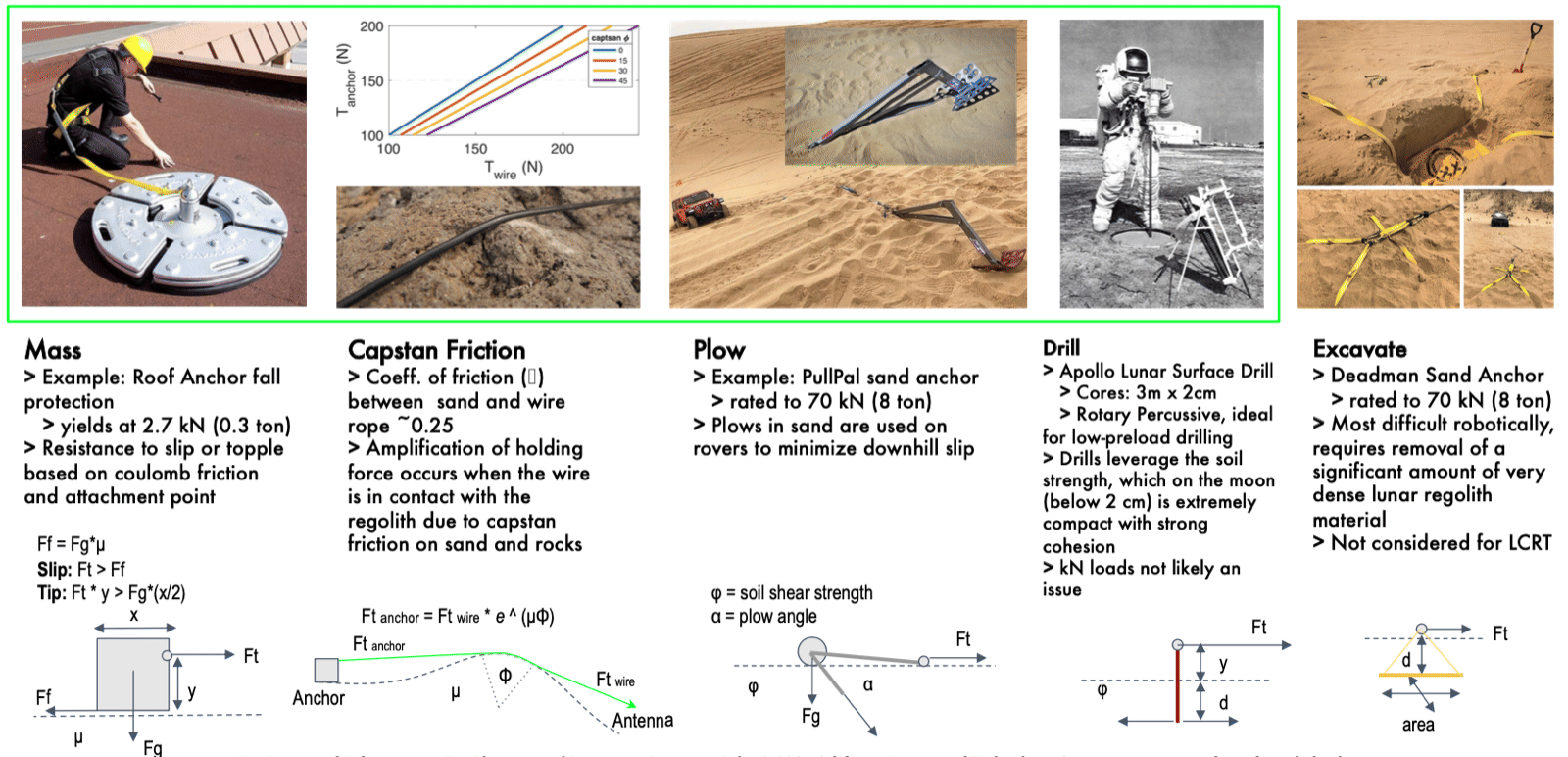}
    \caption{Options for anchoring LCRT's lift-wires. \cite{Ref:McGarey2020_LCRT_Deployment}}
    \label{fig:anchoring_options}
\end{figure}

\begin{figure}[hbt!]
    \centering
    \includegraphics[width=\linewidth]{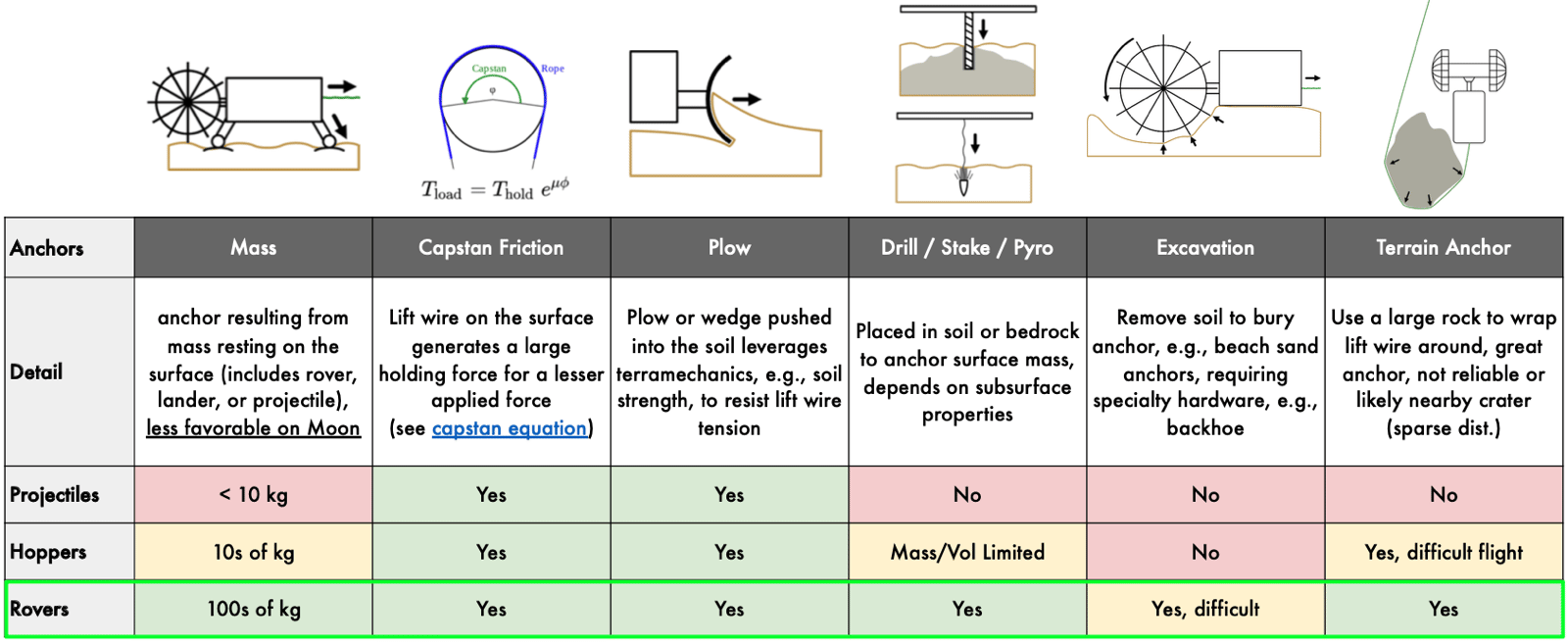}
    \caption{Anchor deployment options \cite{Ref:McGarey2020_LCRT_Deployment}}
    \label{fig:anchoring_deployment_options}
\end{figure}

The trade studies \cite{Ref:McGarey2020_LCRT_Deployment} establish the most optimum approach to anchoring LCRT's lift-wires. We conducted two trade studies: First, to identify the best anchoring approach (shown in Fig. \ref{fig:anchoring_options}), and a second trade study to identify the best deployment option (shown in Fig. \ref{fig:anchoring_deployment_options}). A plow anchor system emerged as the best approach from the trade study, not only due to its low mass and small geometry, but also due its ease of deployment as a projectile.

\subsection{The Anchor Design Model} \label{sec:anchor_design_model}
We designed a preliminary anchor to obtain an estimate of its Size, Weight, and Power (SWaP) requirements and to enable the hardware design of the anchoring system and the overall mission design. SWaP determination is essential because it directly affects the overall mission study and CONOPS. We also used the preliminary design's geometry estimate to develop the anchor hardware for experimental testing. In this section, we will outline the preliminary design process and also discuss the preliminary anchor design. 

\begin{figure}[hbt!]
    \centering
    \includegraphics[width=0.75\linewidth]{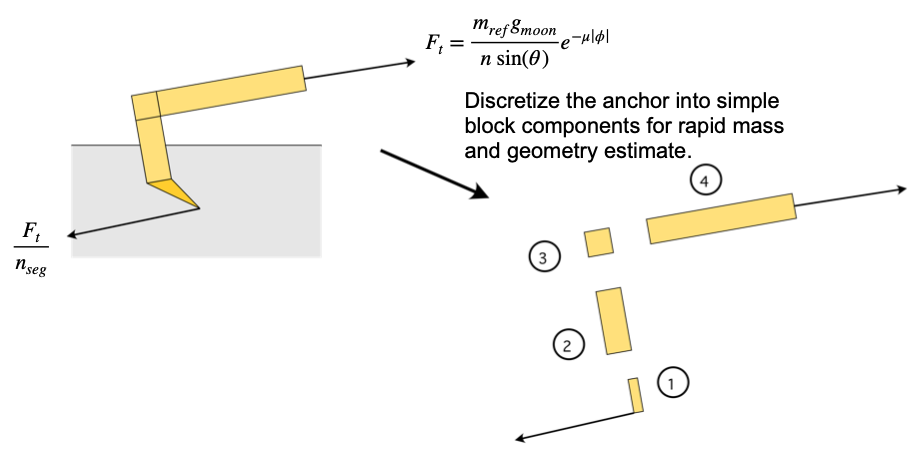}
    \caption{Simplified anchor geometry and its design segments.}
    \label{fig:plow_anchor_segments}
\end{figure}

The anchor design comprises four sections: the tip, the plow, the hub, and the arm, and Fig. \ref{fig:plow_anchor_segments} shows these components labeled 1-4, respectively. In the following discussion, we will often use the term "fluke" to refer to the tip and plow components collectively. Each of the four anchor components serves a specific function. The fluke's tip is the initial segment of the anchor, and its purpose is to engage with the regolith to accomplish the digging process. The tip's geometry is specially designed to rapidly and efficiently accomplish the digging process upon applying the lift wire's tension force. The component following the tip is the fluke's plow. It functions as the load-bearing component of the anchor by distributing the applied tension force over an area. Each of LCRT's anchors can have either 3 or 4 flukes that connect to its hub. Finally, the hub connects to the arm to which the lift wire is attached.

We break down the design of LCRT's anchor into two phases: Plow Anchor Modeling and Structural Modeling. During the Plow Anchor Modeling phase of the design, we obtained the geometric configuration of the anchor's fluke using various lunar regolith models and anchoring loads. We design the supporting elements for the plow components during the structural design phase. The output products from the structural and plow design phases give the anchor's overall size and weight estimate. 

\subsubsection{Structural Modeling} \label{sec:anchor_design_model_structural}

\begin{figure}[hbt!]
    \centering
    \begin{subfigure}[b]{0.49\textwidth}
        \centering
        \includegraphics[width=\linewidth]{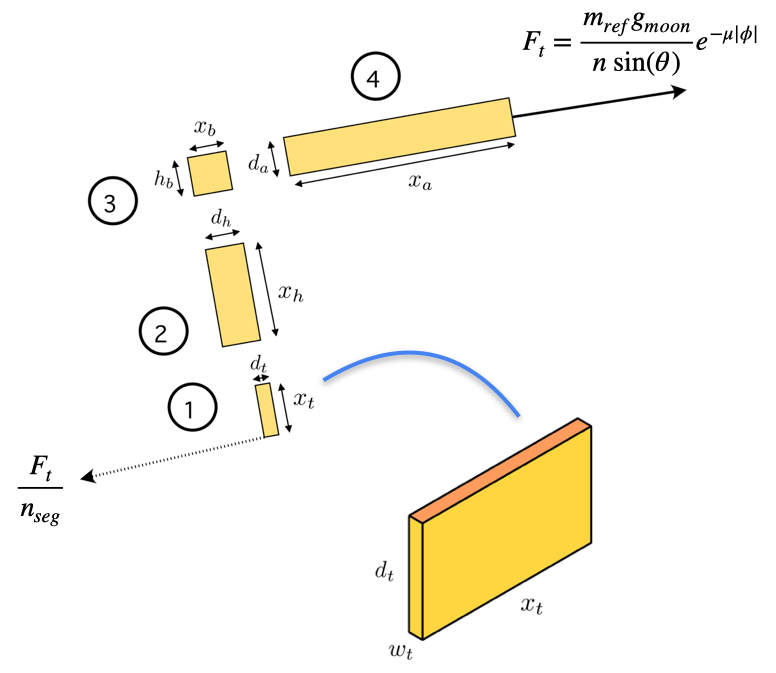}
        \caption{Component 1: Tip.}
        \label{fig:tip_component_geo}
    \end{subfigure}
    \hfill
    \begin{subfigure}[b]{0.49\textwidth}
        \centering
        \includegraphics[width=\linewidth]{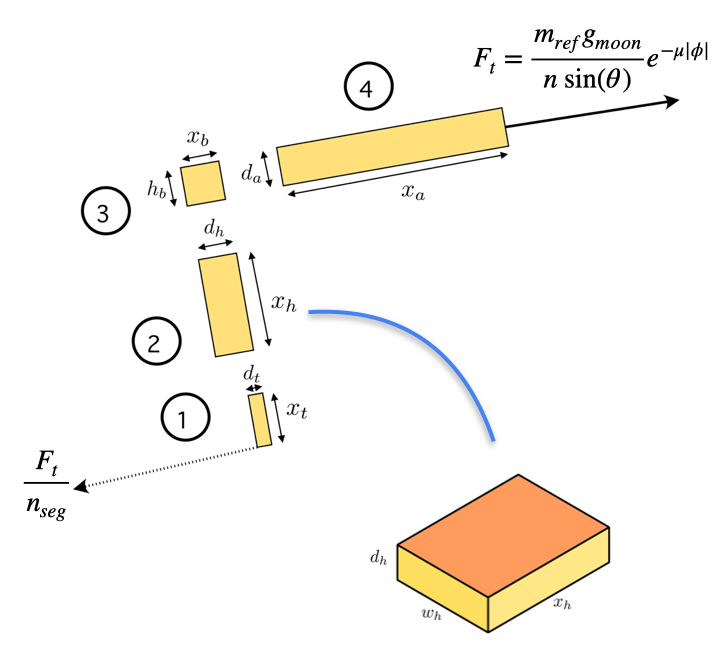}
        \caption{Component 2: Plow.}
        \label{fig:plow_component_geo}
    \end{subfigure}
   \caption{Geometric approximations of components \textbf{1} and \textbf{2} for preliminary design computations.}
   \label{fig:component_geometry}
\end{figure}

The structural design supports the fluke ( discussed in the next section) and the other anchor components. We base the design of the anchor components using elementary solid mechanics; Step 1. Compute the loads on each component; Step 2. Determine the stresses in each component; Step 3. Pick a material and design the geometry that satisfies the mechanical requirements established in Step 2. Repeat steps 1-3 for all four components. We assume all segments are cantilevered with force and moment loads at free ends. Also, we assumed a rectangular geometric approximation, identified by the parameters \m{x_i, y_i} and \m{z_i}, for each component shown in Fig. \ref{fig:plow_anchor_segments}. While the anchor's actual geometry is more geometrically involved, the rectangular approximation suffices for an initial estimate of the geometry. At a later stage and in future papers on LCRT's anchors, we will employ detailed design, Finite-Element-Analysis (FEA) codes, and experimental verification to obtain the accurate geometry and mass. Using elementary solid mechanics, rectangular approximation of structural elements, and the loading condition described in Fig. 2, we obtain the expressions for maximum shear and normal stresses for components 1-4: one and two. 
  
\noindent
\emph{Component 1}
\begin{equation}
    \sigma_{max} = 6 \frac{F_t x_t}{n_{seg} w_t d_t^2}; \quad \tau_{max} = \frac{3}{2} \frac{F_t}{n_{seg} d_t w_t}; \quad \text{volume} =  x_t w_t d_t
    \label{eqn:component_1}
\end{equation}

\noindent
\emph{Component 2}
\begin{equation}
    \sigma_{max} = 6 \frac{F_t (x_t + x_h)}{n_{seg} w_h d_h^2}; \quad \tau_{max} = \frac{3}{2} \frac{F_t}{n_{seg} d_h w_h}; \quad \text{volume}  = x_h w_h d_h
    \label{eqn:component_2}
\end{equation}

\noindent
\emph{Component 3}
\begin{equation}
    \sigma_{max} = 6 \frac{F_t }{d_b h_b} \left( 1 + \frac{6 (x_t + x_h)}{h_b} \right); \quad \tau_{max} = \frac{3}{2} \frac{F_t}{x_b d_b}; \quad \text{volume}  = x_b d_b h_b
    \label{eqn:component_3}
\end{equation}

\noindent
\emph{Component 4}
\begin{equation}
    \sigma_{max} = \frac{F_t}{n_{seg} d_a w_a} \left(1  + \frac{6 (x_t + x_h)}{ d_a } \right); \quad \tau_{\max} = \frac{3}{2} \frac{F_t}{n_{seg} x_a w_a}; \quad \text{volume} = x_a d_a w_a
    \label{eqn:component_4}
\end{equation}

Here, \m{n_{seg}} is the number of fluke segments in the anchor; for LCRT, this value can be either 3 or 4. The normal and shear stress values and material properties are used and evaluated against failure criteria to obtain the geometry parameters \m{x_i}, \m{y_i}, and \m{z_i} for \m{i = t, h, b}, and \m{a}. The choice of \m{x_i}, \m{y_i}, and \m{z_i} for each component directly leads to its volume estimation, \m{v_i} = \m{x_i * y_i * z_i}, and subsequently, its mass using material density. This approach to structural design and mass and volume estimates are highly conservative and may slightly overestimate design parameters. However, it provides a valuable starting point for the detailed design of the anchor and provides the mission design with estimates for geometry and mass estimates. The following equation captures the total volume of the anchor:
 
\noindent
\emph{Total Volume}
\begin{equation}
    \text{Total Volume} = n_{seg} (x_t w_t d_t + x_h w_h d_h) + d_b x_b h_b + x_a d_a w_a. 
    \label{eqn:total_volume}
\end{equation}

\subsubsection{Plow Anchor Model} \label{sec:anchor_design_model_plow}

\begin{figure}[hbt!]
    \centering
    \includegraphics[width=0.6\linewidth]{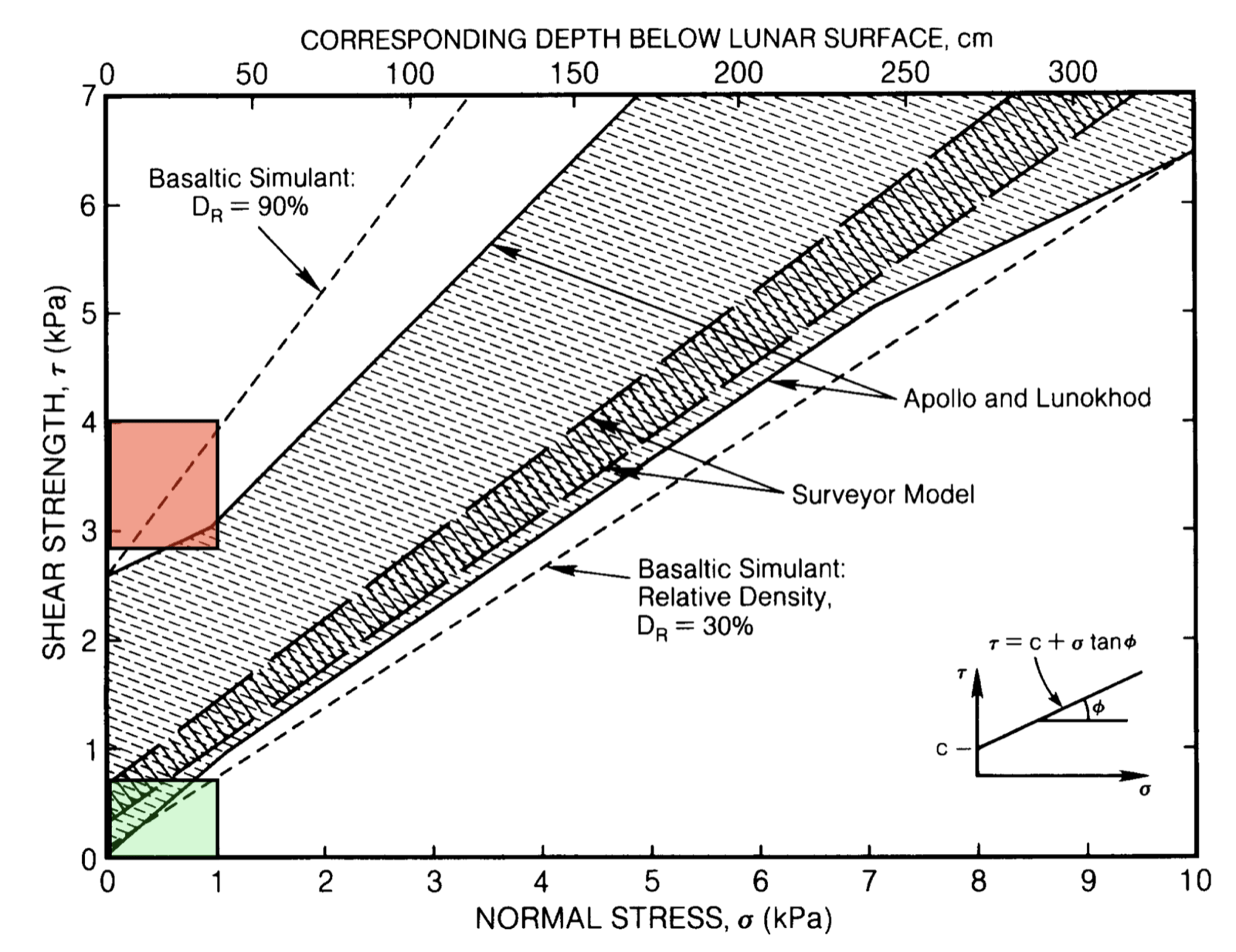}
    \caption{Lunar regolith mechanical properties \cite{Ref:French1991lunar}.}
    \label{fig:regolith_mechanical_properties}
\end{figure}

The plow anchor model provides the anchor with the geometry needed for passive plow anchoring. While the model discussed in the previous section only provides structural support, the geometry obtained from the plow model dictates the anchor's function --- which is to bear the tensile loads imposed on it by the lift wires. The plow anchor model informs the fluke's geometry --- the anchor's tip and plow. The incident area, \m{a_i}, is the projected area of some section of a component, either tip or plow, which is normal to the lift wire's direction of applied tension to the anchor. The incident stress, \m{\sigma_i}, is the applied tension force over the incident area. A segment is the fluke's discretized elemental area indexed using the subscript \m{i}.  

\emph{The plow anchoring process}: Upon deployment, when tension is applied to the lift wire, the anchor initially moves until its tip engages with the regolith, upon which its speed is reduced, and the digging process begins. During the dig phase, the anchor penetrates the lunar regolith until there is sufficient incident area against the regolith to bear the tension load imposed on the anchor. When this occurs, we say the anchor is in the hold phase. We distill the process into three steps: \emph{engagement, dig, and hold}. Essentially, Fig. \ref{fig:regolith_mechanical_properties} is the normal and shear stress estimates of the lunar regolith against depth below the lunar surface. 

Most of the engagement and dig phase occurs at the fluke's tip, and the incident area is designed so that the incident stress of the tip component consistently exceeds the regolith's shear and normal stress for the desired dig depth. The highest possible incident stress is applied to the regolith during the engagement step to force into the dig step and reduce the anchor's travel when tension is applied; therefore, we choose the smallest possible incident area for the tip. The fluke's plow accomplishes the holding step of the anchoring process. Here, the plow's incident area must be large enough to support the lift wire's tension for the given values of the regolith's shear and normal stress at depth; here, the plow's incident area must substantially increase over the tip's incident area. In Fig. \ref{fig:regolith_mechanical_properties}, the red and green boxes show the choice of regolith's mechanical properties engagement-dig and hold phases, respectively. 

\begin{figure}[hbt!]
    \centering 
    \includegraphics[width=0.5\textwidth]{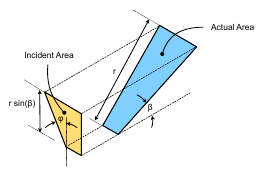}
    \caption{Wedge Element Geometry}
    \label{fig:wedge_geometry}
\end{figure}

We assume a wedge geometry, as shown in Fig. \ref{fig:wedge_geometry}, for each component of the fluke. Here, \m{w} is the width of the wedge's tip, \m{r} its height, \m{\phi} is the wedge angle, and \m{\beta} is the incident angle of the wedge component to the regolith's surface. The incidence angle, beta, allows for varying the incident area while keeping the original area of the component constant by projecting the original area by beta. The elemental wedge area is

\begin{equation}
  d a_i (r) = w \sin(\beta) dr + \sin^2(\beta) \tan(\phi) dr.
  \label{eqn:}
\end{equation}

\noindent
On integrating the above equation for a given depth \m{d}, we obtain the expression of the component's incident area:

\begin{equation}
    a_i(d) = w (d - d_0) \sin(\beta) + \frac{(d - d_0)^2}{2} \sin^2(\beta) \tan(\phi) + a_i(0).
\end{equation}

\noindent 
Here, we increment the element index, \m{i}, in direction starting form the fluke's tip to its plow. Also, \m{a_i(0)} is the accumulated area at the start of integration.

\subsection{LCRT's Lunar Anchor}

\begin{figure}[hbt!]
    \centering
    \begin{subfigure}[b]{0.49\textwidth}
        \centering
        \includegraphics[width=\linewidth]{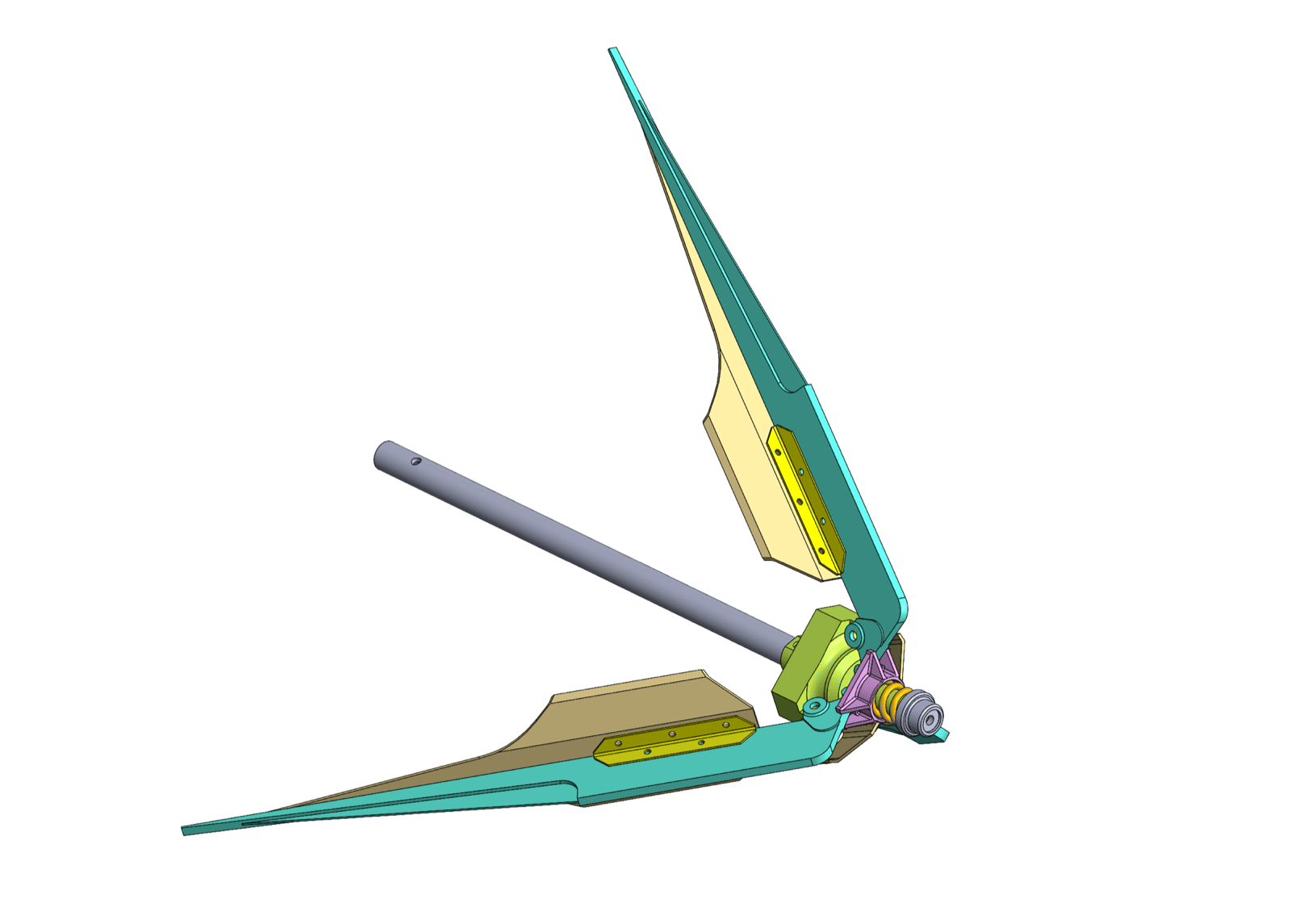}
        \caption{Reflector anchor fully deployed.}
        \label{fig:deployed_view}
    \end{subfigure}
    \hfill
    \begin{subfigure}[b]{0.49\textwidth}
        \centering
        \includegraphics[width=\linewidth]{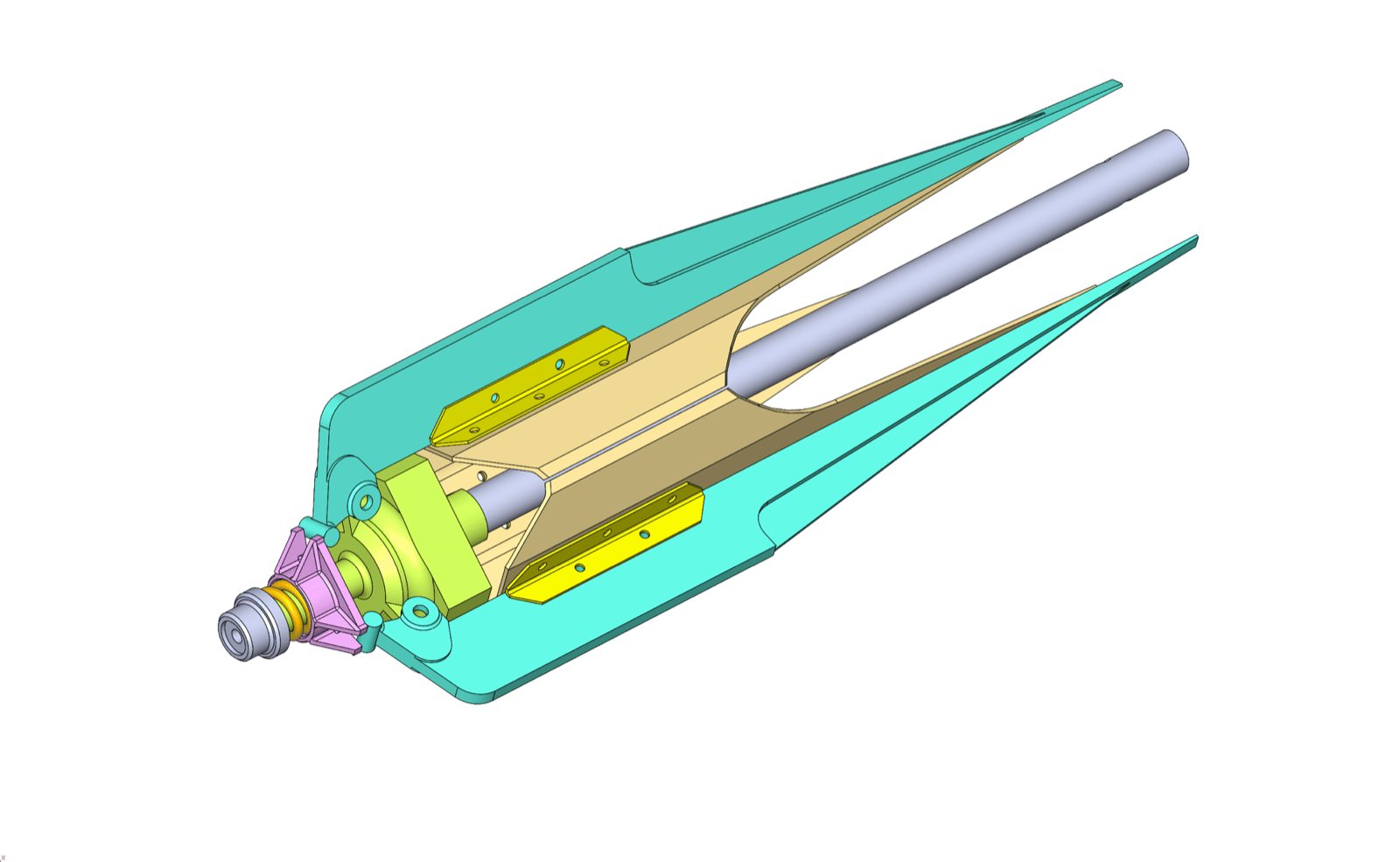}
        \caption{Reflector anchor fully packed (Projectile mode).}
        \label{fig:folded_view}
    \end{subfigure}
   \caption{Geometric approximations of components \textbf{1} and \textbf{2} for preliminary design computations.}
   \label{fig:LCRT Reflector Initial Design}
\end{figure}

We designed a preliminary passive plow anchor for LCRT's reflector and receiver using the structural and plow modeling methods described in Section \ref{sec:anchor_design_model}. The applied tension loads are \m{F_t = 214\,N } and \m{F_t = 224\,N} for the reflector and receiver. We used the regolith properties shown in Fig. \ref{fig:regolith_mechanical_properties} for this design; The red region dictated the design of the tip, and the green region informed the plow's design. Table \ref{tab:anchor_geom} shows the values for \m{x_i}, \m{y_i}, and \m{z_i} for components 1-4 described in Fig. \ref{fig:component_geometry} for all values of \m{i = 1, 2, 3}, and \m{4}. Table \ref{tab:anchor_geom} also shows the respective masses for the reflector and receiver anchors. Note that this version of the Lunar anchor has three fluke segments. Fig. \ref{fig:LCRT Reflector Initial Design} shows the CAD rendering of the Reflector anchor without the fasteners. This anchor version also includes a hinged deployment model for the fluke, which we can pack into a projectile for deployment from the lander (see Fig. \ref{fig:folded_view}). 

\begin{table}
    \centering
    \caption{\label{tab:anchor_geom}LCRT anchor's geometry.} 
    \begin{tabular}{| r | c | c | c |}
        \hline 
        Parameter & Reflector & Receiver/Feed & Units \\
        \hline 
        Mass (per anchor) & 2.16 & 2.66 & [kg] \\
        \m{x_a} & 200 & 150 & [mm] \\
        \m{x_b} & 125 & 120 & [mm] \\
        \m{x_c} & 30 & 50 & [mm] \\
        \m{x_d} & 325 & 300 & [mm] \\
        \m{y_a} & 15 & 17 & [mm] \\
        \m{y_b} & 50 & 50 & [mm]  \\
        \m{y_c} & 15 & 18 & [mm] \\
        \m{y_d} & 15 & 17 & [mm] \\
        \m{z_a} & 5 & 5 & [mm] \\
        \m{z_b} & 8 & 11 & [mm] \\
        \m{z_c} & 15 & 18 & [mm] \\
        \m{z_d} & 15 & 17 & [mm] \\
        \hline
    \end{tabular}     
\end{table}

\subsection{LCRT's Experimental Anchor}
The anchor designed in the previous section stems purely from analytical methods discussed in Section \ref{sec:anchor_design_model}. The analytical methods are only an approximation of a very complex anchoring problem, so the experimental anchor is designed to 1) refine the analytical design process and model and 2) gain a better understanding of the anchor-regolith interaction of engagement, dig and hold phases of the anchoring process. To that end, we are embarking on fabricating and testing an experimental version of the anchor to update, validate and verify the design methods. In this section, we will briefly describe the regolith model and the detailed design of the experimental anchor. \\

\begin{figure}[hbt!]
    \centering
    \begin{subfigure}[b]{0.49\textwidth}
        \centering
        \includegraphics[width=\linewidth, trim={1.0cm, 0.5cm, 1.0cm, 0.4cm}, clip]{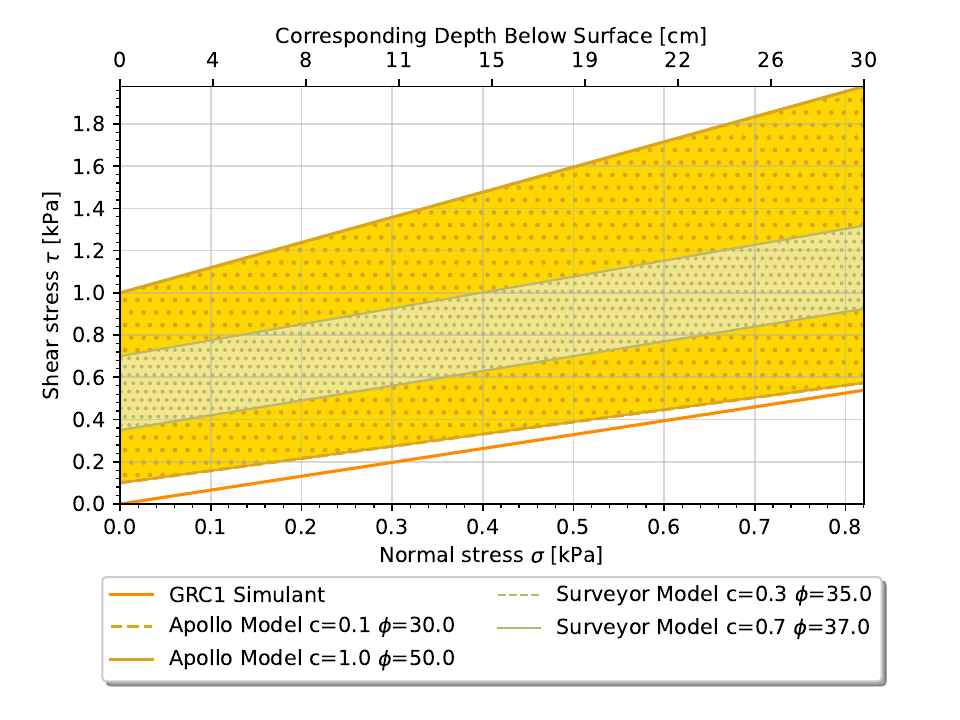}
        \caption{Regolith mechanical properties under Lunar gravity.}
        \label{fig:regolith_lunar_gravity}
    \end{subfigure}
    \hfill
    \begin{subfigure}[b]{0.49\textwidth}
        \centering
        \includegraphics[width=\linewidth, trim={1.0cm, 0.5cm, 1.0cm, 0.4cm}, clip]{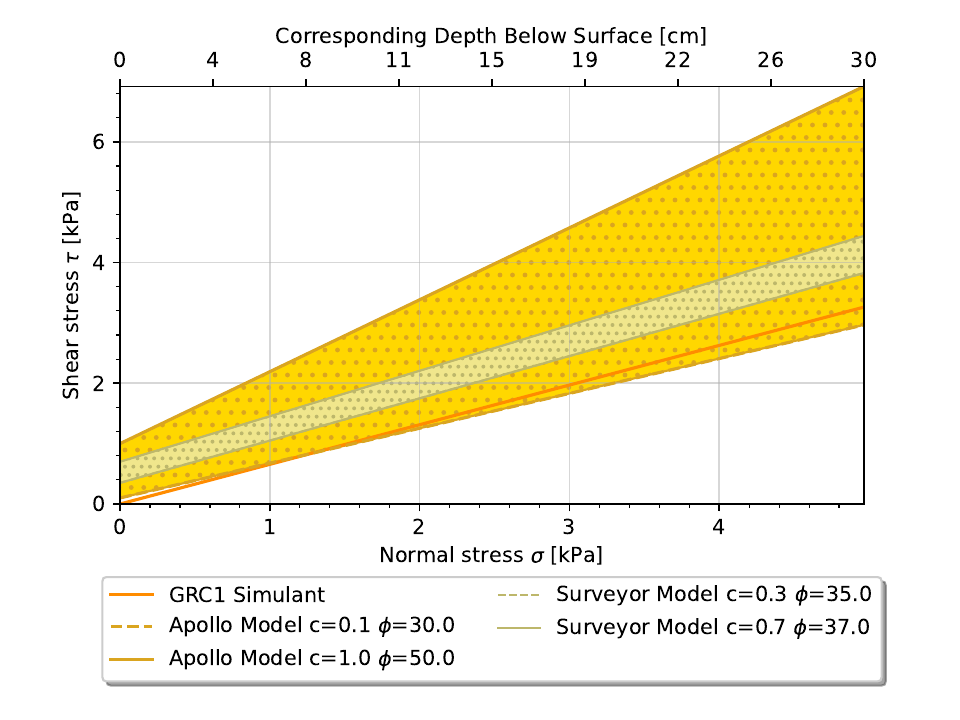}
        \caption{Regolith mechanical properties under Earth gravity.}
        \label{fig:regolith_earth_gravity}
    \end{subfigure}
   \caption{Regolith shear and normal stress model from 0-30 [cm] below surface.}
   \label{fig:regolith_model}
\end{figure}

\noindent
\emph{Lunar Regolith Model in Earth Gravity} \\
Since we will test the anchor in Earth gravity, we need a lunar regolith simulant and its mechanical properties, similar to the data in Fig. \ref{fig:regolith_mechanical_properties}. Due to its wide availability, we chose GRC-1 lunar simulant for the experimental test. Given the equation
\begin{equation}
    \tau = \sigma \tan(\phi) + c 
\end{equation}
 the Mohr-Coulomb criteria model the mechanical property of a regolith using its friction angle, \m{\phi}, and cohesion, \m{c}. For GRC-1, cohesion is \m{1.64 [\textbf{kPa}]}, and the friction angle is \m{33.3 [\textbf{deg.}]}. In Fig. \ref{fig:regolith_lunar_gravity}, we compared the shear and normal stress of GRC-1 against the Apollo and Surveyor models from the Lunar sourcebook \cite{Ref:French1991lunar} from 0-30 [cm] below the surface. It is worth noting that the GRC-1 model is on the lower bound of the Apollo and Surveyor models. Fig. \ref{fig:regolith_earth_gravity} shows the same comparison of the three regolith models but under Earth gravity. The shear-normal stress values are significantly higher due to the increased gravity. \\

\begin{figure}[hbt!]
    \centering
    \includegraphics[width=0.6\textwidth]{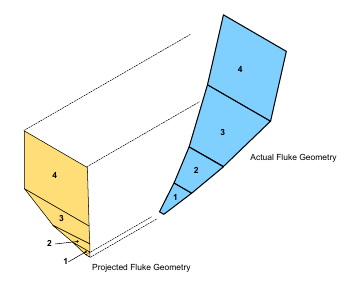}
    \caption{Experimental anchor's fluke sections.}
    \label{fig:anchor_sections}
\end{figure}

\begin{figure}[hbt!]
    \centering 
    \includegraphics[width=0.70\linewidth]{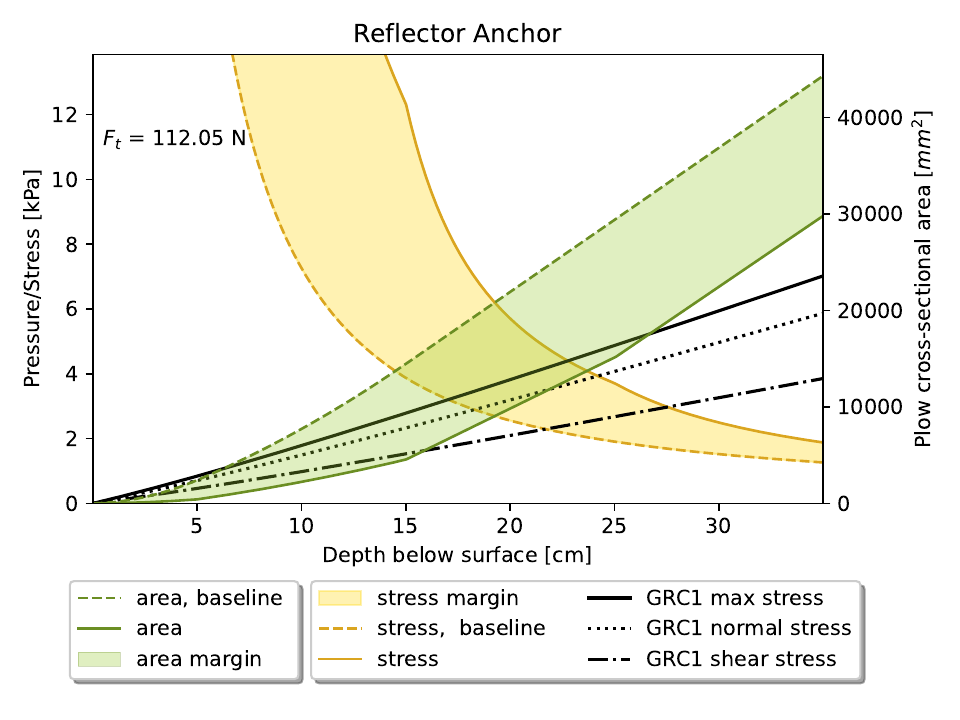}
    \caption{Experimental anchor's stress and area profile vs. GRC-1 mechanical properties.}
    \label{fig:exp_anchor_mech_props} 
\end{figure}

\newpage

\begin{figure}[hbt!]
    \centering
    \begin{subfigure}[b]{0.54\textwidth}
        \centering
        \includegraphics[width=\linewidth, trim={1.0cm, 0.5cm, 1.0cm, 0.4cm}, clip]{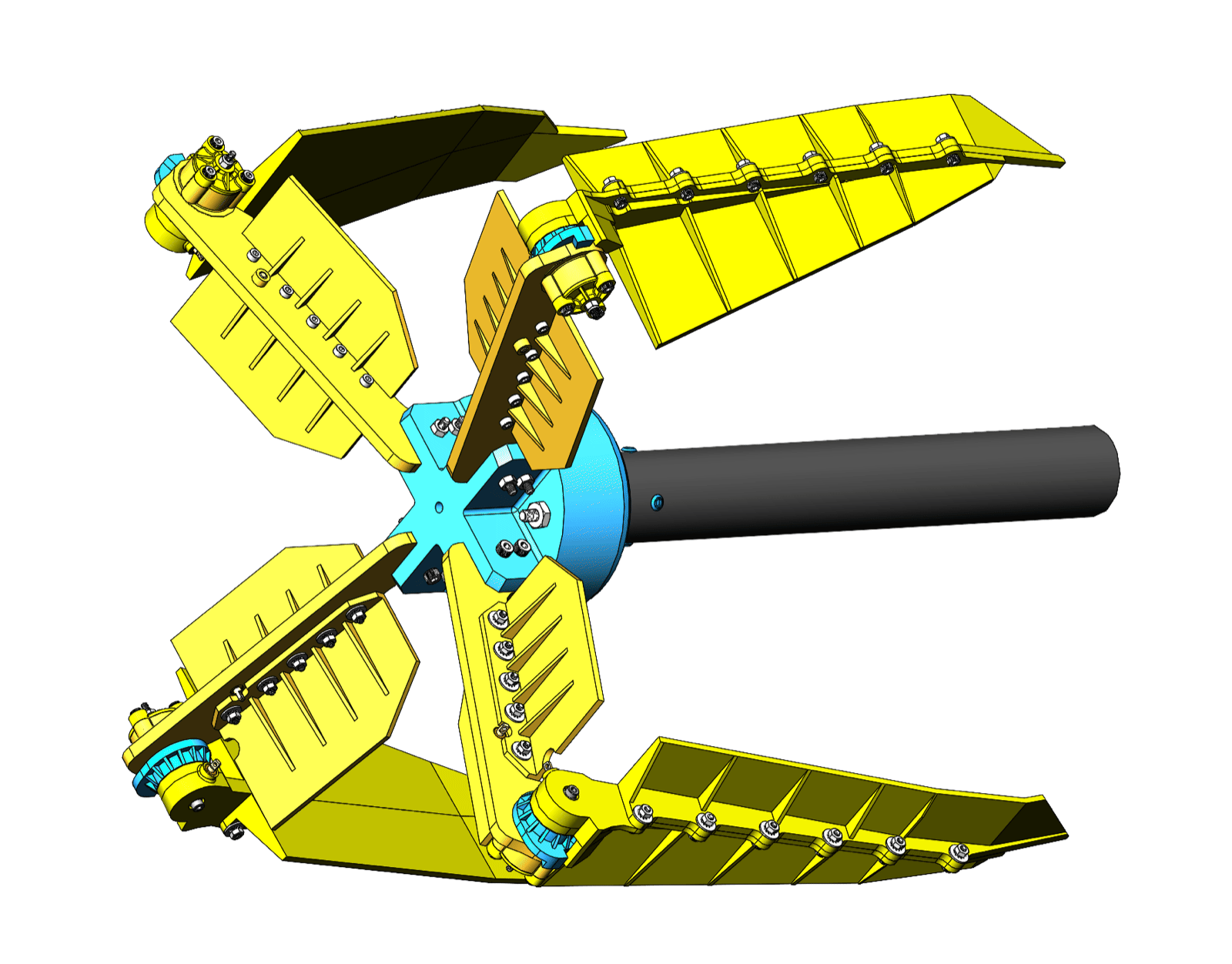}
        \caption{LCRT anchor for experimental testing in Earth gravity and using GRC-1 regolith.}
        \label{fig:exp_anchor_experimental}
    \end{subfigure}
    \hfill
    \begin{subfigure}[b]{0.44\textwidth}
        \centering
        \includegraphics[width=\linewidth, trim={1.0cm, 0.5cm, 1.0cm, 0.4cm}, clip]{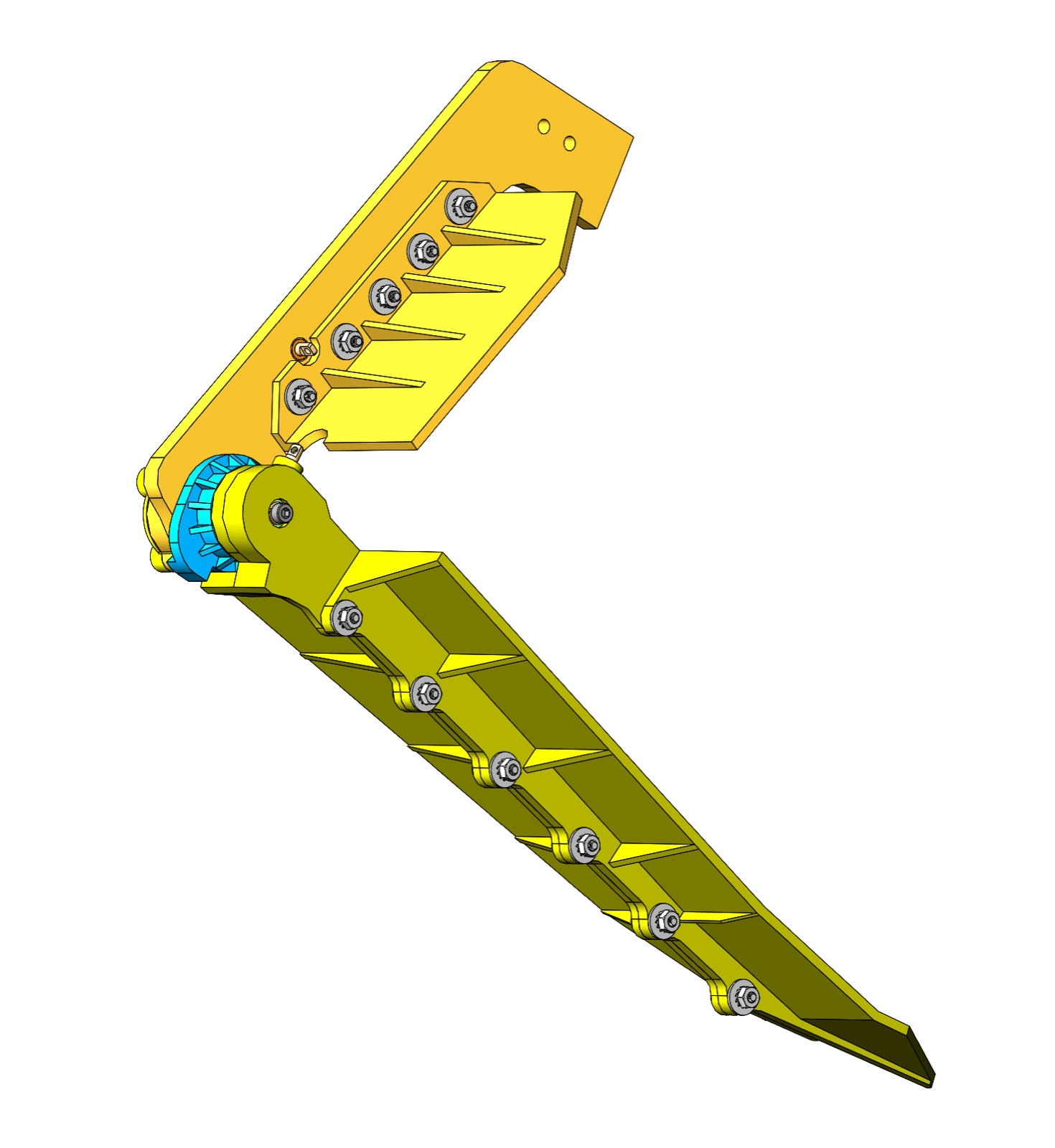}
        \caption{Fluke with variable tip angle; The lock (shown in blue) can be set to different angular position.}
        \label{fig:exp_anchor_hinge}
    \end{subfigure}
    \hfill
    \begin{subfigure}[b]{0.95\textwidth}
        \centering
        \includegraphics[width=\linewidth]{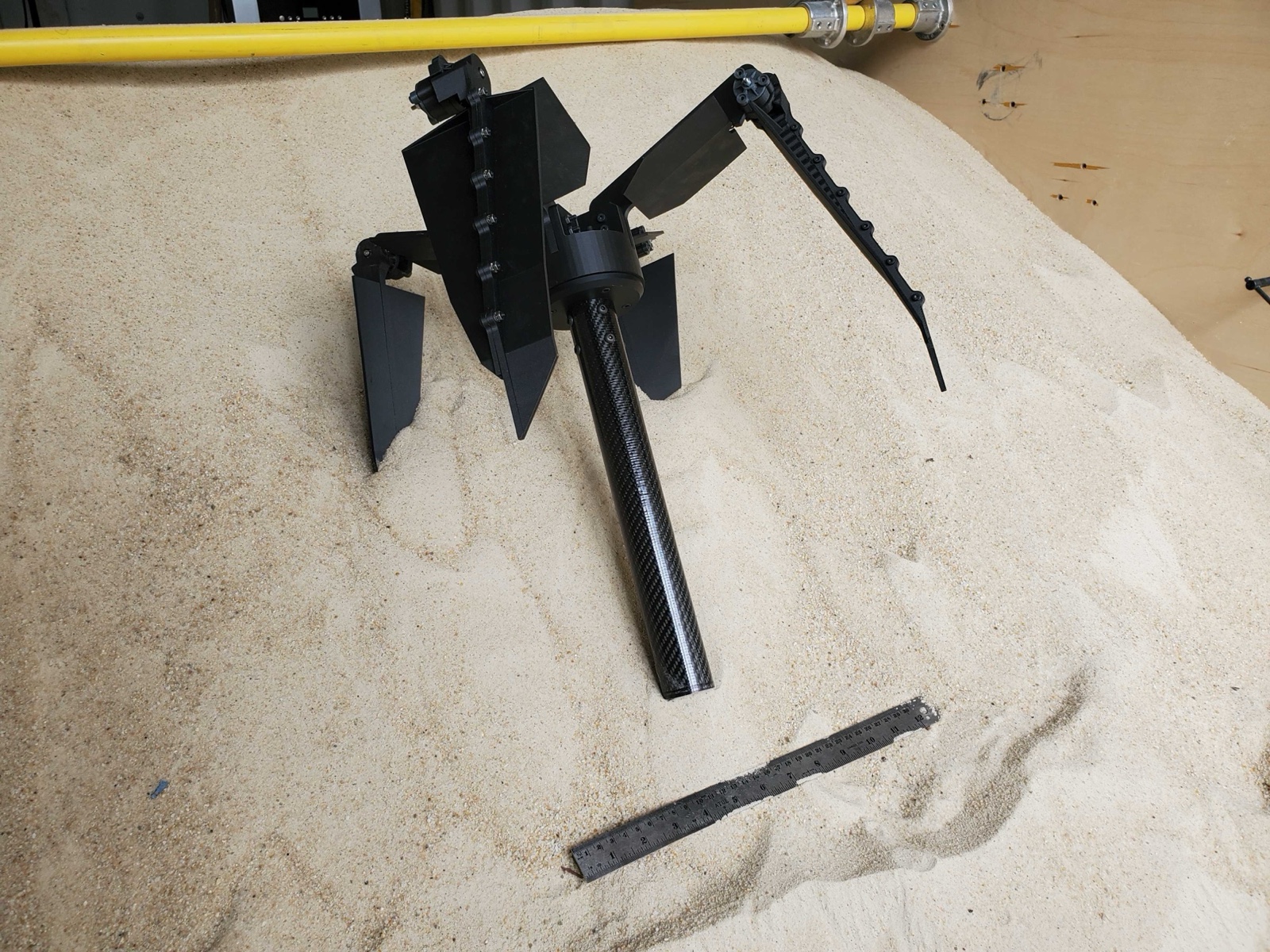}
        \caption{3D-printed experimental anchor being test in GRC-1 lunar regolith simulant}
        \label{fig:Anchor_hardware_test}
    \end{subfigure}
   \caption{LCRT's experimental anchor.}
   \label{fig:exp_anchor}
\end{figure}

\noindent
\emph{Experimental Anchor Design} \\
We designed the experimental anchor using the structural and plow models discussed in Section \ref{sec:anchor_design_model}. Fig. \ref{fig:anchor_sections} shows the four sections that model the fluke: 2 sections for the tip and 2 for the plow. Fig. \ref{fig:anchor_sections} also shows the plow's projected geometry, which will impact the experimental anchor design's engagement, dig and plow phase. A hinge located on the fluke, between the tip and the plow, allows for varying the fluke's projected geometry, enabling the testing of anchor models for varying and discrete incidence angles. Fig. \ref{fig:exp_anchor_hinge} shows the hinge and its locking mechanism, which permits incidence angle variability. Fig. \ref{fig:exp_anchor_mech_props} shows the essential parameters and design criteria for the experimental anchor vs. GRC-1's mechanical properties. Here, the area and stress margins result from the non-zero value of incidence angles in the four fluke sections. Each fluke component is further discretized into 1000 area elements, with normal stress, shear stress, area, and various margins computed for each discrete element. A few observations from Fig. \ref{fig:exp_anchor_mech_props}:

\begin{enumerate}
    \item 0-10 [\textbf{cm}] below the surface: this anchor is in the engagement phase with the GRC-1 simulant, and with \m{\beta = 10} [\textbf{deg.}], the stress margin is substantially increased from the baseline, and this, at least analytically, will enable more effortless engagement with the regolith and decrease sliding or travel when tension is applied. 
    \item 22-30 [\textbf{cm}] below the surface: Analytically, at this depth, the anchor has reached the hold phase, supporting the tension load while being static. Also, since \m{\beta = 80} [\textbf{deg.}], the stress margin is small. 
\end{enumerate}

The experimental anchor will be 3D printed using Markforged Mark 2 printer using the Onyx Pro print material. Fig \ref{fig:exp_anchor_experimental} shows a 3D rendering of the experimental anchor and Fig.~\ref{fig:Anchor_hardware_test} shows the 3D-printed model in GRC-1 lunar regolith simulant. We have a test campaign planned to verify and update the anchor design process, and the results will be available in a future publication. 

\newpage
\section{Lift Wire Design}

The lift wires play a critical role in determining the shape of LCRT's reflector. They have to meet the following requirements:
\begin{itemize}
    \item Sustain the deployment loads and static loads post-deployment
    \item Be rollable on spools for containment during launch
    \item Be resistant to abrasion from rim contact during deployment 
    \item Have low CTE so as to not cause a significant change in the shape of the structure due to thermal cycling
\end{itemize}

In order to meet the low CTE requirement, we have chosen to use CFRP (carbon fiber reinforced polymer) tapes as lift wires. With a worst case coefficient of thermal expansion (CTE) of 5~$ppm/^{\circ}$~C, this leads to an acceptable RMS shape error of 0.069~m, for the worst case night time temperature change of 20$^{\circ}$~C. During the day time, this leads to a maximum reflector deflection of 3.1~m, which does not create any ground contact issues for the reflector, thereby alleviating the need for spooling mechanisms to remain active throughout the lifetime of the telescope's operation. The spools can contain small batteries to power them through the deployment phase and then become passive for the rest of the mission. 

\begin{figure}[!h]
    \centering
    \includegraphics[width=4in]{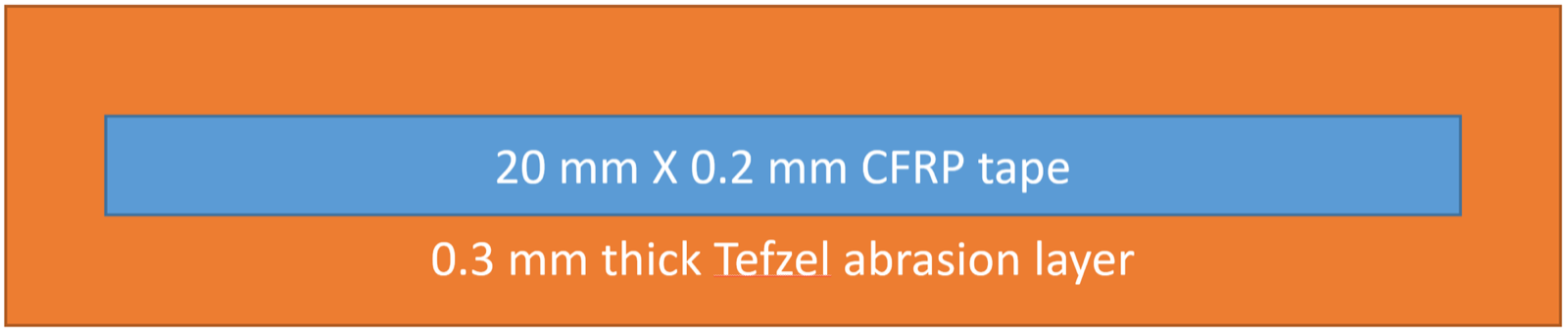}
    \caption{Cross-section of the lift wire}
    \label{fig:lift_wire_cross-section}
\end{figure}

\begin{figure}[!h]
    \centering
    \includegraphics[width=\columnwidth]{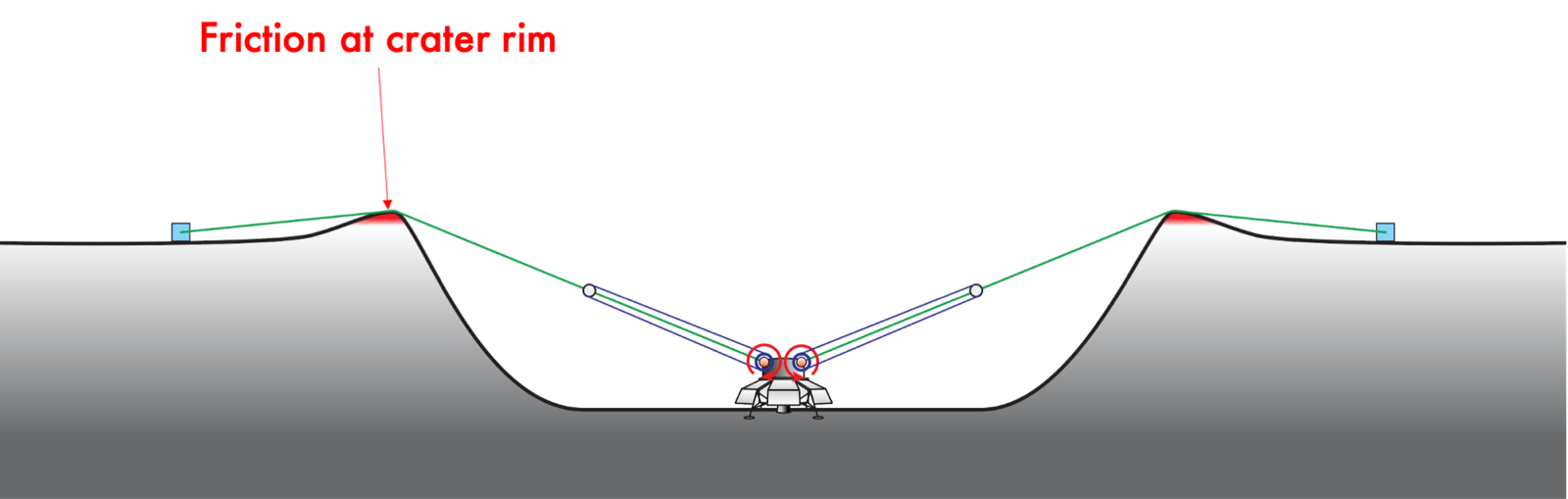}
    \caption{Illustration of anticipated lift wire abrasion from the crater rim}
    \label{Fig.CraterRimAbrasion}
\end{figure}

In order to make them strong and rollable, their dimensions have been chosen to be 20~mm $\times$ 0.2~mm. The outer most portion of the lift wires, close to the anchor will be covered with an abrasion resistant jacket made from Tefzel$^\circledR$ (ETFE - Ethylene Tetra FluoroEthylene), as shown in Fig.~\ref{fig:lift_wire_cross-section}. 
The likely abrasion scenario from the crater rim is illustrated in Fig. \ref{Fig.CraterRimAbrasion}. 

\newpage
\section{Projectile-based Deployment Design \label{sec:Deployment}}

\subsection{Launch System Trade Study}

\begin{figure}[ht!]
\centering
\includegraphics[width=5.5in]{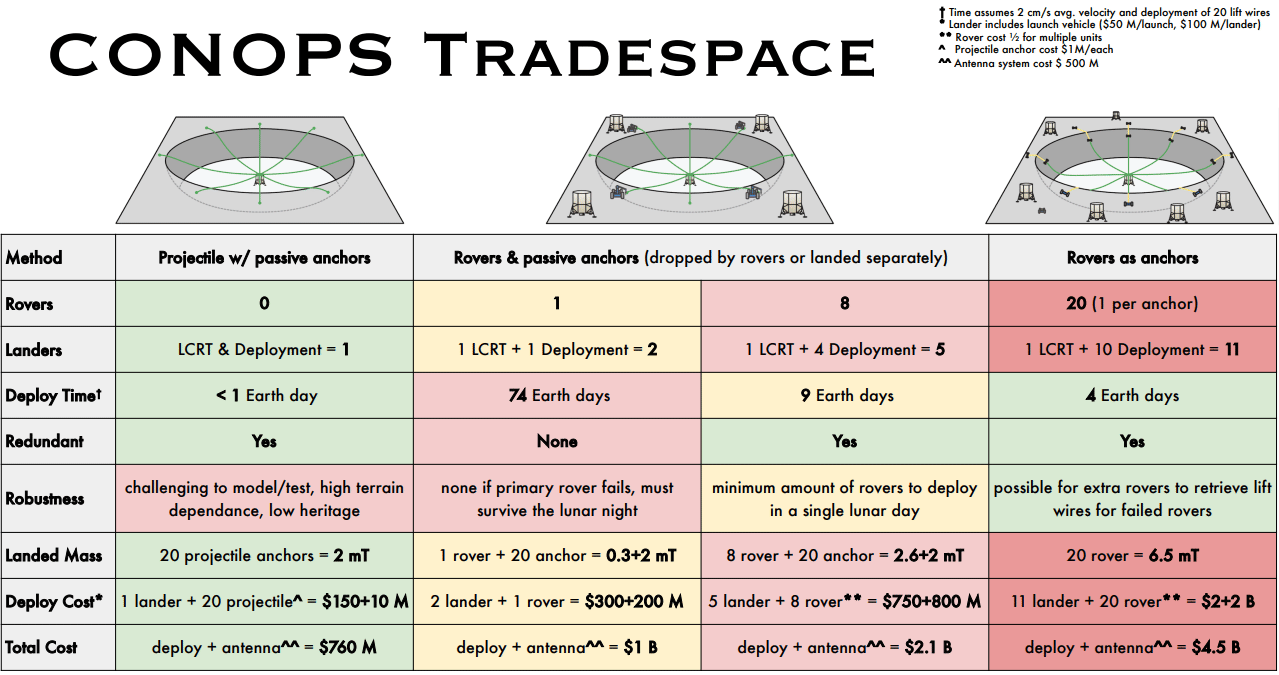}
\caption{The first-order analysis of the initial key trades \cite{Ref:McGarey2020_LCRT_Deployment}.}
\label{fig:deploy_conops}
\end{figure}

A first-order analysis of the initial tradespace was conducted by \cite{Ref:McGarey2020_LCRT_Deployment}. Figure \ref{fig:deploy_conops} shows the initial key trades. The initial tradespace spanned three main models: i) projectile with passive anchors, ii) combined rovers and passive anchors, and iii) rovers as anchors. The first option encompasses a single lander landing at the bottom of the lunar crater, followed by the launch of anchors to the crater rim which will both deploy and anchor the receiver and reflector components of the antenna. The second option describes a combined rover and passive anchor system, where anywhere between 2 and 5 landers may be used depending on the design of number of rovers and passive anchors used to anchor the antenna. The third option describes a system containing zero passive anchors. Only rovers will be used as anchors for the antenna, and multiple landers are required, one located at the bottom of the crater and the remaining landers at the rim of the crater. Although only using rovers as anchors provides the most robust deployment option, the additional mass and cost increase significantly. While using a combination of rovers and passive anchors may be the best option, the sheer scale of the LCRT requires the anchor to travel large distances from the bottom of the crater in order to anchor into the crater rim; the rovers offer less advantage when the required time of operation increases because of power limitations. Given the current rover technology and speed limitations, the only way to decrease the required time of operation is to send more rovers, bringing us back to option three which can only be simulated and not realizable at best. However, the first option not only operates within a reasonable budget because of its lack of reliance on rovers, but also decouples itself from the challenges brought forth by the arrival of lunar night. For these disadvantages by the latter two options and the direct advantages offered by the fully passive anchoring system, we take a closer look at the design and analysis required to build a launcher within option one. 

\subsubsection{Lift Wire Dynamics Model}
\begin{figure}[ht!]
\centering
\includegraphics[width=6in]{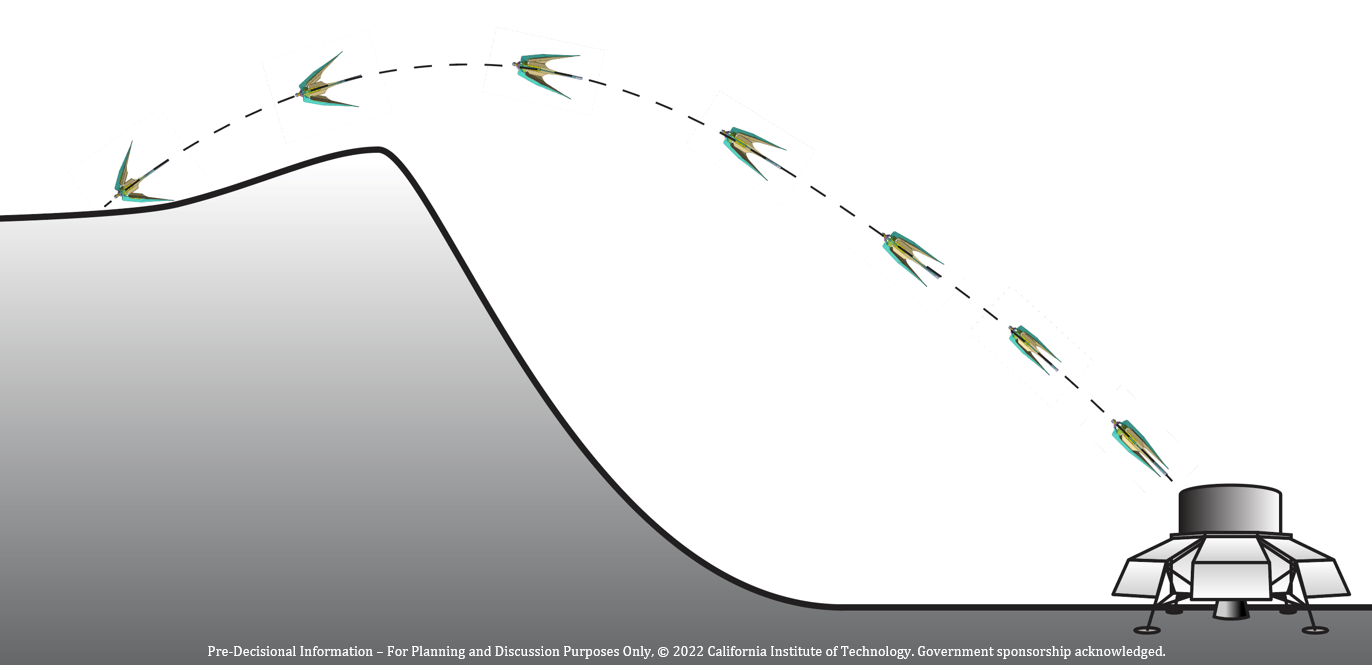}
\caption{A schematic of a necessary anchor flight path required by the launcher.}
\label{fig:anchor_in_action}
\end{figure}

In assessing the feasibility of a deployment system using a projectile launching system, it is necessary to model the lift wire dynamics to understand the projectile geometry and the design conditions required for the anchor to reach the crater rim from the bottom of the lunar crater. Figure \ref{fig:anchor_in_action} shows visually the need for an analysis on the projectile motion and lift-wire dynamics in order to design a launcher that can meet the obtained requirements. 

A first-order analysis on the lift wire dynamics were done by developing a basic ballistic model for the projectile concept \cite{Ref:McGarey2021liftwire}. Basic equations of motions were used to estimate the trajectory of the projectile based on the two main components: i) the Moon's gravity, and ii) the wire acceleration, which decreases throughout the deployment period as the mass of the lift wire deployed increases. This is contingent on a key design factor in which the spool of lift wire connecting the anchors to the reflector or receiver is located at the base of the launcher rather than in the anchor. The equations are shown below:

\begin{subequations}
    \begin{align}
        x(t) &= v_0 * t * \cos(\alpha) - \frac{1}{2} * t^2 * d_{wire} * \cos(\alpha) \label{eqn:x-range}\\
        y(t) &= v_0 * t * \sin(\alpha) - \frac{1}{2} * t^2 * (g + d_{wire}(t) * \sin(\alpha)) \label{eqn:y-range}
    \end{align}
\end{subequations}
where $d_{wire}$ denotes the deceleration of the lift wire, $g$ is the acceleration due to gravity on the Moon, $\alpha$ is the initial launch angle, and $v_0$ is the initial launch velocity of the anchor just after leaving the launch tube. The distance traveled by the projectile starting from the bottom of the lunar crater is decomposed into $x$ and $y$ components and denoted by the variables $x$ and $y$ where the x-direction traverses radially across the crater and the y-direction runs vertically from the bottom of the crater to the surface of the crater. The wire deceleration is modeled as 

\begin{equation}
    d_{wire} = \frac{F_{wire}}{m(t)} \label{eqn:decel}
\end{equation}
where $m(t)$ is the mass of the wire deployed over time and $F_{wire}$ is the constant force required to deploy the wire. From here it can be seen that the contribution of the deceleration of the projectile decreases as the mass deployed over time increases.  

\begin{figure}[ht!]
\centering
\includegraphics[width=4in]{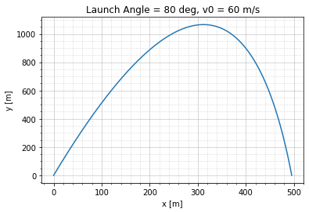}
\caption{A graph of anchor trajectory under the tethered trajectory model.}
\label{fig:lift_behavior}
\end{figure}

\begin{figure}
\centering
\begin{subfigure}{.5\textwidth}
  \centering
  \includegraphics[width=1\linewidth]{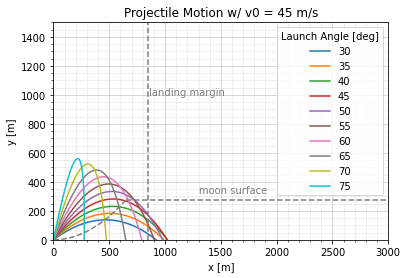}
  \caption{Trajectories for low launch velocity.}
  \label{fig:vel_example_low}
\end{subfigure}%
\begin{subfigure}{.5\textwidth}
  \centering
  \includegraphics[width=1\linewidth]{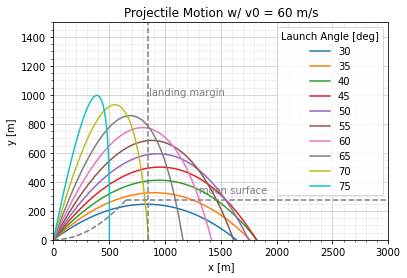}
  \caption{Trajectories for high launch velocity.}
  \label{fig:vel_example_high}
\end{subfigure}
\caption{Example simulations of feasible trajectories for varying launch velocities and angles.}
\label{fig:vel_example}
\end{figure}

For simplicity, air resistance is ignored given the lack of atmosphere on the Moon. Given the chosen lunar crater, Figure \ref {fig:lift_behavior} shows the modified motion of the tethered projectile, and \ref{fig:vel_example} shows the projectile motion of an anchor for a chosen velocity over a range of launch angles. A wide range of launch angle and velocities were simulated, but the results are reduced down to the final design choice shown in the Results section. This procedure was repeated for a range of launch velocities, and the best launch velocity and launch angle conditions were picked. For the LCRT mission, the best launch velocity constituted the lowest launch velocity possible under the assumption that higher launch velocities required greater launch resources such as propellant mass, and the best launch angle condition constituted a small enough angle in which the impact angle of the anchor as it lands on the crater rim decomposes into impact energies that the anchor can structurally withstand. 

The final design conditions chosen were an initial launch velocity of 50 m/s at a launch angle of $45 ^{\circ}$. 

A second-order analysis is being done by modeling the lift wire as discretized nodes joined together by a spring and damper model. This analysis allows for a more rigorous model and simulation of the lift-wire dynamics to include the pulley system located at an intermediate location on the lift-wire necessary for the tension step required during the deployment of the receiver/reflector structures.    
The results to the multi-agent dynamics analysis will be included in the final paper. 

In order to design the final launcher for the projectile deployment method, the energies of the design conditions were analyzed using the following basic equation:

\begin{equation}
    E = \frac{1}{2}m_{anchor}v_0^2 \label{eqn:energy}
\end{equation}
where $m_{anchor}$ is the mass of the designed anchors and $v_0$ is the initial design launch velocity.

\begin{figure}[ht!]
\centering
\includegraphics[width=6.5in]{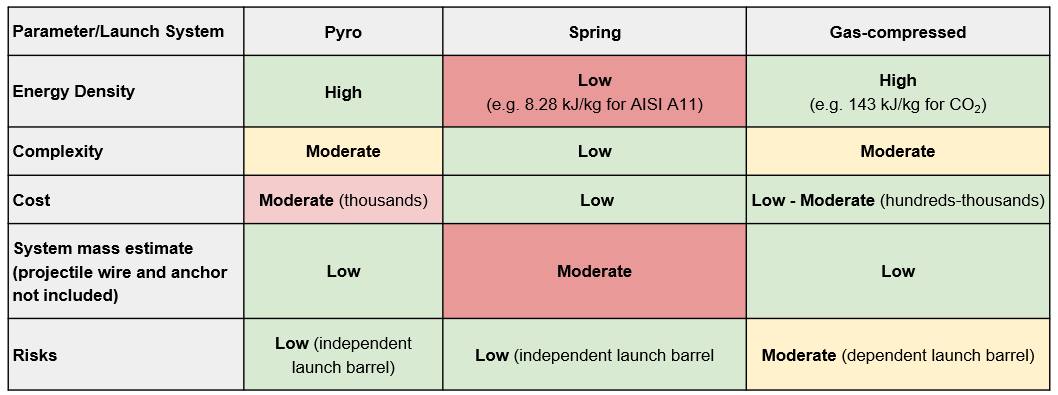}
\caption{The first-order analysis of the initial launcher system trade.}
\label{fig:launcher_trade}
\end{figure}

Based on the energy densities computed, an initial trade space between a pyro, spring, and gas-compressed projectile launcher system was evaluated in Figure \ref{fig:launcher_trade} to inform the overall advantages/disadvantages of each system, and an in-depth analysis of each system is presented in the following sections.

The following four projectile launcher systems were considered and begin with the analysis of energy efficiency followed by the mass estimate. The final system chosen was designed and certain components were tested during summer 2022 at JPL, with results included in the Results section.  

\subsection{Projectile Launch System Trade}
\subsubsection{Spring system}
The spring actuated system was initially considered because of its potential to be a low cost, low mass system \cite{Ref:Chen2012proj}. Additionally, because of its simplicity and ability to achieve a wide range of performance, the spring system was hypothesized to be top choice. However, after assessing the energy density of especially stiff springs, it was found that a spring actuated system would not be very energy efficient. Furthermore, past experiments seemed to validate spring actuated systems of low mass, on the order of magnitude of a few grams, whereas our application lives in the few kilogram range \cite{Ref:Divi2020spring}, and would require a much larger and higher mass spring. The final launcher system would have to consider the mass trade-off between other higher energy density systems. 

\subsubsection{Gas-compressed system}
The gas-compressed launcher system is a highly energy dense launch system. As compared to the energy density provided by even the stiffest spring evaluated previously, CO$_2$ gas, a fairly common choice for compressed gas, has an energy density of approximately 132 kJ/kg. \cite{Ref:McGarey2021liftwire} shows a prototype of a gas compressed launcher for only two projectiles from research done on an adjacent application. The final launcher design specific to the deployment of the LCRT is included in the Results section.

To assess the feasibility of the gas-compressed launcher, an analysis of the gas dynamics are required in order to complete a mass estimate. By obtaining the acceptable range of initial stagnation pressures and barrel lengths, a mass estimate can be obtained through the design of a pressure vessel. The gas dynamics were initially modeled as an adiabatic expansion with work done in the system, but were later modeled iteratively using the force and pressure relationship in order to account for the energy expended to move the projectile of a certain mass through the launch barrel. Figure \ref{fig:barrel_stage} shows a simplified illustration of the work done from the first stage to the final stage when the gas is expanded. A detailed description of the gas dynamics model is explained later in the Gas Dynamics Model section. 

\subsubsection{Pyro System}
A pyro launcher system was also advantageous due to its high energy density, which helps to ultimately reduce its mass contribution. \cite{Ref:Volk2018pyro} uses a pyro-driven launcher developed at German Aerospace Center (DLR) with a design velocity range between 35 m/s and 50 m/s. Additionally, the pyro-launcher was used for a similar application where a tether to the projectile was also required. An initiator is used to ignite the propellant, however, as opposed to a bridge wire as used on the Rosetta mission because it contains higher stability pyrotechnic substances with fast reaction rates. 

The pyrotechnic launcher analysis is similar to the gas-compressed analysis with key differences being equal starting conditions for the projectile in each launch barrel since each barrel's launch propellant and combustion chamber is independent of the other barrels'. Therefore, the calculations completed for the design conditions of one barrel can be used for all launch barrels. The final calculations for the mass estimate of a gas-compressed system can be applied to a similar analysis to be done for a pyrotechnic launcher system.  

\subsubsection{Solid-Rocket Motor System}
Finally, a solid-rocket launcher system was considered because of its apparent simplicity and final product availability. From different manufacturers, solid-rocket motors for similar applications of launching a projectile were readily available for purchase and had the potential to achieve our required launch range on the Moon. However, due to the difficulties of testing a solid-rocket system versus a gas compressed or pyro launcher system, we focused on the gas-compressed system. 

Based on the launcher mass, complexity, and cost of each launcher system, certain components of the gas-compressed launcher system was built and tested over Summer 2022 at JPL and with results included in the Results section. 

\subsection{Gas dynamics model}
From the projectile launcher system trade shown in Figure \ref{fig:launcher_trade}, an analysis was done to design the initial conditions of the gas-compressed system. From the subsequently described model, the required starting pressures, launch tube lengths and pressure, velocity, and force profiles were obtained to determine the design parameters of the launcher system and obtain a mass estimate.  

A rough sketch of the projectile launch schematic is shown in Figure \ref{fig:barrel_stage}. The iterative gas dynamics model began with Equation \ref{eqn:gas_dyn1} shown below, 

\begin{equation}
    \ddot{x}(t_0) = \frac{F_1}{m_{anchor}} = P_1 (\frac{A}{m_{anchor}}) \label{eqn:gas_dyn1}
\end{equation}
where $P_1$ is a chosen initial pressure to be varied for multiple simulations in order to evaluate the best and most efficient starting pressure, $A$ is the inner area of the launch barrel already designed for by the anchor dimensions, $m_{anchor}$ is the mass of the anchor, and $\ddot{x}(t_0)$ is the acceleration of the projectile in the launch barrel tube. Equation \ref{eqn:gas_dyn1} is then integrated to obtain $x(t_1)$ and $\dot{x}(t_1)$ which are the position and velocity of the anchor in the launch barrel tube at the next time step, respectively. For the first iteration, the velocity of the projectile is zero, and the position of the projectile in the barrel is some small value. For these simulations, the initial conditions were $x(t_0) = 0.1$ and $\dot{x}(t_0) = 0$, where $x(t_0)$ is chosen to start at 10 centimeters. Next, $P_1$ is updated using Equation \ref{eqn:gas_dyn2} shown below,

\begin{equation}
    P_2 = P_1 \frac{V_1}{V_2} \label{eqn:gas_dyn2}
\end{equation}
where $P_1$ is still the current chosen initial pressure, $V_1$ is the current gas volume which can be calculated from Equation \ref{eqn:gas_dyn3} and $V_2$ is the new gas volume which can be calculated from Equation \ref{eqn:gas_dyn4}. Equation \ref{eqn:gas_dyn3} obtains the original gas volume using $x(t_0)$ which is the current position of the projectile along the launch barrel tube and $A$ which is the inner tube area. Equation \ref{eqn:gas_dyn4} is the new gas volume using $x(t_0)$ which is the current position of the projectile along the launch barrel tube, $x(t_1)$ which is the new position of the projectile along the launch barrel tube after some acceleration has occurred over some small time step, and $A$ which is again the inner area of the launch barrel tube. 

\begin{equation}
    V_1 = x(t_0) A \label{eqn:gas_dyn3}
\end{equation}

\begin{equation}
    V_2 = (x(t_0) + x(t_1)) A \label{eqn:gas_dyn4}
\end{equation}

Then, we set $P_2$ as $P_1$ and repeat the entire process again beginning at Equation \ref{eqn:gas_dyn1} until $\dot{x}(t_0)$ reaches the desired exit velocity. 

\begin{figure}[!h]
\centering
\begin{subfigure}{.47\textwidth}
  \centering
  \includegraphics[width=1\linewidth]{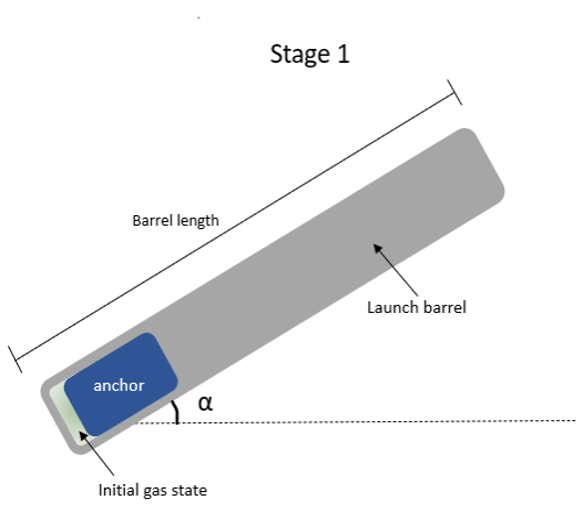}
  \caption{Static stage.}
  \label{fig:stage1}
\end{subfigure}
\begin{subfigure}{.47\textwidth}
  \centering
  \includegraphics[width=1\linewidth]{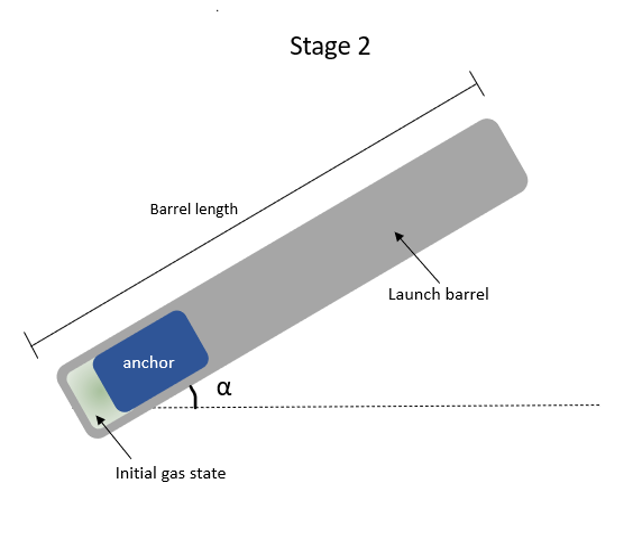}
  \caption{Stage 2.}
  \label{fig:stage2}
\end{subfigure}
\begin{subfigure}{.47\textwidth}
  \centering
  \includegraphics[width=1\linewidth]{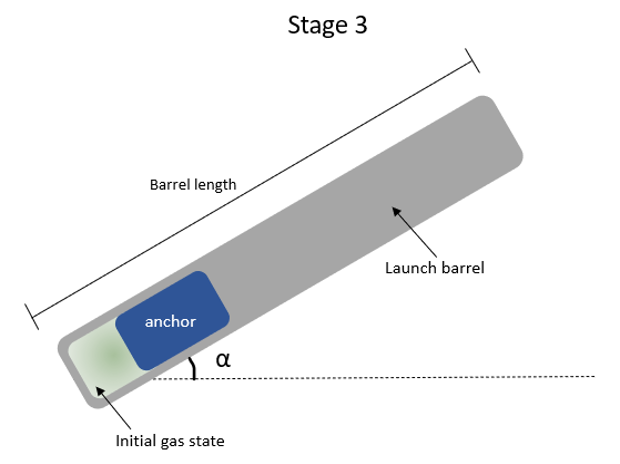}
  \caption{Stage 3.}
  \label{fig:stage3}
\end{subfigure}
\begin{subfigure}{.47\textwidth}
  \centering
  \includegraphics[width=1\linewidth]{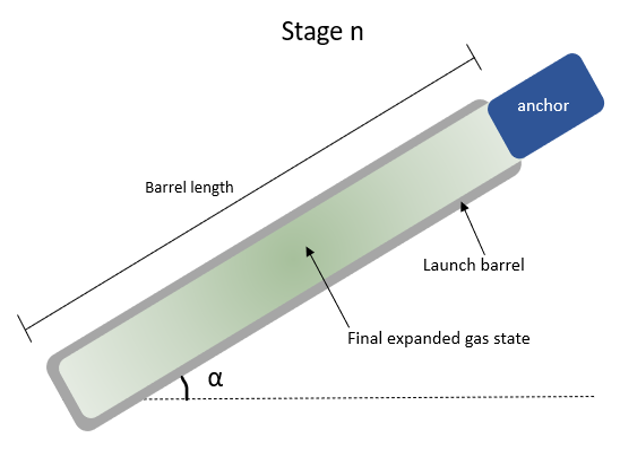}
  \caption{n stages later, when the projectile reaches the end of the barrel.}
  \label{fig:stagen}
\end{subfigure}
\caption{A simplified schematic of the projectile from static stage to launch stage, right before leaving the barrel.}
\label{fig:barrel_stage}
\end{figure}

With this model, by simulating a range of initial design pressures, the velocity, pressure, and force profiles can be examined for the most desired characteristics. From the velocity profile, which was generated from a velocity versus launch tube length plot, the necessary launch tube length for sufficient gas expansion could be visually validated. By generating a pressure profile plot, which was generated from a pressure versus launch tube length plot, several factors could be accounted for choosing the appropriate initial launch pressure for each launch barrel. One important consideration is the efficient use of gas propellant. Although many different combinations of initial starting pressures could achieve the required distance traveled by the projectile, more aggressive choices left substantial remaining pressure in the launch tube by the end of the expansion phase, causing this energy in the pressurized gas to dissipate wastefully into the Moon's atmosphere, or rather, lack of atmosphere. Since mass is a major factor for space missions, it was important to consider as many areas as possible where mass could be reduced. Therefore, it would be ideal to choose an initial pressure that would expand to close to the Moon's atmospheric pressure at the instant the projectile leaves the launch barrel. Finally, a force profile was also of interest, generated from a force versus launch tube length plot, as the force from the launch motion itself would impart a reaction force onto the launcher and inform a future projectile deployment trade.    

\subsection{Launcher mass estimate model}
A mass estimate was an important analysis to obtain to assess the feasibility of this launcher system. From the initial starting pressure and corresponding required launch tube length obtained from the gas dynamics model results, a mass estimate could be obtained by sizing the appropriate tank and launch barrel dimensions. For the central gas tank feeding into each launch barrel as well as the launch barrels, the thickness was sized using hoop stress calculations. The yield strength of the material chosen was used to determine the minimum thickness required to contain the gas pressure, and a factor of safety of 10 was added to the thickness. The central gas tank height and width dimensions were then chosen, but the barrel width was pre-determined by the designed diameter of the anchor projectile, and the length was determined by the gas dynamics model.  

\begin{equation}
    \sigma = \frac{F}{tl} = \frac{PA}{tl} = \frac{P (2\pi r l)}{t l} = \frac{P (2\pi r)}{t} \implies t = \frac{P(2 \pi r)}{\sigma} \label{eqn:hoop_stress}
\end{equation}
where $\sigma$ is the yield strength, $P$ is the pressure inside the vessel, $r$ is the inner radius of the central tank (chosen) or launch barrel (designed), and $t$ is the minimum thickness required of the vessels before failure. 

Using the density of the tank material, the mass could then be obtained by calculating the material/encasing volume of the launch system. As an initial rule of thumb, a 30\% margin was added to the required initial total starting pressure to account for the pressure loss occurring from the prop lines feeding from the central tank to each launch barrel. 

\subsection{Results}

\subsubsection{Lift wire dynamics results}
\begin{figure}[ht!]
\centering
\includegraphics[width=4in]{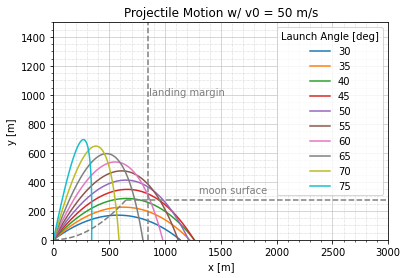}
\caption{Final simulation of design launch angle for a given launch velocity.}
\label{fig:vel2}
\end{figure}

From the life wire dynamics model, simulations of varying launch velocities and launch angles were generated, with Figure \ref{fig:vel2} showing that an initial velocity of 50 m/s at 45$^{\circ}$ launch angle reached the target landing location and resulted in the lowest possible launch velocity and impact energy.

\subsubsection{Gas dynamics results}
\begin{figure}[ht!]
\centering
\includegraphics[width=4in]{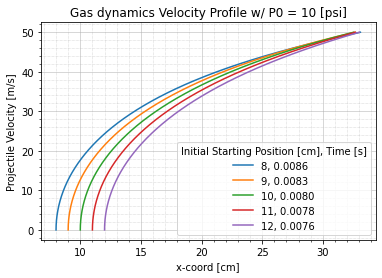}
\caption{Velocity profile of tethered anchor during barrel launch.}
\label{fig:gas_vel}
\end{figure}

\begin{figure}[ht!]
\centering
\includegraphics[width=4in]{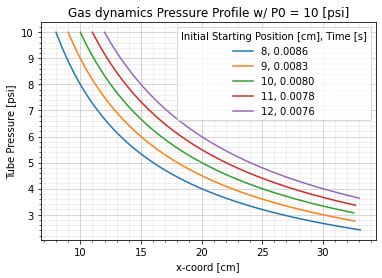}
\caption{Pressure profile inside barrel during anchor launch.}
\label{fig:gas_pressure}
\end{figure}

From Figure \ref{fig:gas_pressure}, 10 psi is an appropriate choice for the initial pressure in the launch barrel. Increasing this initial 10 psi pressure would cause the internal expanded pressure to be overly conservative, as seen in Figure \ref{fig:gas_pressure_high}. Using a 30\% margin accounting for energy loss due to factors including escaping gas around the anchor due to imperfect sealing during the launch process and friction, Figure \ref{fig:gas_pressure_low} shows that an initial starting pressure of 5 psi would risk achieving an exit velocity less than the designed 50 m/s. From Figure \ref{fig:gas_pressure}, it can also be seen that the simulated starting anchor locations in the launch barrel resulted in barrel lengths of negligible difference, and so the following calculations were calculated using the initial starting position of 10 cm away from the bottom of the launch barrel. This starting position is important to obtain since the projectile needs to sit in the launch barrel at a certain non-zero distance away from the bottom of the barrel to create the initial starting pressure in the launch barrel. The time of launch within the tube was also reported in the legend as a sanity check that the launch behavior of the projectile was reasonable. Obtaining millisecond values and shorter launch times when the starting pressure increased showed that this model was an appropriate choice for analysis. Figure \ref{fig:gas_vel} shows that to achieve a 50 m/s exit velocity, the launch barrel length must be approximately 33 cm.  

\begin{figure}[ht!]
\centering
\includegraphics[width=4in]{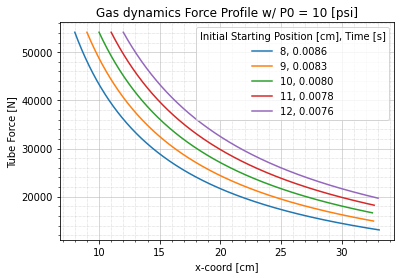}
\caption{Reaction force profile from tethered anchor during barrel launch.}
\label{fig:gas_force}
\end{figure}

\begin{figure}[ht!]
\centering
\includegraphics[width=4in]{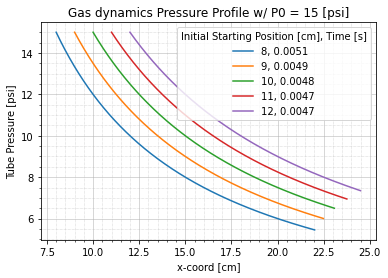}
\caption{Simulation of pressure profile inside barrel during anchor launch with excessive initial gas pressure.}
\label{fig:gas_pressure_high}
\end{figure}

\begin{figure}[ht!]
\centering
\includegraphics[width=4in]{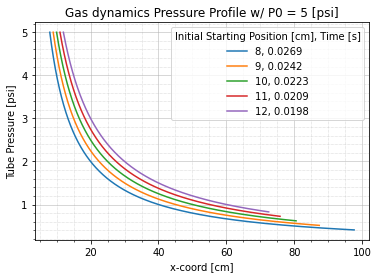}
\caption{Simulation of pressure profile inside barrel during anchor launch with conservative initial gas pressure.}
\label{fig:gas_pressure_low}
\end{figure}

Finally, the force profile as seen in Figure \ref{fig:gas_force} shows the range of reaction forces experienced by the launcher during a single launch. This is useful when designing the launch concept of operations, as deploying a single anchor at a time, two anchors at opposite ends simultaneously, or all anchors simultaneously all have its advantages and disadvantages. 

\subsubsection{Launcher mass estimate}

Using an initial launch barrel starting pressure of 10 psi, the final gas mass was 9.53e-6 kg. This value was calculated using 2 margins. The first margin of 30\% was obtained due to estimation for the energy loss occurring during the launch process, where factors such as friction and gas pressure escaping through the sides of the anchor into the atmosphere may occur. The second margin was applied in calculating the total gas pressure needed to be housed in the central tank. This central tank disperses gas of required pressure into each launch barrel, and would likely experience pressure changes and losses due to the necessary prop lines for the physical build. From Equations \ref{eqn:hoop_stress} describing the equations used to calculated the thickness for these vessels with a factor of safety of ten, the empty central tank mass was calculated to be 8.39e-01 kg, and the total mass of the launch barrel was calculated to be 2.33 kg. As can be seen in Table \ref{tab:launcher_mass_estimate}, intermediate values were reported, but the final estimated mass contributions are in bold. The inner radius of the launch barrel tube used was 0.15 m, based on the design of the anchor, and the ideal gas law was used to calculate the required intermediate volumes of the pressure vessels.  

\begin{table}[!h]
    \centering
    \caption{\label{tab:launcher_mass_estimate}LCRT's deployment launcher mass estimate.} 
    \begin{tabular}{| r | c | c | c |}
        \hline 
        Parameter & Estimate & Units \\
        \hline 
        Pressure (per barrel) & 10 & [psi] \\
        Pressure w/ margin (per barrel) & 13 & [psi] \\
        Pressure w/ margin (per barrel) & 0.8893 & [atm] \\
        Volume (single launch barrel) & 0.0785 & [$m^3$] \\
        R, universal gas constant & 8.205 & [m\textsuperscript{3} atm / mol K] \\
        Moon surface Temperature (max) & 127 & [\textdegree C] \\
        Moon surface Temperature (max) & 400.15 & [K] \\
        n, number of moles & 2.13e-05 & [mol] \\
        N\textsubscript{2} molar mass & 0.0280 & [kg / mol] \\
        Gas mass (per barrel) & 5.96e-07 & [kg] \\
        \textbf{Total gas mass (16 barrels)} & \textbf{9.53e-06} & \textbf{[kg]} \\
        Total barrel pressure (16 barrels) & 208 & [psi] \\
        Central tank gas pressure w/ margin (16 barrels) & 270.4 & [psi] \\
        Central tank gas volume & 4.13e-03 & [m\textsuperscript{3}] \\
        Central tank inner radius (designed) & 0.06 & [m] \\
        Central tank inner height & 0.365 & [m] \\
        Central tank thickness & 2.81e-03 & [m] \\
        Central tank Volume & 4.66e-04 & [m\textsuperscript{3}] \\
        Carbon Fiber Material Density & 1800 & [kg / m\textsuperscript{3}] \\
        \textbf{Central tank empty mass} & \textbf{8.39e-01} & \textbf{[kg]} \\
        Barrel thickness w/ margin & 2.60e-04 &  [m] \\
        Barrel volume & 8.09e-05 &  [m\textsuperscript{3}]\\ 
        Total barrel volume (16 barrels) & 1.19e-03 &  [m\textsuperscript{3}]\\
        \textbf{Total barrel mass (16 barrels)} & \textbf{2.33} &  \textbf{[kg]}\\
        \hline
    \end{tabular}     
\end{table}

\newpage
\thinspace .
\newpage
\thinspace .
\newpage
\section{Active Pulley Design \label{sec:Active_Pulley}}

Once all the anchors have been fired by the launcher system and the anchors have landed on the crater rim, the lander slowly starts reeling in each lift wire connected to anchor until they have dug into the regolith and anchored to a point where they can support the necessary loads. 
Active, motorized pulley systems are reeled out along the length of the feed anchor lines. 
The feed along with receiver electronics is then lifted above the lander by a distance of 175~m to position it at the focus of the reflector.
Similar motorized pulley systems are used to unfurl the stowed reflector along twelve radially symmetric anchor lines into a paraboloid shape. 

\begin{figure}[!h]
\centering
\includegraphics[width=\textwidth]{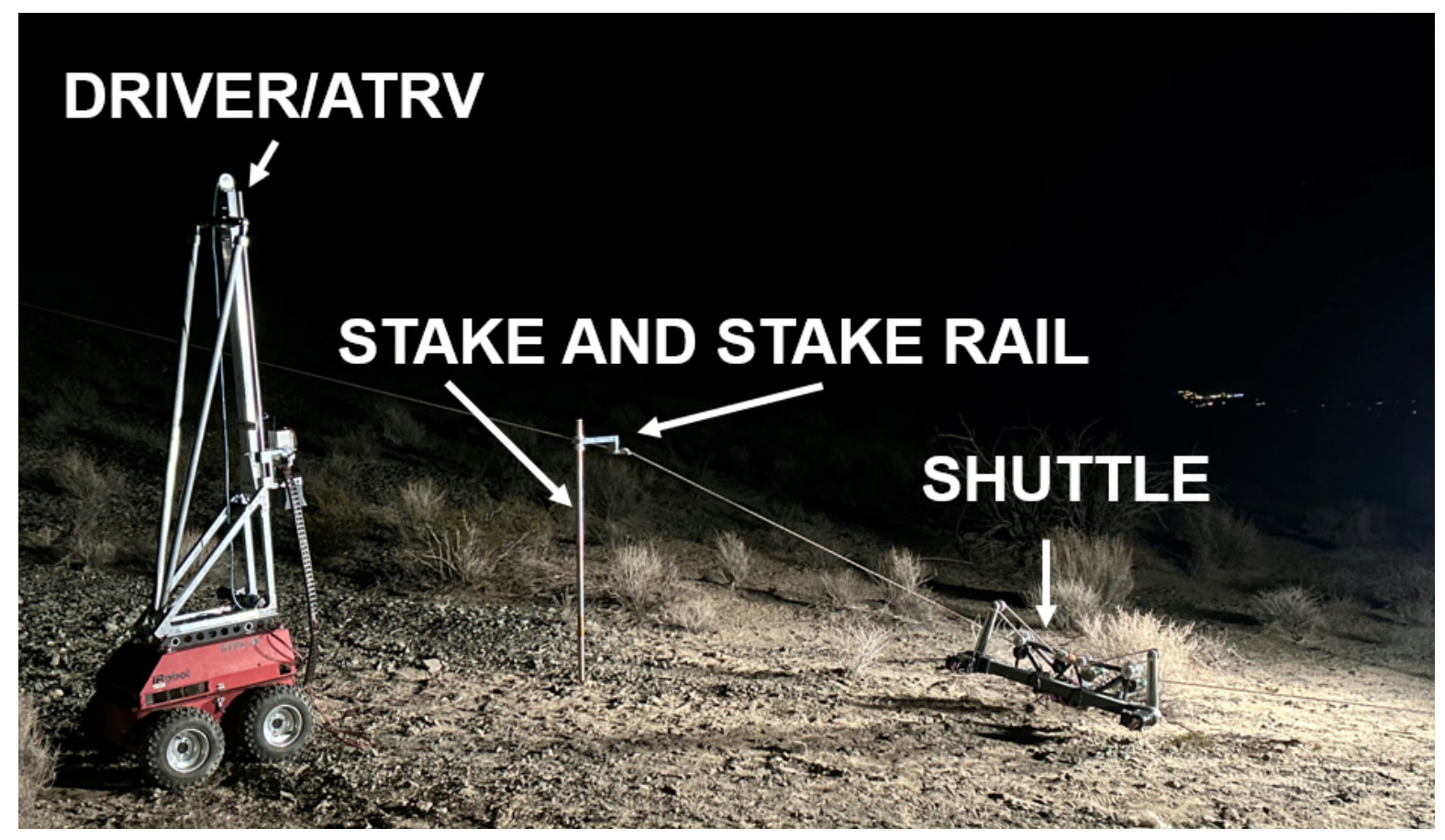}
\caption{Field test in Lucerne Valley of the LATTICE system. The cable-driven robot is called SHUTTLE. \cite{Ref:Coimbra2023LATTICE}}
\label{fig:LATTICE_Shuttle}
\end{figure}

In this section, we describe these active pulleys and how they allow us to fix errors due to the launcher system's accuracy and also handle a few types of faults in the lift wires.
Active pulleys are inspired by cable-driven robotics, where the pulleys are centrally powered and controlled by the lander. 
Although a number of terrestrial active pulley mechanisms exists (e.g. cable-suspended camera systems for stadiums called Spidercam \cite{Ref:Spidercam}), we propose to use the cable-driven robotics mechanism (Fig.~\ref{fig:LATTICE_Shuttle}) for lunar environments built by Caltech's Lunar Architecture for Tree-Traversal In-service-of Cabled Exploration (LATTICE) team \cite{Ref:Coimbra2023LATTICE}.

\begin{figure}[!h]
\centering
\includegraphics[width=0.7\textwidth]{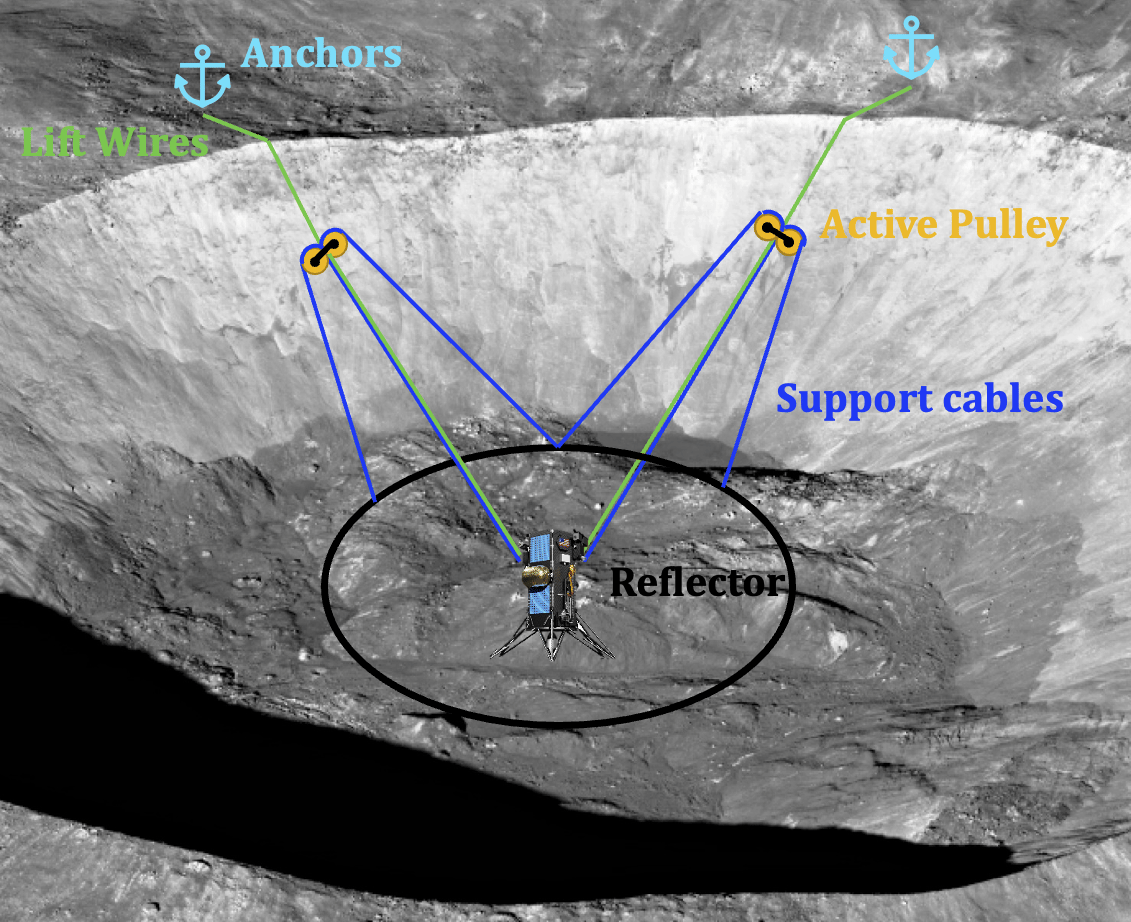}
\caption{Actively pulley system (in yellow), with lift wires (in green), anchors (light blue), and support cables (in dark blue) that are connected to the reflector's edge (in black).}
\label{fig:Active_Pulley}
\end{figure}

\subsection{Redundancy to Reflector Deployment Errors/Failures \label{sec:Redundancy_to_Failures}}

We first introduce the various terms in Fig.~\ref{fig:Active_Pulley}:
\begin{itemize}
\item When the anchor (in light blue) was launched by the projectile launch system, the lift wire (shown in green) was also deployed.  Once the anchors have landed on the crater rim, the lander slowly starts reeling in each lift wire connected to anchor until they have dug into the regolith and anchored to a point where they can support the necessary loads. 
\item Active, motorized pulley systems (shown in yellow) are reeled out along the length of the feed anchor lines. 
\item These active pulley systems pull two support cables (shown in dark blue), that connect to the reflector's edge (shown in black). 
\end{itemize}

Next, we show how this active pulley system can correct for radial and angular errors in the projectile launch system for reflector deployment. 
The control options available to us include: 
\begin{itemize}
\item Active pulley can move up/down the lift wire
\item Each active pulley can independently increase/decrease the length of its two support cables
\end{itemize}

\subsubsection{Nominal Reflector Deployment}

\begin{figure}[!h]
\centering
\includegraphics[width=\textwidth]{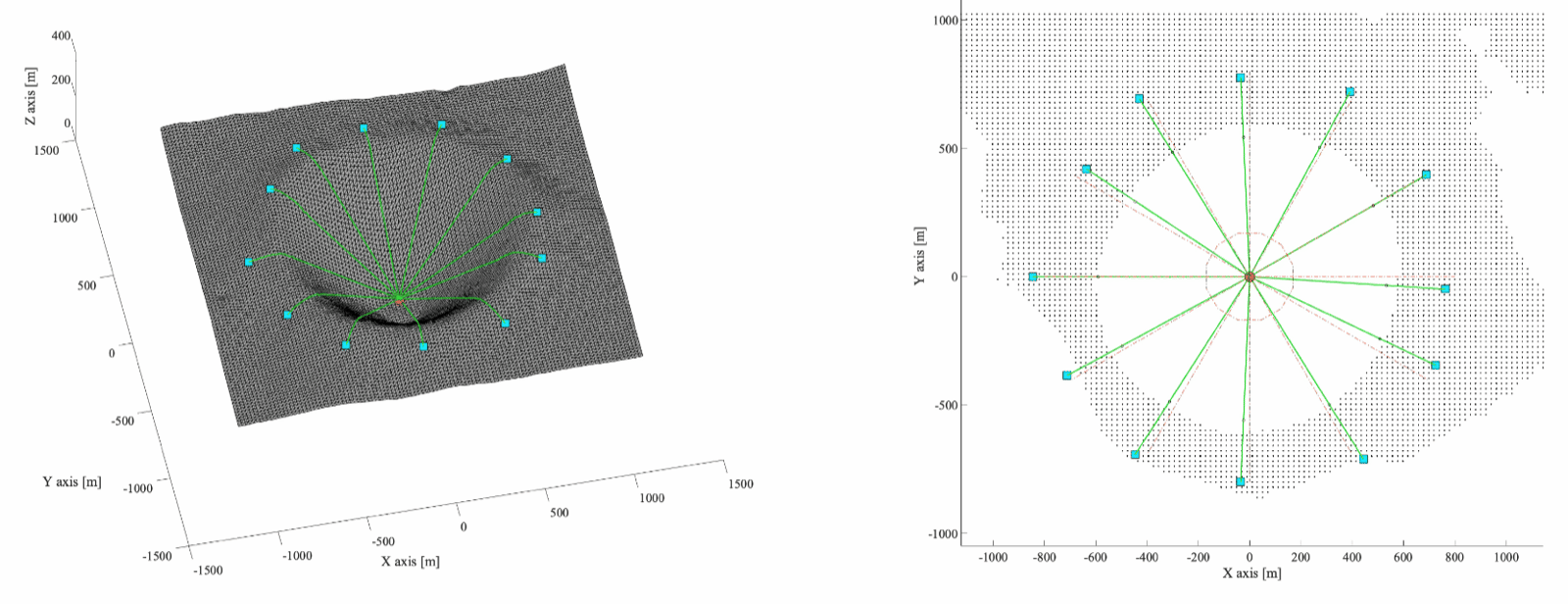}
\caption{Nominal case, with large radial and angular errors in actual location of the anchors.}
\label{fig:AP_Nominal_case}
\end{figure}

We first demonstrate the nominal reflector deployment, where all the lift wires have been deployed. There are large radial and angular errors in actual location of the anchors. 
In Fig.~\ref{fig:AP_Nominal_case}, the green lift wires and blue anchors show the actual deployed locations; while the red dotted lines shows the desired position of these lift wires and the reflector. 

\begin{figure}[!h]
     \centering
     \begin{subfigure}[b]{0.32\textwidth}
         \centering
         \includegraphics[width=\textwidth, trim={0 0 0 30}, clip]{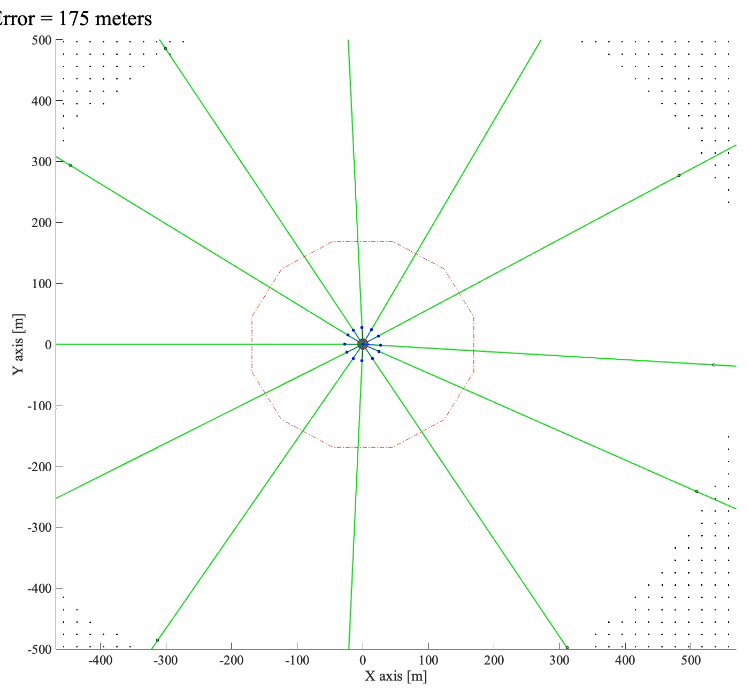}
         \caption{Step 1, RMS error = 175~m}
         \label{fig:AP_Nominal_case_1}
     \end{subfigure}
     \hfill
     \begin{subfigure}[b]{0.32\textwidth}
         \centering
         \includegraphics[width=\textwidth, trim={0 0 0 30}, clip]{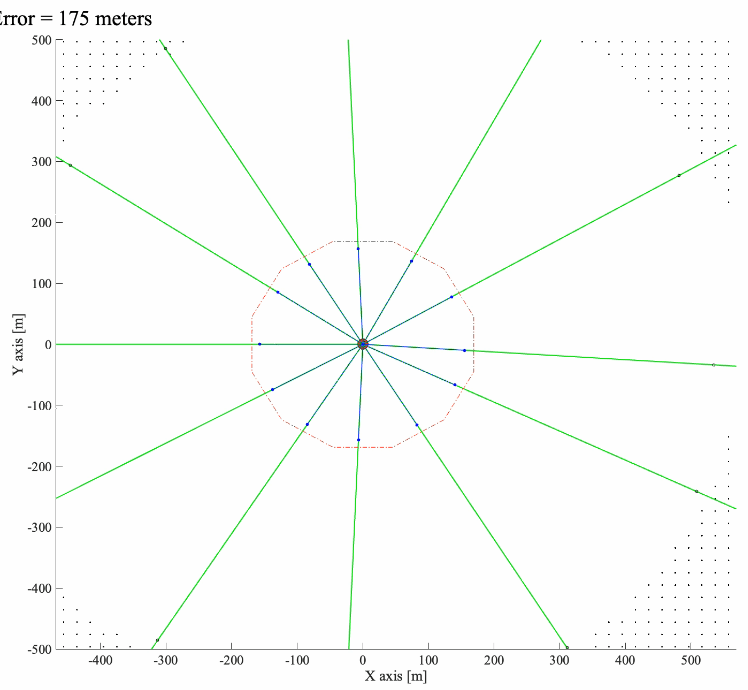}
         \caption{Step 2, RMS error = 175~m}
         \label{fig:AP_Nominal_case_2}
     \end{subfigure}     
     \hfill
     \begin{subfigure}[b]{0.32\textwidth}
         \centering
         \includegraphics[width=\textwidth, trim={0 0 0 30}, clip]{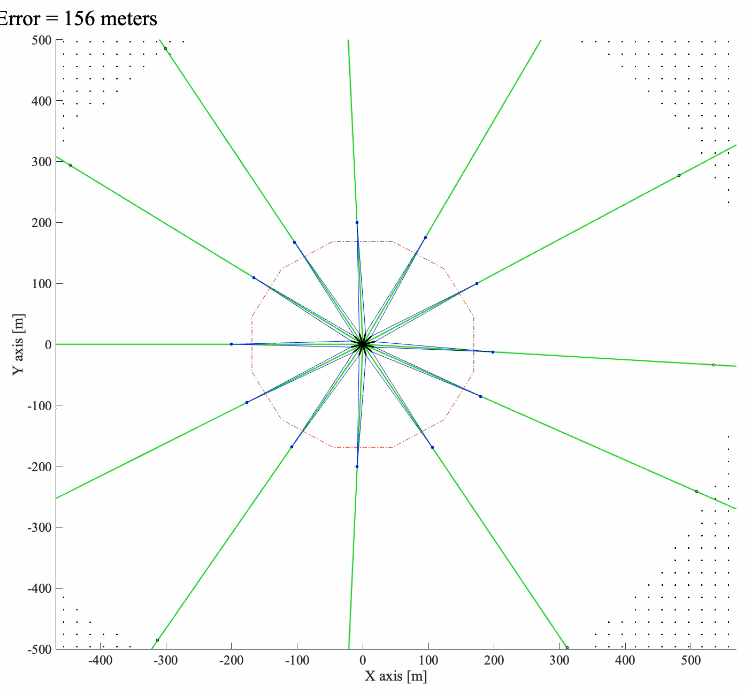}
         \caption{Step 3, RMS error = 156~m}
         \label{fig:AP_Nominal_case_3}
     \end{subfigure}     
     \hfill
     \begin{subfigure}[b]{0.32\textwidth}
         \centering
         \includegraphics[width=\textwidth, trim={0 0 0 30}, clip]{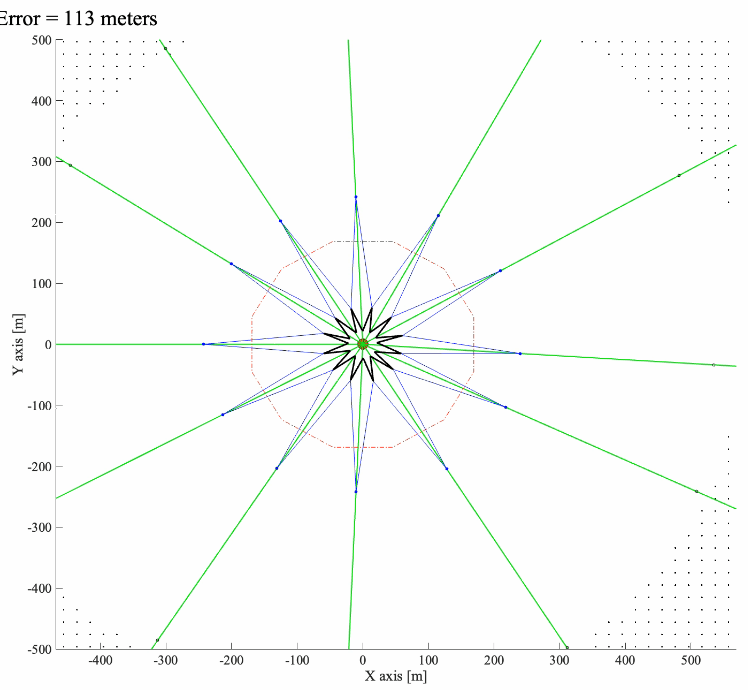}
         \caption{Step 4, RMS error = 113~m}
         \label{fig:AP_Nominal_case_4}
     \end{subfigure}     
     \hfill
     \begin{subfigure}[b]{0.32\textwidth}
         \centering
         \includegraphics[width=\textwidth, trim={0 0 0 30}, clip]{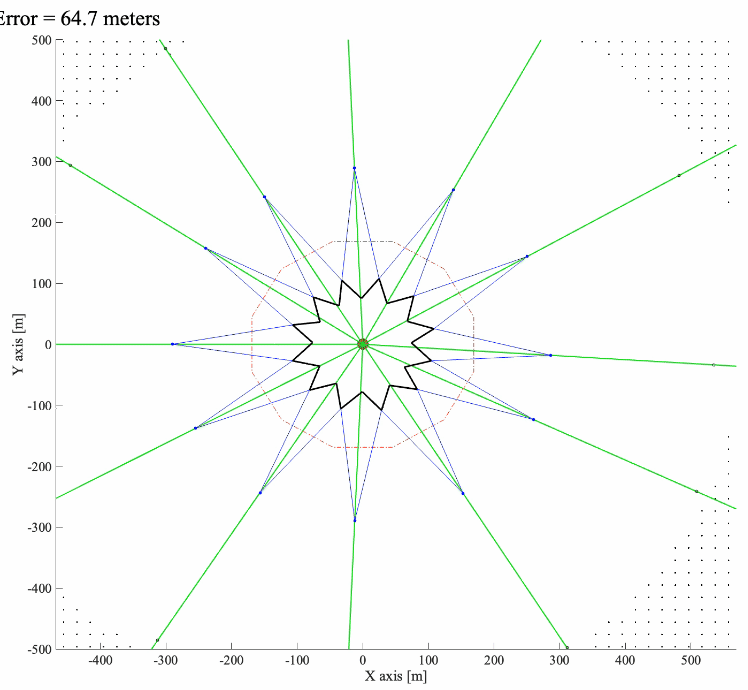}
         \caption{Step 5, RMS error = 64.7~m}
         \label{fig:AP_Nominal_case_5}
     \end{subfigure}     
     \hfill
     \begin{subfigure}[b]{0.32\textwidth}
         \centering
         \includegraphics[width=\textwidth, trim={0 0 0 30}, clip]{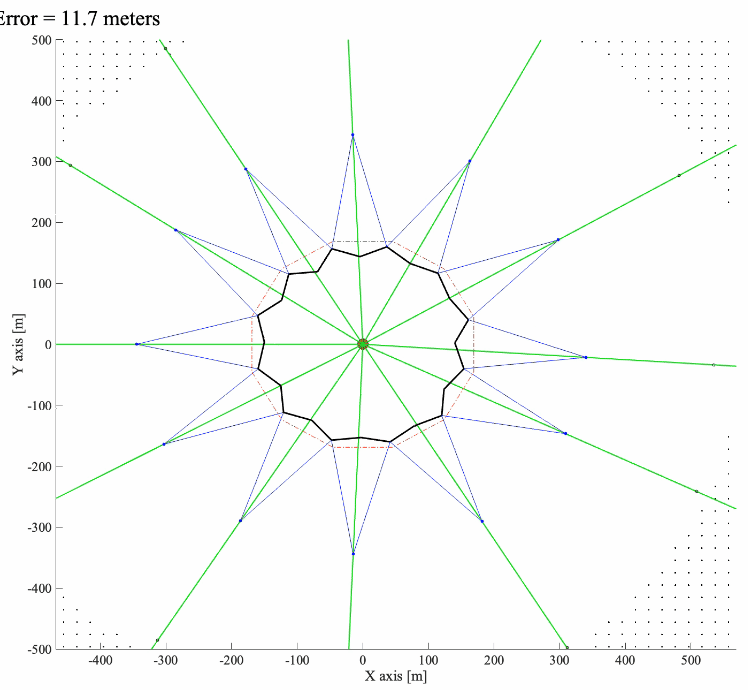}
         \caption{Step 6, RMS error = 11.7~m}
         \label{fig:AP_Nominal_case_6}
     \end{subfigure}     
     \hfill
     \begin{subfigure}[b]{0.32\textwidth}
         \centering
         \includegraphics[width=\textwidth, trim={0 0 0 30}, clip]{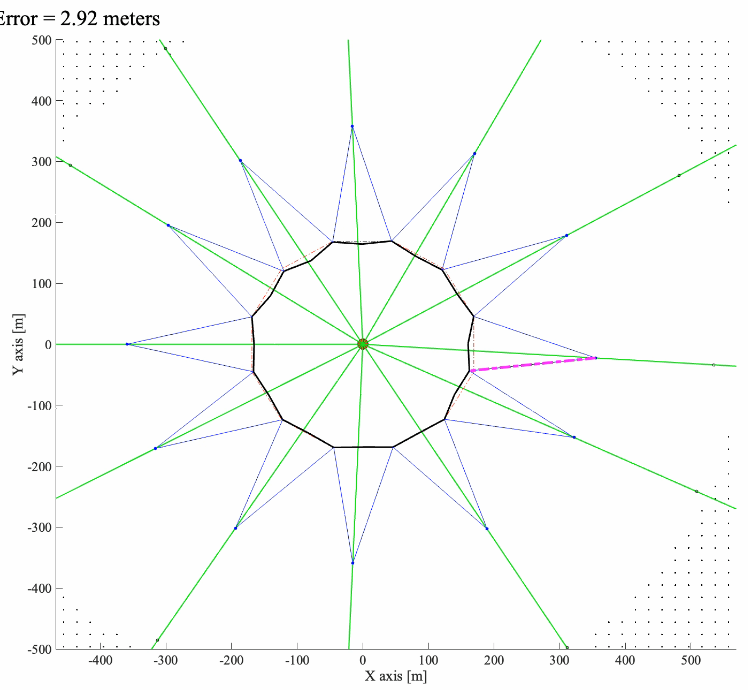}
         \caption{Step 7, RMS error = 2.92~m}
         \label{fig:AP_Nominal_case_7}
     \end{subfigure}     
     \hfill
     \begin{subfigure}[b]{0.32\textwidth}
         \centering
         \includegraphics[width=\textwidth, trim={0 0 0 30}, clip]{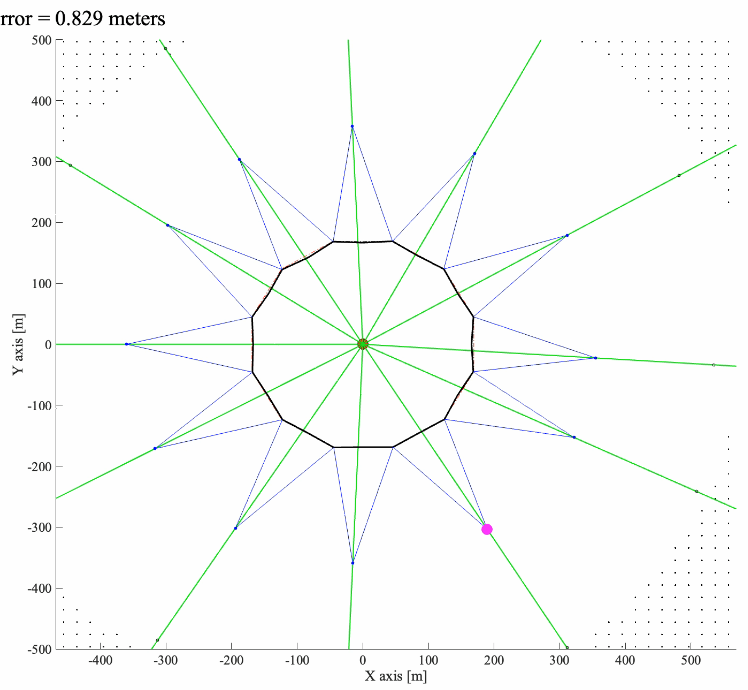}
         \caption{Step 8, RMS error = 0.829~m}
         \label{fig:AP_Nominal_case_8}
     \end{subfigure}     
     \hfill
     \begin{subfigure}[b]{0.32\textwidth}
         \centering
         \includegraphics[width=\textwidth, trim={0 0 0 30}, clip]{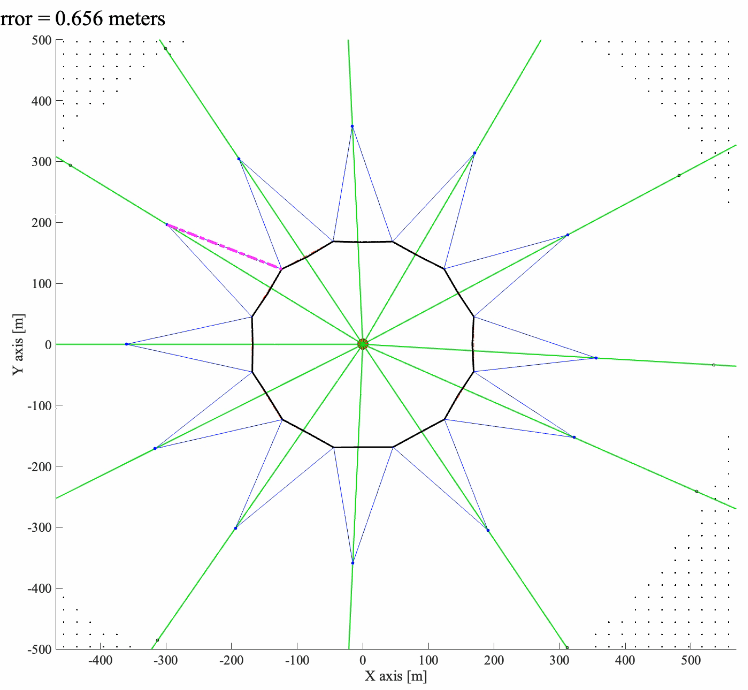}
         \caption{Step 9, RMS error = 0.656~m}
         \label{fig:AP_Nominal_case_9}
     \end{subfigure}     
        \caption{Steps in the nominal deployment of the reflector. The RMS error between the current positions of the reflector edge (in black) and the desired position of the reflector (in red dotted lines) is computed.}
        \label{fig:Nominal_deployment}
\end{figure}

In Fig.~\ref{fig:AP_Nominal_case_1}--\ref{fig:AP_Nominal_case_3}, the active pulleys (blue dots) travel along the lift wires (in green) and pull the support cables (in blue). 
Once the pulleys are sufficiently far away, the support cables start deploying the reflector (where reflector's edges are shown in black) in Fig.~\ref{fig:AP_Nominal_case_3}--\ref{fig:AP_Nominal_case_6}. 
Next an optimization problem is solved to greedy decrease the RMS error between the current positions of the reflector edge (in black) and the desired position of the reflector (in red dotted lines). 
The solution to the optimization problem either changes the support cable length (shown as magenta line in Fig.~\ref{fig:AP_Nominal_case_7} and \ref{fig:AP_Nominal_case_9}) or moves the location of the active cable (shown as magenta dot in Fig.~\ref{fig:AP_Nominal_case_8}). 
Thus, using sufficiently small step lengths, it is possible to correct large errors in the radial and angular errors in the projectile launch system.\footnote{See deployment video here: \url{https://youtu.be/MDYkL0krPmw?t=691} }  

\begin{figure}[!h]
     \centering
     \begin{subfigure}[b]{0.32\textwidth}
         \centering
         \includegraphics[width=\textwidth, trim={0 0 0 30}, clip]{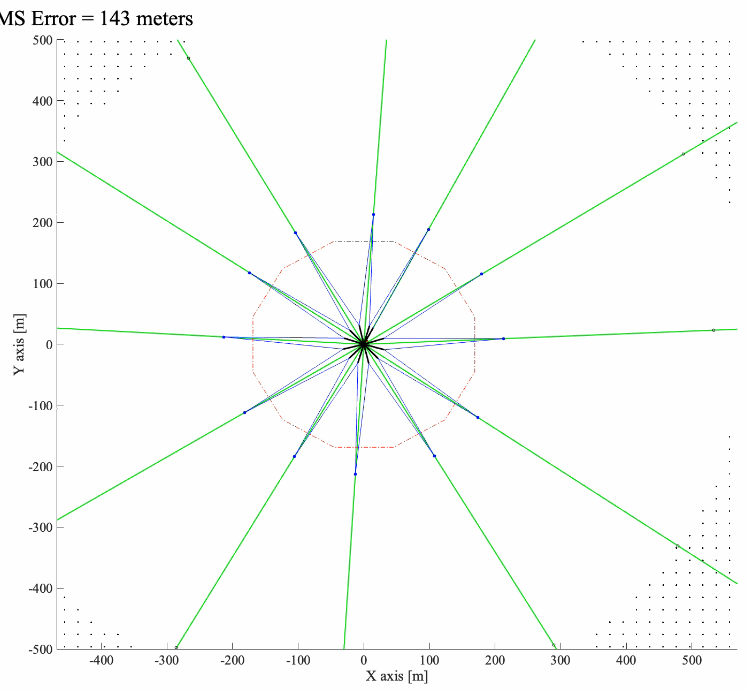}
         \caption{Step 1, RMS error = 143~m}
         \label{fig:AP_1Support_Cable_case_1}
     \end{subfigure}
     \hfill
     \begin{subfigure}[b]{0.32\textwidth}
         \centering
         \includegraphics[width=\textwidth, trim={0 0 0 30}, clip]{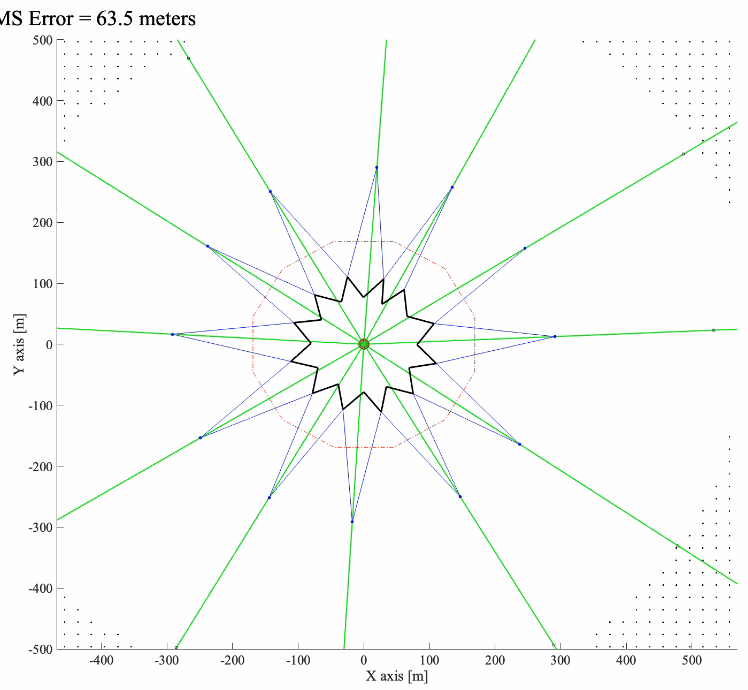}
         \caption{Step 2, RMS error = 63.5~m}
         \label{fig:AP_1Support_Cable_case_2}
     \end{subfigure}     
     \hfill
     \begin{subfigure}[b]{0.32\textwidth}
         \centering
         \includegraphics[width=\textwidth, trim={0 0 0 30}, clip]{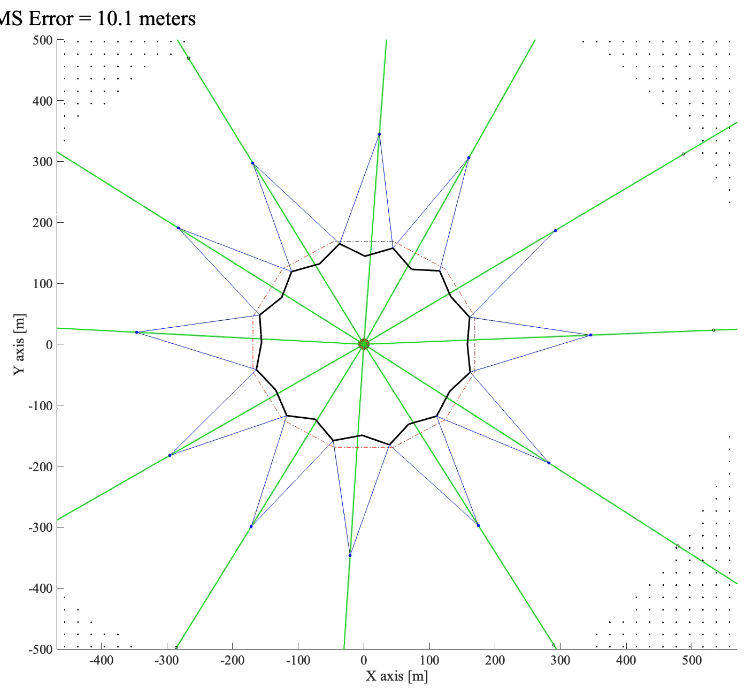}
         \caption{Step 3, RMS error = 10.1~m}
         \label{fig:AP_1Support_Cable_case_3}
     \end{subfigure}     
     \hfill
     \begin{subfigure}[b]{0.32\textwidth}
         \centering
         \includegraphics[width=\textwidth, trim={0 0 0 30}, clip]{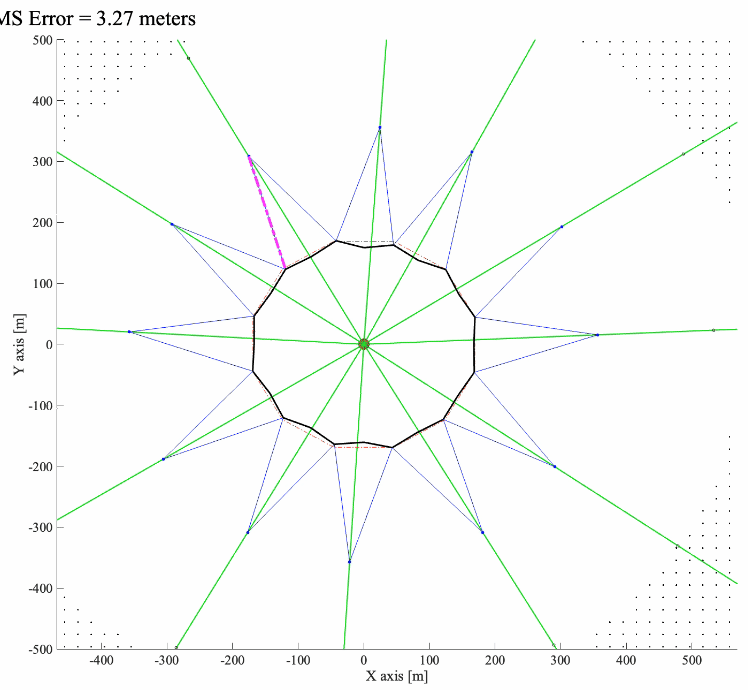}
         \caption{Step 4, RMS error = 3.27~m}
         \label{fig:AP_1Support_Cable_case_4}
     \end{subfigure}     
     \hfill
     \begin{subfigure}[b]{0.32\textwidth}
         \centering
         \includegraphics[width=\textwidth, trim={0 0 0 30}, clip]{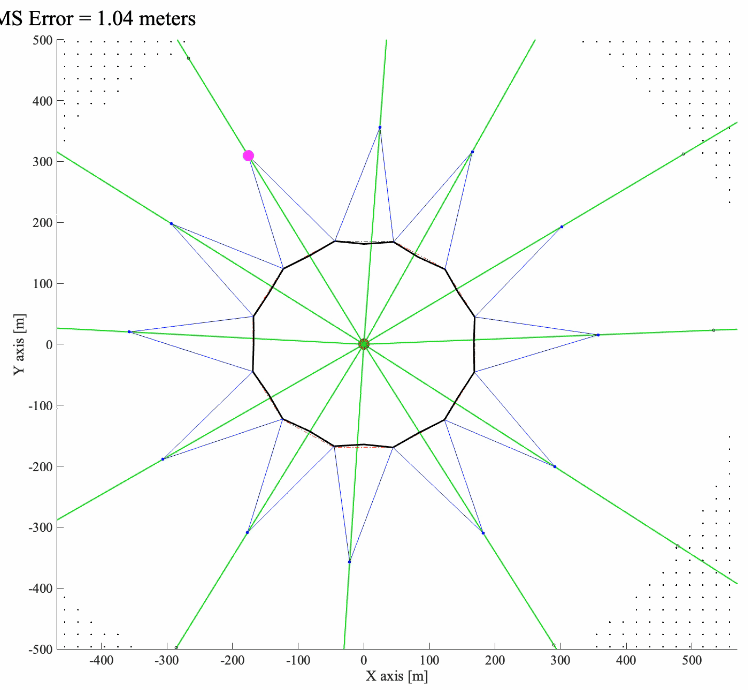}
         \caption{Step 5, RMS error = 1.04~m}
         \label{fig:AP_1Support_Cable_case_5}
     \end{subfigure}     
     \hfill
     \begin{subfigure}[b]{0.32\textwidth}
         \centering
         \includegraphics[width=\textwidth, trim={0 0 0 30}, clip]{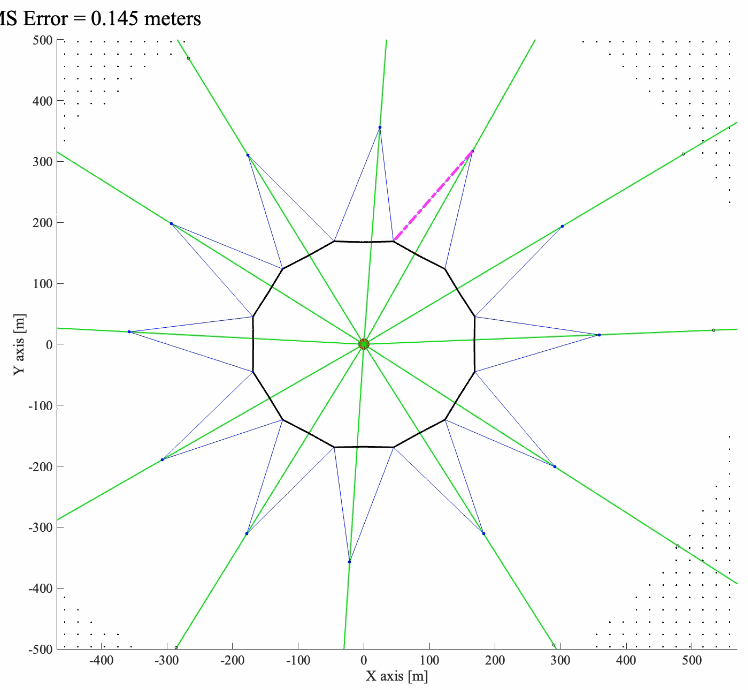}
         \caption{Step 6, RMS error = 0.145~m}
         \label{fig:AP_1Support_Cable_case_6}
     \end{subfigure}       
        \caption{Steps in the deployment of the reflector, when one support cable has failed.}
        \label{fig:AP_1Support_Cable_case}
\end{figure}

\begin{figure}[!h]
     \centering
     \begin{subfigure}[b]{0.32\textwidth}
         \centering
         \includegraphics[width=\textwidth, trim={0 0 0 30}, clip]{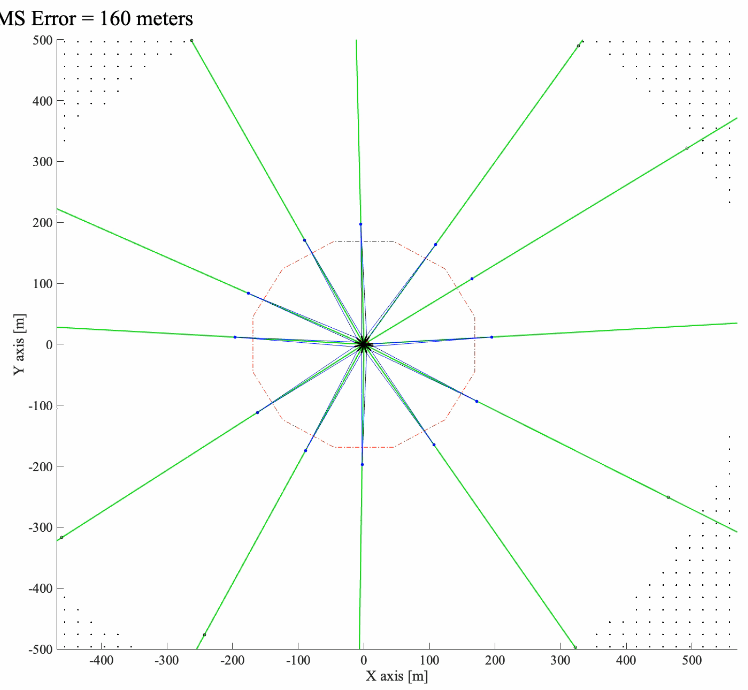}
         \caption{Step 1, RMS error = 160~m}
         \label{fig:AP_1Lift_Wire_case_1}
     \end{subfigure}
     \hfill
     \begin{subfigure}[b]{0.32\textwidth}
         \centering
         \includegraphics[width=\textwidth, trim={0 0 0 30}, clip]{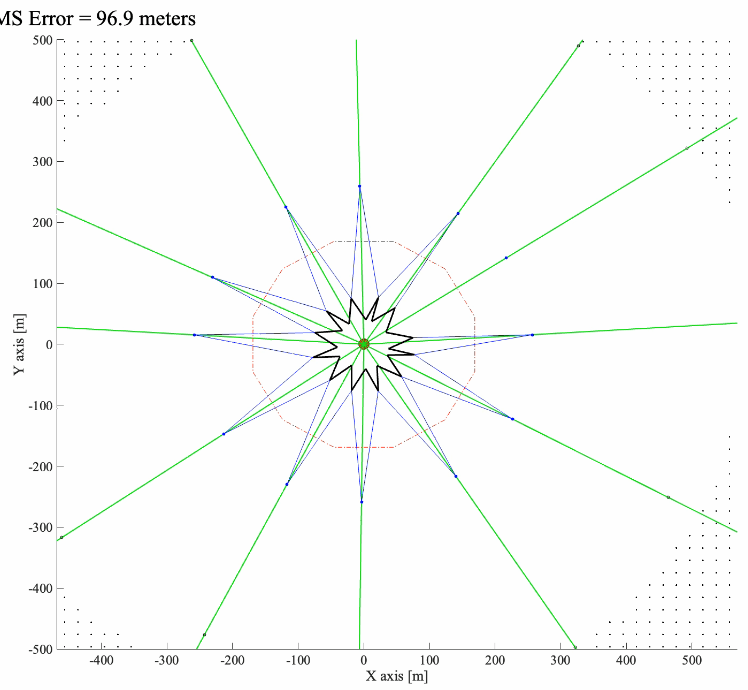}
         \caption{Step 2, RMS error = 96.9~m}
         \label{fig:AP_1Lift_Wire_case_2}
     \end{subfigure}     
     \hfill
     \begin{subfigure}[b]{0.32\textwidth}
         \centering
         \includegraphics[width=\textwidth, trim={0 0 0 30}, clip]{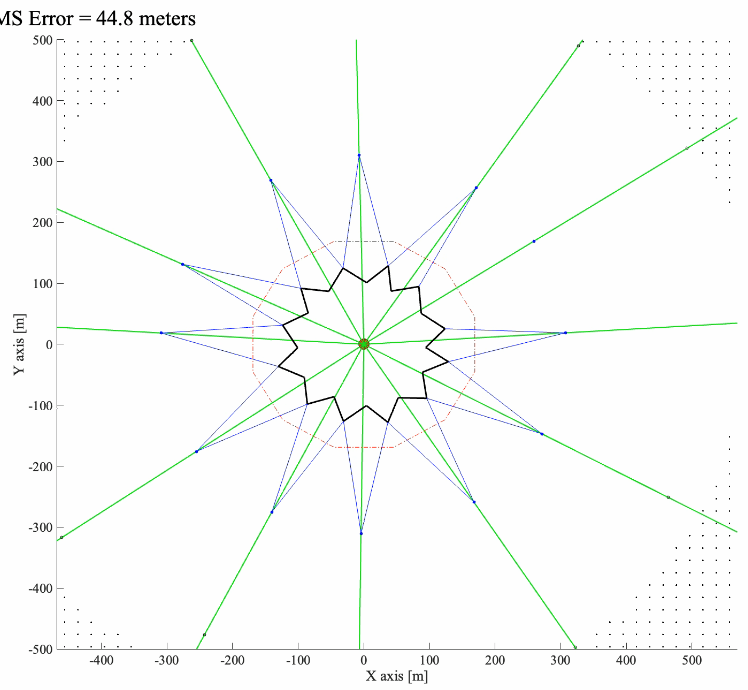}
         \caption{Step 3, RMS error = 44.8~m}
         \label{fig:AP_1Lift_Wire_case_3}
     \end{subfigure}     
     \hfill
     \begin{subfigure}[b]{0.32\textwidth}
         \centering
         \includegraphics[width=\textwidth, trim={0 0 0 30}, clip]{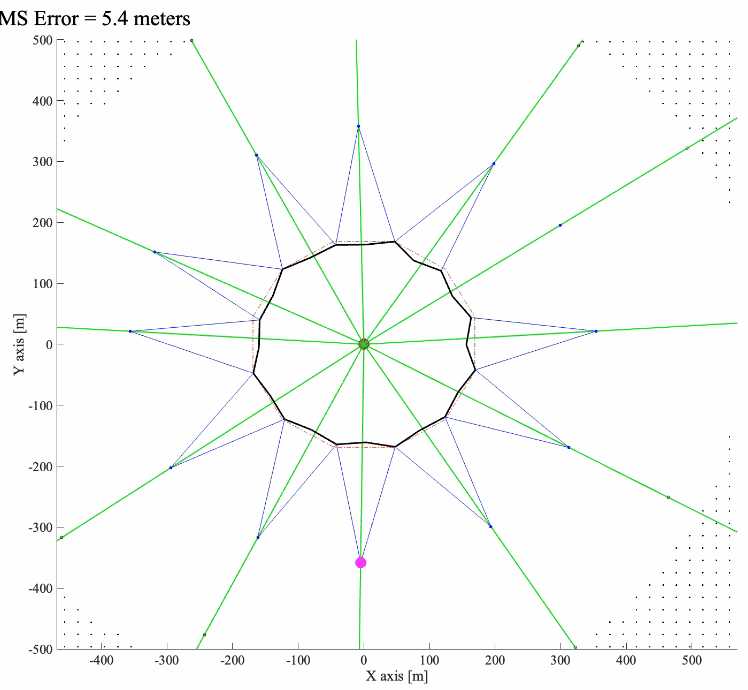}
         \caption{Step 4, RMS error = 5.4~m}
         \label{fig:AP_1Lift_Wire_case_4}
     \end{subfigure}     
     \hfill
     \begin{subfigure}[b]{0.32\textwidth}
         \centering
         \includegraphics[width=\textwidth, trim={0 0 0 30}, clip]{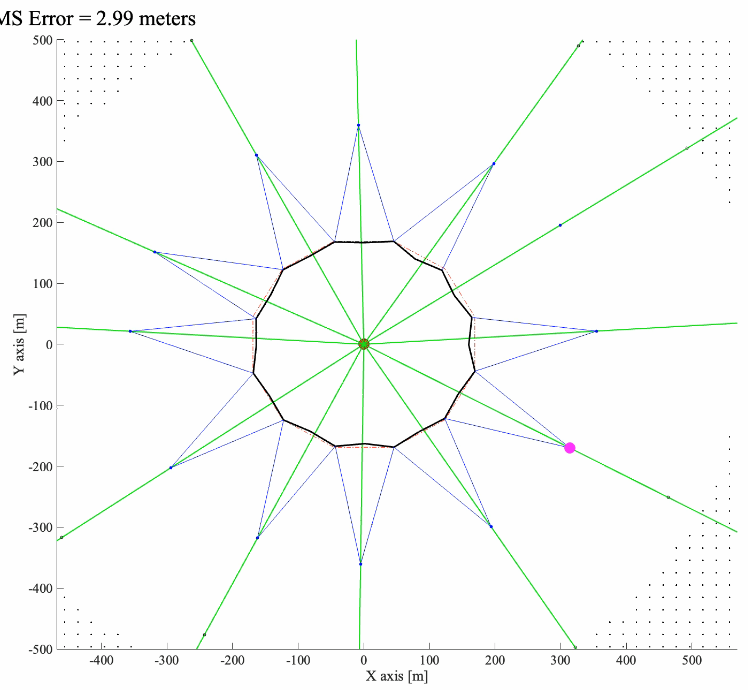}
         \caption{Step 5, RMS error = 2.99~m}
         \label{fig:AP_1Lift_Wire_case_5}
     \end{subfigure}     
     \hfill
     \begin{subfigure}[b]{0.32\textwidth}
         \centering
         \includegraphics[width=\textwidth, trim={0 0 0 30}, clip]{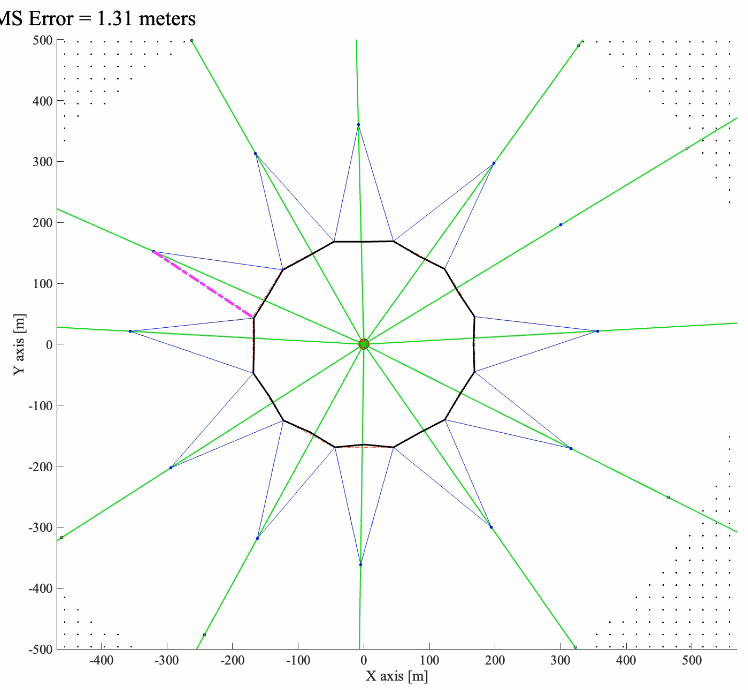}
         \caption{Step 6, RMS error = 1.31~m}
         \label{fig:AP_1Lift_Wire_case_6}
     \end{subfigure}       
        \caption{Steps in the deployment of the reflector, when one lift wire has failed.}
        \label{fig:AP_1Lift_Wire_case}
\end{figure}

\subsubsection{Reflector Deployment with Support Cable and Lift Wire Failures}

If one of the support cables has failed or even a lift wire has failed, it is possible to deploy the reflector and achieve the desired shape as shown in Fig.~\ref{fig:AP_1Support_Cable_case} and \ref{fig:AP_1Lift_Wire_case} respectively. 
Thus, this process of deployment has some amount of redundancy. 

\section{Conclusion and Future Work}
From the analysis conducted on the anchor and a feasible launcher system, a gas-compressed system would yield an appropriate choice of relatively simple design with a reasonable propellant gas pressure final launcher mass. 

The final launch conditions were designed for the launch barrel to be positioned at 45$^{\circ}$ from the horizontal at the bottom of the crater and an exit launch velocity of 50 m/s for the project to reach the target position at the crater rim. From the gas dynamics model, a starting pressure of 10 psi was obtained as an appropriate pressure required to launch the anchor to its target location, and reasonable mass estimates for the total gas required for the launch system as well as major structural components of the launch system were obtained. For the major structural components, the central tank mass was calculated to be 8.39e-1 kg and the total mass of the 16 launch barrels was calculated to be 2.33 kg. The total gas mass was calculated to be 9.53e-6 kg.  

From our analysis of a deployment and anchoring design suitable for the deployment of the LCRT, a large part remaining of this effort involves the real life prototyping and experimental validation of the launch design. Energy losses due to various factors such as escaping gas, friction, prop components, and non-nominal unspooling tension of the tethered anchor all contribute to a resultant exit velocity that was not designed for. Additionally, an uncertainty study is necessary to help guide the margin for error of our theoretical design and real-life prototype and assess what range of performance are acceptable for the successful deployment of the mesh reflector and receiver to achieve its science goals. 
Finally, detailing out the deployment aspect of the launcher system is important beyond the trades, analysis, and design done in this report. The deployment method will largely depend on the design of the launcher system as well as on what reaction forces the launcher system can withstand. This may be an iterative process, since the reaction forces the launcher system can withstand does not necessarily have to dictate the deployment method as certain deployment methods may be more favorable than others, and the launcher system can certainly be redesigned to withstand higher reaction forces.

\chapter{Structural Design of the Reflector and Feed \label{sec:Reflector_wire_mesh}}

We present a structural architecture for a parabolic reflector for a conceptual radio telescope on the Moon. We study a point design with a structural diameter of 1.3 kilometer and a reflector diameter of 350 meter. The structural architecture is based on the tension truss concept: a network of tensioned cables with pre-determined length to provide shape and stability, with a compliant metallic mesh stretched between the cables for radio reflectivity. The reflector hangs from the rim of the crater, and the cables are tensioned through self-weight. This method leads to a lightweight design. We present preliminary structural analyses showing acceptable surface accuracy given various error sources. We discuss two methods for packaging the reflector. The deployment is envisioned to be carried out by robotic means.

\begin{figure}[!h]
\centering
\includegraphics[width=\textwidth]{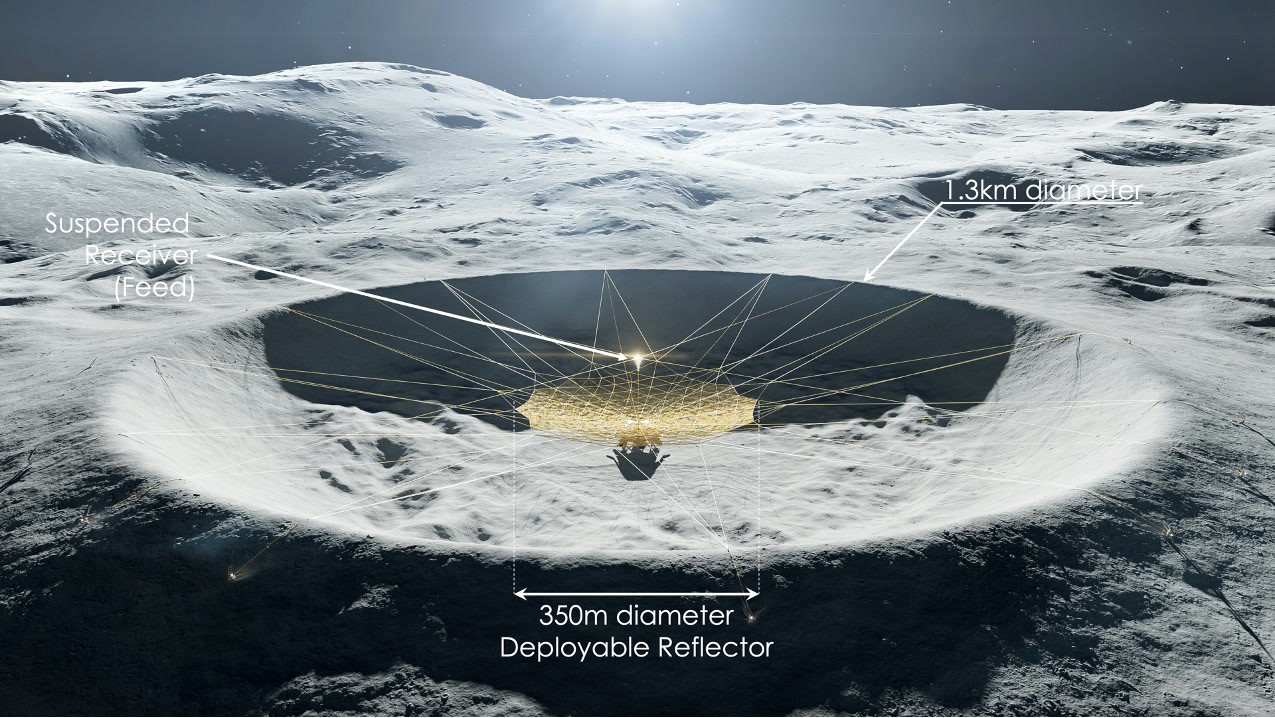}
\caption{Concept art for the Lunar Crater Radio Telescope (artist: Vladimir Vustyansky).} 
\label{fig:lcrt_concept}
\end{figure}

As shown in Figure \ref{fig:lcrt_concept}, a key component of this radio telescope is a kilometer-scale parabolic reflector that is suspended from the crater rim. In the present concept, the paraboloidal radio reflector has \SI{350}{\meter} diameter, deployed in a crater of \SI{1.3}{\kilo\meter} diameter. Here we describe the structural architecture of this radio reflector, the method for packaging the reflector so it may fit inside a lunar lander, and experiments on a sub-scale model constructed to validate the structural design approach.

The LCRT concept of operations involves landing a vehicle on the floor of an appropriate crater on the far side of the Moon. The parabolic reflector is packaged within this lander. Using ballistic harpoons launched from the lander, a set of anchor points is established on the rim of the crater, with cables connecting these anchor points to the lander. Then, by slowly reeling in these cables, the reflector is deployed. Fully deployed, the reflector hangs from these anchor points. The reflector attains stiffness and its parabolic shape through gravitational forces acting on it. Its self-weight serves to shape and tension the reflector. The reflector does not contact the crater, except at the rim, and no structural supports need to be established between the reflector and the crater (except the connections at the rim). This architecture keeps mass low while providing sufficient surface accuracy for science observations.

The reflector consists of a tension truss -- a network of pre-tensioned cables -- that are tensioned through self-weight and ballast masses at the nodes. Stretched between these tensioned cables is a lightweight compliant radio-reflective mesh. The tension truss provides shape and stiffness, and the mesh provides the function of reflecting radio waves. The mesh is so compliant that its influence on the shape and stiffness is negligible.
The scope of this report covers the structural design of the reflector and the methods envisioned for packaging the reflector. 

This report is organized as follows. Section \ref{sec:background} presents background material. Section \ref{sec:deployed_structure} introduces the concept for the structural architecture of the deployed reflector, including studies of the predicted performance in terms of mass and surface error. Section \ref{sec:packaging} provides a discussion of the packaging challenges of this reflector. Section \ref{sec:reflector_model} describes the construction of and experiments conducted with a sub-scale structural model of the reflector. Finally, Section \ref{sec:conclusion} provides concluding thoughts.

\section{Background} \label{sec:background}

\cite{drake1986} proposed the concept of a large radio observatory with a reflector in a lunar crater; \cite{johnson_1988} further developed this concept. However, these early concepts envisioned constructing structures from the crater floor to support the primary reflector, similar to the construction of the \SI{300}{\meter}-diameter Arecibo telescope \cite{Ref:Giovanelli05} and the \SI{500}{\meter}-diameter FAST observatory \cite{Ref:Nan06}. However, both the Arecibo telescope and the FAST observatory are located on the surface of the Earth, and are subject to many disturbance forces that are absent on the lunar surface. As such, a large radio reflector on the Moon may be conceived that does not have such supporting structures connecting the reflector to the crater floor, but is instead simply suspended from the crater walls. Such an approach enables a lightweight and deployable design for the proposed radio reflector.

There exist several mature lightweight deployable parabolic reflectors for space applications. For this application, we borrow ideas from the family of tension truss antennas \cite{miura1990, takano1994} and the the AstroMesh \cite{thomson1999} reflector. Tension-truss reflectors consist of pre-tensioned cables connected in triangular network. More-or-less out-of-plane nodal forces are applied that shape the cable network and pre-tension the cables. Triangular facets of a compliant radio-reflective metallic mesh are stretched between these tensioned cables. The lengths of the cables are chosen to provide the correct shape.

Typically, a backing structure is put in place to react these more-or-less out-of-plane shaping forces. In our case, these out-of-plane shaping forces are applied by the weight of the structure. As needed to best approximate a parabolic surface, small ballast masses are added at the nodes to provide the correct force magnitude. Note that we design the tensioned cables to be straight and the tensioned mesh to be flat; however, there will be some non-zero catenary-like deflection from straight and flat paths. These deflections will be quantitatively bounded in the analysis that follows.

\section{Structural Design of the Deployed Reflector} \label{sec:deployed_structure}

\begin{figure}[hbt!]
\centering
\includegraphics[width=0.9\textwidth]{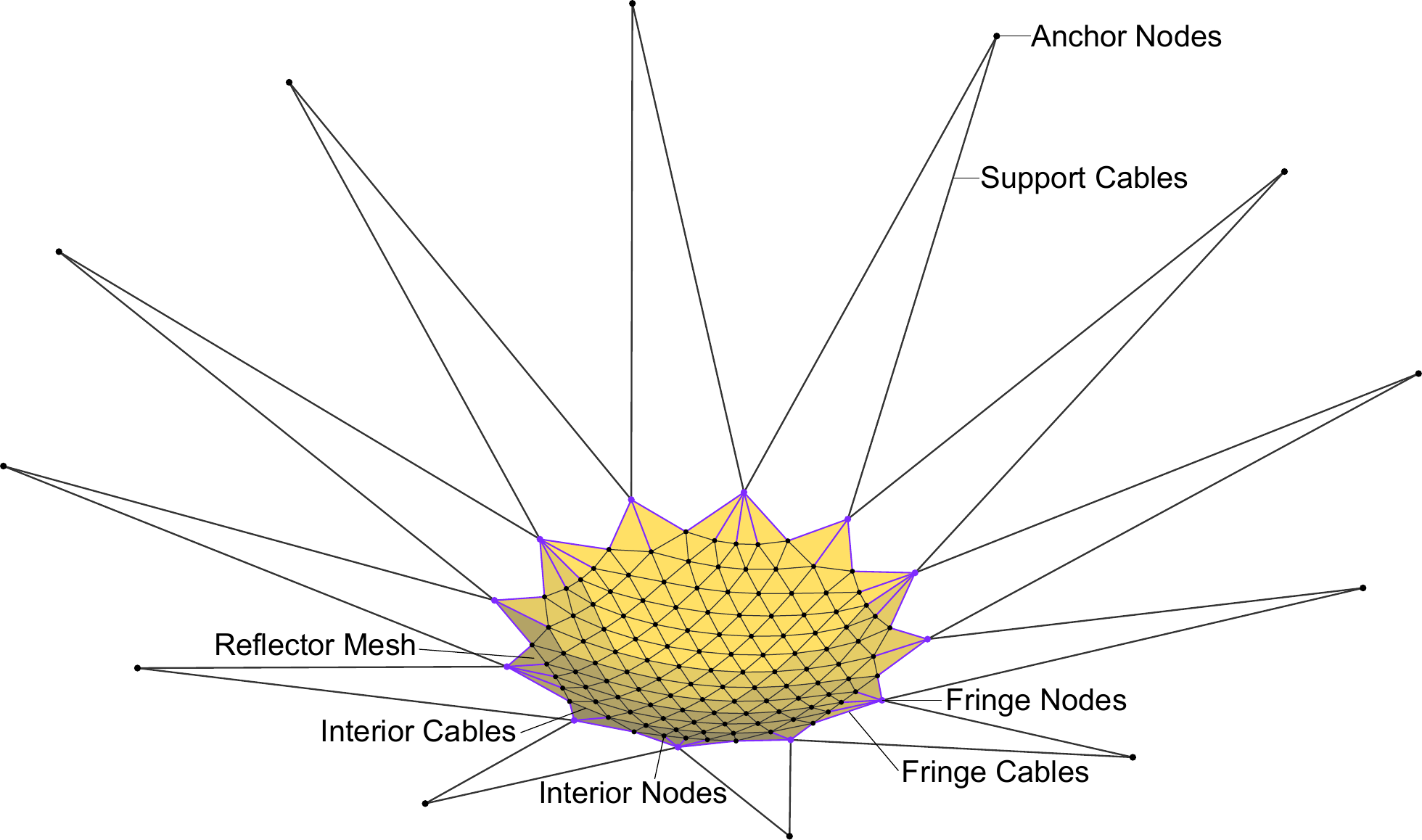} 
\caption{LCRT reflector overview.} \label{fig:reflector_overview}
\end{figure}

\subsection{Form-finding} \label{sec:form_finding}

To compute the form of the hanging reflector, we employ the force density method, which was introduced by Linkwitz and Schek \cite{linkwitz1971, schek1974}. We follow closely the description and terminology of the force density method laid out by Tibert \cite{tibert2002, tibert2003}.

We write the equations of equilibrium for a generic three-dimensional pin-jointed truss structure. For the $i^{th}$ node, the equation of equilibrium in the $x$-direction is written as
\begin{align}
    \sum_j \frac{t_{ij}}{l_{ij}}(x_i - x_j) = f_{xi}
\end{align}
where the sum is over all nodes $j$ connected to node $i$, $t_{ij}$ is the tension in the bar connecting nodes $i$ and $j$, $l_{ij}$ is the length of that bar, and $f_{xi}$ is the $x$-component of the applied force at the $i^{th}$ node. Similar equations may be written in the $y$- and $z$-directions. We define the \emph{force density} in the $ij$ bar $q_{ij} = t_{ij}/l_{ij}$. 

For a structure with $b$ bars that connect at $j$ nodes, we may collect these equations as
\begin{align}
\mathbf{C}^T\mathbf{Q}\mathbf{C}\mathbf{x} & = \mathbf{F}_x \label{eq:fdm_1}
\end{align}
where $\mathbf{C}$ is a $b \times j$ matrix called the incidence matrix, $\mathbf{Q}$ is a diagonal matrix containing force densities in the bars, $\mathbf{x}$ is a column array containing the $x$-coordinates of the nodes, and $\mathbf{F}_x$ is a column array of the $x$-components of the applied nodal forces. Similar equations may be written in the $y$- and $z$-directions.

The incidence matrix $\mathbf{C}$ is constructed as follows: if a bar connects nodes $i$ and $j$, then the corresponding row of $\mathbf{C}$ contains $+1$ in column $i$, $-1$ in column $j$, and zero everywhere else. We partition the incidence matrix as follows:
\begin{align}
\mathbf{C} & = \left[ \mathbf{C}_u \quad \mathbf{C}_f \right]
\end{align}
where $\mathbf{C}_u$ is the submatrix corresponding to the unconstrained nodes and $\mathbf{C}_f$ is the submatrix corresponding to the fixed nodes.

This partitioning allows us to infer from Equation \ref{eq:fdm_1} that:
\begin{align}
\mathbf{C}_u^T\mathbf{Q}\mathbf{C}_u\mathbf{x}_u + \mathbf{C}_u^T\mathbf{Q}\mathbf{C}_f\mathbf{x}_f & = \mathbf{F}_{x,u}
\end{align}
where $\mathbf{x}_u$ and $\mathbf{x}_f$ are arrays of the $x$-locations of the unconstrained and fixed nodes respectively, and $\mathbf{F}_{x,u}$ are the $x$-components of the applied forces at the unconstrained nodes. Similar equations can be written in the $y$- and $z$- directions.

For the parabolic reflector structure where the only forces applied at the unconstrained nodes are forces due to weights, we can say that the there no applied forces to the unconstrained nodes in the $x$ and $y$-directions, i.e., $\mathbf{F}_{x,u} = \mathbf{F}_{y,u} = 0$. This allows us to determine, from only the $x$- and $y$-locations of the fixed nodes, the $x$- and $y$-locations of the unconstrained nodes that satisfy in-plane equilibrium:
\begin{align}
\mathbf{x}_u = -\left( \mathbf{C}_u^T\mathbf{Q}\mathbf{C}_u \right)^{-1} \mathbf{C}_u^T\mathbf{Q}\mathbf{C}_f\mathbf{x}_f & &
\mathbf{y}_u  = -\left( \mathbf{C}_u^T\mathbf{Q}\mathbf{C}_u \right)^{-1} \mathbf{C}_u^T\mathbf{Q}\mathbf{C}_f\mathbf{y}_f \label{eq:equilibriumXY}
\end{align}
That the inverse of $\mathbf{C}_u^T\mathbf{Q}\mathbf{C}_u$ exists is due to the fact that we are dealing with a tension-only structure, i.e., that $\mathbf{Q}$ is a diagonal matrix with all non-negative force densities on the diagonal. Once the $x$- and $y$-coordinates of the unconstrained nodes are found, the $z$-coordinates can be determined using the equation of a paraboloid:
\begin{align}
z_{ui} & = c_2 \left( x_{ui}^2 + y_{ui}^2 \right)
\end{align}
where $c_2$ is a known constant that defines the shape of the paraboloid, equal to $\frac{1}{4 f}$ where $f$ is the focal length. Knowing the $z$-coordinates of the unconstrained nodes, we calculate the $z$-forces $\mathbf{F}_{z,u}$ that must be applied to the unconstrained nodes to equilibriate the tensions in the cable network:
\begin{align}
\mathbf{F}_{z,u} & = \mathbf{C}_u^T\mathbf{Q}\mathbf{C}_u\mathbf{z}_u + \mathbf{C}_u^T\mathbf{Q}\mathbf{C}_f\mathbf{z}_f \label{eq:z-forces_needed}
\end{align}
As stated, this derivation follows closely the work of Tibert \cite{tibert2002, tibert2003}. In existing tension truss reflector designs, e.g., the AstroMesh, these $z$-forces are applied by ``tension ties'' that connect the front and rear nets. In this work, these $z$-forces are applied by the self-weight of the structure and tailored ballast weights at the nodes.

To determine the ballast weights needed, we use first use a lumped-mass technique to determine the self-weight at each nodal location $w_i$. Then, we compare these self-weights to the $z$-forces needed for shaping the structure (Equation \ref{eq:z-forces_needed}) for a uniform force density $q$ across all interior cables, i.e., $\mathbf{Q} = q\mathbf{I}$, where $\mathbf{I}$ is a $b \times b$ identity matrix. We set this force density $q$ to a value such that all nodes require non-negative ballast weights:
\begin{align}
q & = \max_{i} \left\{ \frac{w_i}{-F_{z,ui}(q = 1)} \right\}
\end{align}
where $w_i$ is the lumped self-weight at node $i$, and the denominator is the $z$-force needed at node $i$ for unit and uniform $q$ (i.e., Equation \ref{eq:z-forces_needed} with $\mathbf{Q} = \mathbf{I}$). Note that the solutions to the $x$- and $y$-equilibrium equations (Equation \ref{eq:equilibriumXY}) are insensitive to variations in $q$ if $\mathbf{Q}$ has form $\mathbf{Q} = q\mathbf{I}$.

Once $q$ and thus $\mathbf{F}_{z,u}$ are known, the ballast weight $b_i$ at the $i^{th}$ node can be calculated:
\begin{align}
b_i & = -F_{z,ui} - w_i
\end{align}

\begin{figure}
	\centering
	\subfloat[]{\includegraphics[width=0.45\linewidth]{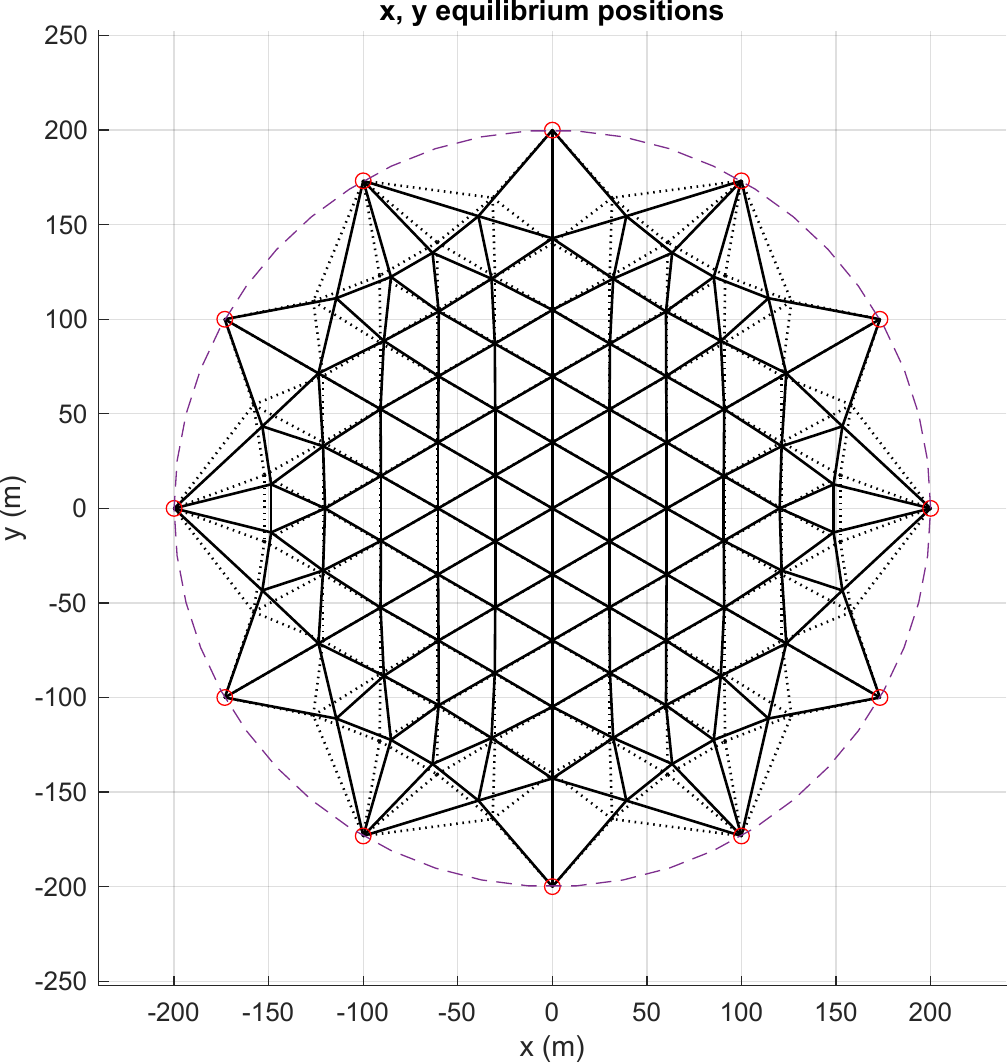}\label{fig:fdm_xy_equilibrium}} \qquad
	\subfloat[]{\includegraphics[width=0.45\linewidth]{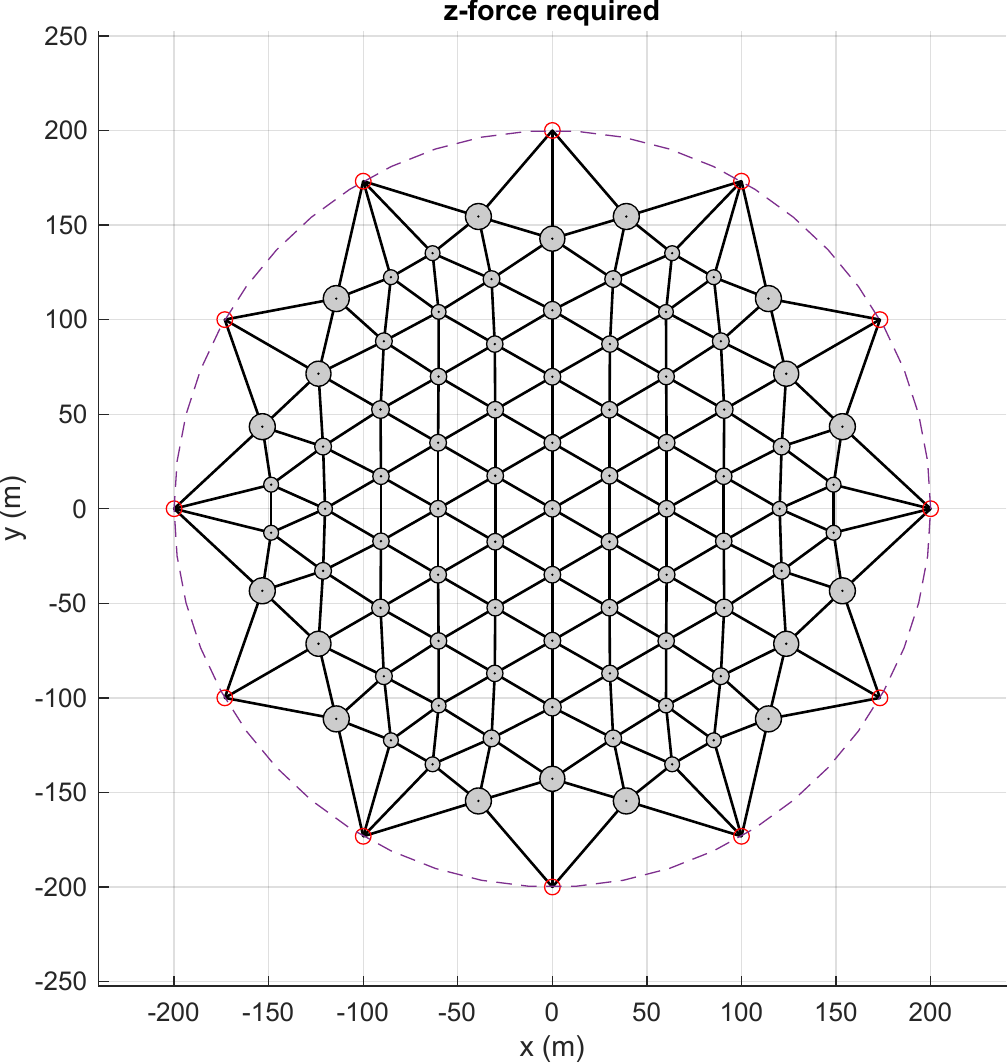}\label{fig:fdm_z_forces}}	
	\caption{Form-finding process for the interior reflector network.}
	\label{fig:fdm}
\end{figure}

Figure \ref{fig:fdm} shows the equilibrium forms of the interior portion of the reflector, developed using the methods described above. Figure \ref{fig:fdm_xy_equilibrium} shows (in the dotted lines) the initial node locations and connectivity needed to develop the incidence matrix, and (in solid lines) the node locations that satisfy the $x$- and $y$-equations of equilibrium (Equation \ref{eq:equilibriumXY}). Figure \ref{fig:fdm_z_forces} shows the $f$-forces required at each node to shape the network.

The procedure above is applied to only the \emph{interior nodes} of the reflector, and the \emph{fringe nodes} are taken to be fully constrained (see Figure \ref{fig:reflector_overview}) to be equally spaced on a circle of radius $r_{reflector}$. The form of the support cables that connect the reflector to anchor points on the crater rim is computed by considering equilibrium at the \emph{fringe nodes} (see Figure \ref{fig:reflector_overview}). Inspecting Figure \ref{fig:reflector_overview}, there are two kinds of fringe nodes -- one where exactly three interior cables meet, and one where more than three interior cables may meet. For this analysis, we label these fringe node types I and II. At each type of fringe node, two support cables meet; we label these support cables according to the type of the fringe node at which they meet. For these two types of fringe node, equations of equilibrium in the radial and $z$ directions are as follow; equilibrium in the tangential direction is satisfied due to symmetry.
\begin{align}
\left( \sum_{i \in I} \Vec{t}_i \right) \cdot \hat{r}_I + 2 t_{sI} \frac{r_{crater} \cos{\alpha/2} - r_{reflector}}{l_s} & = 0 \\
\left( \sum_{i \in I} \Vec{t}_i \right) \cdot \hat{z} + 2 t_{sI} \frac{z_{crater} - z_{fringe} }{l_s} - \left( w_I + b_I \right) & = 0 \\
\left( \sum_{i \in II} \Vec{t}_i \right) \cdot \hat{r}_{II} + 2 t_{sII} \frac{r_{crater} \cos{\alpha/2} - r_{reflector}}{l_s} & = 0 \\
\left( \sum_{i \in II} \Vec{t}_i \right) \cdot \hat{z} + 2 t_{sII} \frac{z_{crater} - z_{fringe} }{l_s} - \left( w_{II} + b_{II} \right) & = 0
\end{align}
where $\sum_{i \in I} \Vec{t}_i$ is the sum of the tension vectors of all interior cables at this fringe node, $\hat{r}$ and $\hat{z}$ are unit vectors in the local radial and $z$ directions, $t_{sI}$ is the tension in a support cable of type I (and same for type II), $l_s$ is the length of the support cables, $r_{crater}$ and $r_{reflector}$ are the radii of the crater and the reflector, respectively, $z_{crater}$ and $z_{fringe}$ are the $z$ coordinates of the anchor node and the fringe nodes, respectively, $w_I$ is the lumped self-weight and $b_I$ is the additional ballast weight at a fringe node of type I (and same for type II). $\alpha = 2\pi / a$ is the uniform angular separation between the $a$ anchor points. There are five unknowns in these four equations: $t_{sI}, t_{sII}, b_I, b_{II}, z_{crater}$. Note that $l_s$ depends on $z_{crater}$ and can be calculated given a value of $z_{crater}$. We obtain two possible solutions for these four equations, by assuming either $b_I = 0$ or $b_{II} = 0$, and we pick the one with the smallest non-negative ballast mass. Note that it is preferable to solve for the force densities $t_{sI}/l_s$ and $t_{sII}/l_s$ (and $z_{crater}$) first, and then compute $l_s$; otherwise these four equations are non-linear.

The full reflector structure, anchored at the perimeter to the crater rim, and pre-tensioned by self-weight and ballast weights, has a full-rank stiffness matrix; that is, the structure is fully stiff and has no singular modes. The computation of the stiffness matrix is described below.

\subsection{Materials}

The tensioned cables are envisioned to be fabricated from pultruded tapes of unidirectional carbon fiber in a polymer matrix. Such tapes have low lengthwise coefficient of thermal expansion (CTE). Low CTE will be favorable for limiting thermal deflections as the structure, designed to operate in the relatively quiescent lunar night, transitions to the lunar day (though it will not be expected to operate in the lunar day). Previous work on starshade structures \cite{arya2021} has demonstrated the utility of such carbon fiber tapes as pre-tensioned structural members for a high-accuracy low-thermal-strain applications. For initial work, we assumed carbon fiber cables with volumetric density \SI{1600}{\kilo\gram\per\cubic\meter} and longitudinal modulus \SI{180}{\giga\pascal}. The interior cables have cross-section \SI{10}{\milli\meter} $\times$ \SI{0.2}{\milli\meter} and the support cables have cross-section \SI{20}{\milli\meter} $\times$ \SI{0.2}{\milli\meter}.

Following the design of previous mesh-based antenna reflectors, the mesh is assumed to be tricot-knit gold-coated molybdenum wires \cite{bassily2013}. The tricot-knitting means that the mesh is flexible and compliant, and is able to sustain high strains without plastic deformation or large edge tractions (which means that the hanging shape of the reflector is dictated by the tension cable network, and not the mesh). The gold coating provides electrical conductivity for RF reflectivity (and lubricity during knitting). The density of such mesh is measured in openings per inch (OPI); currently commercially available meshes range between 5 OPI (\SI{5.1}{\milli\meter} spacing between wires, \SI{12.5}{\gram\per\square\meter} areal density) to 30 OPI (\SI{0.9}{\milli\meter} spacing between wires, \SI{75}{\gram\per\square\meter} areal density) \cite{bassily2013}. For the present application with the shortest wavelength at $\lambda = \SI{6}{\meter}$, the mesh can be much sparser: roughly $\lambda/10 = \SI{600}{\milli\meter}$ spacing between wires, or 0.04 OPI. We do not expect such sparse meshes to be available, so we baseline a mesh at 1 OPI (\SI{25.4}{\milli\meter} between wires, \SI{2.5}{\gram\per\square\meter}), which is a factor of 5 reduction compared to the 5 OPI meshes currently available.

\subsection{Point Design}

\begin{figure}[hbt!]
\centering
\includegraphics[width=0.9\textwidth]{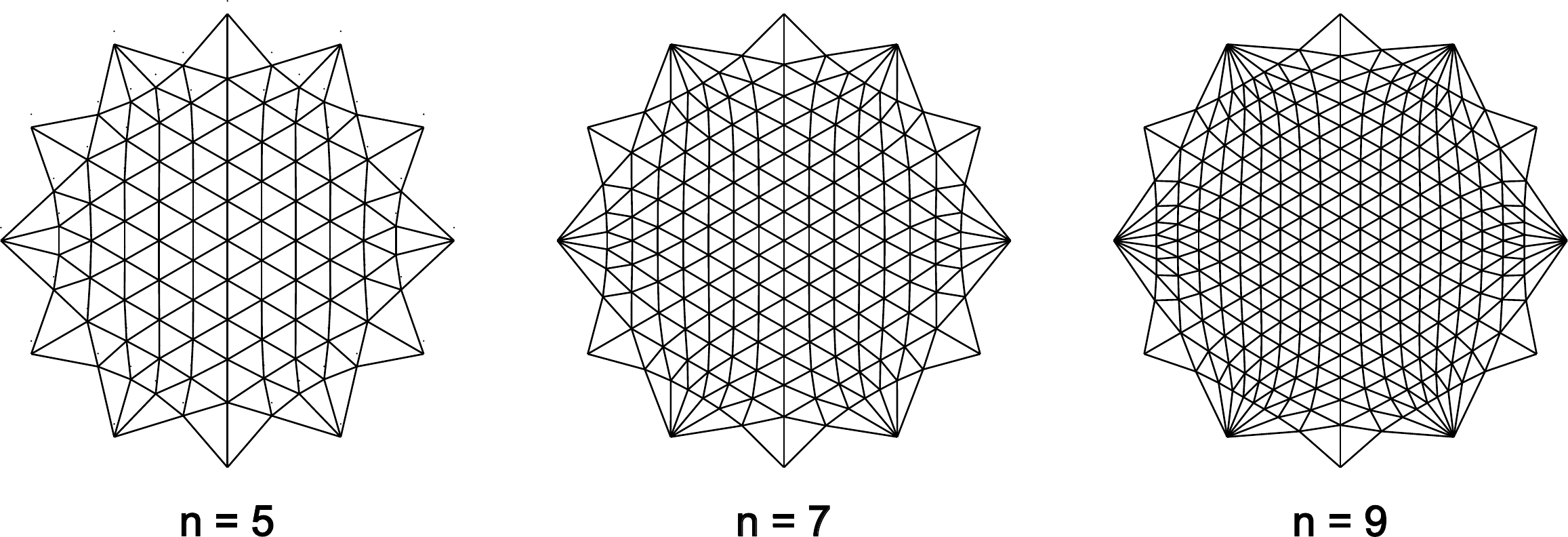}
\caption{Effect on $n$, the number of sub-divisions of a radial line into a triangular net.} \label{fig:n_effect}
\end{figure}

We consider designs with 6-fold rotational symmetry, and 12 anchor points. 6-fold symmetry results in roughly equilateral triangular facets. We study the effect of changing the number of triangular sub-divisions in the reflector net on the mass of the reflector. This is parameterized as $n$, the number of segments in a radial line along the $y$-axis, as shown in Figure \ref{fig:n_effect}.

\begin{figure}[hbt!]
\centering
\includegraphics[width=0.6\textwidth]{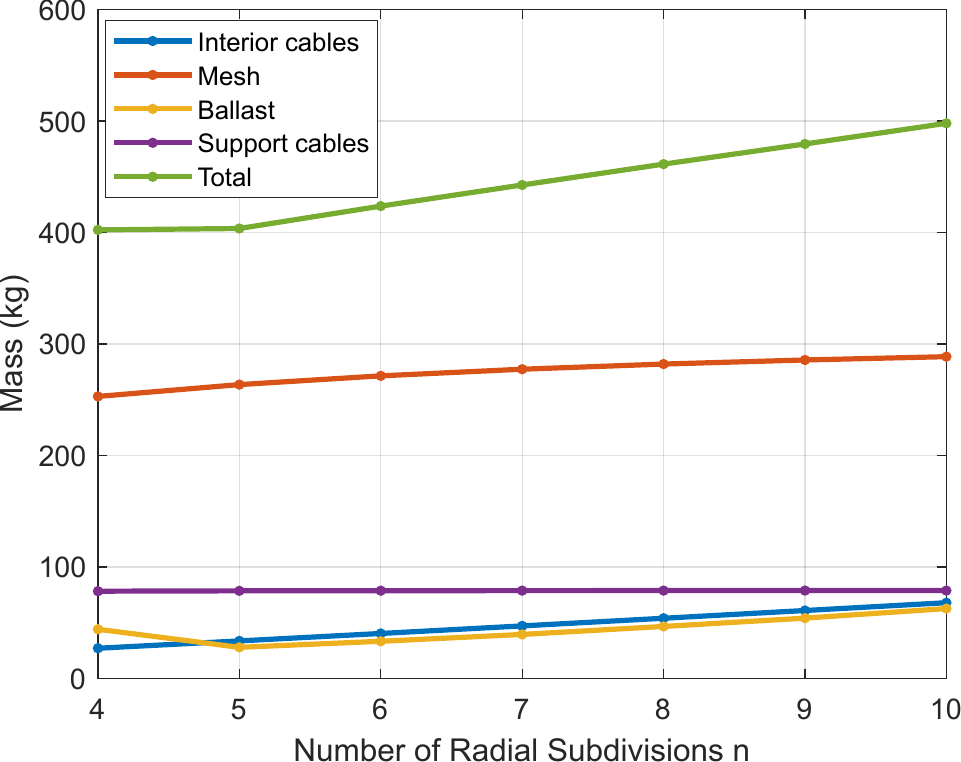}
\caption{Reflector mass as a function of $n$, the number of sub-divisions of a radial line.} \label{fig:mass_n}
\end{figure}

Figure \ref{fig:mass_n} shows the effect of varying mass on a \SI{350}{\meter}-diameter reflector, broken down in terms of the mass of the tension cables, the reflector mesh, and the ballast mass. As can be seen, total mass in the range of \SI{400}{\kilo\gram} to \SI{500}{\kilo\gram} are achievable for this diameter reflector.

\begin{figure}[hbt!]
\centering
\includegraphics[width=0.6\textwidth]{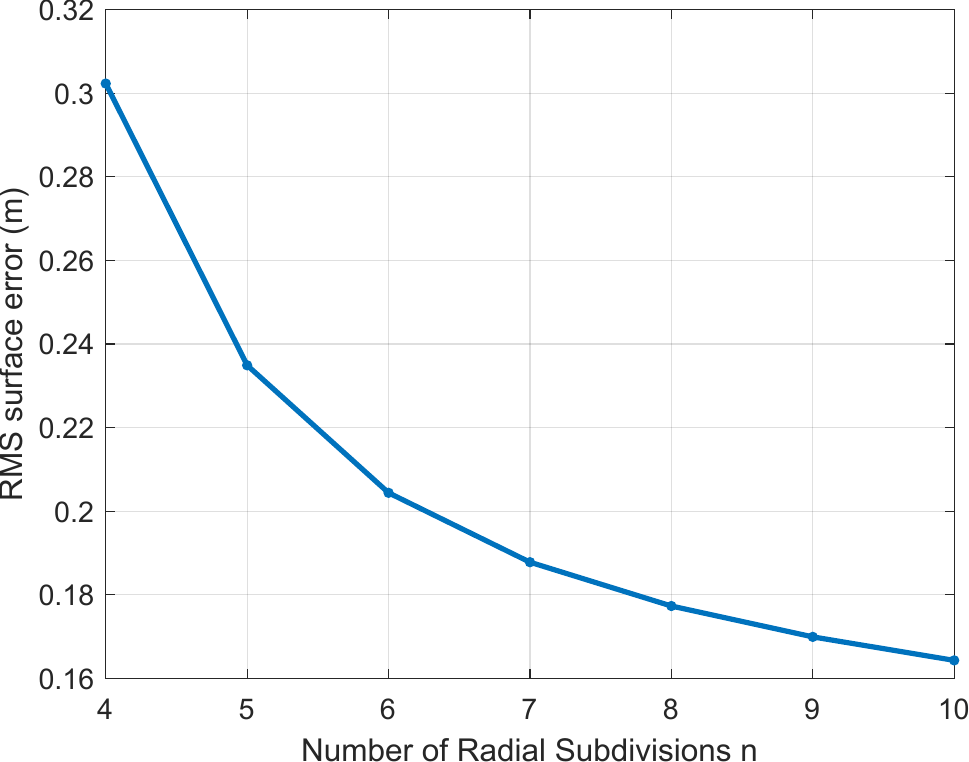}
\caption{Reflector RMS error as a function of $n$, the number of sub-divisions of a radial line.} \label{fig:rms_vs_n}
\end{figure}

Because of its faceted nature, even a perfectly built-and-deployed reflector of this nature has non-zero RMS surface error. Figure \ref{fig:rms_vs_n} shows how this as-built RMS surface error decreases as $n$, the number of subdivisions, is increased. As $n$ is increased, the triangular facets become smaller, and reflector better approximates a paraboloid.

As an acceptable compromise between decreasing RMS error with $n$ and increasing mass with $n$, we pick $n = 7$ for the particular point design. Higher $n$ may be chosen if the corresponding increase in mass can be sustained by the system-level design of LCRT. 

For a 6-fold symmetric reflector with 12 anchor points, $n = 7$, a focal ratio $f/D = 0.5$, reflector diameter \SI{350}{\meter} and crater diameter \SI{1.3}{\kilo\meter}, this design process results in a structure with a total height (from paraboloid apex to anchor node) of \SI{284}{\meter}, and a mass breakdown as shown in Table \ref{tab:mass}. The cables have large factor of safety (at least $58\times$) against failure in tension, assuming cable strength of \SI{1.12}{\giga\pascal} in tension.

\begin{table}[!h]
	\centering
	\begin{tabular}{lr}
    Component & Mass (kg) \\ \hline
    Mesh & 277.4 \\ 
    Support Cables & 78.8 \\
    Interior Cables & 47.1 \\    
    Interior Ballasts & 34.4 \\
    Fringe Node Ballasts & 10.1 \\ \hline \hline
    \textbf{Total} & 447.8
	\end{tabular}
	\caption{Point design mass}
	\label{tab:mass}
\end{table}

\subsection{Performance Analysis}

The primary performance metric for the reflector is the root-mean-square (RMS) surface error $e_{RMS}$, which is a scalar quantity. As shown in Equation \ref{eq:surface_rms}, $e_{RMS}^2$ is calculated by integrating the square of the deviation of reflector from an ideal paraboloidal surface over the area of the reflector, and then normalizing by the area $A$ of the reflector.
\begin{align}
e_{RMS}^2 & = \frac{1}{A} \iint \left( z_{reflector} - z_{ideal} \right)^2 \mathrm{d}A \label{eq:surface_rms}
\end{align}

We compute the RMS surface error $e_{RMS}$ of the reflector due to a variety of sources, over the lifetime of the reflector. Table \ref{tab:shape_errors} lists the computed errors due to individual sources, and the root-sum-square (RSS, or quadrature sum) of all computed errors. Since individual error sources are random and uncorrelated, quadrature summing the resulting RMS errors is proper. The total predicted RMS shape error is \SI{0.591}{\meter}; this meets a preliminary surface error requirement of $\lambda/10$ at the shortest wavelength, or \SI{0.64}{\meter}.

\begin{table}[!h]
	\centering
	\begin{tabular}{llr}
    Source & & RMS error \\ \hline
    \textbf{As-Designed} & & \\
    & Faceting & \SI{0.187}{\meter} \\
    & Cable Sag & \SI{0.038}{\meter} \\
    & Mesh Distortion & - \\ \hline
    \textbf{Manufacturing} & & \\
    & Cable Length Errors & \SI{0.220}{\meter} \\
    & Mass Distribution Error & \SI{0.002}{\meter} \\ 
    & Packaging, Storage & - \\ \hline
    \textbf{Deployment} & & \\
    & Anchor Position Errors & \SI{0.511}{\meter} \\
    & Cable Failure & - \\ \hline
    \textbf{Environmental} & & \\
    & Thermoelastic & \SI{0.069}{\meter} \\
    & Aging & - \\
    & Dynamic Loads & - \\ \hline \hline
    \textbf{RSS Total} & & \SI{0.591}{\meter}
	\end{tabular}
	\caption{Reflector shape errors}
	\label{tab:shape_errors}
\end{table}

We detail below how these surface error contributions were calculated. For many of the error sources, this is a straightforward calculation. For others, we employ a Monte Carlo method to compute sensitivity to random errors. Given schedule constraints, we did not evaluate the RMS errors due to several sources that were expected to be relatively small.

\subsubsection{Computation of RMS Surface Error}

Given the large number of evaluations of the RMS surface error $e_{RMS}$ of the reflector, it was advantageous to implement a fast method to compute the integral in Equation \ref{eq:surface_rms}. Numerical quadrature methods for evaluating double integrals provided with commercial software (e.g., MATLAB's \texttt{quad2d} \cite{shampine2008}) work fastest on rectangular domains, whereas the present integral is evaluated over a number of triangular faces. To develop a fast method for evaluating $e_{RMS}$, numerical quadrature formulae for triangular domains were adopted. Specifically, a seven-point integration method \cite{zienkiewicz2005} was used:
\begin{align}
I & = \iint_{T} f(x, y) \mathrm{d}x \mathrm{d}y \approx A_{T} \sum_{i=1}^{7} g_i f(x_i, y_i) \label{eq:numerical_quad}
\end{align}
where $I$ is the exact integral of $f(x,y)$ over a triangular domain $T$, and the numerical approximation is the weighted sum with weights $g_i$ of the function evaluated at specific points $(x_i, y_i)$ within the triangle $T$. $A_T = \iint_T \mathrm{d}x \mathrm{d}y$ is the area of the triangular domain $T$. The location of points $(x_i, y_i)$ relative to the vertices of the triangle and associated weights $g_i$ are taken from \cite{zienkiewicz2005}. This method is exact for polynomials $f$ of order 5; in the present case, the integrand in Equation \ref{eq:surface_rms} has polynomial order 4. So, it is expected that this method will be exact.

The integral in Equation \ref{eq:surface_rms} is sub-divided into integrals over triangular domains $T_j$ defined by the triangular faces. There are $n_T$ triangular faces. Within each triangular domain, the numerical approximation from Equation \ref{eq:numerical_quad} is used to evaluate $e_{RMS}$:
\begin{align}
e_{RMS}^2 & = \frac{1}{A} \iint \left( z_{reflector} - z_{ideal} \right)^2 \mathrm{d}A \\
& = \frac{1}{A} \sum_{j}^{n_T} \iint_{T_j} \left( z_{reflector} - z_{ideal} \right)^2 \mathrm{d}A \\
& \approx \frac{1}{A} \sum_{j}^{n_T} A_{T_j} \sum_{i = 1}^{7} g_i \left[ z_{ij} - \left\{ c_2 \left( x_{ij}^2 + y_{ij}^2 \right) + c_0 \right\} \right]^2 \label{eq:rms_error_quad}
\end{align}
where the evaluation points $(x_{ij}, y_{ij}, z_{ij})$ are located on the planar triangular faces $T_j$ of the reflector and placed relative to the vertices of the triangle relative according to \cite{zienkiewicz2005}, and $c_2, c_0$ are the constants that define the ideal paraboloid shape.

The evaluation points $(x_{ij}, y_{ij}, z_{ij})$ are located relative to the vertices $\mathbf{p}_{1j}, \mathbf{p}_{2j}, \mathbf{p}_{3j} \in \mathbb{R}^3$ of the triangle $T_j$ according to the following equation:
\begin{align}
 (x_{ij}, y_{ij}, z_{ij}) & = a_{i1} \mathbf{p}_{1j} + a_{i2} \mathbf{p}_{2j} + a_{i3} \mathbf{p}_{3j}
\end{align}
where the constants $a_{i1}, a_{i2}, a_{i3}$ and the associated weights $g_i$ are given in Table \ref{tab:numerical_integration_constants}; \cite{zienkiewicz2005} lists these constants with more decimal places. Note that linear interpolation between the vertices is used in the equation above to compute $z_{ij}$ since the reflector is taken to be planar within each face.

\begin{table}[!h]
	\centering
	\begin{tabular}{ccc|c}
	$a_{i1}$ & $a_{i2}$ & $a_{i3}$ & $g_i$ \\ \hline
	1/3 & 1/3 & 1/3 & 0.225 \\ \hline
	0.060 & 0.470 & 0.470 & 0.132 \\
	0.470 & 0.060 & 0.470 & 0.132 \\
	0.470 & 0.470 & 0.060 & 0.132 \\ \hline
	0.797 & 0.101 & 0.101 & 0.126 \\
	0.101 & 0.797 & 0.101 & 0.126 \\
	0.101 & 0.101 & 0.797 & 0.126
	\end{tabular}
	\caption{Numerical integration constants for triangular domains \cite{zienkiewicz2005}}
	\label{tab:numerical_integration_constants}
\end{table}

A beneficial side-effect of this method of computing the RMS surface error is that the best-fit paraboloid with constants $c^*_2, c^*_0$ that minimizes the RMS surface error can be straightforwardly computed. Equation \ref{eq:rms_error_quad} can be written in linear algebraic form:
\begin{align}
e_{RMS} & = \frac{1}{\sqrt{A}} \left\lVert \begin{bmatrix} \left( A_{T_j}g_i \right)^\frac{1}{2}z_{ij} \end{bmatrix} - \begin{bmatrix} \left( A_{T_j}g_i \right)^\frac{1}{2} \left( x_{ij}^2 + y_{ij}^2 \right) & \left( A_{T_j}g_i \right)^\frac{1}{2} \end{bmatrix} \begin{bmatrix} c_2 \\ c_0 \end{bmatrix} \right\rVert \\
& = \frac{1}{\sqrt{A}} \left\lVert \mathbf{X} - \mathbf{M}\mathbf{c} \right\rVert
\end{align}
where $\lVert \cdot \rVert$ is the Euclidean norm, $\mathbf{X}$ is a $7 n_T \times 1$ column matrix, $\mathbf{M}$ is a $7 n_T \times 2$ matrix, and $\mathbf{c} = \left[c_2, c_0\right]^T$. From this, it is well-known that $\mathbf{c}^*$ minimizes the norm $\left\lVert \mathbf{X} - \mathbf{M}\mathbf{c} \right\rVert$ over any possible $\mathbf{c}$:
\begin{align}
\mathbf{c}^* & = \mathbf{M}^+\mathbf{X}
\end{align}
where $(\cdot)^+$ is the Moore-Penrose inverse, and $\mathbf{c}^* = [c^*_2, c^*_0]^T$. \cite{tibert2002} uses a similar method to compute the best-fit paraboloid, but uses weights $g_i = 1$ throughout.

For many error sources, it is reasonable to compute the RMS error relative to a best-fit paraboloid, since changing $c_2, c_0$ has the effect of translating the focal point of the reflector along the $z$-axis. We anticipate being able to move the RF receiver in this manner to compensate for many of these error sources.

\subsubsection{As-Designed Shape Error}

We expect \SI{0.187}{\meter} RMS error from the as-designed faceted reflector with $n = 7$; see Figure \ref{fig:rms_vs_n}.

We further expect \SI{0.038}{\meter} RMS error from the deviation of the as-assumed straight cables. In reality, the tensioned cables will hang roughly as catenaries in the lunar gravity environment. To estimate the magnitude of this effect on the RMS error of the reflector, we computed the maximum catenary deflection of a horizontal tensioned cable whose length is the mean length $\overline{l}$ of all cables in the reflector, and whose tension is the mean tension $\overline{t}$ of all cables:
\begin{align}
d_{catenary} & = \frac{\overline{t}}{\mu g}\left( 1 - \cosh{\frac{\overline{l}\mu g}{2\overline{t}}} \right)
\end{align}
where $\mu$ is the linear density of the cable, and $g = \SI{1.62}{\meter\per\square\second}$ is the acceleration due to gravity on the lunar surface.

We use $d_{catenary}$ as an upper bound for the RMS error of the as-designed reflector due to gravity sag.

Note that we expect that the mesh in each triangular facet will sag due to gravity, as well, and thus deviate from flat. This deviation will depend on the tension in the mesh, and its determination is left for future work.

\subsubsection{Cable Length Errors} \label{sec:cable_length_errors}

The manufactured cable lengths will deviate from the ideal as-desiged cable lengths. To estimate the effect of such deviation on the surface RMS, we use the following method.

Treating the deployed reflector as a pin-jointed truss, the compatibility matrix $\mathbf{B}$ relates the nodal deflections $\mathbf{d}$ to the bar extensions $\mathbf{e}$ \cite{guest2006}:
\begin{align}
\mathbf{B}\mathbf{d} & = \mathbf{e}
\end{align}
It can be shown from energy arguments that the compatibility matrix is the transpose of the equilibrium matrix: $\mathbf{B} = \mathbf{A}^T$. Thus, given a set of cable length errors $\mathbf{e}$, the set of nodal deflections that result in such cable length errors (in a least squares way) is $\tilde{\mathbf{B}}^+\mathbf{e}$. Here, the trimmed compatibility matrix $\tilde{\mathbf{B}}$ is used; this has columns that correspond to the fixed anchor node deflections removed, since it is assumed that the anchor nodes do not deflect.

\begin{figure}[hbt!]
\centering
\includegraphics[width=0.6\textwidth]{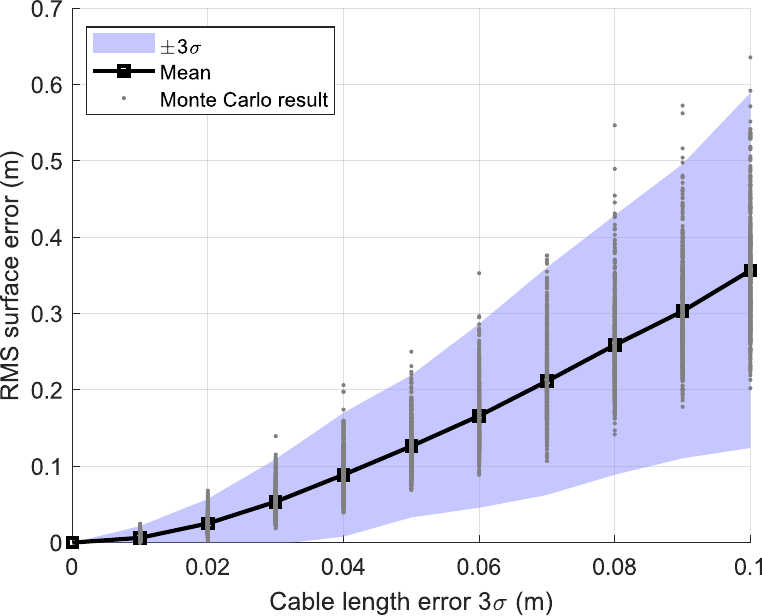}
\caption{Reflector RMS error as a function of cable length error.} \label{fig:rms_vs_cable_length_error}
\end{figure}

Figure \ref{fig:rms_vs_cable_length_error} shows the effect of random cable length errors on the surface RMS of the reflector. A Monte Carlo method was used to generate this plot; for each value of $3\sigma$ cable length error, a random Gaussian distribution of sets of cable length errors was generated, and for each set of cable length errors, the surface RMS error (relative to the best-fit paraboloid) was calculated. Based on the distribution of surface RMS errors for each value of $3\sigma$ cable length error, the mean and $3\sigma$ RMS error values were calculated, and are plotted.

We assume that the cables can be made with length error $3\sigma = \SI{0.050}{\meter}$, which is well within current metrology approaches for cable lengths of $\sim\SI{30}{\meter}$. The corresponding $3\sigma$ RMS error is \SI{0.220}{\meter}.

\subsubsection{Self-Weight Errors}

The weight distribution of the manufactured reflector will deviate from the as-designed ideal. To estimate the effect of such deviations on the surface RMS, the following method is employed.

The stiffness matrix of the deployed reflector is calculated using a pre-tensioned pin-jointed truss model of the reflector and the method specified in \cite{guest2006}. The full stiffness matrix $\mathbf{K} \in \mathbb{R}^{3j \times 3j}$ of deployed reflector relates the nodal deflections $\mathbf{d} \in \mathbb{R}^{3j \times 1}$ to the externally applied nodal forces $\mathbf{f} \in \mathbb{R}^{3j \times 1}$:
\begin{align}
\mathbf{K}\mathbf{d} & = \mathbf{f} \\
\mathbf{K} & = \mathbf{A}\left( \mathbf{G} - \hat{\mathbf{T}} \right)\mathbf{A}^T + \mathbf{S}
\end{align}
where $\mathbf{A}$ is the equilibrium matrix, $\mathbf{G}$ is a diagonal matrix of bar stiffnesses, $\hat{\mathbf{T}}$ is a diagonal matrix of force densities, and $\mathbf{S}$ is the stress matrix. See \cite{guest2006} for additional details about the computation of these matrices. Note that $\hat{\mathbf{T}}$ and $\mathbf{S}$ both depend on the pre-stress present in the reflector, and so this method of computing stiffness accounts for the contribution from pre-stress.

\begin{figure}[hbt!]
\centering
\includegraphics[width=0.6\textwidth]{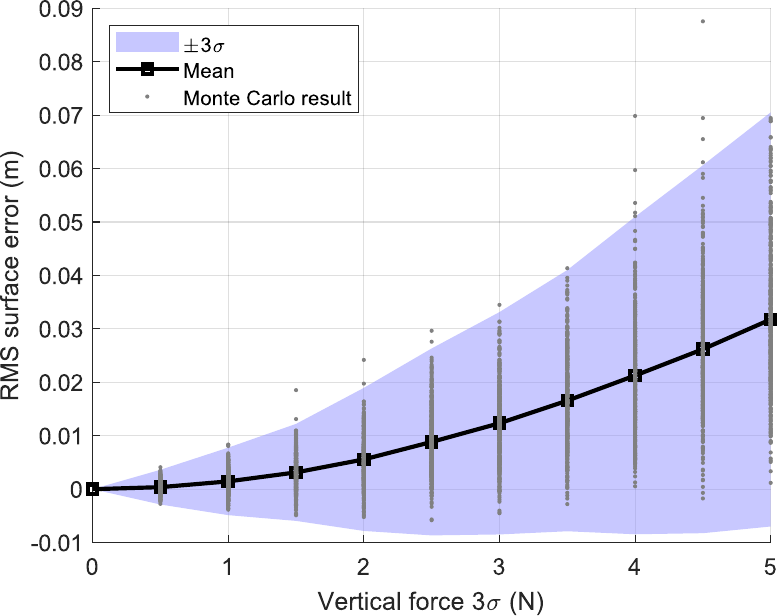}
\caption{Reflector RMS error as a function of self-weight error.} \label{fig:rms_vs_vertical_force}
\end{figure}

The stiffness matrix is used to evaluate nodal deflections given random vertical forces applied due to deviations in the self-weight (including ballast weights) of the reflector. This study is conducted using a Monte Carlo method, with random Gaussian distributions of vertical forces being generated with set $3\sigma$ values, and the resulting mean and $3\sigma$ reflector RMS error (relative to the best-fit paraboloid) distributions being extracted. The results of this study are shown in Figure \ref{fig:rms_vs_vertical_force}.

For the present study, we assume that the $3\sigma$ vertical force error is \SI{0.3}{\newton}, which is 10\% of the mean vertical force applied at the nodes. This results in a $3\sigma$ RMS error of \SI{0.002}{\meter}.

\subsubsection{Anchor Position Errors}

It is desired to determine, given the deflections of the anchor nodes, the resulting change in surface error of the reflector. There are $a$ anchor nodes. Consider a set of deflection modes of the anchor nodes: $\mathbf{v}_0 \in \mathbb{R}^{3j \times a}$. Each column of $\mathbf{v}_0$ represents the unit deflection of a single anchor node in, for example, the radial direction. (A similar process is adopted for anchor deflections in the tangential and $z$ directions.) Non-unit anchor node deflections can be described by $\mathbf{v}_0\mathbf{q}_0$ where the components of $\mathbf{q}_0 \in \mathbb{R}^{a \times 1}$ are the $a$ generalized variables that represent the magnitude of the each mode. The nodal deflections of the remainder of the $j - a$ non-anchor nodes can be similarly written as a linear combination of $3(j - a)$ modes, with each mode a unit deflection along a Cartesian coordinate, and $3(j - a)$ generalized variables: $\mathbf{v_1}\mathbf{q_1}$. Here, $\mathbf{v}_1 \in \mathbb{R}^{3j \times 3(j - a)}$ and $\mathbf{q}_1 \in \mathbb{R}^{3(j - a) \times 1}$. Thus, we write the deflections $\mathbf{d}$ of all nodes as the following sum:
\begin{align}
\mathbf{d} & = \mathbf{v}_0\mathbf{q}_0 + \mathbf{v}_1\mathbf{q}_1
\end{align}
Note that the mode shapes $\mathbf{v}_0$ and $\mathbf{v}_1$ are known \emph{a priori}, and the problem is to find $\mathbf{q}_1$ given $\mathbf{q}_0$.

Since the deflections at the anchor nodes are being prescribed, it is assumed the necessary external forces are being provided that enforce these prescribed deflections. Thus, the rows in the matrix equation $\mathbf{K}\mathbf{d} = \mathbf{f}$ that correspond to the $3a$ equations that correspond to the external forces at the anchor nodes can be removed. This yields a trimmed stiffness matrix $\tilde{\mathbf{K}} \in \mathbb{R}^{3(j - a) \times 3j}$ and a trimmed force vector $\tilde{\mathbf{f}} \in \mathbb{R}^{3(j - a) \times 1}$, and allows for the problem to be solved as follows:
\begin{align}
\tilde{\mathbf{K}}\mathbf{d} & = \tilde{\mathbf{f}} \\
\Rightarrow \tilde{\mathbf{K}}\left( \mathbf{v}_0\mathbf{q}_0 + \mathbf{v}_1\mathbf{q}_1 \right) & = \tilde{\mathbf{f}} \\
\Rightarrow \mathbf{q}_1 & = \left( \tilde{\mathbf{K}}\mathbf{v}_1 \right)^{-1} \left( \tilde{\mathbf{f}} - \tilde{\mathbf{K}}\mathbf{v}_0\mathbf{q}_0 \right)
\end{align}
This method assumes that the matrix $\tilde{\mathbf{K}}\mathbf{v}_1$ with size $3(j-a) \times 3(j-a)$ is invertible. $\tilde{\mathbf{f}}$ represents the external loading from self-weight at each node.

\begin{figure}
	\centering
	\subfloat[]{\includegraphics[width=0.5\linewidth]{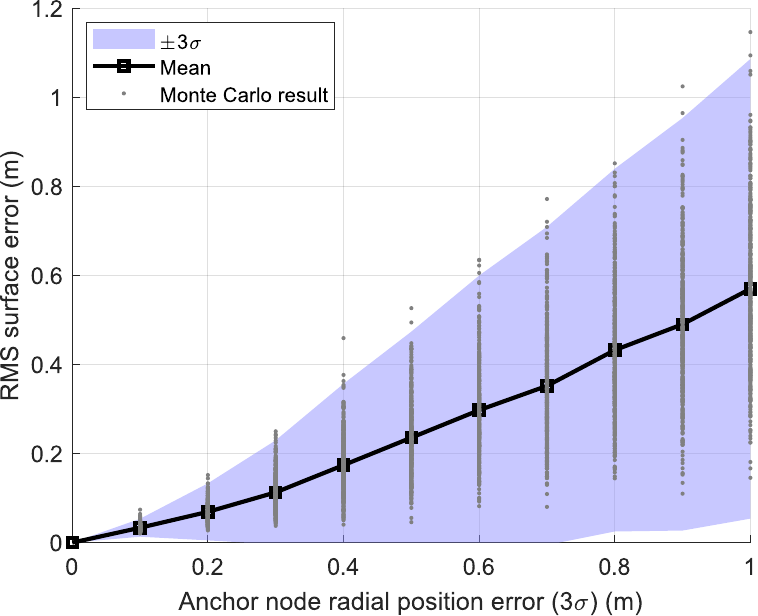}\label{fig:rms_vs_anchor_radial}} \\
	\subfloat[]{\includegraphics[width=0.5\linewidth]{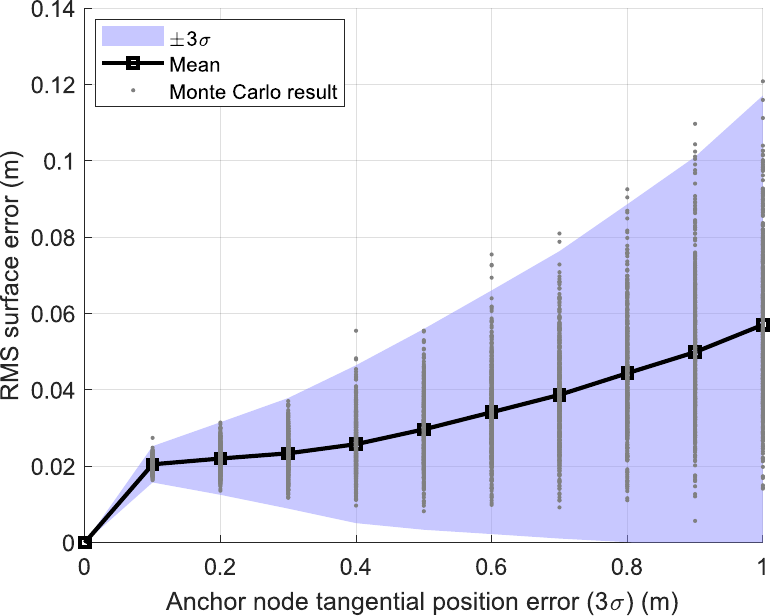}\label{fig:rms_vs_anchor_tangential}} \\
    \subfloat[]{\includegraphics[width=0.5\linewidth]{images/rms_error_node_position_tangential.pdf}\label{fig:rms_vs_anchor_z}}
	\caption{RMS error due to anchor position errors.}
	\label{fig:rms_vs_anchor}
\end{figure}

Figure \ref{fig:rms_vs_anchor} presents the results of a Monte Carlo study that uses the method above to evaluate the RMS surface error that arises from random deviations in the radial, tangential, and $z$ components of the anchor positions. For the present work, we assume that $3\sigma$ anchor position errors of \SI{0.5}{\meter} in all axes are achievable; this results in $3\sigma$ RMS errors of \SI{0.474}{\meter} due to the radial component, \SI{0.056}{\meter} due to the tangential component, and \SI{0.182}{\meter} due to the $z$-component. A root-sum-square of these errors results in a total $3\sigma$ RMS surface error of \SI{0.511}{\meter} due to anchor position errors.

To achieve anchor position errors of $3\sigma$ \SI{0.5}{\meter} in all axes will likely require some active adjustment of the connection between the anchors dug into the regolith and the support cables that hold up the reflector. This could be achieved with motorized pulleys, for example. However, the exact design of such a mechanism represents a future challenge.

In computing these RMS surface errors due to anchor position errors, we assume that the RF receiver can be re-positioned after reflector deployment to account for the change in focal point from the as-designed ideal. As such, these RMS errors are computed as the difference between the deformed reflector shape and a best-fit paraboloid.

\subsubsection{Thermoelastic Distortion Errors}

Assuming a worst-case CTE of \SI{5e-6}{\per\celsius} for the tensioned cables, and a worst-case uniform temperature change of \SI{20}{\celsius} during a lunar night, the resulting cable thermal strains can be calculated, and so can the cable extensions. Using the method  defined in Section \ref{sec:cable_length_errors} of translating cable extensions to nodal deflections, the nodal deflections due to thermoelastic cable extensions can be calculated, as can the resulting RMS surface error. For the particular point design under study, this yields a RMS surface error due to thermoelastic deformation of \SI{0.069}{\meter}. Note that we assume that the feed does \emph{not} translate to compensate for thermoelastic deformations; that is, the reported RMS error is relative to the as-designed paraboloidal surface, and not a best-fit one.

Further note that the telescope is not expected to be operational during the lunar day, and so for the purposes of calculated RMS surface error, we use a small temperature change of \SI{20}{\celsius}. Between lunar night and day, the temperature of the reflector may change as much as \SI{300}{\celsius}. This larger temperature change yields a deflection of \SI{3.1}{\meter} at the apex of the paraboloidal reflector. While this level of deflection would be unsuitable for science measurements (and science measurements are paused during lunar day regardless), the deflection is not so large as to cause the reflector to lay on the floor of the crater during the day.

\section{Subscale Reflector Model} \label{sec:reflector_model}

\begin{figure}[!h]
	\centering
	\subfloat[Test article]{\includegraphics[height=0.35\linewidth]{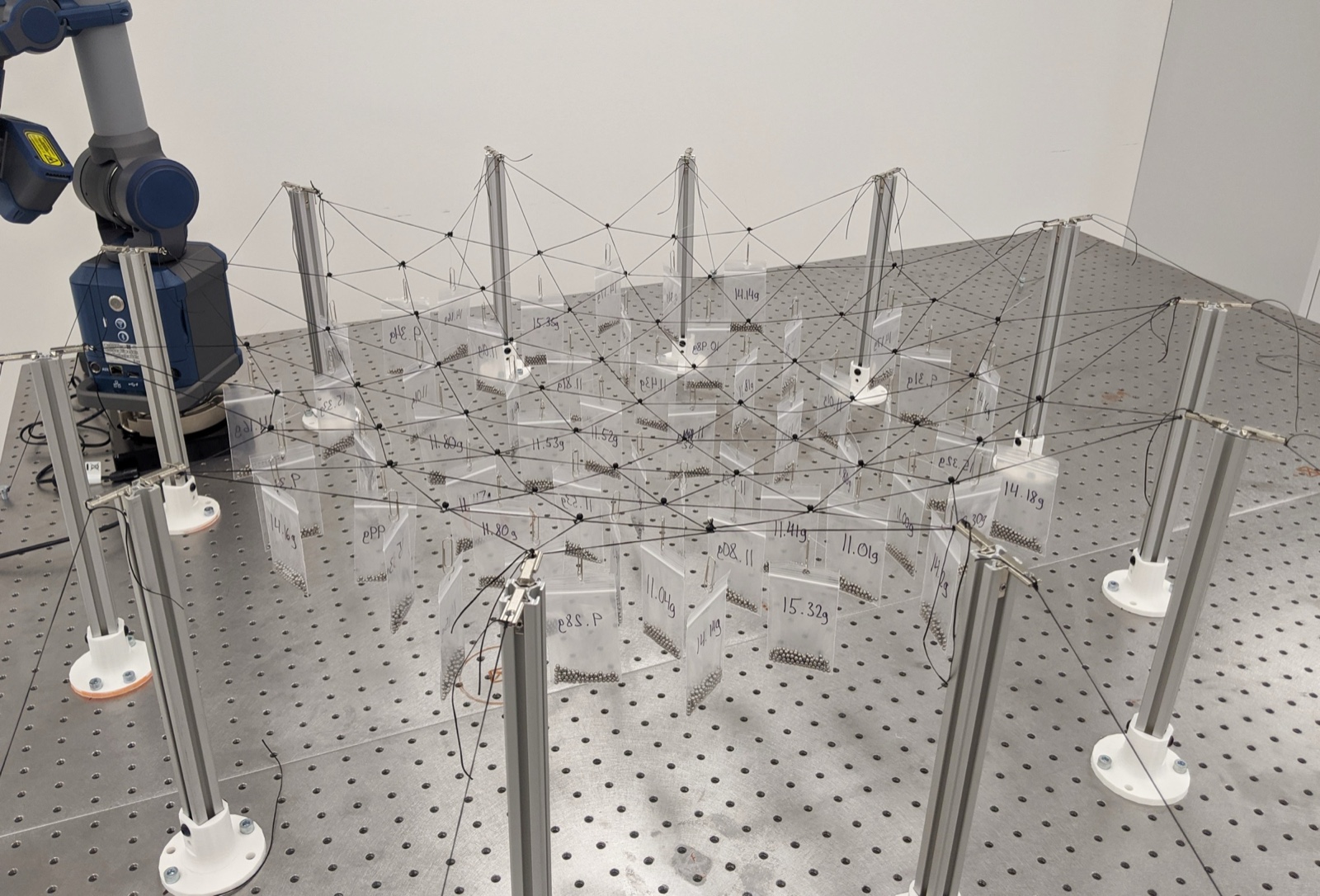}\label{fig:test_article}} \qquad
	\subfloat[Fabrication tool]{\includegraphics[height=0.35\linewidth]{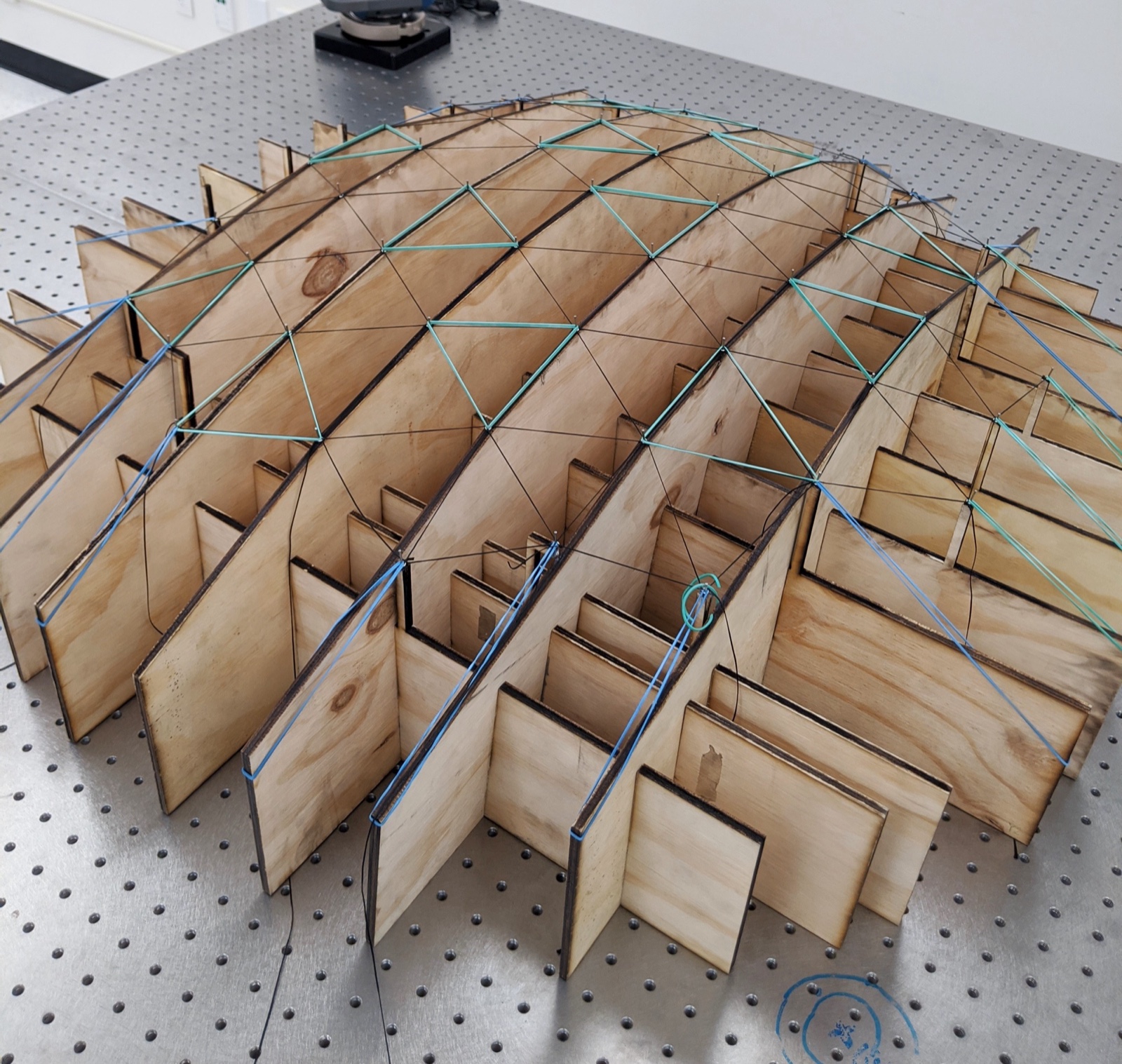}\label{fig:test_article_tool}}
	\caption{Subscale reflector test article.}
	\label{fig:test_article_ab}
\end{figure}

To validate the reflector structural design process, especially the form-finding process described in Section \ref{sec:form_finding}, a sub-scale model was constructed and its shape measured. This model, illustrated in Figure \ref{fig:test_article}, has 6-fold symmetry, $n = 4$, a focal ratio of 0.5, and a designed diameter of \SI{0.914}{\meter}. Note that the support cables were not implemented in this model, and neither was the RF-reflective mesh. The model was anchored to 12 aluminum extrusions bolted to a table.

The model consists of waxed braided polyester cord knotted to \SI{4}{\milli\meter}-diameter metallic jewellery jump rings. To construct the model, a tool was designed and fabricated, see Figure \ref{fig:test_article_tool}. This tool was made using laser-cut plywood boards ($\sim\SI{6.35}{\milli\meter}$ thickness). Wire brads were nailed into the boards marked the node locations. For construction, the \SI{4}{\milli\meter} jump rings were slid onto the wire brads, and the polyester cords were knotted to the jump rings. Rubber bands were used to hold the jump rings against the plywood boards during the fabrication process.

Measured weights (stainless steel balls in plastic bags) were attached to the nodes. The masses of these weights ranged from \SI{9.4}{\gram} to \SI{15.4}{\gram}, and were designed to produce cable tensions between \SI{0.28}{\newton} to \SI{0.79}{\newton}. The weights were hung from nodes using monofilament line, which passed through (with a stopping knot on the top end) $\sim$\SI{4.5}{\milli\meter}-diameter glass craft beads that rested on top of the jump rings. These beads serve dual purpose: they hold the weights, and they serve as metrology targets for the measurement of the as-constructed shape of the model.

\begin{figure}[hbt!]
\centering
\includegraphics[width=0.6\textwidth]{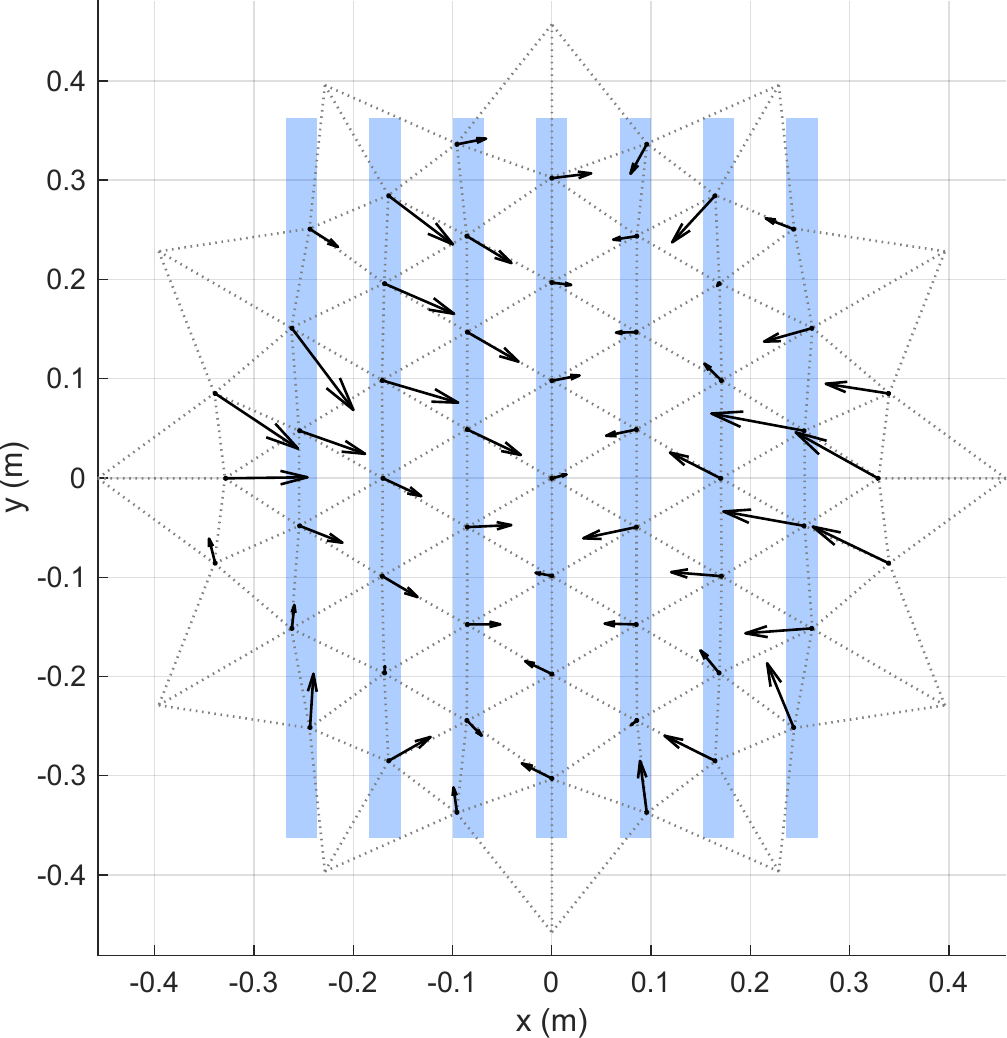}
\caption{Measured test article error. The arrows indicate the magnitude and direction of the deviation between the measured and the designed. The arrow lengths are uniformly scaled up for clarity; the largest error magnitude is 9.7 millimeter. The blue rectangles represent the orientation of the plywood boards that directly supported the net during construction.} \label{fig:test_article_error}
\end{figure}

The shape of the model was measured using a FaroArm (\SI{2.5}{\meter} Quantum E MAX) with a laser-line scanner (FAROBlu xR). The laser-line scanner was used to measure (without contact) a point cloud on the surface of all the beads. According to the product brochure, this measurement has a maximum permissible error of \SI{48}{\micro\meter}. Individual spheres were fit to each bead surface. The measured location of the centers of these spheres were compared to the as-designed location of these spheres; the as-designed location of the sphere center is not exactly at node, but displaced normal to the parabolic surface by the known radius of the bead. The measured locations are compared to the designed locations in Figure \ref{fig:test_article_error}.

The maximum measured error magnitude was \SI{9.7}{\milli\meter}, with a mean of \SI{4.2}{\milli\meter}. Note that the error directions are largely radially inwards and roughly orthogonal to the orientation of the plywood boards that directly supported the net in the fabrication tool. We hypothesize that a large portion of the manufacturing error is due to the compliance of these plywood boards in fabrication tool. These boards are able to flex at the millimeter scale out-of-plane; however, they are quite stiff in-plane, and so the error components are more-or-less orthogonal to these boards.

\section{Packaging Concepts} \label{sec:packaging}

We considered two conceptual methods for packaging the reflector: origami-inspired spiral wrapping \cite{zirbel2013}, and star-folding-and-coiling \cite{arya2016_1, arya2016_2}.

\begin{figure}
	\centering
	\subfloat[Fold pattern]{\includegraphics[height=0.35\linewidth]{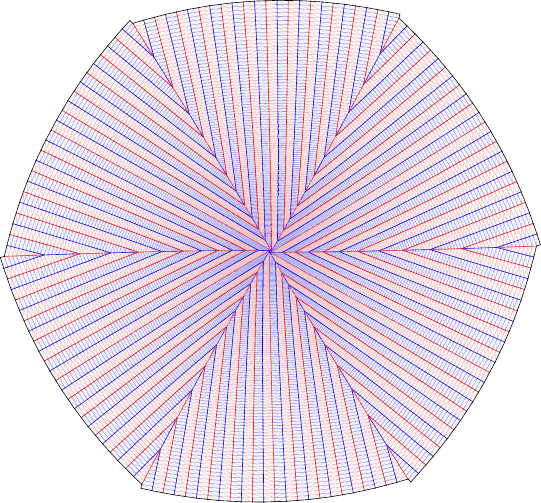}\label{fig:flasher_pattern}} \qquad
	\subfloat[Stowed format]{\includegraphics[height=0.35\linewidth]{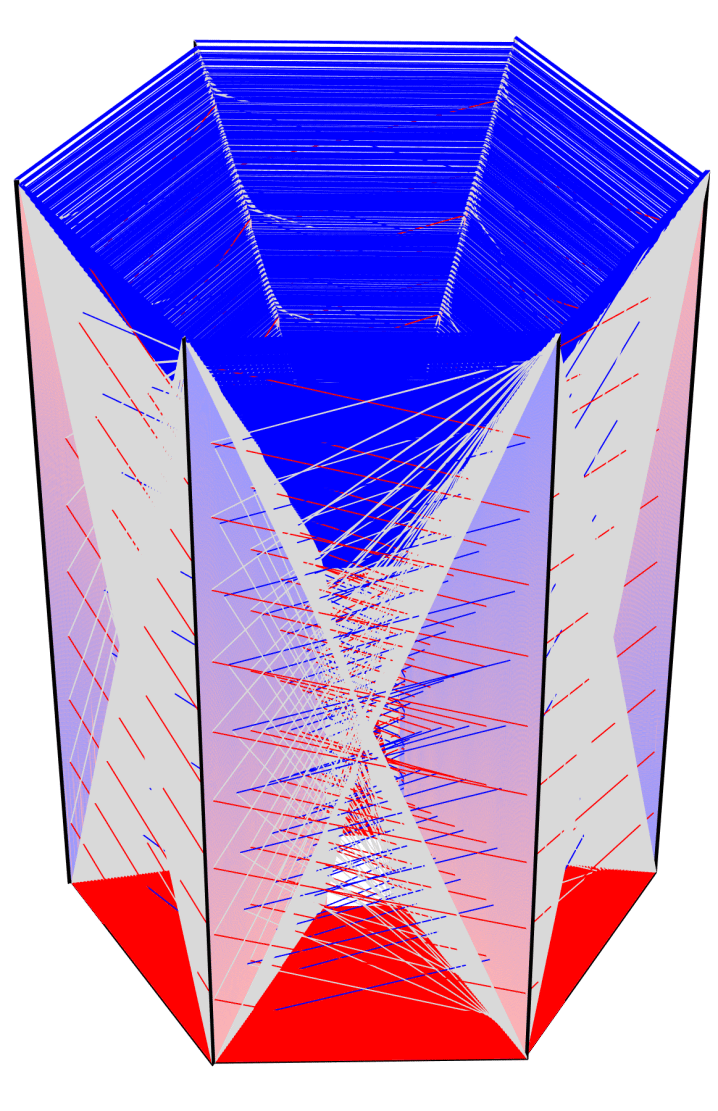}\label{fig:flasher_pattern_stowed}}
	\caption{Origami-inspired spiral wrapping pattern.}
	\label{fig:flasher_pattern_ab}
\end{figure}

Figure \ref{fig:flasher_pattern_ab} shows a conceptual origami spiral wrapping fold pattern that could be used to stow this structure. This pattern was generated using Robert Lang's publicly available Mathematica code \cite{langMathematica}, with parameters $r = 12, h = 10, m = 6, dr = 0.002$. This pattern has \SI{350}{\meter} deployed diameter. When stowed, see Figure \ref{fig:flasher_pattern_stowed}, the fold pattern has \SI{5.39}{\meter} stowed diameter, \SI{7.32}{\meter} stowed height, with \SI{1.4}{\milli\meter} spacing between wraps. This is compatible with the envisioned thickness of the reflector, and with stowage onboard current and future launch vehicles.

\begin{figure}
	\centering
	\subfloat[]{\includegraphics[width=0.6\linewidth]{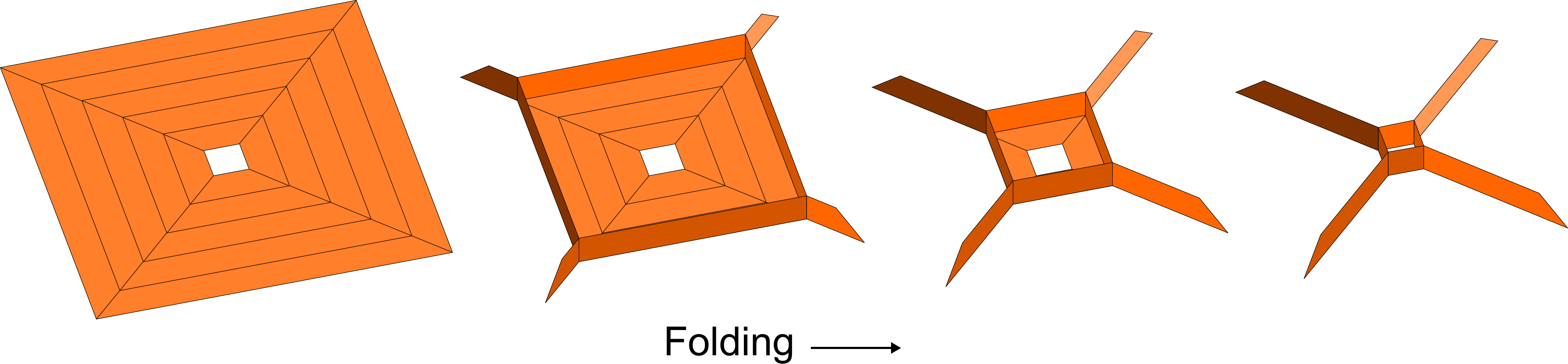}\label{fig:slip_star_a}} \\
	\subfloat[]{\includegraphics[width=0.6\linewidth]{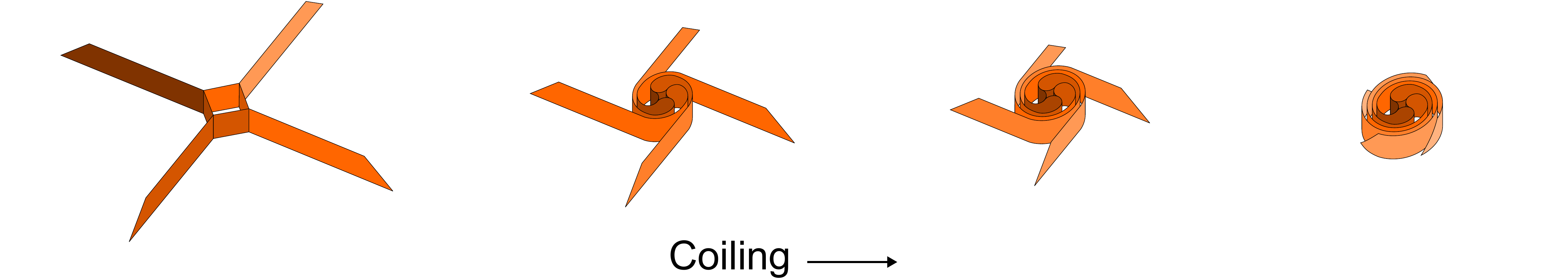}\label{fig:slip_star_b}}
	\caption{Star folding and coiling packaging concept.}
	\label{fig:slip_star}
\end{figure}

\begin{figure}
	\centering
	\subfloat[Fold pattern]{\includegraphics[height=0.35\linewidth]{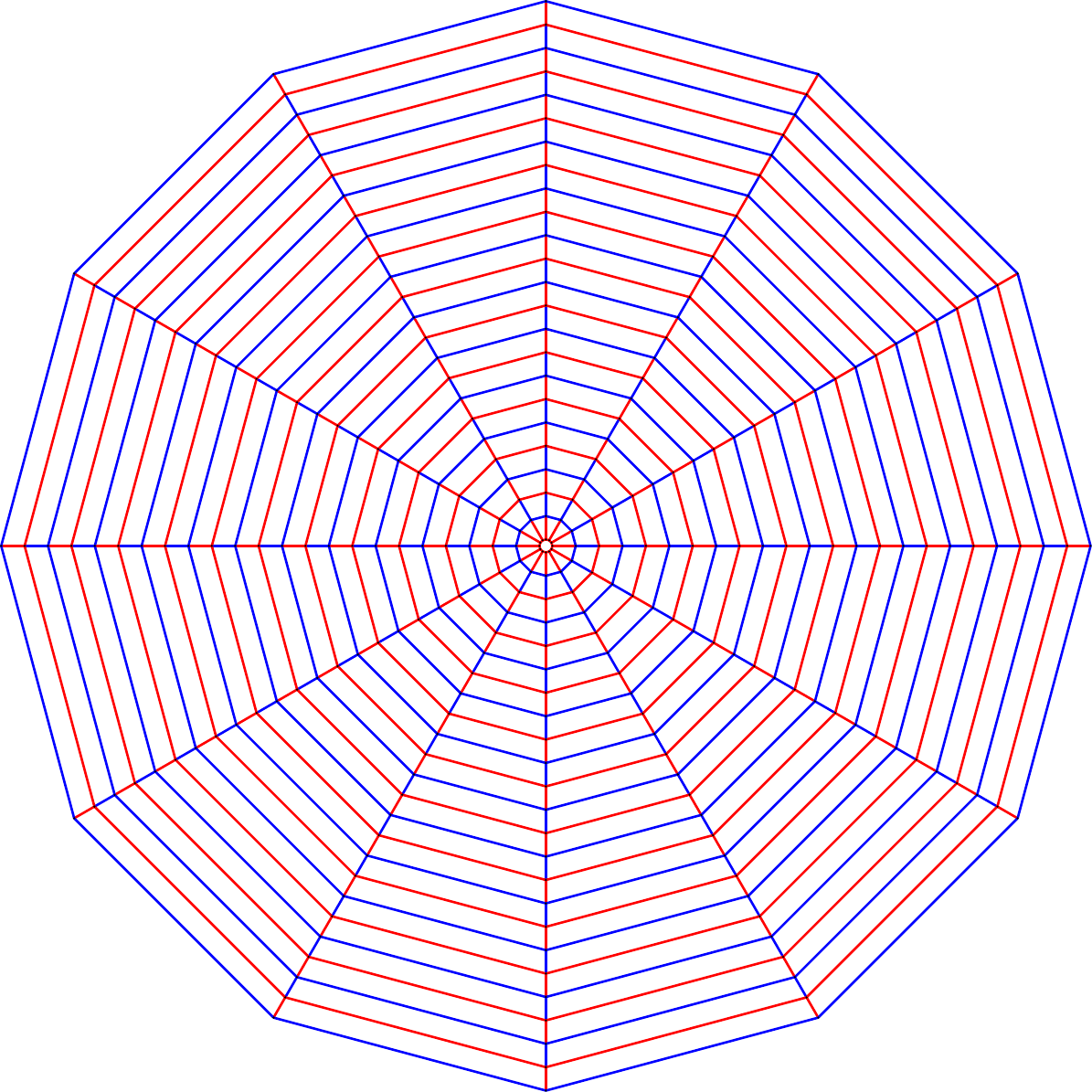}\label{fig:slip_star_pattern}} \qquad
	\subfloat[Coiled cross-section]{\includegraphics[height=0.35\linewidth]{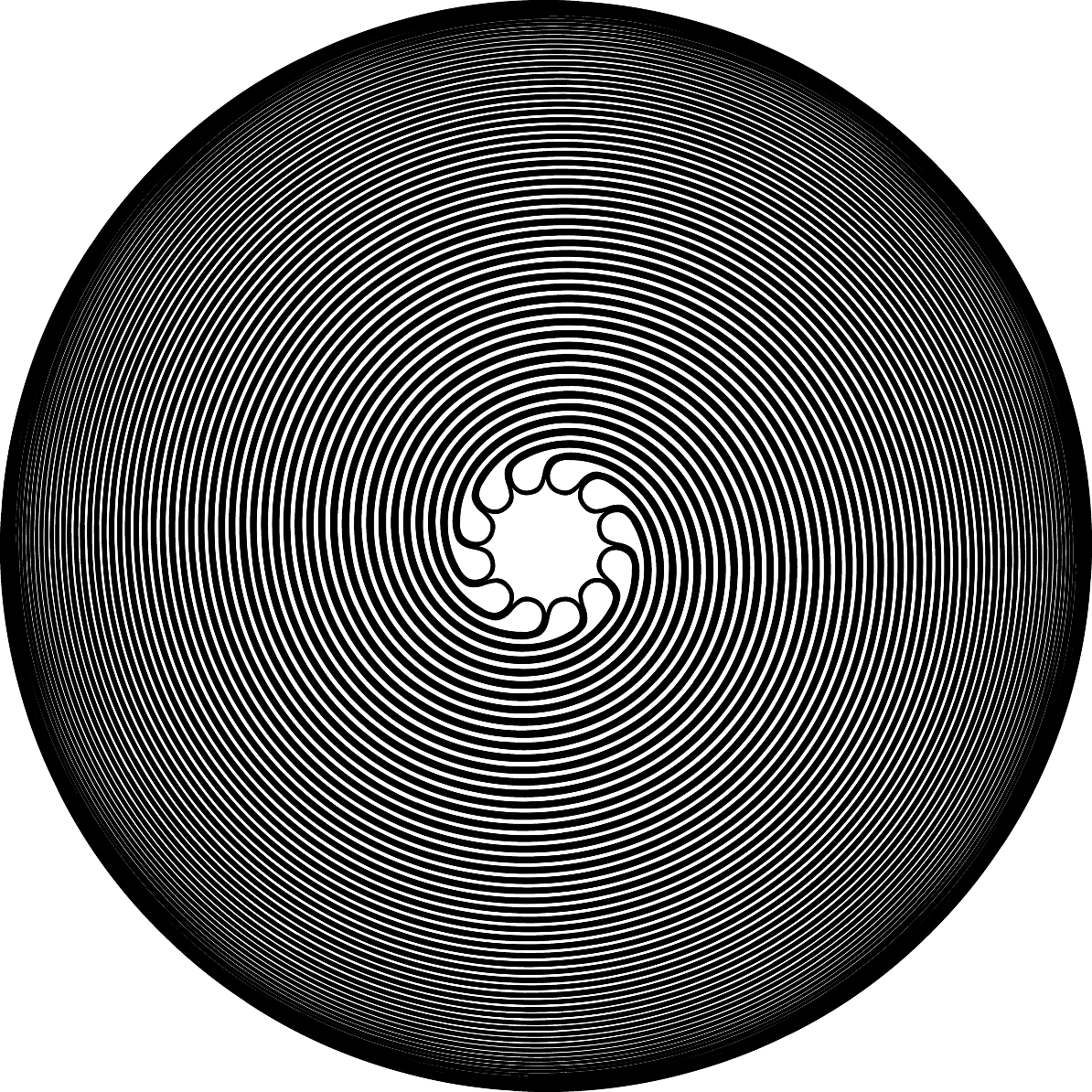}\label{fig:slip_star_coiled}}
	\caption{Fold pattern and coiled format for star-folding-and-coiling concept.}
	\label{fig:slip_star_lcrt}
\end{figure}

Another concept for folding the reflector is star-folding-and-coiling. Figure \ref{fig:slip_star} illustrates this two-stage packaging method for a 4-sided structure. This concept can be applied to the LCRT reflector by using a 12-fold-symmetric fold pattern as shown in Figure \ref{fig:slip_star_pattern}. This pattern has \SI{7}{\meter} spacing between the alternating mountain and valley folds in a single sector, leading to 24 fold lines in a single sector for a \SI{350}{\meter}-diameter reflector. Wrapping the folded structure with minimum radius of curvature of \SI{50}{\milli\meter} with \SI{1}{\milli\meter} spacing between wrapped layers produces a compact cylindrical stowed format. Figure \ref{fig:slip_star_coiled} shows a cross-section of the coiled format.

The stowed star-folded-and-coiled structure has a packaged diameter of \SI{4.24}{\meter}, a packaged height of \SI{7}{\meter}, and maximum slip between wrapped layers of \SI{35}{\milli\meter}. These values are compatible with stowage onboard existing and future launch vehicles.

Future work will be needed to study the relative benefits of these two packaging methods. Note that both these packaging methods are for flat structures, whereas the envisioned reflector is paraboloidal; further work is required to adapt these methods for doubly curved surfaces. Recent advances \cite{dufour_2021, parque_2021} have shown that it is possible to package paraboloidal reflectors using origami-inspired spiral wrapping.

\section{Design of the Deployable Feed}

\begin{figure}[!h]
     \centering
     \begin{subfigure}[b]{0.48\textwidth}
         \centering
         \includegraphics[width=\textwidth]{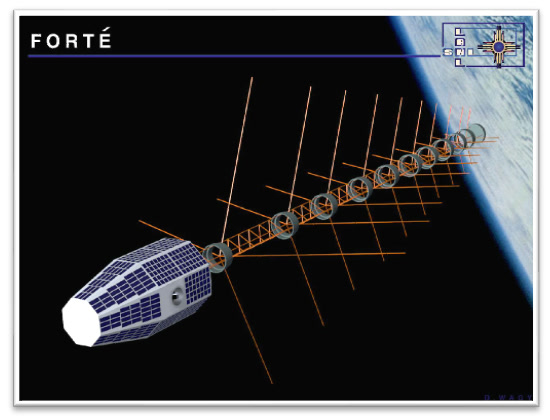}
     \end{subfigure}
     \hfill
     \begin{subfigure}[b]{0.48\textwidth}
         \centering
         \includegraphics[width=\textwidth]{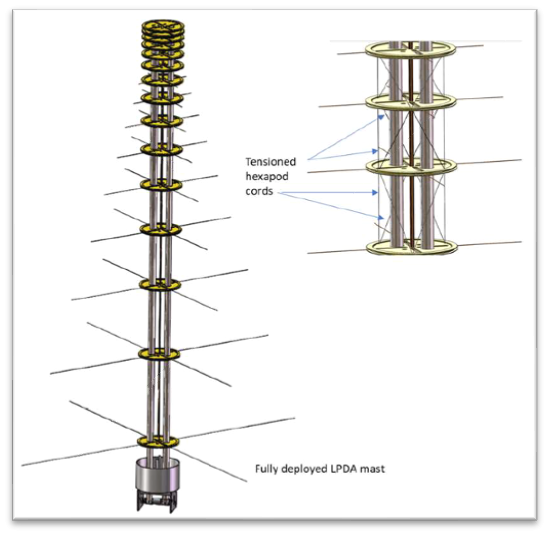}
     \end{subfigure}
     \caption{FORTE spacecraft and its deployed feed antenna \cite{Ref:Rohweller1995FORTE}}
        \label{fig:FORTE}
\end{figure}

\begin{figure}[!h]
    \centering
    \includegraphics[width=\columnwidth]{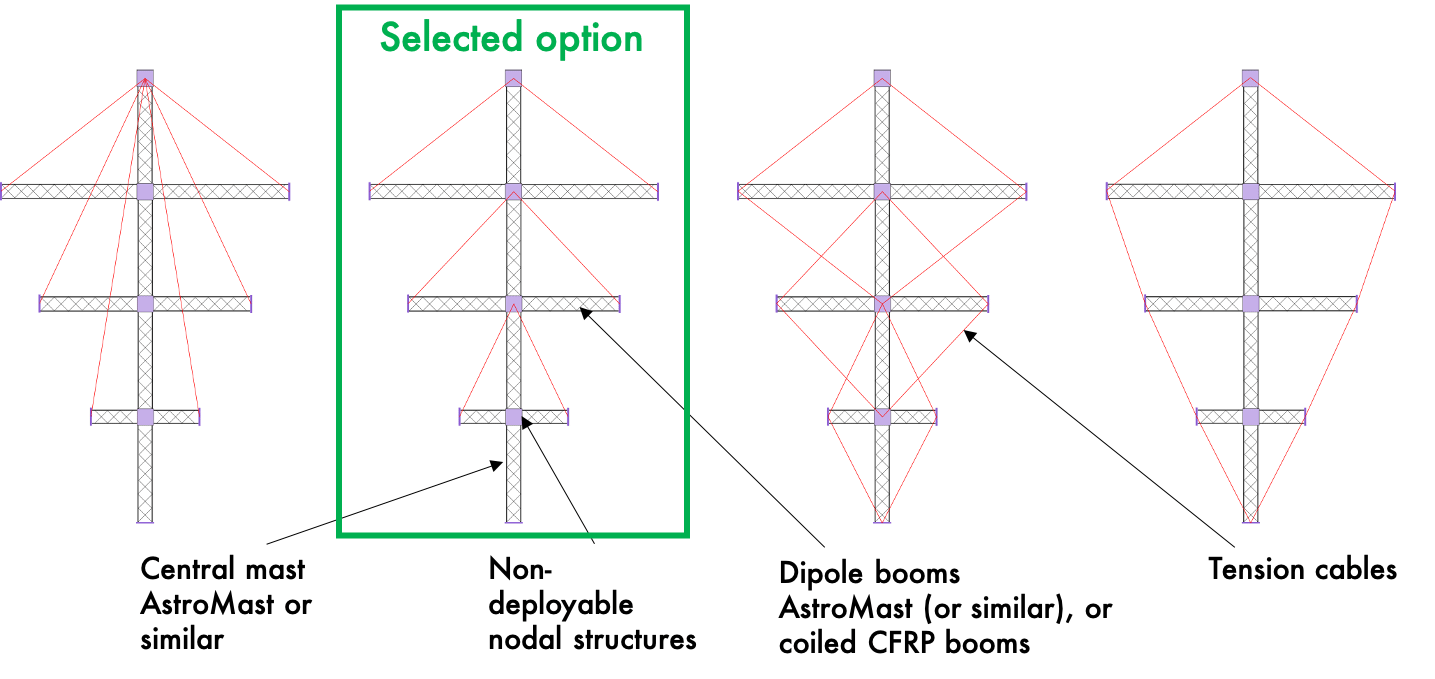}
    \caption{Feed deployment alternatives}
    \label{fig:Feed_options}
\end{figure}

In-space deployment of feed antenna is a mature technology, since a 11 m LPDA was deployed by FORTE (Fast On-Orbit Recording of Transient Events) spacecraft in 1997 \cite{Ref:Rohweller1995FORTE} as shown in Fig.~\ref{fig:FORTE}. 
We studied a number of feed deployment alternatives, and the green option in Fig.~\ref{fig:Feed_options} was selected.

The feed structure can be broken down into 19 modules. Each module consists of 5 deployable booms: one that extends along the main axis of the feed to separate the module from the others and 4 that extend orthogonal to the 1st and each other which act as the dipoles. All booms along the main axis are a type of astromast while the dipoles are either astromasts or tape-springs, depending on their length. The dipole lengths range from 18.5m to just under 1m. 

\begin{figure}[!h]
    \centering
    \includegraphics[height=\columnwidth, angle=90]{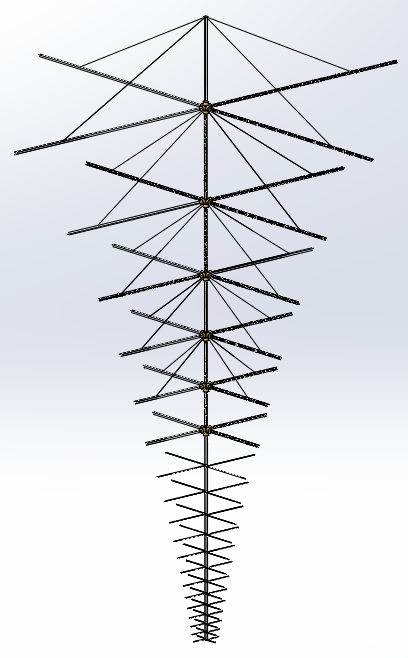}
    \caption{The feed structure fully deployed.}
    \label{fig:fullFeed}
\end{figure}

Due to the extreme lengths of the larger dipoles, the distributed load from gravity is a major concern. In particular, excessive deflection and buckling pose a threat to the feasibility of this design. To solve these issues, cable stays are added (seen in the image above) as extra support for the longer masts. This report will evaluate the performance of a cantilevered and cable-stayed architecture for the 6 longest dipoles to inform the design of the feed structure.

\begin{figure}[h]
    \centering
    \includegraphics[width=\columnwidth]{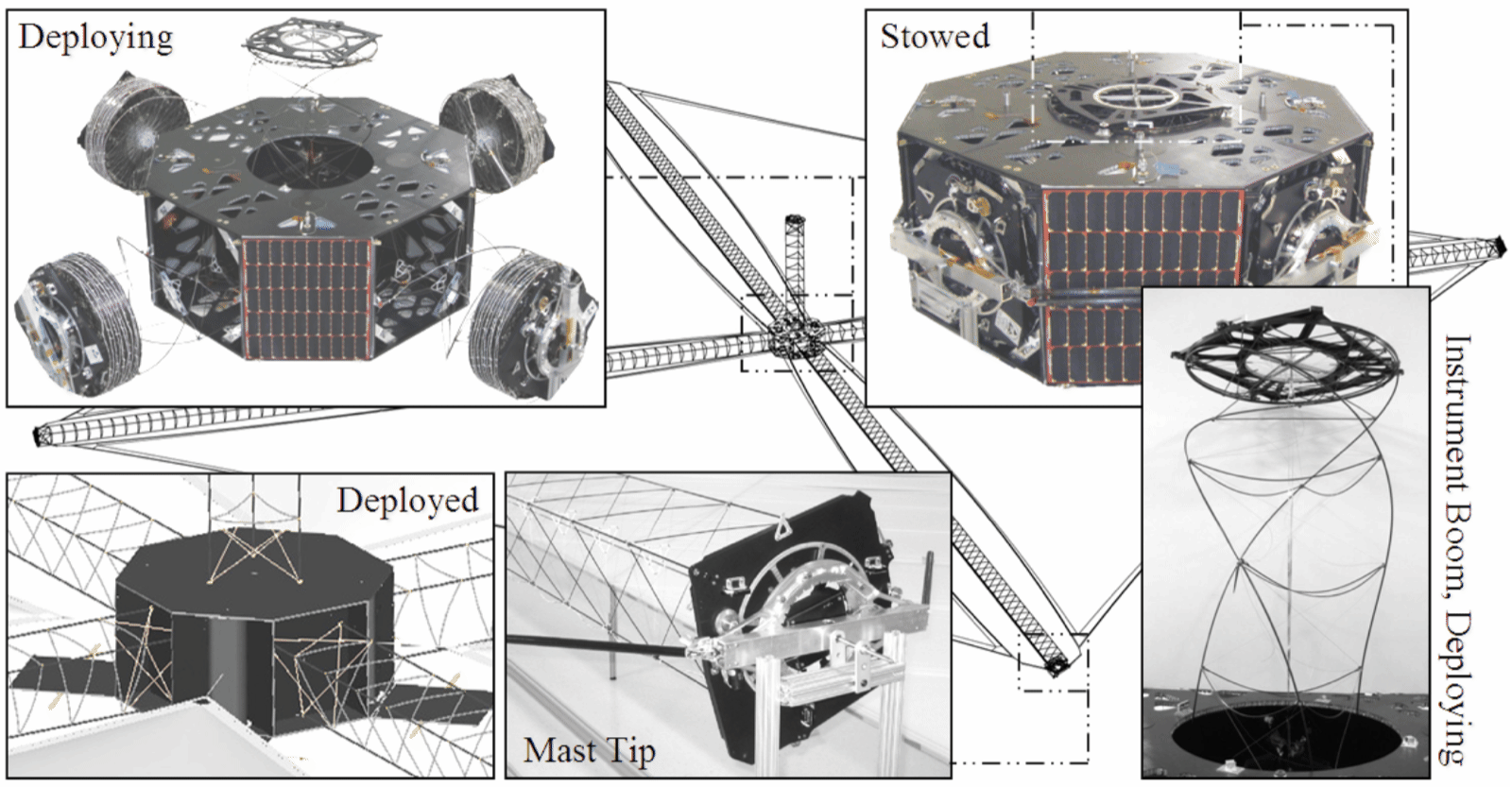}
    \caption{One module of the feed structure. \cite{Murphy2005}}
    \label{fig:feedModule}
\end{figure}

\subsection{Mast Technologies}
\begin{figure}[h]
    \centering
    \includegraphics[width=\textwidth]{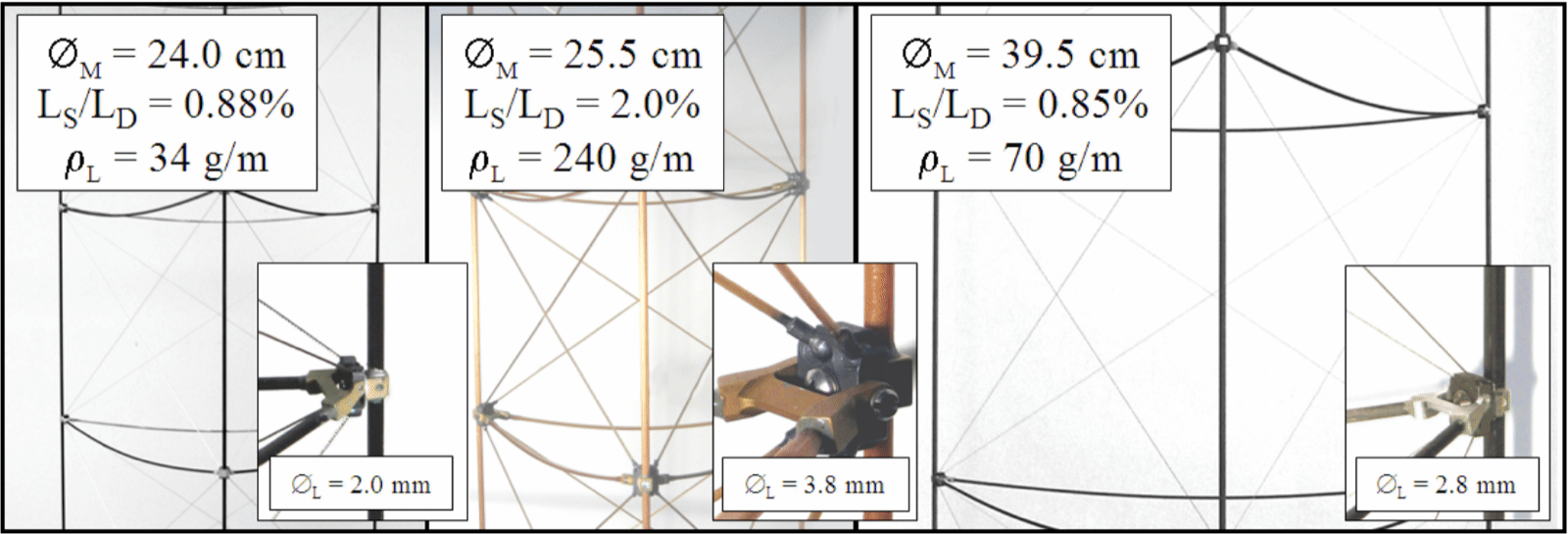}
    \caption{Characteristics of the ST8, ISP GSD, and ST9 deployable booms. \cite{Murphy2005}}
    \label{fig:astromasts}
\end{figure}

Three different astromasts are used in this study to evaluate what technology is required. The first was demonstrated in Phase A of the New Millennium Space Technology 8 (ST8) program. The second is a basic S2-glass boom with long heritage. The third is proposed for ST9. The features of the booms are given in Figure \ref{fig:astromasts}.

Using the measured Young's modulus of 188 GPa and 51.7 Gpa \cite{Ref:Lake2002development} for the carbon-composite and S2-glass and the calculated second moment of area for each triangular truss, the bending stiffness, $EI$, was found for each boom. Values for the stiffness of ST8 and ST9 were also found from other experimental sources, which contradicted the calculated stiffnesses. The measured stiffnesses are used for further calculations throughout this document.

\begin{table}[h!]
\centering
\begin{tabular}{||c c c c c||} 
 \hline
 Boom Type & Calculated & Measured & Difference & \% Difference\\ [0.5ex] 
 \hline\hline
 ST8 & 12773 $Nm^2$ & 8095 $Nm^2$ & 4678 $Nm^2$ & 36.6\% \\ 
 \hline
 ISP & 14302 $Nm^2$ & -- & -- & -- \\
 \hline
 ST9 & 67818 $Nm^2$ & 61448 $Nm^2$ & 6370 $Nm^2$ & 9.4\% \\
 \hline
\end{tabular}
\caption{Stiffness of carbon-composite booms.}
\label{table:1}
\end{table}

The SHEAth-based Rollable LEnticular-Shaped and low-Stiction (SHEARLESS) composite booms \cite{Ref:Fernandez2017advanced} is another promising mast technology, but its does not have adequate stiffness for our application. 

\subsection{Analysis}
\subsubsection{Excessive Deflection}
For a cantilevered beam, the maximum deflection $W_{b_{max}}$ occurs at $x=L$ and is characterized by:
\begin{equation}
    W_{b_{max}}=-\frac{pL^4}{8EI}
\end{equation}
where $p$ is the distributed load, $L$ is the length of the beam, and $EI$ is the bending stiffness.

For the cable-stayed architecture, the maximum deflection $W_{ch_{max}}$ occurs at $x=0.578L$ and is characterized by:
\begin{equation}
    W_{ch_{max}} = -\frac{-0.428a\hat{L}_vL^5p}{8a\pi^2EI\hat{L}_vL-3pL^4}
\end{equation}
where $a=2.045$, $\hat{L}_v$ is non-dimensionalized $L_v$ ($\hat{L}_v = L_v/L$), and $L_v$ is the height above the base that the cable is attached \cite{Ref:Pellegrino2021}.

The maximum deflection for each boom was calculated in both configurations. In all cases, the deflection was below the allowed deflection (1/40th of the length). A plot of the margin of deflection, defined as $(allowed - actual) / allowed$, at each module number is below.

\begin{figure}[h]
    \centering
    \includegraphics[width=\textwidth]{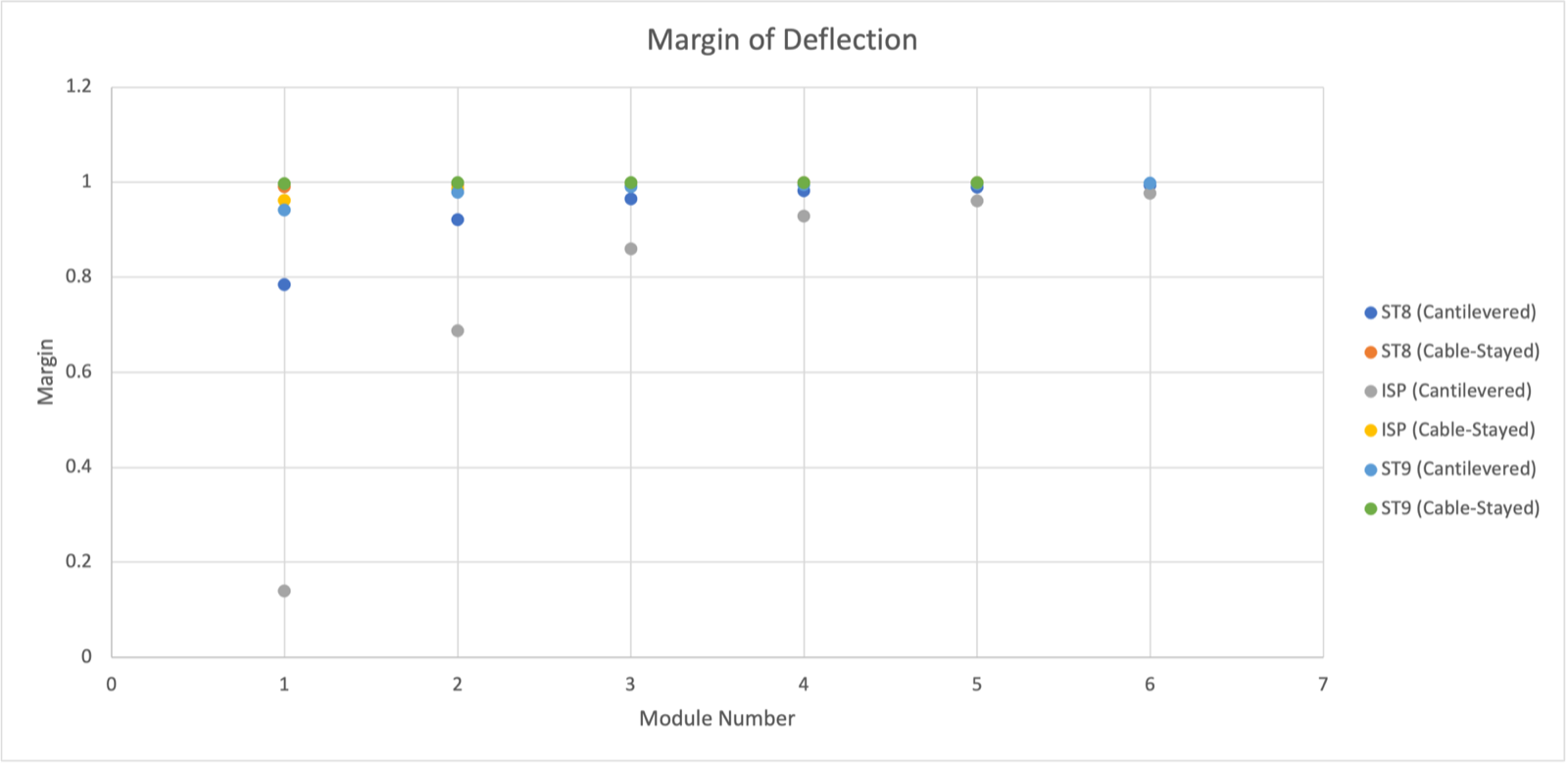}
    \caption{The margin of deflection for each boom in both configurations.}
    \label{fig:deflection}
\end{figure}

The smallest margin of deflection was for the cantilevered ISP boom at the 18.5m length, $0.162$. The largest was for the cable stayed ST9 boom at the 5th module (the shortest boom considered in the cable-stayed architecture), $8707$. Clearly, excessive deflection is not an issue in the design, especially if the ST9 boom is used.

Note that while attaching the cable two-thirds down the length of the boom would minimize the maximum deflection, it would greatly increase the complexity in the deployment mechanism and is not required as the specifications for allowable deflection are met in the original configuration.

\subsubsection{Global Euler Buckling}
The critical values of $p$ corresponding to global buckling of the vertical column, $p_{cv_{gcr}}$, and the horizontal beam-column, $p_{ch_{gcr}}$, are given by \cite{Ref:Pellegrino2021}:
\begin{equation}
    p_{cv_{gcr}}=2.727\pi^2\frac{EI}{L^3\hat{L}_v^2}
\end{equation}
\begin{equation}
    p_{ch_{gcr}}=5.453\pi^2\frac{EI\hat{L}_v}{L^3}
\end{equation}

The table below outlines the distributed load on each boom and the critical load for the longest length boom. Even for these long booms which have the lowest critical load, the actual load is much lower than the failure point. Therefore, global Euler buckling is not an issue of concern for the cable-stayed architecture. There is no global bucking limit in the cantilevered architecture as there is no axial compression of the beam. 

\begin{table}[h!]
\centering
\begin{tabular}{||c c c c||} 
\hline
Boom Type & $p_h$ & $p_{cv_{gcr}}$ & $p_{ch_{gcr}}$ \\ [0.5ex] 
\hline\hline
 ST8 & 0.055 $N/m$ & 268.9 $N/m$ & 24.61 $N/m$ \\ 
\hline
 ISP & 0.389 $N/m$ & 475.1 $N/m$ & 43.39 $N/m$ \\
\hline
ST9 & 0.113 $N/m$ & 2041 $N/m$ & 186.8 $N/m$ \\
\hline
\end{tabular}
\caption{Critical loads.}
\label{table:2}
\end{table}

\subsubsection{Local Euler Buckling}
The local buckling critical load for just one section of a longeron in the astromast is given by \cite{Ref:McEachen2005st8}:
\begin{equation}
    p_{cr}=\frac{\pi^2EI}{L_{bay}^2}
\end{equation}
with the critical stress being $\sigma_{cr} = p_{cr} / A_{longeron}$. $L_{bay}$ is assumed to be equal to the distance between two longerons. The load on the longerons of the mast are affected by the mast's orientation around its long axis. The mast will be most resistant to local buckling when it has two longerons on the bottom side and one on the top as this distributes the stress evenly along two longerons. The stress due to bending, $\sigma_{b}$, for a single longeron in this orientation is:
\begin{equation}
    \sigma_{b} = \frac{M_{max}R_{mast}}{2I_{mast}}
\end{equation}
There is also a stress due to compression from the cable. This stress is simply $\sigma_{c} = T_h /3A_{longeron}$ where the axial compression $T_h$ is:
\begin{equation}
    T_h = \frac{3pL^2}{8L_v}
\end{equation}
making the the max stress on a single longeron:
\begin{equation}
    \sigma_{max} = \frac{M_{max}R}{2I} + \frac{pL^2}{8L_vA_{longeron}}
\end{equation}
The max moment at the root for a cantilevered beam is:
\begin{equation}
M_{max} = \frac{pL^2}{2}
\end{equation}
The max moment for the cable-stayed architecture is \cite{Ref:Pellegrino2021}:
\begin{equation}
    M_{ch_{max}}= \frac{pL^2}{8} + T_h|w_{ch_{max}}|
\end{equation}

The figure below shows the margin of local buckling for the cable-stayed configuration. The cantilevered configuration was analyzed but its performance was below that of the cable-stayed and failing, so it was not included. All of the boom technologies experience local buckling at the root for the longest 18.5m boom. 
\begin{figure}[h]
    \centering
    \includegraphics[width=\textwidth]{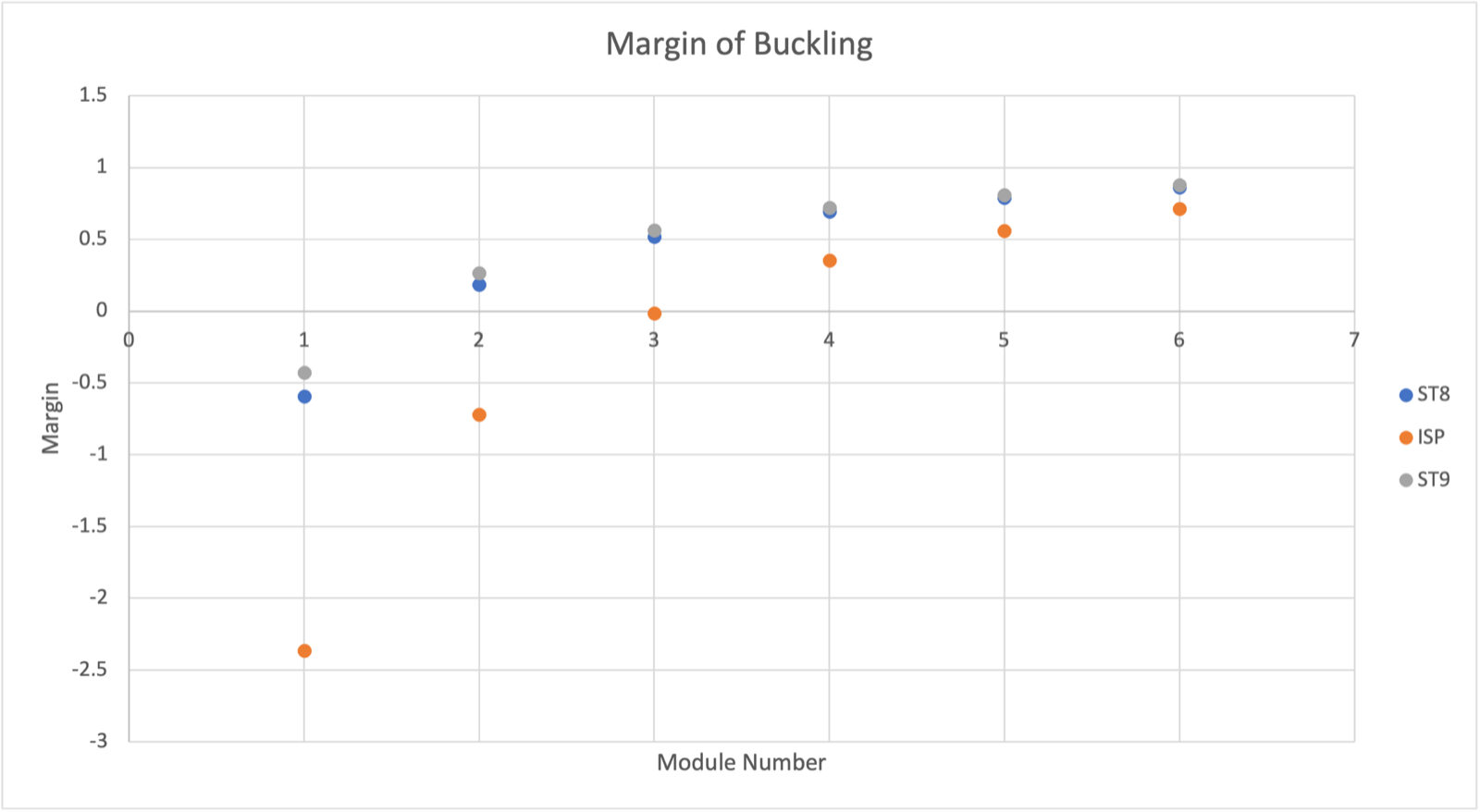}
    \caption{The margin of local buckling for each boom in a cable-stayed configuration.}
    \label{fig:buckling}
\end{figure}

\section{Conclusion and Future Work} %

This report presented a tension-truss-based structural architecture for a parabolic reflector with \SI{350}{\meter} RF aperture for a conceptual radio telescope in a crater on the far side of the Moon. The reflector is suspended from the crater rim, and attains stiffness through pre-stress acquired through self-weight. We presented a form-finding process for this reflector, based on the force density method. For the chosen point design, the reflector has a mass of \SI{448}{\kilo\gram} and a maximum expected surface RMS error of \SI{0.591}{\meter}. These values are compatible with the overall concept for the radio observatory.
Also presented were two potential concepts for stowing the reflector such that it fits on a launch vehicle and a lunar lander. Further work is required to mature these packaging methods for the present application.
Finally, we demonstrated the essential structural architecture using a \SI{0.9}{\meter}-diameter sub-scale reflector model. This prototype demonstrated deployed stiffness attained through pre-stress generated through self-weight. The measured surface error of the sub-scale model was less than \SI{9.7}{\milli\meter} relative to the as-designed shape.

The current boom technologies and/or structure design do not meet the requirements of the LCRT feed. The longest boom locally buckles for all mast types and the margin for the second module is not high enough for a space mission. The ST9 boom had the best performance as did the cable-stayed architecture. 
Using a cable-stayed ST9 astromast, the margin of local buckling could be brought within the acceptable range by modifying a few parameters, such as the location the cable is attached to the boom, the height of the vertical boom, the material or size of the longerons, or properties of the mast. The simpilest solution entails shortening the lengths of the bays on the ST9 astromast. Through a preliminary goal seek analysis, it was found that a 12cm reduction of $L_{bay}$ would increase the margin of buckling to 0, and a 28cm reduction would increase the margin to 0.5. How changing this parameter affects the linear density or stiffness of the bay was not explored and requires further research.

Further work on this analysis includes research of the approaches to prevent long booms from buckling. Changing the design of the astromast to have shorter bays or decrease in radius over its length are potential solutions, but how those changes affect the other mast parameters should be explored. Increasing the longeron radius would make them less resistant to buckling, but the proportion to which this increases the boom mass, and thus max moment, is unknown. Additionally, calculations for the new $EI$ would need to be offset by some factor as the calculated versus measured $EI$ vary. Changing the location the cable attaches to the boom could be a solution, but further research into the equations for moment and deflection in this configuration would need to be done. Finally, new architectures could be considered, such as having a tape spring attached to the end of an astromast to lower the mass at the end of the boom. This could be possible as the current architecture can hold a boom of 15.47m without buckling and 3.03m tape spring would be sufficiently stiff as well.

\chapter{Radio Frequency (RF) Performance of the Reflector and Feed \label{sec:RF_performance}}

The potential wavelength range for the LCRT spans over 6 m to 100 m, resulting in a large detector. As a general rule of thumb, the mass and the cost of telescopes typically scale as Diameter$^{3/2}$. Payload mass, tension in the wires and anchors have a dependency on the reflector size, thus having a smaller diameter reflector is better from the perspective of cost and mechanical implementation. However, the RF performance of a reflector antenna deteriorates as the dish diameter is reduced. Hence, a trade study was conducted for the reflector size, operational frequency band considering various implementation limitations, and their implications on the telescope performance. The RF performance of the telescope has been analyzed inside the Lunar crater and the effects of lunar regolith have been studied. 

LCRT consists of meshed reflector and resonance optimized log periodic dipole array feed suspended inside a lunar crater on the far side of the moon. The instrument is being designed in the 4.7 MHz - 47 MHz band (6.4 - 64 m wavelength) to cover the cosmological signatures currently visible in the ultra-long wavelengths due to cosmological red shift. The LCRT detector is fixed in its position with a stationary feed. As the Moon follows its trajectory, the detector scans the sky. 

Usually the spatial resolution and directionality requirements determine the antenna gain and beam width requirements for the radio telescope reflector antenna. However, there are two factors for LCRT which significantly define the RF pipeline and in turn the antenna requirements: (a) the galactic foreground, which is orders of magnitude stronger than the signal, and (b) the reflections from the lunar surface with lesser understood electrical behaviour. 

\begin{figure}[!h]
     \centering
     \begin{subfigure}[b]{0.48\textwidth}
         \centering
         \includegraphics[width=\textwidth]{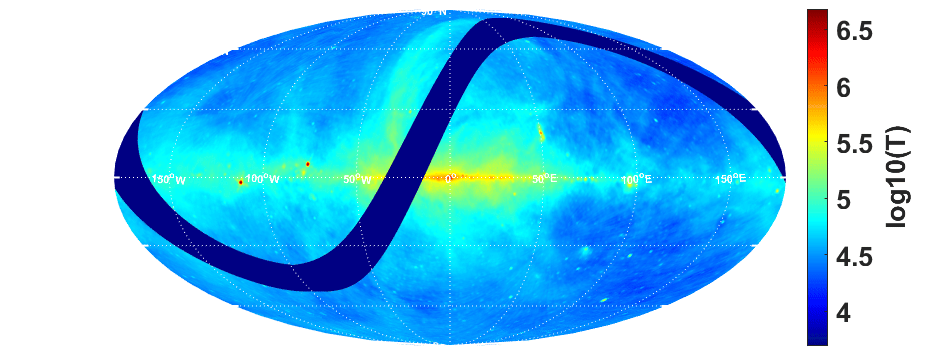}
         \caption{350m diameter}
     \end{subfigure}
     \hfill
     \begin{subfigure}[b]{0.48\textwidth}
         \centering
         \includegraphics[width=\textwidth]{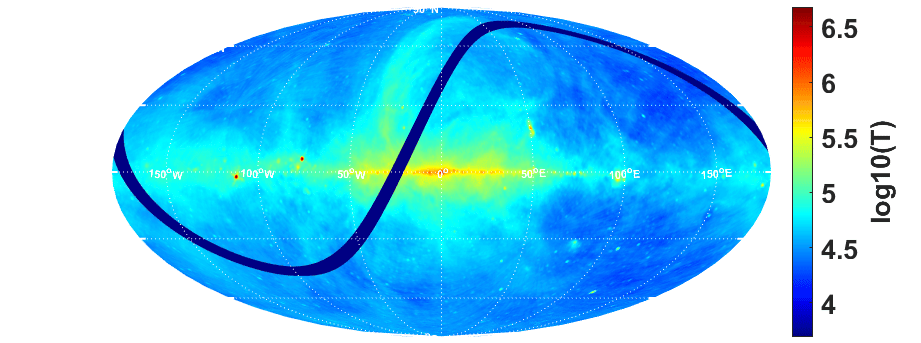}
         \caption{1000m diameter}
     \end{subfigure}
    \caption{Galactic foreground in the Galactic reference frame. LCRT’s beam path with actual beam width at 3 MHz corresponding to 350 m and 1000 m reflector diameters}
    \label{fig:Galactic_noise_diameter}
\end{figure}

\section{RF-based reasoning of LCRT's size \label{sec:RF_LCRT_size_350m}}

Recent research suggests using a telescope with high spatial resolution capabilities for suppressing the galactic foreground signals \cite{Ref:Liu13global}. 
Fig. \ref{fig:Galactic_noise_diameter} presents the galactic foreground for the lunar sky and LCRT beam path across the sky at 3 MHz, scaled to the beam width for 1 km and 350 m diameter reflector. The larger reflector follows a narrower track across the sky, thus it is easier to avoid the bright part of the sky and focus on the quieter part of the sky, reducing the effect of the galactic foreground.

Another set of mission concepts like FARSIDE (Farside Array for Radio Science Investigations of the Dark Ages and Exoplanets) \cite{Ref:Burns2019farside} and ROLSS (Radio Observatory for Lunar Sortie Science) \cite{Ref:Lazio11_ROLSS}, use sparse dipole arrays and rely on galactic foreground physical models and data driven models. A high-resolution telescope is beneficial; however, the lack of angular resolution can still be compensated by the integration time and signal processing techniques and thus is not the sole driving factor for sizing the reflector. However, due to the complex nature of the lunar regolith and the unknown depth of the lunar bedrock \cite{Ref:French1991lunar,Ref:Grimm2018new}, the reflections and scattering from the lunar surface can result in an amplified, phase-shifted response to the incident wave and result in systematic errors. Hence, it is advisable to shield the detector from the interactions with the lunar regolith, or in terms of antenna performance, to keep the side lobe levels sufficiently low as compared to the main beam pointing towards the sky. 

\begin{figure}[!h]
    \centering
    \includegraphics[width=\columnwidth]{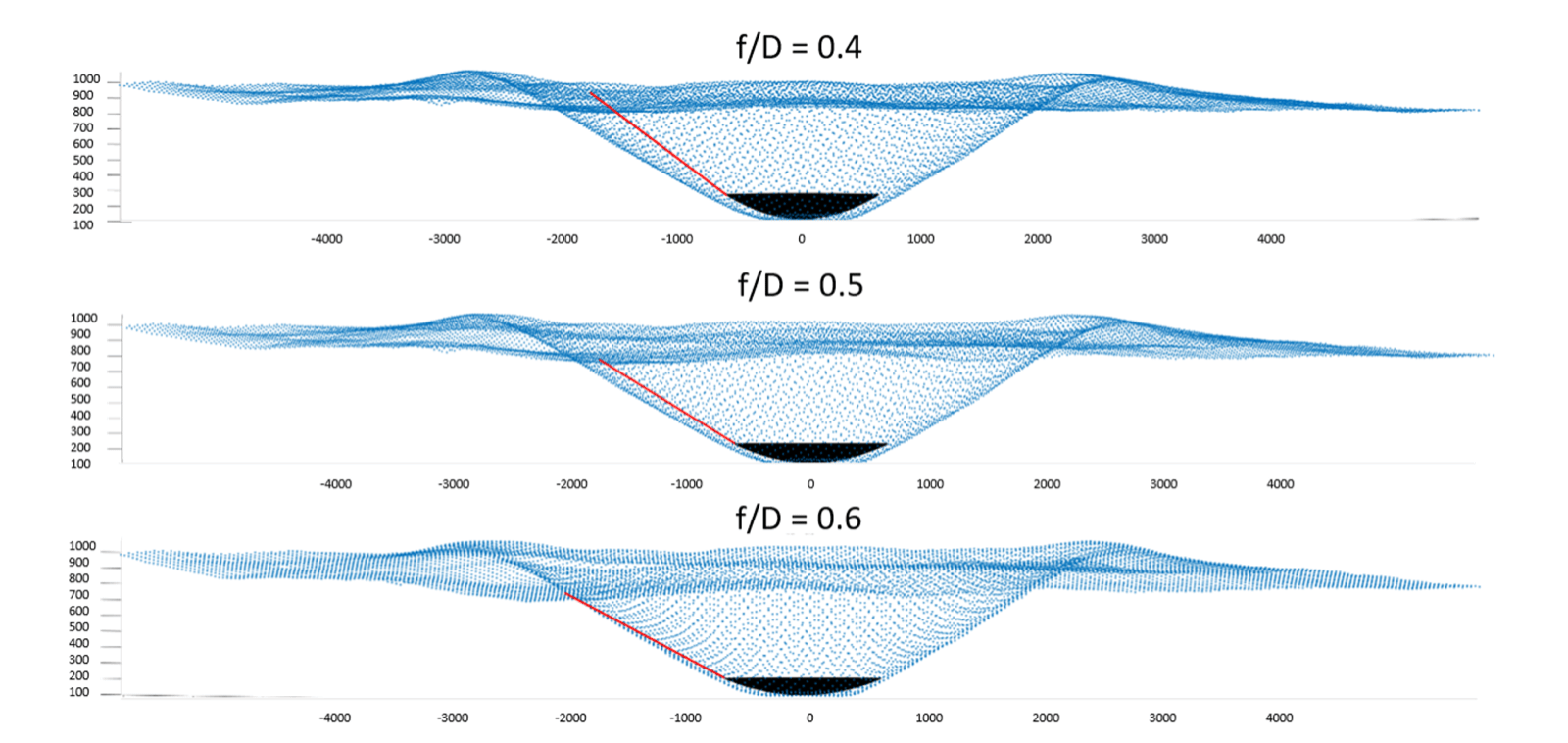}
    \caption{Focal length to diameter ratio (F/D) study for the selected lunar crater}
    \label{fig:Crater_F_by_D}
\end{figure}

In order to achieve high gain and angular resolution, the diameter of the reflector is advised to be at least 10 wavelengths at the lowest frequency, which translates into a 1km diameter for 3 MHz, and was chosen in the earlier design. However, launching and deploying a 1 km antenna on lunar surface is extremely complex in terms of both cost and technology. Hence, a trade study was conducted for the reflector size and its effect on the performance of the telescope at different frequencies in the band of interest. The antenna was modelled using TICRA's GRASP (General Reflector Antenna Software Package) software \cite{Ref:TICRA_GRASP}
where the LPDA feed is represented with a spherical wave expansion. Preliminary analysis shows that f/D ratio of 0.45-0.5 seems to fit with the shape/slope of the selected crater (Fig. \ref{fig:Crater_F_by_D}). A performance comparison has been shown for different reflector sizes over different frequencies in the 3-50 MHz band in Table \ref{tab:RF_sidelobe_suppression}. The angular resolution is representative of the galactic foreground suppression, and the side lobe suppression is a measure of isolating the telescope from lunar regolith. Since, the Cosmic Dark Ages signal is uniform across the sky, the signal coming from the entire zenith direction in the clear field of view is our signal of interest. Owing to the presence of crater walls, this field of view is approximately $\pm60^{\circ}$ from the zenith direction. The signal from the rest of the directions which we observe at the receiver is basically the reflected signal from the lunar regolith. Thus, the side lobe level suppression is the difference of peak gain and the average side lobe level outside the sky field of view. 

\begin{table}[!h]
\centering
\begin{tabular}{ |p{1in}||p{0.75in}|p{0.75in}||p{0.75in}|p{0.75in}||p{0.75in}|p{0.75in}|  }
\hline
 & \multicolumn{2}{c||}{Reflector Diameter 1000 m} & \multicolumn{2}{c||}{Reflector Diameter 350 m} & \multicolumn{2}{c|}{Reflector Diameter 200 m} \\
\hline
 Frequency & SLL supp. (dB) & Ang. Res.  ($^{\circ}$) & SLL supp. (dB) & Ang. Res.  ($^{\circ}$) & SLL supp. (dB) & Ang. Res.  ($^{\circ}$) \\
\hline
\hline
3 MHz & -19.7 & 5.94$^{\circ}$ & -9.3 & 15.1$^{\circ}$ & -5.57 & 32.6$^{\circ}$ \\
\hline
5 MHz & -26.59 & 4.14$^{\circ}$ & -17.3 & 10.1$^{\circ}$ & -11.5 & 17.3$^{\circ}$ \\
\hline
10 MHz & -34.42 & 1.8$^{\circ}$ & -24.2 & 5.94$^{\circ}$ & -19.3 & 8.82$^{\circ}$ \\
\hline
20 MHz & -40.94 & 1$^{\circ}$ & -30.7 & 2.52$^{\circ}$ & -25.8 & 4.32$^{\circ}$ \\
\hline
30 MHz & -44.74 & 0.72$^{\circ}$ & -34.6 & 1.8$^{\circ}$ & -29.7 & 3.06$^{\circ}$ \\
\hline
40 MHz & -47.22 & 0.42$^{\circ}$ & -37.1 & 1.26$^{\circ}$ & -32.2 & 2.2$^{\circ}$ \\
\hline
50 MHz & -48.9 & 0.36$^{\circ}$ & -38.8 & 1.08$^{\circ}$ & -34.9 & 1.8$^{\circ}$ \\
\hline

\end{tabular}
\caption{Side lobe suppression and Angular resolution of Reflector antenna with different diameters over 3-50 MHz frequency band}
\label{tab:RF_sidelobe_suppression}
\end{table}

As the reflector diameter reduces, the gain reduces, and in turn the side lobe suppression reduces. The deterioration in the performance is more pronounced towards the lower frequency end. For 3 MHz, on reducing the reflector diameter from 1 km to 200 m, the beam reduces to being unidentifiable from the side lobes. A reflector with diameter 350 m, performs well in the 7-50 MHz frequency range with a side lobe suppression better than 20 dB and an angular resolution better than $7^{\circ}$. 
At redshifts higher than z = 300 (frequencies < 4.7 MHz), the neutral hydrogen signal is expected to disappear, thus in the lower end frequency in 3-4.7 MHz range a sub-optimal performance might be acceptable. 
From the perspective of the trade-off between the RF performance, mechanical implementation, deployment, and cost, a 350 m telescope could be a better choice. The side lobe suppression margin effectively translates into signal to noise ratio levels. SNR of 5 or 10 is considered enough to get a statistically significant result, thus it leaves us with a margin to incorporate the losses during implementation. Thus, the telescope is targeted to design for optimum performance in 4.7-47 MHz band with a 350 m aperture.

This report discusses the practical implementation of the 350m reflector antenna and analyze the RF performance compliance with the science requirements. The antenna performance is impacted by: (1) feed illumination, (2) the reflector surface, and (3) reflections from the lunar crater. 

\begin{figure}[!h]
     \centering
     \begin{subfigure}[b]{0.32\textwidth}
         \centering
         \includegraphics[width=\textwidth]{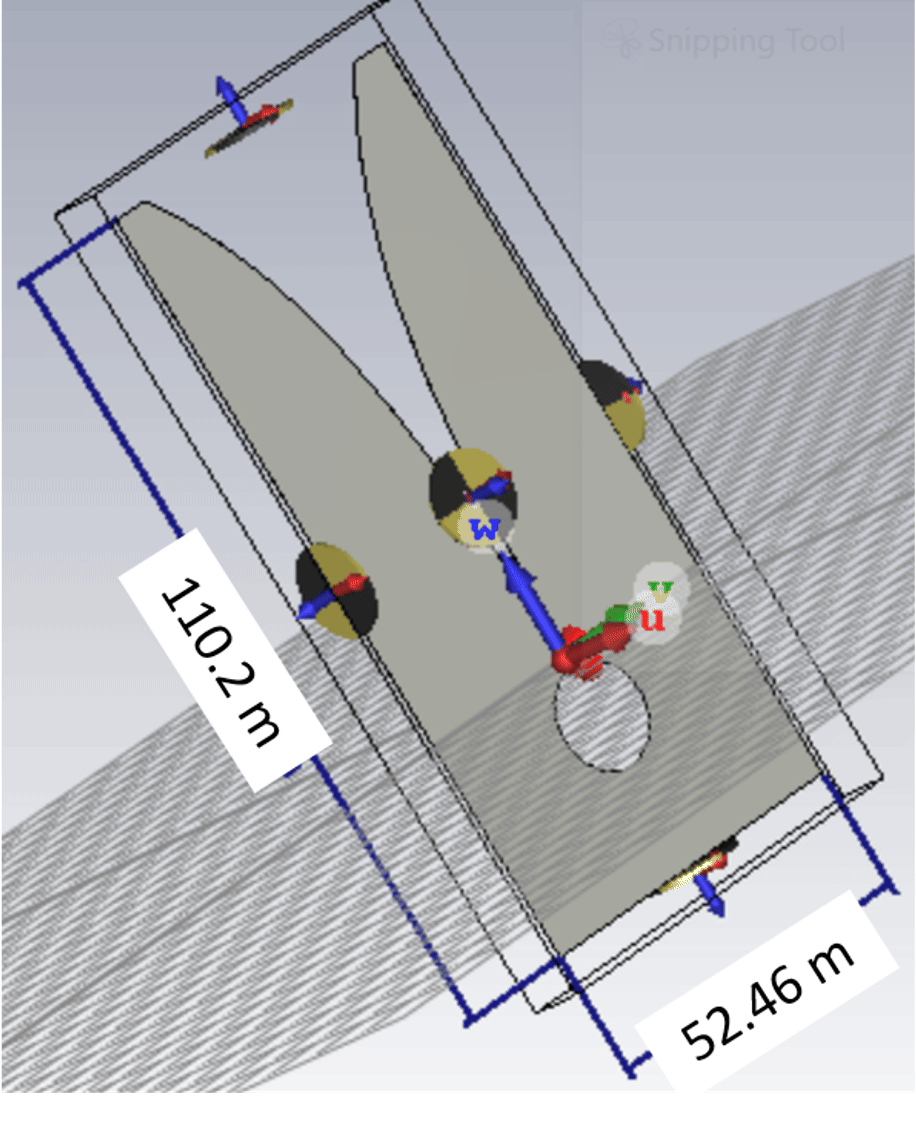}
         \caption{Vivaldi antenna}
     \end{subfigure}
     \hfill
     \begin{subfigure}[b]{0.32\textwidth}
         \centering
         \includegraphics[width=\textwidth]{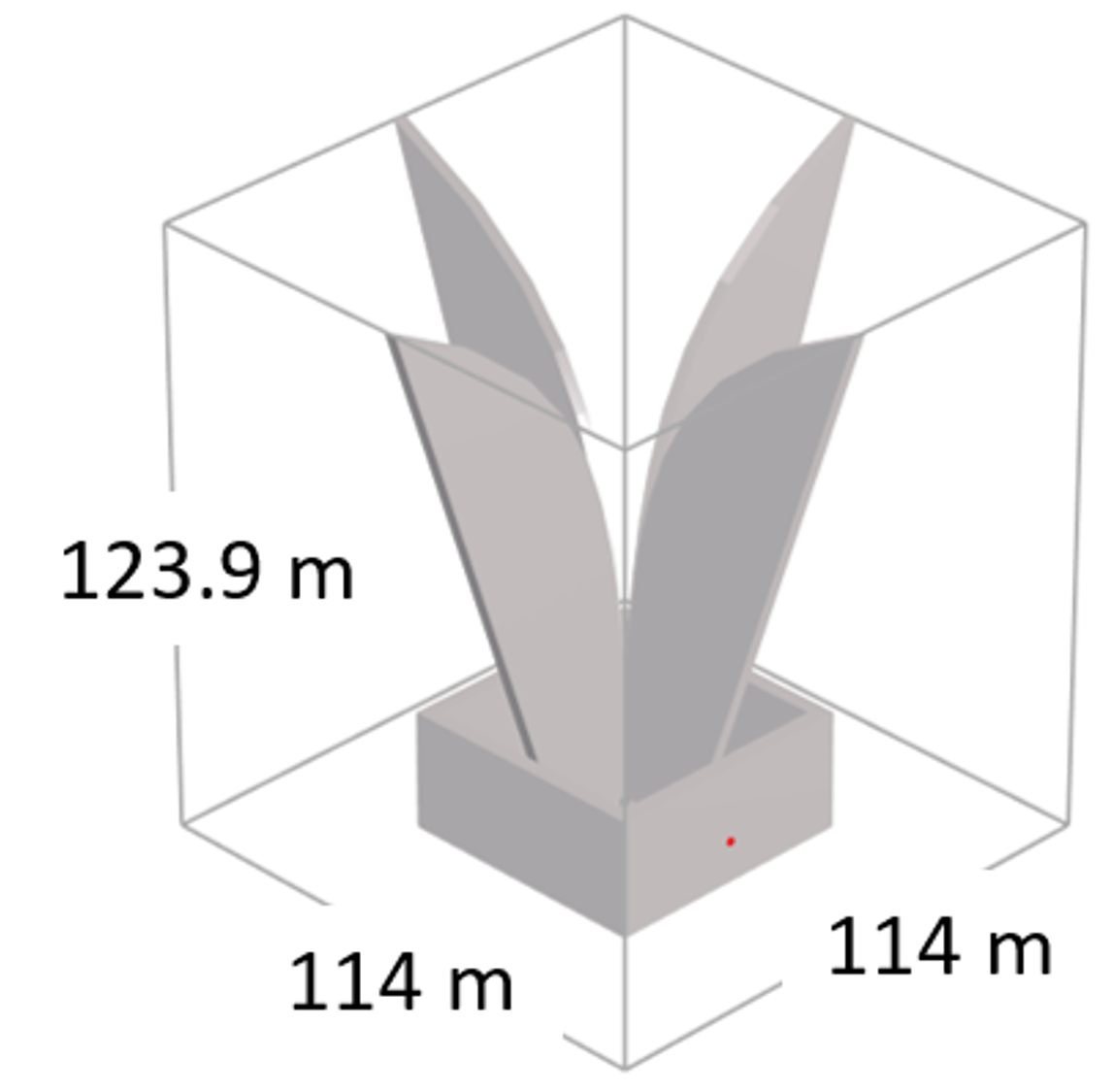}
         \caption{Quad-ridged horn antenna}
     \end{subfigure}
     \hfill
     \begin{subfigure}[b]{0.32\textwidth}
         \centering
         \includegraphics[width=\textwidth]{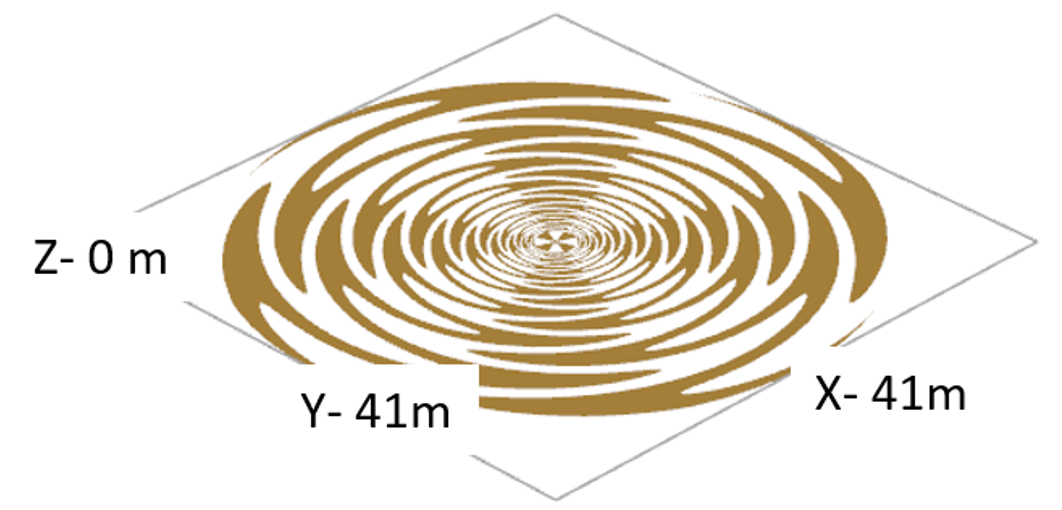}
         \caption{Sinuous antenna}
     \end{subfigure}
     \hfill
     \begin{subfigure}[b]{0.32\textwidth}
         \centering
         \includegraphics[width=\textwidth]{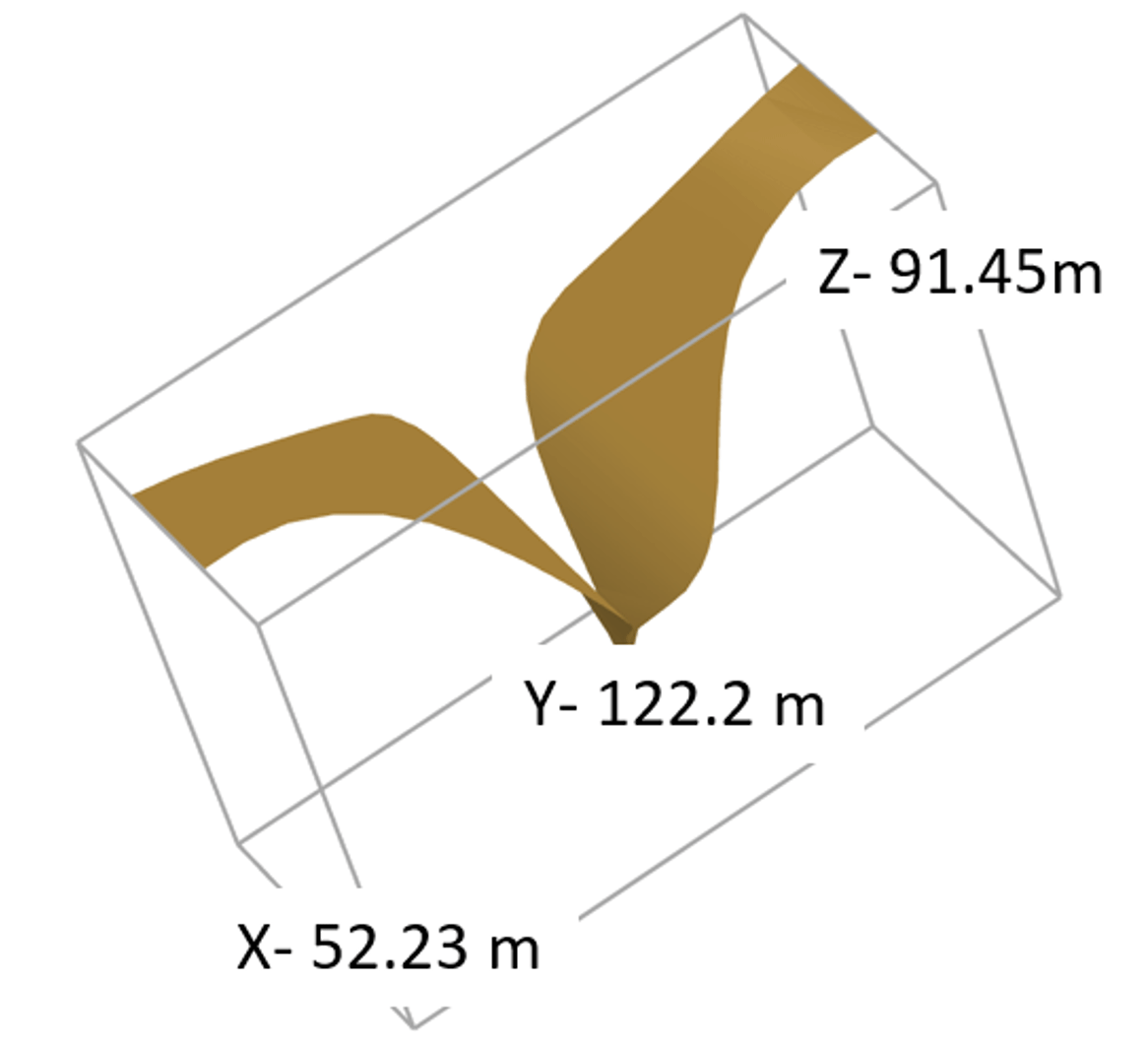}
         \caption{Elliptically profiled horn antenna}
     \end{subfigure}
     \hfill
     \begin{subfigure}[b]{0.32\textwidth}
         \centering
         \includegraphics[width=\textwidth]{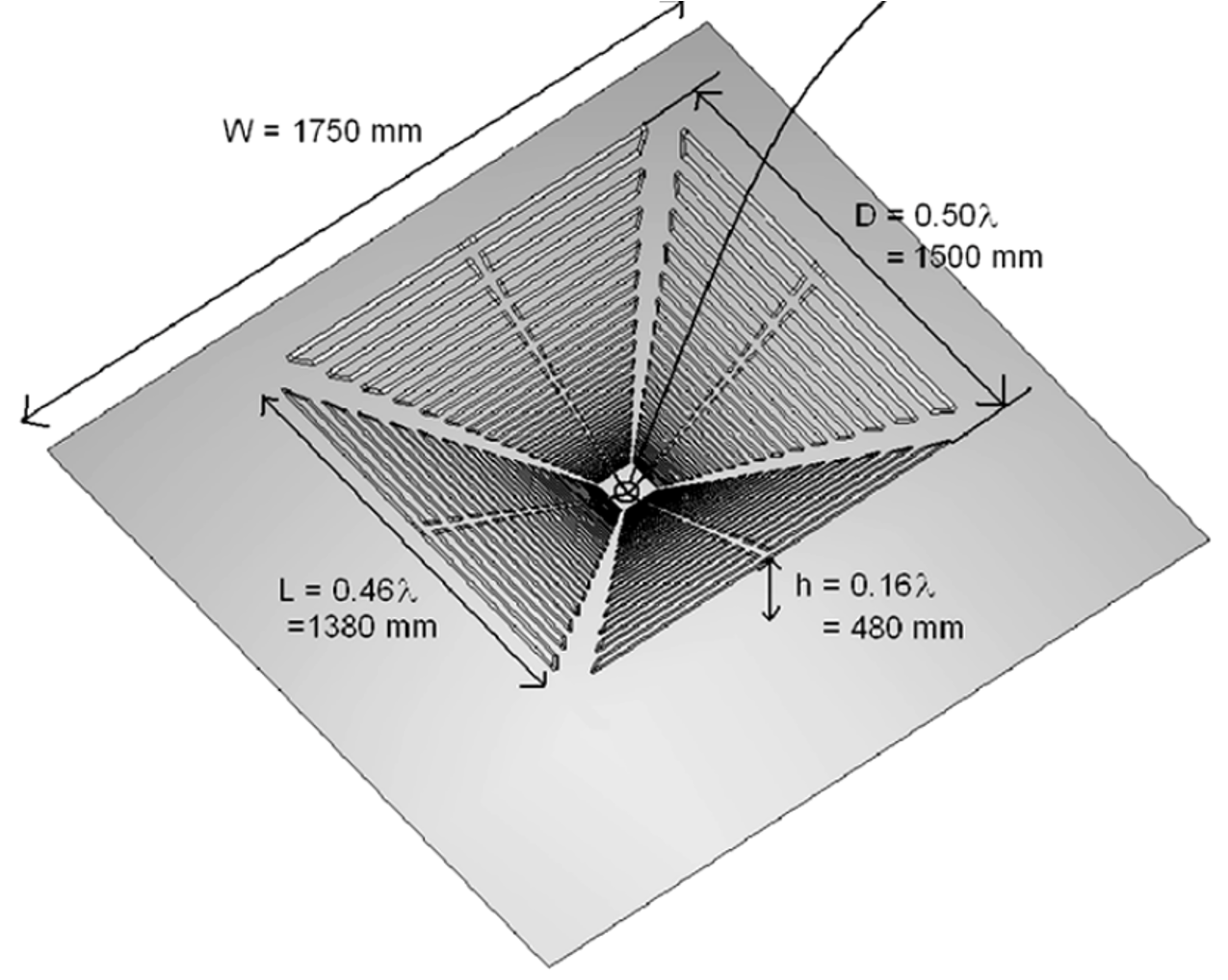}
         \caption{Eleven antenna}
     \end{subfigure}
     \hfill
     \begin{subfigure}[b]{0.32\textwidth}
         \centering
         \includegraphics[width=\textwidth]{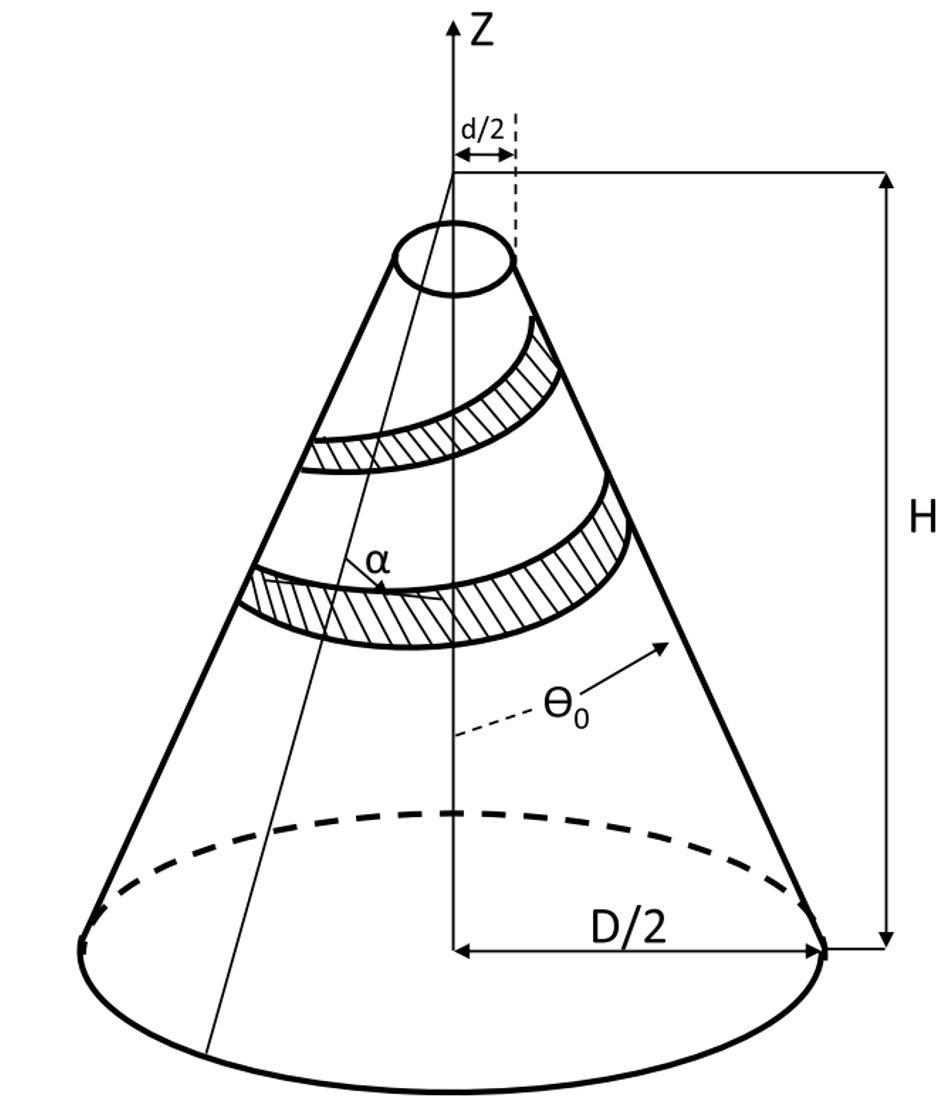}
         \caption{Conical Log-Spiral antenna}
     \end{subfigure}
    \caption{Alternate antenna configurations considered for LCRT feed}
    \label{fig:alternate_antenna}
\end{figure}

\section{Feed Design and RF Performance}

The receiver (or, equivalently feed) should provide a dual linearly polarized wide band performance for 4.7-47 MHz with stable gain and radiation patterns. The next most important requirement for the feed is to be able to capture the signals reflected from the reflector efficiently, while avoiding the signals from the surrounding lunar regolith. In order to sustain the high radiation environment and the extreme temperature variations on the Lunar surface, an all metal antenna is a suitable solution. Cylindrical dipole elements have been used frequently for deployable antennas, and can be packed with high compaction. Log Periodic Dipole Arrays (LPDA) are excellent candidates for wide band, stable gain performance. In-space deployment of LPDA is a mature technology, e.g. a 11 m LPDA was deployed by FORTE (Fast On-Orbit Recording of Transient Events) spacecraft in 1997 \cite{Ref:Rohweller1995FORTE}. 
A dual linearly polarized LPDA antenna has thus been used as the feed/receiver element \cite{Ref:Gupta22_LCRT}. 

Other antennas have also been considered as the prospective wideband feed elements like Vivaldi antenna, Quad ridged and Elliptically profiled horn antennas, Sinuous antenna etc (Fig. \ref{fig:alternate_antenna}). Horn antennas can provide wideband performance but in order to operate at the lowest frequency end, it requires a large aperture. Sinuous or spiral antenna can be used; however, they need a metallic backing or a cavity to cancel out the symmetric back lobe radiation which is a significant source of chromaticity and limits the antenna bandwidth. Vivaldi antennas [18], Eleven Antenna [19] and Conical Log Spiral Antennas [20] have been used in existing telescopes and they have been discussed in detail and compared with our design in the next section. 

For the LPDA antenna, multiple dipoles resonate in each frequency band, thus the antenna directivity is heavily dependent on the number of dipoles and the taper factor [21]. Another, noticeable feature for a wideband LPDA antenna ranging over a frequency bandwidth of 10:1 is that most of the
axial length is occupied by the lower frequency dipole elements. This is due to the redundancy of the dipoles towards lower frequency end due to the logarithmically spaced dipoles. Eliminating the redundancies can effectively reduce the number of dipoles and can result in a smaller axial length to implement the designated bandwidth [21]. In order to find the appropriate resonance distribution, the resonance frequency interval is manipulated to increase in a fixed proportion from low to high frequency. A resonance interval scaling factor $k_f$ is thus introduced. $k_f$ is a constant and is slightly higher than 1. The resonance point interval between the largest and the second largest element  $d_f$ is calculated as:
\begin{equation}
d_f = (f_{max} - f_{min}) \frac{1 - k_f}{1 - k_f^{(N-1)}} \thinspace,
\end{equation}
where $N$ is the number of elements. The resonance frequency for the dipoles ($n = 1$ to $(N-1)$) is then calculated as:
\begin{equation}
f_n = f_{min} + d_f \frac{1 - k_f^n}{1 - k_f} \thinspace .
\end{equation}

\begin{figure}[!h]
     \centering
     \begin{subfigure}[b]{0.7\textwidth}
         \centering
         \includegraphics[width=\textwidth]{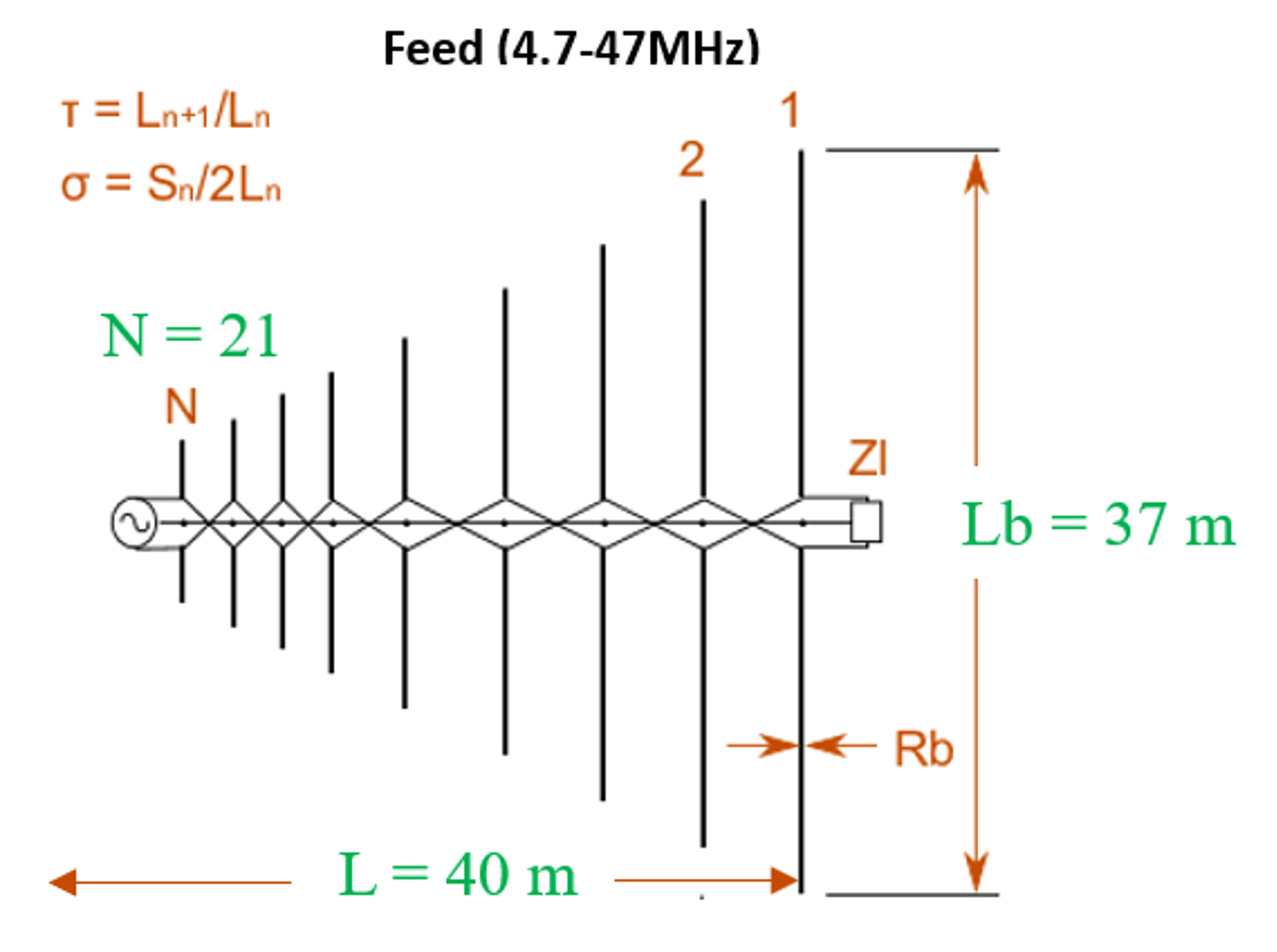}
         \caption{LCRT's Log Periodic Dipole Array (LPDA) Antenna feed}
     \end{subfigure}
     \hfill
     \begin{subfigure}[b]{0.48\textwidth}
         \centering
         \includegraphics[width=\textwidth]{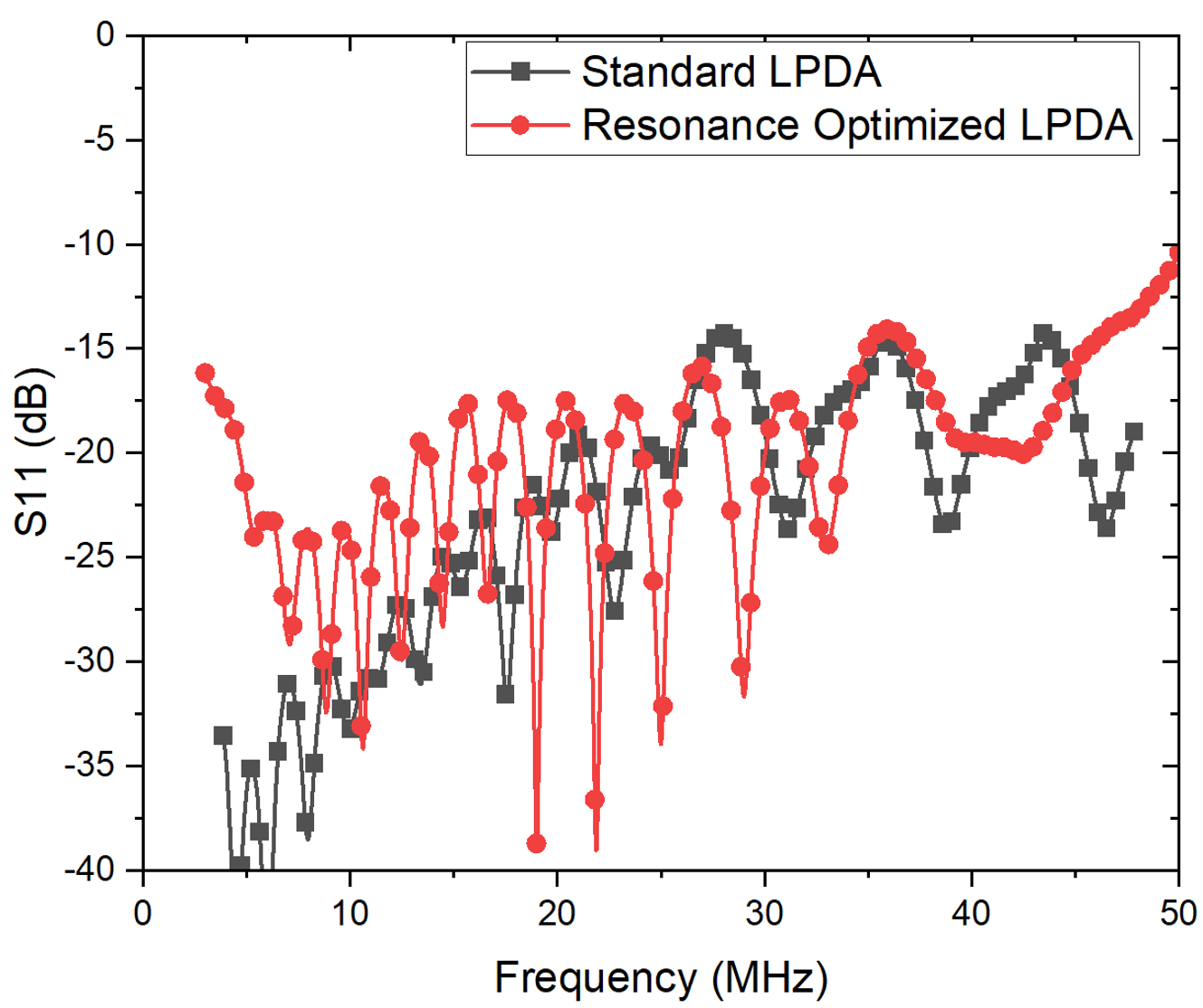}
         \caption{Reflection coefficient versus frequency}
     \end{subfigure}
     \hfill
     \begin{subfigure}[b]{0.48\textwidth}
         \centering
         \includegraphics[width=\textwidth]{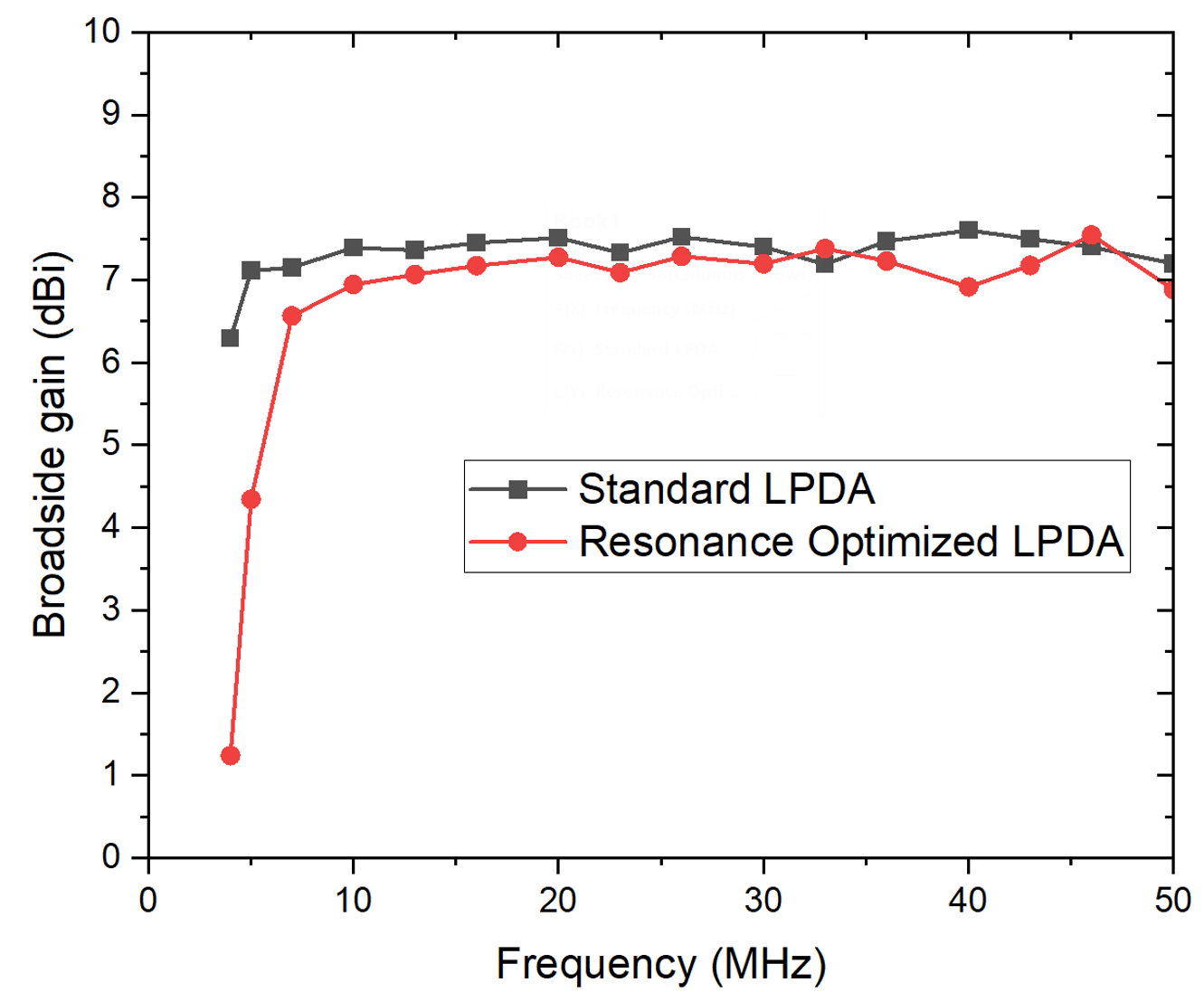}
         \caption{Broadside gain versus frequency}
     \end{subfigure}
    \caption{LPDA configuration and antenna performance comparison for the standard LPDA and the resonance optimized LPDA}
    \label{fig:LCRT_LPDA}
\end{figure}

The scaling factor and the spacing between the dipole elements are optimized to obtain acceptable radiation performance while limiting the antenna axial length. Fig. \ref{fig:LCRT_LPDA} presents a comparison in performance between a standard LPDA and a resonance optimized LPDA. Resonance point optimization reduces the redundancy in the lower frequency, thus resulting in a miniaturized antenna with length 40 m, however, it results in a lower gain in 3-7 MHz.

\begin{figure}[!h]
     \centering
     \begin{subfigure}[b]{0.48\textwidth}
         \centering
         \includegraphics[width=\textwidth]{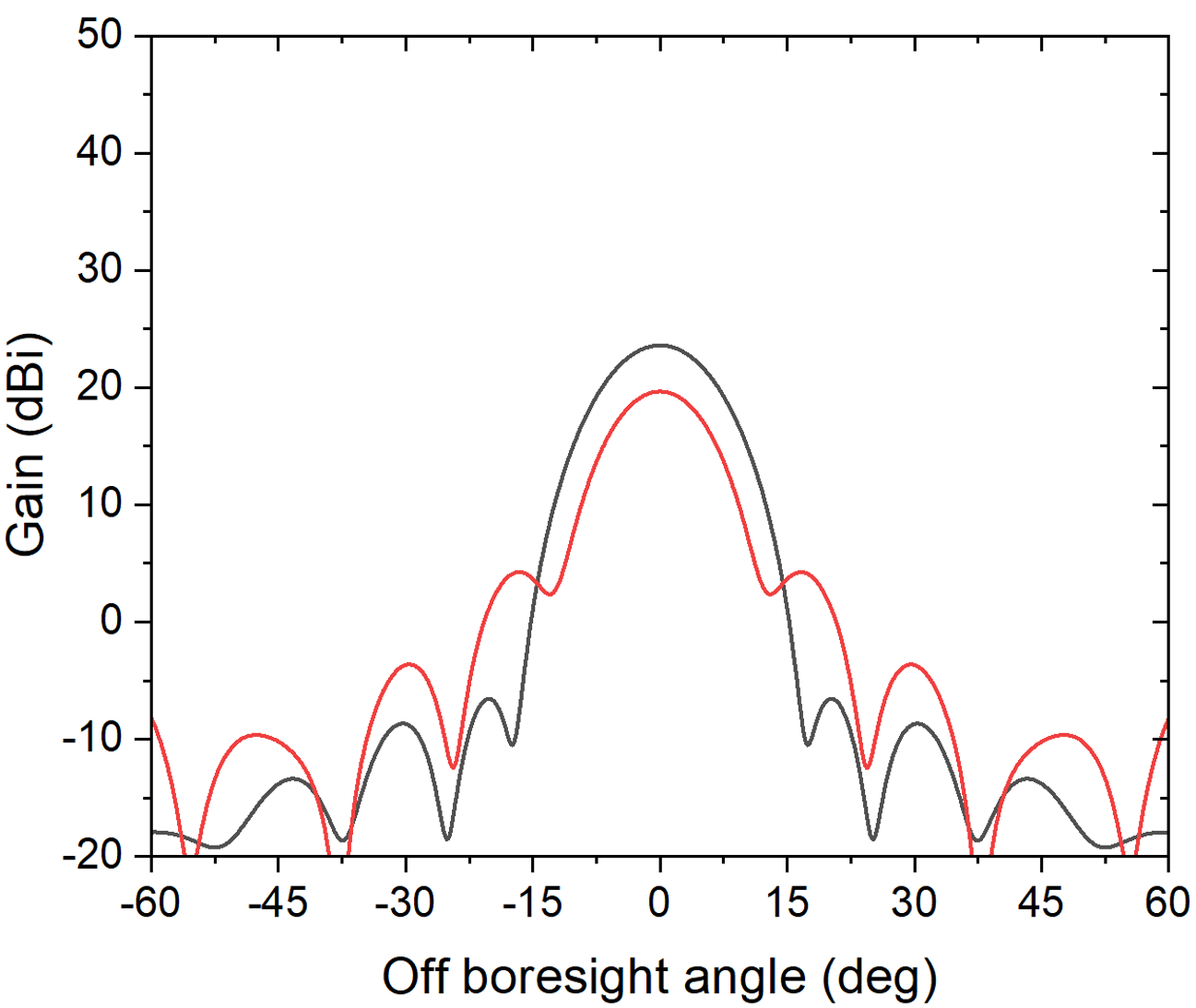}
         \caption{4.7 MHz}
     \end{subfigure}
     \hfill
     \begin{subfigure}[b]{0.48\textwidth}
         \centering
         \includegraphics[width=\textwidth]{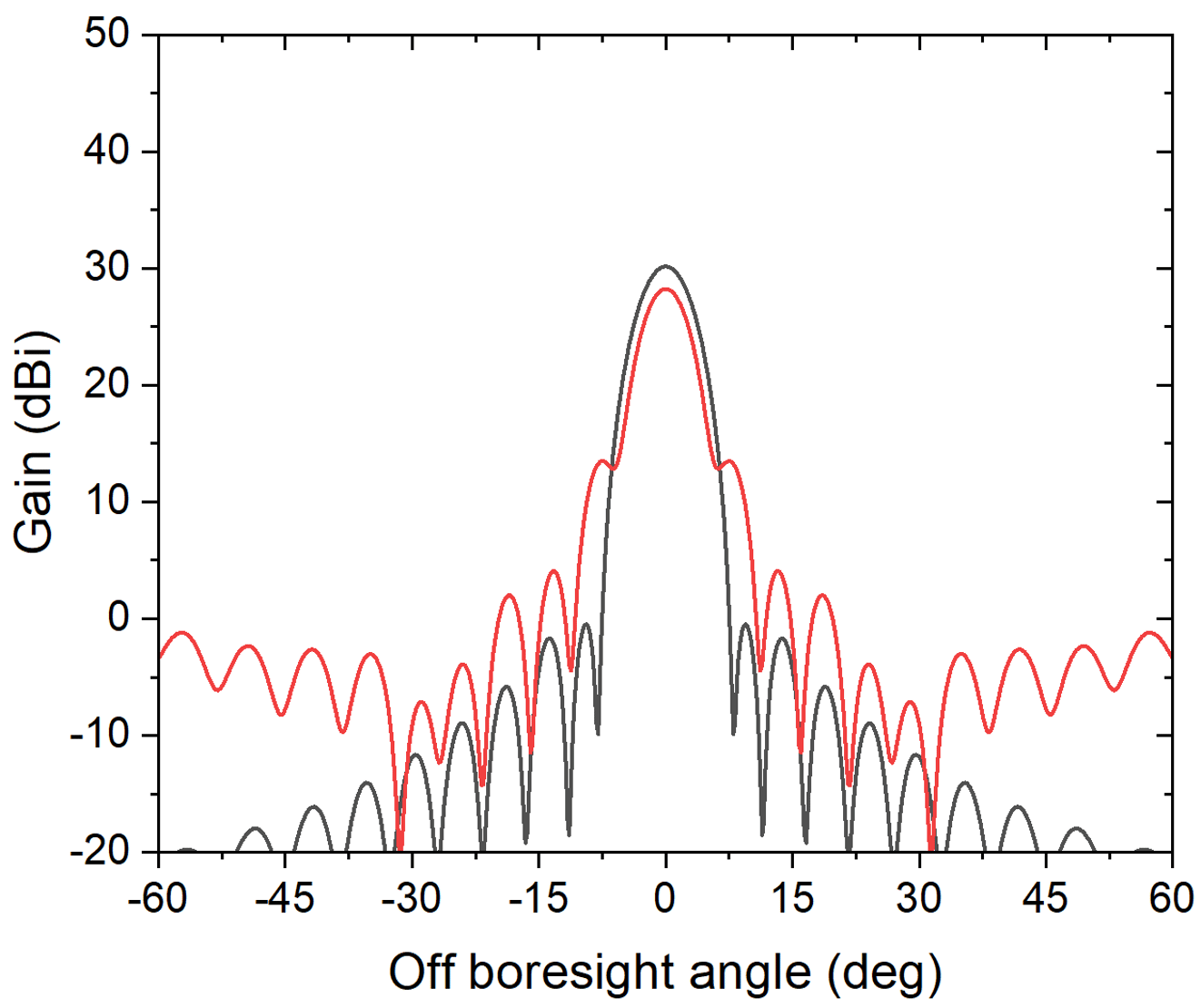}
         \caption{10 MHz}
     \end{subfigure}
     \hfill
     \begin{subfigure}[b]{0.48\textwidth}
         \centering
         \includegraphics[width=\textwidth]{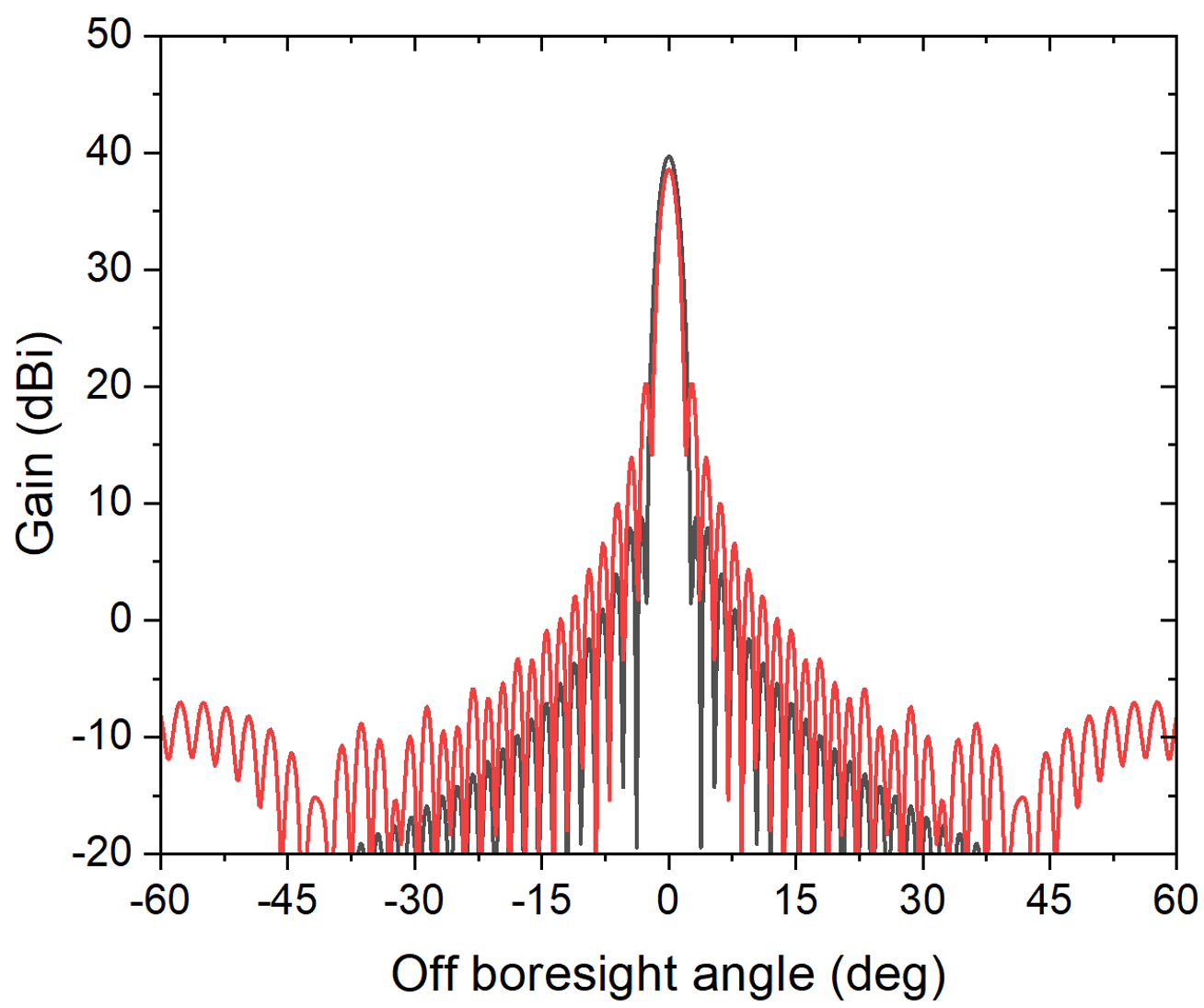}
         \caption{30 MHz}
     \end{subfigure}
     \hfill
     \begin{subfigure}[b]{0.48\textwidth}
         \centering
         \includegraphics[width=\textwidth]{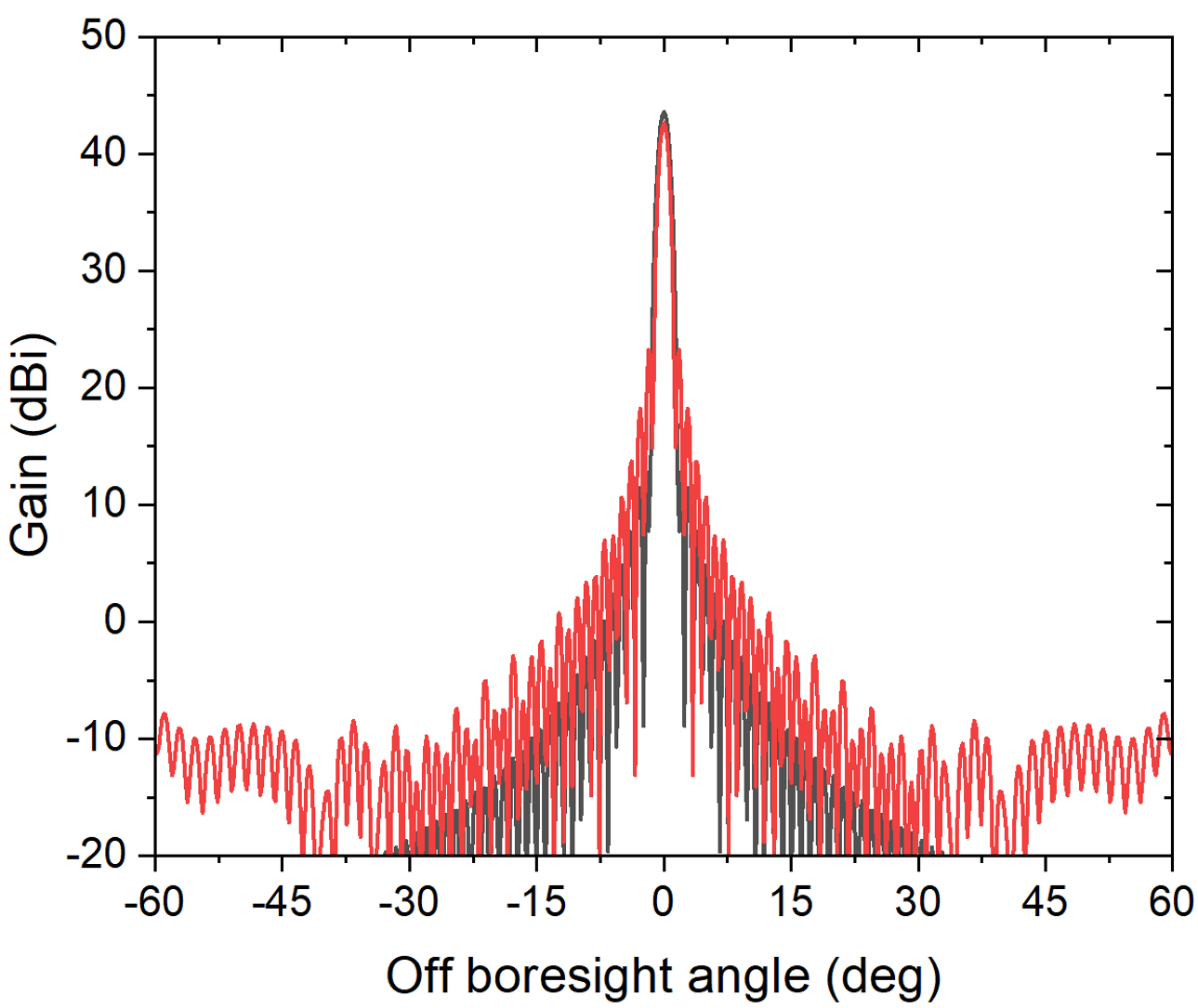}
         \caption{47 MHz}
     \end{subfigure}
    \caption{Comparison of reflector antenna performance with ideal feed and LPDA feed (-- Ideal gaussian feed, \textcolor{red}{--} LPDA feed)}
    \label{fig:RF_LPDA_comparision}
\end{figure}

The radiation performance of the 350m reflector for an ideal gaussian feed and the LPDA feed has been compared across 4.7-47 MHz frequency band is shown in Fig. \ref{fig:RF_LPDA_comparision}. An ideal feed design assumes an edge taper of -12dB at 53$^{\circ}$. A gain of 23.6 dBi and 43.6 dBi can be obtained at 4.7 MHz and 47 MHz, respectively. These are the highest achievable gain values with highest illumination and spillover efficiency. The LPDA feed radiation patterns from CST Microwave Studio have been imported in TICRA GRASP and used as spherical wave expansion. We can observe that for higher frequency end, the RF performance is similar for both LPDA and ideal gaussian feeds with slight increase in the side lobe levels. However, at 4.7 MHz, due to the less directive nature of the LPDA feed, spillover loss is higher, thus reducing the gain in forward direction by approximately 4 dBi, while increasing the side lobe levels (Table \ref{tab:RF_ideal_LPDA}). 

\begin{table}[!h]
\centering
\begin{tabular}{ |p{2in}||p{1in}|p{1in}|p{1in}|p{1in}|  }
\hline
Feed & 4.7 MHz & 10 MHz & 30 MHz & 47 MHz \\
\hline
\hline
Ideal Gaussian (-12 dB taper) & 23.61 dBi & 30.16 dBi & 39.71 dBi & 43.61 dBi \\
\hline
LPDA feed & 19.66 dBi & 28.24 dBi & 38.6 dBi & 42.64 dBi \\
\hline

\end{tabular}
\caption{Reflector antenna gain comparison for ideal gaussian beam and LPDA feed}
\label{tab:RF_ideal_LPDA}
\end{table}

\begin{figure}[!h]
     \centering
     \begin{subfigure}[b]{0.48\textwidth}
         \centering
         \includegraphics[width=\textwidth]{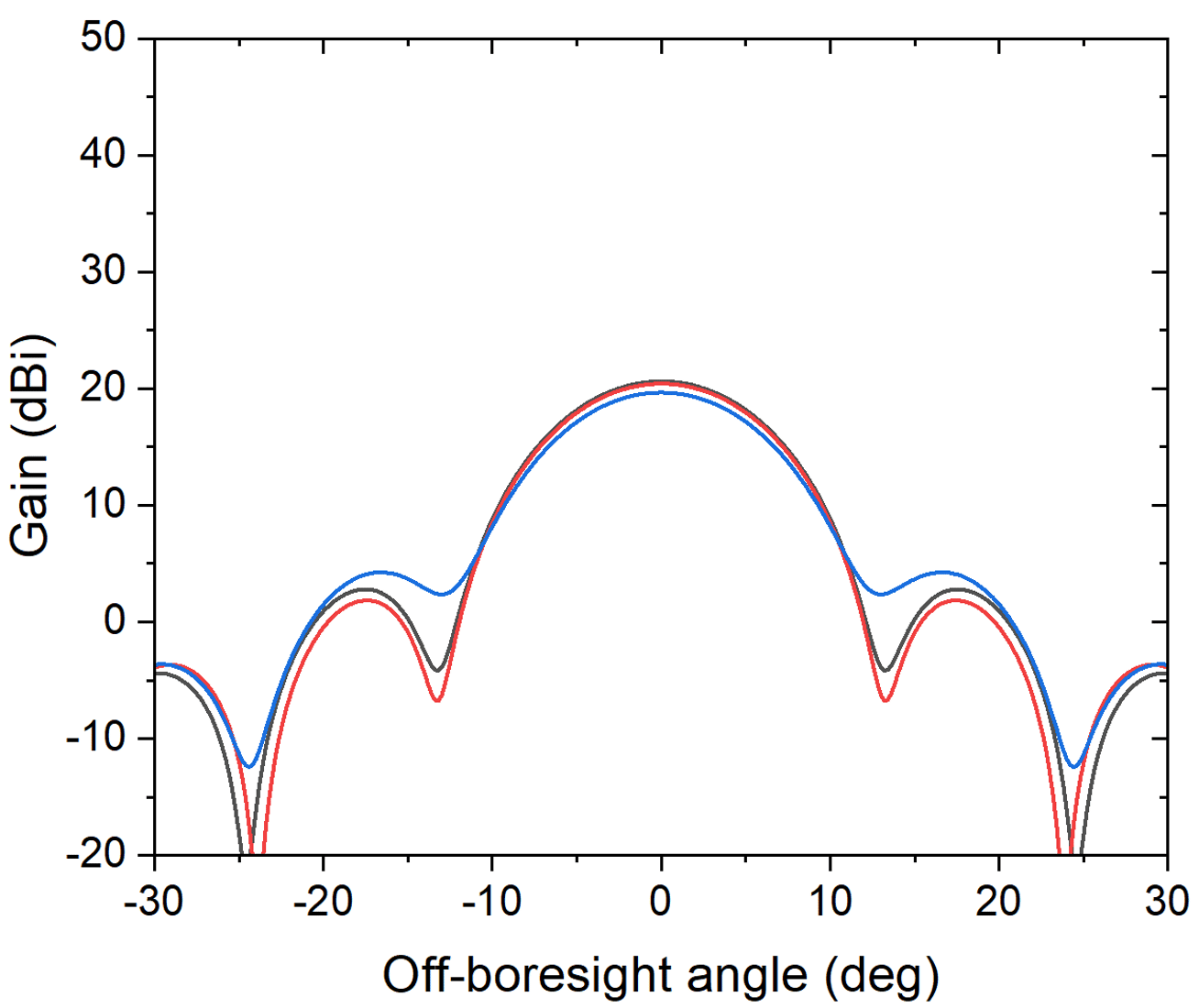}
         \caption{4.7 MHz}
     \end{subfigure}
     \hfill
     \begin{subfigure}[b]{0.48\textwidth}
         \centering
         \includegraphics[width=\textwidth]{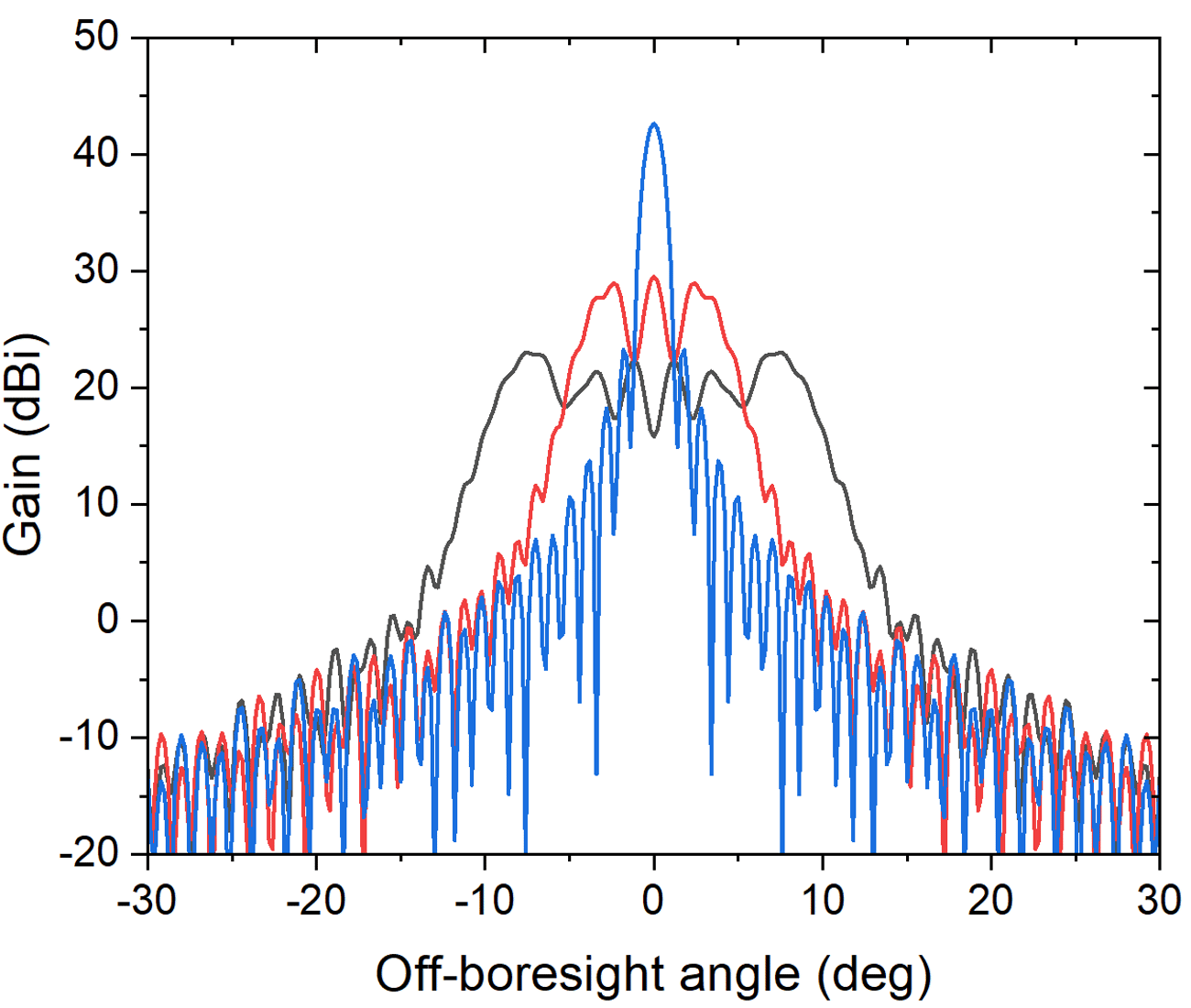}
         \caption{47 MHz}
     \end{subfigure}
     \hfill
     \begin{subfigure}[b]{0.6\textwidth}
         \centering
         \includegraphics[width=\textwidth]{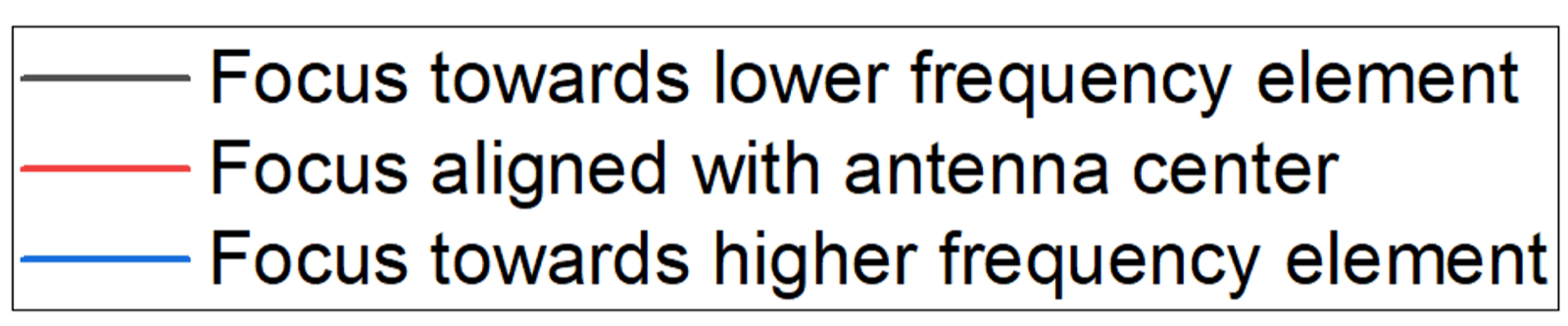}
     \end{subfigure}
    \caption{Effect of feed offset phase center from focal point}
    \label{fig:RF_feed_offset}
\end{figure}

Another reason for the reduction in gain at 4.7 MHz is the offset in the feed antenna phase center from the reflector focal point as shown in Fig. \ref{fig:RF_feed_offset}. As the bandwidth requirement is 10:1, the phase center of LPDA also changes with respect to frequency depending upon the resonating dipoles position. It can be observed from Fig. \ref{fig:RF_feed_offset} that the higher frequency performance is heavily dependent on LPDA position as the change is significant in terms of the wavelength. The LPDA thus needs to be positioned in such a way that the dipoles resonating towards high frequency side align with the reflector focal point. For a longer LPDA, the errors due to phase centre offset amplify, thus putting an upper bound on the LPDA antenna length, and in turn, the antenna gain. The feed blockage has been computed as 0.1 dB and 0.35 dB for 4.7 MHz and 47 MHz, respectively. Thus LPDA with larger spacing and more number of dipoles can result in a more focused beam to illuminate the reflector, however, at a cost of larger size, feed blockage and phase centre offset. 

In order to account for the misalignment of the feed during deployment, feed has been displaced upto 1 m in vertical and horizontal directions. Table III presents the effect of the feed misalignment. The feed displacement in the vertical direction has opposite effect on the low and high frequency ends, similar to the phase center offset. However, in both the cases, the losses are lower than 0.1 dB. When the feed is displaced by 1 m in the horizontal direction the beam squints by 2$^{\circ}$, however, as we are looking for sky averaged signal it does not affect the measurement.

\begin{table}[!h]
\centering
\begin{tabular}{ |p{2in}||p{1in}|p{1in}||p{1in}|p{1in}| }
\hline
 & \multicolumn{2}{c||}{4.7 MHz} & \multicolumn{2}{c|}{47 Mhz} \\
\hline
Misalignment & Loss (dB) & Beam pointing ($^{\circ}$) & Loss (dB) & Beam pointing ($^{\circ}$) \\
\hline
Vertical 0.5 m & -0.046 dB & 0$^{\circ}$ & 0.043 dB & 0$^{\circ}$ \\
\hline
Vertical 1 m & -0.092 dB & 0$^{\circ}$ & 0.11 dB & 0$^{\circ}$ \\
\hline
Vertical -0.5 m & 0.043 dB & 0$^{\circ}$ & -0.018 dB & 0$^{\circ}$ \\
\hline
Vertical -1 m & 0.085 dB & 0$^{\circ}$ & -0.007 dB & 0$^{\circ}$ \\
\hline
Horizontal .5 m & 0.01 dB & 1$^{\circ}$ & 0.046 dB & 1$^{\circ}$ \\
\hline
Horizontal 1 m & 0.01 dB & 2$^{\circ}$ & 0.07 dB & 2$^{\circ}$ \\
\hline

\end{tabular}
\caption{Effect of feed position misalignment}
\label{tab:RF_feed_misalignment}
\end{table}

\section{Reflector Design and RF Performance}

\begin{figure}[!h]
    \centering
    \includegraphics[width=0.6\columnwidth]{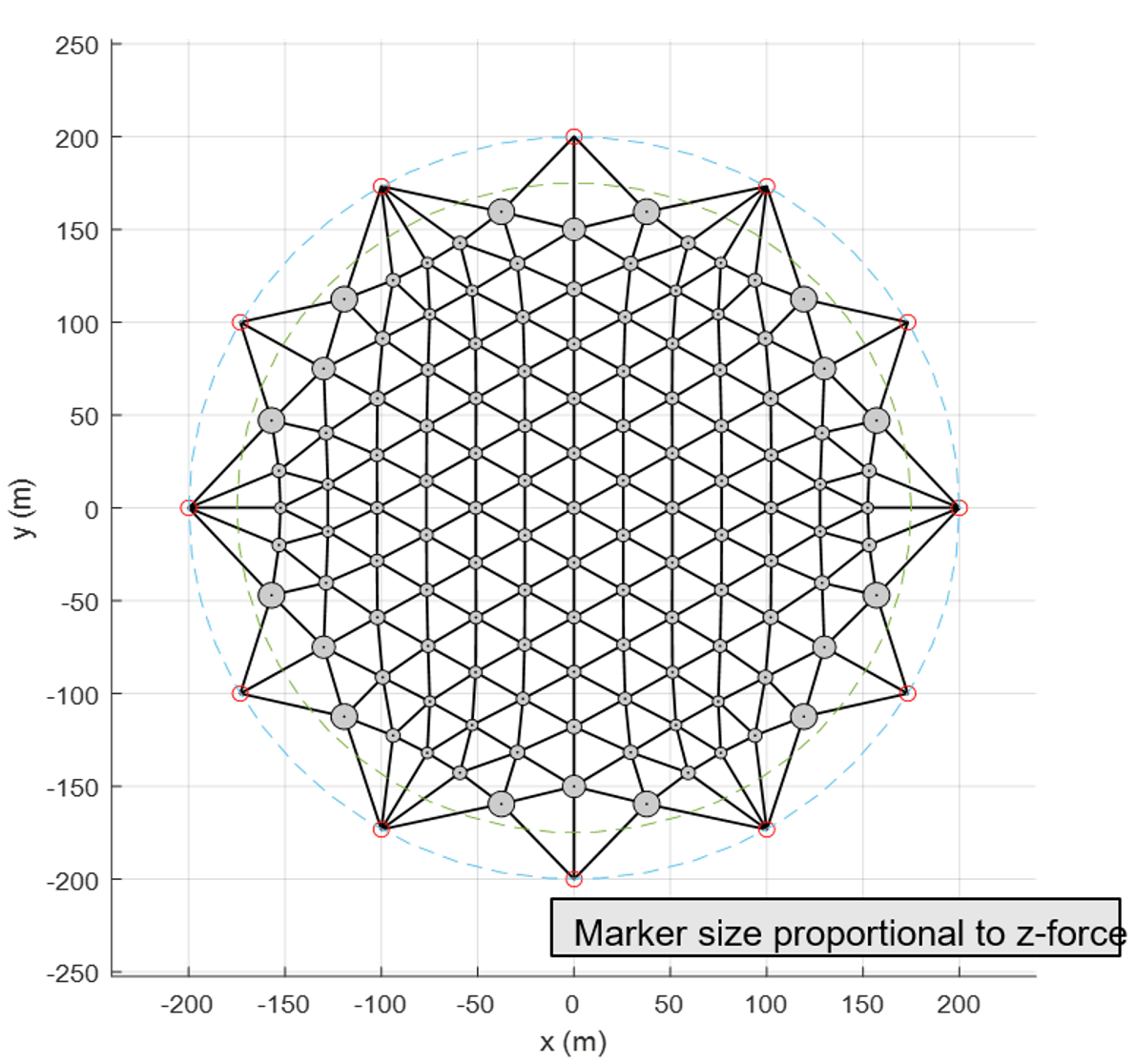}
    \caption{Faceted reflector surface (from \cite{Ref:Arya23_LCRT})}
    \label{fig:RF_Faceted_reflector}
\end{figure}

For the implementation of the large parabolic reflector, the structural shape and the RF reflection functions have been decoupled. The structure is obtained using a tensioned cable network, and the RF reflection is obtained using a compliant metallic mesh \cite{Ref:Arya23_LCRT}. The reflector attains the shape by hanging from the crater rim through the faceted structure with distributed weight on the nodes. The current 350m reflector has been discretized using 151 interior nodes, 24 fringe nodes and 12 anchor nodes, with the facet length of 29.6m (Fig. \ref{fig:RF_Faceted_reflector}). Overall, the effect of manufacturing error, pulley positioning error and thermal fluctuations has been accounted in the form of surface RMS error of approximately 0.64m, which results in the reflector shape error of 0.6 dB and 6 dB at 4.7MHz and 47MHz \cite{Ref:Arya23_LCRT}. Out of these sources of error, the discretization (as designed) error could be accounted for in the RF simulations and partially countered by optimizing the feed position relative to the focal point of the resultant surface. However, the others sources of uncertainty like the positioning of the anchors, cable length, failure of one or more support cables, thermal distortions are random errors and will emerge during the deployment and operation.

The discretized surface has been included in the simulations with linear interpolation between the nodes, and it results in 0.05dB and 0.4dB loss at 4.7MHz and 47MHz, respectively suggesting an optimal choice of facets length (Table \ref{tab:reflector_faceting}).

\begin{table}[!h]
\centering
\begin{tabular}{ |p{1in}|p{1in}|p{1in}|p{1in}|p{1in}|p{1in}| }
\hline
Frequency & Ideal Parabolic Reflector Gain (dBi) & Faceted reflector Gain (dBi) & Faceting loss (dB) & Faceted + Meshed reflector gain (dBi) & Loss due to Meshing (dB) \\
\hline
4.7 MHz & 20.061 & 20.011 & 0.05 & 20.011 & 0 \\
\hline
10 MHz & 28.59 & 28.526 & 0.065 & 28.526 & 0 \\
\hline
30 MHz & 39.019 & 38.717 & 0.302 & 38.715 & 0.002 \\
\hline
47 MHz & 43.058 & 42.662 & 0.396 & 42.654 & 0.008 \\
\hline
\end{tabular}
\caption{Effect of faceting and wire meshing on the reflector antenna performance}
\label{tab:reflector_faceting}
\end{table}

\begin{figure}[!h]
     \centering
     \begin{subfigure}[b]{0.48\textwidth}
         \centering
         \includegraphics[width=\textwidth]{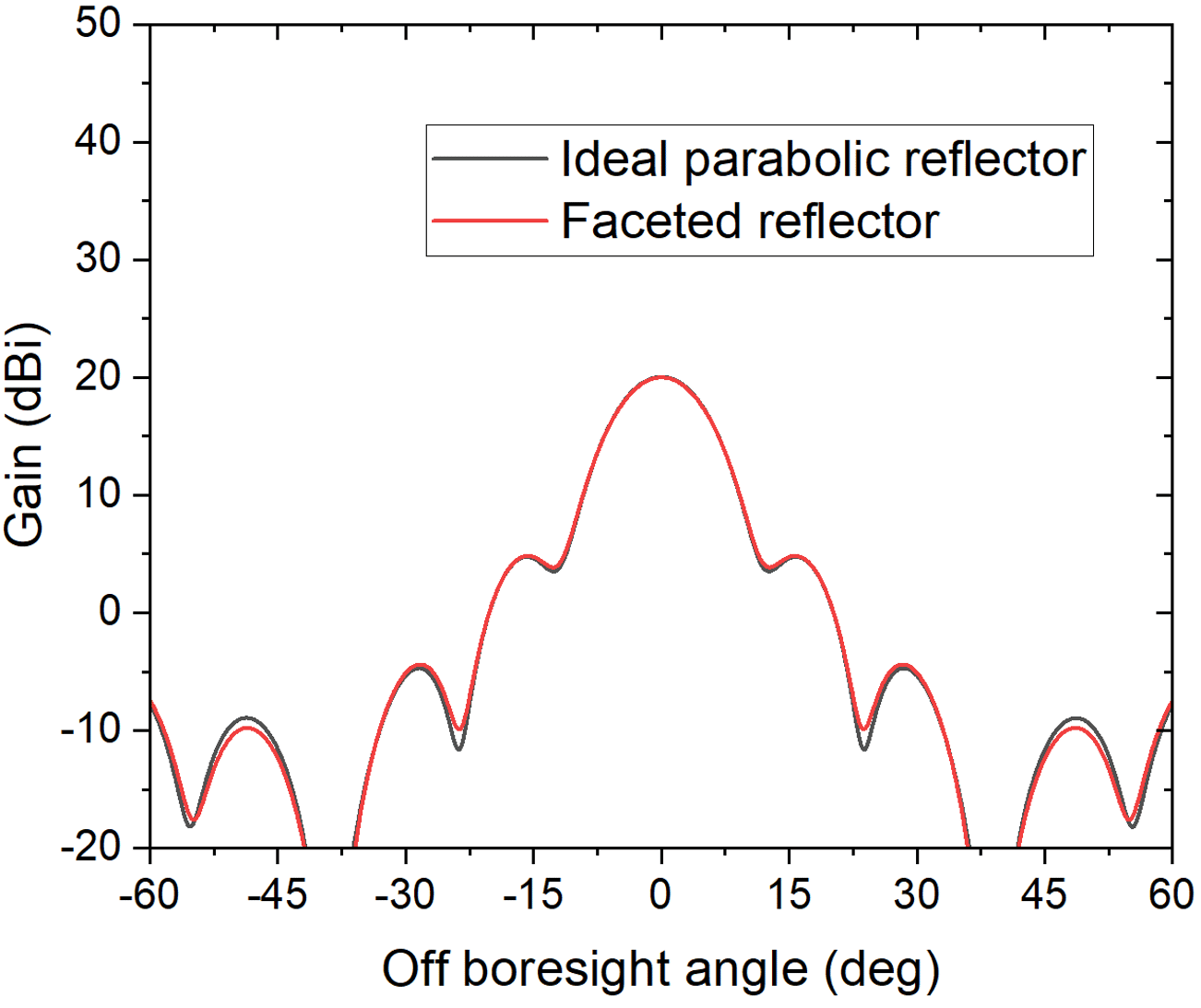}
         \caption{4.7 MHz}
     \end{subfigure}
     \hfill
     \begin{subfigure}[b]{0.48\textwidth}
         \centering
         \includegraphics[width=\textwidth]{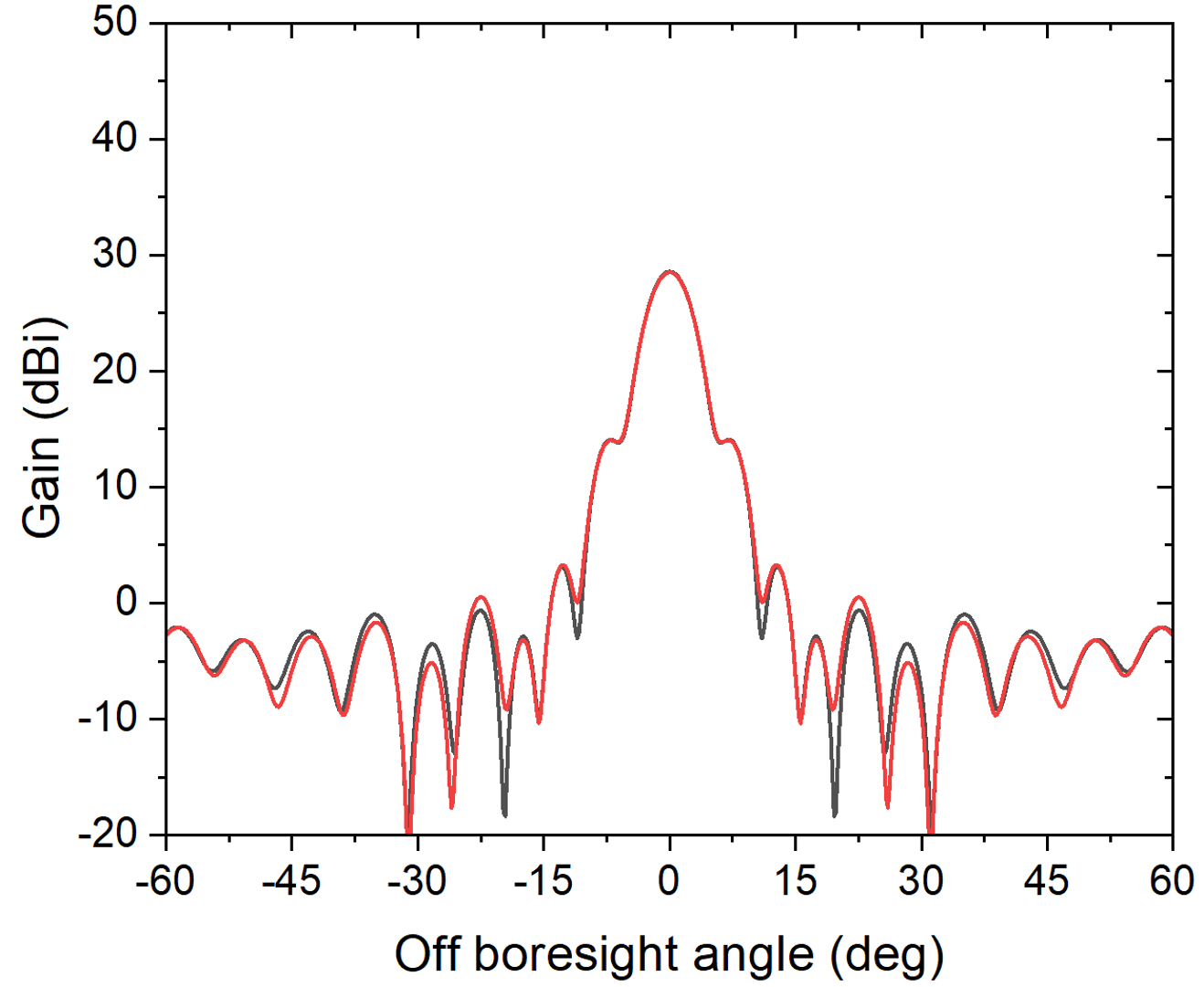}
         \caption{10 MHz}
     \end{subfigure}
     \hfill
     \begin{subfigure}[b]{0.48\textwidth}
         \centering
         \includegraphics[width=\textwidth]{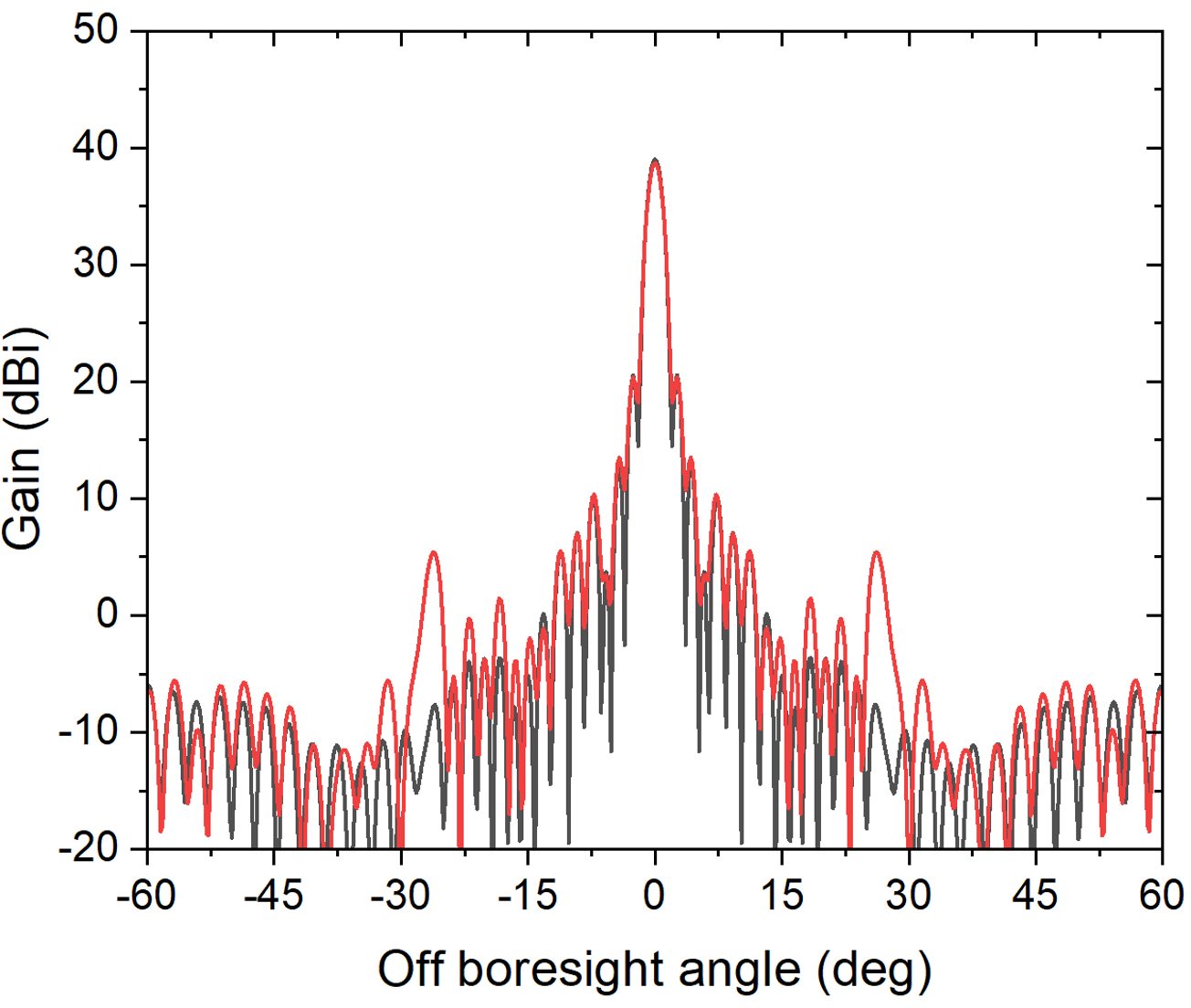}
         \caption{30 MHz}
     \end{subfigure}
     \hfill
     \begin{subfigure}[b]{0.48\textwidth}
         \centering
         \includegraphics[width=\textwidth]{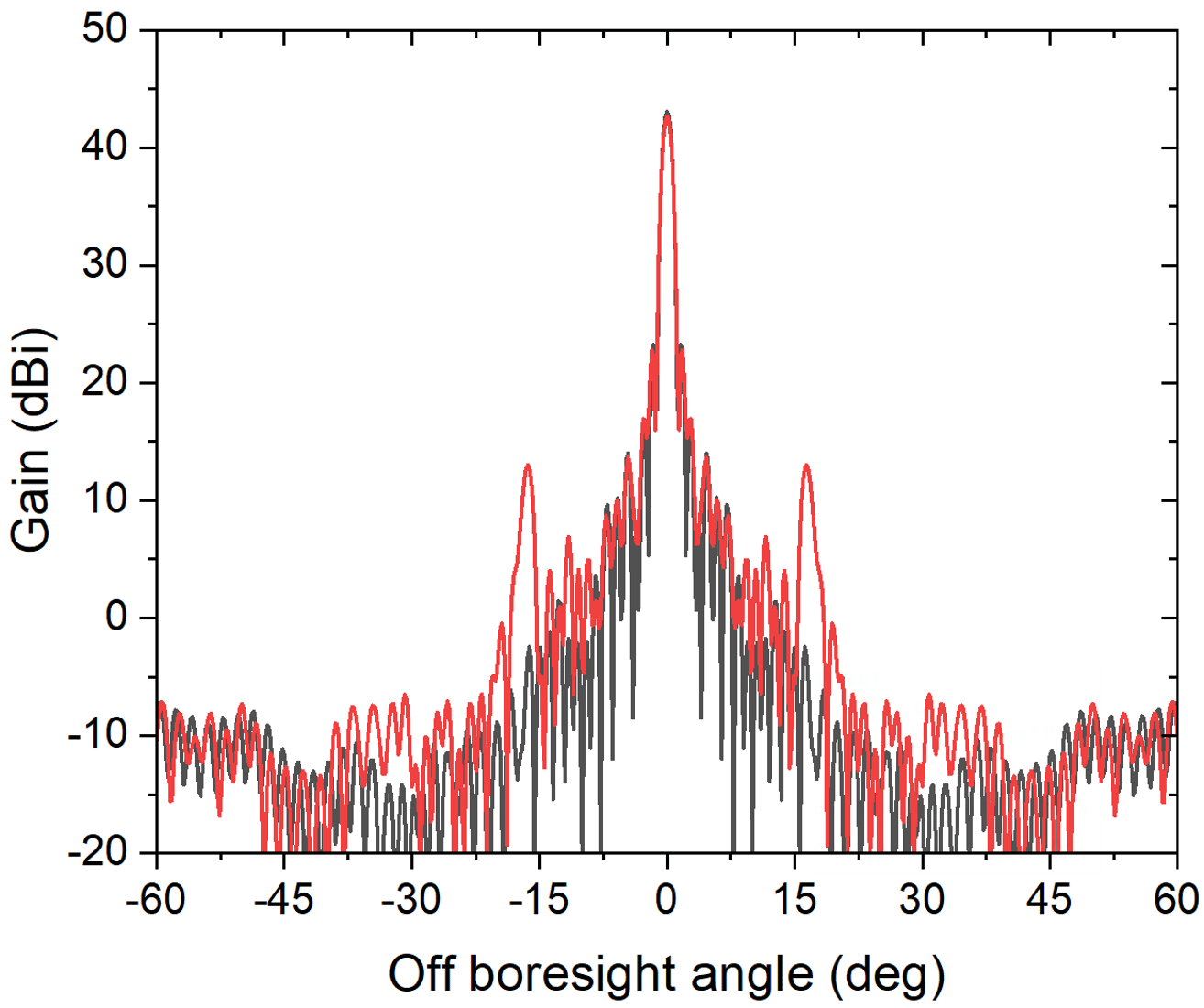}
         \caption{47 MHz}
     \end{subfigure}
    \caption{Effect of surface faceting on antenna radiation patterns }
    \label{fig:RF_reflector_faceting}
\end{figure}

The slightly higher values of gain as compared to Table \ref{tab:RF_ideal_LPDA} for ideal parabolic reflector are due to the presence of fringe nodes in the reflector rim to support the cables to the anchor while maintaining the parabolic shape over 350 m diameter surface. Fig. \ref{fig:RF_reflector_faceting} presents the effect of surface inaccuracy on the radiation pattern for the reflector antenna. An increase in side lobes can be observed as the frequency increases. Towards the high frequency end, the grating lobes appear in the sky field of view, however, their levels are 30 dB down from the main lobe. Also, it is worth mentioning, that the performance towards the higher frequency end could be improved using denser nodes for the surface implementation, however, this would increase the mass and cost of the structure considerably.

\begin{table}[!h]
\centering
\begin{tabular}{ |p{0.75in}||p{0.75in}||p{0.75in}||p{0.75in}|p{0.75in}|p{0.75in}|p{0.75in}|  }
\hline
Gap & OPI & Wire diameter & \multicolumn{4}{c|}{Gain (dBi)} \\
\hline
 & & & 4.7MHz & 10MHz & 30MHz & 47MHz \\
\hline
\hline
Ideal & 0 & - & 23.61 & 30.16 & 39.71 & 43.61 \\
\hline
25.4 mm & 1 & 0.025 mm & 23.61 & 30.16 & 39.7 & 43.6 \\
\hline
25.4 cm & 0.1 & 0.25mm & 23.61 & 30.13 & 39.43 & 42.97 \\
\hline
50 cm & 0.05 & 0.5mm & 23.59 & 30.05 & 38.75 & 41.55 \\
\hline
1 m & 0.025 & 1mm & 23.51 & 29.71 & 36.72 & 38.26 \\
\hline

\end{tabular}
\caption{RF Gain (measured in dBi) with mesh spacing for 350 reflector}
\label{tab:RF_reflector_OPI}
\end{table}

\begin{figure}[!h]
     \centering
     \begin{subfigure}[b]{0.48\textwidth}
         \centering
         \includegraphics[width=\textwidth]{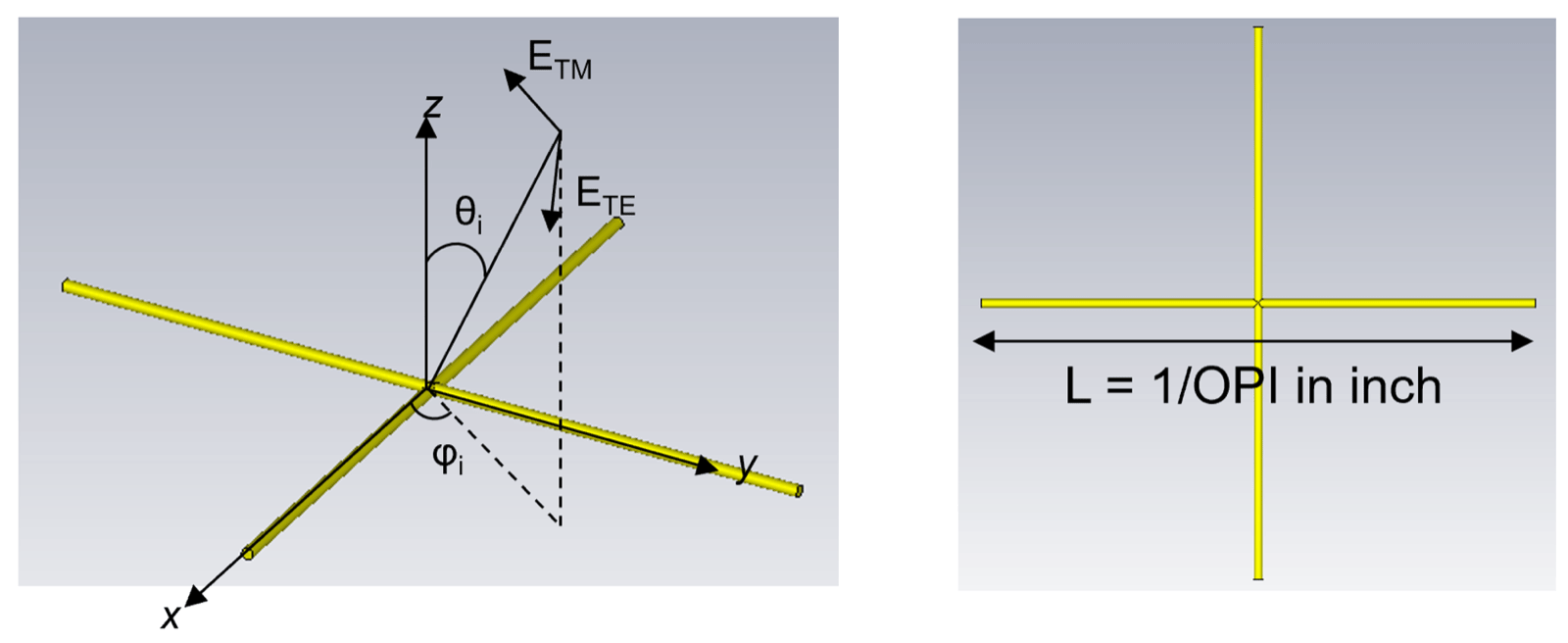}
         \caption{Unit cell used to characterize gain loss caused by mesh OPI.}
     \end{subfigure}
     \hfill
     \begin{subfigure}[b]{0.48\textwidth}
         \centering
         \includegraphics[width=\textwidth]{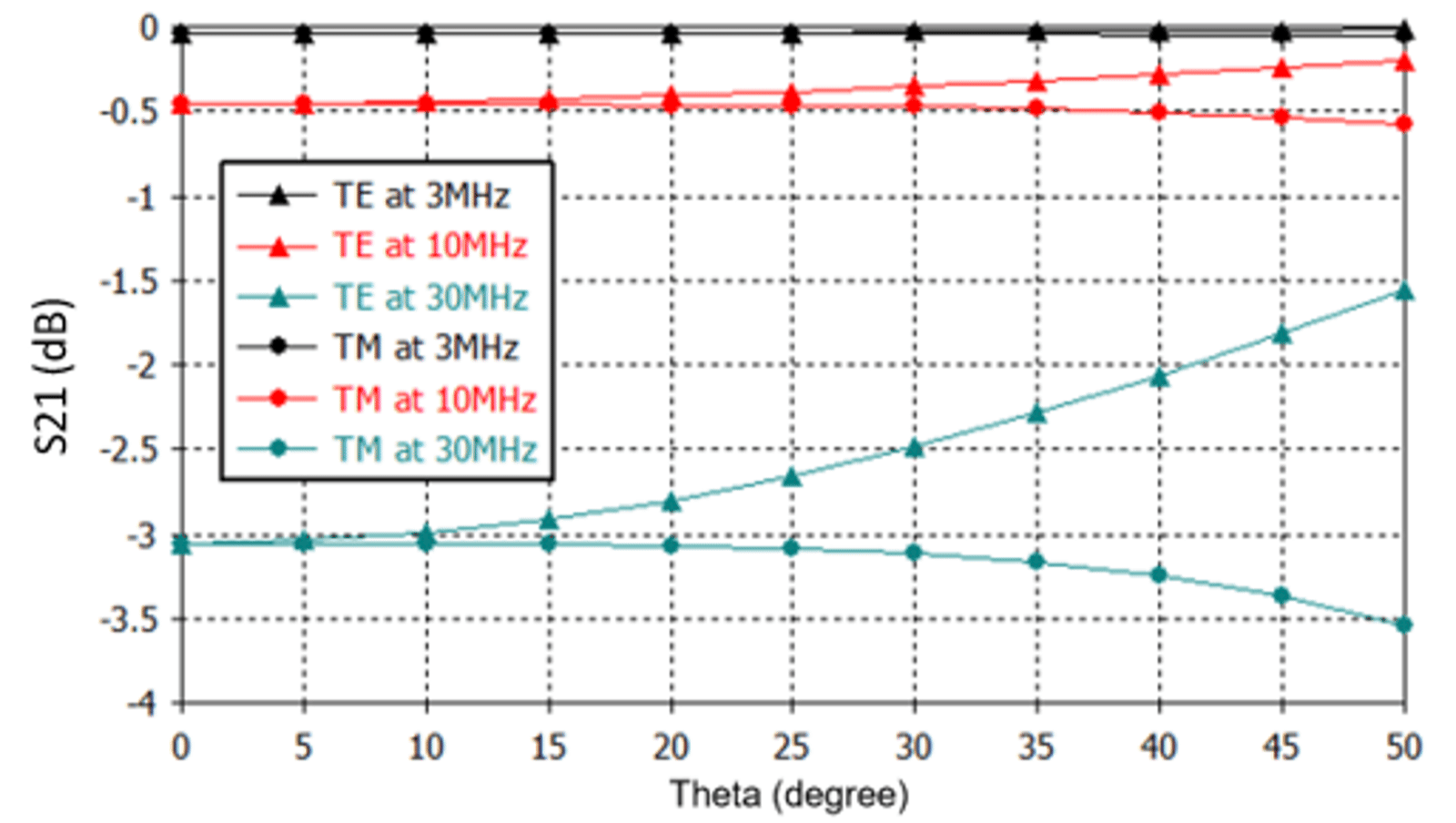}
         \caption{Insertion Loss for mesh OPI of 0.0254 for 3, 10 and 30 MHz.}
     \end{subfigure}
    \caption{Characterizing effect of mesh OPI}
    \label{fig:RF_OPI_loss}
\end{figure}

The RF reflection is achieved using a compliant gold-coated molybdenum wire mesh stretched between the tensioned cables. On Earth, RF telescopes have mesh spacing of $\lambda$/20 for the minimum wavelength in order to achieve near-ideal RF performance, however, due to the mass considerations it is not feasible for LCRT. The current state of the art of the art for the available meshes is approximately 5 openings per inch (OPI) \cite{Ref:Arya23_LCRT} but is expected to scale up to 1 OPI. Table \ref{tab:RF_reflector_OPI} compares the reflector gain values for different OPI meshes against the ideal solid parabolic reflector. It can be observed that as the mesh spacing increases, the antenna gain reduces due to the RF losses as compared to an ideal reflector. This effect is more pronounced in the higher frequency side due to the mesh opening being a significant portion of wavelength. For 1 OPI mesh, the losses are negligible, and the RF calculations predict that we can accommodate 20 times sparser mesh (0.05 OPI), with 2 dB loss at the highest frequency of 47MHz. In addition to the surface of the reflector, the mesh OPI loss should be assessed carefully. Periodic boundary conditions along with Floquet port excitations was used to perform a full wave simulation of the mesh in CST MWS (Fig. \ref{fig:RF_OPI_loss}). The loss caused by OPI was carefully assessed from 3MHz to 30MHz for a mesh OPI of 0.0254 which corresponds to gaps of 1m. It can be seen that the losses are negligible up to 10MHz while increase drastically at the upper frequency band. While this is a preliminary study, more effort will be made to find the ideal trade between mass and RF performance across the entire frequency band. However, this plot gives an insight on how the mesh OPI will be critical for this mission. More information about mesh OPI modelling and prediction of gain loss can be found in \cite{Ref:Manohar2016characterization,Ref:Chahat2020radar}. The results reported in Table \ref{tab:RF_reflector_OPI} are in agreement with the results obtained using the full wave simulation.

The key components in the LCRT reflector thus span six orders of magnitude, i.e., the reflector is 350 m in diameter, while the wires used in the mesh are ~0.25 mm in diameter and hence present significant challenges in the analysis and deployment of the structure. Multiple studies are being conducted to converge on a feasible solution which can result in a feed and reflector combination to maximize the antenna efficiency and to maintain loss under the science traceability matrix requirements. LCRT only operates during the lunar nights, when the temperature variation is limited to 10 K. Hence, even though, the detector needs to maintain its structural integrity under large thermal fluctuations (100$^{\circ}$C to -173$^{\circ}$C), the parabolic shape should be necessarily maintained only during lunar nights for efficient RF performance.

\begin{figure}[!h]
     \centering
     \begin{subfigure}[b]{0.48\textwidth}
         \centering
         \includegraphics[width=\textwidth]{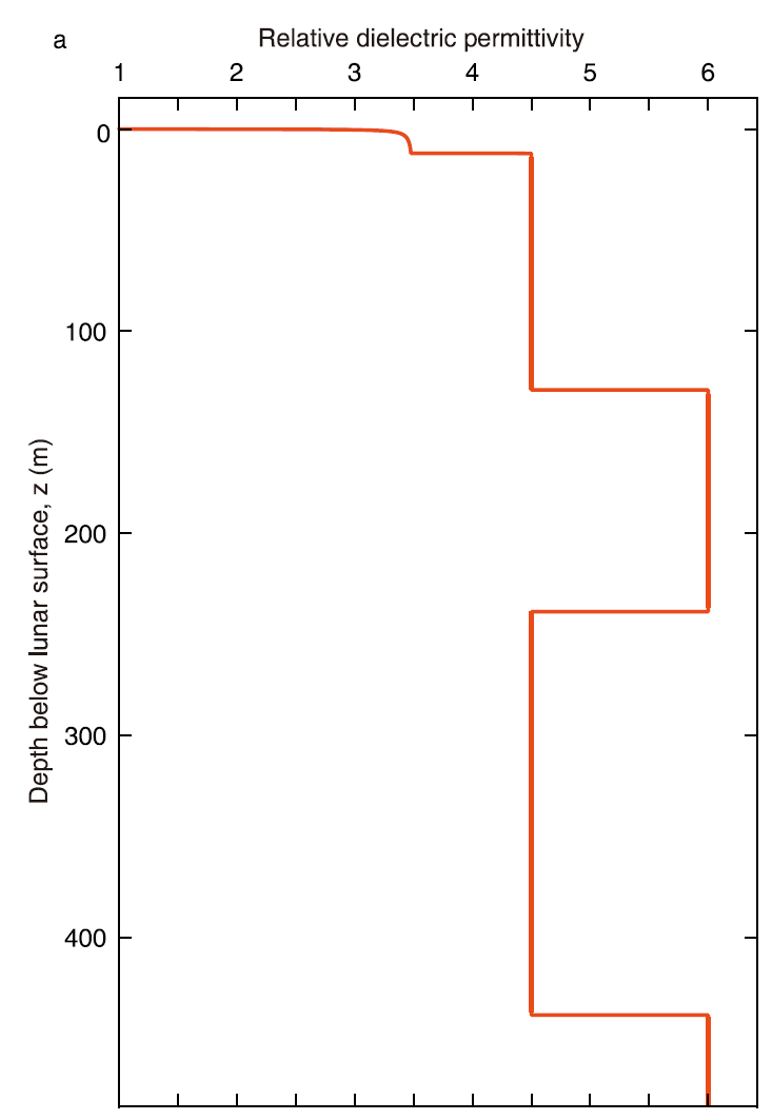}
         \caption{Measured lunar regolith dielectric constant at Chang’E 4 landing site in South Pole Aitken Basin \cite{ref:Chang'e4}}
             \label{fig:RF_regolith_data_ChangE}
     \end{subfigure}
     \hfill
     \begin{subfigure}[b]{0.48\textwidth}
         \centering
         \includegraphics[width=\textwidth]{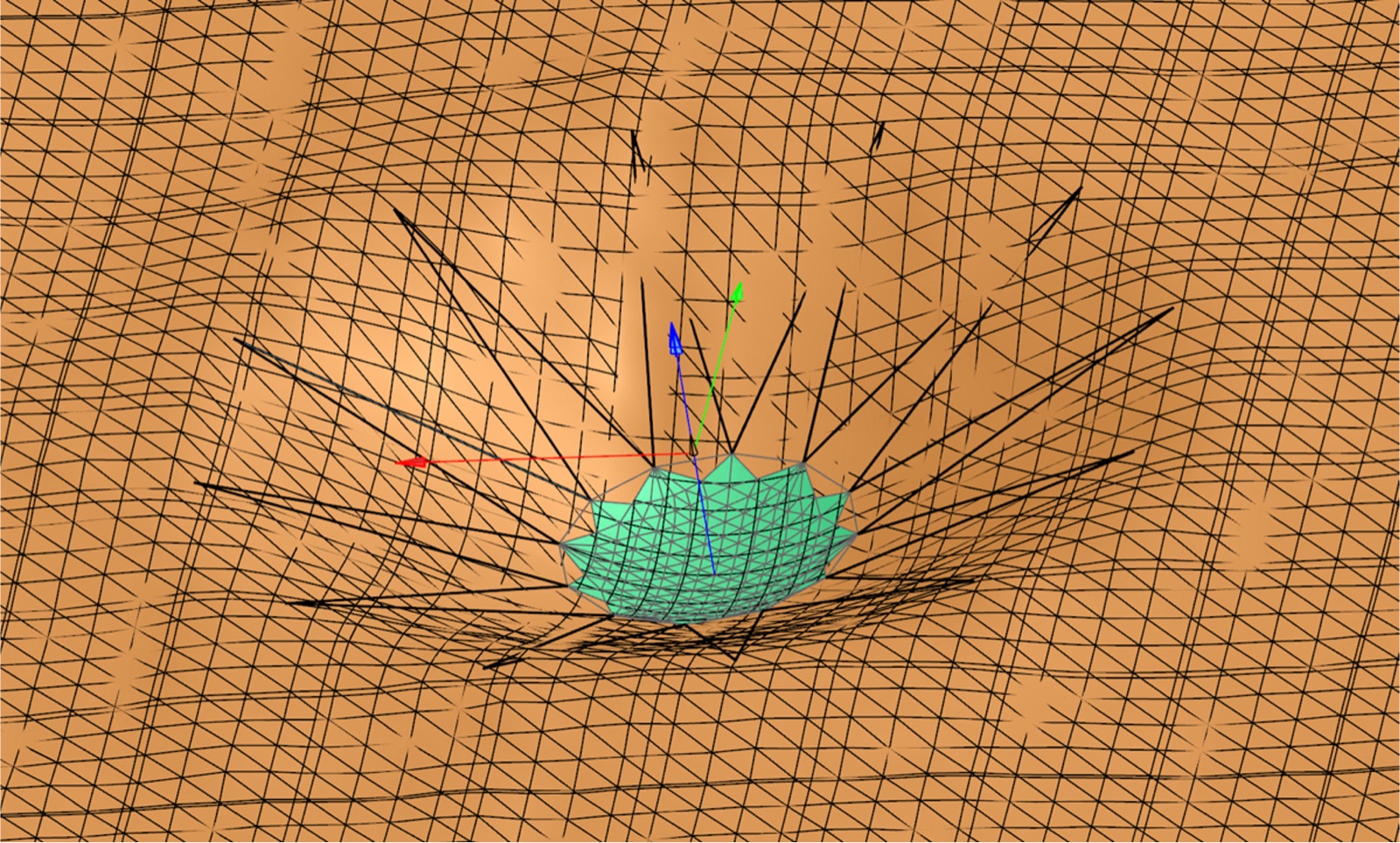}
         \caption{RF Modelling of the feed, reflector and lunar crater in GRASP}
             \label{fig:RF_regolith_sims_GRASP}
     \end{subfigure}
    \caption{Measured lunar regolith data and RF modelling of LCRT in the lunar crater}
    \label{fig:RF_regolith_data_sims}
\end{figure}

\section{RF Performance in Lunar Crater \label{sec:RF_lunar_crater}}

Based on the Lunar Reconnaissance Orbiter Camera (LROC) database \cite{Ref:Robbins2019}, an appropriately sized lunar crater with 1.3 km diameter and 275m depth has been chosen on the farside of the moon. Though, there is less information available about the lunar regolith behavior, recent measurements by Chang’E 4 provides information about the lunar regolith dielectric constant and loss tangent values up to 400m depth (Fig. \ref{fig:RF_regolith_data_ChangE}) \cite{ref:Chang'e4}. It has been reported that for the first 50m depth, the dielectric constant varies from 1 to 4.5, and the next 400m regolith has a dielectric constant in 4.5-6 range. Also, the loss tangent for the upper layers is 0.007 and the lower layers are more lossy with the loss tangent of approximately 0.015. With the available DEM of the crater with positions at 10 m discrete intervals, the crater structure was imported into GRASP simulations and was assigned the dielectric variation as observed from the Chang’E 4 data. The RF model of the feed, reflector and lunar crater has been shown in Fig. \ref{fig:RF_regolith_sims_GRASP}. The reflector is placed in the center of the crater at a height of 10m from the crater floor, as an approximation of how the reflector would be lifted above the ground, while still being connected to the lander. 

\begin{figure}[!h]
     \centering
     \begin{subfigure}[b]{0.48\textwidth}
         \centering
         \includegraphics[width=\textwidth]{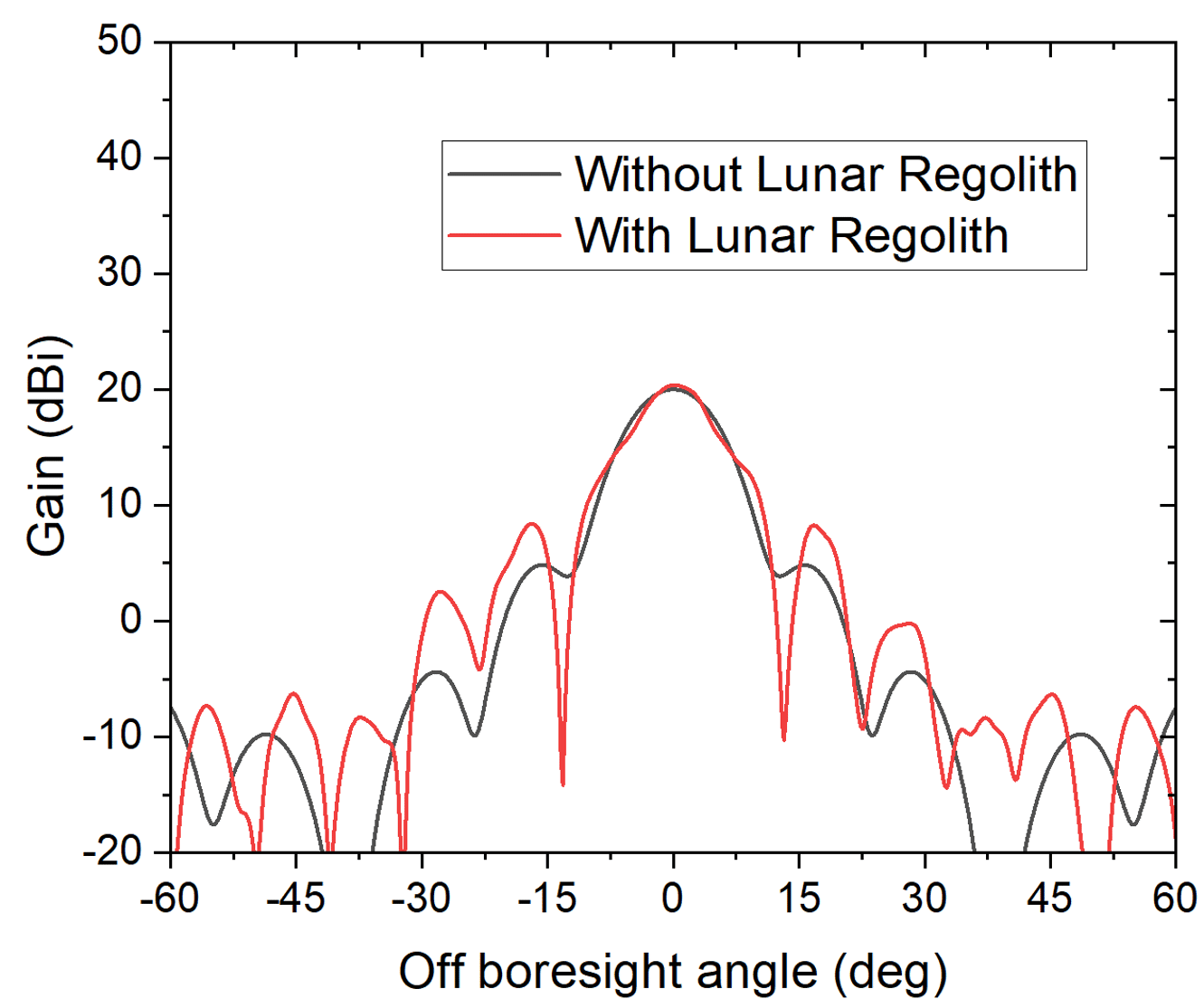}
         \caption{4.7 MHz}
     \end{subfigure}
     \hfill
     \begin{subfigure}[b]{0.48\textwidth}
         \centering
         \includegraphics[width=\textwidth]{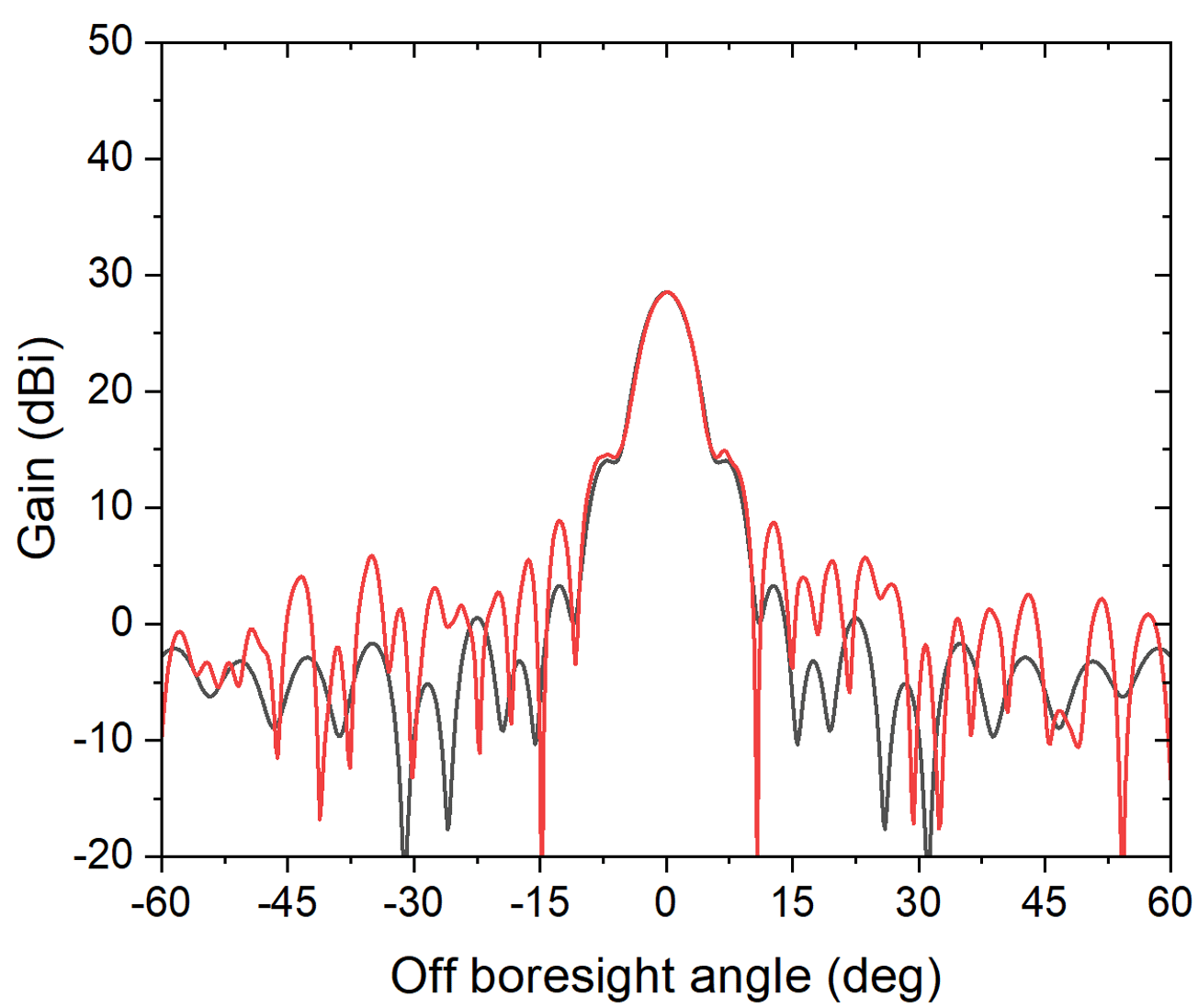}
         \caption{10 MHz}
     \end{subfigure}
     \hfill
     \begin{subfigure}[b]{0.48\textwidth}
         \centering
         \includegraphics[width=\textwidth]{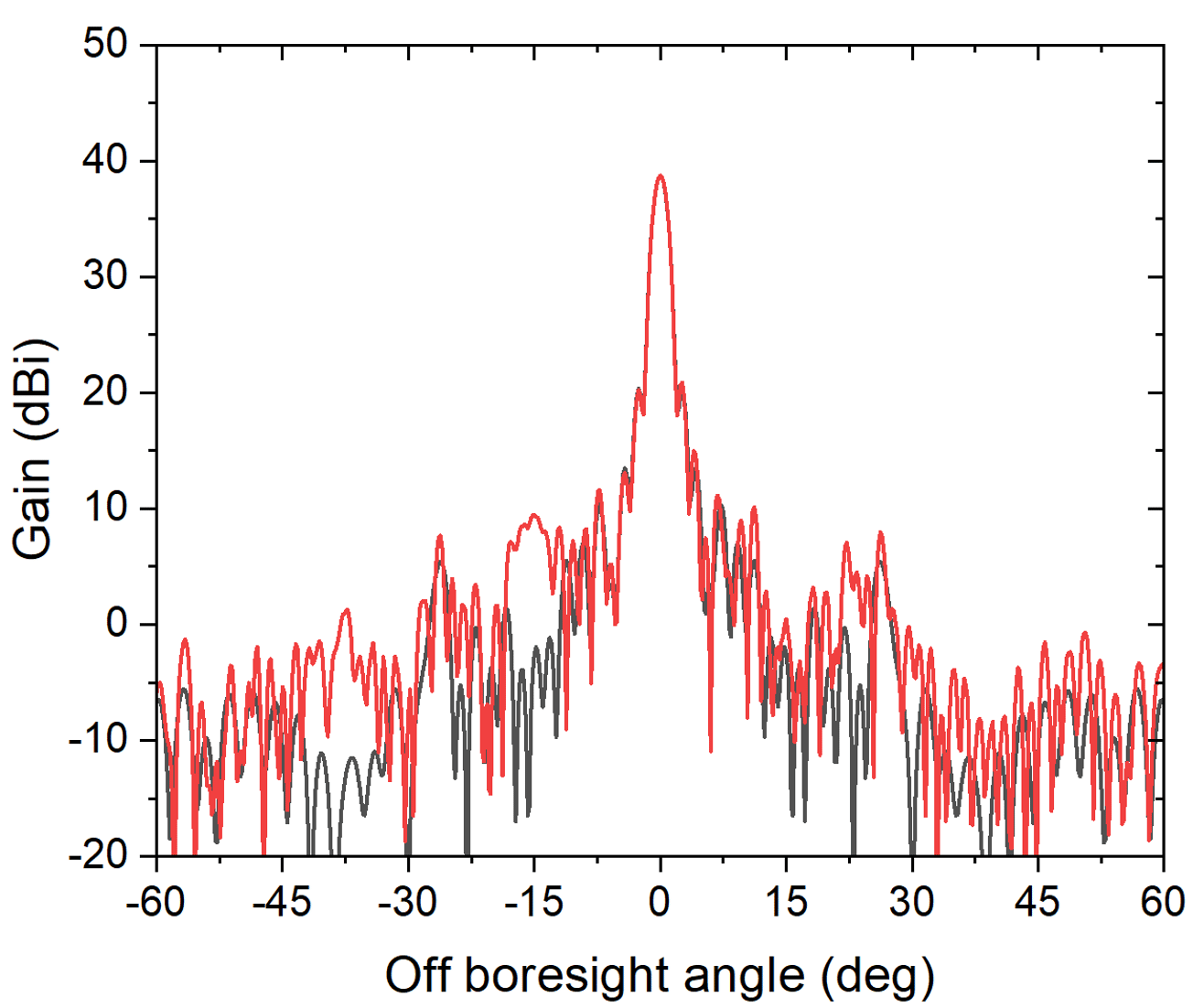}
         \caption{30 MHz}
     \end{subfigure}
     \hfill
     \begin{subfigure}[b]{0.48\textwidth}
         \centering
         \includegraphics[width=\textwidth]{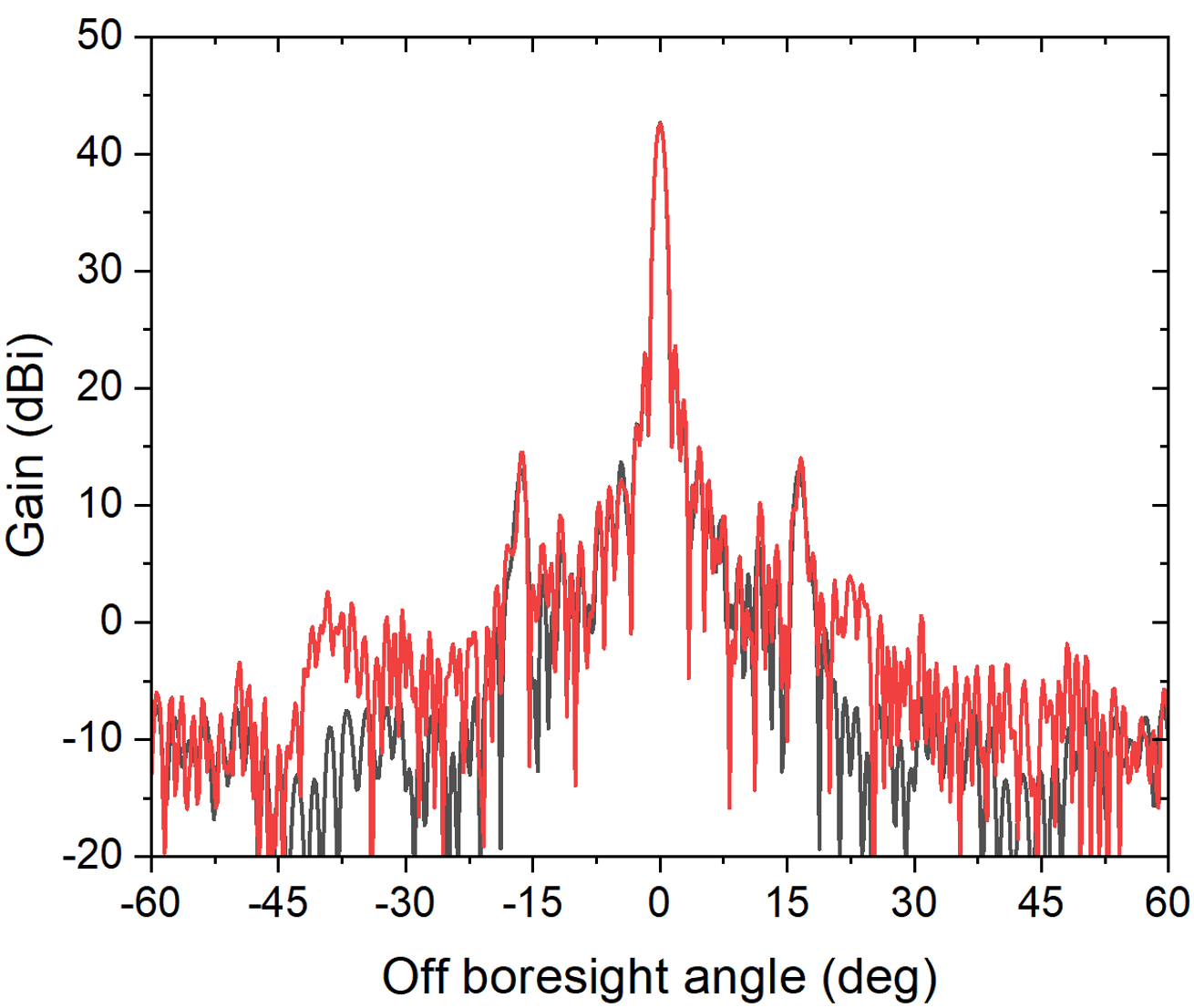}
         \caption{47 MHz}
     \end{subfigure}
    \caption{Comparison of RF Performance with and without the Lunar crater (-- Without crater, \textcolor{red}{--} With crater)}
    \label{fig:RF_crater}
\end{figure}

Fig. \ref{fig:RF_crater} compares the performance of the telescope in the sky field of view, with and without the crater. It can be observed that in the presence of the crater, the radiated fields show significantly higher ringing as a function of the elevation angle. This is a result of the reflections from the dielectric crater surface, which add constructively or destructively into the main beam. On certain occasions, the peak gain is higher due to the illumination of the crater. These effects are more prominent towards the lower frequency range, as we have seen that the spillover is higher due to the less directive feed. In either case, these variations could be visualized as the interference of the reflected signals from the crater walls, and the antenna design is evolving (a) towards minimizing the interaction between the regolith and the feed, and (b) modelling these interactions reliably so that this information could be used in the signal processing pipeline. However, it is worth mentioning, that LCRT can provide a significantly higher isolation from the lunar regolith, as compared to the equivalent mission concepts using array of dipoles. In the next phase of project, we plan on modelling these effects and finding the limit the range of variations in the radiation patterns due to the variations in electrical properties of the lunar surface and crater shape. 

\section{Literature Survey: Other Telescopes with Wideband Antennas}

Hydrogen Epoch of Reionization Array (HERA) telescope focuses on studying the formation of stars from the Cosmic Dawn and Epoch of Reionization. In the first phase, two orthogonal dipole antennas surrounded by a metal cage operating over 110-190 MHz band were used \cite{Ref:Ddeboer2015hera}. The metallic cage provides directionality for effective illumination of the dish, however, limits the bandwidth of operation for the antenna. In Phase II, a dual polarized Vivaldi feed is being used for each reflector and the frequency of operation has been extended to 50-250 MHz. The f/D ratio for the 14 m diameter reflector is 0.357 and the array of dishes are fixed on ground pointing towards the sky and collecting the signal from the drifting sky for months to achieve a statistical detection. The 1.87 m antenna has been designed to operate above 82 MHz in order to shrink the size, however, the cut off frequency is not abrupt and the antenna is still able to receive larger wavelengths. But in that case, the maximum radiation mode changes and the feed behaves like a wideband dipole, resulting in an increase in the beam width and the back lobe. Thus at the low frequency, the dish is over-illuminated and the spillover efficiency is degraded. Above 90 MHz, the spillover efficiency is between 65-70\%.

For next generation of radio telescopes for VLBI2010 Global Observing System (VGOS), the quadruple-ridged flared horn \cite{Ref:Akgiray2012circular}, the Eleven feed \cite{Ref:Yang2011cryogenic} and the Conical Log-Spiral feed \cite{Ref:Abdalmalak2019ultrawideband} are being considered. The Eleven antenna is a log-periodic series of two parallel half wave dipoles separated by a half wavelength. Due to the presence of two symmetric dipoles, the directivity of 11 dBi can be obtained throughout the frequency band and the phase center remains stable as a function of frequency. However, the return loss for the antenna is high, approximately upto 5 dB.

For Square Kilometer Array (SKA), a log periodic dipole array backed by ground plane has been used, to minimize the effect of variability in the electrical characteristics due to local terrain and humidity conditions \cite{Ref:Bolli2020test}. With larger number of dipoles and grounding of the antenna, a smooth spectral response has been obtained with high directivity.
 
LOFAR \cite{Ref:Van2013lofar} uses two different antennas to cover the low and high frequency range, each an array of dipoles. Low band stations are divided into inner and outer sections which cannot be simultaneously operated.

\section{Conclusions and Future Work}

LCRT's detector operating at large wavelengths present stringent challenges for RF and mechanical implementation to achieve the science goals. This report presents a trade study based on the science pipeline requirements to find a compromise between mass, deployment, cost and RF performance across the entire frequency band. A 350 m reflector antenna operating in the 4.7-47 MHz band has been chosen as an optimal design with the available knowledge, and the RF performance analysis has been done for this design including the non-idealities due to feed, reflector and lunar crater. This paper gives an insight on how the reflector size, surface RMS, mesh OPI, feed antenna size will be critical for this mission. Also, it is worth noticing that the losses in the lower frequency side and mainly contributed by the RF performance as we consciously choose to have a sub-optimal feed and reflector antenna at lower frequency against the small size. Similarly, the losses in the high frequency are mainly attributed to the mechanical implementation, where the discretization and surface RMS has been compromised for a feasible mass. The performance in the lower band could potentially be compensated using the calibration and modelling of the foreground signals and the lunar surface behavior. A preliminary study to model the effects of scattering from the lunar surface has been presented. Currently, the detailed modelling of the lunar surface interaction with variable electrical and structural properties is being conducted which will be fed to the science modeling pipeline for processing of the data.

\chapter{Important Secondary Technologies \label{sec:Secondary_Technologies}}

Since humanity wants to have a permanent presence on the Moon, a number of national space agencies and commercial industries are building technologies that we plan to utilize for LCRT. 

\section{Micro-meteorite Bombardment Risk \label{sec:Micro-meteorite_Management}}

\begin{figure}[!h]
     \centering
     \begin{subfigure}[b]{0.3\textwidth}
         \centering
         \includegraphics[width=\columnwidth]{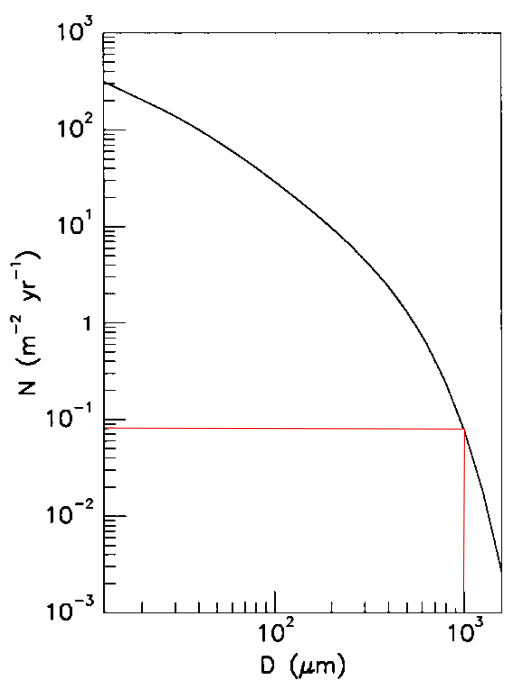} 
        \caption{Cumulative density flux of impact events as a function of the impact-crater diameter created upon impact on an aluminum plate on the lunar surface. (Image credit \cite{Ref:vanzani1997meteoroid})}
        \label{fig:MeteoroidFlux}
     \end{subfigure}
     \hfill
     \begin{subfigure}[b]{0.3\textwidth}
         \centering
         \includegraphics[width=\columnwidth]{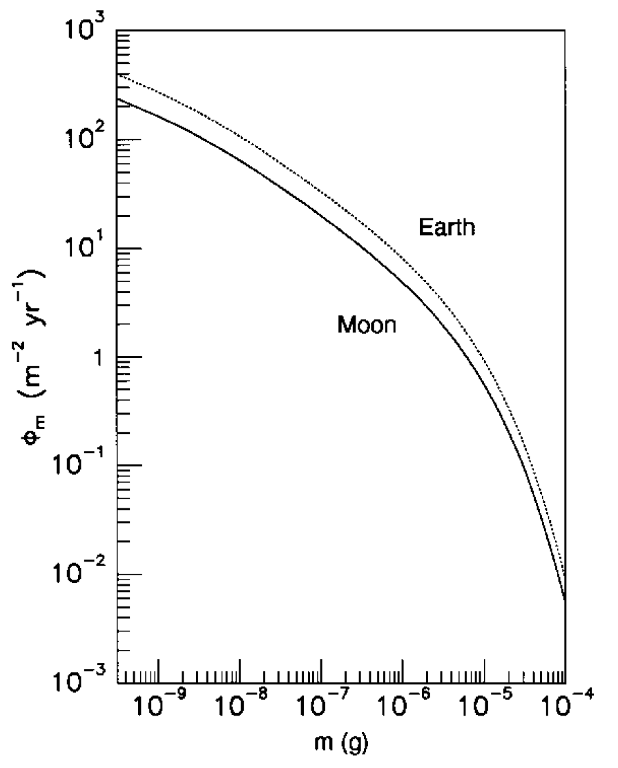} 
        \caption{Cumulative meteoroid flux (Image credit \cite{Ref:vanzani1997meteoroid})}
        \label{fig:MeteoroidFlux_2}
     \end{subfigure}
     \hfill
     \begin{subfigure}[b]{0.3\textwidth}
         \centering
         \includegraphics[width=\columnwidth, angle=90]{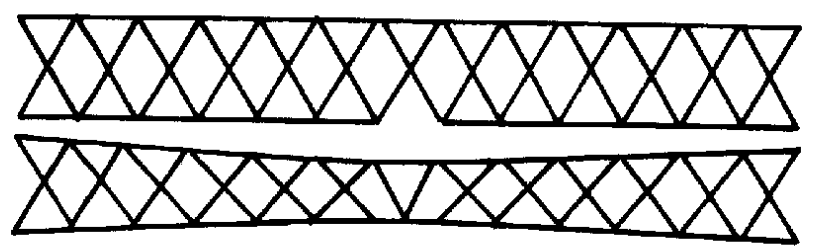} 
        \caption{A failure resistant design for a tether showing a single cut in the system. (Image credit \cite{Ref:Hoyt2001failure}). The general idea is to create redundancy by replacing the individual lift wires with a redundant system of wires.}
        \label{fig:MeteoroidResistant}
     \end{subfigure}
        \caption{Micro-meteoroid impact risk and mitigation}
\end{figure}

Micrometeoroids often pose a threat to large space structures like LCRT. 
The flux of such particles for the lunar environment can be obtained from the plot in Fig.~\ref{fig:MeteoroidFlux}--\ref{fig:MeteoroidFlux_2} reproduced from Vanzani et al. \cite{Ref:vanzani1997meteoroid}. This figure shows that the cumulative flux density corresponding to this damage threshold is 0.08 m$^{-2}$ yr$^{-1}$. The flux itself can now be estimated by multiplying this estimate with the cross sectional area of the lift wires.
Here, we present a first-order analysis of the micrometeoroid impact risk to the design of LCRT. 

Since the reflector mesh is made up a large number of interconnected wires, the severance of a few of those wires will not have any significant detrimental impact on the mechanical or electromagnetic performance of the mesh. The bigger risk is the likelihood of an impact event cutting one of the twelve lift wires holding up the reflector or one of the four lift wires holding up the feed. 
We first tabulate the total length of different types of cables that make up LCRT's reflector and the consequences of their severance. These are summarized in Table \ref{Tab.WiresList}.

\begin{table}[!h]
\begin{tabular}{ |p{0.25in}|p{1in}|p{1.5in}|p{1in}|p{1.5in}| }
\hline
\textbf{ID} & \textbf{Cable type} & \textbf{Cross section} & \textbf{Total surface area ($m^2$}) & \textbf{Consequence of Cut}\\
\hline
\hline
1 & Mesh & 0.025 mm diameter & 577 & Negligible impact on surface RMS \\
\hline
2 & Internal cable & 10~mm $\times$ 2~mm & 96 & Small impact on surface RMS \\
\hline
3 & Lift wire & 20~mm $\times$ 2~mm & 212.2 & Significant impact on surface RMS \\
\hline
\end{tabular}
\caption{List of LCRT cables, their total area and consequence of cut due to micrometeoroid impact. The IDs of the various cables used in this table are illustrated in Fig. \ref{Fig.CableIDs}}
\label{Tab.WiresList}
\end{table}

\begin{figure}[!h]
    \centering
    \includegraphics[width=\columnwidth]{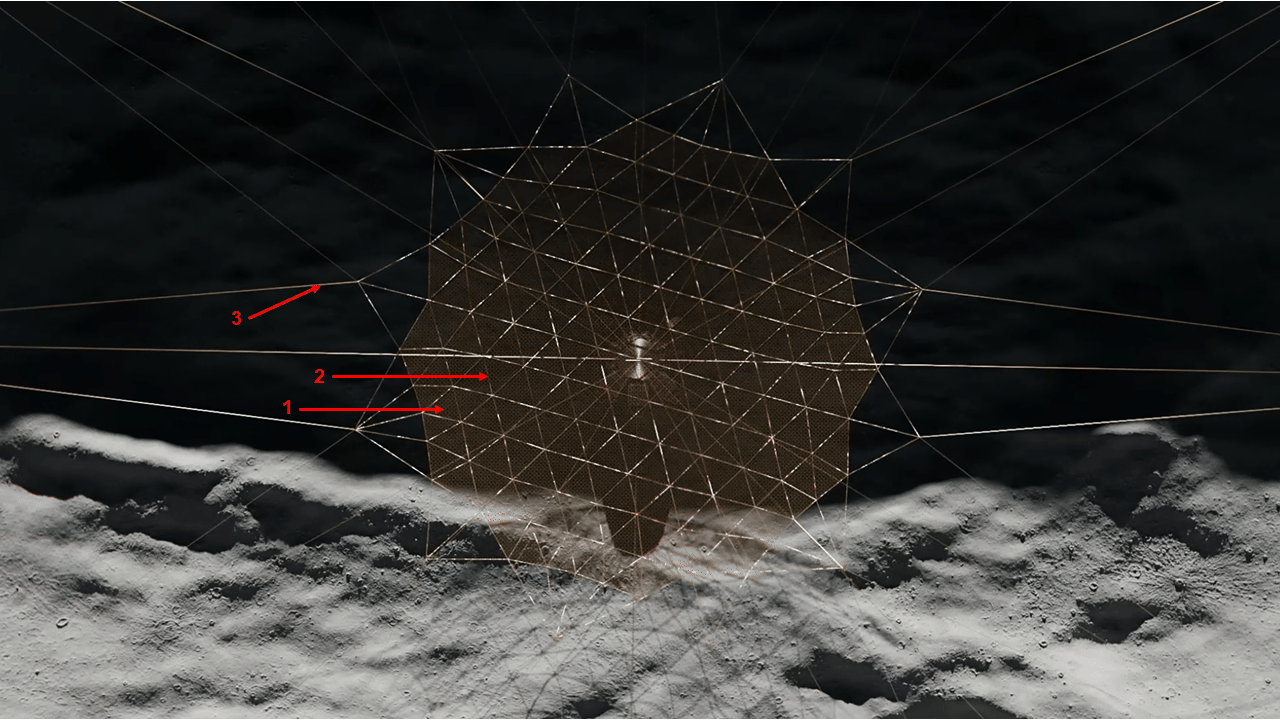}
    \caption{IDs of various LCRT cables.}
    \label{Fig.CableIDs}
\end{figure}

This table highlights that we primarily care about impacts that can cut the lift wires since they have a significant impact on the surface RMS of the reflector. We now assume that a hole half the width of the wire would end up cutting the wire. Given the small thickness of the cable, a meteoroid diameter of at least 5~mm would be necessary to create a 10~mm hole in the 20~mm wide lift wire. Assuming a meteoroid density of 500~$kg/m^3$, this gives us a threshold meteoroid mass of 32.7~mg. In other words, only meteoroids heavier than 32.7~mg impacting the lift wire are assumed to cut the cable. The cumulative flux of meteoroids with mass greater than 32.7~mg can be calculated using Grun's flux model \cite{Ref:Grun1985}. Using Equation A3 from \cite{Ref:Grun1985}, we arrive at a flux estimate of $2.063 \times 10^{-13}$~$m^{-2}s^{-1}$. For a surface area of 212.2~$m^2$ and a period of 1 year, we can now use Poisson statistics 
\begin{equation}
P(X=k) = \frac{\lambda^k e^{-\lambda}}{k!}
\end{equation}
to arrive at a probability of 0.0014 wire cutting events per year. This is a low enough probability to not require redundant wiring solutions. 

If needed, we can further overcome this minor risk using designs and weave patterns with in-build redundancy, such as the one shown in Fig.~\ref{fig:MeteoroidResistant} proposed by Hoyt and Forward \cite{Ref:Hoyt2001failure}. 

\newpage
\section{Lunar Dust Management}

\begin{figure}[!h]
    \centering
    \includegraphics[width=\columnwidth]{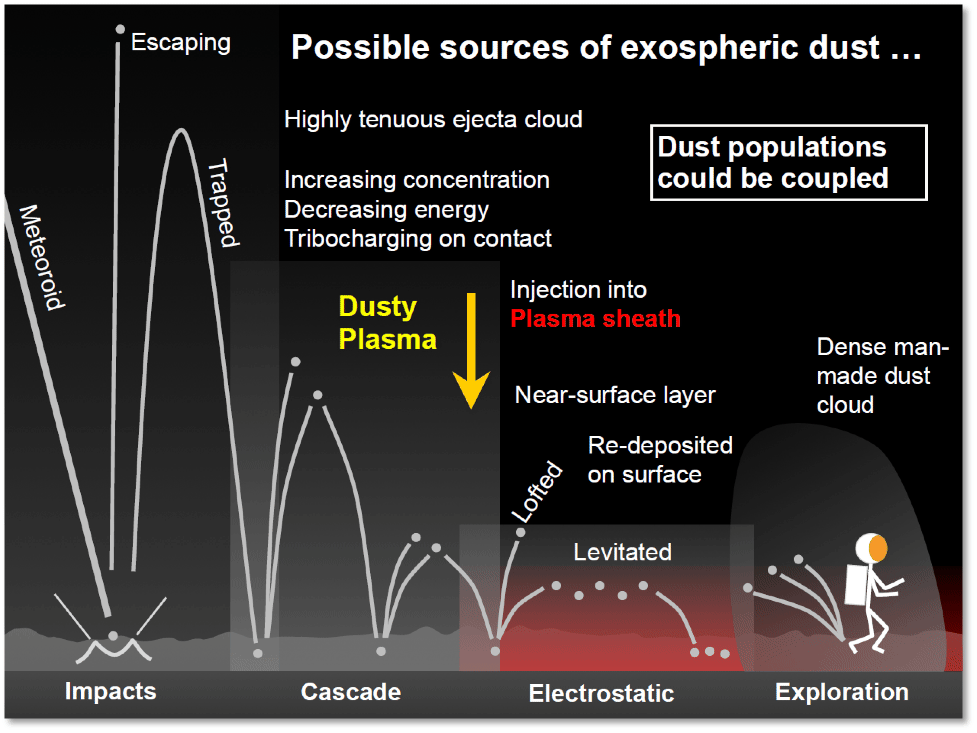}
    \caption{Possible sources of lunar dust \cite{Ref:Stubbs2007dynamic}}
    \label{fig:dust_sources}
\end{figure}

Lunar dust is a potential hazard for every robotic mission, and we plan to investigate methods to combat it, like reducing the number of moving parts to avoid clogging, cleaning solar panels regularly, and other mitigation methods. There are a number of sources for lunar dust, including impacts, electrostatic lofting, and exploration-related dust. 

Lunar dust will not affect LCRT’s science performance since:
\begin{itemize}
\item Lofted dust is transparent in LCRT wavelength band, as the size of lofted dust grains (0.1-10 $\mu$m) is significantly smaller than the wavelength of radio waves (10-50 m)

\item The electron density resulting from photoemission from lofted dust grains in the lunar exosphere is low enough ($n_e \approx 10^8$~m$^{-3}$ \cite{Ref:Withers2021theoretical}) that the radio waves will not be significantly affected.

The dielectric constant $\varepsilon$ (or relative permittivity) depends on the density of a medium (in this case the dust plasma exosphere) and the frequency of the light traveling through it, and can be calculated with the following equation:
\begin{equation}
\varepsilon = 1 - \frac{\omega_p^2}{\omega^2}
\end{equation}
where $\omega_p$ is the angular plasma frequency and $\omega$ is the wave frequency. 
The angular plasma frequency can be approximated as $\omega_p \approx \sqrt{3000 \times n_e}$, and the wave frequency of LCRT is 4.7--47 MHz or $\omega \approx 10^7$~s$^{-1}$. The dielectric constant is then:
\begin{equation}
\varepsilon = 1 - \frac{3000 \times 10^8}{(10^7)^2} = 1 - (3\times10^{-3})
\end{equation}
The plasma frequency $\omega_p$ is significantly smaller than the wave frequency $\omega$ so the dielectric constant $\varepsilon \approx 1$, meaning the radio waves in LCRT’s band pass will be transmitted through the tenuous lunar dust-related ionosphere.

\item Deposition rates for dust originating from the tenuous ejecta cloud and electrostatic transport have been calculated by the Apollo Dust Detector Experiment \cite{Ref:Hollick2013LunarDust} and the Chang’E-3 Lunar Dust Detector \cite{Ref:Li2019ChangE3}, and range from $\approx 20$--$100$~$\mu$g/cm$^2$/year. 
At this rate, we calculate that 0.885 kg of dust will be deposited over the entire reflector mesh surface over the course of one year. This additional mass on the reflector due to deposition of lofted dust is therefore insignificant and not expected to affect performance. 

\end{itemize}

Exploration-related dust (e.g., due to astronauts, rovers, etc.) is known to stick to spacesuits, optical and thermal control surfaces, and rovers, and can cause issues (e.g. thermal management issues) if unaccounted for \cite{Ref:Mckay1971saturn}. 

\begin{figure}[!h]
    \centering
    \includegraphics[width=\columnwidth]{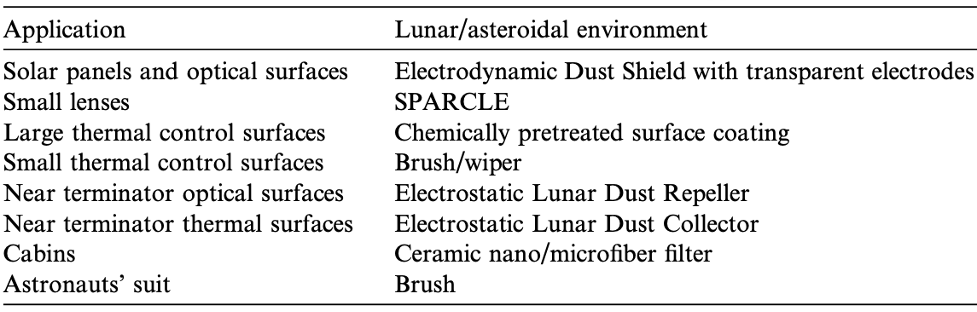}
    \caption{Recommended dust mitigation technologies \cite{Ref:Afshar2015review}}
    \label{fig:dust_mitigation}
\end{figure}

A number of dust mitigation technologies have been developed in the decades since the Apollo missions, and the advantages/recommended uses of each are summarized in Fig.~\ref{fig:dust_mitigation} from \cite{Ref:Afshar2015review}. For the protection of solar panels and optical surfaces, Electrodynamic Dust Shield technology is recommended. For other surfaces (e.g., large thermal control surfaces), a chemically pretreated surface coating may provide the greatest dust protection. In future work, we will investigate these dust mitigation methods for the different components of LCRT.

\newpage
\section{Local Positioning System for the Reflector and Receiver \label{sec:Positioning_System_mesh}}
\begin{figure}[!h]
    \centering
    \includegraphics[width=0.7\textwidth]{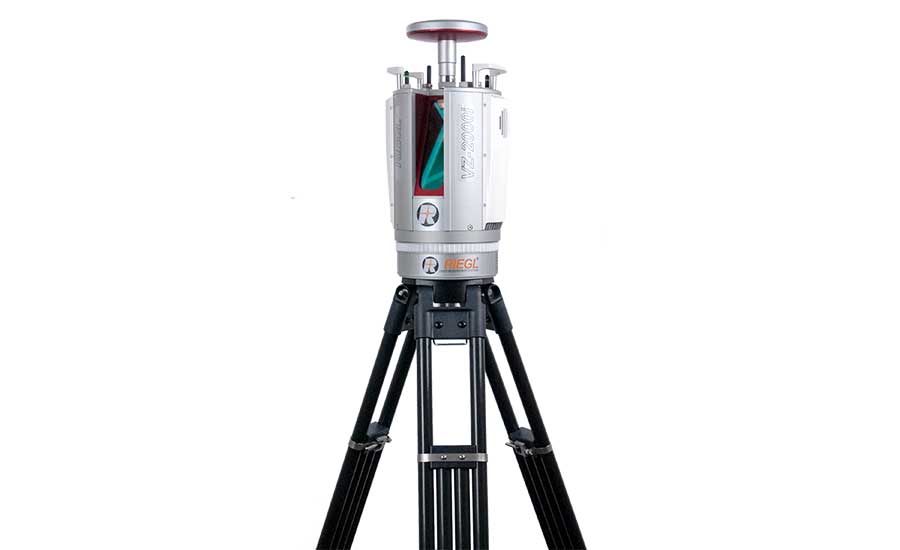}
    \caption{RIEGL VZ-2000i Terrestrial Laser Scanner.  Image credit: Dr. Christoph Holst, University of Bonn Germany}
    \label{fig:RIEGL_VZ-2000i}
\end{figure}

We will use Terrestrial Laser Scanner (TLS) for high-accuracy (sub-cm-level) positioning of robots and antenna components within the crater. 
TLS have been used on Earth for a variety of applications. 
The RIEGL VZ-2000i in Fig.~\ref{fig:RIEGL_VZ-2000i} has the following specifications \cite{Ref:TLS_RIEGL}:
\begin{itemize}
    \item Range: 2.5~km on Earth
    \item Accuracy: 5~mm
    \item Weight: 9.8~kgs
    \item Power: nominal 70~W, maximum 87~W
    \item Size: 206mm x 346mm
    \item Nominal Operating Temperature: $10^\circ$C to $50^\circ$C
\end{itemize}
It has been deployed at the 100~m Green Bank Radio Telescope to measure surface deformations due to temperature, wind, and other disturbances on Earth. 

LunaNet (Fig.~\ref{fig:LunaNet}) based position, navigation, and timing (PNT) solutions are also being explored by the larger space community. 

\newpage
\section{Thermal Design}

\begin{figure}[!h]
    \centering
    \includegraphics[width=\textwidth]{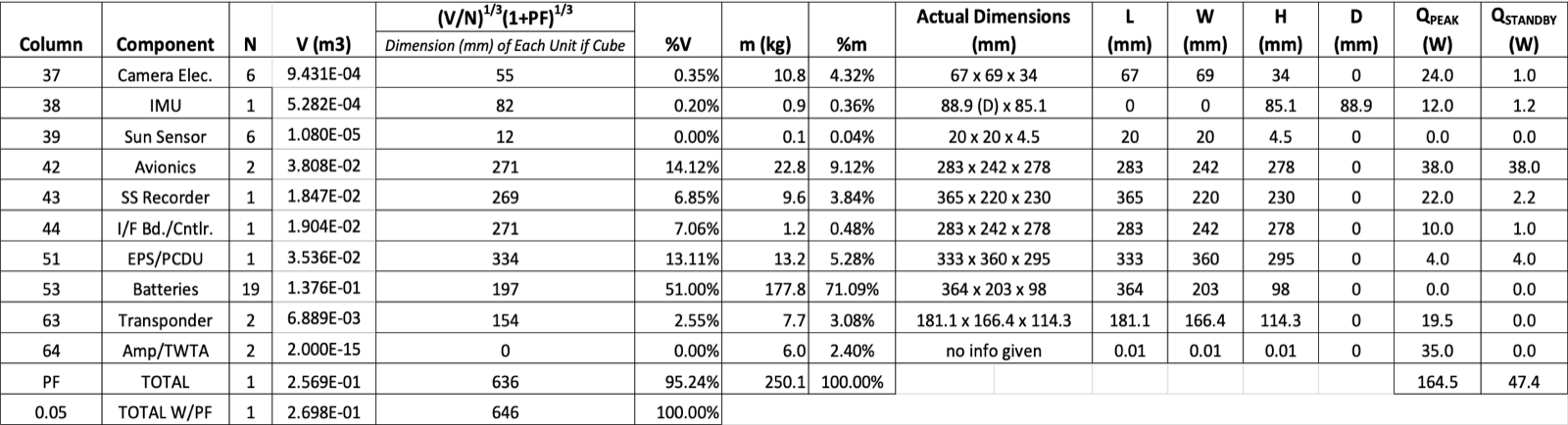}
    \caption{MEL/PEL assessment from Thermal Respective}
    \label{fig:Thermal_Power_Table}
\end{figure}

LCRT's thermal design is based on the thermal design heritage of JPL's CLPS-payload Farside Seismic Suite (FSS) \cite{Ref:Panning2021FSS} and Planetary and Lunar Environment Thermal Toolbox Elements (PALETTE). 
Given the volume and power budget in Sections~\ref{sec:Mass_Volume_Budget} and \ref{sec:Power_Budget} respectively, 
we first start with a cumulative table in Fig.~\ref{fig:Thermal_Power_Table} of all the components that are important from thermal perspective. 
The power during lunar day sizes the radiator while the power during lunar night sizes the batteries. 

\begin{figure}[!h]
    \centering
    \includegraphics[width=\textwidth]{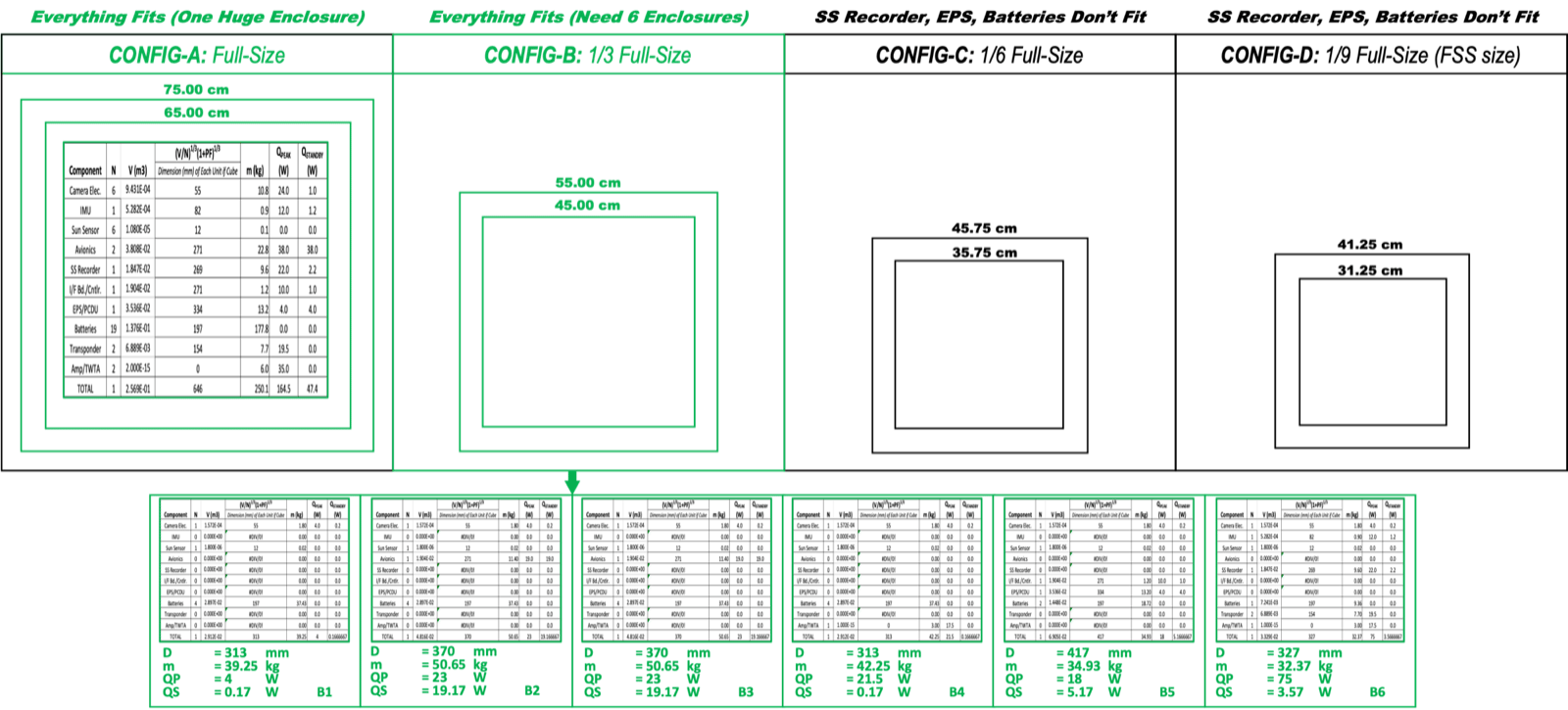}
    \caption{Packaging options include Full Size Enclosure and Smaller Alternatives.}
    \label{fig:Thermal_Packaging_options}
\end{figure}

\begin{figure}[!h]
    \centering
    \includegraphics[width=\textwidth]{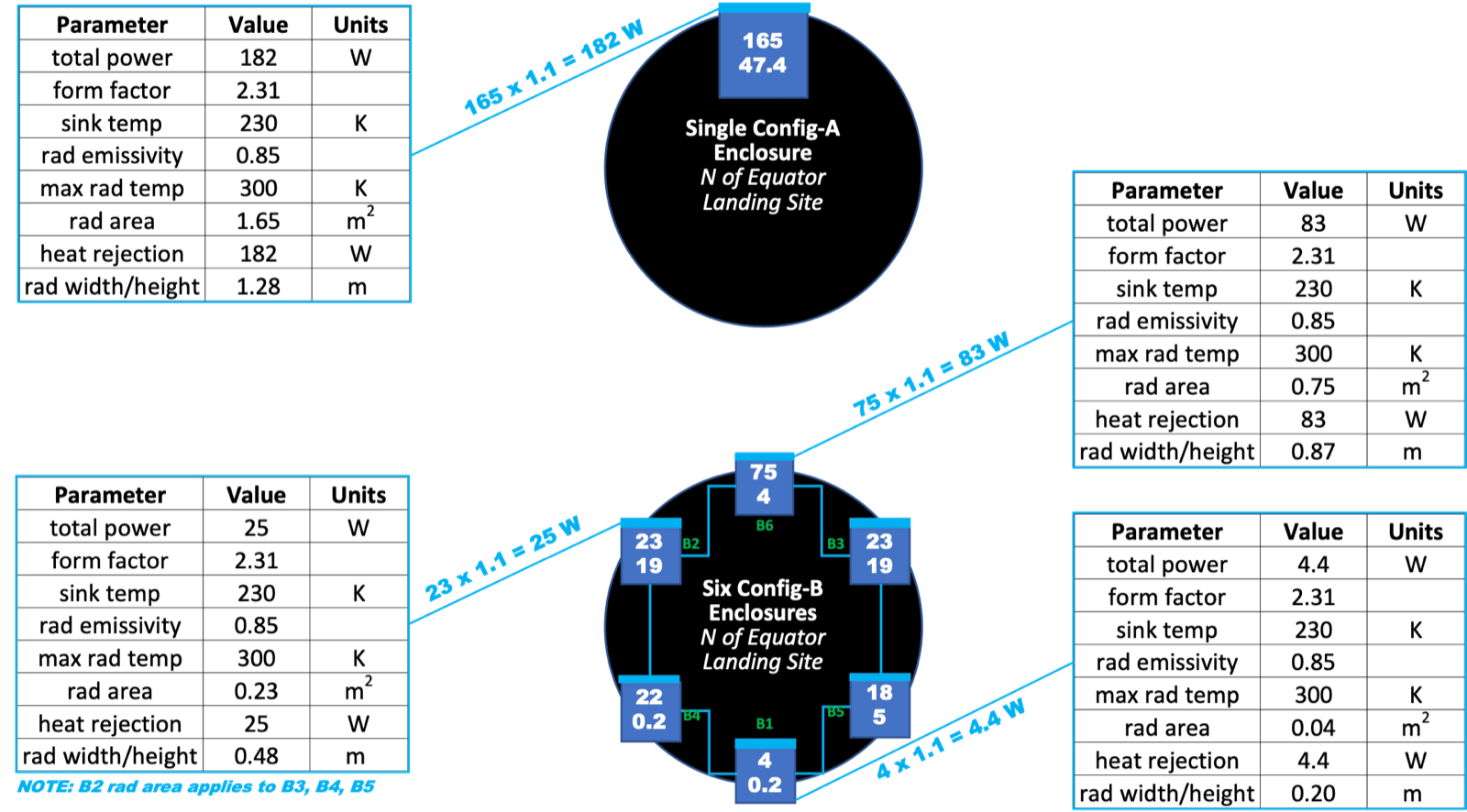}
    \caption{Additional details about packaging options CONFIG-A and CONFIG-B}
    \label{fig:Thermal_Packaging_ConfigAB}
\end{figure}

\begin{figure}[!h]
    \centering
    \includegraphics[width=\textwidth]{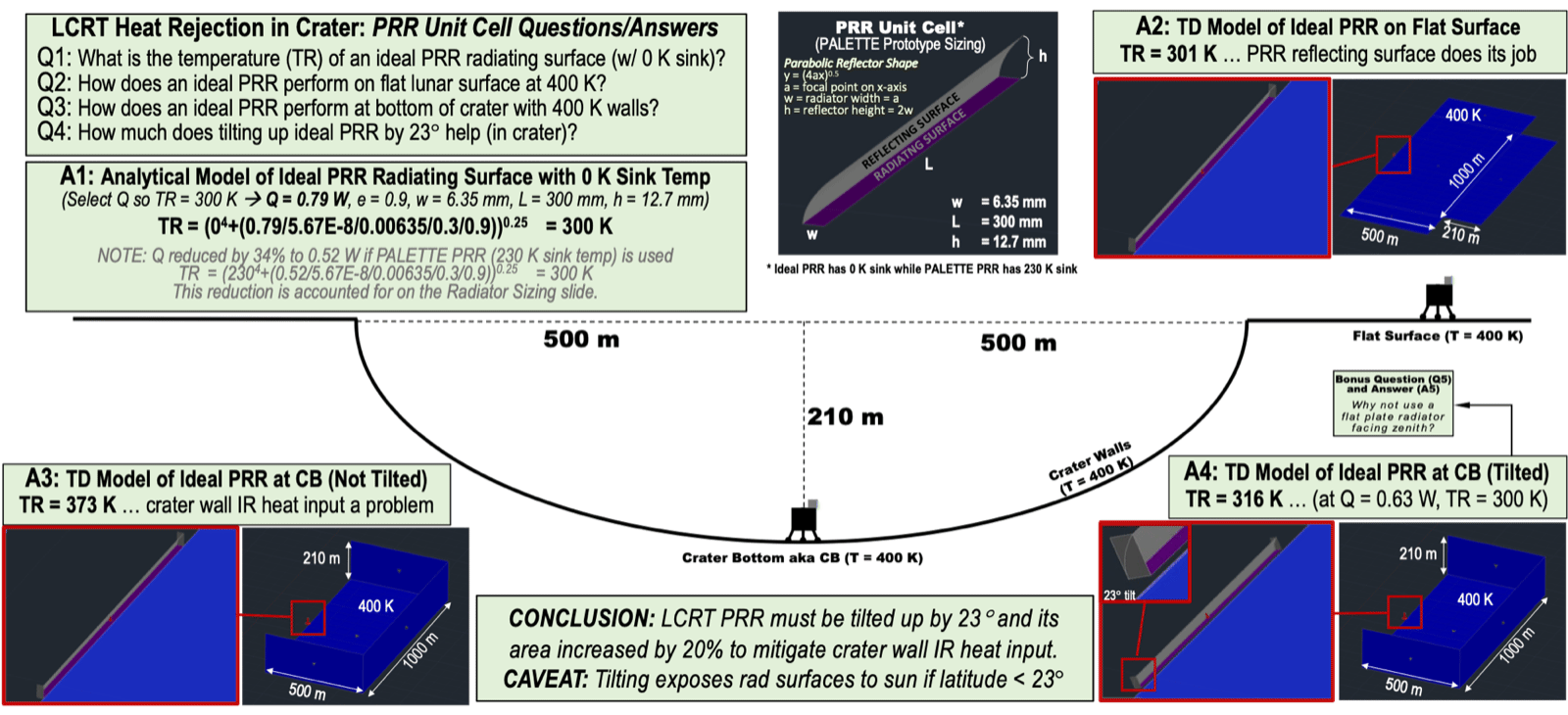}
    \caption{Heat rejection using PALETTE's Parabolic Reflector Radiators (PRR)}
    \label{fig:Thermal_Heat_Rejection}
\end{figure}

\begin{figure}[!h]
    \centering
    \includegraphics[width=\textwidth]{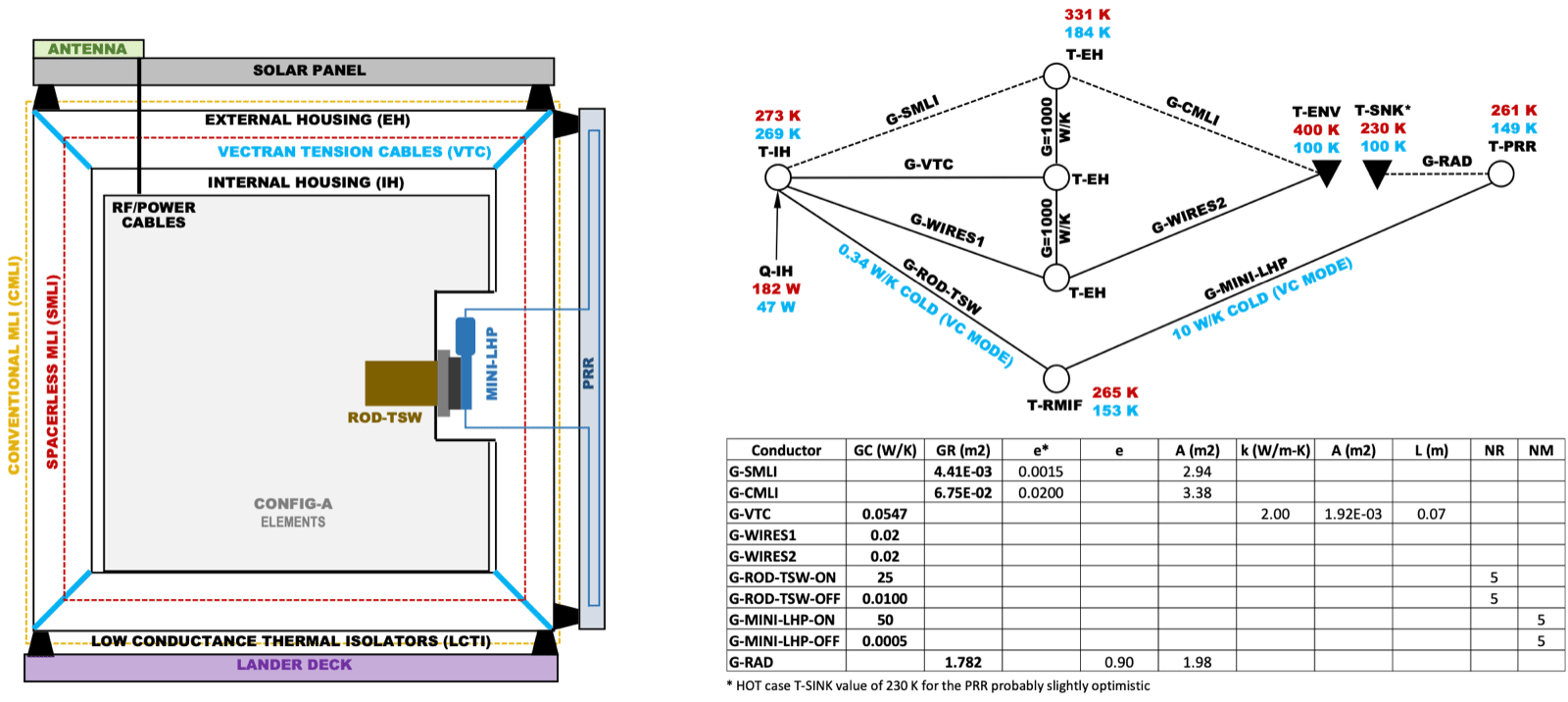}
    \caption{Steady-State \textcolor{red}{HOT}/\textcolor{cyan}{COLD} Case Results for Config-A}
    \label{fig:Steady-State_HOT_COLD_Config-A}
\end{figure}

\begin{figure}[!h]
    \centering
    \includegraphics[width=\textwidth]{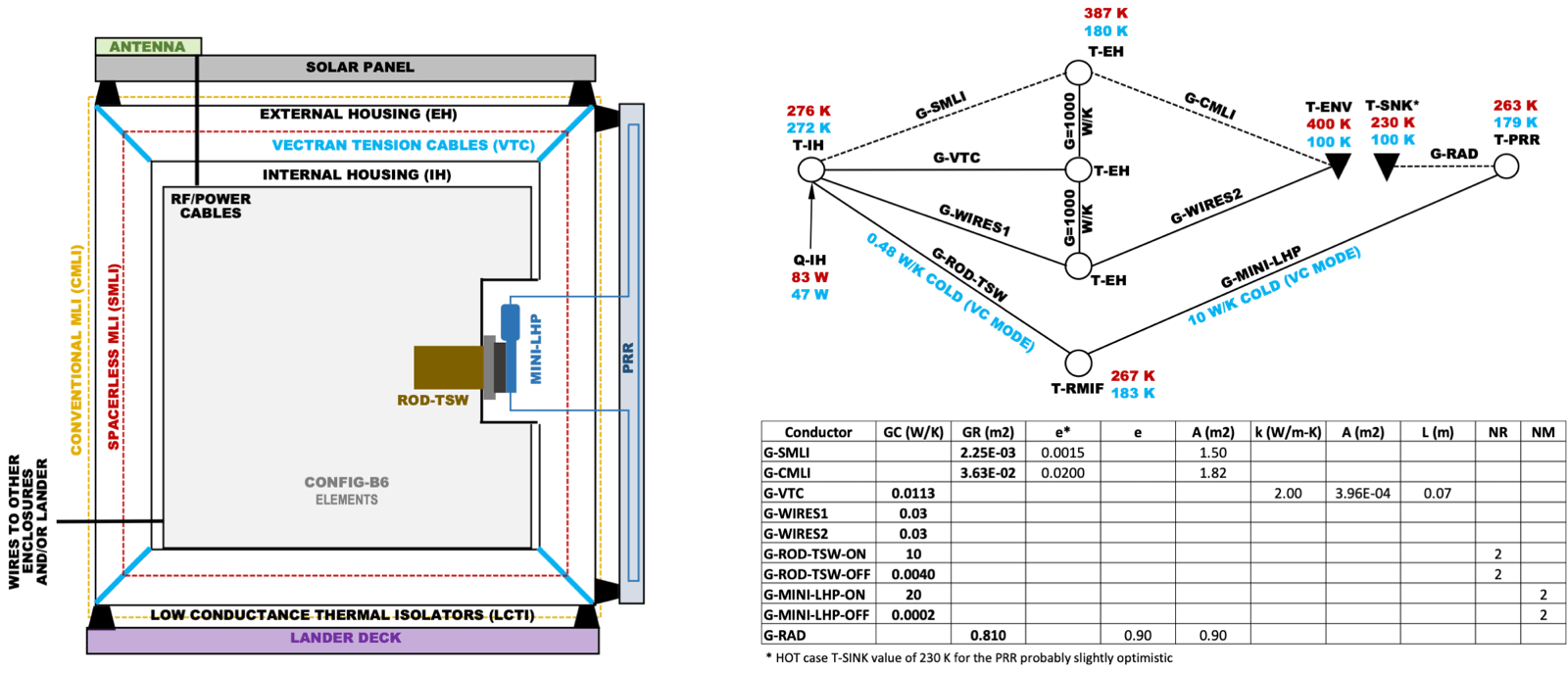}
    \caption{Steady-State \textcolor{red}{HOT}/\textcolor{cyan}{COLD} Case Results for Config-B6}
    \label{fig:Steady-State_HOT_COLD_Config-B6}
\end{figure}

\begin{figure}[!h]
    \centering
    \includegraphics[width=\textwidth]{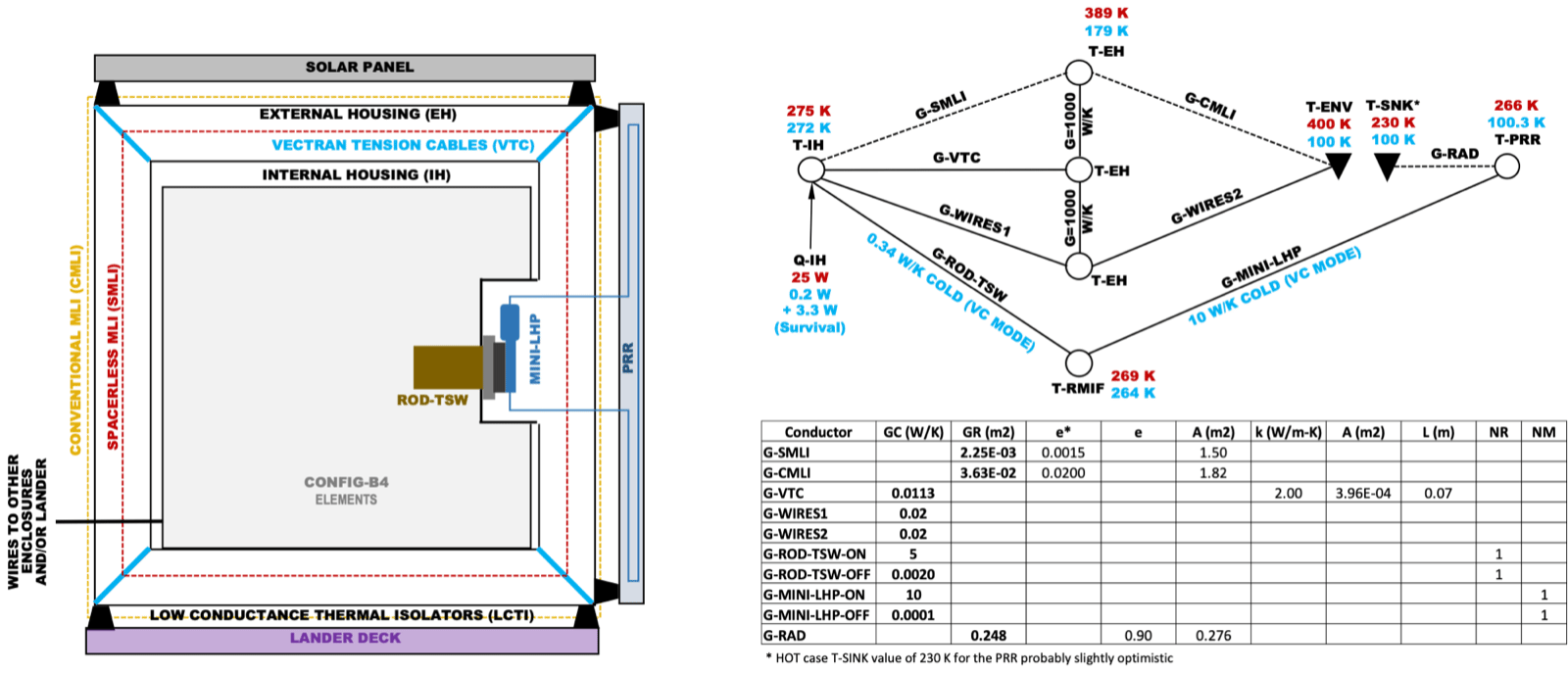}
    \caption{Steady-State \textcolor{red}{HOT}/\textcolor{cyan}{COLD} Case Results for Config-B4}
    \label{fig:Steady-State_HOT_COLD_Config-B4}
\end{figure}

Next we considered 4 different packaging options, and feasible options are shown in green in Fig.~\ref{fig:Thermal_Packaging_options} and details in Fig.~\ref{fig:Thermal_Packaging_ConfigAB}.
Config-A is one huge enclosure that houses all the components. 
Config-B divides the components into 6 parts, that are housed into smaller enclosures. 
Some of the important comments about this thermal design are:
\begin{itemize}
\item Lander is at bottom center of 1~km diameter crater with 0.21 depth/diameter ratio.
\item Equatorial landing site at $\approx 10^{\circ}$N of the equator. 
\item Crater surface temp is 400 K at lunar noon and 100 K at night.
\item Radiator sized for peak dissipation at lunar noon with 10\% Q margin. 
\item Radiators are Parabolic Reflector Radiators (PRR) with PALETTE design, which have a 230 K sink temp. See Fig.~\ref{fig:Thermal_Heat_Rejection} for details of this heat rejection system. 
\item Single or six enclosure configurations have zenith-facing solar panels (not key factor)
\item Six enclosures roughly evenly spaced around lander deck and mounted at edge, as shown in Fig.~\ref{fig:Thermal_Packaging_ConfigAB}.
\item Radiators face North in Northern hemisphere.
\item Highest power dissipator is in optimum position (facing North). 
\item Use 8 layers of spacerless MLI in each enclosure (effective emissivity of 0.0015).

\item Vectran tension cables (VTC) diameter (D) sized using mass, i.e. $m_{FSS}/D_{FSS}^2 = m_{LCRT}/D_{LCRT}^2$: 
\begin{itemize}
\item Config-A: $m_{FSS}$ = 33 kg, $D_{FSS}$ = 0.25'', $m_{LCRT}$ = 250.1 kg $\rightarrow D_{LCRT}$ = 0.69'', i.e. (11/16 = 0.6875'')
\item Config-B: $m_{FSS}$ = 33 kg, $D_{FSS}$ = 0.25'', $m_{LCRT}$ = 50.65 kg $\rightarrow D_{LCRT}$ = 0.31'', i.e. (5/16 = 0.3125'')
\item 5/16'' VTCs have 10K lb. breaking strength; 11/16'' VTCs should have 48K lb. breaking strength
\end{itemize}

\item Config-A enclosure has same wire G as FSS: G = 0.02 W/K
\item Config-B6 enclosure has 1.5X wire G as FSS: G = 0.03 W/K (elec. conn. + 2 transponders)
\item Other 5 Config-B enclosures have same wire G as FSS: G = 0.02 W/K
\item Config-A has 5 FSS-size 40 W mini-LHPs + ROD-TSWs in parallel (cost: \$1.25M)
\item Config-B6 has 2 FSS-size 40 W mini-LHPs + ROD-TSWs in parallel (cost: \$0.5M)
\item Config-B1, B2, B3, B4, B5 enclosures have 1 FSS-size 40 W mini-LHP + 1 ROD-TSW (cost: \$0.25M each)

\item Steady-State \textcolor{red}{HOT}/\textcolor{cyan}{COLD} Case Results for Config-A (Fig.~\ref{fig:Steady-State_HOT_COLD_Config-A}), Config-B6 (Fig.~\ref{fig:Steady-State_HOT_COLD_Config-B6}), and Config-B4 (Fig.~\ref{fig:Steady-State_HOT_COLD_Config-B4}).

\end{itemize}

\chapter{Synergy with Artemis Mission \label{ch:Synergy_with_Artemis}}

Although LCRT is being designed for robotic construction and deployment, in this chapter we explore a complementary strategy to build LCRT with the Artemis mission. 
The White House’s ``National Cislunar Science \& Technology Strategy'' report \cite{Ref:WH_Cislunar_Startegy_2022} states the potential for lunar far-side radio astronomy in the Shielded Zone of the Moon. 
The possibility of potentially building LCRT with the Artemis mission was the focus of the recent NASA Engineering and Safety Center (NESC) workshop on ``Unique Science from the Moon in the Artemis Era'' \cite{Ref:Valinia2022unique}.

\begin{figure}[!h]
    \centering
    \includegraphics[width=\textwidth]{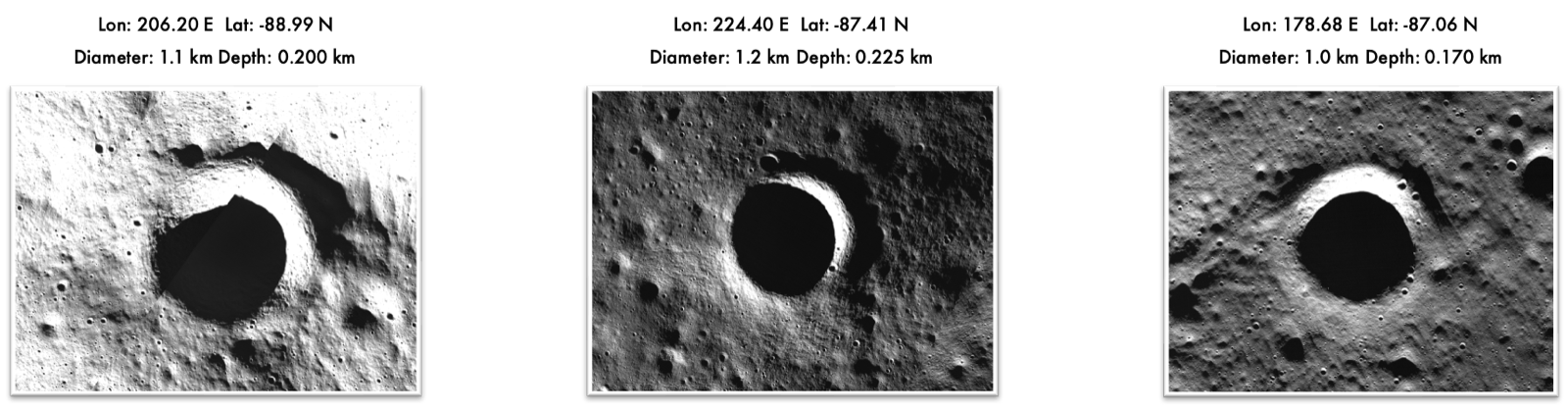}
    \caption{Some crater options for LCRT near the lunar South pole}
    \label{fig:Artemis_South_Pole_Crater_options}
\end{figure}

\begin{figure}[!h]
    \centering
    \includegraphics[width=0.6\textwidth]{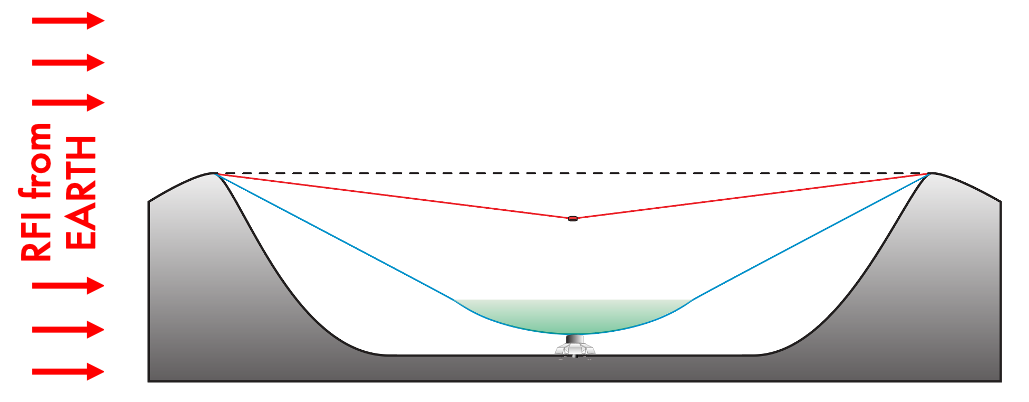}
    \caption{RFI from Earth is a concern for LCRT near the lunar South pole}
    \label{fig:Artemis_South_Pole_Crater_RFI}
\end{figure}

Since Artemis mission is going to the near-side lunar South pole, we selected a number of appropriate craters for LCRT near the south pole in Fig.~\ref{fig:Artemis_South_Pole_Crater_options}.
Radio Frequency Interference (RFI) from Earth is a concern near the South pole as shown in Fig.~\ref{fig:Artemis_South_Pole_Crater_RFI}.
It might be possible to shield LCRT by putting it in a deeper crater and hoping the crater walls can shield this RFI.

\begin{figure}[!h]
    \centering
    \includegraphics[width=\textwidth]{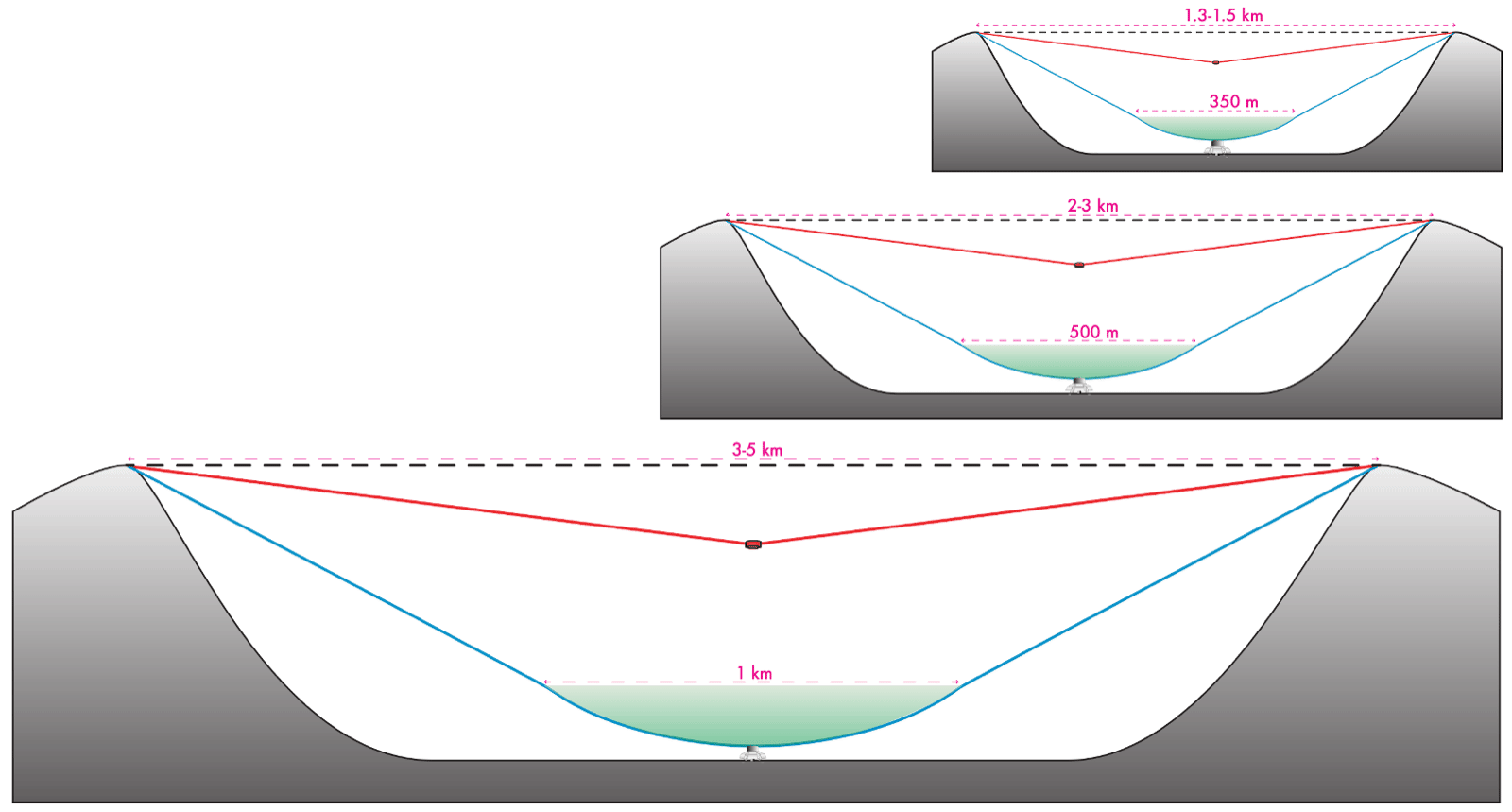}
    \caption{Larger LCRT's could be built by astronauts}
    \label{fig:Artemis_larger_LCRT}
\end{figure}

\begin{figure}[!h]
    \centering
    \includegraphics[width=\textwidth]{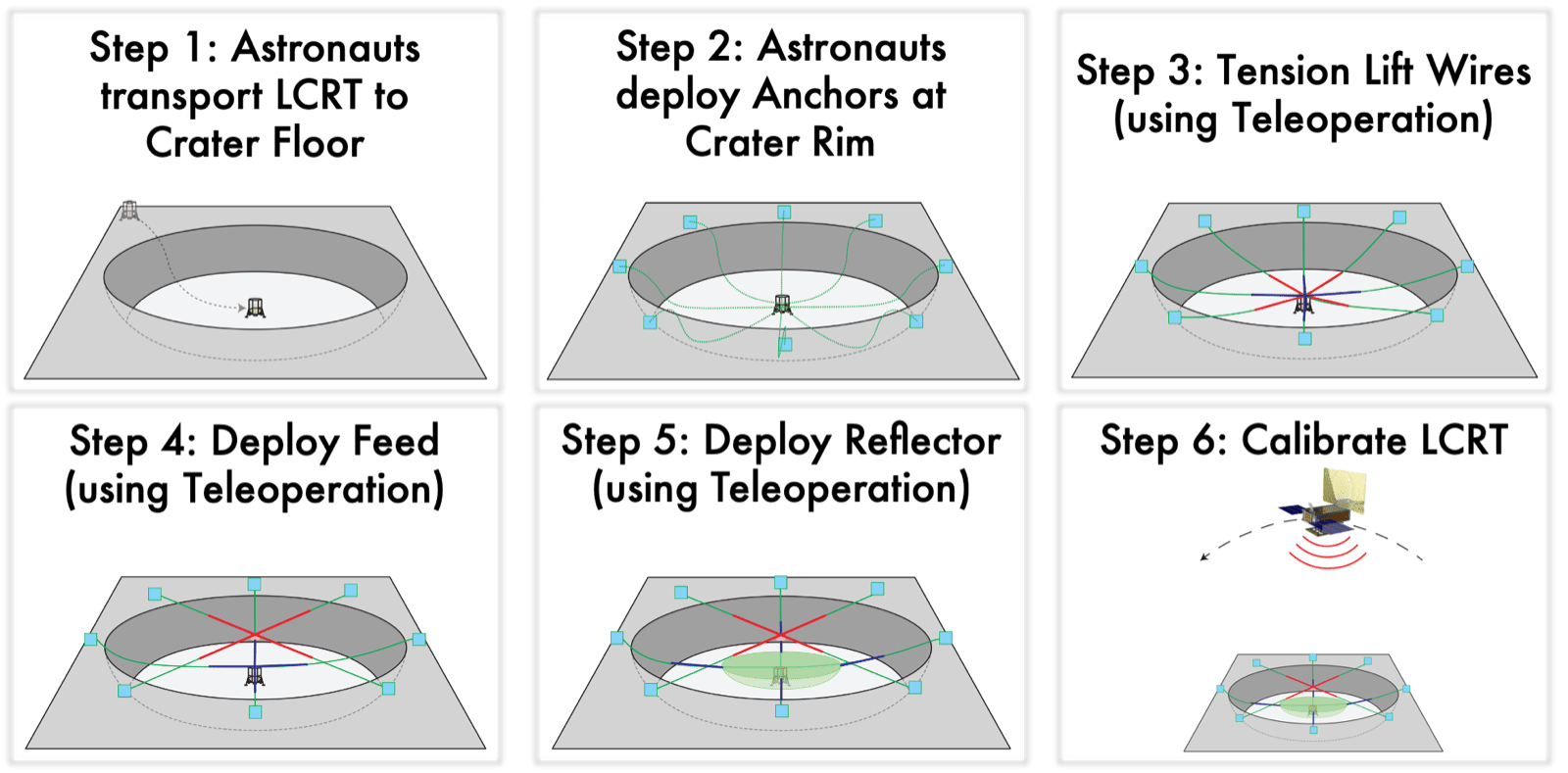}
    \caption{ConOps for building LCRT with astronauts}
    \label{fig:Artemis_ConOps_LCRT}
\end{figure}

It is possible to build larger LCRTs, with better signal-to-noise ratios (SNR), with the help of astronauts as shown in Fig.~\ref{fig:Artemis_larger_LCRT}.
The revised concept of operations (ConOps) with astronauts is shown in Fig.~\ref{fig:Artemis_ConOps_LCRT}. 
The key concerns with this strategy is that the astronauts have to navigate the crater walls during this construction process, but the structural integrity of the crater walls is unknown. 

Here we highlighted a few ideas that could be pursued if LCRT is to built with the help of the Artemis mission.  

\chapter{Conclusions and Future Work \label{ch:conclusions_future_work}}

In this report, we presented a feasible design for constructing LCRT on the farside of the Moon. 
We will deploy a 350~m diameter parabolic reflector and feed system in a 1.3~km diameter lunar crater on the far side.
We will observe the universe in (so far unexplored) 6--64~m radio wavelengths. 
This will provide scientific insights into the evolution of the Universe and Dark Ages. 
Finally, LCRT has created a lot of public excitement, that we are nurturing it with outreach events. 

We believe the LCRT concept as a whole is currently at Concept Maturity Level (CML)~3, where CML~3 is defined as ``\textit{Trade Space Exploration has been done around the science objectives and architectural trades between the spacecraft system, ground system and mission design to explore impacts on and understand the relationship between science return, cost, and risk}'' \cite{Ref:Wessen2013space}.

\begin{figure}[!h]
    \centering
    \includegraphics[width=\textwidth]{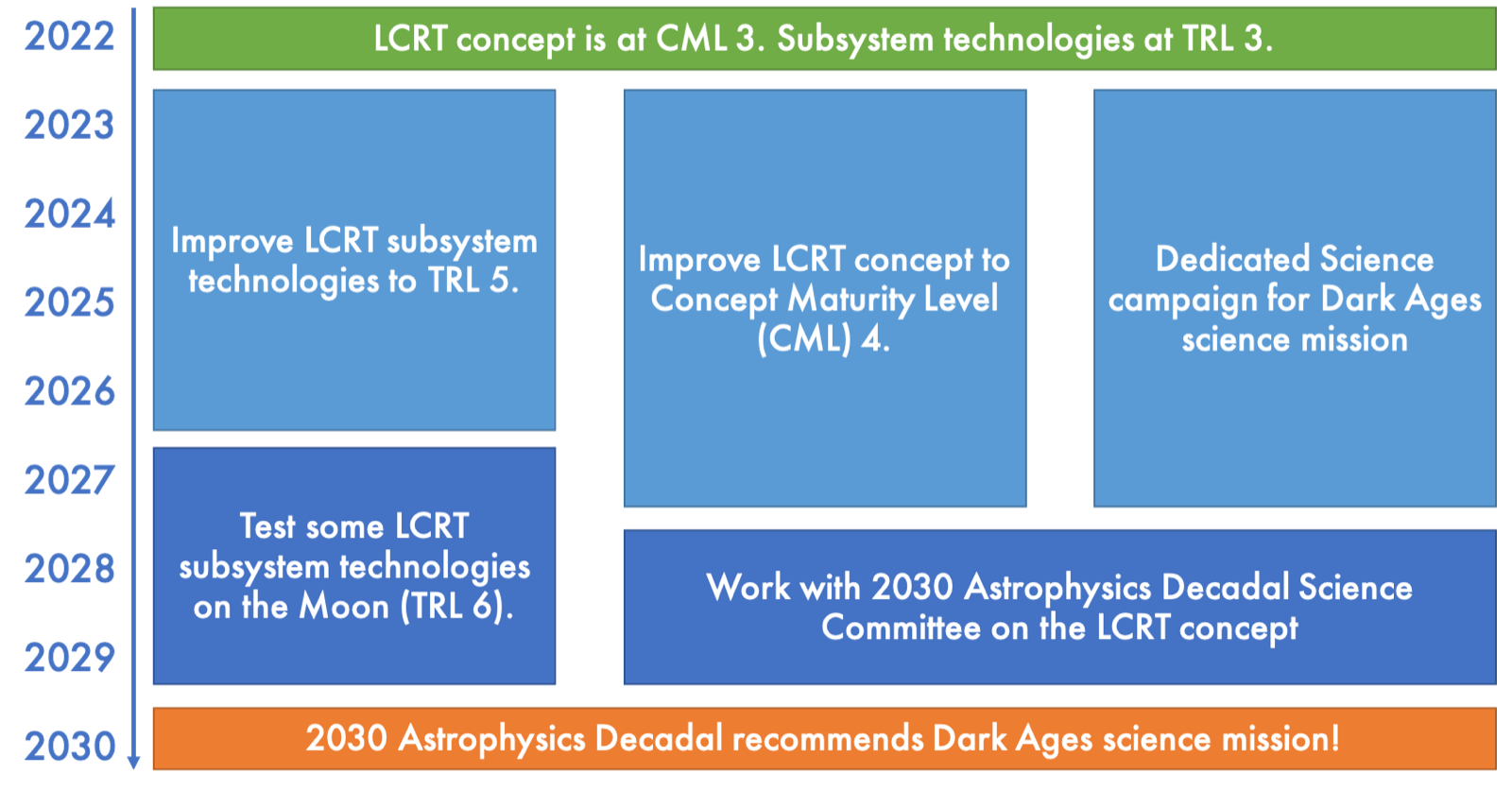}
    \caption{Proposed Future Work}
    \label{fig:LCRT_Future_Work}
\end{figure}

The individual component technologies are at Technology Readiness Level (TRL)~3, where TRL~3 is defined as ``\textit{Analytical and experimental critical function and/or characteristic proof of concept.}'' \cite{Ref:TRL}. 
For example, we show:
\begin{itemize}

\item In Chapter~\ref{ch:Anchor_and_Deployment}, we present designs and detailed analysis of the anchors, projectile-based deployment system, lift wires, and active pulleys. We also demonstrate proof of concept using an experimental anchor prototype in Fig.~\ref{fig:exp_anchor}.

\item  In Chapter~\ref{sec:Reflector_wire_mesh}, we present detailed analysis about the structural design of the reflector and feed, and demonstrate proof of concept using a 1~m subscale reflector prototype in Fig.~\ref{fig:test_article_ab}.

\item In Chapter~\ref{sec:RF_performance}, we present designs and detailed analysis of the RF performance of the reflector and feed, including RF performance in the lunar crater environment in Section~\ref{sec:RF_lunar_crater}.  

\end{itemize} 

Fig.~\ref{fig:LCRT_Future_Work} shows the future work that needs to be done to mature the LCRT concept. 
Over the next few years, we propose to mature the key technologies for LCRT to TRL 5, so that it can then be tested on the Moon using CLPS missions. 
Meanwhile, we want to improve the overall LCRT concept to CML 4 and carry out a dedicated science campaign for a potential Dark Ages science mission in the next decade. 
With all this preparation, we hope LCRT will be a leading candidate in the 2030 Astrophysics Decadal Science Committee's list of missions; and then get recommended for a Dark Ages science mission in the next decade.

\addcontentsline{toc}{chapter}{Bibliography}
\bibliographystyle{IEEEtran}
\bibliography{LCRT.bib}

@Book{Ref:Astronomy10_Decadal,
  author    = {R. D. Blandford and others},
  title     = {New Worlds, New Horizons in Astronomy and Astrophysics},
  year      = {2010},
  publisher = {The National Academies Press, Washington, DC},
}

@Article{Ref:Kouveliotou14,
  author  = {Kouveliotou, Centrella and Agol, E and Batalha, N and Bean, J and Bentz, M and Cornish, N and Dressler, A and Figueroa-Feliciano, E and Gaudi, S and Guyon, O and others},
  title   = {Enduring quests-daring visions ({NASA} astrophysics in the next three decades)},
  journal = {arXiv preprint arXiv:1401.3741},
  year    = {2014},
}

@Article{Ref:Furlanetto06,
  author    = {Furlanetto, Steven R and Oh, S Peng and Briggs, Frank H},
  title     = {Cosmology at low frequencies: The 21cm transition and the high-redshift Universe},
  journal   = {Physics Reports},
  year      = {2006},
  volume    = {433},
  number    = {4},
  pages     = {181--301},
  publisher = {Elsevier},
}

@Article{Ref:Pober15,
  author    = {Pober, Jonathan C and Ali, Zaki S and Parsons, Aaron R and McQuinn, Matthew and Aguirre, James E and Bernardi, Gianni and Bradley, Richard F and Carilli, Chris L and Cheng, Carina and DeBoer, David R and others},
  title     = {64 Constraints on reionization. {II.} The Temperature of the z=8.4 intergalactic medium},
  journal   = {The Astrophysical Journal},
  year      = {2015},
  volume    = {809},
  number    = {1},
  pages     = {62},
  publisher = {IOP Publishing},
}

@Article{Ref:Ali15,
  author    = {Ali, Zaki S and Parsons, Aaron R and Zheng, Haoxuan and Pober, Jonathan C and Liu, Adrian and Aguirre, James E and Bradley, Richard F and Bernardi, Gianni and Carilli, Chris L and Cheng, Carina and others},
  title     = {64 CONSTRAINTS on REIONIZATION: The 21cm POWER SPECTRUM at z=8.4},
  journal   = {The Astrophysical Journal},
  year      = {2015},
  volume    = {809},
  number    = {1},
  pages     = {61},
  publisher = {IOP Publishing},
}

@Article{Ref:Monsalve17,
  author  = {Monsalve, Raul A and Rogers, Alan EE and Bowman, Judd D and Mozdzen, Thomas J},
  title   = {Results from EDGES High-Band: I. Constraints on Phenomenological Models for the Global $21$cm Signal},
  journal = {The Astrophysical Journal},
  year    = {2017},
  volume  = {847},
  number  = {64},
  pages   = {12pp},
}

@Article{Ref:Burke55,
  author    = {Burke, BF and Franklin, KL},
  title     = {Observations of a variable radio source associated with the planet {J}upiter},
  journal   = {Journal of Geophysical Research},
  year      = {1955},
  volume    = {60},
  number    = {2},
  pages     = {213--217},
  publisher = {Wiley Online Library},
}

@Article{Ref:Franklin56,
  author  = {Franklin, KL and Burke, BF},
  title   = {Radio observations of {J}upiter.},
  journal = {The Astronomical Journal},
  year    = {1956},
  volume  = {61},
  pages   = {177},
}

@InBook{Ref:Lazio17,
  author    = {J. Lazio},
  title     = {Radio Observations as an Exoplanet Discovery Method},
  booktitle = {Handbook of Extrasolar Planets},
  year      = {2017},
  editor    = {H. J. Deeg and J. A. Belmonte},
  publisher = {Springer},
  address   = {Berlin},
}

@Article{Ref:Lazio16_KISS,
  author  = {Lazio, T Joseph W and Shkolnik, Evgenya and Hallinan, Gregg and Planetary Habitability Study Team and others},
  title   = {Planetary Magnetic Fields: Planetary Interiors and Habitability},
  journal = {Planetary Magnetic Fields: Planetary Interiors and Habitability, Final Report funded by the Keck Institute for Space Studies, 2016, 147pp.},
  year    = {2016},
}

@Article{Ref:Burns90,
  author    = {Burns, Jack O and Duric, Nebojsa and Taylor, G Jeffrey and Johnson, Stewart W},
  title     = {Observatories on the Moon},
  journal   = {Scientific American},
  year      = {1990},
  volume    = {262},
  number    = {3},
  pages     = {42--49},
  publisher = {JSTOR},
}

@Article{Ref:Lazio11_ROLSS,
  author    = {Lazio, T Joseph W and MacDowall, RJ and Burns, Jack O and Jones, DL and Weiler, KW and Demaio, L and Cohen, A and Dalal, N Paravastu and Polisensky, E and Stewart, K and others},
  title     = {The radio observatory on the lunar surface for solar studies},
  journal   = {Advances in Space Research},
  year      = {2011},
  volume    = {48},
  number    = {12},
  pages     = {1942--1957},
  publisher = {Elsevier},
}

@InProceedings{Ref:Lazio09_DALI,
  author    = {Lazio, T Joseph W and Burns, J and Jones, D and Kasper, J and Neff, S and MacDowall, R and Weiler, K and others},
  title     = {The Dark Ages Lunar Interferometer ({DALI}) and the Radio Observatory for Lunar Sortie Science ({ROLSS})},
  booktitle = {Bulletin of the American Astronomical Society},
  year      = {2009},
  volume    = {41},
  pages     = {344},
}

@InProceedings{Ref:Burns11_DARE,
  author    = {Burns, Jack O and Lazio, J and Bowman, J and Bradley, R and Carilli, C and Furlanetto, S and Harker, G and Loeb, A and Pritchard, J},
  title     = {The Dark Ages Radio Explorer ({DARE})},
  booktitle = {Bulletin of the American Astronomical Society},
  year      = {2011},
  volume    = {43},
}

@Article{Ref:Giovanelli05,
  author    = {Giovanelli, Riccardo and Haynes, Martha P and Kent, Brian R and Perillat, Philip and Saintonge, Amelie and Brosch, Noah and Catinella, Barbara and Hoffman, G Lyle and Stierwalt, Sabrina and Spekkens, Kristine and others},
  title     = {The {A}recibo legacy fast {ALFA} survey. {I.} Science goals, survey design, and strategy},
  journal   = {The Astronomical Journal},
  year      = {2005},
  volume    = {130},
  number    = {6},
  pages     = {2598},
  publisher = {IOP Publishing},
}

@Article{Ref:Nan06,
  author    = {Nan, Rendong},
  title     = {Five hundred meter aperture spherical radio telescope ({FAST})},
  journal   = {Science in China series G},
  year      = {2006},
  volume    = {49},
  number    = {2},
  pages     = {129--148},
  publisher = {Springer},
}

@TechReport{Ref:Bely97,
  author      = {P.-Y. Bely and R. J. Laurance and S. Volonte and R. R. Ambrosini and A. van Ardenne and C. H. Barrow and J.-L. Bougeret and J.-M. Marcaide and G. Woan},
  title       = {Very Low Frequency Array on the Lunar Far Side},
  institution = {European Space Agency},
  year        = {1997},
}

@InProceedings{Ref:Quadrelli15flexible,
  author    = {Quadrelli, Marco B and Stoica, Adrian and Ingham, Michel and Thakur, Anubhav},
  title     = {Flexible Electronics-Based Transformers for Extreme Environments},
  booktitle = {Proc. of the AIAA SPACE},
  year      = {2015},
}

@InProceedings{Ref:Bhasin06lunar,
  author = {Bhasin, Kul B and Hackenberg, Anthony W and Slywczak, Richard A and Bose, Prasanta and Bergamo, Marcos and Hayden, Jeffrey L},
  title  = {Lunar relay satellite network for space exploration: architecture, technologies and challenges},
  booktitle = {AIAA International Communications Satellite Systems Conference},
  year   = {2006},
}

@InCollection{Ref:Burns90lunar,
  author    = {Burns, Jack O},
  title     = {The lunar observer radio astronomy experiment ({LORAE})},
  booktitle = {Low frequency astrophysics from space},
  year      = {1990},
  publisher = {Springer},
  pages     = {19--28},
}

@InProceedings{Ref:Jones98astronomical,
  author    = {Jones, DL and Weiler, KW and Allen, RJ and Desch, MM and Erickson, WC and Kaiser, ML and Kassim, NE and Kuiper, TBH and Mahoney, MJ and Marsh, KA and others},
  title     = {The astronomical low-frequency array ({ALFA})},
  booktitle = {IAU Colloq. 164: Radio Emission from Galactic and Extragalactic Compact Sources},
  year      = {1998},
  volume    = {144},
  pages     = {393},
}

@Article{Ref:Bergman09first,
  author  = {Bergman, Jan ES and Blott, Richard J and Forbes, Alistair B and Humphreys, David A and Robinson, David W and Stavrinidis, Constantinos},
  title   = {{FIRST E}xplorer--An innovative low-cost passive formation-flying system},
  journal = {arXiv preprint arXiv:0911.0991},
  year    = {2009},
}

@Article{Ref:Rajan16space,
  author    = {Rajan, Raj Thilak and Boonstra, Albert-Jan and Bentum, Mark and Klein-Wolt, Marc and Belien, Frederik and Arts, Michel and Saks, Noah and van der Veen, Alle-Jan},
  title     = {Space-based aperture array for ultra-long wavelength radio astronomy},
  journal   = {Experimental Astronomy},
  year      = {2016},
  volume    = {41},
  number    = {1-2},
  pages     = {271--306},
  publisher = {Springer},
}

@Article{Ref:Liu13global,
  author    = {Liu, Adrian and Pritchard, Jonathan R and Tegmark, Max and Loeb, Abraham},
  title     = {Global 21cm signal experiments: A designer’s guide},
  journal   = {Physical Review D},
  year      = {2013},
  volume    = {87},
  number    = {4},
  pages     = {043002},
  publisher = {APS},
}

@Article{Ref:Nesnas12axel,
  author    = {Nesnas, Issa AD and Matthews, Jaret B and Abad-Manterola, Pablo and Burdick, Joel W and Edlund, Jeffrey A and Morrison, Jack C and Peters, Robert D and Tanner, Melissa M and Miyake, Robert N and Solish, Benjamin S and others},
  title     = {Axel and {DuAxel} rovers for the sustainable exploration of extreme terrains},
  journal   = {Journal of Field Robotics},
  year      = {2012},
  volume    = {29},
  number    = {4},
  pages     = {663--685},
  publisher = {Wiley Online Library},
}

@Article{Ref:Burns2019farside,
  author  = {Burns, Jack and Hallinan, Gregg and Lux, Jim and Romero-Wolf, Andres and Chang, Tzu-Ching and Kocz, Jonathan and Bowman, Judd and MacDowall, Robert and Kasper, Justin and Bradley, Richard and others},
  title   = {FARSIDE: A Low Radio Frequency Interferometric Array on the Lunar Farside},
  journal = {arXiv preprint arXiv:1907.05407},
  year    = {2019},
}

@Article{Ref:Gong2014inversion,
  author    = {Gong, Xiaohui and Paige, David A and Siegler, Matthew A and Jin, Ya-Qiu},
  title     = {Inversion of dielectric properties of the lunar regolith media with temperature profiles using chang'e microwave radiometer observations},
  number    = {2},
  pages     = {384--388},
  volume    = {12},
  journal   = {IEEE Geoscience and Remote Sensing Letters},
  publisher = {IEEE},
  year      = {2014},
}

@Article{Ref:Mo2015simulations,
  author    = {Mo, Zhang and Mao-Hai, Huang and Yi-Hua, Yan},
  title     = {Simulations of ultra-long wavelength interferometers in Earth orbit and on the lunar surface},
  number    = {3},
  pages     = {443},
  volume    = {15},
  journal   = {Research in Astronomy and Astrophysics},
  publisher = {IOP Publishing},
  year      = {2015},
}

@InProceedings{Ref:Bandyopadhyay2018_LCRT,
  author       = {Bandyopadhyay, Saptarshi and Lazio, Joseph and Stoica, Adrian and Goldsmith, Paul and Blair, Brad and Quadrelli, Marco and de la Croix, Jean-Pierre and Rahmani, Amir},
  booktitle    = {2018 IEEE Aerospace Conference},
  title        = {Conceptual ideas for radio telescope on the far side of the moon},
  organization = {IEEE},
  pages        = {1--10},
  year         = {2018},
}

@Article{Ref:Robbins2019,
  author    = {Robbins, Stuart J},
  title     = {A New Global Database of Lunar Impact Craters> 1--2 km: 1. Crater Locations and Sizes, Comparisons with Published Databases, and Global Analysis},
  number    = {4},
  pages     = {871--892},
  volume    = {124},
  journal   = {Journal of Geophysical Research: Planets},
  publisher = {Wiley Online Library},
  year      = {2019},
}

@Misc{Ref:Hoyt2001failure,
  author    = {Hoyt, Robert P and Forward, Robert L},
  title     = {Failure resistant multiline tether},
  note      = {US Patent 6,173,922},
  month     = jan #{~16},
  publisher = {Google Patents},
  year      = {2001},
}

@InProceedings{Ref:Mcgarey2019_DuAxel,
  author       = {McGarey, Patrick and Reid, William and Nesnas, Issa},
  booktitle    = {2019 IEEE Aerospace Conference},
  title        = {Towards Articulated Mobility and Efficient Docking for the {DuAxel} Tethered Robot System},
  organization = {IEEE},
  pages        = {1--9},
  year         = {2019},
}

@inproceedings{Ref:McGarey2020_LCRT_Deployment,
  title={A Concept For The Deployment Of A Large Lunar Crater Radio Telescope On The Moon Using Teams Of Tethered Robots},
  author={P. McGarey and S. Bandyopadhyay and R. Rafizadeh and A. Goel and M. Arya and I. Nesnas and J. Lazio and P. Goldsmith and A. Stoica and M. Quadrelli and G. Hallinan},
  booktitle={International Symposium on Artificial Intelligence, Robotics and Automation in Space (i-SAIRAS)},
  year={2020}
}

@article{Ref:Datta2016_Ionosphere,
  title={The Effects of the Ionosphere on Ground-based Detection of the Global 21 cm Signal from the Cosmic Dawn and the Dark Ages},
  author={Datta, Abhirup and Bradley, Richard and Burns, Jack O and Harker, Geraint and Komjathy, Attila and Lazio, T Joseph W},
  journal={The Astrophysical Journal},
  volume={831},
  number={1},
  pages={6},
  year={2016},
  publisher={IOP Publishing}
}

@Article{Ref:Shen2020_Ionospheric,
  author  = {Emma Shen and Dominic Anstey and Eloy de Lera Acedo and Anastasia Fialkov and Will Handley},
  title   = {Quantifying Ionospheric Effects on Global 21-cm Observations},
  journal = {Monthly Notices of the Royal Astronomical Society},
  volume={503},
  number={1},
  pages={344--353},
  year    = {2021},
}

@article{Ref:Robertson2010_Universe,
  title={Early star-forming galaxies and the reionization of the Universe},
  author={Robertson, Brant E and Ellis, Richard S and Dunlop, James S and McLure, Ross J and Stark, Daniel P},
  journal={Nature},
  volume={468},
  number={7320},
  pages={49--55},
  year={2010},
  publisher={Nature Publishing Group}
}

@Article{Ref:Furlanetto2019_Astro_White_paper,
  author  = {Steven Furlanetto and Judd D. Bowman and Jordan Mirocha and Jonathan C. Pober and Jack Burns and Chris L. Carilli and Julian Munoz and James Aguirre and Yacine Ali-Haimoud and Marcelo Alvarez and Adam Beardsley and George Becker and Patrick Breysse and Volker Bromm and Philip Bull and Tzu-Ching Chang and Xuelei Chen and Hsin Chiang and Joanne Cohn and Frederick Davies and David DeBoer and Joshua Dillon and Olivier Doré and Cora Dvorkin and Anastasia Fialkov and Bryna Hazelton and Daniel Jacobs and Kirit Karkare and Saul Kohn and Leon Koopmans and Ely Kovetz and Paul La Plante and Adam Lidz and Adrian Liu and Yin-Zhe Ma and Yi Mao and Kiyoshi Masui and Andrew Mesinger and Steven Murray and Aaron Parsons and Benjamin Saliwanchik and Jonathan Sievers and Nithyanandan Thyagarajan and Hy Trac and Eli Visbal and Matias Zaldarriaga},
  title   = {Astro 2020 Science White Paper: Fundamental Cosmology in the Dark Ages with 21-cm Line Fluctuations},
  journal = {arXiv preprint arXiv:1903.06212},
  year    = {2019},
}

@article{Ref:Rapetti2020_21cm,
  title={Global 21 cm Signal Extraction from Foreground and Instrumental Effects. II. Efficient and Self-consistent Technique for Constraining Nonlinear Signal Models},
  author={Rapetti, David and Tauscher, Keith and Mirocha, Jordan and Burns, Jack O},
  journal={The Astrophysical Journal},
  volume={897},
  number={2},
  pages={174},
  year={2020},
  publisher={IOP Publishing}
}

@inproceedings{Ref:Alibay2017_SunRISE,
  title={Sun Radio Interferometer Space Experiment (SunRISE) Proposal: Status Update},
  author={Alibay, Farah and W Lazio, T Joseph and Kasper, Justin C and Neilsen, Tim},
  year={2017},
  booktitle = {AIAA/USU Conference on Small Satellites},
  month     = {Aug.},
  address   = {Logan, UT}
}

@article{Ref:Kaiser1996_Wind,
  title={{WIND/WAVES} observations of man-made radio transmissions},
  author={Kaiser, ML and Desch, MD and Bougeret, J-L and Manning, R and Meetre, CA},
  journal={Geophysical research letters},
  volume={23},
  number={10},
  pages={1287--1290},
  year={1996},
  publisher={Wiley Online Library}
}

@article{Ref:Bougeret2008_STEREO,
  title={{S/WAVES:} The radio and plasma wave investigation on the {STEREO} mission},
  author={Bougeret, Jean-Louis and Goetz, K and Kaiser, ML and Bale, SD and Kellogg, PJ and Maksimovic, M and Monge, N and Monson, SJ and Astier, PL and Davy, S and others},
  journal={Space Science Reviews},
  volume={136},
  number={1-4},
  pages={487--528},
  year={2008},
  publisher={Springer}
}

@article{Ref:Bowman2018_EDGES,
  title={An absorption profile centred at 78 megahertz in the sky-averaged spectrum},
  author={Bowman, Judd D and Rogers, Alan EE and Monsalve, Raul A and Mozdzen, Thomas J and Mahesh, Nivedita},
  journal={Nature},
  volume={555},
  number={7694},
  pages={67--70},
  year={2018},
  publisher={Nature Publishing Group}
}

@article{burns2019dark,
  title={Dark Cosmology: Investigating Dark Matter \& Exotic Physics in the Dark Ages using the Redshifted 21-cm Global Spectrum},
  author={Burns, Jack O and Bale, Stuart and Bassett, Neil and Bowman, Judd and Bradley, Richard and Fialkov, Anastasia and Furlanetto, Steven and Hecht, Michael and Klein-Wolt, Marc and Lonsdale, Colin and others},
  journal={arXiv preprint arXiv:1902.06147},
  year={2019}
}

@article{bassett2020RFI,
  title={Characterizing the Radio Quiet Region Behind the Lunar Farside for Low Radio Frequency Experiments},
  author={Bassett, Neil and Rapetti, David and Burns, Jack O and Tauscher, Keith and MacDowall, Robert},
  journal={arXiv preprint arXiv:2003.03468},
  year={2020}
}

@article{Ref:Srianand2000cosmic,
  title={The cosmic microwave background radiation temperature at a redshift of 2.34},
  author={Srianand, Raghunathan and Petitjean, Patrick and Ledoux, Cedric},
  journal={Nature},
  volume={408},
  number={6815},
  pages={931--935},
  year={2000},
  publisher={Nature Publishing Group}
}

@article{Ref:Tauscher2018,
	title={Global 21 cm Signal Extraction from Foreground and Instrumental Effects. I. Pattern Recognition Framework for Separation Using Training Sets},
	author={Tauscher, Keith and Rapetti, David and Burns, Jack O and Switzer, Eric},
	journal={The Astrophysical Journal},
	volume={853},
	number={2},
	pages={187},
	year={2018},
	publisher={IOP Publishing}
}

@article{rao2017,
	title={Modeling the radio foreground for detection of CMB spectral distortions from the cosmic dawn and the epoch of reionization},
	author={Rao, Mayuri Sathyanarayana and Subrahmanyan, Ravi and Shankar, N Udaya and Chluba, Jens},
	journal={The Astrophysical Journal},
	volume={840},
	number={1},
	pages={33},
	year={2017},
	publisher={IOP Publishing}
}

@article{Ref:vanzani1997meteoroid,
  title={Micrometeoroid impacts on the lunar surface},
  author={Vanzani, V and Marzari, F and Dotto, E},
  journal={LPI},
  pages={1481},
  year={1997}
}

@article{Ref:Gopalswamy2004recent,
  title={Recent advances in the long-wavelength radio physics of the Sun},
  author={Gopalswamy, N},
  journal={Planetary and Space Science},
  volume={52},
  number={15},
  pages={1399--1413},
  year={2004},
  publisher={Elsevier}
}

@book{Ref:French1991lunar,
  title={Lunar sourcebook: A user's guide to the Moon},
  author={French, Bevan M and Heiken, Grant and Vaniman, David},
  year={1991},
  publisher={CUP Archive}
}

@article{Ref:Grimm2018new,
  title={New analysis of the Apollo 17 surface electrical properties experiment},
  author={Grimm, Robert E},
  journal={Icarus},
  volume={314},
  pages={389--399},
  year={2018},
  publisher={Elsevier}
}

@article{Ref:Honniball2020molecular,
  title={Molecular water detected on the sunlit Moon by SOFIA},
  author={Honniball, CI and Lucey, PG and Li, S and Shenoy, S and Orlando, TM and Hibbitts, CA and Hurley, DM and Farrell, WM},
  journal={Nature Astronomy},
  pages={1--7},
  year={2020},
  publisher={Nature Publishing Group}
}

@InProceedings{Ref:Bandyopadhyay2021_LCRT,
  author       = {S. Bandyopadhyay and P. McGarey and A. Goel and R. Rafizadeh and M. Delapierre and M. Arya and J. Lazio and P. Goldsmith and N. Chahat and A. Stoica and M. Quadrelli and I. Nesnas and K. Jenks and G. Hallinan},
  booktitle    = {{IEEE} Aerospace Conference},
  title        = {Conceptual Design of the Lunar Crater Radio Telescope ({LCRT}) on the Far Side of the {M}oon},
  organization = {IEEE},
  year         = {2021},
  notes = {accepted}
}

@Electronic{Ref:NASA-Nokia-Cellular-Network,
  title = {{2020 NASA Tipping Point Selections}},
  note  = {{URL}: \url{https://www.nasa.gov/directorates/spacetech/solicitations/tipping_points/2020_selections} [cited \today]},
}

@Electronic{Ref:TLS_RIEGL,
  title = {{RIEGL VZ-2000i Terrestrial Laser Scanning System}},
  note  = {{URL}: \url{http://products.rieglusa.com/item/terrestrial-scanners/vz-2000i-terrestrial-laser-scanning-system/1098} [cited \today]},
}

@Electronic{Ref:ARACMO_Anchor,
  title = {{ARACMO: Advanced Regolith Anchoring for Cable-assisted Mobility, Phase I}},
  note  = {{URL}: \url{https://techport.nasa.gov/view/34170} [cited \today]},
  year  = {2021},
  author = {Jeffrey Slostad},
}

@article{Ref:Schilizzi2007preliminary,
  title={Preliminary specifications for the square kilometre array},
  author={Schilizzi, RT and Alexander, P and Cordes, JM and Dewdney, PE and Ekers, RD and Faulkner, AJ and Gaensler, BM and Hall, PJ and Jonas, JL and Kellermann, KI},
  journal={SKA Memorandum},
  volume={100},
  year={2007},
  publisher={Citeseer}
}

@Electronic{Ref:Arecibo_LCRT_Astronomy,
  title = {{Arecibo is dead. Should we build its replacement on the Moon?}},
  note  = {{URL}: \url{https://astronomy.com/news/2021/01/arecibo-is-dead-should-we-build-its-replacement-on-the-moon} [cited \today]},
  year  = {2021},
  author = {Eric Betz},
}

@Electronic{Ref:TICRA_GRASP,
  title = {{TICRA GRASP}},
  note  = {{URL}: \url{https://www.ticra.com/software/grasp/} [cited \today]},
}

@techreport{Ref:Bandyopadhyay2021_NIAC_Phase1_Report,
  author       = {S. Bandyopadhyay and J. Lazio and P. Goldsmith and P. McGarey and A. Goel and R. Rafizadeh and M. Delapierre and M. Arya and  N. Chahat and A. Stoica and M. Quadrelli and I. Nesnas and K. Jenks and G. Hallinan and R. Wilson},
  title        = {Lunar Crater Radio Telescope ({LCRT}) on the Far Side of the {M}oon},
  institution = {{NASA Innovative Advanced Concepts (NIAC)} Phase 1 Report},
  year         = {2021},
}

@BOOK{Ref:NAP26141,
  title     = {Pathways to Discovery in Astronomy and Astrophysics for the 2020s},
  note      = {{URL}: \url{https://www.nap.edu/catalog/26141/pathways-to-discovery-in-astronomy-and-astrophysics-for-the-2020s} [cited \today]},
  year      = 2021,
  publisher = {National Academies of Sciences Engineering and Medicine},
  address   = {Washington, DC},
}

@article{Ref:Li2019ChangE3,
  title={In situ measurements of lunar dust at the {Chang'E-3} landing site in the northern Mare Imbrium},
  author={Li, Detian and Wang, Yi and Zhang, He and Zhuang, Jianhong and Wang, Xiaojun and Wang, Yongjun and Yang, Shengsheng and Sun, Zezhou and Wang, Xianrong and Chen, Liping and others},
  journal={Journal of Geophysical Research: Planets},
  volume={124},
  number={8},
  pages={2168--2177},
  year={2019},
  publisher={Wiley Online Library}
}

@article{Ref:Hollick2013LunarDust,
  title={Lunar weather measurements at three {Apollo} sites 1969--1976},
  author={Hollick, Monique and O'Brien, Brian J},
  journal={Space Weather},
  volume={11},
  number={11},
  pages={651--660},
  year={2013},
  publisher={Wiley Online Library}
}

@techreport{Ref:Rohweller1995FORTE,
  title={{FORTE} antenna element and release mechanism design},
  author={Rohweller, David J and Butler, T Af},
  year={1995},
  url   = {https://www.osti.gov/servlets/purl/10120264},
  institution={Los Alamos National Lab., NM (United States)}
}

@inproceedings{arya2016_1,
	address = {San Diego, California, USA},
	title = {Ultralight {Structures} for {Space} {Solar} {Power} {Satellites}},
	doi = {10.2514/6.2016-1950},
	booktitle = {3rd {AIAA} {Spacecraft} {Structures} {Conference}},
	publisher = {American Institute of Aeronautics and Astronautics},
	author = {Arya, Manan and Lee, Nicolas and Pellegrino, Sergio},
	month = jan,
	year = {2016},
}

@phdthesis{arya2016_2,
  title = {{Packaging and Deployment of Large Planar Spacecraft Structures}},
  author = {Manan Arya},
  year = {2016},
  school = {California Institute of Technology}
}

@article{zirbel2013,
	title = {Accommodating {Thickness} in {Origami}-{Based} {Deployable} {Arrays}},
	volume = {135},
	doi = {10.1115/1.4025372},
	number = {11},
	journal = {Journal of Mechanical Design},
	author = {Zirbel, Shannon A and Lang, Robert J and Thomson, Mark W and Sigel, Deborah A and Walkemeyer, Phillip E and Trease, Brian P and Magleby, Spencer P and Howell, Larry L},
	month = oct,
	year = {2013},
	pages = {111005},
}

@inproceedings{Murphy2005,
  title={Demonstration of a 20-m solar sail system},
  author={Murphy, David and McEachen, Michael and Macy, Brian and Gaspar, James},
  booktitle={46th AIAA/ASME/ASCE/AHS/ASC Structures, Structural Dynamics and Materials Conference},
  pages={2126},
  year={2005}
}

@inproceedings{Ref:Wang23_LCRT,
  title         = {Lift Wire Deployment and Anchoring System for the Lunar Crater Radio Telescope on the Far Side of the Moon},
  author        = {R. Wang and V. Gehlot and S. Bandyopadhyay and A. Goel and B. Byron and P. McGarey and R. Wilson and K. Jenks},
  booktitle     = {{AIAA SciTech} Space Exploration},
  month         = {Jan.},
  address       = {National Harbor, MD},
  year          = {2023}
}

@inproceedings{Ref:Arya23_LCRT,
  title         = {Kilometer-Scale Parabolic Reflector for a Radio Telescope in a Lunar Crater},
  author        = {M. Arya and A. Verniani and M. Delapierre and D. Pisanti and G. Gupta and A. Goel and J. Lazio and P. Goldsmith and S. Bandyopadhyay},
  booktitle     = {{AIAA SciTech} Space Exploration},
  month         = {Jan.},
  address       = {National Harbor, MD},
  year          = {2023}
}

@inproceedings{Ref:Goel22_LCRT,
  title         = {Ultra-Long Wavelength Radio Astronomy Using the Lunar Crater Radio Telescope ({LCRT}) on the Farside of the Moon},
  author        = {A. Goel and D. Pisanti and P. Mcgarey and G. Gupta and M. Arya and N. Chahat and P. Goldsmith and J. Lazio and S. Bandyopadhyay},
  booktitle     = {240th American Astronomical Society {(AAS)} Meeting},
  month         = {June},
  address       = {Pasadena, CA},
  year          = {2022}
}

@inproceedings{Ref:Gupta22_LCRT,
  title         = {Detector Development for the Lunar Crater Radio Telescope},
  author        = {G. Gupta and M. Arya and A. Goel and S. Bandyopadhyay and P. Goldsmith and P. Mcgarey and J. Lazio and N. Chahat},
  booktitle     = {Wireless, Antenna and Microwave Symposium {(WAMS)}},
  month         = {June},
  address       = {Rourkela, India},
  year          = {2022}
}

@inproceedings{Ref:Culbertson22_LCRT,
  title         = {Multi-Robot Assembly Scheduling for the Lunar Crater Radio Telescope on the Far-Side of the Moon},
  author        = {P. Culbertson and A. Goel and P. Mcgarey and M. Schwager and S. Bandyopadhyay},
  booktitle     = {{IEEE} Aerospace Conference},
  month         = {Mar.},
  address       = {Big Sky, MT},
  year          = {2022}
}

@article{Ref:Barker2016,
  title={A new lunar digital elevation model from the Lunar Orbiter Laser Altimeter and {SELENE} Terrain Camera},
  author={Barker, MK and Mazarico, E and Neumann, GA and Zuber, MT and Haruyama, Junichi and Smith, DE},
  journal={Icarus},
  volume={273},
  pages={346--355},
  year={2016},
  publisher={Elsevier}
}

@Electronic{Ref:LROC_Quickmap,
  title = {{LROC} Quickmap Tool},
  note  = {{URL}: \url{https://quickmap.lroc.asu.edu/} [cited \today]},
}

@article{Ref:Fa2015regolith,
  title={Regolith stratigraphy at the Chang'E-3 landing site as seen by lunar penetrating radar},
  author={Fa, Wenzhe and Zhu, Meng-Hua and Liu, Tiantian and Plescia, Jeffrey B},
  journal={Geophysical Research Letters},
  volume={42},
  number={23},
  pages={10--179},
  year={2015},
  publisher={Wiley Online Library}
}

@article{Ref:Bandfield2011lunar,
  title={Lunar surface rock abundance and regolith fines temperatures derived from LRO Diviner Radiometer data},
  author={Bandfield, Joshua L and Ghent, Rebecca R and Vasavada, Ashwin R and Paige, David A and Lawrence, Samuel J and Robinson, Mark S},
  journal={Journal of Geophysical Research: Planets},
  volume={116},
  number={E12},
  year={2011},
  publisher={Wiley Online Library}
}

@article{Ref:Cahill2014miniature,
  title={The miniature radio frequency instrument’s (Mini-RF) global observations of Earth’s Moon},
  author={Cahill, Joshua TS and Thomson, BJ and Patterson, G Wesley and Bussey, D Benjamin J and Neish, Catherine D and Lopez, Norberto R and Turner, F Scott and Aldridge, T and McAdam, M and Meyer, HM and others},
  journal={Icarus},
  volume={243},
  pages={173--190},
  year={2014},
  publisher={Elsevier}
}

@inproceedings{culbertson2019,
  title = {Multi-{{Robot Assembly Sequencing}} via {{Discrete Optimization}}},
  booktitle = {2019 {{IEEE}}/{{RSJ International Conference}} on {{Intelligent Robots}} and {{Systems}} ({{IROS}})},
  author = {Culbertson, Preston and Bandyopadhyay, Saptarshi and Schwager, Mac},
  year = {2019},
  month = nov,
  pages = {6502--6509},
  month_numeric = {11}
}

@article{bektas2006a,
  title = {The Multiple Traveling Salesman Problem: {{An}} Overview of Formulations and Solution Procedures},
  shorttitle = {The Multiple Traveling Salesman Problem},
  author = {Bektas, Tolga},
  year = {2006},
  month = jun,
  journal = {Omega},
  volume = {34},
  number = {3},
  pages = {209--219},
  issn = {0305-0483},
  language = {English}
}

@article{dohn2011a,
  title = {The Vehicle Routing Problem with Time Windows and Temporal Dependencies},
  author = {Dohn, Anders and Rasmussen, Matias Sevel and Larsen, Jesper},
  year = {2011},
  journal = {Networks. An International Journal},
  volume = {58},
  number = {4},
  pages = {273--289},
  issn = {1097-0037},
  language = {English}
}

@incollection{nemhauser1988,
  title = {The Scope of Integer and Combinatorial Optimization},
  booktitle = {Integer and Combinatorial Optimization},
  author = {Nemhauser, George and Wolsey, Laurence},
  year = {1988},
  eprint = {https://onlinelibrary.wiley.com/doi/pdf/10.1002/9781118627372.ch1},
  pages = {1--26},
  publisher = {{John Wiley \& Sons, Ltd}},
  chapter = {I.1},
  isbn = {978-1-118-62737-2}
}

@misc{jones1998,
  title = {Survey of Job Shop Scheduling Techniques},
  author = {Jones, Albert and Rabelo, Luis},
  year = {1998},
  publisher = {{Encyclopedia of Electrical and Electronics Engineering}},
  language = {English}
}

@article{jimenez2013a,
  title = {Survey on Assembly Sequencing: {{A}} Combinatorial and Geometrical Perspective},
  shorttitle = {Survey on Assembly Sequencing},
  author = {Jim{\'e}nez, P.},
  year = {2013},
  month = apr,
  journal = {Journal of Intelligent Manufacturing},
  volume = {24},
  number = {2},
  pages = {235--250},
  issn = {0956-5515, 1572-8145},
  language = {English}
}

@inproceedings{brown2020a,
  title = {Optimal {{Sequential Task Assignment}} and {{Path Finding}} for {{Multi}}-{{Agent Robotic Assembly Planning}}},
  booktitle = {2020 {{IEEE International Conference}} on {{Robotics}} and {{Automation}} ({{ICRA}})},
  author = {Brown, Kyle and Peltzer, Oriana and Sehr, Martin A. and Schwager, Mac and Kochenderfer, Mykel J.},
  year = {2020},
  month = may,
  pages = {441--447},
  issn = {2577-087X}
}

@inproceedings{yu2013b,
  title = {Planning Optimal Paths for Multiple Robots on Graphs},
  booktitle = {2013 {{IEEE International Conference}} on {{Robotics}} and {{Automation}}},
  author = {Yu, Jingjin and LaValle, Steven M.},
  year = {2013},
  month = may,
  pages = {3612--3617}
}

@misc{gurobi,
  title = {Gurobi Optimizer Reference Manual},
  author = {{Gurobi Optimization, LLC}},
  year = {2021}
}

@article{acton2018,
  title = {A Look towards the Future in the Handling of Space Science Mission Geometry},
  author = {Acton, Charles and Bachman, Nathaniel and Semenov, Boris and Wright, Edward},
  year = {2018},
  month = jan,
  journal = {Planetary and Space Science},
  volume = {150},
  pages = {9--12},
  issn = {00320633},
  language = {en}
}

@misc{trimesh,
    author = {{Dawson-Haggerty et al.}},
    title = {\texttt{trimesh}},
    howpublished = {\url{https://trimsh.org/}},
    version = {3.2.0},
    date = {2019-12-8},
}

@misc{potpourri3d,
    author = {Nicholas Sharp},
    title = {\texttt{potpourri3d}},
    howpublished = {\url{https://github.com/nmwsharp/potpourri3d}},
    version = {0.0.4},
    date = {2021-5-28},
}

@article{golden1979a,
  title = {A {{Framework For Probabilistic Vehicle Routing}}},
  author = {Golden, Bruce L. and Yee, James R.},
  year = {1979},
  month = jun,
  journal = {A I I E Transactions},
  volume = {11},
  number = {2},
  pages = {109--112},
  issn = {0569-5554},
  language = {English}
}

@article{laporte1992a,
  title = {The {{Vehicle Routing Problem}} with {{Stochastic Travel Times}}},
  author = {Laporte, Gilbert and Louveaux, Fran{\c c}ois and Mercure, H{\'e}l{\`e}ne},
  year = {1992},
  month = aug,
  journal = {Transportation Science},
  volume = {26},
  number = {3},
  pages = {161--170},
  issn = {0041-1655, 1526-5447},
  language = {English}
}

@article{malandraki1992,
  title = {Time {{Dependent Vehicle Routing Problems}}: {{Formulations}}, {{Properties}} and {{Heuristic Algorithms}}},
  shorttitle = {Time {{Dependent Vehicle Routing Problems}}},
  author = {Malandraki, Chryssi and Daskin, Mark S.},
  year = {1992},
  month = aug,
  journal = {Transportation Science},
  volume = {26},
  number = {3},
  pages = {185--200},
  issn = {0041-1655, 1526-5447},
  language = {en}
}

@article{andresfigliozzi2012,
  title = {The Time Dependent Vehicle Routing Problem with Time Windows: {{Benchmark}} Problems, an Efficient Solution Algorithm, and Solution Characteristics},
  shorttitle = {The Time Dependent Vehicle Routing Problem with Time Windows},
  author = {Andres Figliozzi, Miguel},
  year = {2012},
  month = may,
  journal = {Transportation Research Part E: Logistics and Transportation Review},
  volume = {48},
  number = {3},
  pages = {616--636},
  issn = {13665545},
  language = {en}
}

@article{mor2020,
  title = {Vehicle Routing Problems over Time: A Survey},
  shorttitle = {Vehicle Routing Problems over Time},
  author = {Mor, A. and Speranza, M. G.},
  year = {2020},
  month = jun,
  journal = {4OR},
  volume = {18},
  number = {2},
  pages = {129--149},
  issn = {1619-4500, 1614-2411},
  language = {en}
}

@article{laporte1992b,
  title = {The Traveling Salesman Problem: {{An}} Overview of Exact and Approximate Algorithms},
  shorttitle = {The Traveling Salesman Problem},
  author = {Laporte, Gilbert},
  year = {1992},
  month = jun,
  journal = {European Journal of Operational Research},
  volume = {59},
  number = {2},
  pages = {231--247},
  issn = {03772217},
  language = {en}
}

@article{vandenakker2008a,
  title = {Minimizing the Number of Late Jobs in a Stochastic Setting Using a Chance Constraint},
  author = {{van den Akker}, Marjan and Hoogeveen, Han},
  year = {2008},
  month = feb,
  journal = {Journal of Scheduling},
  volume = {11},
  number = {1},
  pages = {59--69},
  issn = {1094-6136, 1099-1425},
  language = {English}
}

@inproceedings{ma2018a,
  title = {Multi-{{Agent Path Finding}} with {{Deadlines}}},
  booktitle = {Proceedings of the {{Twenty}}-{{Seventh International Joint Conference}} on {{Artificial Intelligence}}},
  author = {Ma, Hang and Wagner, Glenn and Felner, Ariel and Li, Jiaoyang and Kumar, T. K. Satish and Koenig, Sven},
  year = {2018},
  month = jul,
  pages = {417--423},
  publisher = {{International Joint Conferences on Artificial Intelligence Organization}},
  address = {{Stockholm, Sweden}},
  isbn = {978-0-9992411-2-7},
  language = {English}
}

@inproceedings{honig2018a,
  title={Conflict-based search with optimal task assignment},
  author={H{\"o}nig, Wolfgang and Kiesel, Scott and Tinka, Andrew and Durham, Joseph and Ayanian, Nora},
  booktitle={Proceedings of the International Joint Conference on Autonomous Agents and Multiagent Systems},
  year={2018}
}

@article{beale1969,
  title = {Special Facilities in a General Mathematical Programming System for Nonconvex Problems Using Ordered Sets of Variables},
  author = {Beale, E. and Tomlin, John},
  year = {1969},
  month = jan,
  journal = {Operational Research},
  volume = {69},
  pages = {447--454}
}

@article{dunning2017,
  title = {{{JuMP}}: {{A}} Modeling Language for Mathematical Optimization},
  author = {Dunning, Iain and Huchette, Joey and Lubin, Miles},
  year = {2017},
  journal = {SIAM Review},
  volume = {59},
  number = {2},
  pages = {295--320}
}

@article{crane2017,
  title = {The Heat Method for Distance Computation},
  author = {Crane, Keenan and Weischedel, Clarisse and Wardetzky, Max},
  year = {2017},
  month = oct,
  journal = {Communications of The Acm},
  volume = {60},
  number = {11},
  pages = {90--99},
  publisher = {{ACM}},
  address = {{New York, NY, USA}},
  issn = {0001-0782},
  acmid = {3131280},
  issue_date = {November 2017}
}

@book{flaherty2013,
  title = {Riemannian Geometry},
  author = {Flaherty, F. and {do Carmo}, M.P.},
  year = {2013},
  series = {Mathematics: {{Theory}} \& Applications},
  publisher = {{Birkh\"auser Boston}},
  isbn = {978-0-8176-3490-2},
  lccn = {91037377}
}

@article{ascher1981,
  title = {Reformulation of {{Boundary Value Problems}} into ``{{Standard}}'' {{Form}}},
  author = {Ascher, U. and Russell, R. D.},
  year = {1981},
  month = apr,
  journal = {SIAM Review},
  volume = {23},
  number = {2},
  pages = {238--254},
  issn = {0036-1445, 1095-7200},
  language = {en}
}

@phdthesis{tibert2002,
	address = {Stockholm, Sweden},
	title = {Deployable {Tensegrity} {Structures} for {Space} {Applications}},
	school = {Royal Institute of Technology},
	author = {Tibert, Gunnar},
	year = {2002},
}

@inproceedings{tibert2003,
	address = {Norfolk, Virginia},
	title = {Optimal {Design} of {Tension} {Truss} {Antennas}},
	doi = {10.2514/6.2003-1629},
	booktitle = {44th {AIAA}/{ASME}/{ASCE}/{AHS}/{ASC} {Structures}, {Structural} {Dynamics}, and {Materials} {Conference}},
	author = {Tibert, Gunnar},
	month = apr,
	year = {2003},
}

@article{miura1990,
	title = {Concept of the tension truss antenna},
	volume = {28},
	url = {https://arc.aiaa.org/doi/10.2514/3.25172},
	doi = {10.2514/3.25172},
	number = {6},
	journal = {AIAA Journal},
	author = {Miura, Koryo and Miyazaki, Yasuyuki},
	month = jun,
	year = {1990},
	pages = {1098--1104},
}

@inproceedings{thomson1999,
	title = {The {AstroMesh} deployable reflector},
	doi = {10.1109/APS.1999.838231},
	booktitle = {IEEE Antennas and Propagation Society International Symposium},
	author = {Thomson, Mark W},
	year = {1999},
	pages = {1516--1519},
}

@inproceedings{takano1994,
  author = {Takano, T. and Natori, M. and Miyoshi, K.},
  booktitle = {Proceedings of IEEE Antennas and Propagation Society International Symposium and URSI National Radio Science Meeting}, 
  title = {A tension-truss deployable antenna for space-use and its obtainable characteristics}, 
  year = {1994},
  volume = {2},
  pages = {878--881},
  doi={10.1109/APS.1994.407925}
}

@inbook{bassily2013,
  title = {Handbook of Reflector Antennas and Feed Systems Volume 3: Applications of Reflectors},
  editor = {Rao, Sudhakar and Shafai, Lotfollah and Sharma, Satish K},
  chapter = {Deployable Reflectors},
  author = {Bassily, Samir F and Thomson, Mark W},
  publisher = {Artech House},
  year = {2013},
  pages = {341--382},
}

@article{linkwitz1971,
  title = {{Einige Bemerkungen
zur Berechnung von vorgespannten Seilnetzkonstruktionen
(Remarks concerning the analysis of
prestressed cable structures)}},
  author = {Linkwitz, K and Schek, H-J},
  year = 1971,
  journal = {Ingenieur-Archiv},
  volume = {40},
  pages = {145--158}
}

@article{schek1974,
  author = {Schek, H-J},
  title = {The force density method for form finding and computation of general networks},
  journal = {Computational Methods in Applied Mechanics and Engineering},
  volume = {3},
  pages = {115--134},
  year = {1974}
}

@article{arya2021,
author = {Manan Arya and Flora S. Mechentel and David R. Webb and John B. Steeves and Doug Lisman and Stuart B. Shaklan and Samuel  C. Bradford and Eric Kelso and Kenzo Neff and Amanda Swain and Andrei Iskra and Neal Beidleman and John D. Stienmier and Gregg Freebury and Andrew Tomchek and Tayler Thomas and Craig Hazelton and Kassi Butler and Kamron Medina and Mike Pulford and Larry Adams and David Hepper and Dana Turse},
title = {{Demonstration of deployment repeatability of key subsystems of a furled starshade architecture}},
volume = {7},
journal = {Journal of Astronomical Telescopes, Instruments, and Systems},
number = {2},
publisher = {SPIE},
pages = {1 -- 29},
year = {2021},
doi = {10.1117/1.JATIS.7.2.021202}
}

@article{shampine2008,
    title = {{MATLAB Program for Quadrature in 2D}},
    author = {Shampine, L F},
    journal = {Applied Mathematics and Computation},
    volume = {202},
    number = {1},
    year = 2008,
    pages = {266--274}
}

@inbook{zienkiewicz2005,
    title = {{The Finite Method: Its Basis and Fundamentals}},
    author = {Zienkiewicz, O C and Taylor, R L and Zhu, J Z},
    year = {2005},
    edition = {6},
    chapter = {5},
    pages = {164--165},
    publisher = {Elsevier Butterworth-Heinemann},
    address = {Oxford, UK}
}

@article{guest2006,
	title = {The stiffness of prestressed frameworks: {A} unifying approach},
	volume = {43},	
	doi = {10.1016/j.ijsolstr.2005.03.008},	
	journal = {International Journal of Solids and Structures},
	author = {Guest, Simon},
	year = {2006},	
	pages = {842--854}	
}

@inproceedings{drake1986,
    title = {{Very Large Arecibo-Type Telescopes}},
    author = {Frank D Drake},
    booktitle = {{Future Astronomical Observatories on the Moon}},
    editors = {Jack O Burns and Wendell W Mendell},
    address = {Houston, TX},
    year = {1986},
    pages = {91},
    note = {{NASA Conference Publication 2489}}
}

@article{johnson_1988,
	title = {Engineering for a 21st {Century} {Lunar} {Observatory}},
	volume = {1},
	doi = {10.1061/(ASCE)0893-1321(1988)1:1(35)},
	number = {1},
	journal = {Journal of Aerospace Engineering},
	author = {Johnson, Stewart W.},
	month = jan,
	year = {1988},
	pages = {35--51},
}

@misc{langMathematica,
    title = {{Mathematica 8 Notebook}},
    howpublished = {{https://langorigami.com/publication/accommodating-thickness-in-origami-based-deployable-arrays/}},
    year = {2012}
}

@inproceedings{dufour_2021,
	title = {Origami {Deployable} {Reflector} {Antenna} for {CubeSats}},
	doi = {10.2514/6.2021-1703},
	booktitle = {{AIAA} {Scitech} 2021 {Forum}},
	publisher = {American Institute of Aeronautics and Astronautics},
	author = {Dufour, Louis and Datashvili, Leri S. and Guinot, Francois and Legay, Hervé and Goussetis, George},
	month = jan,
	year = {2021},
}

@article{parque_2021,
	title = {Packaging of thick membranes using a multi-spiral folding approach: {Flat} and curved surfaces},
	volume = {67},
	doi = {10.1016/j.asr.2020.09.040},
	number = {9},
	journal = {Advances in Space Research},
	author = {Parque, Victor and Suzaki, Wataru and Miura, Satoshi and Torisaka, Ayako and Miyashita, Tomoyuki and Natori, Michihiro},
	month = may,
	year = {2021},
	pages = {2589--2612},
}

@phdthesis{Ref:Ebert2017dynamic,
  title={Dynamic anchoring in soft regolith for celestial exploration},
  author={Ebert, Tom and Larochelle, Pierre},
  year={2017},
  school={Ph. D. thesis, Florida Institute of Technology, Melbourne, FL}
}

@techreport{Ref:Anderson2016talus,
  title={Talus Low-G Anchoring System Final Design Review},
  year={2016},
  author={Anderson, Aaron and Stofleth, Matt and Lutz, Jeff and Niksa, Mike and Patel, Harsh},
  institution = {Purdue University},
}

@Electronic{Ref:Machine_Moon,
  title = {{Machine to melt Moon rocks and derive metals may launch in 2024}},
  note  = {{URL}: \url{https://arstechnica.com/science/2022/01/machine-to-melt-moon-rocks-and-derive-metals-may-launch-in-2024/} [cited \today]},
}

@incollection{Ref:Crabtree2008helical,
  title={Helical anchors: Lateral resistance for shaping the lunar surface},
  author={Crabtree, Jason and Klosky, J Ledlie and Gash, Richard and Miller, Daniel},
  booktitle={Earth \& Space 2008: Engineering, Science, Construction, and Operations in Challenging Environments},
  pages={1--10},
  year={2008}
}

@inproceedings{Ref:Dille2020phalanx,
  title={{PHALANX}: Expendable projectile sensor networks for planetary exploration},
  author={Dille, Michael and Nuch, Danny and Gupta, Shiven and McCabe, Steven and Verzic, Nicholas and Fong, Terry and Wong, Uland},
  booktitle={2020 IEEE Aerospace Conference},
  pages={1--12},
  year={2020},
  organization={IEEE}
}

@Electronic{Ref:SPIDER,
  title = {{Sensing and Positioning in Deep Environments with Retrieval (SPIDER)}},
  note  = {{URL}: \url{https://www.sbir.gov/sbirsearch/detail/1671171} [cited \today]},
}

@inproceedings{Ref:Kollmer2021probing,
  title={Probing regolith-covered surfaces in low gravity},
  author={Kollmer, Jonathan E and Featherstone, Jack and Bullard, Robert and Emm, Tristan and Jackson, Anna and Reid, Riley and Shefferman, Sean and Dove, Adrienne and Colwell, Joshua and Daniels, Karen E},
  booktitle={EPJ Web of Conferences},
  volume={249},
  pages={02005},
  year={2021},
  organization={EDP Sciences}
}

@Electronic{Ref:Comet_Hitchhiker,
  title = {{Comet Hitchhiker Would Take Tour of Small Bodies}},
  note  = {{URL}: \url{https://www.nasa.gov/feature/jpl/comet-hitchhiker-would-take-tour-of-small-bodies} [cited \today]},
}

@article{Ref:Taylor2005microwave,
  title={Microwave sintering of lunar soil: properties, theory, and practice},
  author={Taylor, Lawrence A and Meek, Thomas T},
  journal={Journal of Aerospace Engineering},
  volume={18},
  number={3},
  pages={188--196},
  year={2005},
  publisher={American Society of Civil Engineers}
}

@article{Ref:Zhang2021rock,
  title={Rock abundance and evolution of the shallow stratum on Chang'e-4 landing site unveiled by lunar penetrating radar data},
  author={Zhang, Ling and Xu, Yi and Bugiolacchi, Roberto and Hu, Bin and Liu, Cai and Lai, Jialong and Zeng, Zhaofa and Huo, Zhijun},
  journal={Earth and Planetary Science Letters},
  volume={564},
  pages={116912},
  year={2021},
  publisher={Elsevier}
}

@Electronic{Ref:Rosetta,
  title = {{Roset­ta - Eu­rope's comet chas­er}},
  note  = {{URL}: \url{https://www.dlr.de/content/en/missions/rosetta.html} [cited \today]},
}

@Electronic{Ref:InSight,
  title = {{InSight}},
  note  = {{URL}: \url{https://en.wikipedia.org/wiki/InSight} [cited \today]},
}

@techreport{Ref:Schrader2010lunar,
  title={Lunar regolith simulant user's guide},
  author={Schrader, CM and Rickman, DL and McLemore, CA and Fikes, JC},
  year={2010},
  institution = {NASA Marshall Space Flight Center},
}

@inproceedings{Ref:McGarey2021liftwire,
  title={Development of a Loop Antenna Deployment System for TEM-Based Subsurface Mars Water Detection},
  author={McGarey, Patrick and Carpenter, Kalind and Nunes, Daniel and Barba, Nathan and Manthena, Raju and Krieger, Seth and Burgin, Mariko and Giersch, Louis and Grimm, Robert and Stamenkovic, Vlada},
  booktitle={IEEE Aerospace Conference},
  pages={1--11},
  year={2022},
  organization={IEEE}
}

@techreport{Ref:Chen2012proj,
	title = {P5643 {Projectile} {Launcher}},
	author = {Chen, Po Ching and Cox, James and Cunningham, Gisselle},
	pages = {19},
    year = {2012},
    note  = {{URL}: \url{http://mechatronics.engineering.nyu.edu/pdf/pl-report.pdf} [cited \today]},
    institution = {New York University},
}

@article{Ref:Divi2020spring,
	title = {Latch-based control of energy output in spring actuated systems},
	volume = {17},
	doi = {10.1098/rsif.2020.0070},
	number = {168},
	journal = {Journal of The Royal Society Interface},
	author = {Divi, Sathvik and Ma, Xiaotian and Ilton, Mark and St. Pierre, Ryan and Eslami, Babak and Patek, S. N. and Bergbreiter, Sarah},
	month = jul,
	year = {2020},
	note = {Publisher: Royal Society},
}

@article{Ref:Volk2018pyro,
	title = {Development and testing of a pyro-driven launcher for harpoon-based comet sample acquisition},
	volume = {152},
	issn = {0094-5765},
	doi = {10.1016/j.actaastro.2018.07.045},
	journal = {Acta Astronautica},
	author = {Völk, Stefan and Ulamec, Stephan and Biele, Jens and Hecht, Matthias and Lell, Peter and Fleischmann, Josef and Althapp, Sebastian and Grebenstein, Markus and Nuth, Joseph A. and Wegel, Donald C. and Smith, Walter F. and Purves, Lloyd R. and Adams, Douglas S. and Hill, Stuart and Leary, James C. and Weaver, Harold A. and Sandford, Scott A.},
	month = nov,
	year = {2018},
	pages = {218--228},
}

@inproceedings{Ref:Manohar2016characterization,
  title={Characterization of Ka-band mesh surfaces for CubeSat reflector antennas: From simple wire grid model to complex knits},
  author={Manohar, Vignesh and Rahmat-Samii, Yahya},
  booktitle={2016 United States National Committee of URSI National Radio Science Meeting (USNC-URSI NRSM)},
  pages={1--2},
  year={2016},
  organization={IEEE}
}

@article{Ref:Chahat2020radar,
  title={Radar in a CubeSat: RainCube},
  author={Chahat, Nacer and Sauder, Jonathan and Babuscia, Alessandra and Thomson, Mark},
  journal={CubeSat Antenna Design},
  pages={91--138},
  year={2020},
  publisher={Wiley Online Library}
}

@techreport{Ref:Ddeboer2015hera,
  title={{HERA} Phase {I} feed design},
  author={DeBoer, David},
  year={2015},
  institution={Department of Astronomy, University of California Berkeley},
}

@article{Ref:Akgiray2012circular,
  title={Circular quadruple-ridged flared horn achieving near-constant beamwidth over multioctave bandwidth: Design and measurements},
  author={Akgiray, Ahmed and Weinreb, Sander and Imbriale, William A and Beaudoin, Christopher},
  journal={IEEE Transactions on antennas and propagation},
  volume={61},
  number={3},
  pages={1099--1108},
  year={2012},
  publisher={IEEE}
}

@article{Ref:Yang2011cryogenic,
  title={Cryogenic 2--13 {GHz} eleven feed for reflector antennas in future wideband radio telescopes},
  author={Yang, Jian and Pantaleev, Miroslav and Kildal, Per-Simon and Klein, Benjamin and Karandikar, Yogesh and Helldner, Leif and Wadefalk, Niklas and Beaudoin, Christopher},
  journal={IEEE Transactions on Antennas and Propagation},
  volume={59},
  number={6},
  pages={1918--1934},
  year={2011},
  publisher={IEEE}
}

@article{Ref:Abdalmalak2019ultrawideband,
  title={Ultrawideband conical log-spiral circularly polarized feed for radio astronomy},
  author={Abdalmalak, Kerlos Atia and Botello, Gabriel Santamar{\'\i}a and Llorente-Romano, Sergio and Rivera-Lavado, Alejandro and Flygare, Jonas and Fern{\'a}ndezs, Jos{\'e} Antonio L{\'o}pez and Puente, Jos{\'e} Manuel Serna and Garc{\'\i}a-Castillo, Luis Emilio and Segovia-Vargas, Daniel and Pantaleev, Miroslav and others},
  journal={IEEE Transactions on Antennas and Propagation},
  volume={68},
  number={3},
  pages={1995--2007},
  year={2019},
  publisher={IEEE}
}

@article{Ref:Bolli2020test,
  title={Test-driven design of an active dual-polarized log-periodic antenna for the square kilometre array},
  author={Bolli, Pietro and Mezzadrelli, Lorenzo and Monari, Jader and Perini, Federico and Tibaldi, Alberto and Virone, Giuseppe and Bercigli, Mirko and Ciorba, Lorenzo and Di Ninni, Paola and Labate, Maria Grazia and others},
  journal={IEEE Open Journal of Antennas and Propagation},
  volume={1},
  pages={253--263},
  year={2020},
  publisher={IEEE}
}

@article{Ref:Van2013lofar,
  title={{LOFAR}: The low-frequency array},
  author={van Haarlem, Michael P and Wise, Michael W and Gunst, AW and Heald, George and McKean, John P and Hessels, Jason WT and de Bruyn, A Ger and Nijboer, Ronald and Swinbank, John and Fallows, Richard and others},
  journal={Astronomy \& astrophysics},
  volume={556},
  pages={A2},
  year={2013},
  publisher={EDP Sciences}
}

@article{Ref:Pellegrino2021,
    author = "Andrew J. Lee and Sergio Pellegrino",
    title = "Cable-Stayed Architectures for Large Deployable Spacecraft.",
    journal = {AIAA Scitech 2021 Forum.},
    year = {2021},
    DOI = {10.2514/6.2021-1386},
}

@inproceedings{Ref:Fernandez2017advanced,
  title={Advanced deployable shell-based composite booms for small satellite structural applications including solar sails},
  author={Fernandez, Juan M},
  booktitle={International Symposium on Solar Sailing 2017},
  number={NF1676L-25486},
  year={2017}
}

@inproceedings{Ref:Lake2002development,
  title={Development of coilable longerons using elastic memory composite material},
  author={Lake, Mark and Hazelton, Craig and Murphey, Thomas and Murphy, Dave},
  booktitle={43rd AIAA/ASME/ASCE/AHS/ASC Structures, Structural Dynamics, and Materials Conference},
  pages={1453},
  year={2002}
}

@inproceedings{Ref:McEachen2005st8,
  title={The {ST8 SAILMAST} validation experiment},
  author={McEachen, Michael and Trautt, Thomas and Murphy, David},
  booktitle={46th AIAA/ASME/ASCE/AHS/ASC Structures, Structural Dynamics and Materials Conference},
  pages={1884},
  year={2005}
}

@article{Ref:Grun1985,
  title={Collisional balance of the meteoritic complex},
  author={Gr{\"u}n, Eberhard and Zook, Herbert A and Fechtig, Hugo and Giese, RH},
  journal={Icarus},
  volume={62},
  number={2},
  pages={244--272},
  year={1985},
  publisher={Elsevier}
}

@article{Ref:Stubbs2007dynamic,
  title={A dynamic fountain model for dust in the lunar exosphere},
  author={Stubbs, Timothy J and Vondrak, Richard R and Farrell, William M},
  journal={Dust in Planetary Systems},
  volume={643},
  pages={185--189},
  year={2007}
}

@techreport{Ref:Mckay1971saturn,
  title={{Saturn V} Launch Vehicle, Flight Evaluation Report--{AS}--512, Apollo 16 Mission},
  author={McKay, GH},
  year={1972},
  institution={NASA}
}

@article{Ref:Afshar2015review,
  title={Review of dust transport and mitigation technologies in lunar and Martian atmospheres},
  author={Afshar-Mohajer, Nima and Wu, Chang-Yu and Curtis, Jennifer Sinclair and Gaier, James R},
  journal={Advances in Space Research},
  volume={56},
  number={6},
  pages={1222--1241},
  year={2015},
  publisher={Elsevier}
}

@article{Ref:Pritchard2012,
  title={21 cm cosmology in the 21st century},
  author={Pritchard, Jonathan R and Loeb, Abraham},
  journal={Reports on Progress in Physics},
  volume={75},
  number={8},
  pages={086901},
  year={2012},
  publisher={IOP Publishing}
}

@article{Ref:Haslam1982,
  title={A 408-MHZ All-Sky Continuum Survey. II. The Atlas of Contour Maps},
  author={Haslam, C. G. T and Salter, C. J. and Stoffe, H. and Wilson, W. E.},
  journal={Astronomy and Astrophysics Supplement},
  volume={47},
  number={1},
  pages={},
  year={1982},
  publisher={}
}

@article{Ref:Tauscher2020,
  title={Formulating and Critically Examining the Assumptions of Global 21 cm Signal Analyses: How to Avoid the False Troughs That Can Appear in Single-spectrum Fits},
  author={Tauscher, Keith and Rapetti, David and Burns, Jack O.},
  journal={The Astrophysical Journal},
  volume={897},
  number={2},
  pages={},
  year={2020},
  publisher={}
}

@article{Ref:Tauscher2020III,
	title={Global 21 cm Signal Extraction from Foreground and Instrumental Effects. III. Utilizing Drift-scan Time Dependence and Full Stokes Measurements},
	author={Tauscher, Keith and Rapetti, David and Burns, Jack O},
	journal={The Astrophysical Journal},
	volume={897},
	number={2},
	pages={175},
	year={2020},
	publisher={IOP Publishing}
}

@article{Ref:Tauscher2021IV,
	title={Global 21 cm Signal Extraction from Foreground and Instrumental Effects. IV. Accounting for Realistic Instrument Uncertainties and Their Overlap with Foreground and Signal Models},
	author={Tauscher, Keith and Rapetti, David and Nhan, Bang D. and Handy, Alec and Bassett, Neil and Hibbard, Joshua and Bordenave, David and Bradley, Richard F. and Burns, Jack O},
	journal={The Astrophysical Journal},
	volume={915},
	number={1},
	pages={66},
	year={2021},
	publisher={IOP Publishing}
}

@article{Ref:Ando2007,
	title={Bayesian predictive information criterion for the evaluation of hierarchical Bayesian and empirical Bayes models},
	author={Ando, Tomohiro},
	journal={Biometrika},
	volume={94},
	number={2},
	pages={443-458},
	year={2007},
	publisher={}
}

@article{Ref:HEALPix2005,
  title={{HEALPix}: A framework for high-resolution discretization and fast analysis of data distributed on the sphere},
  author={Gorski, Krzysztof M and Hivon, Eric and Banday, Anthony J and Wandelt, Benjamin D and Hansen, Frode K and Reinecke, Mstvos and Bartelmann, Matthia},
  journal={The Astrophysical Journal},
  volume={622},
  number={2},
  pages={759--771},
  year={2005},
  publisher={IOP Publishing}
}

@electronic{PERSES,
  author = {Tauscher, Keith and Bassett, Neil and Hibbard Joshua},
  title = {{Pre-EoR Signal Extraction Software (PERSES)}},
  Note = {{URL}: \url{https://github.com/CU-NESS/perses} [cited \today]},
}

@book{Ref:Condon2016,
  title = {Essential Radio Astronomy},
  subtitle = {1st edn},
  author = {Condon, J. and Ransom, S.},
  volume = {4},
  year = {2016}, 
  publisher = {41 William St, Princeton, NJ 08540: Princeton University Press},
}

@article{Ref:Hibbard2020,
	title={Modeling the Galactic Foreground and Beam Chromaticity for Global 21 cm Cosmology},
	author={Hibbard, Joshua J. and Tauscher, K. and Rapetti, D. and Burns, Jack O.},
	journal={The Astrophysical Journal},
	volume={905},
	number={2},
	pages={113},
	year={2020},
	publisher={IOP Publishing}
}

@article{Ref:Pritchard2010,
	title={Constraining the unexplored period between the dark ages and reionization with observations of the global 21 cm signal},
	author={Pritchard, Jonathan R. and Loeb, Abraham},
	journal={Physical Review D},
	volume={82},
	number={023006},
	pages={},
	year={2010},
	publisher={}
}

@article{Ref:Komatsu2009,
	title={FIVE-YEAR WILKINSON MICROWAVE ANISOTROPY PROBE OBSERVATIONS: COSMOLOGICAL INTERPRETATION},
	author={Komatsu, E. and Dunkley, J. and  Nolta, M. R. and   Bennett, C. L. and  Gold, B. and Hinshaw, G.  and Jarosik, N. and Larson, D. and Limon, M.  and  Page, L. and Spergel, D. N. and Halpern, M. and Hill, R. S. and Kogut, A. and Meyer, S. S. and Tucker, G. S. and Weiland, J. L. and Wollack, E. and Wright, E. L.},
	journal={The Astrophysical Journal Supplement Series},
	volume={180},
	number={2},
	pages={330},
	year={2009},
	publisher={IOP Publishing}
}

@article{Ref:rao2017,
	title={Modeling the radio foreground for detection of CMB spectral distortions from the cosmic dawn and the epoch of reionization},
	author={Sathyanarayana Rao, Mayuri and Subrahmanyan, Ravi and Udaya Shankar, N  and Chluba, Jens},
	journal={The Astrophysical Journal},
	volume={840},
	number={1},
	pages={33},
	year={2017},
	publisher={IOP Publishing}
}

@article{Ref:Acton1996,
  title={Ancillary Data Services of NASA's Navigation and Ancillary Information Facility},
  author={Acton, C.H.},
  journal={Planetary and Space Science},
  volume={44},
  number={1},
  pages={65-70},
  year={1996},
  publisher={Elsevier}
}

@article{Ref:Acton2017,
  title={A look toward the future in the handling of space science mission geometry},
  author={Acton, C. and Bachman, N. and Semenov, B. and Wright, E.},
  journal={Planetary and Space Science},
  volume={150},
  number={},
  pages={9-12},
  year={2018},
  publisher={Elsevier}
}

@article{Ref:Annex2020,
  title={SpiceyPy: a Pythonic Wrapper for the SPICE Toolkit},
  author={Annex et al.},
  journal={Journal of Open Source Software},
  volume={5},
  number={46},
  pages={2050},
  year={2020},
  publisher={}
}

@electronic{Ref:NASA_Risk_Classification,
	Note = {{URL}: \url{https://psyche.asu.edu/nasa-risk-classification/} [cited \today]},
	Title = {NASA Risk Classification}
}

@electronic{Ref:ESA_Moonlight,
	Note = {{URL}: \url{https://www.esa.int/Applications/Telecommunications_Integrated_Applications/Lunar_satellites} [cited \today]},
	Title = {ESA Lunar satellites}
}

@electronic{Ref:Spidercam,
	Note = {{URL}: \url{https://en.wikipedia.org/wiki/Spidercam} [cited \today]},
	Title = {Spidercam}
}

@inproceedings{Ref:Coimbra2023LATTICE,
  title={Design of a Lunar Architecture for Tree Traversal in Service of Cabled Exploration},
  author={Coimbra, Kaila and Junker, Calle and Pabarcius, Lucas and Tisdale, Malcolm G and Boggaram, Sravani and Daigle, Robert and Ng, Nathan and Singh, Parul and Wexler, Tomas and Chung, Soon-Jo},
  booktitle={AIAA SCITECH Forum},
  pages={0020},
  year={2023}
}

@inproceedings{Ref:Panning2021FSS,
  title={Farside Seismic Suite (FSS): First seismic data from the farside of the Moon delivered by a commercial lander},
  author={Panning, Mark and Kedar, Sharon and Bowles, Neil and Calcutt, Simon and Cutler, James and Elliott, John and Garcia, Raphael F and Kawamura, Taichi and Lognonne, Philippe and Miller, Edward and others},
  booktitle={AGU Fall Meeting Abstracts},
  volume={2021},
  pages={P54C--01},
  year={2021}
}

@techreport{Ref:Valinia2022unique,
  title={Unique Science from the Moon in the Artemis Era},
  author={Valinia, Azita and Grunsfeld, John M and Hess, Michael G and Green, James and Schier, James and Haas, Jon P and Weber, Renee C and Dischinger, Charles and White, Nicholas E and McCleskey, Carey M and others},
  year={2022},
  institution={NASA Engineering and Safety Center (NESC)},
  Note = {{URL}: \url{https://www.nasa.gov/nesc/workshops/Unique-Science-from-the-Moon-in-the-Artemis-Era} [cited \today]},
}

@article{Ref:SARAS,
	title={Astrophysical constraints from the SARAS 3 non-detection of the cosmic dawn sky-averaged 21-cm signal},
	author={Bevins, HTJ and Fialkov, A and de Lera Acedo, E and Handley, WJ and Singh, S and Subrahmanyan, R and Barkana, R},
	journal={Nature Astronomy},
	pages={1--11},
	year={2022},
	publisher={Nature Publishing Group UK London},
}

@article{Ref:Withers2021theoretical,
  title={A theoretical assessment of the feasibility of potential Lunar Reconnaissance Orbiter radio occultation observations of the lunar ionosphere},
  author={Withers, Paul and Stubbs, TJ and Mazarico, E},
  journal={Advances in Space Research},
  volume={67},
  number={12},
  pages={4099--4109},
  year={2021},
  publisher={Elsevier},
}

@electronic{Ref:ALO,
	Note = {{URL}: \url{https://www.nasa.gov/sites/default/files/atoms/files/alo_tt_status_june_2022.pdf} [cited \today]},
	Title = {Astrophysical Lunar Observatory ({ALO})}
}

@electronic{Ref:Hongmeng,
	Note = {{URL}: \url{https://www.scmp.com/news/china/science/article/3187409/china-plans-view-universes-dark-past-using-fleet-telescopes} [cited \today]},
	Title = {China plans to view the universe’s dark past using a fleet of telescopes orbiting the moon}
}

@inproceedings{Ref:Wessen2013space,
  title={Space mission concept development using concept maturity levels},
  author={Wessen, Randii and Borden, Chester S and Ziemer, John K and Moeller, Robert C and Ervin, Joan and Lang, Jared},
  booktitle={AIAA Space 2013 Conference and Exposition},
  pages={5454},
  year={2013}
}

@electronic{Ref:TRL,
	Note = {{URL}: \url{https://esto.nasa.gov/trl/} [cited \today]},
	Title = {Technology Readiness Levels ({TRLs})}
}

@techreport{Ref:WH_Cislunar_Startegy_2022,
  author      = {Prabhakar, Arati and Koizumi, Kei and Daniels, Matthew and Bretl, Kathrine},
  title       = {National Cislunar Science and Technology Strategy},
  institution = {Executive Office of the President of the United States},
  year        = {2022},
  month       = {Nov.},
  note        = {{URL}: \url{https://www.whitehouse.gov/wp-content/uploads/2022/11/11-2022-NSTC-National-Cislunar-ST-Strategy.pdf} [cited \today]},
}

@article{Ref:Penzias1965measurement,
  title={A measurement of excess antenna temperature at 4080 Mc/s.},
  author={Penzias, Arno A and Wilson, Robert Woodrow},
  journal={Astrophysical Journal, vol. 142, p. 419-421},
  volume={142},
  pages={419--421},
  year={1965}
}

\end{document}